\documentclass[12pt]{article}
\usepackage{amsfonts}
\usepackage{amsmath}
\usepackage{amssymb}
\usepackage{graphicx}
\usepackage{color}
\usepackage[all, knot]{xy}
\usepackage{tikz}
\usepackage{array}
\usepackage{hyperref}
\usepackage{ulem}
\usepackage{booktabs}

\usepackage{comment}

\usepackage[utf8]{inputenc}
\usepackage{epstopdf}
\usepackage{subcaption}
\usepackage{amsthm}
\usepackage{enumitem}
\usepackage{mathrsfs}
\usepackage{mathtools}

\usepackage[margin=3cm]{geometry}

\def \be {\begin{equation}}
\def \ee {\end{equation}}
\def \bea {\begin{eqnarray}}
\def \eea {\end{eqnarray}}

\def \rr {\raise.35ex\hbox{\small $\prime$}\kern-.17em{\mbox{\large $\imath$}}}

\def \dels {\partial\kern-.6em /\kern.1em}
\def \As {{A\kern-.5em / \kern.5em}}
\def \Ds {D\kern-.7em / \kern.5em}

\def \ks {k\kern-.5em /}
\def \ls {l\kern-.5em /}

\def \dd {\dot{\delta}}

\newcommand{\ci}[1]{}

\newcommand{\p}{\partial}

\newcommand{\ba}{\begin{eqnarray}}
\newcommand{\ea}{\end{eqnarray}}
\newcommand{\bal}{\begin{align}}
\newcommand{\eal}{\end{align}}
\newcommand{\bay}[1]{\left(\begin{array}{#1}}
\newcommand{\eay}{\end{array}\right)}

\newcommand{\hide}[1]{}

\DeclareMathOperator{\Tr}{Tr}

\newlist{axioms}{enumerate}{2}
\setlist[axioms,1]{label=\textbf{A\arabic{axiomsi}.}, ref=A\arabic{axiomsi}}
\setlist[axioms,2]{label=\textbf{A\arabic{axiomsi}\rlap{\myEnumCounter{axiomsii}}.},%
                   ref=A\arabic{axiomsi}\myEnumCounter{axiomsii},%
                   align=parleft,%
                   leftmargin=0em,%
                   itemsep=1.4ex,%
                   before={\stepcounter{axiomsi}}}

  \usetikzlibrary{decorations.markings}

\renewcommand{\dd}{\mathrm{d}}

\hypersetup{hidelinks,pageanchor=false,bookmarksnumbered=true,pdftitle={Thermal Winding and Charge Selection in Surface-Defect Renyi Entropy}}
\allowdisplaybreaks[2]

\begin{document}
\begin{titlepage}

\begin{center}

\textbf{\LARGE
Thermal Winding and Charge Selection in Surface-Defect R\'enyi Entropy
\vskip.3cm
}
\vskip .5in
{\large
Chen-Te Ma$^{a}$ \footnote{e-mail address: yefgst@gmail.com}, 
\\
\vskip 1mm
}
{\sl
$^a$
Hetao Institute of  Mathematics and Interdisciplinary Sciences, Shenzhen,\\ 
Guangdong 518017, China.
}
\\
\vskip 1mm
\vspace{40pt}
\end{center}

\begin{abstract}
\noindent
A surface defect can change how entanglement grows with the ball's radius.
We join copies across the ball to calculate a supersymmetric R\'enyi entropy.
In a solvable model at three copies, splitting the source equally between two rotations gives five-sixths of the one-charge logarithmic coefficient, as symmetry predicts.
Gravity represents the interacting surface by a brane.
For equal sources and no imposed scalar pole, a finite deformation of the straight brane lowers its real action at three copies.
Small bosonic deformations first lower it at quadratic order at eight copies.
The interacting three-copy coefficient remains open.
\end{abstract}
\end{titlepage}
\hypersetup{pageanchor=true}
\setcounter{tocdepth}{3}
\hypersetup{bookmarksdepth=3}
{\hypersetup{linkcolor=black}\tableofcontents}
\newpage
\section{Introduction}\label{std:intro}

\noindent
A surface defect is a surface in spacetime along which quantum fields obey special conditions.
We compare the entanglement between a ball and its exterior with and without a defect crossing the ball.
The logarithmic part of this entanglement difference changes by the same amount each time the radius doubles.
For an entropy defined to preserve supersymmetry, a proposed relation fixes this contribution from the response of the surface to an internal rotation.
We test that relation in a model confined to the surface and ask which step needs new information when the surface interacts with its surroundings.
\\

\noindent
Even in the vacuum, a measurement inside the ball can give several outcomes.
Their probabilities $p_j$, indexed by $j\in\mathcal I$, are the eigenvalues of the reduced density matrix that describes the ball alone.
Measuring two independently prepared vacua in this eigenbasis gives $j$ both times with probability $p_j^2$.
The probability of any match is therefore $\sum_{j\in\mathcal I}p_j^2$, whose negative logarithm is the ordinary second R\'enyi entropy.
Two equally likely outcomes give a match probability of $1/4+1/4=1/2$ and an entropy of $\ln 2$.
For any integer $n>1$, the probability that all $n$ outcomes match is $\sum_{j\in\mathcal I}p_j^n$.
Its logarithm divided by $1-n$ gives the ordinary $n$th R\'enyi entropy.
Joining $n$ copies cyclically across the ball computes this sum in field theory.
The supersymmetric version also applies symmetry rotations, which weight the fields according to the charges they carry.
\\

\noindent
Ref.~\cite{Huang:2026gqx} proposed that a symmetry coefficient, the R-symmetry 't~Hooft anomaly, fixes a contribution to supersymmetric R\'enyi entropy for defects in four and six dimensions.
We study the planar Gukov--Witten (GW) defect in four-dimensional $\mathcal N=4$ super Yang--Mills theory, where gauge and scalar fields obey specified conditions near the plane~\cite{Gukov:2006jk,Drukker:2008wr}.
The theory is conformal (it has scale symmetry) and supersymmetric (its bosons and fermions are related).
The defect retains half this supersymmetry, a property called half-BPS after Bogomolny, Prasad, and Sommerfield.
Ref.~\cite{Huang:2025eze} gives a six-dimensional comparison for a different partition function.
\\

\noindent
At a fixed time, the surface defect meets the ball along an interval of length $2R$, where $R$ is the radius (left sketch).
The two ends of this interval mark where the copies meet on the defect.
A circuit around one end takes a field to the next copy, and a circuit in the same direction around the other end takes it to the previous copy.
We smooth each join by filling a small disk, called a \emph{cap}.
For fixed field values on the rim, summing over fields inside the disk gives an amplitude.
The amplitudes for all rim configurations specify the state prepared by the cap.
Up to a local change of scale, the isolated surface between the rims is a cylinder, so its amplitude measures which states can travel from one rim to the other (right sketch).
For a surface coupled to its surroundings, the sum also includes fields outside the surface.
\begin{center}
\includegraphics[width=.90\linewidth]{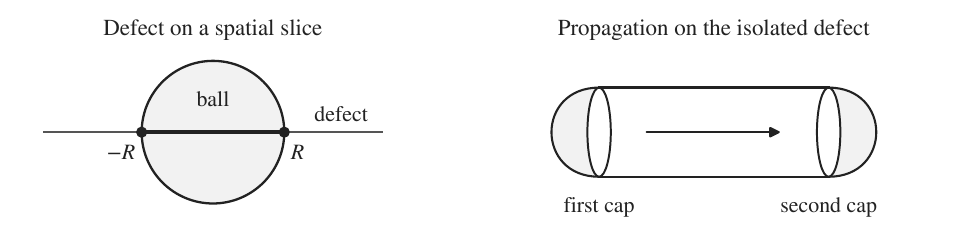}
\end{center}

\noindent
The number of copies, or replicas, is $n$.
A partition function $Z$ sums the weights of the allowed fields, including their response to the applied rotations of the supersymmetry generators (R symmetry).
On $n$ joined copies, inserting the defect changes the partition function by a factor $Z_{D,n}/Z_{0,n}$, with $D$ denoting its presence and $0$ its absence.
On $n$ independent copies, multiplying the one-copy weights gives $(Z_{D,1}/Z_{0,1})^n$.
Their quotient isolates the effect of joining the copies and defines the defect supersymmetric R\'enyi entropy (dSRE) for integer $n>1$,
\begin{equation}
\mathfrak R_n=\frac{Z_{D,n}/Z_{0,n}}{(Z_{D,1}/Z_{0,1})^n},
\qquad S_{D,n}=\frac{\operatorname{Re}\ln\mathfrak R_n}{1-n}.
\label{intro:ratio}
\end{equation}
The radius $R$ and the shortest resolved length $\epsilon$ enter through the dimensionless ratio $R/\epsilon$.
After separating any terms that grow as powers of this ratio, we write $w_n$ for the coefficient of $\ln(R/\epsilon)$ in $\operatorname{Re}W_n$, with $W_n=\ln(Z_{D,n}/Z_{0,n})$.
Taking the logarithm of the quotient in Eq.~(\ref{intro:ratio}) subtracts $n$ one-copy contributions, so the logarithmic term in the entropy is
\begin{equation}
S_{D,n}\big|_{\log}=C_n\ln(R/\epsilon),
\qquad C_n=\frac{n w_1-w_n}{n-1}.
\label{standard:definition}
\end{equation}
At three copies, $C_3=(3w_1-w_3)/2$.
A term that contributes $u$ on each sheet adds $3u$ to both $3w_1$ and $w_3$, so it cancels.
Doubling $R$ at fixed $\epsilon$ increases the logarithmic term in the entropy by $C_3\ln 2$.
Even if the weight in Eq.~(\ref{intro:ratio}) is complex, the real part of its logarithm is the logarithm of its magnitude.
For noninteger $n$, we state which smooth family of backgrounds or actions continues the integer-copy construction.
\\

\noindent
The symmetry coefficient in the proposed relation can be determined independently of the entropy.
A 't~Hooft anomaly is a change of the quantum partition function under an external gauge transformation that no local adjustment to the action can remove.
A local change in the unit of length probes a different response, the Weyl anomaly.
For our two-dimensional surface, the local gauge and gravitational anomalies are encoded in a differential form of degree four called the anomaly polynomial.
In our gauge group SU($N$), the integer $N\geq2$ counts the colors.
The defect distinguishes one color direction from the other $N-1$, leaving the subgroup S[U(1) $\times$ U($N-1$)] that preserves this split (the Levi subgroup).
Its R-symmetry anomaly coefficient is $k_R=2(N-1)$.
We apply a source for two internal rotations and denote their nonnegative shares by $s_2$ and $s_3$, with $s_2+s_3=1$.
In the one-charge case, only one rotation receives the source, and in the balanced case, each receives half.
\\

\noindent
Our solvable example has independent fields on the surface, so the surrounding fields cancel in the defect-to-empty ratio.
Each of $m_T\geq1$ independent sets contains four periodic scalar fields and four real fermions moving in each direction.
The allowed scalar values form a four-dimensional torus $T^4$ for each set, hence the name compact torus model.
Its $(4,4)$ supersymmetry supplies four symmetry generators in each direction of propagation~\cite{Gates:1984nk}.
The field count gives $c_L=c_R=6m_T$ for the response to geometry and $k_R=2m_T$ for the strength of current fluctuations.
We normalize the charges as $Q_A=2J_A$ for $A\in\{L,R\}$, where $J_A$ generates an SU(2) rotation.
The smooth sources of Sec.~\ref{junction:workedexample} act on the vacuum with zero torus momentum and winding.
\\

\noindent
A charged field acquires a rotation called its \emph{holonomy} on circling a cap.
For unit charge, a full turn and no turn give the same holonomy.
A \emph{lift} records the angle including full turns, as fixed by the flux through the smooth disk.
Here the two rotations commute, and their lifts are $a_R=(n-1)/2$ and $a_L=(n-1)(s_2-s_3)/2$.
At the endpoint, a twist operator sends each field to the next copy.
Its scaling dimension $\Delta_n=h_L+h_R$, the sum of its left- and right-moving weights, determines how rapidly the amplitude decays as the endpoints separate.
For the cap preserving a right-moving supercharge, joining the copies and applying the fluxes give the two terms in the first line,
\begin{align}
\Delta_n&=\frac{k_R}{4}\left(n-\frac1n\right)
+\frac{k_R}{2n}(a_L^2+a_R^2),
\label{intro:freeweights}\\
C_n^{\rm tor}&=\frac{2\Delta_n}{n-1}
=k_R\left[1-s_2s_3\frac{n-1}{n}\right].
\label{intro:freeentropy}
\end{align}
The two endpoints a distance $2R$ apart give an amplitude proportional to $(2R/\epsilon)^{-2\Delta_n}$.
Its logarithm contributes $-2\Delta_n\ln(R/\epsilon)$, so dividing by $1-n$ gives Eq.~(\ref{intro:freeentropy}).
At three copies with equal charges, the geometry contributes $2k_R/3$ to $\Delta_3$, the right flux $a_R=1$ adds $k_R/6$, and the left flux $a_L=0$ contributes zero.
Thus, $C_3^{\rm tor}=\Delta_3=5k_R/6$.
A one-charge source gives $s_2s_3=0$ and $C_n^{\rm tor}=k_R$ at every integer $n>1$.
For $m_T=N-1$, the whole result agrees with the finite-$N$ prediction of Ref.~\cite{Huang:2026gqx}.
The calculation obtains the state and its normalization from the regular disk without assuming the extended equivariant integration prescription. This shows that preparing the two ends affects the answer even at fixed symmetry data.
For example, suppose that two states of the same charge can travel along a cylinder of length $L$ with energies $E_0<E_1$.
Their combined amplitude is $u_0\exp(-LE_0)+u_1\exp(-LE_1)$, where $u_j$ is the product of the amplitudes to prepare and receive state $j\in\{0,1\}$.
For fixed nonzero overlaps, the ratio of the second contribution to the first decays as $\exp[-L(E_1-E_0)]$.
If either end has zero overlap with state $0$, the measured decay rate is instead $E_1$, provided $u_1\ne0$.
States with equal energy require summing their amplitudes first, since the sum can vanish even when its terms are nonzero.
For the full argument, a sufficient starting point is a unitary sector preserved by the sources, with $c_L=c_R=3k_R$, a normalizable reference state and known evolution in those sources.
Lower energies must give zero net contribution, the magnitude of the total reference overlap must remain bounded above and away from zero, and higher energies must be uniformly negligible relative to it.
Eq.~(\ref{standard:definition}) also retains any logarithm from preparing the ends that survives the one-sheet subtraction.
The torus model meets these conditions explicitly using the replica, covering-space, and current methods of Refs.~\cite{Nishioka:2016guu,Giveon:2015cgs,Lunin:2000yv,Benjamin:2020swg}.
\\

\noindent
Ref.~\cite{Huang:2026gqx} computed the interacting defect's anomaly from the surface fields of a gauged linear sigma model (GLSM) and from the symmetry response transported to the surface by the surrounding gauge fields (anomaly inflow).
Its extended equivariant integration prescription then evaluates the anomaly polynomial at particular rotation weights to predict an entropy.
The internal weights are $\Delta_i=-1+(1-1/n)s_i$ for $i\in\{2,3\}$, and the auxiliary weight is $1/n$.
In our normalization, the prediction of Ref.~\cite{Huang:2026gqx} reads
\begin{equation}
C_n^{\rm anom}=k_R\left[1-s_2s_3\frac{n-1}{n}\right].
\label{intro:anomaly}
\end{equation}
Both endpoints contribute to the logarithmic part of the hyperbolic length, $V_{\mathbb H^1}|_{\log}=2\ln(R/\epsilon)$.
Ref.~\cite{Huang:2026gqx} checked a related vacuum energy by closing time into a circle and summing over states with symmetry weights (the Schur index).
Its chiral algebra has central charge $c_{\rm Schur}=-12c_{4d}$, where $c_{4d}>0$ is the four-dimensional Weyl-anomaly coefficient.
Closing time takes a trace, so each state returns to itself.
A spatial interval has two independently prepared ends, and a state counted in the trace can have zero amplitude to reach either end.
\\

\noindent
For the GW surface, the surrounding gauge field couples to a current on the surface~\cite{Huang:2026gqx}.
Consequently, the surrounding fields acquire different weights when we insert the defect, even after normalizing by the empty theory.
A calculation using a symmetry-protected set of states would need to determine which states the two caps prepare, their overlaps, and the overall normalization.
Ref.~\cite{Huang:2026gqx} left the field-theory derivation of its prescription open.
The solvable model gives the proposed coefficient directly.
The corresponding preparation data remain unknown for the interacting defect at balanced sources.
\\

\noindent
At large $N$ and large coupling $\lambda=g_{\rm YM}^2N$, the interacting surface also has a description in terms of gravity.
Its representative is a D3 brane, an extended object with three spatial dimensions that sweeps out a four-dimensional history.
The brane reaches inward from the surface and wraps a circle among the internal dimensions.
The probe approximation lets us vary its shape while holding the surrounding ten-dimensional geometry fixed.
The straight shape gives the leading large-$N$ term in Eq.~(\ref{intro:anomaly}), with independent checks on one sheet and for small fluctuations~\cite{Constable:2002xt,Jensen:2018rxu,Choi:2024ktc,Jiang:2024wzs}.
The anchored boundary still allows the brane to turn internally, and a circle it wraps can shrink to zero size in the interior.
Such a closing of the brane is also called a \emph{cap}, a geometric use of the word distinct from the endpoint disks that prepare field-theory states.
\\

\noindent
The straight brane solves the classical equations of motion with the specified boundary conditions, a property called being \emph{on shell}.
Its action is stationary, so the first derivative along each allowed deformation vanishes.
The Hessian is the matrix of second derivatives of the real action in imaginary time, or the corresponding operator for fields.
Its quadratic form gives the curvature along each deformation.
At three copies with equally shared charge and zero scalar residue (no imposed scalar pole), every allowed real bosonic deformation has nonnegative curvature.
A simple function illustrates why a finite deformation can still lower the action even when the curvature is positive, since $f(t)=t^2-3t^4+t^6$ has $f''(0)=2$ but $f(1)=-1<f(0)$.
For the brane, finding even one admissible shape of lower action rules out a global minimum, whether or not that shape solves the classical equations.
We obtain the greatest lower bound (the infimum) by exhibiting a sequence of shapes that approaches it and proving that none can go below it.
At finite periodic geodesic length, no smooth connected shape with the required regular end attains this bound at three balanced copies.
The entropy also depends on which stationary shapes contribute and what quantum weight each carries.
\\

\noindent
The force on a brane that tilts away from the straight configuration depends on the internal geometry.
We reconstruct that geometry from the five-dimensional STU solution, which keeps three commuting gauge fields and their scalar partners~\cite{Huang:2014pda}.
This reconstruction of the ten-dimensional fields is called an uplift~\cite{Ciceri:2014wya,Baguet:2015sma}.
We use the type-IIB action and five-form conventions of Refs.~\cite{Giddings:2001yu,Lietti:2017gtc} and the scalar-gradient term of Ref.~\cite{Suh:2021ifj}.
This term vanishes on the slice used for the straight potential, which explains why the straight-brane check cannot settle its sign.
It matters when the brane moves internally, and its sign differs from Ref.~\cite{Huang:2026gqx} even after interchanging the one-form and four-form factors.
\\

\noindent
Previous studies identified worldsheet and bulk instabilities and used defect probes to study supersymmetric traces~\cite{Drukker:2006ga,Belin:2013dva,Yu:2026fbk,Chen:2023lzq}.
Here the geometry is fixed, and the varied object is the brane itself.
Smoothness and analytic transport let us follow the conditions for equality from one patch of a brane to the next~\cite{morrey,ozeki}.
To identify the conserved charges of a deformation, we continue the coordinate along the defect geodesic to real time, obtaining a geometry related to known monodromy backgrounds~\cite{Arav:2024exg}.
A calibration, a differential form that bounds an integral over the brane, then gives an energy bound at specified angular momenta~\cite{Martucci:2011dn,Gutowski:2003rg}.
The five-form flux measures how much charge a winding cap carries relative to the straight brane~\cite{McGreevy:2000cw}.
\\

\noindent
Supersymmetric localization pairs fluctuations and reduces the field integral~\cite{Pestun:2007rz}.
At one charge, it gives $k_R$ at fixed angular cap width~\cite{Naseer:2021cfm,Nawata:2014nca,Ashok:2017odt,Chalabi:2020iie}.
A fixed physical width instead probes the amplitude as the angular width shrinks.
At balance, the ellipsoid supercharge selects a different defect orientation~\cite{Hama:2012bg}.
Inflow determines the local anomaly response~\cite{Bah:2020jas}, and spin bordism tests for an additional global phase~\cite{Davighi:2019rcd}.
The partition function's transformation law and the mean defect current constrain the sources~\cite{Closset:2019ucb,Bianchi:2019sxz}.
On one copy, a scalar expectation value measures the scale response~\cite{Herzog:2019rke}.
\\

\noindent
In the compact model, the states prepared by regular caps reproduce the anomaly prediction.
At one charge, the smooth-sphere result supports the straight brane at leading order in $N$.
At three balanced copies, comparing the two theories on identical shrinking caps removes their common curvature response and isolates the unknown interacting contribution.

\subsection{Summary of Results}\label{std:summary}

\noindent
At three balanced copies with zero scalar residue, the compact model with $m_T=N-1$ gives exactly $5(N-1)/3$.
Gravity gives $5N/3$ for the straight brane and would give $3N/2$ from the limiting real action at identical sources.
The straight value exceeds the compact result by $5/3$, independent of $N$.
Its excess over the limiting-action result is $N/6$, which grows with the number of colors and equals ten percent of the straight value.
Determining the interacting entropy requires the endpoint overlaps and the integration contour, which specifies the shapes included in the quantum sum.
Tab.~\ref{std:three} and Sec.~\ref{status:section} compare the assumptions behind these values.

\begin{itemize}

\item \noindent
Sec.~\ref{std:geometry} fixes the boundary data and identifies the stationary winding brane, which is straight when the scalar residue vanishes.
The first derivative of its action vanishes, and the finite contribution of the imposed scalar pole cancels between the joined and independent copies in Eq.~(\ref{geom:residue-replica-cancellation}).
Within the slice $\mu_1=1$, where the brane stays on the first internal circle, Eq.~(\ref{sp:omega}) supplies a lower bound attained by the prescribed winding brane.

\item \noindent
Sec.~\ref{std:axis} tests whether finite or small displacements can lower the straight brane's action and whether a competing brane has lower energy at the same charge.
Trial shapes give the upper bound on the infimum in Eq.~(\ref{cont:bounds}), and several restricted families reach their own exact limiting values.
The trials constrain where the action first falls near one charge and give its slope where winding cancels the source.
We allow bending and slipping together, and at four balanced copies a twice-wrapped trial resolves a case left open by the once-wrapped estimates.
At three balanced copies the set $\mathcal A$ of allowed real brane histories $\Sigma$ has the exact action bound
\begin{equation}
\delta\widehat I_n=\frac{\Delta\operatorname{Re}I_n}{T_3(2\pi n)(2\pi)V_1},
\qquad \inf_{\Sigma\in\mathcal A}\delta\widehat I_3[\Sigma]=-\frac1{36},
\label{intro:actionshift}
\end{equation}
Here $\Delta$ subtracts the straight action at the same sources, $T_3=N/(2\pi^2)$ is the brane tension, and $V_1=2\ln(R/\epsilon)+O(1)$ is the regulated geodesic length.
We also denote the normalized shift by $\operatorname{Re}\Delta\mathcal I[\Sigma]$.
The classical weight $\exp(-\operatorname{Re} I_n)$ and the logarithm in $V_1$ give $\delta w_n=-4Nn\,\delta\widehat I_n$.
At $n=3$, the limiting shift $-1/36$ raises $w_3$ by $N/3$.
Eq.~(\ref{standard:definition}) divides this increase by $1-3$ at fixed $w_1$, lowering $C_3$ from $5N/3$ to $3N/2$.

\noindent
To establish the lower bound for all shapes, we allow the brane to bend into any of the ten dimensions.
We bound the contribution of each small four-dimensional patch, then add the bounds over the brane in Eqs.~(\ref{full:gap}) and (\ref{full:lower}).
For squared horizon radius $B=r_H^2\geq1/2$, equality fixes the smooth brane with the prescribed regular end and flux data.
It is straight for zero scalar residue and has the winding profile $y=\kappa/r$ for finite residue $\kappa$, where $r$ is the bulk radius and $y$ is the transverse coordinate.
A smooth brane with a regular anchored end cannot attain a negative sharp bound, including the three-copy balanced value.

\noindent
Small displacements test local stability through the second derivative of the action.
At balance and zero residue, all quadratic curvatures are nonnegative through seven copies, and a negative curvature first appears at eight.
At one charge and zero residue, the first negative curvature occurs at five copies.
At four copies, one curvature already vanishes, and the fourth-order term along that direction lowers the action, as shown in Eqs.~(\ref{st12:endpoint}) and (\ref{st12:quartic}).
Appendix~\ref{app:stability} extends these tests to finite residue and the region near the horizon, and Eq.~(\ref{ind13:subcritical}) identifies an unstable branch of higher action.
\\

\noindent
The real-time test fixes a conserved charge and the boundary data.
The charge $\mathcal J$ combines the angular momenta in Eq.~(\ref{main8:charge}), and $E$ generates evolution along the continued defect geodesic.
The bound $\Delta(E+\mathcal J)\geq0$ excludes a lower energy at the straight brane's charge for the specified boundary and flux data.
At five copies with one charge, the rotating solution gains $N/10$ in charge and loses exactly $N/10$ in energy, saturating Eq.~(\ref{lor11:n5charges}).
Appendix~\ref{app:energy} also gives the oscillation frequencies and the energy cost of restoring a quantized charge in another plane.
At balance, all smooth outer caps in the one-plane rotating family have higher energy than the straight brane.

\item \noindent
Sec.~\ref{std:replica} redistributes a fixed source between two rotations and tests the one-charge limit by localization.
The limiting action gives the same candidate entropy at every split where winding cancels the applied rotation.
Eq.~(\ref{split:discrete}) shows how its dependence on the split differs from the straight-brane and anomaly predictions.
At three copies in the compact model, transferring a signed fraction $d$ of the total source between initially equal shares gives $s_2s_3=(1/2+d)(1/2-d)=1/4-d^2$ for $|d|\leq1/2$.
The ratio $C_3^{\rm tor}/k_R$ therefore rises from $5/6$ by $2d^2/3$, so reversing the transfer leaves the result unchanged.
Two caps with identical outer rotations can carry different fluxes, as Eq.~(\ref{new:flow}) and the charge variance show.
Eqs.~(\ref{ind13:sew}) and (\ref{ind13:weight}) test whether the caps can be joined and whether their charges distinguish them.

\noindent
For the one-charge localization test, the interacting model couples a two-dimensional $(4,4)$ GLSM on the defect to four-dimensional $\mathcal N=4$ SU($N$) gauge fields.
For a smooth cap of fixed dimensionless shape, each color pair linking different blocks supplies two powers of the sphere radius to the defect-to-empty ratio.
There are $N-1$ such pairs for the simple defect, both on one sheet and on $n$ sheets, so $w_1=w_n=2(N-1)=k_R$.
The entropy subtraction then gives $(w_n-nw_1)/(1-n)=k_R$.
At three copies, the straight brane gives $2N$, and the limiting real action gives $3N/2$ by Eqs.~(\ref{loc15:saddle-comparison}) and (\ref{loc15:infimum-comparison}).
Per color at large $N$, these three-copy coefficients are $2$, $2$, and $3/2$ for localization, the straight brane, and the limiting action, respectively.
This supports using the straight saddle to obtain the leading coefficient if the physical sources and shrinking-cap limits match, though additional saddles are still possible.
Rotating the defect or taking the temporal-circle index of Eq.~(\ref{bdy14:screened-hopf-index}) changes the observable.

\item \noindent
Sec.~\ref{std:field} compares what the shrinking caps measure in the balanced interacting defect and in the compact torus theory.
Near one copy, the responses of the scalar and stress tensor to changing the sources and geometry give $C_{1^+}=k_R$ in the specified order of limits.
At three copies, in the fixed round frame, intrinsic curvature supplies $2k_R/3$ of the logarithmic change as the cap narrows.
The anomaly prediction needs a total of $k_R/3$ for a round one-sheet cap with no logarithmic cutoff error, leaving $-k_R/3$ to be supplied by the other responses.
Eq.~(\ref{loc2:cap-bound}) bounds the local curvature term, Eq.~(\ref{a14:matched-replica-subtraction}) relates the total cap response to entropy, and Eq.~(\ref{cap15:slope}) measures that response by comparing two widths.
Eq.~(\ref{cap22:normalized-matching-error}) retains a possible cutoff error.
With differentiable matching near one copy, a further test of the proposed entropy slope is $\left.\partial_n^2 B_n\right|_{1^+}=k_R/2$, where $B_n$ is the cap logarithm coefficient on $n$ sheets.

\noindent
In the compact $(4,4)$ torus theory, we prepare the regular vacuum with smooth commuting sources.
Fourier modes separate the copies, and expressing fermion currents through bosons gives the endpoint scaling dimensions.
The cap prepares the state with the required overlap, so its two-point function gives Eq.~(\ref{intro:freeentropy}).
The model also shows why the exterior rotation alone cannot determine an entropy.
At three balanced copies, a conjugate pair of charged insertions on the caps lowers the coefficient by $k_R/6$, from $5k_R/6$ to $2k_R/3$, in the normalized free correlator with fixed local frames, the vacuum one-sheet denominator, and no extra projection.
The new state has the same exterior rotation but fails the supersymmetry condition of the original endpoint.
For the interacting defect, we divide by the $m_T=N-1$ torus result on the same smooth geometry to cancel the common curvature response.
As the angular width $\eta$ tends to zero, $\mathcal D_3=B_3^{\rm GW}-B_3^{\rm tor}$ measures the remaining coefficient of $\ln(1/\eta)$, with $B_3^{\rm tor}=k_R/3$ known.
If the cutoff limits are uniform and their replica-subtracted logarithmic error vanishes, the entropy satisfies
\begin{equation}
C_3^{\rm coupled}=\frac{5k_R}{6}-\frac{\mathcal D_3}{2}.
\label{intro:residual}
\end{equation}
With these limits, a positive excess slope lowers the entropy coefficient by half that slope.
If the two slopes agree, the anomaly prediction follows.
A logarithmic error in simultaneously removing both cutoffs would shift the result further, and the interacting slope itself remains to be measured.

\item \noindent
Sec.~\ref{std:inflow} tests whether a cap can prepare a winding state using the phase each acquires under a symmetry rotation.
Eqs.~(\ref{jn9:inflow}) and (\ref{jn9:cap}) give the leading probe anomaly and the corresponding phase on a smooth disk.
An overlap is invariant under a simultaneous symmetry rotation of the cap and the state.
If their charges differ, the rotation also multiplies the overlap by a nontrivial phase, forcing it to vanish.
For a fixed occupied plane and the stated completion, this excludes simultaneous overlap with two undressed windings of different symmetry phases.
Following that charge across replica number requires a continuous family and a common lift of the rotations.
Under the stated bundle assumptions, the spin-bordism calculation excludes an additional flat torus anomaly.
A matching charge permits an overlap, while its magnitude and $\mathcal D_3$ still require dynamical input.

\end{itemize}

\noindent
Sec.~\ref{std:geometry} fixes the brane data, and Sec.~\ref{std:axis} constructs competing shapes using the flux and winding calculations in Appendix~\ref{app:bulkgeometry}.
Appendix~\ref{app:tenbound} proves the bound for general shapes, Appendix~\ref{app:stability} derives the fluctuation tests, and Appendix~\ref{app:energy} derives the real-time energy bound at fixed charge.
Sec.~\ref{std:replica} compares the entropy at different charge splits using the microscopic gauge theory and localization calculation in Appendix~\ref{app:chargesources}.
Sec.~\ref{std:field} relates the smooth-cap limits in Appendix~\ref{app:caplimits} to the endpoint states and torus calculation in Appendix~\ref{app:capstates}.
Sec.~\ref{std:inflow} derives the charge selection rule and includes its global anomaly checks in Appendix~\ref{app:inflow}.
Sec.~\ref{std:literature} compares the predictions using the matching tests in Appendix~\ref{app:comparisons}, and Sec.~\ref{std:conclusion} identifies the open measurements.
\label{std:introend}

\section{Joining Replicas and Fixing Brane Boundary Conditions}\label{std:geometry}

\noindent
In the gravity description, a D3 brane extends inward from the surface defect.
Different shapes can meet the same boundary conditions and still have different actions.
We use the geometry and action of Refs.~\cite{Huang:2026gqx,Drukker:2008wr,Huang:2014pda,Giddings:2001yu,Suh:2021ifj}.
With the sources held fixed and the brane confined to one geometric slice, the winding brane solves the classical equations and attains the lowest action in that slice.
Its shape is straight when the scalar field has no prescribed pole at the defect (zero scalar residue).
Sec.~\ref{std:axis} compares this solution with branes that can bend away from the slice in any of the ten dimensions.
\\

\noindent
On the surface, changing sheets around an endpoint of the cut is distinct from encircling the surface itself in the surrounding space.
Appendix~\ref{app:bulkgeometry} gives both identifications and derives the regular gauge used to evaluate the flux.
It also verifies stationarity under all bosonic variations and evaluates the endpoint terms under changes of gauge.
To compare actions at the same sources, we use the same regular gauge and subtract the same outer-boundary divergence for both branes.
Appendix~\ref{app:energy} gives the spinor equation used to test which supersymmetries the brane preserves.
\\

\noindent
The four-form bound applies to every admissible brane in the slice, and the winding solution attains it.
A prescribed scalar pole adds the same finite action per sheet to this solution.
That contribution cancels when the joined action is compared with the actions of the independent sheets, so the entropy of this branch is independent of the pole strength.

\subsection{Probe and Boundary Data}

\noindent
Two brane shapes can describe the same defect only when their prescribed data agree at the outer boundary.
The integer $N\geq2$ specifies the surrounding gauge group SU($N$), and $\lambda=g_{\rm YM}^2N$ combines $N$ with the Yang--Mills coupling $g_{\rm YM}$.
The defect leaves two blocks of sizes $1$ and $N-1$ in the gauge matrices, with their combined determinant equal to one.
Their symmetry group S[U(1) $\times$ U($N-1$)] is called the simple Levi subgroup.
The real numbers $\beta$ and $\gamma$ set the scalar residue, the coefficient of the leading pole in a scalar field close to the defect.
We also fix the phase acquired on transport around any noncontractible brane circle by a flat gauge connection, whose local field strength vanishes.
We use the large-$N$, large-$\lambda$ probe approximation and measure lengths in units of the anti-de Sitter (AdS) radius.
The boundary $S^1_n\times\mathbb H^3$ is the product of the Euclidean time circle of period $2\pi n$ and three-dimensional hyperbolic space of unit curvature radius.
The brane wraps a spatial geodesic of regulated length $V_1$, the thermal circle, and an internal angle $\xi_1$.
In cylindrical coordinates on $\mathbb H^3$, we set $y=\sinh\chi$ as the transverse radius and $\psi$ as its azimuth.
In the two-charge STU black hole~\cite{Huang:2026gqx,Huang:2014pda}, we define
\begin{align}
t_i&=(1-1/n)s_i,\quad s_2+s_3=1,\quad s_i\ge0,\nonumber\\
B&=(1-t_2)(1-t_3)=r_H^2,\quad C=t_2t_3,\nonumber\\
q_i&=t_i(1-t_j),\quad H_i=1+q_i/r^2,\quad j\ne i .
\label{l:params}
\end{align}
Here $i,j$ range over $2,3$, and $H=H_2H_3$ collects the two charge factors.
The time circle closes at a zero of $f=r^2H-1$.
For $r>0$, the factorization $f=(r^2-B)(r^2-C)/r^2$ requires $r^2=B$ or $r^2=C$ wherever the circle closes.
As we approach from large $r$, we meet the larger value $B$ first.
A smooth gauge potential has zero integral around an infinitesimal contractible circle.
We implement this by subtracting the horizon value, $A_i=H_i^{-1}(r)-H_i^{-1}(r_H)$.
Thus, $A_i$ vanishes where the thermal circle contracts and tends to $t_i$ at the outer edge, giving the accumulated rotation angle $2\pi n t_i$.
\\

\noindent
We fix the scalar residue, the outer shape and the phases acquired by the flat brane connection around its circles (its holonomies).
The corresponding winding profile is
\begin{equation}
r y=\kappa=2\pi |\beta+\mathrm{i}\gamma|/\sqrt\lambda,\quad
\psi+\xi_1=\varphi_0,\quad \mu_1=1 ,
\label{p:embed}
\end{equation}
The internal sphere has three complex coordinates $Z_a=\mu_a\exp(\mathrm{i}\xi_a)$, where $a=1,2,3$, $\mu_a\ge0$ and $\sum_{a=1}^3\mu_a^2=1$.
On this brane, $\mu_1=1$, and one turn around $\xi_1$ gives one opposite turn in $\psi$ wherever $\psi$ is defined.
We use Cartesian coordinates to follow displacements through an internal origin, where the angle loses its meaning.
The bulk radius $r$, Euclidean time $\tau$, and geodesic coordinate $v$ range over $r_H\le r\le\Lambda$, $0\le\tau<2\pi n$, and $0\le v<V_1$, respectively.
Here $r_H$ is the horizon radius, $0\le\xi_a<2\pi$ for $a=1,2,3$, $y\ge0$, and $0\le\psi<2\pi$.
The one-forms $A_i(r)\,\dd\tau$ are connections, and $A(r)$ below multiplies a four-form potential.
On the slice $\mu_1=1$, the four-form of Eq.~(\ref{sp:omega}) gives a lower bound attained by Eq.~(\ref{p:embed}).
Two distinct circles can close in the constructions below.
Closing the wrapped internal circle ends the brane smoothly in the bulk and produces a probe cap.
Filling the small circle around a replica endpoint takes place on the boundary and prepares the quantum state there.
For a displacement along a fixed line in one of the other planes $i=2,3$, we write $Z_i=w\exp(\mathrm{i}\xi_i^{(0)})$ with a fixed axis angle $\xi_i^{(0)}$.
The Cartesian coordinate $w$ passes smoothly through zero, while the polar radius is $\mu_i=|w|$ and $\mu_1=\sqrt{1-w^2}$.
A smooth graph with $|w|<1$ retains the topology and flat holonomies of the original brane.

\subsection{Bulk Fields and D3 Probe Action}

\noindent
The geometry in Eq.~(\ref{l:params}) solves a five-dimensional model called STU, which retains three abelian gauge fields and two independent scalar fields of type-IIB supergravity.
The brane can also move along five internal directions. Hence, its action uses the metric and flux reconstructed in ten dimensions, a procedure called an uplift.
In the probe approximation, these fields stay fixed. At the same time, the four-dimensional history of the brane varies at the prescribed outer edge.
\\

\noindent
Two ten-dimensional fields enter the force on the brane.
The Einstein-frame metric $G_{MN}$ sets the cost in volume, and the Ramond--Ramond (RR) five-form field strength $F_5$ specifies the flux.
The dilaton $\phi_0$ and axion $C_0$ are constant, and the two-form potentials $B_2$ and $C_2$ vanish.
In the Einstein frame, the scalar curvature enters the action without a dilaton prefactor.
The two constant scalars combine into the axiodilaton $C_0+\mathrm{i}\exp(-\phi_0)$, with $\mathrm{i}^2=-1$ and italic $i$ reserved for an index.
Before analytic continuation, the relevant type-IIB pseudoaction and equations are~\cite{Giddings:2001yu,Suh:2021ifj}
\begin{align}
S_{\rm IIB}^{(G,F_5)}
&=\frac{1}{2\kappa_{10}^2}\int_{\mathcal M_{10}}\dd^{10}x\sqrt{-G}
\left(R_{10}-\frac{F_{M_1\cdots M_5}F^{M_1\cdots M_5}}{4\cdot5!}\right),
\nonumber\\
\dd F_5&=0,\qquad F_5=*_{10,L}F_5,\qquad
R_{MN}=\frac{1}{96}F_{MPQRS}F_N{}^{PQRS}.
\label{geom:iibsector}
\end{align}
Here $\mathcal M_{10}$ is spacetime, $\kappa_{10}$ sets the gravitational coupling, and repeated spacetime indices $M,N,P,Q,R,S,M_1,\ldots,M_5$ run from $0$ to $9$.
The metric and orientation define the Lorentzian Hodge dual $*_{10,L}$, which pairs each set of five directions with its complement.
Self-duality equates the paired components of $F_5$.
The expression is a \emph{pseudoaction} because its variation gives the field equations only if self-duality is imposed afterward.
Imposing it first would cancel the electric and magnetic parts of the contracted square and erase the flux contribution to $R_{MN}$.
In the unit-radius vacuum, $F_5=4(\mathrm{vol}_{\mathrm{AdS}_5}+\mathrm{vol}_{S^5})$, where each $\mathrm{vol}$ is the oriented volume form of the indicated space.
With the self-dual orientation, the field equation gives opposite Ricci curvatures on the two factors, $R_{\mu\nu}=-4G_{\mu\nu}$ for external indices $\mu,\nu=0,\ldots,4$ and $R_{\hat a\hat b}=4G_{\hat a\hat b}$ for internal frame indices $\hat a,\hat b=1,\ldots,5$.
\\

\noindent
The supersymmetric STU model is five-dimensional $\mathcal N=2$ gauged supergravity coupled to two vector multiplets~\cite{Suh:2021ifj}.
Eight real supercharges relate bosons and fermions in groups called multiplets.
The gravity multiplet contains two spin-$3/2$ gravitini, and each vector multiplet contains two spin-$1/2$ gaugini.
A reality condition called the symplectic-Majorana condition relates the spinors in each pair.
We set the fermions to zero in the background.
A supersymmetry survives if its transformation preserves this choice and the bosonic fields, as tested by the ten-dimensional Killing-spinor equation and uplift in Appendix~\ref{lor8:susydata}.
\\

\noindent
The five-dimensional fields are the metric $g_5$, three abelian gauge potentials $\mathsf A^a$ with field strengths $\mathsf F^a=\dd\mathsf A^a$ for $a=1,2,3$, and three positive scalar variables $X_a$.
The condition $X_1X_2X_3=1$ leaves just two independent scalar fields.
With unit gauge coupling and the orientation convention of Ref.~\cite{Suh:2021ifj}, its bosonic action is
\begin{align}
S_5=\frac{1}{16\pi G_5}\int_{\mathcal M_5}\bigg[&R_5*_5 1
-\frac12\sum_{a=1}^3X_a^{-2}\dd X_a\wedge *_5\dd X_a
-\frac12\sum_{a=1}^3X_a^{-2}\mathsf F^a\wedge *_5\mathsf F^a
\nonumber\\
&+4\sum_{a=1}^3X_a^{-1}*_5 1
+\mathsf A^3\wedge\mathsf F^1\wedge\mathsf F^2\bigg].
\label{geom:stuaction}
\end{align}
Here $G_5$ is Newton's constant, $R_5$ is the scalar curvature of $\mathcal M_5$, and the metric $g_5$ determines the Hodge dual $*_5$.
The form $*_5 1$ gives the volume element, while the squares of $\dd X_a$ and $\mathsf F^a$ measure gradients and field strengths.
The last term, the Chern--Simons coupling, uses the antisymmetric product $\wedge$ and changes by a boundary term under a gauge transformation.
In components it is $\epsilon^{\mu\nu\rho\sigma\lambda}\mathsf F^1_{\mu\nu}\mathsf F^2_{\rho\sigma}\mathsf A^3_\lambda/4$, with all five indices summed from $0$ to $4$.
The orientation symbol vanishes for repeated indices, so electric fields along the same radial and time directions give zero in the background equations.
The scalar parametrization $X_1=\exp(-\phi_1/\sqrt6-\phi_2/\sqrt2)$, $X_2=\exp(-\phi_1/\sqrt6+\phi_2/\sqrt2)$, and $X_3=\exp(2\phi_1/\sqrt6)$ makes the kinetic term $-\tfrac12\sum_{b=1}^2\dd\phi_b\wedge *_5\dd\phi_b$.
The black-hole fields in Eq.~(\ref{l:params}) obey $X_1=H^{1/3}$ and $X_i=H^{1/3}/H_i$ for $i=2,3$, and the Euclidean connection coefficients $A_i$ are the continued versions of $\mathsf A^i$.
Every solution of this five-dimensional model gives a ten-dimensional solution of Eq.~(\ref{geom:iibsector}), a property called consistent truncation.
We hold that solution fixed when we vary the probe.
\\

\noindent
The D3 bosonic fields are the embedding coordinates $X^M(\sigma)$, with $M=0,\ldots,9$ and worldvolume coordinates $\sigma^\alpha$ for $\alpha=0,\ldots,3$, and an abelian worldvolume connection.
The brane fermions are a pair $\Theta$ of ten-dimensional chiral spinors, whose components include a local gauge freedom described below.
For the constant-dilaton background, we use the normalized real curvature $F=\exp(-\phi_0/2)F_{\rm phys}$, where $F_{\rm phys}$ is the physical connection curvature, and set $\mathcal F=2\pi\alpha'F$ and $\vartheta_0=\exp(\phi_0)C_0$.
The parameter $\alpha'$ is the inverse string tension divided by $2\pi$, and the Lorentzian Dirac--Born--Infeld plus Wess--Zumino action in this normalization is
\begin{equation}
S_{\rm D3}=-T_3\int_{\Sigma_{\rm L}}\dd^4\sigma\sqrt{-\det(P[G]+\mathcal F)}
+T_3\int_{\Sigma_{\rm L}}\left(P[C_4]+\frac{\vartheta_0}{2}\mathcal F\wedge\mathcal F\right),
\qquad T_3=\frac{N}{2\pi^2}.
\label{geom:d3action}
\end{equation}
The pullback $P[G]$ is the metric measured along the four tangent directions $\alpha,\beta=0,\ldots,3$ of the oriented brane history $\Sigma_{\rm L}$.
The first term in Eq.~(\ref{geom:d3action}) measures its volume when the worldvolume flux vanishes, and the second gives the coupling to the background gauge potentials.
Both terms have coefficient $T_3$ because the brane tension and RR charge are equal in these units.
A unit five-sphere has volume $\pi^3$ and flux density $4\,\mathrm{vol}_{S^5}$, so it carries flux $4\pi^3$.
Flux quantization requires $T_3(4\pi^3)=2\pi N$, which fixes $T_3=N/(2\pi^2)$ and makes the classical action proportional to the number of colors.
Kappa symmetry is the local freedom to change the brane spinor $\Theta$ without changing its physical state.
At $\Theta=0$, the transformation is $\delta_\kappa\Theta=(1+\Gamma_{\rm D3})\kappa_{\rm loc}$, where $\kappa_{\rm loc}$ is a gauge parameter distinct from the scalar residue $\kappa$.
Since $\Gamma_{\rm D3}^2=1$, the factor $(1+\Gamma_{\rm D3})/2$ projects onto the half of the spinor components that this symmetry can change.
A bulk supersymmetry survives on the brane if its parameter $\epsilon$, called a Killing spinor, obeys $\Gamma_{\rm D3}\epsilon=\epsilon$.
Eq.~(\ref{lor8:killingequation}) in Appendix~\ref{lor8:susydata} gives the equation for $\epsilon$, and Sec.~\ref{main:fixedcharge} gives the charge condition.
For the volume comparison, we set $\Theta=0$.
\\

\noindent
After continuation to imaginary time, the action is $I_E=T_3\int_{\Sigma_E}\dd^4\sigma\sqrt{\det(P[G_E]+\mathcal F)}-\mathrm{i}T_3\int_{\Sigma_E}(P[C_4^{(E)}]+\vartheta_0\mathcal F\wedge\mathcal F/2)$, with Euclidean worldvolume $\Sigma_E$, real positive-definite $G_E$, and continued complex RR potential $C_4^{(E)}$.
We define the real electric potential $C_e$ by $\operatorname{Re}[-\mathrm{i}P(C_4^{(E)})]=-P[C_e]$.
The real part of the zero-flux action is therefore $T_3$ times the induced volume minus $T_3\int_{\Sigma_E}P[C_e]$.
For real $F$, the constant-axion term contributes only a phase to the Euclidean amplitude.

\subsection{Winding Solution and Branch Contribution}\label{std:sub335}

\noindent
A brane can lower its area while changing its coupling to the background flux.
The action contains both effects, so the shape must make their combined first variation vanish.
To calculate that variation, we use the abbreviations $h=r^2H$, $Q=q_2+q_3$ and $U_y=1+y^2$.
The radial potential $A=r^4+Qr^2-r_H^4-Qr_H^2$ vanishes at the horizon in the regular gauge used below, giving the radial action
\begin{equation}
\mathcal L=r\sqrt{(U_y+fr^2 y'^2)(1+h y^2)}+Ayy'.
\label{p:lag}
\end{equation}
At zero worldvolume flux, the Dirac--Born--Infeld (DBI) term is the induced volume and the Wess--Zumino (WZ) term couples to the Ramond--Ramond potentials.
The pullback $P[\cdot]$ evaluates a tensor along the brane, and the prime denotes a radial derivative.
In our orientation, the real Euclidean action at zero worldvolume flux is the induced volume minus the pullback of the electric potential $C_e$, times the tension.
Magnetic and constant-axion terms can affect the phase.
Eq.~(\ref{p:lag}) gives the density after division by $T_3(2\pi n)(2\pi)V_1$, with $T_3=N/(2\pi^2)$ in unit AdS radius.
\\

\noindent
The radial bound follows by writing the two factors under the square root as squared vector lengths.
The vectors are $(\sqrt{U_y},\sqrt f\,r y')$ and $(\sqrt{U_y},-\sqrt f\,y)$.
Their scalar product gives a lower bound, and the identity $A-r^2f=r^2-r_H^2$ puts it in the form
\begin{equation}
{\cal L}\ge r+\tfrac12[(r^2-r_H^2)y^2]' .
\label{p:bound}
\end{equation}
Indeed, $h=1+f$ gives $U_y+fy^2=1+hy^2$, so the second squared length is the required radicand.
The scalar product times $r$ is $rU_y-r^2fyy'$.
Adding $Ayy'$ leaves $r+ry^2+(r^2-r_H^2)yy'$, whose last two terms integrate to a boundary value.
Equality requires parallel vectors with the same positive first component.
Outside the horizon, their second components must therefore satisfy $ry'=-y$, and the prescribed value of $ry$ fixes $y=\kappa/r$.
The bound first tests stationarity under radial variations and then allows us to address the other displacements.
At fixed sources, any radial variation of the saturating brane leaves the endpoint term unchanged to first order.
The remaining variations satisfy the angular and gauge equations, and symmetry forbids a linear force into either unoccupied internal plane.
The proof in Sec.~\ref{std:sub387} extends this radial bound to all homologous branes on the slice.
Integrating the saturated radial bound from $r_H$ to the cutoff gives
\begin{equation}
\frac{I_n(\kappa)-I_n(0)}{T_3 (2\pi n)(2\pi)V_1}
=\frac{\kappa^2}{2}\left(1-\frac{r_H^2}{\Lambda^2}\right).
\label{p:endpoint}
\end{equation}
Here $\Lambda$ is the radial cutoff and $V_1=2\ln(R/\epsilon)+O(1)$.
At fixed residue $\kappa$, the normalized difference tends to $\kappa^2/2$ as $\Lambda$ grows.
Restoring the normalization multiplies this number by the thermal period $2\pi n$, so it contributes in proportion to the number of sheets.
\\

\noindent
A contribution proportional to $n$ is called sheet-linear and cancels when we subtract $n$ independent sheets evaluated at the same residue and with the same cutoff.
The classical branch has weight $\exp(-I_n^{\rm ren})$, so its logarithm is $-I_n^{\rm ren}$.
At zero residue the radial density is $r$, and subtracting $\Lambda^2/2$ from its integral $(\Lambda^2-B)/2$ leaves $-B/2$ per unit $T_3(2\pi n)(2\pi)V_1$.
Restoring that factor and using $V_1=2\ln(R/\epsilon)+O(1)$ gives $-I_n^{\rm ren}=2NnB\ln(R/\epsilon)+O(1)$, with $B=r_H^2$ in the horizon-regular gauge~\cite{Huang:2026gqx}.
Since $B=1$ on one sheet, the replica subtraction gives the branch coefficient $C_n^{\rm wind}=2Nn(1-B)/(n-1)$ for $n>1$, in agreement with Eqs.~(\ref{l:params}) and (\ref{p:result}).
For three equally charged copies, $B=4/9$ gives $C_3^{\rm wind}=5N/3$.
\\

\noindent
The cancellation of the scalar-residue term can be displayed before taking any replica entropy limit.
We define $\Delta_\kappa I_n^{\rm ren}=I_n^{\rm ren}(\kappa)-I_n^{\rm ren}(0)$, holding the residue, the geodesic regulator, and the subtraction prescription fixed as $n$ changes.
The radial cutoff limit in Eq.~(\ref{p:endpoint}) gives
\begin{align}
\Delta_\kappa I_n^{\rm ren}
&=\frac{T_3(2\pi n)(2\pi)V_1\kappa^2}{2}
=NnV_1\kappa^2,\nonumber\\
\Delta_\kappa I_n^{\rm ren}-n\Delta_\kappa I_1^{\rm ren}&=0,\nonumber\\
\Delta_\kappa S_{D,n}^{\rm branch}
&=\frac{\Delta_\kappa I_n^{\rm ren}-n\Delta_\kappa I_1^{\rm ren}}{n-1}=0,
\quad n>1.
\label{geom:residue-replica-cancellation}
\end{align}
For example, on three sheets the residue increases the action by $3NV_1\kappa^2$, exactly the increase for three independent one-sheet branes.
It therefore disappears when we subtract the action of the independent copies.
For general $n>1$, Eq.~(\ref{geom:residue-replica-cancellation}) uses $W_n^{\rm branch}=-I_n^{\rm ren}$, which accounts for the denominator $n-1$ when written in terms of the action.
We must prescribe the same $\kappa$ and the same endpoint terms on every geometry for this cancellation to apply.
This establishes the residue dependence of the classical branch.
The full amplitude also includes quantum fluctuations and the normalization of the cap states.

\subsection{Four-Form Bound for Winding Brane}\label{std:sub387}

\noindent
A four-form $\omega$ assigns a signed number to the four tangent vectors of a brane patch.
Its \emph{comass} is the largest $|\omega(e_1,e_2,e_3,e_4)|$ on ordered orthonormal vectors.
Comass at most one bounds that number by the patch volume, and integration bounds the whole brane volume.
On the slice $\mu_1=1$, we write $\xi=\xi_1$ and $C_4=C_e$ for the real electric potential in the horizon-regular gauge of Appendix~\ref{std:sub354}.
Its exterior derivative is the electric flux.
A four-form with the same derivative accounts for the Wess--Zumino coupling directly in the geometric bound, without using a Killing spinor.
Two branes are homologous here if, after we identify their common boundary, their oriented difference bounds a region on which we can integrate the flux.
The form we use is
\begin{align}
\Omega={}&\dd\tau\wedge\dd v\wedge
\big[r\,\dd r\wedge\dd\xi-r y^2\,\dd r\wedge\dd\psi
+r^2 f y\,\dd y\wedge\dd\psi\big] .
\label{sp:omega}
\end{align}
The metric in Eq.~(\ref{sp:metric}) fixes the unit of length in every direction so that we can factor out the unit covectors along the thermal circle and the geodesic.
The remaining two-form pairs a direction in the $(r,y)$ plane with one in the $(\xi,\psi)$ plane, and in orthonormal frames those pairings form the matrix
\begin{equation}
{\cal M}=\begin{pmatrix}
U_y^{-1/2} & -y/\sqrt{U_yh} \\
0 & \sqrt{f/h}
\end{pmatrix}.
\end{equation}
A unit tangent patch may tilt independently in either of the two remaining planes.
The largest value of $|u^T\mathcal M v|$ over unit vectors $u,v$ in those planes is the largest singular value of $\mathcal M$, or the square root of the larger eigenvalue of $\mathcal M^T\mathcal M$.
The two unit directions already factored out restore the four-form and leave this maximum unchanged.
\\

\noindent
Here $h=1+f$, and $\mathcal M^T\mathcal M$ has trace $1+f/(U_yh)$ and determinant $f/(U_yh)$.
The eigenvalues are the roots of $(s-1)(s-f/(U_yh))=0$.
Since $h=1+f$, $f\ge0$, and $U_y\ge1$, the second root is smaller than one.
The comass is therefore one, meaning the four-form measures at most the volume of any tangent patch in the exterior.
The polar area form and $y^2\dd\psi$ extend across the axis, while each $\dd\tau$ term carries $\dd r$ or $f$ and is regular at the bolt.
We also have $\dd\Omega=\dd C_4$ since $(r^2f)'+2r=4r^3+2Qr$.
A primitive regular on the entire slice gives the closed difference in the form
\begin{equation}
\Omega-C_4=\dd P_{\rm slice},\qquad
P_{\rm slice}=\frac{r^2-r_H^2}{2}\,
\dd\tau\wedge\dd v\wedge(\dd\xi-y^2\dd\psi).
\end{equation}
The primitive is regular where either circle closes because $(r^2-r_H^2)\dd\tau$ and $y^2\dd\psi$ are smooth there.
At the common outer edge, $\dd\psi=-\dd\xi$ turns its last factor into $(1+y^2)\dd\xi$.
With $r=\Lambda$ and $y=\kappa/\Lambda$, the boundary integral per unit coordinate volume is $(\Lambda^2-B)(1+\kappa^2/\Lambda^2)/2$.
This is the straight area plus the residue shift in Eq.~(\ref{p:endpoint}).
The local bound is $\mathrm{vol}-P[C_4]\ge P[\Omega-C_4]$, and Stokes' theorem gives the same boundary integral on the right for every homologous brane with this edge.
Eq.~(\ref{p:embed}) saturates the bound, making the winding brane a minimum throughout the slice.
A ten-dimensional spinor calibration would additionally require testing the internal kappa projector on the black-hole Killing spinor.

\section{Thermal Winding, Action Bounds, and Stability}\label{std:axis}

\noindent
We ask whether a brane can lower its real action by turning as it goes around the imaginary-time circle, with its outer boundary held fixed.
We construct such winding shapes using the full nonlinear action of Sec.~\ref{std:geometry}.
One smooth trial with lower action is enough to rule out a global minimum for the straight brane.
Such a trial is called off shell when it does not obey the equations of motion, so its existence alone cannot identify a competing classical solution.
Minimizing over particular families gives their exact limiting actions and an upper bound on the infimum over all shapes.
A bound on each small patch of the brane gives the complementary lower bound for arbitrary shapes.
Selecting the configurations that contribute to the quantum entropy requires a separate calculation.
The Euclidean integration contour fixes which configurations enter the amplitude, and a configuration on that contour can have zero weight if either endpoint state has zero overlap with it.
\\

\noindent
Near the outer boundary, the background rotates a charged internal direction as we follow the imaginary-time circle.
A brane can turn in the opposite sense and reduce the rotation it experiences.
The obstacle is that the time circle shrinks to a point at the horizon, where the brane must have a single, well-defined position.
We compare the action saved by canceling the outer rotation with the cost of a shape that closes smoothly inside.
\\

\noindent
Appendix~\ref{app:bulkgeometry} constructs smooth winding trials, including their return to the prescribed boundary, and tests how folds or bending change their action.
Appendix~\ref{app:tenbound} proves the lower bound on every oriented tangent plane and determines when an entire brane attains it.
Appendix~\ref{app:stability} derives the fluctuation operators and tests their signs at fixed sources, including finite scalar residue and every allowed angular winding.
Appendix~\ref{app:energy} derives the conserved charges after continuation to real time and constructs the rotating brane used for the fixed-charge comparison.
\\

\noindent
At zero scalar residue, the straight brane minimizes the real action for one and two copies. However, a smooth finite deformation lowers it for every charge split from three copies onward.
The first negative quadratic direction occurs later, at eight balanced copies or at five copies with one charge.
In real time, the bound compares energies at fixed conserved charge, which explains how a rotating brane carrying a different charge can have lower energy.

\subsection{Global Bound and Sharp Cases}

\noindent
At zero residue ($\kappa=0$), the straight brane lies on the geodesic $y=0$.
We subtract its action and divide by $T_3(2\pi n)(2\pi)V_1>0$, where $T_3=N/(2\pi^2)$, so a negative difference means a lower action.
The infimum over allowed shapes is $I_{\rm real}=\inf_{\Sigma\in\mathcal A}\operatorname{Re}\Delta{\cal I}[\Sigma]$.
The class $\mathcal A$ contains real oriented branes homologous to the reference, with its singly wrapped regulated edge, scalar sources and flat holonomies.
It allows real worldvolume flux and dependence on any spatial or angular coordinate, subject to the common cutoff below.
We compare total actions at finite periodic geodesic length before taking densities, so a localized deformation counts.
Two numbers bound the result,
\begin{equation}
d_n=\min_{i=2,3;\,m\in\mathbb Z}|t_i+m/n|,
\qquad L_n=\min(0,(2B-1)/4).
\end{equation}
For every real $n\ge1$ at zero residue, we have
\begin{equation}
\boxed{L_n\ \le\ I_{\rm real}\ \le\
\min(0,(2B-1+d_n^2)/4).}
\label{cont:bounds}
\end{equation}
\\

\noindent
The left side of Eq.~(\ref{cont:bounds}) limits how much any allowed change of shape can lower the action.
The right side comes from a sequence of trial shapes, so once the upper bound is negative, some smooth trial must already have negative action.
Equality of the two bounds determines the limiting action even if no single trial reaches it.
A full turn over a thermal period $2\pi n$ adds $1/n$ to the angular rate.
The minimum $d_n$ is the residual rate after choosing the best whole number of turns in either charged plane, and the source is called screened when this residual rate is zero.
\\

\noindent
We first keep the geodesic period finite and fix a radial cutoff $\Lambda$.
Every shape in $\mathcal A_\Lambda$ rejoins the straight brane before that radius and follows it from there outward.
Increasing $\Lambda$ retains every old trial and adds possible new ones, so the infimum decreases or stays fixed and has the limit
\begin{equation}
I_{\rm real}
=\inf_{\Lambda>r_H}\ \inf_{\Sigma\in\mathcal A_\Lambda}
\operatorname{Re}\Delta\mathcal I[\Sigma]
=\lim_{\Lambda\to\infty}
\inf_{\Sigma\in\mathcal A_\Lambda}
\operatorname{Re}\Delta\mathcal I[\Sigma] .
\end{equation}
A profile with zero source can still have a tail extending to infinity.
In Appendix~\ref{std:sub484}, we first make the tail return smoothly to the reference profile, including the action of that return, and only then move the return outwards.
Each such trial has a finite cutoff and obeys the same lower bound, so its limiting action also obeys the bound.
Below, $(x-k)_+=\max(x-k,0)$ is the positive part of $x-k$, and square-bracket averages are normalized integrals over the stated periodic coordinates.
The bounds coincide if $B\ge1/2$ or if $nt_i$ is integral for either charge.
From $1/n\le B\le(n+1)^2/(4n^2)$, the straight brane is a minimum at one and two copies, while a smooth deformation lowers the action at every charge split for all integers $n\ge3$.
At three equal-charge copies, $t_2=t_3=1/3$ and a single turn with $m=-1$ cancels the source, since $t_i+m/n=1/3-1/3=0$.
The resulting common value of the bounds is
\begin{equation}
I_{\rm real}(3)=-1/36\qquad(s_2=s_3=1/2).
\label{cont:third}
\end{equation}
\\

\noindent
The threshold of three copies follows from two simple estimates.
For one or two copies, $B\ge1/n\ge1/2$, so the zero action difference of the straight brane saturates the lower bound.
For integers $n\ge3$, $B\le(n+1)^2/(4n^2)\le4/9$ and rounding $nt_i$ to the nearest integer gives $d_n\le1/(2n)\le1/6$.
Even the upper bound is then negative, since $2B-1+d_n^2\le8/9-1+1/36=-1/12$.
At three balanced copies, $d_n=0$ and $B=4/9$, giving $(2B-1)/4=-1/36$.
\\

\noindent
Away from the geodesic, a deformation changes both the area and the electric coupling.
We choose a continuous, piecewise smooth three-form $P$ such that $\Omega=C_e+\dd P$ has absolute value at most one on each oriented unit four-plane.
The coefficient of $\dd\tau\wedge\dd v\wedge\dd\xi_1$ in $P$ is $(r^2-k)_+\mu_1^2/2$, with $k=\max(B,1/2)$.
It vanishes up to $r^2=k$, while the other terms account for the charged planes and for motion away from the geodesic.
After factoring out $\dd v$, the principal angles describe how the other three tangents tilt between perpendicular groups of directions.
Eq.~(\ref{full:gap}) proves the required singular-value bound by a sum of nonnegative terms.
The magnetic coupling affects only the phase, and real worldvolume flux can only increase the volume term.
At fixed boundary data and relative homology class, Stokes' theorem reduces the integral of $\dd P$ to the outer edge.
Subtracting the reference action at the same cutoff gives the lower bound $L_n=(B-k)/2$, including for folds, smooth interior caps, and finite prescribed residue.
For $B\geq1/2$, this bound is zero, and the reference solution attains it.
The equality conditions fix $ry\exp[\mathrm{i}(\psi+\xi_1)]$ to its prescribed boundary value on a smooth, complete, connected brane with a regular singly wrapped end and no other ends.
At fixed flat holonomies, the resulting solution is the winding profile of Eq.~(\ref{p:embed}), which is straight when $\kappa=0$.

\subsection{Construction of Lower-Action Configurations}

\noindent
A brane can wind against the applied rotation near the boundary and unwind smoothly in the interior by shifting into the second charged plane.
At three balanced copies and zero scalar residue, a sequence of such shapes approaches a normalized real action $1/36$ below the straight value.
A separate smooth trial at finite radius already lowers the action, so excluding the straight brane as a global minimum does not depend on reaching that limit.
\\

\noindent
For the upper bound, we take $Z_i=(R_0/r)\exp(\mathrm{i}m\tau/n)$ outside a large radius $R_0$.
Its asymptotic covariant angular velocity is $t_i+m/n$.
In the core, we keep the wrapped radius $\mu_1$ small but positive and unwind the phase into the other charged plane before the thermal circle closes.
The loop of charged directions is contractible in $S^3$.
\\

\noindent
A nonzero field restricted to one circle cannot lose an integer winding by a smooth deformation.
Here the two charged planes together have unit directions on $S^3\subset\mathbb C^2$.
The brane can transfer its amplitude to the second plane until the first phase has zero amplitude and can unwind, leaving the boundary winding intact.
Relative to the straight brane, the smaller core contributes $-(R_0^2-B)/2$ to the action, while returning to the prescribed boundary costs $+R_0^2/2$.
The terms that grow with the trial radius cancel, leaving $B/2$ from these two pieces.
The exterior adds $[-1+(t_i+m/n)^2]/4+O(R_0^{-2})$, where the square is the cost of the uncanceled rotation.
We send the smoothing and cutoff errors to zero at fixed $R_0$ before taking $R_0$ large.
With this order of limits, these contributions yield the upper bound in Eq.~(\ref{cont:bounds}).
Whenever their limiting sum is strictly negative, some smooth trial at finite radius must already have lower action.
\\

\begin{figure}[htbp]\centering
\includegraphics[width=85mm]{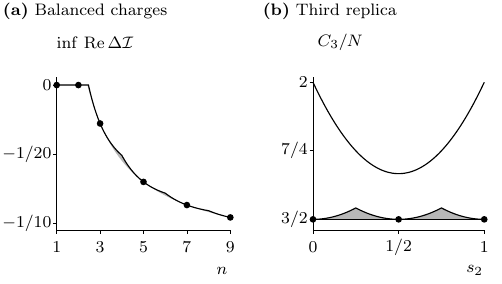}
\caption{Panel (a) shows how closely Eq.~(\ref{cont:bounds}) pins down the lowest real action as the number of copies varies at balanced charges.
A dot marks an integer where the lower and upper bounds meet, fixing the value exactly.
On the geodesic, the upper edge is also exact when the total displacement magnitude is independent of time.
Panel (b) fixes the number of copies at three and varies the division of the source between the two charges.
The upper curve gives the straight-brane R\'enyi coefficient, and the shaded band gives the allowed values $3/2\leq C_3^{\rm real}/N\leq(3/2)(1+d_3^2)$ inferred from real-action minimization.
The three marked source divisions give the same net rotation around the exterior circle.}\label{fig:slip}\end{figure}

\noindent
With three balanced copies and finite periodic geodesic length, a smooth brane wrapping the prescribed boundary once cannot attain this lower value, even if it closes on a cap in the interior.
Reaching equality would force both charged coordinates to vanish on an open patch near the boundary.
A smooth minimizer obeys an elliptic field equation with analytic coefficients on regular patches, so those coordinates are analytic and their vanishing continues along the connected brane.
The brane would then stay in the slice with nonnegative action difference, ruling out equality with $-1/36$.
For an unscreened source, Fig.~\ref{fig:slip}(a) shows that the two bounds can leave an interval.
At balanced $n=3$, the two bounds have the same first derivative, giving $\partial_n C_n^{\rm real}=-N/4$ for the candidate entropy obtained from the real infimum, as derived in Eq.~(\ref{stable:slope}).
For $p$ boundary wrappings, the gap per wrapping above $L_n$ is at most $1/(16n^2p^2)$ (Appendix~\ref{std:sub876}).

\subsubsection{Smooth Negative Trial at Fixed Radius}\label{std:sub1000}

\noindent
A single finite-radius example demonstrates lowering without taking the limit that determines the sharp bound.
We choose three balanced copies, trivial holonomy around the wrapped circle, and $Z_i=w\exp(-\mathrm{i}\tau/3)$ with $w=2/r$ for $r\geq2$.
The apparent end at $r=2$ is smooth since the real and imaginary parts of $Z_1$ give Cartesian coordinates there and $r=2/\sqrt{1-|Z_1|^2}$.
At the outer boundary we use the same cutoff prescription as for the straight brane, and the resulting estimate is strictly negative, $\operatorname{Re}\Delta{\cal I}<-1/60$.
A smooth taper restores the straight outer edge, and the estimate derived in Appendix~\ref{std:sub579} stays strictly negative if the taper is sufficiently far away.
This example requires neither a singular tip nor a limit in which a noncontractible internal circle shrinks to zero size.
On that fixed compact deformation, any fixed local higher-derivative correction with bounded density and coefficient tending to zero at strong coupling cannot remove the strict sign at sufficiently large coupling.

\subsection{Local Stability of Straight Brane}\label{std:stability}

\noindent
At three balanced copies and zero residue, a finite change of brane shape lowers its real action.
We now ask whether the decrease can begin with an arbitrarily small displacement from the straight shape.
We start from the exact winding solution in Eq.~(\ref{p:embed}), which becomes the straight brane when the prescribed scalar residue vanishes.
Its action is stationary, so along each allowed direction the linear term in the displacement vanishes.
A negative second derivative, or curvature, means that even a sufficiently small displacement along that direction lowers the real action.
At fixed sources, any admissible negative direction excludes a local minimum along that disturbance.
\\

\noindent
At zero scalar residue, the first negative quadratic direction appears at eight balanced copies and at five copies with one charge.
At four copies with one charge, the quadratic term vanishes along one profile.
The fourth-order term along that profile is negative, so arbitrarily small disturbances already lower the real action.

\subsubsection{Real Bosonic Variations}

\noindent
We vary the six normal displacements of the brane and its worldvolume gauge field while fixing the surrounding geometry, the boundary sources and the flat holonomies.
The reference embedding obeys the DBI and Wess--Zumino field equations, and the endpoint terms in its first variation vanish at these fixed data.
For a fixed smooth admissible disturbance $\Xi$ of compact support, we use regular field coordinates to vary the stationary brane $\Phi_0$ along the path $\Phi_0+t\Xi$.
The first derivative along this path vanishes by stationarity.
If the action is twice differentiable along this path, its Taylor expansion gives
\begin{equation}
\operatorname{Re}I[\Phi_0+t\Xi]-\operatorname{Re}I[\Phi_0]
=\frac{t^2}{2}\,\delta^2\operatorname{Re}I_{\Phi_0}[\Xi,\Xi]+o(t^2),
\qquad t\to0.
\label{st7:negativepath}
\end{equation}
Once the quadratic coefficient is negative, we can make the displacement as small as we wish along that path and still lower the real action.
When a direction has zero curvature, the next nonzero power of its amplitude can decide the sign, as happens at fourth order in the one-charge example.
A lower action farther away also remains possible even if every direction curves upward initially.
To prove a nonlinear local minimum one needs a neighborhood in a specified norm where the higher-order terms are controlled, for example by a uniform positive quadratic lower bound that dominates the remainder.
\\

\noindent
The brane can move in six directions perpendicular to its four-dimensional history.
At zero residue, two of these move it away from the geodesic in hyperbolic space $\mathbb H^3$ and are Cartesian coordinates within the six-dimensional slice.
The other four group into two charged planes $Z_i=U_i+\mathrm{i}W_i$ for $i=2,3$, with $j$ denoting the other plane for either choice of $i$.
We normalize a Fourier mode as $Z_i=u(r)\exp[\mathrm{i}(m\tau/n+h_1\xi_1+\ell v)]$ per unit coordinate volume of $(\tau,\xi_1,v)$, with $m,h_1\in\mathbb Z$ and $\ell\in\mathbb R$ on the infinite geodesic, or $\ell\in(2\pi/V_1)\mathbb Z$ for the periodic regulator.
In the normalization $I^{(2)}=(T_3V/2)\mathcal Q$, its real quadratic form is
\begin{align}
\operatorname{Re}\mathcal Q&=\mathcal B_{\rm BF}+\int_{r_H}^{\infty}r\,\dd r\,
\left[\frac{f}{H_j}|u'|^2+V_{m,h_1,\ell}|u|^2\right],\nonumber\\
V_{m,h_1,\ell}
&=-\frac{x+2q_i}{x+q_i}+\frac{H_i}{f}
(\mathcal A_i+m/n)^2\nonumber\\
&\quad+H_i h_1^2
+\frac{\ell^2}{xH_j},\qquad x=r^2 .
\label{sm:fullmom}
\end{align}
The connection coefficient $\mathcal A_i=A_i$ is evaluated in the same regular gauge as in Eq.~(\ref{cont:reV}).
For $h_1=0$, the fixed-source endpoint term is $\mathcal B_{\rm BF}=|b_\infty|^2$ with $b_\infty=\lim_{r\to\infty}ru(r)$.
For $h_1\ne0$, the faster falloff in Eq.~(\ref{st3:chargedfalloffs}) gives $\mathcal B_{\rm BF}=0$.
The last two coefficients follow from $H_iH^{-1/2}g^{\xi_1\xi_1}=H_i$ and $H_iH^{-1/2}g^{vv}=1/(xH_j)$.
\\

\noindent
The neutral displacements obey the nonnegative bound on the first internal circle, with their formal zero mode changing the prescribed scalar residue.
At zero background flux, the real gauge-field term is a positive Maxwell form.
The internal rotation symmetries decouple the neutral and charged displacements and the two charged planes.
In Eq.~(\ref{sm:fullmom}), internal-circle momentum $h_1$ and geodesic momentum $\ell$ add nonnegative gradient costs.
Thermal winding $m$ requires a separate comparison because it can partly cancel the background connection $\mathcal A_i$.
The magnetic term linear in $\ell$ is imaginary and hence does not enter this sign test.

\subsubsection{Balanced and One-Charge Thresholds}\label{main:thresholds}

\noindent
At balance, both charged planes have the same static radial form.
With $\alpha=(n+1)/(2n)$, $\eta=1-\alpha$, $k=\eta/\alpha$ and $z=(r^2-\alpha^2)/(r^2-\eta^2)$, the exterior lies on $0\leq z<1$.
Writing the displacement as $(r^2-\eta^2)^{-1/2}\phi(z)$ gives the static functional $E_k[\phi]=2\mathcal Q/\alpha$ in Eq.~(\ref{sm:slipinteger}).
For $1\leq n\leq7$, a positive nonincreasing test function $F$ satisfies $L_kF/F\geq7/4000$ for the radial operator $L_k$.
Integration by parts, after writing $\phi=F(\phi/F)$, gives a nonnegative gradient square and a potential term of at least $(7/4000)\int_0^1 |\phi|^2\dd z$.
The extension to negative thermal winding uses $z^{|m|/2}F$, the endpoint behavior required by smoothness, in Eq.~(\ref{st12:compare}).
The opposite winding sign adds a nonnegative term.
Thus every allowed bosonic harmonic has nonnegative real quadratic action up to seven balanced copies.
\\

\noindent
At eight copies, $k=7/9$ and the static trial $\phi(z)=1-3z/20-z^2/10$ gives
\begin{align}
E_{7/9}[\phi]&=\frac{27801259}{86436000}
+\frac{1447209}{6722800}\ln(2/9)<0.
\end{align}
The two terms result from integrating the static quadratic functional on $0\leq z\leq1$.
Eq.~(\ref{an14:log}) with $t=9/2$ and $M=4$ supplies a rational lower bound on $\ln(9/2)$ that verifies the strict negative sign.
Cutting this profile off smoothly at the horizon and at infinity adds an arbitrarily small gradient cost and preserves the strict sign.
On the infinite geodesic, a smooth envelope of width $L$ makes the negative radial contribution proportional to $L$. In contrast, the positive gradient cost is proportional to $1/L$.
Equivalently, one can retain the compact radial trial on a geodesic segment of length $L$ and taper it to zero in two fixed-width end regions.
The negative contribution grows with $L$ while the total end cost stays bounded.
Thus a compactly supported disturbance already lowers the action at eight copies.
At three balanced copies, a finite displacement lowers the real action, but the Hessian has no negative direction.
These statements use real bosonic probe variations in the fixed ambient geometry and do not determine the time evolution or the integration contour of the quantum amplitude.
\\

\noindent
For every division of the charge and $1\leq n\leq4$, a separate positive comparison function bounds the real quadratic form from below by zero.
At one charge, its marginal channel is the plane with zero applied rotation, with weights $u=0$ in that plane and $v=1-d$ in the other, where $d=1/n$.
The compact radial variable is $z=(r^2-B)/(r^2-C)$ with $B=d$ and $C=0$, and $H_0=1-(1-d)z$.
For the positive test $F=1-z/(4d+1)$, the zero-winding radial operator $L_0$ of Eq.~(\ref{st12:radial}) gives
\begin{equation}
H_0^2 L_0 F=\frac{(4d-1)(1-z)[1+2d-(1-d)z]}{4d+1}.
\label{st12:endpoint}
\end{equation}
With $d=1/n$, the factor $4d-1$ changes sign precisely at four copies, and all other factors on the right are positive inside the interval.
At $n=4$, $F=1-z/2$ therefore solves the zero-mode equation and respects the regular and source-free endpoint conditions.
For $n>4$, the same positive trial family has $\int_0^1 F L_0F\,\dd z<0$, and smoothing its ends preserves the sign.
Five copies therefore give the first negative quadratic direction at one charge.
At four copies the marginal mode is constant along the geodesic, and its first nonzero nonlinear contribution decides the sign.
\\

\noindent
At $n=4$, the source-free radial profile is $w=\varepsilon(1+1/(4r^2))/(2r)$ with $r_H=1/2$ and $|\varepsilon|<1/2$.
Its tail $rw\to\varepsilon/2$ has a finite positive boundary cost $\varepsilon^2/8$.
Including this term yields
\begin{align}
\Delta\mathcal I(\varepsilon)&=\frac{\varepsilon^2}{8}
+\int_{1/2}^\infty r\left[\sqrt{1-\frac{\varepsilon^2}{16r^6}}-1\right]dr
\nonumber\\
&=-\varepsilon^4/20+O(\varepsilon^6).
\label{st12:quartic}
\end{align}
The quadratic bulk term $-\varepsilon^2/8$ cancels the positive endpoint cost exactly.
For $0<u<1$, strict concavity gives $\sqrt{1-u}<1-u/2$, so the integral is strictly more negative than its quadratic approximation for every allowed nonzero amplitude.
Its first surviving power is quartic, explaining how the brane can lower its action at four copies even though its Hessian has no negative direction.
For any such amplitude, one can choose a sufficiently distant smooth taper retaining the sign.
Thus, arbitrarily small slipping profiles lower the action at the endpoint with zero Hessian eigenvalue.
For a finite periodic geodesic, this is an ordinary decrease in the total action, and on the infinite geodesic it is a decrease per unit length.
A compact envelope also preserves the sign on the infinite line if its length is allowed to grow as the amplitude tends to zero.
\\

\noindent
These thresholds concern the straight solution at zero scalar residue.
At finite residue, a negative second variation along any admissible static internal displacement also gives a negative direction of the full probe quadratic form, since all its other components can be set to zero.
A nonnegative nonlinear bound derived in a restricted radial sector controls the shapes within that sector.
The variations here range over bosonic probe fields at fixed sources and background.
The fermion and gravitational fluctuations require their own operators.
At finite residue, the exact winding brane remains a minimizer in the $B\geq1/2$ regime.
For an interior split and finite residue, the near-horizon mass in Eq.~(\ref{l:bf}) instead gives a compact negative test at sufficiently large finite $n$.
The one-charge stationary branch bifurcating on the $n<4$ side has higher action and a negative amplitude curvature by Eqs.~(\ref{ind13:subcritical}) and (\ref{dyn14:branchcurvature}).

\subsection{Energy at Fixed Conserved Charge}\label{main:fixedcharge}

\noindent
A shape with lower Euclidean action can carry a different charge from the straight brane even when its outer sources agree.
To compare energies, we continue the geodesic coordinate to real time, $v=\mathrm{i}t_{\rm L}$, leaving the replica angle $\tau$ as a spatial circle.
The energy $E$ generates translations in $t_{\rm L}$, $J_i$ generates rotations in internal plane $i\in\{2,3\}$, and $P_\tau$ generates translations along the replica circle in the convention $\delta Z=\partial_\tau Z$.
Each rotation charge $J_i$ is the conserved momentum conjugate to its rotation angle.
The Wess--Zumino coupling contains a term linear in angular velocity, so differentiating the action with respect to that velocity can give a nonzero contribution to $J_i$ even for a static shape.
For source weights $t_i$, the charge held fixed is $\mathcal J=\sum_{i=2}^{3}(1-t_i)J_i-P_\tau$.
Averaging the two supersymmetry bounds in Appendix~\ref{app:energy} cancels the rotation term with opposite signs and gives $\Delta(E+\mathcal J)\geq0$ in Eq.~(\ref{main8:charge}).
With the same regulated boundary, scalar sources, relative D3 charge, dissolved-string charges, and flux classes, a competitor at the reference value of $\mathcal J$ therefore has $\Delta E\geq0$.
\\

\noindent
A smooth real-time solution shows why the charge condition matters.
With five copies, all the source in plane $2$, and zero scalar residue, the once-wound rotating cap of Eq.~(\ref{lor11:n5embedding}) solves the field equations and closes smoothly on the outer branch shown in Fig.~\ref{fig:cap9}.
Eqs.~(\ref{lor11:n5charges}) and (\ref{lor11:n5bound}) give $\Delta E=-N/10$ and $\Delta\mathcal J=N/10$, so the solution saturates the bound on their sum.
Its continuation generally has complex Euclidean fields, and the source here differs from the balanced three-copy source.
Whether there is a second smooth, real Euclidean stationary brane with lower action at three balanced copies remains open.

\section{Charge Sharing, Replica Entropy, and One-Charge Localization}\label{std:replica}

\noindent
An entropy measures what joining the copies changes beyond the $n$ independent one-sheet contributions.
A probe action supplies one candidate for that change.
The surface theory gives an independent test because the flux through its joining disk can change even when the rotation measured around the rim is fixed.
The quiver specifies the surface matter, its anomaly polynomial records the response to a symmetry rotation, and a neutral twist operator joins the copies by cyclically permuting their fields.
Adding internal symmetry flux at the join gives a charged twist in the isolated surface theory.
For the isolated compact model, Sec.~\ref{std:field} calculates the state prepared by a smooth cap and recovers the proposed entropy from that state.
\\

\noindent
For the balanced interacting defect, the coefficient remains undetermined because a different cap preparation or a lower real probe action alone does not determine the weight in the specified replica partition function.
Appendix~\ref{app:chargesources} gives the microscopic actions, supersymmetry transformations, and fluctuation determinants used in the one-charge calculation.
It also derives the bounds for general charge sharing and tests how current insertions distinguish caps with the same exterior rotation.
\\

\noindent
For one applied charge and three copies, localization gives the smooth-cap entropy coefficient $2(N-1)$ when the angular cap width is held fixed.
Its leading term agrees with the straight brane's $2N$, while the lowest limiting real action would give $3N/2$.
In the neutral probe calculation, a prescribed scalar residue $\kappa$ shifts the ordinary entropy's logarithmic coefficient by $-2N\kappa^2/3$.

\subsection{Microscopic Ambient and Defect Theories}\label{bdy8:microscopic}

\noindent
The surrounding theory is four-dimensional $\mathcal N=4$ SU($N$) super Yang--Mills theory with a gauge connection, six real scalars, and four Weyl fermions in the adjoint representation.
The round-sphere action and supersymmetry transformations are Eqs.~(\ref{bdy8:ambient-action}) and (\ref{bdy8:ambient-susy})~\cite{Pestun:2007rz}.
The surface has a two-dimensional $(4,4)$ gauged linear sigma model with eight real supercharges, four propagating in either direction~\cite{Huang:2026gqx,Constable:2002xt}.
For a split into $\nu$ positive blocks $N_I$ with $\sum_{I=1}^{\nu}N_I=N$, its gauge nodes are U($p_i$), with $p_i=\sum_{I=1}^iN_I$ for $i=1,\ldots,\nu-1$, and $p_\nu=N$ is the terminal flavor rank.
Each node has a vector multiplet, and a hypermultiplet couples neighboring nodes through fields in conjugate representations.
In the interacting theory, the surrounding SU($N$) gauge multiplet gauges the terminal flavor symmetry of the surface action in Eqs.~(\ref{bdy8:glsm-action}) and (\ref{bdy8:glsm-superpotential}).
\\

\noindent
We denote the bulk fields by $\Phi$, the surface fields by $\chi$ and their prescribed sources by $\mathfrak S$.
At a common regulator, $\mathscr C_4(\mathfrak S)$ and $\mathscr C_\Sigma(\Phi;\mathfrak S)$ denote the integration domains with the specified contours, boundary conditions and gauge fixing.
The action is $S_4[\Phi;\mathfrak S]+S_\Sigma[\chi,\Phi;\mathfrak S]$, and the ratio with and without the defect is
\begin{align}
\mathcal Z_\Sigma[\Phi;\mathfrak S]
&=\int_{\mathscr C_\Sigma(\Phi;\mathfrak S)}\mathcal D\chi\,\exp\!\left[-S_\Sigma[\chi,\Phi;\mathfrak S]\right],\nonumber\\
\frac{Z_D[\mathfrak S]}{Z_0[\mathfrak S]}
&=\frac{\int_{\mathscr C_4(\mathfrak S)}\mathcal D\Phi\,\exp(-S_4[\Phi;\mathfrak S])
\mathcal Z_\Sigma[\Phi;\mathfrak S]}
{\int_{\mathscr C_4(\mathfrak S)}\mathcal D\Phi\,\exp(-S_4[\Phi;\mathfrak S])}
=\left\langle\mathcal Z_\Sigma[\Phi;\mathfrak S]\right\rangle_{0,\mathfrak S}.
\label{bdy6:conditional-expectation}
\end{align}
The functional measures $\mathcal D\Phi$ and $\mathcal D\chi$ in Eq.~(\ref{bdy6:conditional-expectation}) include ordinary integration over the bosonic fields and Berezin integration over the anticommuting fermionic fields.
For one anticommuting variable $\vartheta$, the Berezin integral extracts its coefficient, $\int\dd\vartheta\,(a+\vartheta b)=b$.
The first integral holds the surrounding fields fixed while the surface fluctuates.
The second averages that surface weight over the bulk fields using the normalized, gauge-fixed measure of the theory without the defect.
When the flavor gauging is switched off, the surface weight is independent of $\Phi$ and factors out of the bulk integral, giving the product of the surface and ambient partition functions for the full theory.
For the interacting Gukov--Witten defect, the surrounding fields gauge the surface flavor symmetry, so the surface weight generally varies with $\Phi$.
\\

\noindent
Before gauging the terminal flavor group, the quaternionic dimensions of the links and gauge group are $n_{\rm h}=\sum_{i=1}^{\nu-1}p_i p_{i+1}$ and $n_{\rm v}=\sum_{i=1}^{\nu-1}p_i^2$.
On the regular Higgs branch, each generator removes one quaternionic dimension through three real constraints and the identification along one gauge orbit.
This construction is the hyper-K\"ahler quotient described in Appendix~\ref{std:sub2793}.
The remaining dimensions give the isolated model's central charge $c$ for each chirality and its R-current anomaly $k_R$,
\begin{align}
n_{\mathrm h}-n_{\mathrm v}
&=\sum_{i=1}^{\nu-1}p_i(p_{i+1}-p_i)
=\sum_{1\le I<J\le\nu}N_IN_J,\nonumber\\
c&=6(n_{\mathrm h}-n_{\mathrm v}),\qquad
k_R=2(n_{\mathrm h}-n_{\mathrm v})
=N^2-\sum_{I=1}^{\nu} N_I^2.
\label{bdy3:quiver-count}
\end{align}
The simple split $1+(N-1)$ gives $N-1$ pairs crossing the two blocks, hence $k_R=2(N-1)$.
The anomaly survives the coupling to the surrounding gauge field when the symmetry is preserved.
Whether it determines the spatial entropy also depends on which state the joined fields prepare.

\subsection{From Probe Action to Entropy}

\noindent
For a nonzero defect expectation value, we define $I_n=-\ln\langle D\rangle_n$ and use its real part $-\ln|\langle D\rangle_n|$, which is independent of the logarithm branch.
The observable compares the defect on joined copies to its contribution on $n$ independent copies, giving the action difference $I_n-nI_1$.
After division by $n-1$, the coefficient of $\ln(R/\epsilon)$ in the real part is $C_n$, where $R$ is the ball radius and $\epsilon$ is the short-distance cutoff.
For the winding D3, this logarithm comes from the length $V_1=2\ln(R/\epsilon)+O(1)$, giving
\begin{equation}
C_n^{\rm wind}=2N[1+s_2s_3(1/n-1)]=\frac{2Nn}{n-1}(1-B).
\label{p:result}
\end{equation}
The scalar-residue term is finite in the radial cutoff and proportional to $nV_1$, so even its longitudinal logarithm cancels in $I_n-nI_1$ at fixed residue.
An independent check on the ordinary replica is given in Sec.~\ref{std:sub2777}.
\\

\noindent
On the winding branch at zero scalar residue, the coefficients of $\ln(R/\epsilon)$ in $\ln|\langle D\rangle|$ are $w_n^{\rm wind}=2NnB$ and $w_1=2N$, where $B=r_H^2$ is the squared horizon radius.
The one-sheet action already attains the real-action lower bound.
For integer $n\geq3$, inserting the limiting action of the joined branes therefore adds $4NnI_{\rm real}/(n-1)$ to the straight result, where $I_{\rm real}$ is the infimum of the normalized real-action shift relative to that branch.
In substituting the lower bound of Eq.~(\ref{cont:bounds}), the two terms proportional to $B$ cancel because $2(1-B)+(2B-1)=1$.
The upper bound adds $d_n^2$ to the same sum.
Multiplying by $Nn/(n-1)$ gives
\begin{equation}
\boxed{\frac{Nn}{n-1}\le C_n^{\rm real}\le
\frac{Nn}{n-1}(1+d_n^2).}
\label{new:plateau}
\end{equation}
Here $d_n=\operatorname{dist}((n-1)s_2,\mathbb Z)/n$ is the mismatch between the imposed rotation and the nearest integer winding in these units.
At $s_2=p/(n-1)$ with $p\in\{0,\ldots,n-1\}$, the mismatch vanishes, and both bounds give $C_n^{\rm real}=Nn/(n-1)$.
At $n=3$, this is $3N/2$ for all three screened splits, while the winding brane gives $2N$ at either one-charge endpoint and $5N/3$ at balance [Fig.~\ref{fig:slip}(b)].
At other splits, the upper bound still lies below the straight result by Eq.~(\ref{rep22:uniform-gap}).
\\

\noindent
Three screened splittings isolate the response to the charge distribution.
At integer $n\ge3$, we set $s_2=p/(n-1)$ and $s_3=1-s_2$, and take $p=1,\ldots,n-2$.
Increasing $p$ by one multiplies the external holonomy by $\exp[2\pi \mathrm{i}(R_2-R_3)]=1$, including on spinors.
We write $\delta_p^2 C=C(p+1)-2C(p)+C(p-1)$.
The real probe infimum, the straight probe, and the anomaly prescription of Ref.~\cite{Huang:2026gqx} give respectively
\begin{align}
\delta_p^2 C_n^{\rm real}&=0,\qquad
\delta_p^2 C_n^{\rm wind}=\frac{4N}{n(n-1)},\nonumber\\
\delta_p^2 C_n^{\rm anom}&=\frac{2k_R}{n(n-1)}.
\label{split:discrete}
\end{align}
The three-point difference measures how much the middle value bends away from a straight line between its neighbors.
It removes every term constant or linear in $p$, including the one-sheet normalization.
At $n=3$, the outer values correspond to putting the source into either charge alone, and the middle value shares it equally.
On the straight branch, the difference is $2N-2(5N/3)+2N=2N/3$, whereas the real-infimum difference is zero because the bounds coincide at $3N/2$ at all three points.
Increasing $p$ by one leaves the exterior rotation fixed while adding one unit of left-moving flux through the cap, with the right-moving flux fixed.
The integer flux can change the scaling weight of the state at the endpoint.
The compact surface model realizes the anomaly expression for its regular cap in Sec.~\ref{std:field}.
For the original interacting defect, selecting the physical coefficient also requires the cap states and the integration contour, so the formal real-action substitution does not determine that coefficient.

\subsection{One-Charge Localization and Straight-Brane Prediction}\label{main:localization-test}

\noindent
At one external charge, we can keep the original defect orientation $D_1$ and measure the entropy coefficient directly in the coupled gauge theory on a smooth sphere.
We take the simple split $1+(N-1)$ with $N\geq2$, zero scalar residue, and caps whose angular width is held fixed as the sphere radius $R$ changes.
Supersymmetric localization evaluates the partition function by deforming the action while preserving a supercharge, so that the integral reduces to symmetric configurations and their fluctuations.
The configurations are labeled by the eigenvalues $a_r$ of a constant scalar, with $r=1,\ldots,N$ and $\sum_{r=1}^N a_r=0$.
In the ratio with and without the defect, paired fluctuations cancel. Each pair of colors $r<s$ in different blocks leaves a factor $-1/[\mathrm{i}(a_r-a_s)]^2$.
At fixed $Ra_r$, this factor grows as $R^2$, while the remaining dimensionless integral is finite and nonzero in the specified chamber.
For example, doubling $R$ halves each difference $a_r-a_s$ and multiplies its inverse square by four.
The logarithm of each surviving factor thus increases by $\ln 4=2\ln 2$, contributing two units to the radius exponent.
There are $N-1$ such pairs on either one or $n$ sheets, so $w_n=w_1=2(N-1)$ and the replica difference gives $C_n^{\rm loc}=(w_n-nw_1)/(1-n)=2(N-1)$ by Eq.~(\ref{new:local}).
\\

\noindent
At three copies with one charge, the straight brane gives $2N$, while inserting the real-action infimum gives $3N/2$ by Eqs.~(\ref{loc15:saddle-comparison}) and (\ref{loc15:infimum-comparison}).
The boundary result therefore supports the straight saddle at leading order in $N$ for this smooth measurement.
To transfer this conclusion to the spatial replica, we must also control the limit in which the physical cap width shrinks with the cutoff.
For a round one-sheet cap and uniform matching with vanishing replica-subtracted logarithmic error, Eq.~(\ref{loc15:matched-saddle-condition}) gives $C_3^{\rm one,matched}=2(N-1)-B_3^{\rm one}/2$, where $B_3^{\rm one}$ is the coefficient of $\ln(1/\eta)$ as the angular width $\eta$ shrinks at fixed $R$.
A slope growing more slowly than $N$ preserves the straight result at leading order, while agreement with the limiting-action value would require $B_3^{\rm one}=N+o(N)$.
The localized integral measures the scale dependence directly, but the weight and endpoint overlap of an individual gravity saddle still require separate information.
\\

\noindent
The choice of observable also matters at equal charge sharing.
For the original orientation $D_1$, Eq.~(\ref{bdy14:polar-rank-obstruction}) shows that the usual balanced ellipsoid supercharge fails the spin condition at the poles.
On the same smooth balanced background, the rotated defect $D_2$ admits the chosen supercharge and gives $k_R/2$ in Eq.~(\ref{bal9:rotated}).
A supersymmetric index counts states in a protected trace around a time circle. In contrast, the spatial replica joins the fields across an interval and depends on the state prepared at each end.
The following ordinary-entropy check turns off the external R charge on every copy.

\subsection{Ordinary Entropy from Neutral Replica}\label{std:sub2777}

\noindent
We can turn off the background R charge on every sheet and repeat the measurement for ordinary entanglement entropy.
Eq.~(\ref{p:lag}) then has $h=r^2$ and $f=r^2-1-M/r^2$, with neutral black-hole mass parameter $M=0$ on one sheet.
Changing $n$ changes $M$ and, in principle, also changes the brane profile.
At $n=1$, however, the profile $y=\kappa/r$ is stationary at the prescribed sources.
The first-order variation due to moving that profile reduces to the endpoint term checked below.
We can thus compute the first derivative by varying the geometry on the one-sheet profile, whose DBI density at fixed $r$ expands as
\begin{align}
{\cal L}_{\rm DBI}&=r\sqrt{(1+\kappa^2-M\kappa^2/r^4)(1+\kappa^2)}\nonumber\\
&=r(1+\kappa^2)-\frac{M\kappa^2}{2r^3}+O(M^2).
\end{align}
To integrate this expansion, its error must remain small over the entire radial interval.
The expanded factor is $\sqrt{1-z_M}$ with $z_M=M\kappa^2/[r^4(1+\kappa^2)]$, and the exact error after $1-z_M/2$ is $-z_M^2/[2(1+\sqrt{1-z_M})^2]$.
Near $n=1$, $r_H$ stays positive and bounded away from zero, so sufficiently small $|M|$ gives $|z_M|\leq1/2$ at every $r\geq r_H$.
Multiplying by $r(1+\kappa^2)$ bounds the error by a constant times $M^2 r^{-7}$.
Its radial integral is bounded by the same constant times $M^2/(6r_H^6)$ and hence stays of order $M^2$ near $n=1$.
In the horizon-regular gauge of Eq.~(\ref{p:lag}), the neutral potential is $A=r^4-r_H^4$.
The one-sheet profile gives $yy'=-\kappa^2/r^3$, so the Wess--Zumino density is $Ayy'=-\kappa^2r+\kappa^2r_H^4/r^3$.
Its first term cancels the $r\kappa^2$ piece of the volume density.
After subtracting the zero-residue density $r$, the surviving first-order integrand is $\kappa^2(r_H^4-M/2)r^{-3}$.
Its integral from $r_H$ to infinity is $\kappa^2(r_H^4-M/2)/(2r_H^2)$ up to $O(M^2)$, with $M=r_H^4-r_H^2$ and $2r_H-1/r_H=1/n$.
Since $r_H'(1)=-1/3$, taking the replica derivative gives $-2N\kappa^2/3$ in the ordinary entropy coefficient.
A change in the stationary profile could affect the first derivative only through the endpoint term $[(\partial\mathcal L/\partial y')\delta y]$.
At $M=0$, the lower endpoint gives zero, and the upper term falls as $O(r^{-2})$ at fixed residue.
The lower integration limit $r_H$ moves as the number of sheets changes, but its displacement is accounted for by integrating from $r_H$ itself.
Any source normalization added once per independent sheet cancels in $I_n-nI_1$.
\\

\noindent
The period of the replica circle changes continuously along the neutral family used to take the derivative at $n=1$.
At the radius $r_H$ where the circle closes, smoothness requires its period to be $4\pi/f'(r_H)=2\pi n$.
The horizon condition $f(r_H)=0$ gives $f'(r_H)=2r_H+2M/r_H^3=4r_H-2/r_H$.
Together these equations fix how the horizon moves with $n$,
\begin{align}
r_H(n)&=\frac{1+\sqrt{1+8n^2}}{4n},\qquad n>0,\nonumber\\*
\bigl(2+r_H^{-2}\bigr)r_H'(n)&=-n^{-2},\qquad
r_H(1)=1,\qquad r_H'(1)=-\frac13.
\label{rep17:neutral-horizon-derivative}
\end{align}
The mass parameter consequently has $M'(1)=(4r_H^3-2r_H)r_H'|_{n=1}=-2/3$, which makes the discarded $O(M^2)$ terms second order in $n-1$.
This derivative concerns the neutral black-hole family and is distinct from differentiating the supersymmetric charged horizon relation.
\\

\noindent
On the neutral replica family near $n=1$, let $I^{\rm neut}_{n,\Lambda}(\kappa)$ denote the regulated D3 probe action on the stationary branch through the one-sheet profile $y=\kappa/r$, with outer cutoff $r=\Lambda$.
We compare the probe with scalar residue $\kappa$ to the zero-residue probe on the same $n$-sheet geometry, using the common cutoff and source normalization of the radial calculation above.
After removing the D3 tension $T_3$, the periods $2\pi n$ and $2\pi$ of the two wrapped circles, and the regulated geodesic length $V_1$, the remaining radial action difference is
\[
F(n)\equiv\lim_{\Lambda\to\infty}
\frac{\operatorname{Re} I^{\rm neut}_{n,\Lambda}(\kappa)
-\operatorname{Re} I^{\rm neut}_{n,\Lambda}(0)}
{T_3(2\pi n)(2\pi)V_1}.
\]
The argument $\kappa$ is suppressed because the residue is held fixed when $n$ varies.
To first order in $n-1$, stationarity allows us to use the one-sheet profile in the perturbed density, and the integral $\int_{r_H}^{\infty}r^{-3}\,\dd r=1/(2r_H^2)$ supplies the radial factor.
Substituting $M=r_H^4-r_H^2$ gives the expansion
\begin{equation}
F(n)=\frac{\kappa^2}{2r_H^2}\left(r_H^4-\frac M2\right)+O((n-1)^2)
=\frac{\kappa^2}{4}(r_H^2+1)+O((n-1)^2),
\qquad F'(1)=-\frac{\kappa^2}{6}.
\label{neutral:radial-action-expansion}
\end{equation}
In particular, $r_H(1)=1$ gives $F(1)=\kappa^2/2$, and the derivative is $(\kappa^2/2)r_H(1)r_H'(1)=-\kappa^2/6$ by Eq.~(\ref{rep17:neutral-horizon-derivative}).
Before the one-sheet subtraction, the logarithmic coefficient in the corresponding action difference is $4NnF(n)$.
After subtraction and division by $n-1$, it becomes $4Nn[F(n)-F(1)]/(n-1)$, a difference quotient.
As $n\to1$, only the change per unit $n$ survives, giving the residue-dependent shift $4NF'(1)=-2N\kappa^2/3$ in ordinary entropy.
The reference profile determines the slope because it is stationary at one copy.
Its shape at a finite distance from $n=1$ must be computed separately.

\section{Replica Endpoint States and Scale Response of Smooth Caps}\label{std:field}

\noindent
The surface intersects the edge of the replica cut at the two ends of an interval.
Rounding off each intersection gives a small disk called a cap.
The fields in each disk prepare a state on its rim, and an excitation traveling between the rims contributes only if it couples to both states.
In the compact two-dimensional model, we determine the two states and their normalization directly, recovering the entropy predicted by the symmetry anomaly without assuming the extended equivariant prescription.
A different preparation can couple to a lower-energy excitation with the same rotation around the rim.
\\

\noindent
Which states the two caps prepare in the four-dimensional interacting theory remains open.
Appendix~\ref{app:caplimits} derives the one-copy response of the interacting defect, the curvature contribution at three copies, and the conditions for removing the cap and ultraviolet cutoffs together.
Appendix~\ref{app:capstates} constructs the state on a disk from its path integral, gives the supersymmetry transformations of the torus fields, and evaluates the replica sums.
\\

\noindent
At three balanced copies, the regular disk in the compact model with $N-1$ torus factors gives the entropy coefficient $5(N-1)/3$.
The state that would give the smaller coefficient $4(N-1)/3$ has zero overlap with this disk.
Comparing the two theories on identical caps cancels their common curvature response, leaving the change with cap width that must still be measured for the interacting defect.

\subsection{Action and Supersymmetry of Compact Torus Model}\label{junction:torustheory}

\noindent
Our isolated surface theory has $4m_T$ periodic real scalars $X^I$, with $I=1,\ldots,4m_T$ and positive integer $m_T$, and one real fermion of each chirality for every scalar.
The scalar values form the product torus $\mathcal M=(T^4)^{m_T}$ with positive constant metric $g_{IJ}$, zero potential and zero antisymmetric two-form.
In two-dimensional $(1,1)$ superspace, a superfield $\Phi^I$ combines $X^I$, its fermions and an auxiliary field.
For Grassmann coordinates $\theta^\pm$, derivatives $\partial_\pm=\partial_0\pm\partial_1$, constant supersymmetry parameters $\epsilon^\pm$ and target-length normalization $\alpha'_T>0$, the action and manifest transformations are
\begin{align}
D_\pm&=\partial_{\theta^\pm}+\mathrm{i}\theta^\pm\partial_\pm,
&\mathsf Q_\pm&=\partial_{\theta^\pm}-\mathrm{i}\theta^\pm\partial_\pm,
&D_\pm^2&=\mathrm{i}\partial_\pm,\nonumber\\
S_{\mathcal M}
&=\frac{1}{4\pi\alpha'_T}
\int_\Sigma d^2x\,d^2\theta\,
g_{IJ}D_+\Phi^I D_-\Phi^J,
&\delta_0\Phi^I&=(\epsilon^+\mathsf Q_++\epsilon^-\mathsf Q_-)\Phi^I.
\label{junction:torusaction}
\end{align}
\\

\noindent
The constant metric makes the action quadratic, and three complex structures on each torus supply the other supersymmetries.
There are four supercharges in each direction of propagation.
We use the regular vacuum with zero momentum and winding on the compact target.
\\

\noindent
For each torus factor, the four real bosons and four real fermions give $c_L=c_R=6$, and its two complex fermions of each chirality have Cartan charges $q_1=1$ and $q_2=-1$.
The gauge anomaly is the signed sum of their squared charges, so the complete model has
\begin{equation}
I_4^{\mathcal M}=m_T(x_L^2-x_R^2),\qquad
k_R=m_T\sum_{\alpha=1}^{2}q_\alpha^2=2m_T,\qquad
c_L=c_R=6m_T=3k_R.
\label{junction:workedanomaly}
\end{equation}
This computation determines the 't Hooft anomaly before a replica geometry or an entropy coefficient is introduced.
The normalized curvatures are $x_A=dA_A/(2\pi)$, and the opposite anomaly signs for the two chiralities are the orientation convention fixed in Eq.~(\ref{junction:freeanomalynorm}).
The equality of left and right central charges eliminates a gravitational-anomaly term from this example.
\\

\noindent
A list of allowed phases leaves open which excitation the disk produces.
We start with the replica vacuum at the center of an $n$-cycle and follow it to the rim.
The calculation applies to an isolated compact two-dimensional theory with commuting left and right abelian currents of level $k_R$, charges $Q_A=2J_A$, and $c_L=c_R=3k_R$, as in the free torus example.
On the covering space, the axially symmetric disk has metric $dr^2+F(r)^2d\vartheta^2$, angle $\vartheta\sim\vartheta+2\pi$ and smooth connection $A_{A,\vartheta}(r)=\alpha_A(r)$.
Regularity makes $\alpha_A=O(r^2)$ near the bare center, and we set $\alpha_A=a_A$ in the outer collar with no additional sources or charged insertions.
The coordinate $ds=dr/F(r)$ turns outward evolution into propagation on a conformal cylinder of circumference $2\pi$.
Throughout the disk, we use the same regular gauge and track the accumulated angle, including any full turns.
\\

\noindent
We follow the state from one concentric circle to the next as the flux grows.
For either chirality, a constant spatial holonomy shifts $Q$ to $Q+k_R\alpha$, the abelian spectral flow of the long string~\cite{Benjamin:2020swg}.
Putting this shift into the energy $Q^2/(2k_R)$ adds $\alpha Q+k_R\alpha^2/2$ to $L_0$.
The source is uniform on each circle, so its minimal coupling measures only the total charge $Q$ there.
Changing its radial profile $\alpha(s)$ changes the coefficients of $Q$, $L_0$ and the identity, all of which commute.
A state of definite charge and dilation energy therefore acquires a multiplier at each step. It stays in the same eigenstate in the fixed cylinder frame.
\\

\noindent
The transfer operator between real radial times $-\infty<s_{\rm in}<s_{\rm out}<\infty$ can be written as
\begin{equation}
U(s_{\rm out},s_{\rm in})=\exp\!\left[-(s_{\rm out}-s_{\rm in})L_0
-Q\int_{s_{\rm in}}^{s_{\rm out}}\alpha(s)\,ds
-\int_{s_{\rm in}}^{s_{\rm out}}\mathcal E_{\rm id}(s)\,ds\right],
\label{junction:radialtransfer}
\end{equation}
To prepare the regular vacuum, we take $s_{\rm in}\to-\infty$ at fixed $s_{\rm out}$ with the common vacuum normalization.
The first two terms in the exponent vanish on this vacuum because its unshifted eigenvalues are $L_0=Q=0$.
The remaining scalar $\mathcal E_{\rm id}$ contains the quadratic current energy $k_R\alpha^2/2$, the cylinder vacuum energy and the chosen local identity counterterms.
At the rim, the conserved vacuum charge $Q=0$ corresponds to the flux-shifted charge $k_Ra_A$.
Every radial step thus multiplies the vacuum by a number, even if a different charged state passes below it in energy.
Eq.~(\ref{split:mode}) identifies the resulting ray, or state up to an overall multiplier.
The multiplier enters the logarithm of the measured amplitude, so a scalar source can affect the entropy even if it preserves the ray.
The current level fixes the current contribution to this multiplier, and Appendix~\ref{app:capstates} computes the part from the disk metric.

\subsection{Compact Torus Example without Extended Equivariant Prescription}\label{junction:workedexample}

\noindent
For an integer $n>1$, we choose $s_2,s_3\geq0$ with $s_2+s_3=1$ and define $f=s_2-s_3$, $a_R=(n-1)/2$, and $a_L=(n-1)f/2$.
For each direction of propagation $A\in\{L,R\}$, we denote the scaling weight of the prepared state by $h_A$ and its Cartan charge by $Q_A$.
The replica Fourier label is $r=0,\ldots,n-1$, and the two fermion charges in chirality $A$ give the unwrapped vertices $\nu_{r,\alpha}^{(A)}=[r-(n-1)/2+q_\alpha a_A]/n$.
The bosonic twist weight is independent of $a_A$, while the fermionic weight is the sum of the squares of these vertices, so
\begin{align}
h_A
&=m_T\sum_{r=0}^{n-1}\left[
\frac{r}{n}\left(1-\frac rn\right)
+\frac12\sum_{\alpha=1}^{2}
\bigl(\nu_{r,\alpha}^{(A)}\bigr)^2\right]
\nonumber\\
&=m_T\left[\frac{n^2-1}{4n}+\frac{a_A^2}{n}\right],
&Q_A&=m_T\sum_{r=0}^{n-1}\sum_{\alpha=1}^{2}q_\alpha\nu_{r,\alpha}^{(A)}=2m_Ta_A.
\label{junction:workedweights}
\end{align}
The two finite sums in Eq.~(\ref{junction:modesums}) determine the weights.
The bosonic sum gives $(n^2-1)/(6n)$, and the centered labels have squared sum $\sum_{r=0}^{n-1}[r-(n-1)/2]^2=n(n^2-1)/12$.
The charge identities $q_1+q_2=0$ and $q_1^2+q_2^2=2$ remove the cross term in the weight and give the rim charge $2m_Ta_A$.
The computed values $h_R=m_T(n-1)/2$ and $Q_R=m_T(n-1)$ saturate $2h_R=Q_R$.
For this unitary right-moving algebra, saturation makes the twist chiral and supersymmetric. At the same time, the left Cartan source acts as a commuting flavor deformation~\cite{Giveon:2015cgs}.
The spectrum establishes the equality for this model without assuming it for a coupled defect.
\\

\noindent
The conjugate cap at the other endpoint prepares the corresponding dual ray, and the normalized two-point function has exponent $2(h_L+h_R)$ by Eq.~(\ref{junction:vertexentropy}).
The disk-transfer proof fixes its nonzero vacuum component and excludes the lower-weight occupation-shifted vertices for this preparation.
Consequently, its supersymmetric replica coefficient is
\begin{align}
C_n^{\mathcal M}
&=\frac{2(h_L+h_R)}{n-1}
=2m_T\left[1-\frac{n-1}{4n}(1-f^2)\right]
\nonumber\\
&=k_R\left[1-\frac{n-1}{n}s_2s_3\right].
\label{junction:workedentropy}
\end{align}
The last equality uses $1-f^2=4s_2s_3$ and the independently counted anomaly $k_R=2m_T$.
We calculated $k_R$ by counting fields, and we calculated the entropy by following the state from the center of each disk to its rim.
Their agreement tests the proposed anomaly relation within the specified model.
The calculation determines the overlap directly, without using the extended equivariant prescription.
It also fixes the overall amplitude by normalizing the vertex two-point function.
Appendix~\ref{app:capstates} computes the corresponding smooth-cap contributions from the current and from rescaling the metric.
Changing the vacuum, inserting a charged operator at a cap center, or changing the sources can prepare a different state and change what must be calculated.
\\

\noindent
For a direct comparison of anomaly normalizations, we set $m_T=N-1$ with integer $N\geq2$.
At $n=3$ and $s_2=s_3=1/2$, the explicit result is
\begin{equation}
h_L=\frac{2(N-1)}3,\qquad
h_R=N-1,\qquad
C_3^{\mathcal M}=\frac{5(N-1)}3.
\label{junction:workedthird}
\end{equation}
Choosing the smallest absolute value for every fermion vertex charge would give $h_R=2(N-1)/3$, $Q_R=0$, and $C_3^{\rm min}=4(N-1)/3$.
The specified regular disk prepares a different charge, so the state yielding this smaller number has zero overlap with it.
The disk result $5(N-1)/3$ agrees with the anomaly prediction for the simple Levi defect in Ref.~\cite{Huang:2026gqx}.
On the gravity side, the straight D3 gives $5N/3$, whereas inserting the infimum of its real action into the same subtraction gives $3N/2$.
The agreement of the first two calculations at leading order leaves open which state the interacting GW defect prepares, because its fields also couple to the surrounding gauge theory and its source multiplet.

\subsection{Scale Response of Balanced Interacting Defect}\label{main:balanced-response}

\noindent
For the interacting defect with equal charge sharing, we keep the orientation $D_1$ and vary the applied fields together with the geometry.
At one copy, the ordinary and supersymmetric backgrounds coincide.
The first derivative in replica number therefore measures a change in the action evaluated on the round sphere, through the difference between its mean values with and without the defect in Eq.~(\ref{a14:relative-first-variation}).
We take this derivative while the cap is resolved, then shrink the cap with the scale separation $\epsilon\ll\eta R\ll R$, where $\epsilon$ is the ultraviolet cutoff and $\eta$ is the angular width.
The ordinary variation of the ambient curvature contributes $d_2/9$ to $w'_1$, and the additional balanced scalar source contributes $-k_R/3$.
Here $d_2$ and $b$ are the ambient-curvature and intrinsic Euler anomaly coefficients, respectively.
For the replica subtraction, we set $n=1+h$ with $h>0$ and expand $w_{1+h}=w_1+h\,w'_1+o(h)$ at fixed smooth cap width.
The numerator $(1+h)w_1-w_{1+h}$ is then $h(w_1-w'_1)+o(h)$, and division by $h$ gives the limit in Eq.~(\ref{a15:one-sheet-replica-limit}).
Since $b=d_2=3k_R$, the two terms in $w'_1$ cancel in the subsequent shrinking-cap limit, leaving $w_1=b/3=k_R$ in Eq.~(\ref{bdy4:round-accounting}).
\\

\noindent
At three copies, enlarging a sphere with caps of fixed angular width and narrowing the caps at fixed sphere radius measure different scale dependences.
After removing the cutoff at each positive width, we can extract the coefficient $B_3$ of $\ln(1/\eta)$ by comparing widths $\eta$ and $\eta^q$, with fixed $q>1$, as in Eq.~(\ref{cap15:slope}).
In a fixed round reference metric, the two conical regions bordering the caps supply the intrinsic-curvature contribution $B_3^{\rm Euler}=2k_R/3$ by Eq.~(\ref{e15:Bn}).
For a round one-sheet cap, reproducing $C_3=5k_R/6$ requires $B_3+e_3=k_R/3$, where $e_3$ denotes the replica-subtracted cutoff error per unit $\ln(R/\epsilon)$ along the simultaneous shrinking path in Eq.~(\ref{cap22:normalized-matching-error}).
If $e_3=0$, the remaining responses must therefore supply $-k_R/3$.
The compact model supplies a reference with the same intrinsic curvature response, allowing the comparison below to isolate the part still to be measured for the interacting defect.

\subsection{Comparing Coupled and Solvable Defects on Identical Caps}\label{std:sub3773}

\noindent
We now compare the two theories at balanced charge, on the same induced metric and at the same angular width $\eta$.
The interacting numerator is renormalized at each positive width, with its four-dimensional fields still coupled to the defect.
The denominator is the product of $N-1$ torus partition functions in the prescribed minimal sources.
At fixed sphere radius and common subtraction convention, the real logarithm of their ratio is
\begin{equation}
H_n(\eta)=\operatorname{Re}\ln\!
\left[
\frac{Z_{D_1,n}^{\rm ren}(\eta)/Z_{0,n}^{\rm ren}(\eta)}
{\bigl[Z_{T^4,n}^{\rm ren}(\eta)\bigr]^{N-1}}
\right].
\label{junction:matchedreference}
\end{equation}
\\

\noindent
The intrinsic curvature response cancels because the two theories have the same Euler anomaly on that metric.
The spatial currents, auxiliary sources, and their couplings to the fluctuating four-dimensional fields can still affect the numerator.
Comparing the widths $\eta$ and $\eta^q$, for a fixed $q>1$, isolates the remaining cap logarithm,
\begin{align}
\mathcal D_n&=\lim_{\eta\downarrow0}
\frac{H_n(\eta^q)-H_n(\eta)}{(q-1)\ln(1/\eta)}\nonumber\\
&=B_n^{D_1}-\frac{k_R(n-1)^2}{4n}\qquad(q>1).
\label{cap15:double}
\end{align}
\\

\noindent
Here $B_n^{D_1}$ is the coefficient of $\ln(1/\eta)$ for the interacting defect at fixed sphere radius and angular cap width $\eta$.
The round one-sheet geometry gives $B_1^{\rm tor}=B_1^{D_1}=0$, and the balanced three-sheet torus calculation gives $B_3^{\rm tor}=k_R/3$.
The replica subtraction then turns the measured difference $\mathcal D_3=B_3^{D_1}-k_R/3$ into the shift $-\mathcal D_3/2$ from $5k_R/6$, as in Eq.~(\ref{intro:residual}), provided the joint cutoff matching holds, and its replica-subtracted error has no logarithm.
Under those matching conditions, the proposed anomaly coefficient requires the residual slope $\mathcal D_3$ to vanish.
The source symmetry of the interacting defect permits this measurement, but its anomaly does not determine the value of $\mathcal D_3$.

\section{Anomaly Inflow and Symmetry Restrict Winding States}\label{std:inflow}

\noindent
A winding brane contributes only if the cap can prepare its state.
A rotation that preserves the sources gives each state of definite charge a phase, called its character.
A nonzero overlap requires the two phases to agree at every angle.
The quantized Ramond--Ramond (RR) coupling gives the leading cap anomaly.
It distinguishes the phases of certain winding probes without extra charged excitations.
Under the specified spin and bundle assumptions, we also exclude an extra flat anomaly of the internal torus.
The phase of the prepared cap and its overlaps are still needed to select a contribution to the entropy, so the selection rule alone supplies no counterexample to the extended equivariant prediction.
\\

\noindent
The calculation first applies a rotation to the background fields, then to the state the cap prepares.
The background fields have a local response fixed by anomaly inflow.
To identify the state's conserved charge, we must also specify its phase relative to the empty reference.
We make this comparison for both equal and unequal sources.
\\

\noindent
Anomaly inflow cancels a change in the boundary amplitude with a change in a term defined one dimension higher.
For each of the two rotations, $b_i=F_i/(2\pi)$, $i\in\{2,3\}$, measures the flux of its complex line bundle $L_i$ in units with integer periods on closed two-cycles.
These normalized curvature forms are the Chern roots.
The Euler class measures an obstruction to choosing an everywhere nonzero section of an oriented bundle and, for two complex lines, is the product of their first Chern classes.
An equivariant form keeps the symmetry curvatures as variables, so the formula records both geometric rotations and gauge transformations.
\\

\noindent
The overlap test compares a charge carried by the brane with the charge prepared by the cap.
Appendix~\ref{app:energy} calculates the angular charges of the rotating branes, and Appendix~\ref{app:chargesources} identifies the rotations of the applied fields.
Appendix~\ref{app:capstates} integrates the surface anomaly over the disk to determine its response to these rotations.
Appendix~\ref{app:inflow} checks the flux normalization. It shows why an ordinary internal torus bundle with an independent spin structure supplies no additional flat anomaly.
It also gives examples of states that share a rotation charge and derives an energy constraint when two independent charges match.
\\

\noindent
For a brane winding in a single internal plane on the geodesic, a rotation preserving the sources assigns a different charge to each winding number.
An endpoint with a definite rotation charge can therefore couple to at most one of these classical windings before extra charged excitations are added.
The relative charge after the flux subtraction stays fixed as the replica number changes, provided the rotation acts on the fields with the same lift, the relative anomaly cancels, and the cap states remain continuous and nonzero.

\subsection{Background Response Action and Inflow Data}\label{junction:inflowaction}

\noindent
A gauge transformation can change the phase of the quantum amplitude on the surface $\Sigma$.
To calculate that phase, we regard $\Sigma$ as the boundary of an auxiliary oriented three-manifold $Y_3$, equipped with a spin structure so that fermions are defined.
We extend the two commuting background connections $A_A$, $A\in\{L,R\}$, into $Y_3$ and write $x_A=F_A/(2\pi)$ for their normalized curvatures.
The following Chern--Simons form relates the three-dimensional phase to the anomaly polynomial of Eq.~(\ref{split:descent}) before the disk integration.
\begin{equation}
I_3^{(0)}=\frac{k_R}{8\pi^2}
(A_L\wedge F_L-A_R\wedge F_R),
\qquad F_A=dA_A,
\qquad dI_3^{(0)}=\frac{k_R}{2}(x_L^2-x_R^2)=I_4.
\label{junction:inflowcs}
\end{equation}
A small gauge transformation adds $d\lambda_A$ to the potential, so the measured curvature $F_A$ stays fixed.
Since $dF_A=0$, the change $d\lambda_A\wedge F_A$ in the three-dimensional form is exactly $d(\lambda_AF_A)$.
Its integral thus depends only on the boundary, allowing the auxiliary bulk phase to cancel the surface phase change.
The calculation introduces no new propagating fields, and when the potentials require several coordinate patches, their transition functions must also be specified.
\\

\noindent
A small gauge transformation changes the logarithm of the surface partition function by $2\pi\mathrm{i}\int_\Sigma I_2^{(1)}$ in our orientation.
The bulk phase $\exp[-2\pi\mathrm{i}\int_{Y_3}I_3^{(0)}]$ changes by the opposite phase because Stokes' theorem takes $\int_{Y_3}dI_2^{(1)}$ to $\int_\Sigma I_2^{(1)}$.
The product therefore stays invariant under this transformation.
For a dimensionless gauge parameter $\lambda_A$, substituting $\delta A_A=d\lambda_A$ gives
\begin{equation}
\delta I_3^{(0)}=dI_2^{(1)},\qquad
I_2^{(1)}=\frac{k_R}{8\pi^2}
(\lambda_LF_L-\lambda_RF_R),\qquad
\delta\ln Z_\Sigma
=\frac{\mathrm{i} k_R}{4\pi}\int_\Sigma
(\lambda_LF_L-\lambda_RF_R).
\label{junction:inflowvariation}
\end{equation}
The phase obtained by varying the partition function in this way is called the consistent anomaly.
A local function of the sources can be added to the current so that it transforms covariantly under gauge transformations.
To define a conserved charge on a cut surface, we must further specify which boundary contribution is included at the cut.
For real sources, the right-hand side is purely imaginary, so $\delta\ln|Z_\Sigma|=0$ even when the phase changes.
For finite transformations that cannot be continuously shrunk to the identity, we must also specify the allowed bundles and the spin structure.
Appendix~\ref{app:inflow} checks these global data for the torus symmetry.
\\

\noindent
The D3 brane couples to the Ramond--Ramond potential $C_4$ through the Wess--Zumino phase $\exp(\mathrm{i}T_3\int_{W_4}P[C_4])$ on its oriented worldvolume $W_4$.
Given a filling $V_5$ with $\partial V_5=W_4$, the same phase is $\exp(\mathrm{i}T_3\int_{V_5}P[F_5])$, with a common boundary phase convention for relative amplitudes.
Replacing one filling by another adds the flux of a closed cycle.
For the internal sphere generator, this adds $2\pi N$ to the phase angle, since $T_3\int_{S^5}F_5=2\pi N$, and leaves the exponential unchanged.
This flux and the specified action of the two internal rotations determine the anomaly class below.
The brane volume and its preserved supersymmetries are determined separately by the DBI term and kappa projector in Sec.~\ref{std:geometry} and Appendix~\ref{std:sub2616}.
The endpoint state and its normalization still require a calculation of the preparation.

\subsection{Straight-Probe Inflow on Resolved Intersection}\label{std:sub3884}

\noindent
The quantized flux through the five-sphere determines the straight brane's phase.
The six transverse directions form three complex lines $\mathbf 1\oplus L_2\oplus L_3$, and $b_i=F_i/(2\pi)$ is the normalized curvature for rotation of line $L_i$, $i\in\{2,3\}$.
The RR class $e_5$ integrates to one over each sphere fiber.
The first line is trivial and provides an everywhere nonzero direction. Hence, the Euler-class obstruction to extending $e_5$ consistently with the rotations vanishes.
Restricting the angular five-form of Ref.~\cite{Bah:2020jas} to these two rotations gives the same result.
Only the wrapped circle $S^1_1$ is fixed by both factors of $T=$ U(1)$_2\times$ U(1)$_3$.
The two planes normal to this circle are precisely $L_2$ and $L_3$, with oriented equivariant Euler class $b_2b_3$.
\\

\noindent
Although the flux is defined on the whole sphere, its integral can also be evaluated on the points left fixed by both rotations.
The map $\iota:S^1_1\hookrightarrow S^5$ includes this circle in the sphere, and $\iota^*e_5$ evaluates the flux form there, retaining its dependence on the background curvatures.
The fixed-point integration formula divides the circle contribution by $b_2b_3$, one curvature factor for each of the two normal planes that move under the rotations.
To carry out this formal division, we first invert nonzero curvature polynomials, then multiply back to recover a polynomial identity.
With the sphere flux normalized to one, the formula reads
\begin{equation}
1=\int_{S^5}e_5
=\frac{1}{b_2 b_3}\int_{S^1_1}\iota^*e_5 .
\end{equation}
Multiplying both sides by $b_2b_3$ gives the polynomial identity $\int_{S^1_1}\iota^*e_5=b_2b_3$.
The identity now also makes sense if one curvature is zero, in which case the circle integral vanishes.
\\

\noindent
The wrapped brane couples to $N$ units of sphere flux, since $T_3\int_{S^5}F_5=2\pi N$.
Integrating the flux form over the internal circle removes one of its five directions, leaving the four-form that determines the defect anomaly.
In the orientation of the covariant Ward identity of Eq.~(\ref{split:descent}), the two plane curvatures are $b_2=x_R+x_L$ and $b_3=x_R-x_L$, giving
\begin{equation}
I_4^{\rm probe}=-N b_2 b_3=N(x_L^2-x_R^2).
\label{jn9:inflow}
\end{equation}
The product of curvatures is $(x_R+x_L)(x_R-x_L)=x_R^2-x_L^2$, explaining the relative sign.
The straight probe has coefficient $N$, and the microscopic defect has $N-1$ multiplying $x_L^2-x_R^2$, so they agree at leading order in $N$.
In terms of plane rotations, this is a mixed response proportional to $b_2b_3$.
For instance, turning off the curvature in either plane makes this polynomial zero even with curvature present in the other, excluding terms proportional to $b_2^2$ or $b_3^2$ in this embedding.
\\

\noindent
On the disk $D$, the flux in plane $i\in\{2,3\}$ is $p_i=(n-1)s_i$ in the specified angular lift and boundary convention.
We separate each curvature as $b_i=b_{i,B}+p_i y$, where $b_{i,B}$ is pulled back from the test base and $B$ is a label.
The integrals $\int_Dy=1$ and $\int_Dy^2=e$ give
\begin{equation}
\int_D I_4^{\rm probe}
=-N(p_3 b_{2,B}+p_2 b_{3,B}+p_2p_3e).
\label{jn9:cap}
\end{equation}
At balance and $n=3$, the split $s_2=s_3=1/2$ gives $p_2=p_3=1$.
Each background-curvature coefficient in Eq.~(\ref{jn9:cap}) is then $-N$, and the coefficient of the disk rotation $e$, defined using the smooth covering disk, is also $-N$.
In the same angular convention, the microscopic defect gives $-(N-1)$ in each place.
The straight probe thus reproduces the leading term of all three responses for large $N$.
\\

\noindent
In $b_2b_3=(b_{2,B}+p_2y)(b_{3,B}+p_3y)$, the term with neither flux has no disk component.
Eq.~(\ref{junction:diskintegrals}) assigns one power of $y$ to the integral one and two powers to the integral $e$.
The cross terms therefore yield the two internal responses, and the term in $p_2p_3$ yields the disk-rotation response.
The probe counts $N$ flux units, and the microscopic defect counts $N-1$.
This fixes the anomalous phase, while an ordinary symmetry charge and the projection onto individual energy states still depend on the preparation.

\subsection{Compact Symmetries of Resolved Cap}\label{std:sub3943}

\noindent
Comparing one sheet with three requires the same rotation on the entire regulated fields and source bundles at every intervening real $n$.
Its angular period $P_{\rm ang}$ is $2\pi$ for an ordinary rotation and $4\pi$ on the spin double cover when one turn multiplies fermionic states by $-1$.
Suppose on a connected interval of positive $n$ containing 1 that both cap rays remain nonzero and continuous, and that we have fixed a common convention for their anomalous phases.
Their relative phase at angle $\theta\in\mathbb R/(P_{\rm ang}\mathbb Z)$ is then $\exp[\mathrm{i}d(n)\theta]$.
A full period must return the phase to one, so $d(n)P_{\rm ang}/(2\pi)$ is an integer, and continuity keeps it at its one-sheet value.
\\

\noindent
The finite-resolution sources in Ref.~\cite{Huang:2014pda} illustrate the need to find the actual stabilizer.
We use its replica angle $\vartheta=\tau/n$ and denote the normal azimuth by $\psi$.
The smooth Killing-spinor construction in Ref.~\cite{Huang:2014pda} identifies a spin matrix acting on either Killing spinor with the SU(2)$_R$ matrix
\begin{equation}
V_\perp(\alpha)=\sigma_1\cos\alpha+\sigma_2\sin\alpha,\qquad
\alpha=\psi+\vartheta .
\end{equation}
The R-symmetry connection of Ref.~\cite{Huang:2014pda} points along this matrix or its quarter-turn, with coefficients that depend only on the two meridional coordinates.
At fixed replica angle, changing the normal angle $\psi$ by $\delta$ changes $\alpha$ by the same amount, and hence rotates this direction in the $\sigma_1,\sigma_2$ plane.
The identity $V_\perp(\alpha+\delta)=\exp(-\mathrm{i}\delta\sigma_3/2)V_\perp(\alpha)\exp(\mathrm{i}\delta\sigma_3/2)$ gives the internal Cartan rotation that compensates this change.
Together, the two operations preserve the connection.
The SU(2)$_L$ flavor symmetry of the equal-charge background remains available.
Combining its Cartan with that compensation gives, for either chosen unused plane $j\in\{2,3\}$, a circle generated by $B_\psi+\varepsilon R_j$, with $\varepsilon=\pm1$ fixed by the active-action convention, $B_\psi$ the unit normal rotation and $R_j$ the unit internal-plane rotation.
The displayed auxiliary tensors are independent of $\psi,\vartheta$ in the invariant orthonormal frame and are SU(2)$_R$ singlets.
At zero residue, the parabolic monodromy and GW support preserve the combined transformation.
\\

\noindent
The stabilizer is the group that preserves the whole background, down to the gauge-bundle transition functions and auxiliary fields.
The Pauli matrices $\sigma_a$, $a\in\{1,2,3\}$, satisfy $[\sigma_a,\sigma_b]=2\mathrm{i}\sum_{c=1}^{3}\varepsilon_{abc}\sigma_c$ for $a,b\in\{1,2,3\}$, where $\varepsilon_{abc}$ is totally antisymmetric and $\varepsilon_{123}=1$.
The compensated rotation above passes the local test.
For the specified covariant completion, we also require that it extend through the entire smooth regulator with the same boundary phase convention.
Measuring the Cartan rotation around the outer rim cannot establish this extension.
\\

\noindent
We compare the normal-rotation charges by joining the spatial section of the straight probe to that of the one-plane cap with its orientation reversed.
Their common ultraviolet boundaries cancel, so the resulting three-dimensional integration surface has no boundary.
On the geodesic, the normal-rotation vector $B_\psi$ vanishes, and the combined rotation fixes both sections.
The Ramond--Ramond moment three-form for this rotation is consequently closed on the relevant fixed set.
The specified filling $D^2\times S^5$ has vanishing third cohomology, so the closed form there is the derivative of a two-form.
Stokes' theorem now expresses its integral as an integral over the empty boundary, giving zero independently of the gauge.
\\

\noindent
Here the glued cycle represents the difference of two chains with a common boundary, or a relative cycle.
The moment three-form enters the Wess--Zumino Noether charge, and its derivative is fixed by contracting the flux with the rotation vector.
The cancellation just derived uses the same Ramond--Ramond phase convention on both chains and their boundary.
The DBI contribution to the normal moment vanishes too, leaving only the internal-rotation contribution $\varepsilon\Delta Q_j^{\rm probe}$ to the relative compensated charge.
Its magnitude is $N|m|$ for integer thermal winding $m$.
{For nonzero winding $m$, the relative weight therefore excludes simultaneous matching of the straight and undressed cap lines to the same end character.
For $m=0$, this particular character test allows both lines.}
\\

\noindent
A change of variables in the path integral on a cap without an insertion rotates its rim data and preserves its sources.
After a common choice of anomaly phase, the nonzero cap vector therefore transforms within its own ray.
Under SU(2)$_L$ it must be a singlet, since connected SU(2) has no nontrivial continuous one-dimensional representation.
SU(2)$_L$ can rotate any occupied unit vector in the pair of complex planes into any other, so all these orientations lie on a single symmetry orbit.
We test an orientation in plane $i\in\{2,3\}$ by rotating the other plane $j\in\{2,3\}\setminus\{i\}$ together with the normal direction.
This rotation, generated by $B_\psi+\varepsilon R_j$, fixes the chosen orientation.
On a singlet, $J_L$ vanishes, so $R_j-J_R=\pm J_L$ lets us replace $R_j$ by $J_R$ in its action.
If the overlap respects the symmetry, its value at this fixed orientation must have the character of the end cap.
Rotating to another orientation relates the two overlaps and cannot repair a mismatch already present at the fixed representative.
The classical straight line and the undressed cap with nonzero winding $m$ differ in Wess--Zumino weight by $N|m|$, so at most one of the two orbits can contribute to the same uninserted end.
This exclusivity applies to the undressed classical probe lines in a covariantly regulated zero-residue insertion.
It requires no value for the common additive charge of the end cap.
It does not choose which character occurs, nor does it apply to a cap with additional excitations carrying the compensating quantum numbers.

\subsection{Winding Selection Away from Balanced Charges}\label{std:sub4052}

\noindent
The same test can distinguish windings when the applied symmetry flux is divided unequally.
For the defect in its original orientation $D_1$, we use the smooth Cartan flavor source of Eq.~(\ref{bal9:splitrotated}).
We keep zero scalar residue and choose the cutoff profile $\rho$ independent of the two rotation angles, so that both rotations can be tested against the remaining sources.
In the polar Killing-spinor frame of Ref.~\cite{Huang:2014pda}, the spinor columns acquire opposite half-angle phases under the normal rotation $B_\psi$.
Its compensation by $\varepsilon J_R$ fixes the spinors and their bilinears in this frame.
The flavor connection $b\rho\,d\vartheta$, its polar scalar, and its field strength share the symmetry.
The auxiliary triplet is fixed covariantly by these fields and the spinor bilinears through the background-vector-multiplet supersymmetry equation of Ref.~\cite{Naseer:2021cfm}.
Because this additional source is Cartan valued, the flavor Cartan $J_L$ also survives.
Combining the two symmetries gives both $K_j=B_\psi+\varepsilon R_j$, $j=2,3$, for every split.
\\

\noindent
We consider a smooth bare one-plane cap on the geodesic, occupying an eigenplane $i\in\{2,3\}$.
A rotation $K_j$ associated with the unoccupied eigenplane, $j\in\{2,3\}\setminus\{i\}$, fixes the whole phase orbit of the cap.
Its geometric normal-rotation contribution vanishes relative to the straight configuration, as the glued-cycle calculation shows.
The remaining internal charge counts oriented windings, each weighted by the $N$ units of five-form flux.
For the rotating outer caps in the orientation of Eq.~(\ref{cap9:charges}), the winding is $m=-k$ with $k\in\mathbb Z_{\ge0}$, so their relative $K_j$ weight is $\varepsilon Nk$.
For example, relative to the straight reference of weight zero, the caps with $k=1$ and $k=2$ carry weights $\varepsilon N$ and $2\varepsilon N$.
For the chosen occupied plane, an end prepared without an insertion carries one rotation character. It can therefore match at most one bare winding.
With unequal sources, we apply this test separately to the two source eigenplanes.
The preparation must still tell us which character the end carries, and a charged excitation on the cap would change the matching condition.
Applying the classical result to quantum cap states also requires the fluctuation determinants and the spectrum of charged excitations.
\\

\noindent
{The compensated circle acts on the boundary data at the cut.
We use the common anomaly trivialization and denote its action by the geometric angle $\theta\in\mathbb R/(P_{\rm ang}\mathbb Z)$, denoted $U(\theta)$.
In unitary notation, a vector $|k\rangle$ in the undressed winding line and the prepared end vector $|\Psi_{\rm end}\rangle$ transform by
\[
U(\theta)|k\rangle=\exp(\mathrm{i}q_k\theta)|k\rangle,
\qquad
U(\theta)|\Psi_{\rm end}\rangle
=\exp(\mathrm{i}q_{\rm end}\theta)|\Psi_{\rm end}\rangle .
\]
The real numbers $q_k$ and $q_{\rm end}$ are their weights for the same generator $K_j$.
We write the pairing as $\mathcal A_k=\langle\Psi_{\rm end}|k\rangle$, with the end ray in the bra.
The unitarity identity $U(\theta)^\dagger U(\theta)=\mathbf 1$ gives $\mathcal A_k=\langle U(\theta)\Psi_{\rm end}|U(\theta)k\rangle$.
Complex conjugation of the bra phase supplies the minus sign in}
\begin{equation}
\begin{aligned}
\mathcal A_k
&=\exp\!\big[\mathrm{i}(q_k-q_{\rm end})\theta\big]\mathcal A_k,
\qquad
\mathcal A_k\ne0\ \Longrightarrow\ q_k=q_{\rm end},\\
q_k-q_{k'}&=\varepsilon N(k-k'),
\qquad k,k'\in\mathbb Z_{\ge0}.
\end{aligned}
\label{inflow14:characterselection}
\end{equation}
At a full period, every allowed character has phase one, so measuring only that angle misses a charge difference.
Invariance holds for every $\theta$, however, and the coefficient of the term linear in $\theta$ gives $(q_k-q_{\rm end})\mathcal A_k=0$.
For example, if the end has the weight of the $k=1$ line, the $k=2$ line has an extra weight $\varepsilon N$ and its undressed overlap vanishes.
This conclusion uses only the symmetry of the pairing. It holds for the two classical phase lines without assigning them quantum energies.
If the cap carries another excitation with charge $q_{\rm exc}$, multiplying the two phases adds their exponents and changes the condition to $q_k+q_{\rm exc}=q_{\rm end}$.
\\

\noindent
The caps prepare vectors $|\Psi_-\rangle$ and $|\Psi_+\rangle$ of weights $q_-$ and $q_+$ in a common convention.
If propagation $\mathcal T$ preserves their shared rotation, it can be rotated at either end, $U_+(\theta)\mathcal T=\mathcal T U_-(\theta)$.
The amplitude $\langle\Psi_+|\mathcal T|\Psi_-\rangle$ acquires the phase $\exp[\mathrm{i}(q_--q_+)\theta]$, which must be one at all angles for a nonzero amplitude.
Only states in the common charge sector can connect the ends, with an integral over any continuous spectrum.
Their energies and relative phases still matter because propagation can mix these states, and their contributions can cancel.

\subsection{Following Symmetry Charges as Replica Number Changes}\label{std:sub4058}

\noindent
We can compare the charges of the microscopic defect and the probe even before deciding whether the classical straight brane is an exact quantum energy eigenstate.
For one unit of RR flux, $\ell$ denotes the one-dimensional space in which the straight configuration's Wess--Zumino phase takes values.
Integrating over the internal circle $S^1_1$ leaves this line over the defect cut circle.
Its $N$th power carries the classical straight-brane phase, with quantum fluctuations still to be calculated.
Eq.~(\ref{jn9:inflow}) assigns one flux unit the polynomial $I_4(\ell)=-b_2b_3$, whereas the microscopic defect relative to the empty theory has polynomial $-(N-1)b_2b_3$.
We therefore remove $N-1$ copies of the unit-flux phase.
We assume a fixed compact circle with the same boundary lift for both preparations, cancellation of the relative anomaly including global phases, and continuous nonzero cap rays in the defect and empty theories.
Under these assumptions, the product
\begin{equation}
(\Psi_{D}\otimes\Psi_{0}^{\vee})\otimes
\ell^{\otimes -(N-1)}
\end{equation}
transforms as an ordinary compact-circle representation.
The dual ray contributes the inverse phase of the empty cap, so the product compares rotation phases without dividing state vectors.
At one sheet, the defect identity has zero planar and internal charges, and the smooth zero-flux disk has zero relative weight in the common lift.
The product's initially zero integer weight then stays zero, giving $q_D-q_0=(N-1)q_\ell$ for each initially neutral generator.
The classical straight probe carries $Nq_\ell$, so at fixed sources and lift the microscopic charge differs by one unit-flux weight $-q_\ell$, of order $N^0$.
Matching a particular state's charge permits an overlap but leaves its magnitude undetermined.
\\

\noindent
We can express this charge comparison as a single weight by adding the charges of each factor in the product line and reversing the sign for each dual factor.
The weight of its rotation character is
\begin{equation}
d(n)=q_D(n)-q_0(n)-(N-1)q_\ell(n).
\label{junction:relativecharacter}
\end{equation}
After the relative anomalies are canceled, a rotation through the full angular period $P_{\rm ang}$ must act as the identity on the product line.
Consequently $d(n)P_{\rm ang}/(2\pi)$ is an integer.
If the period and the lift of the rotation stay fixed and the nonzero cap rays vary continuously, this integer cannot change as $n$ varies.
The round one-sheet cap has $d(1)=0$, so the charge relation persists along that family.
It can fail if the prepared vector vanishes, the lifted circle changes, or its boundary phase convention jumps.
These are conditions on the preparation and can be checked without assigning an energy to the cap.
\\

\noindent
Two states can have the same charge and different dilation energies.
A cap that prepares either one has the same rotation character, yet sending that state down a long cylinder gives a different decay rate.
An entropy prediction from charge alone thus requires a protected relation between charge and propagation energy, no lower contributing energy, and control of both the nonzero leading overlap and the scalar normalization as the cutoff is removed.
In the isolated current-algebra model we can instead calculate the entire normalized propagation in the selected sector.
For the coupled junction, the Ward identity and the topological test constrain transformation phases and leave this propagation amplitude open.
\\

\noindent
The dual ray $\Psi_0^\vee$ reverses the phase of the empty cap, and $\ell^{\otimes -(N-1)}$ supplies $N-1$ inverse unit-flux phases.
Tensoring adds their anomaly polynomials, so the local response cancels as $-(N-1)b_2b_3+(N-1)b_2b_3=0$.
An ordinary integral character also requires cancellation of any remaining global phase and a common lift of the geometric rotation.
\\

\noindent
For the ordinary internal torus bundles with independently specified spin structure, Appendix~\ref{app:inflow} rules out an extra flat phase after this local cancellation.
The same argument still requires a common geometric lift of the rotation at the cut.
Under these hypotheses, the charge can be followed from one sheet to three. At the same time, the overlap and the energy of a contributing state remain dynamical data.

\section{Comparison with Previous Results}\label{std:literature}

\noindent
Tab.~\ref{std:three} compares the logarithmic entropy coefficients for three copies and equal charges.
The compact surface theory gives $5(N-1)/3$ exactly.
The anomaly rule predicts the same number for the interacting surface.
On the gravity side, increasing the number of colors $N$ by one increases the straight-brane result by $5/3$, and the limiting-action result by $3/2$.
The two gravity answers therefore differ even in their leading dependence on $N$.
Eq.~(\ref{intro:residual}) gives a boundary test of the interacting answer when the cutoffs match as specified.
\\

\noindent
In the compact theory, the anomaly and the entropy can be calculated independently.
Counting the fields on $(T^4)^{m_T}$ gives the anomaly level $k_R=2m_T$ and central charges $c_L=c_R=6m_T$.
Following the state prepared at the join gives Eq.~(\ref{intro:freeentropy}), which reproduces the dependence on copy number and charge sharing predicted by the extended equivariant prescription.
For the defect in Ref.~\cite{Huang:2026gqx}, the corresponding state also depends on the surrounding four-dimensional fields.
\\

\noindent
At three balanced copies and zero scalar residue, every allowed small bosonic deformation of the straight brane has nonnegative quadratic action, yet a finite deformation lowers the real action.
At finite regulated geodesic length, smooth branes approach the lower bound. However, none with the prescribed regular end and no other ends attains it.
To infer the entropy from either classical value, we also need the weights of the contributing configurations and their overlaps with the states at both ends of the cut.

\begin{table}[htbp]
\centering\small
\caption{Four ways of obtaining a coefficient of $\ln(R/\epsilon)$ for three copies and equally shared charge.
Both gravity calculations hold the same distant sources fixed and set the scalar residue to zero.
Only the first row calculates a normalized entropy directly in the specified compact model.}
\label{std:three}
\begin{tabular}{@{}p{.28\linewidth}p{.18\linewidth}p{.45\linewidth}@{}}
\hline
Method & Coefficient & What the number establishes
\\
\hline
Compact torus model & $5(N-1)/3$ & The states prepared at the two ends determine this coefficient exactly for $m_T=N-1$.
\\
Straight D3 branch & $5N/3$ & This stationary brane gives the term proportional to $N$ in the anomaly prediction.
\\
Lowest limiting real D3 action & $3N/2$ & Inserting the limiting action gives this coefficient.
The contribution of shapes near that limit is unknown.
\\
Anomaly rule for interacting defect & $5(N-1)/3$ & The symmetry rule predicts this value at finite $N$.
\\
\hline
\end{tabular}
\end{table}

\subsection{Boundary and Bulk Comparisons}\label{comparison:methodssection}

\noindent
The anomaly coefficient of the simple interacting defect is $k_R=2(N-1)$.
Ref.~\cite{Huang:2026gqx} obtained this coefficient both by counting surface fermions and by evaluating anomaly inflow from the surrounding fields.
This agreement fixes the input for the proposed entropy relation.
\\

\noindent
Tab.~\ref{comparison:methods} distinguishes three experiments one can perform with the partition function.
Following the theory around a circle in time extracts a vacuum energy, joining copies across space measures an entropy, and resizing a smooth sphere at fixed cap shape measures a scale response.
Agreement between two of these results requires comparing the background fields and the states they prepare.
\\

\begin{table}[!t]
\centering\small
\caption{What each boundary calculation measures, compared with Ref.~\cite{Huang:2026gqx}.
The compact model describes fields confined to the surface, while the gauged linear sigma model in the middle column couples the surface to surrounding fields.
The last row states the condition for agreement when the two short-distance limits are matched uniformly.}
\label{comparison:methods}
\begin{tabular}{@{}p{.19\linewidth}p{.34\linewidth}p{.39\linewidth}@{}}
\hline
Quantity & Ref.~\cite{Huang:2026gqx} & Present calculation
\\
\hline
Anomaly $k_R$ & Counting surface fermions agrees with tracking the surrounding fields' symmetry response to the surface.
& Both calculations use this same $k_R$ in \mbox{Eq.}~(\ref{comparison:anomalyinput}).
\\
Supersymmetric defect entropy & The rule evaluates the anomaly polynomial at the rotations of the joined copies.
& \mbox{Eq.}~(\ref{junction:coupledresponse}) varies the interacting partition function with the sources in \mbox{Eq.}~(\ref{junction:sourcechainrule}).
\\
Defect vacuum energy in Schur limit & The lowest weight in the defect representation fixes the time-circle exponent.
& \mbox{Eq.}~(\ref{comparison:schurnorm}) tests whether the time-circle calculation gives a positive squared norm.
\mbox{Eq.}~(\ref{junction:radialtransfer}) evolves the isolated cap state.
\\
One-charge entropy & $C_n=k_R$ follows from the anomaly prescription.
& \mbox{Eq.}~(\ref{new:local}) gives $C_n^{\rm loc}=k_R$ at fixed cap shape.
\mbox{Eq.}~(\ref{bdy7:matched-localization}) tracks the extra term when the cap shrinks.
\\
Compact-model entropy & The prediction concerns a surface coupled to the bulk field theory.
& \mbox{Eq.}~(\ref{junction:workedentropy}) gives the result for the isolated surface with $k_R=2m_T$.
\\
Isolated cap logarithm & The defect fields remain coupled to the surrounding gauge field.
& \mbox{Eq.}~(\ref{cap15:benchmark}) adds the flux and curvature contributions to the cap slope $B_n^{\rm 2d}$.
\\
Balanced coupled entropy & The prescription gives $C_3=5k_R/6$.
& \mbox{Eq.}~(\ref{comparison:coupledtest}) tests the prediction by shrinking the interacting cap and measuring its excess slope over the compact model in \mbox{Eq.}~(\ref{cap15:double}).
\\
\hline
\end{tabular}
\end{table}

\noindent
Ref.~\cite{Huang:2026gqx} proposed a rule for turning the anomaly into an entropy, called the extended equivariant prescription.
The anomaly polynomial records the response to rotations of the background fields.
The rule assigns the auxiliary rotation the weight $1/n$ and substitutes the two commuting symmetry rotations appropriate to $n$ sheets.
In the normalization of Eq.~(\ref{standard:definition}), this gives
\begin{equation}
C_n^{\rm anom}
=k_R\left[1-s_2s_3\frac{n-1}{n}\right].
\label{standard:comparison}
\end{equation}
Our coefficient is twice the coefficient of hyperbolic length in Ref.~\cite{Huang:2026gqx} because $V_{\mathbb H^1}|_{\log}=2\ln(R/\epsilon)$.
The independent anomaly calculation fixes $k_R$.
The step to be tested is the rule that converts $k_R$ into a spatial entropy.
Ref.~\cite{Huang:2026gqx} left its field-theoretic derivation open and emphasized the need to include the coupling to the surrounding fields.
\\

\noindent
Ref.~\cite{Huang:2026gqx} specified how neighboring copies join and how the fields rotate around a join.
A direct calculation fills each join with a disk and sums over its interior, keeping the fields on the rim fixed.
An insertion at its center can change the resulting amplitude without changing the rotation seen outside.
Two fillings agree for the entropy coefficient when their normalized replica amplitudes have the same logarithmic growth along the prescribed cutoff path.
The compact model provides an explicit filling, and Eq.~(\ref{cap15:double}) compares it with the as-yet-undetermined microscopic cap in Ref.~\cite{Huang:2026gqx}.
\\

\noindent
For one charge, the coupled localization result is $C_n^{\rm loc}=k_R$ on the specified smooth backgrounds at fixed dimensionless cap width.
This agrees with the proposed value and, at leading order in $N$, with the straight brane.
When the width shrinks with the cutoff, the cap response and the cutoff error must also be included.
For balanced sources, Eq.~(\ref{intro:residual}) shows what remains to be measured in the interacting defect after uniform matching with zero replica-subtracted error slope.

\subsection{On-Shell Minima and Stability}\label{status:section}

\noindent
Eq.~(\ref{p:embed}) gives the stationary profile $y=\kappa/r$ fixed by the scalar residue $\kappa$, including the straight brane at $\kappa=0$.
For every fixed finite $\kappa$, this profile also minimizes the real Euclidean action if $B=r_H^2\geq1/2$ under the boundary, relative flux, and regulator conditions of Sec.~\ref{std:axis}.
Every one- or two-sheet charge split meets this bound.
Appendix~\ref{std:sub1364} proves uniqueness up to coordinates and gauge, at fixed holonomies, among smooth, complete, connected branes with the specified regular singly wrapped end and no other ends.
For $B<1/2$, stationarity still holds, and the minimum requires a separate test.
\\

\noindent
In a charged plane, an allowed winding can sometimes cancel the rotation imposed at the boundary, a condition we call screening.
If screening is possible, the scalar residue is zero, $B<1/2$, and the periodic geodesic has finite length; the lowest value approachable by $\Delta\mathcal I$ is $(2B-1)/4$.
At three balanced copies this is $-1/36$, and smooth trial branes that end once at the required boundary approach it without reaching it, as shown in Eq.~(\ref{cont:third}) and Appendix~\ref{std:sub1282}.
When screening fails, the two bounds in Eq.~(\ref{cont:bounds}) leave a gap, and we do not know the limiting action or whether a stationary brane attains it.
The trials show that a finite deformation can improve on the straight action at every integer $n\ge3$ at zero residue and in the finite-residue examples studied here.
Finding a solution at lower action is a separate task.
The known stationary branch near the one-charge threshold on the $n<4$ side of Eq.~(\ref{ind13:subcritical}) has higher action and a negative second variation.
For the balanced third replica, it remains to be found whether a regular unwound tip can be continued all the way to the prescribed outer boundary in Appendix~\ref{std:sub1408}.
\\

\noindent
A local test follows displacements from the straight brane with its boundary data fixed.
Its action has zero first derivative, so a negative second derivative along one allowed displacement suffices to lower the action arbitrarily close to the straight shape.
At zero residue, the first such integer replica is five for one charge ($n>4$) and eight for equal charges, by Eq.~(\ref{st12:endpoint}) and Appendix~\ref{std:sub1672}.
All splits pass the quadratic test for $1\leq n\leq4$, and the balanced split passes it for $n=7$.
A zero second derivative calls for the next nonzero term.
At one charge and $n=4$, that term is quartic and negative under the cutoff and support conditions of Eq.~(\ref{st12:quartic}).
At three balanced copies, the demonstrated decrease requires a finite change of shape.
Appendices~\ref{std:sub1436} and \ref{std:sub1530} treat the local tests for finite scalar residue.
\\

\noindent
In real time, Eq.~(\ref{main8:charge}) bounds the sum of the energy and angular charge by $\Delta(E+\mathcal J)\ge0$.
At fixed $\mathcal J$, the charge difference vanishes, leaving $\Delta E\ge0$ under the stated boundary and flux conditions.
An exact rotating cap can have lower energy by carrying a different angular charge, as its two measured numbers in Eq.~(\ref{cap9:charges}) show.
To contribute to the spatial entropy, a configuration must also have a weight on the Euclidean integration contour and couple to the states prepared at the two ends.

\label{status:end}

\subsection{Testing Contributions of Brane Shapes to Replica Entropy}\label{discussion:saddles}

\noindent
A physical replica calculation adds amplitudes before taking a logarithm.
Each stationary configuration can carry a weight set by the integration contour and by how the ends were prepared.
When a semiclassical expansion is valid with the regulators in place, these ingredients enter the defect-to-empty ratio as follows.
\begin{equation}
\frac{Z_{D,n}}{Z_{0,n}}
\sim\sum_{\sigma\in\mathcal S_n}
c_{\sigma,n}\,\mathcal A_{\sigma,n}
\exp\!\left[-I_{\sigma,n}^{\rm ren}\right]
+\mathcal Z_n^{\rm end}.
\label{discussion:saddle-expansion}
\end{equation}
In the sum, $\sigma\in\mathcal S_n$ labels a stationary Euclidean brane with renormalized action $I_{\sigma,n}^{\rm ren}$, and the brane itself can be complex.
The contour determines its weight $c_{\sigma,n}$, while $\mathcal A_{\sigma,n}$ accounts for fluctuations and for how strongly the two caps couple to it.
The last term allows for families that leave every bounded region of the space of shapes while their actions approach a limit.
Their contribution depends on the integrated weight of nearby shapes, which a limiting action alone does not give.
The ratio in Eq.~(\ref{intro:ratio}) thus requires adding the amplitudes with their phases before taking the logarithm and subtracting the one-sheet result.
\\

\noindent
For the straight brane to give the leading large-$N$ result, its fluctuation and cap factors and the sum of other amplitudes must leave its order-$N$ replica logarithm intact.
The limiting real action establishes a bound on shapes with the prescribed boundary data. In contrast, the contribution of shapes approaching that bound depends on their integrated weight.
Appendix~\ref{app:comparisons} quantifies both conditions with the same one-sheet subtraction used to define the entropy.

\label{discussion:end}

\section{Discussion and Conclusion}\label{std:conclusion}

\noindent
The defect contribution is the difference between the supersymmetric R\'enyi entropies of the same ball with and without the surface.
When the radius doubles at fixed resolution, the logarithmic part of that difference changes by $C_n\ln 2$ on $n$ copies.
On the surface, doubling the radius separates the two ends of the cut by twice their original distance.
A small disk at each end prepares a state, and propagation between the two states determines how the amplitude depends on this distance.
The disk amplitudes can be computed in the isolated model and also involve the surrounding fields for the interacting defect.
\\

\noindent
The isolated model contains $m_T$ sets of four periodic scalar fields and their fermion partners, with one four-dimensional torus of scalar values per set.
Counting the fields gives the current strength $k_R=2m_T$ and the left and right central charges $c_L=c_R=6m_T$.
A smooth disk with minimal flux prepares a definite state from the regular vacuum.
Its propagation energy and the change of each disk amplitude under rescaling together give
\begin{equation}
C_n^{\rm tor}=k_R\left[1-s_2s_3\frac{n-1}{n}\right].
\label{conclusion:directboundary}
\end{equation}
With one source, $s_2s_3=0$ and $C_n^{\rm tor}=k_R$ for every integer $n>1$.
With equal sources and three copies, $s_2s_3=1/4$ and $(n-1)/n=2/3$, so the coefficient falls by one sixth to $5k_R/6$.
For $m_T=N-1$, this gives the finite-$N$ formula of Ref.~\cite{Huang:2026gqx} directly from the prepared state, its normalization and its response to shrinking the cap, without assuming the extended equivariant prescription.
\\

\noindent
Symmetry charge restricts which states can reach a cap, but several energies can carry the same charge.
In Appendix~\ref{cap:alternative-endpoints}, an insertion at the center of a disk changes the decay rate along the cylinder while preserving its commuting charges.
To determine that rate in another theory, it suffices to identify a unitary sector preserved by the sources in which the reference energy can be calculated.
At that energy, we sum the products of preparation and reception amplitudes, and the magnitude of the sum must stay bounded above and away from zero.
Lower energies must give zero net weight and higher energies must remain negligible relative to the leading contribution as the cutoff is removed.
The remaining normalization of the ends must also cancel at logarithmic order between joined and independent copies.
The regular vacuum and minimal Cartan sources meet these conditions in the compact model.
Whether they hold for this derivation of the coupled prediction in Ref.~\cite{Huang:2026gqx} remains open.
\\

\noindent
In gravity, we can hold the sources fixed and compare the actions of different brane shapes.
For three balanced copies and zero scalar residue, the classical straight brane gives $C_3^{\rm wind}=C_3^{\rm str}=5N/3$.
Both labels describe the same solution, straight in the external directions and wrapped around the internal circle of Eq.~(\ref{p:embed}).
The brane can turn internally around the thermal circle without changing its boundary or relative wrapping class.
A sequence of these shapes approaches a normalized action $1/36$ below the straight value, and a bound on every oriented patch excludes any further decrease.
At finite periodic geodesic length, no smooth connected brane with the required regular singly wrapped end attains that bound.
Inserting it into the entropy formula gives $3N/2$, whose physical significance depends on the weight of configurations near the limit.
\\

\noindent
The finite deformation at three balanced copies rules out a global minimum for the straight brane at zero scalar residue.
At the straight shape itself, the first derivative vanishes, and all allowed bosonic second derivatives are nonnegative.
Directions with zero second derivative require higher-order tests.
Eight is the first balanced integer replica where a negative second derivative alone proves that arbitrarily small changes of shape lower the real action.
Real-time energy answers a different question because the lower-action sequence changes the angular charge $\mathcal J$.
At fixed charge and with the stated boundary, brane and flux conditions, $\Delta(E+\mathcal J)\geq0$ reduces to $\Delta E\geq0$.
At five copies, an exact one-charge cap loses $N/10$ in energy and gains $N/10$ in angular charge.
At balance, all smooth outer caps in the exact one-plane rotating family have $\Delta E>0$.
To connect an energy result to the entropy, we must also fix the physical charge, the Euclidean contour, and the total leading overlap and normalization of the endpoints.
\\

\noindent
For the simple Levi defect at three balanced copies, Ref.~\cite{Huang:2026gqx} predicts $5k_R/6=5(N-1)/3$.
The straight brane gives its term proportional to $N$, with a definite constant $-5/3$ left to test.
At one charge, supersymmetric localization gives the interacting coefficient $C_n^{\rm loc}=k_R$ when the sphere changes size with its cap shape fixed.
The entropy calculation shrinks the cap as the spatial resolution improves.
If the replica-subtracted cutoff error has no logarithm, agreement with the fixed-shape answer then requires the cap logarithm to cancel in the one-sheet subtraction.
A balanced test must also retain the orientation, sources, and preparation of the original defect.
Ref.~\cite{Huang:2026gqx} checked the vacuum energy through a trace around time, which does not specify the preparation and reception amplitudes of this spatial measurement.
\\

\noindent
A boundary test varies the angular cap width $\eta$ at fixed sphere radius and three balanced copies.
In the fixed round metric, the compact model has a curvature contribution $2k_R/3$ and a current contribution $-k_R/3$ to the coefficient of $\ln(1/\eta)$.
The interacting surface and the $N-1$ reference tori have the same curvature contribution at the same induced metric.
Dividing their amplitudes at each width cancels this contribution.
Eq.~(\ref{cap15:double}) extracts the excess slope $\mathcal D_3$ from the logarithm of that ratio at two widths.
Their separation on a logarithmic scale grows as the caps narrow, suppressing bounded offsets.
With uniform cutoff matching and zero replica-subtracted error slope, the interacting entropy coefficient is then $5k_R/6-\mathcal D_3/2$.
\\

\noindent
The open gravity question is whether a second stationary brane has the same sources and lower action at three balanced copies.
For radial shapes, the search starts at a smooth tip and integrates the classical equations toward the boundary.
With vanishing thermal winding, scalar residue, and boundary holonomies, regularity at each trial tip radius $r_*>r_H=2/3$ supplies the initial data in Appendix~\ref{std:sub1408}.
A trial succeeds only if the boundary source it produces matches the prescribed one.
Near the boundary, the slipping field $w$ is small, with quadratic excess action density $[r^3(w')^2-rw^2]/2$.
Writing $u=rw$ reduces the linearized equation $(r^3w')'+rw=0$ to $(r\partial_r)^2u=0$.
Since $r\partial_r$ differentiates with respect to $\ln(r/r_0)$, the asymptotic solution is $u=b_\infty+J\ln(r/r_0)$ for a reference radius $r_0>0$.
The slope $J(r_*)=\lim_{r\to\infty}r\partial_r[rw(r)]$ must vanish to exclude an unwanted scalar source. At the same time, the intercept $b_\infty$ is an allowed response that enters the boundary action.
At finite periodic geodesic length, Eq.~(\ref{intro:actionshift}) restricts any such smooth connected lower-action solution with the regular end to $-1/36<\delta\widehat I_3<0$.
A candidate within that interval would still require a stability test, nonzero contour weight, and overlap with the two cap states.
\\

\noindent
For the balanced $D_1$ defect at finite $N$, two comparisons can separate a genuine cap response from a cutoff effect.
In Eq.~(\ref{cap15:double}), we first remove the cutoff at two angular widths, $\eta$ and $\eta^q$, where $q>1$.
The rescaled source profile, couplings, and subtraction convention are fixed, and both theories use the same induced metric at each width.
In the physical replica, the cap shrinks with the resolution $\delta=\epsilon/R$, so Eq.~(\ref{cap22:normalized-matching-error}) compares the error on that path with three one-sheet errors.
For the round one-sheet cap, $B_1=0$, and the single logarithm in Eq.~(\ref{cap15:double}) gives the three-sheet slope $B_3^{D_1}=k_R/3+\mathcal D_3$.
The difference between the paths can add its own replica-subtracted logarithmic slope $e_3$.
When both slopes exist, Eq.~(\ref{cap22:normalized-matching-error}) gives
\begin{equation}
C_3^{\rm matched}
= k_R-\frac{k_R/3+\mathcal D_3+e_3}{2}
=\frac{5k_R}{6}-\frac{\mathcal D_3+e_3}{2}.
\label{conclusion:finite-rank-test}
\end{equation}
The factor $-1/2$ comes from the three-copy entropy normalization $1/(1-3)$.
In particular, a measured deficit $d=5k_R/6-C_3^{\rm matched}$ would determine $\mathcal D_3+e_3=2d$.
Even exact agreement, $d=0$, permits cancellation between the cap response and the cutoff error.
An independent bound giving $e_3=0$ would let the smooth-cap measurement determine the entropy coefficient on its own.
\\

\noindent
On the gravity side, the proposed finite-$N$ value differs from the classical straight-brane result by $5(N-1)/3-5N/3=-5/3$.
This test requires that the straight configuration contributes to the physical contour and that the relative remainder in Eq.~(\ref{discussion:prefactoridentity}) has zero logarithmic coefficient for one and three copies.
Then Eq.~(\ref{discussion:prefactorentropy}) assigns the correction to the factor multiplying the classical exponential, including fluctuations and the cap amplitudes.
If $\gamma_j^{\rm pref}$ denotes this factor's logarithmic coefficient for $j\in\{1,3\}$, the rank-independent part of $(3\gamma_1^{\rm pref}-\gamma_3^{\rm pref})/2$ must equal $-5/3$ for agreement.
Computing the two coefficients with a common regulator would test the quantum correction to the straight brane.
On the field-theory side, measuring the change as the caps shrink and controlling the cutoff error would determine whether the interacting defect has the predicted entropy coefficient.
\label{std:conclusionend}

\section*{Acknowledgments}

\noindent
The author thanks Kazuo Hosomichi and Xing Huang for their helpful discussions and Nan-Peng Ma for his encouragement.

\appendix
\numberwithin{equation}{section}
\renewcommand{\theHequation}{appendix.\Alph{section}.\arabic{equation}}

\section{Replica Geometry, Flux, and Winding Trials}\label{app:bulkgeometry}

\noindent
We start by joining the replica sheets and fixing the gauge for the background flux, so that two branes with the same outer sources can be compared.
A brane can reduce the action from its coupling to the applied rotation by winding in the opposite direction as it goes around the thermal circle.
At three balanced copies and zero scalar residue, a sequence of smooth shapes on the geodesic approaches a normalized real action $1/36$ below the straight value.
Each shape returns to the prescribed boundary, and none attains the limit.

\subsection{Replica Sewing and Probe Dynamics}

\noindent
A circuit around an endpoint of the cut changes the replica sheet. In contrast, a circuit in the plane normal to the defect measures the rotation prescribed there.
We use the same joined geometry with and without the defect and fix a flux potential that is regular where the thermal circle closes.
Continuing the probe action in Eq.~(\ref{geom:d3action}) to imaginary time fixes the sign of the flux coupling, and retaining the outer boundary term gives the finite-residue contribution in Eq.~(\ref{p:endpoint}).

\subsubsection{Replica Endpoint Disks}

\noindent
At a fixed time, the region whose entropy we seek is a ball, and the part of the defect inside it is a line segment.
The two ends of this segment explain why two small smooth caps enter the defect calculation.
In flat Euclidean coordinates $(t_E,x,x_\perp^1,x_\perp^2)$, the defect is the plane $\Sigma_{\rm def}=\{x_\perp^1=x_\perp^2=0\}$.
For a ball $A_R$ of radius $R>0$ at $t_E=0$, the segment and its two endpoints $P_\pm$ are given by
\begin{align}
A_R&=\{t_E=0:\ x^2+(x_\perp^1)^2+(x_\perp^2)^2\leq R^2\},\nonumber\\
A_R\cap\Sigma_{\rm def}&=[-R,R]_{t_E=0},\qquad
\partial A_R\cap\Sigma_{\rm def}=\{P_-,P_+\},\nonumber\\
P_\pm&=(0,\pm R,0,0).
\label{geom:cut-intersections}
\end{align}
Here $\partial A_R$ is the two-sphere bounding the ball and the two transverse coordinates carry labels $1,2$.
For $n>1$, crossing the cut through the interior of the ball changes the sheet label, but a small closed path detects that change only if it links the bounding sphere.
The sphere is therefore called the branch locus in the surrounding space, and its two intersection points $P_\pm$ are the branch locus seen by fields confined to the defect.
\\

\noindent
Each new copy contains both the fields in the surrounding space and the fields on the surface embedded in it.
At the cut, a field that leaves copy $j$ enters copy $j+1$.
For integer $n\geq1$, the sheet labels run over $j\in\{0,\ldots,n-1\}$, with the last copy joined back to the first, as in
\begin{align}
\Phi_4^{[j]}(0^+,\mathbf x)
&=\Phi_4^{[j+1]}(0^-,\mathbf x),\qquad |\mathbf x|\leq R,\nonumber\\
\varphi_2^{[j]}(0^+,x)
&=\varphi_2^{[j+1]}(0^-,x),\qquad -R\leq x\leq R.
\label{geom:common-replica-sewing}
\end{align}
Here $\Phi_4$ stands for all surrounding fields, $\varphi_2$ for all defect fields, and $\mathbf x=(x,x_\perp^1,x_\perp^2)\in\mathbb R^3$.
The symbols $0^+$ and $0^-$ label opposite sides of the time cut, with spin, gauge and R-symmetry data identified as prescribed.
A small loop around an interior point of the segment crosses the cut twice, advancing one sheet and then returning to its starting sheet.
A loop around an endpoint crosses once and ends on the next or previous sheet, depending on its orientation.
This is why smoothing the join on the defect requires two disks, one at each endpoint.
Both partition functions in $Z_{D,n}/Z_{0,n}$ use the same surrounding geometry, but only the numerator lets the surrounding fields interact with the defect.
\\

\noindent
We smooth the geometry inside a narrow tube around the entangling sphere.
Over a small patch $U\subset\partial A_R$, the tube has a transverse disk $D^2_{\perp,\eta}$ of size of order $\eta R$ at each point, with $\eta>0$ the dimensionless cap width.
At each intersection $P_\pm$, the defect meets the sphere at right angles, so the transverse disk there lies in the defect plane $(t_E,x)$.
A circuit in that plane goes around the replica endpoint and tests the joining of copies.
A circuit in the other plane, $(x_\perp^1,x_\perp^2)$, goes around the defect itself and tests the prescribed change of the fields, called Gukov--Witten monodromy.
The geometry and the background connection on the endpoint disk are part of the data in both theories.
In the compact model of Sec.~\ref{std:field}, the disk prepares a state of the surface fields alone.
For the interacting theory of Sec.~\ref{std:replica}, the same preparation integrates over the surrounding fields as well, unless a reduction to surface fields can be justified.

\subsubsection{Sign of Euclidean Flux Coupling}

\noindent
The sign of this real electric term follows directly from the real and imaginary parts of the continued potential.
We write its pullback as $P[C_4^{(E)}]=\mathcal C_{\rm R}+\mathrm{i}\mathcal C_{\rm I}$, where $\mathcal C_{\rm R}$ and $\mathcal C_{\rm I}$ are real four-forms on $\Sigma_E$, so that
\begin{equation}
-\mathrm{i}P[C_4^{(E)}]=\mathcal C_{\rm I}-\mathrm{i}\mathcal C_{\rm R},
\qquad
\operatorname{Re}[-\mathrm{i}P[C_4^{(E)}]]=\mathcal C_{\rm I}=-P[C_e].
\label{geom18:real-wz}
\end{equation}
The factor $-\mathrm{i}$ thus turns the imaginary part of the continued RR potential into a real contribution to the action.
For real $F$ and $\vartheta_0$, the axion term $\vartheta_0\mathcal F\wedge\mathcal F/2$ contributes only to the phase.
That phase remains relevant to the full Euclidean amplitude, while the bounds below compare the real actions.

\subsubsection{Thermal Regularity and Radial Field Equation}

\noindent
The identities $B-C=1/n$ and $H_i(r_H)=(1-t_i)^{-1}$ show that $B$ is the outer root and that $H(r_H)=1/B$.
The period follows from the radial and thermal entries of Eq.~(\ref{sp:metric}).
With $H_H=H(r_H)$, $f'_H=f'(r_H)=2/(n\sqrt B)$, and $\rho=2H_H^{1/4}\sqrt{(r-r_H)/f'_H}$, the metric near $r=r_H$ becomes
\[
\dd s^2_{r,\tau}
=[1+O(\rho^2)]\,\dd\rho^2+
\rho^2\left[\frac{(f'_H)^2}{4H_H}+O(\rho^2)\right]\dd\tau^2 .
\]
The factor $(f'_H)^2/(4H_H)=1/n^2$ turns the leading metric into the flat polar metric with radius $\rho$ and angle $\tau/n$.
A circle a small distance $\rho$ from a smooth center must have circumference $2\pi\rho$ to leading order, which fixes the period of $\tau$ to $2\pi n$.
The same smooth gauge gives $A_i(r_H)=0$ where the time circle closes and $A_i\to t_i$ at large radius.
A unit charge taken around the full outer circle therefore accumulates the angle $2\pi n t_i$.
For three balanced copies, $t_i=1/3$, so this angle is one complete turn even though the connection vanishes at the center.
\\

\noindent
To check the stationarity of the profile in Eq.~(\ref{p:embed}), we start from the radial density in Eq.~(\ref{p:lag}) and then let the other bosonic directions vary.
With $\mathcal P_y=U_y+fr^2y'^2$ and $\mathcal Q_y=1+hy^2$, the radial Euler--Lagrange equation reads
\begin{align}
0&=\frac{\dd}{\dd r}\Pi_y-\frac{\partial\mathcal L}{\partial y},
\qquad
\Pi_y=fr^3y'\sqrt{\frac{\mathcal Q_y}{\mathcal P_y}}+Ay,
\nonumber\\
\frac{\partial\mathcal L}{\partial y}
&=ry\left(\sqrt{\frac{\mathcal Q_y}{\mathcal P_y}}
+h\sqrt{\frac{\mathcal P_y}{\mathcal Q_y}}\right)+Ay'.
\label{geom:radial-eom}
\end{align}
On $y=\kappa/r$, the two radicands coincide, and $A-r^2f=r^2-B$ gives
\begin{equation}
\Pi_y=\kappa\left(r-\frac Br\right),\qquad
\frac{\partial\mathcal L}{\partial y}
=\kappa\left(1+\frac B{r^2}\right)=\frac{\dd\Pi_y}{\dd r}.
\label{geom:straight-eom}
\end{equation}
Stationarity requires both the interior equation and the endpoint condition $[\Pi_y\delta y]_{r_H}^{\Lambda}=0$.
The outer variation vanishes at a fixed edge, and $\Pi_y(r_H)=0$ handles the inner end for a regular profile.
When the outer edge is taken to infinity, fixing the source is enough because $\Pi_y\delta y=\kappa\,\delta(ry)+o(1)$ and $\delta(ry)\to0$.
A constant shift $\psi \to \psi+\xi_1$ leaves the action unchanged, giving a conserved angular current.
Its radial component vanishes on the winding brane, and every other component is constant along its own coordinate, so the angular equation holds.
Each complex plane $Z_2,Z_3$ supplies two real normal displacements.
A half-turn reverses a displacement through the origin of either plane and leaves the action unchanged, ruling out a linear term.
At $\kappa>0$ the radial and angular equations cover the two other normal directions.
At $\kappa=0$ the same half-turn test applies in regular Cartesian coordinates on the external axis.
For the gauge field, transposition sends $F$ to $-F$ inside the DBI determinant without changing its value, so its derivative vanishes at $F=0$.
The other flux coupling is quadratic, and tangent displacements only relabel points.
Thus, Eq.~(\ref{p:embed}) solves all the bosonic equations at fixed sources.

\subsubsection{Gauge Choice for Flux at Brane Boundaries}\label{std:sub354}

\noindent
Evaluating the flux contribution requires a gauge potential that is regular where a circle closes in the interior and is compared consistently at the outer boundary.
The geometry is the ten-dimensional uplift of the STU solution used for the holographic dSRE in Ref.~\cite{Huang:2026gqx}.
On the slice $\mu_1=1$, the brane wraps the internal angle $\xi=\xi_1$, and $U_y=1+y^2$ measures its distance from the geodesic.
The six-dimensional metric available to the brane on this slice is
\begin{align}
\dd s_6^2&=H^{-1/2}(f\,\dd\tau^2+\dd\xi^2)
+H^{1/2}\big(\dd r^2/f+r^2\dd s_{\mathbb H^3}^2\big),
\nonumber\\
\dd s_{\mathbb H^3}^2&=\dd y^2/U_y+U_y\,\dd v^2+y^2\dd\psi^2 .
\label{sp:metric}
\end{align}
On this slice we denote the real electric potential $C_e$ by $C_4$ and reserve $C_4^{(E)}$ for the full complex potential.
The warp factors follow from $X_1=H^{1/3}$ and $H_1=1$.
A radial step also changes $y$, so its metric coefficient is $H^{1/2}(f^{-1}+r^2y'^2/U_y)$.
A step in $\xi$ also turns $\psi$ by the opposite angle and gives $H^{-1/2}(1+h y^2)$.
Together with the $\tau$ and $v$ entries, these give the volume in Eq.~(\ref{p:lag}).
\\

\noindent
For $\psi=\varphi_0-\xi$, the four tangents $(\tau,v,r,\xi)$ are perpendicular, so their squared lengths multiply to give the determinant.
The outside powers of $H$ cancel, leaving $r^2(U_y+fr^2y'^2)(1+h y^2)$.
The slice also selects the flux along $\dd r\wedge\dd\tau\wedge\dd v\wedge y\,\dd y\wedge\dd\psi$, with coefficient $2r^3(H_2+H_3)=4r^3+2Qr$ in our orientation.
This fixes $A'=4r^3+2Qr$, and regularity at the closing thermal circle fixes $A(r_H)=0$.
The factor $y\,\dd y\wedge\dd\psi$ is ordinary plane area, regular even at $y=0$.
On the brane $\dd\psi=-\dd\xi$ and $\dd y=y'\dd r$, giving $P[C_4]=-Ayy'\,\dd\tau\,\dd v\,\dd r\,\dd\xi$.
The Euclidean kinetic term is real on the slice, including for imaginary electric chemical potentials.
\\

\noindent
At $n=1$, $r\sinh\chi$ is the radius in the two transverse embedding coordinates of Euclidean $\mathrm{AdS}_5$.
In its $\mathrm{AdS}_3\times S^1$ slicing, this radius is $\sinh u_0$.
Eq.~(\ref{p:embed}) then reproduces the unbranched surface-operator embedding described in Ref.~\cite{Drukker:2008wr}.
The two transverse complex coordinates inside $S^5$ transform under independent rotations.
Invariance forbids a linear force at their common origin even at unequal $q_2,q_3$.
The pullbacks of $B_2,C_2$ vanish and the axiodilaton is constant, so zero worldvolume field strength solves its field equation.
Flat worldvolume holonomies are held fixed.
For finite $n$ in the stated charge range, the exterior has $f>0$, $H>0$ and $r_H>0$.
Near its smooth bolt, $r-r_H$ is proportional to squared polar proper distance.
\\

\noindent
The set where the thermal circle shrinks is called the bolt.
Near it, $\rho$ measures proper distance, $\theta=\tau/n$ is a polar angle of period $2\pi$, and $r-r_H=O(\rho^2)$.
An angle alone is undefined at the center of a disk.
In local coordinates $X=\rho\cos\theta$ and $Y=\rho\sin\theta$, the combination $\rho^2\dd\theta=X\dd Y-Y\dd X$ is smooth there.
This is why the factor $r^2-r_H^2$ makes $(r^2-r_H^2)\dd\tau$ regular at the bolt.
The expansion $y=\kappa/r_H+O(r-r_H)$ then extends the brane across the center with no extra phase around the thermal circle.

\subsubsection{Endpoint Subtractions and Finite Scalar Residue}

\noindent
The square completion of the radial bound in Sec.~\ref{std:sub335} follows from
\begin{align}
&(U_y+fr^2y'^2)(1+h y^2)\nonumber\\
&\quad=(U_y-fr y y')^2+fU_y(ry'+y)^2 .
\end{align}
At $ry'=-y$, the last square vanishes and $U_y-fr y y'=U_y+fy^2>0$, which fixes the sign when we take the square root.
The winding solution then has radial action density $r+\kappa^2r_H^2/r^3$ in this gauge.
Writing the Wess--Zumino density as $Ayy'=(Ay^2)'/2-A'y^2/2$ moves part of the action to the endpoints.
For fixed $\kappa\ne0$, the large-radius estimates $A\sim r^4$ and $y^2=\kappa^2/r^2$ give $Ay^2\sim\kappa^2 r^2$.
Discarding the outer endpoint would therefore discard a term that grows with the cutoff.
Both evaluations then give Eq.~(\ref{p:endpoint}).
A cutoff shift of $O(1/\Lambda)$ changes the full difference in Eq.~(\ref{p:endpoint}) by only $o(1)$.
A regular change of the RR potential can also make the one-sheet action independent of $\kappa$.
We shift the potential by an exact form whose primitive is proportional to $(r^2-r_H^2)y^2\,\dd\tau\wedge\dd v\wedge\dd\psi/2$, choosing the sign to subtract $[(r^2-r_H^2)y^2]'/2$ from the density.
The factors $y^2$ and $r^2-r_H^2$ make this primitive smooth where the azimuthal and thermal circles, respectively, shrink.
Its outer-boundary contribution is proportional to $n$ at fixed $\kappa$, and the density on the winding solution reduces to $r$.
Local functionals of the fixed neutral residue, intrinsic cylinder data, and flat R connections make the same contribution per sheet.
An extra coupling to a normalizable bulk field or an explicit point insertion prescribes additional data.
The boundary variational principle and the regular RR potential also enter absolute probe actions~\cite{Drukker:2008wr,Jiang:2024wzs}.

\subsection{Geodesic Bounds and Smooth Winding Trials}

\noindent
We construct the upper bound in Eq.~(\ref{cont:bounds}) from branes that stay on the external geodesic but can turn in either of the two charged internal planes.
The trials close smoothly in the interior and return to the prescribed outer boundary before the cutoff is removed.
At three balanced copies and zero scalar residue, their limiting action meets the lower bound, even though no smooth brane on the geodesic with the specified regular end attains it.

\subsubsection{Nonlinear Bound for Internal Maps on Hyperbolic Geodesic}\label{std:sub439}

\noindent
We first hold the brane on the external hyperbolic geodesic at $\kappa=0$, while allowing it to move in either of the two charged internal planes.
A singly wrapped brane of this type is a normal graph when every reference point $(\tau,r,v,\xi_1)$ has just one transverse displacement above it.
The two complex displacement fields can each depend on all four coordinates.
A graph can bend, but it cannot fold back and put two different points over the same reference point.
This distinction matters when we extend the bound to folded shapes using local tangent planes.
Both comparisons fix the regulated boundary and the flat worldvolume holonomies.
We write $z^2=\mu_2^2+\mu_3^2$, $U=\mu_1^2=1-z^2$, $p_i=\mu_i^2/z^2$, $S=\sum_{i=2,3}p_i/H_i$, and $D=U+z^2S$.
We first take $0<z<1$.
\\

\noindent
The real Wess--Zumino action on this axis is fixed by the boundary.
To see this without choosing an internal four-form gauge, we continue the Lorentzian five-form of the STU uplift~\cite{Suh:2021ifj}.
Here, the symbol $G_5$ labels the electric part of the Lorentzian five-form, and each term contains the hyperbolic three-volume.
A brane on the geodesic has only one hyperbolic tangent direction, even as its internal map varies from one shape to another.
The three-volume therefore vanishes on the entire five-dimensional region swept out between the two shapes.
Under $t=-\mathrm{i}\tau$, $G_5$ is imaginary because the Lorentzian volume and $*_5\dd X_i$ contain $\dd t$, and the remaining electric terms have $X_i^{-2}*_5F^i=2\mathrm{i}q_i\omega_3$ with real continued angular connections.
Here $\omega_3$ denotes the hyperbolic volume form.
The continued ten-dimensional Lorentzian Hodge star supplies another factor $\pm\mathrm{i}$ relative to the real Euclidean star, so the dual (magnetic) five-form is real.
In the Euclidean brane action, its integral is multiplied by $-\mathrm{i}T_3$ and changes only the phase, including any quantized flux picked up by changing the interpolation.
For zero worldvolume flux we may therefore compare real actions on the geodesic simply by comparing DBI volumes.
\\

\noindent
The charged angular squares in the Euclidean metric are nonnegative.
The amplitude part satisfies $\sum_{i=2,3} H_i(\dd\mu_i)^2\ge(\dd z)^2/S$ as an inequality of quadratic forms, by weighted Cauchy--Schwarz.
Including $(\dd\mu_1)^2$ gives a lower metric
\begin{align}
\widehat g={}&f\sqrt{D/H}\,\dd\tau^2
+\sqrt{HD}\left(\dd r^2/f+x\,\dd v^2\right)\nonumber\\
&+\frac{1}{\sqrt{HD}}\left(U\,\dd\xi_1^2+
\frac{D}{US}\,\dd z^2\right),\qquad x=r^2 .
\end{align}
On a graph, the determinant lemma gives
\begin{equation}
{\cal L}_{\rm DBI}\ge r\sqrt{D\left[U+
\frac{f}{HS}(\partial_r z)^2\right]} .
\end{equation}
All terms from the other derivatives of $z$ in that determinant are nonnegative.
\\

\noindent
On a graph, the lower metric is a diagonal matrix $G$ plus one square $a\,uu^T$, where $u$ is the gradient of the total displacement $z$.
The determinant identity $\det(G+a\,uu^T)=\det G\,[1+a\,u^TG^{-1}u]$ expresses the volume change directly in terms of this gradient.
In the coordinate order $(\tau,r,v,\xi_1)$ the four contributions are
\begin{align}
G&=\operatorname{diag}\left(f\sqrt{D/H},\frac{\sqrt{HD}}f,
x\sqrt{HD},\frac{U}{\sqrt{HD}}\right),
\qquad \det G=xDU,\nonumber\\
\det\widehat g
&=xD\left[U+\frac{(\partial_\tau z)^2}{fS}
+\frac{f(\partial_r z)^2}{HS}
+\frac{(\partial_v z)^2}{HxS}
+\frac{D(\partial_{\xi_1}z)^2}{US}\right].
\label{axis:determinant12}
\end{align}
Here $a=D/(\sqrt{HD}\,US)$, and all diagonal entries of $G^{-1}$ are positive where $f>0$ and $0<z<1$.
Dropping the angular and geodesic derivative squares therefore gives a lower bound even when those derivatives are large.
At the axes and the bolt, Cartesian coordinates give the same comparison without the polar coordinate singularity.
\\

\noindent
We set $k_0=\max(B,1/2)$ and use the positive part $K=(x-k_0)_+$, which is zero below $k_0$ and equals $x-k_0$ above it.
With $Q=q_2+q_3$ and $P=q_2q_3$, the comparison we need for $x\ge k_0$ is
\begin{equation}
\frac{xf}{H}-K^2=(2k_0-1)x+x(1-H^{-1})-k_0^2\ge0 .
\end{equation}
At $x=k_0$, the difference is $k_0 f(k_0)/H(k_0)\ge0$.
Its derivative is nonnegative because
\begin{equation}
\frac{\dd}{\dd x}\big[x(1-H^{-1})\big]
=\frac{(Q^2-P)x^2+2QPx+P^2}{(x^2+Qx+P)^2}\ge0 .
\end{equation}
The reason for bounding $K^2$ is that it determines how much charged displacement can enter a four-form while its integral still gives a lower bound on volume.
We use the closed four-form
\begin{equation}
\Omega_0=\dd\tau\wedge\dd v\wedge
\dd\!\left[\frac K2\,U\,\dd\xi_1\right],
\end{equation}
with the brane orientation chosen so its pullback on the straight exterior is positive.
Its squared comass for $\widehat g$ at $x>k_0$ is
\begin{equation}
\frac{1}{D}\left[U+\frac{K^2HS}{xf}\,z^2\right]\le1 .
\end{equation}
The estimate follows by inserting $K^2H/(xf)\leq1$ into the numerator and using $U+Sz^2=D$.
For $x<k_0$, the form vanishes.
At a shrinking internal circle, $U\dd\xi_1=\mu_1^2\dd\xi_1$ is regular in Cartesian coordinates, and the original metric and $\Omega_0$ also extend across $z=0$.
At the bolt, $K$ vanishes at least linearly in $r-r_H$, so the primitive is regular where the thermal circle closes.
The primitive also vanishes at $x=k_0$, so splitting the integral there creates no boundary contribution.
Every surface with the prescribed boundary gives the same integral of $\Omega_0$ as the straight brane, namely $\int_{\sqrt{k_0}}^\Lambda r\,\dd r$ per unit coordinate volume.
The straight brane's actual DBI volume starts at $\sqrt B$, so subtracting it leaves
\begin{equation}
\operatorname{Re}\Delta{\cal I}\ge\frac{B-k_0}{2}.
\label{sm:axisbound}
\end{equation}
The bound holds for normal graphs with the prescribed boundary and for homologous axis embeddings with that same regulated boundary.
To test whether it can be reached at screened boundary holonomy, it suffices to construct singly wrapped graphs whose actions approach it.

\subsubsection{Global Radial Bound with Arbitrary Charge Splitting and Internal Orientation}\label{std:sub484}

\noindent
We next let the brane slip away from the first internal plane as it moves outwards from the horizon.
Both internal amplitudes and their phases may vary with $r$. At the same time, the shape is independent of Euclidean time, the wrapped angle, and position along the geodesic.
The external embedding lies on the geodesic, the scalar residue and worldvolume field strength vanish, and the brane wraps $\xi_1$.
We set $x=r^2$, $u_i=(1-1/n)s_i$ for $i=2,3$, and
\begin{equation}
B=(1-u_2)(1-u_3)=r_H^2,\qquad C=u_2u_3 .
\end{equation}
Then $u_2+u_3=1-1/n$, $q_i=u_i(1-u_j)$ for $j\ne i$, and $f=(x-B)(x-C)/x$.
We write $H_i=1+q_i/x$, $H=H_2H_3$.
In the horizon-regular gauge of Sec.~\ref{std:geometry}, $A_{i\tau}=A_i=H_i^{-1}(r)-H_i^{-1}(r_H)=u_i(x-B)/(x+q_i)$.
This sign is the one used in the covariant thermal derivative $D_\tau=\partial_\tau+\mathrm{i}A_i$ acting on $Z_i$.
For a slip in plane $i$, we define
\begin{align}
d_i&={u_i(1-u_i),}\nonumber\\
k_i&=(B+d_i+{q_j})/2=(1-u_i^2)/2,\nonumber\\
g_i&=f/H_j=\frac{(x-B)(x-C)}{x+{q_j}},\nonumber\\
c_i&=1-\frac{1}{H_i}-\frac{H_i A_{i\tau}^2}{f}=\frac{u_i/n}{x-C}.
\label{sl:generalcoeffs}
\end{align}
\\

\noindent
The connection term in $c_i$ contains $A_{i\tau}^2/f$, with both numerator and denominator zero at the horizon.
We can take this limit without dividing by zero by first combining the terms at $x>B$.
Substituting $H_i=(x+q_i)/x$ and $A_{i\tau}=u_i(x-B)/(x+q_i)$ gives
\begin{align}
c_i
&=\frac{q_i(x-C)-u_i^2(x-B)}{(x+q_i)(x-C)},\nonumber\\
q_i(x-C)-u_i^2(x-B)
&=u_i(1-u_i-u_j)(x+q_i)
=\frac{u_i}{n}(x+q_i).
\end{align}
Since $B-C=1/n$ and $x\ge B$, the simplified expression gives $c_i(B)=u_i$ and $0\le c_i(x)\le u_i<1$ at finite $n$.
In particular, the horizon has a regular coefficient despite the apparent $0/0$ in $A_{i\tau}^2/f$.
Outside the horizon, $g_i>0$, so radial gradients carry a positive cost in the second factor of the single-plane DBI density,
\begin{equation}
{\cal L}_i=r\sqrt{(1-c_iw^2)(1-w^2+g_iw'^2)} .
\label{l:nonlin}
\end{equation}
In particular,
\begin{equation}
xg_i(1-c_i)=\frac{x(x-B)(x-d_i)}{x+{q_j}}.
\label{sl:singlecomass}
\end{equation}
\\

\noindent
The total displacement into the charged planes is $z=|\boldsymbol w|$, with radial amplitudes $\mu_i=w_i(r)$ and remaining radius $\mu_1=\sqrt U$, where $U=1-z^2$.
At $z>0$, the fractions $p_i=w_i^2/z^2$ sum to one and specify how the two planes share the displacement.
The fractions enter $D=U+z^2 S$ through the weighted mean $S=\sum_{i=2,3}p_i/H_i$, giving the uplift factor $\Delta=H^{1/3}D$.
The estimates below extend through zeros of $z$ by continuity or hold almost everywhere when derivatives are involved.
The four-form part of the action stays fixed as the brane slips with its outer boundary held fixed.
Indeed, any electric five-form term containing a geodesic leg also contains the hyperbolic volume form, which vanishes on a single geodesic.
The ten-dimensional dual terms have no geodesic leg at all, and varying the internal phases leaves this argument intact because their Kaluza--Klein connections point only along time.
\\

\noindent
For constant internal phases, the induced determinant gives exactly
\begin{align}
\frac{L^2}{r^2}
&=\left(1-\sum_{i=2,3} c_iw_i^2\right)
\left(U+\frac{f}{HD}\mathcal A\right),\nonumber\\
\mathcal A
&=U\sum_{i=2,3} H_iw_i'^2+(\boldsymbol w\cdot\boldsymbol w')^2.
\label{sl:twoplane}
\end{align}
A phase $\xi_i=\varphi_i(r)$ can also turn as the radius changes.
After removing the part of the radial tangent parallel to the time tangent, we put $h_i=H_iw_i^2$ and find that the phase gradients add to the radial metric an amount
\begin{equation}
\frac{1}{\sqrt{HD}}\left[
\sum_{i=2,3} h_i\varphi_i'^2
-\frac{(\sum_{i=2,3} h_i A_{i\tau}\varphi_i')^2}
{fD+\sum_{i=2,3} h_i A_{i\tau}^2}\right]\geq0 .
\end{equation}
The subtracted square is bounded by the weighted Cauchy--Schwarz inequality, so a radial phase turn cannot lower the area.
The four-form contribution is still fixed.
Applying the same inequality to the radial amplitudes gives $U\sum_{i=2,3}H_iw_i'^2+(\boldsymbol w\cdot\boldsymbol w')^2 \geq Dz'^2/S$, a bound in terms of the total displacement alone.
\\

\noindent
The amplitude estimate can be derived without fixing the direction of $\boldsymbol w$.
At $z>0$, differentiation of $z^2=\sum_{i=2,3}w_i^2$ and weighted Cauchy--Schwarz yield
\begin{equation}
(zz')^2=\left(\sum_{i=2,3}w_iw_i'\right)^2
\le\left(\sum_{i=2,3}\frac{w_i^2}{H_i}\right)
\left(\sum_{i=2,3}H_iw_i'^2\right)
=z^2S\sum_{i=2,3}H_iw_i'^2 .
\end{equation}
Since $\boldsymbol w\cdot\boldsymbol w'=zz'$, the second contribution to $\mathcal A$ is exactly $z^2z'^2$.
The first is at least $Uz'^2/S$, so together they give $\mathcal A\ge (U/S+z^2)z'^2=(D/S)z'^2$.
A change of orientation at fixed $z$ can increase the radial cost even though it leaves the right side unchanged.
Thus, we obtain $L\geq r\sqrt{(1-c_{\rm eff} z^2)(1-z^2+g_{\rm eff} z'^2)}$ with $g_{\rm eff}=f/(HS)$ and $c_{\rm eff}=\sum_{i=2,3} p_i c_i$.
In particular, we get
\begin{equation}
g_{\rm eff}(1-c_{\rm eff})
=\sum_{i=2,3}\frac{p_i/H_i}{S}\,g_i(1-c_i).
\label{sl:angularaverage}
\end{equation}
\\

\noindent
The weights $p_i/(H_iS)$ sum to one and are nonnegative.
Thus, the average in Eq.~(\ref{sl:angularaverage}) is at least its smaller single-plane value.
A bound shared by both planes survives any redistribution of the displacement between them, including one that changes with radius.
\\

\noindent
We set $k=\max(B,k_2,k_3)$.
For each plane, if $B\geq k_i$, Eq.~(\ref{sl:singlecomass}) {is at least $(x-B)^2$ for $x\geq B$}, since their difference is $(x-B)[(B-d_i-{q_j})x+B {q_j}]/(x+{q_j})$.
{If $k_i>B$, we instead compare Eq.~(\ref{sl:singlecomass}) with $(x-k_i)^2$ on $x\geq k_i$.}
The cubic terms cancel in the numerator, and $2k_i=B+d_i+q_j$ cancels the quadratic coefficient as well.
The numerator is therefore a straight line in $x$,
\begin{equation}
D_i(x)=x(x-B)(x-d_i)-(x+{q_j})(x-k_i)^2.
\end{equation}
At the left endpoint, $D_i(k_i)=k_i(k_i-B)(k_i-d_i)>0$ because $k_i-d_i=(1-u_i)^2/2$.
Its slope $(k_i-B)(k_i-d_i)+{q_j} k_i$ is also positive, so the inequality holds along the entire interval.
Taking the larger cutoff $k$ works for both planes and gives $K^2\leq r^2g_{\rm eff}(1-c_{\rm eff})$ for $K=x-k$ and $x\geq k$.
The scalar-product bound for $(\sqrt{1-z^2},\sqrt{g_{\rm eff}}\,z')$ and $(\sqrt{1-z^2},-Kz/[r\sqrt{g_{\rm eff}}])$ then yields $L\geq r-(Kz^2)'/2$.
On $B\leq x<k$, positivity gives $L\geq0$.
For source-free compact variations, the total derivative integrates to zero because $K$ vanishes at $x=k$ and the displacement vanishes at the outer end.
A $\boldsymbol w\sim\boldsymbol B_0/r$ tail uses the same ultraviolet cost, $|\boldsymbol B_0|^2/2$, as a logarithmically slow compact cutoff.
\\

\noindent
If $k=B$, the straight brane attains the bound.
For $k>B$, we use a single plane with $k_i=k$ and let its displacement approach $w_i=1$ up to $R_0$, followed by a tail $w_i=R_0/r$.
At each fixed $R_0$, smooth profiles with $|w_i|<1$ approach the area of this shape.
In the tail, $g_i=x-(B+C+{q_j})+O(x^{-1})$ and $c_i=(d_i-C)/x+O(x^{-2})$ give an area difference of $-(B+d_i+{q_j})/4+O(R_0^{-2})$.
The inner region saves $(R_0^2-B)/2$, while gradually returning the tail to the fixed boundary costs $R_0^2/2$ in the compact-data closure.
The terms of order $R_0^2$ cancel before we take $R_0\to\infty$, leaving the sharp bound
\begin{align}
\inf_{\Sigma\in\mathcal A_{\rm rad}}\delta I_{\rm rad}[\Sigma]
&=\frac{B-\max(B,k_2,k_3)}{2}\nonumber\\
&=\min\!\left(0,\,
\min_{\substack{i,j\in\{2,3\}\\i\ne j}}\frac{(1-u_i)(1/n-u_j)}{4}\right).
\label{sl:generalinf}
\end{align}
Here $\mathcal A_{\rm rad}$ allows static radial profiles in both charged planes, including radial phase changes, with the common fixed-source completion at the cutoff.
The result is per unit tension and per unit volume of the three integrated worldvolume directions.
The factor $1-u_i$ is positive at finite $n$, so the sign of the candidate from plane $i$ is decided by $1/n-u_j$.
Since $u_j=(1-1/n)s_j$, this candidate beats the straight brane precisely when $n>1+1/s_j$ for $s_j>0$.
Allowing either plane picks the larger of $s_2,s_3$ and places the threshold at $1+1/\max(s_2,s_3)$.
If $k>B$, a smooth profile that keeps its internal circle open still pays a positive area cost in the shell $B<x<k$, and its action stays strictly above the infimum.
\\

\noindent
Far from the horizon, the scalar displacement has the mass $m^2=-1$ in unit-radius $\mathrm{AdS}_3$.
This is the Breitenlohner--Freedman (BF) bound, the lowest mass squared compatible with linear stability there.
At that mass, the two independent leading radial behaviors are $r^{-1}\ln r$ and $r^{-1}$.
Fixing the source to zero removes the logarithmic term but leaves a response $B_0$ that can vary, so $w=B_0/r+o(r^{-1})$, with $r\,[w-B_0/r]\to0$ as $r\to\infty$.
To compare this tail with a shape that rejoins the reference at a finite radius, we must account for the cost of returning the response to zero.
That cost adds $+B_0^2/2$ to the difference computed by integrating Eq.~(\ref{l:nonlin}) on the tail alone.
We introduce $u=rw$ and the logarithmic coordinate $\ell=\ln r$, retaining $x=r^2$ for the squared radius elsewhere.
For a distant taper beginning at $\ell=\ell_0$ with logarithmic width $L_\ell>0$, the integration interval is $[\ell_0,\ell_0+L_\ell]$, and the quadratic action difference is
\begin{equation}
\tfrac12\int_{\ell_0}^{\ell_0+L_\ell}\big[(\partial_\ell u)^2-2u\partial_\ell u\big]\,\dd\ell
=\tfrac12 B_0^2+\tfrac12\int_{\ell_0}^{\ell_0+L_\ell}(\partial_\ell u)^2\,\dd\ell .
\label{sl:taper}
\end{equation}
\\

\noindent
Returning to the reference takes $u$ from $B_0$ to zero, so the integral of $-\partial_\ell(u^2)/2$ is always $+B_0^2/2$.
A linear return over length $L_\ell$ has slope $-B_0/L_\ell$ and integrated squared slope $B_0^2/L_\ell$, which vanishes in the long-interval limit.
A smooth approximation gives the same limit.
At fixed $B_0$, moving the start of the taper outwards suppresses the asymptotic corrections, leaving just the endpoint cost $+B_0^2/2$ in the comparison with compactly supported profiles.
\\

\noindent
The asymptotic quadratic density follows directly from $g=r^2+O(1)$ and $c=O(r^{-2})$ in Eq.~(\ref{l:nonlin}).
With $w=u/r$, we have $w'=(\partial_\ell u-u)/r^2$, and hence
\begin{equation}
(\mathcal L-r)\,\dd r
=\frac12\big[(\partial_\ell u-u)^2-u^2\big]\,\dd\ell
+O(\exp(-2\ell))\,\dd\ell.
\end{equation}
For fixed response $B_0$ and fixed smooth taper shape, moving the start of the taper outwards makes the integral of the subleading terms vanish.
We complete this cutoff procedure separately for every trial radius $R_0$, and only then send $R_0$ to infinity.
The order matters because $B_0$ grows in proportion to $R_0$ in the sequence, whereas the error estimate was obtained with $B_0$ fixed.
\\

\noindent
The endpoint cost also follows by varying a tail while holding its logarithmic source at zero and allowing its response $B_0$ to change.
For a differentiable expansion, $u=rw\to B_0$ and $\partial_\ell u\to0$ imply $r^2w'=\partial_\ell u-u=-B_0+o(1)$.
From Eq.~(\ref{l:nonlin}), the momentum is $\Pi_w=r g_iw'\sqrt{(1-c_iw^2)/(1-w^2+g_iw'^2)}$.
The square root tends to one and $g_i=r^2+O(1)$, so $\Pi_w=-B_0r+o(r)$.
A response variation $\delta w=\delta B_0/r+o(r^{-1})$ then leaves a boundary variation $-B_0\delta B_0+o(1)$, exactly canceled by varying $B_0^2/2$.
This calculation uses the derivative falloff, whereas the gradual return in Eq.~(\ref{sl:taper}) still defines the endpoint cost if only the integrated action is controlled.
For a radial graph reaching the horizon with constant response coefficient, the action at fixed source is thus
\begin{equation}
\Delta\mathcal I_{\rm fixed\ source}
=\lim_{\Lambda\to\infty}
\int_{r_H}^{\Lambda}(\mathcal L-r)\,\dd r
+\frac12 B_0^2 .
\end{equation}
A different finite term depending on $B_0$ would change this boundary variational problem unless the corresponding boundary condition were also changed.

\subsubsection{Finite-Amplitude Fourth-Replica Example}
\noindent
The fourth replica gives an example in which a finite, explicitly specified deformation already tests the bound.
At balanced charges, Eq.~(\ref{sl:generalcoeffs}) gives $B=25/64$, $C=9/64$ and $d=e=15/64$.
We choose $R_0=2$, $\delta=1/200$ and $m=\sqrt{1-\delta^2}$, so the internal direction cosine $\mu_1$ never falls below $1/200$.
The trial has constant displacement $w=m$ up to $R_0$, falls as $mR_0/r$ beyond it, and returns to the prescribed boundary through the distant ultraviolet taper derived above.
On the inner interval, the density obeys $L\le r\delta$.
On the outer interval, the arithmetic--geometric mean inequality applied to the two factors in Eq.~(\ref{l:nonlin}) bounds its difference from $r$ by $-m^2R_0^2[c+1-g/x]/(2r)$.
Including the ultraviolet term gives
\begin{align}
\Delta{\cal I}&\le -(R_0^2-B)(1-\delta)/2
+ m^2R_0^2(1/2-J/4),\nonumber\\
J&=\int_{4}^\infty (c+1-g/x)\,\dd x/x\nonumber\\
&=\tfrac{64}{15}\ln(271/256)-\tfrac23\ln(247/256)-\tfrac{15}{256}.
\end{align}
The sign is decisive here because the straight brane has zero action difference by definition.
The right side is less than $-1/300$, leaving room to smooth the trial while keeping its action negative.
We can check the sign without rounding by using $y=(t-1)/(t+1)$ for $t>1$ and enclosing each logarithm between rational bounds after $M$ terms,
\begin{align}
S_M(y)&=2\sum_{j=0}^{M-1}\frac{y^{2j+1}}{2j+1},\nonumber\\
0&<\ln t-S_M(y)<\frac{2y^{2M+1}}{(2M+1)(1-y^2)} .
\label{an14:log}
\end{align}
For the two logarithms above, we use $M=1$ with $t=271/256$ and $256/247$.
The negative margin allows both the distant return and the corner at $R_0$ to be smoothed with an action change smaller than that margin.
The resulting trial lowers the action at finite $R_0$ even though its internal circle remains open at every radius.

\subsubsection{Thermal Winding and Sharpness of Axis Bound}\label{std:sub579}

\noindent
A full circuit in the replica geometry lasts $2\pi n$, so a phase that turns $m$ times has angular frequency $\omega=m/n$, with $m$ any integer.
On an outer radial interval we place the displacement in one charged plane, $Z_i=w(r)\exp(\mathrm{i}\omega\tau)$, with $Z_j=0$ and wrapped radius $\mu_1=\sqrt{1-w^2}$.
The winding changes only the angular part of the radial density in Eq.~(\ref{l:nonlin}), replacing $c$ by
\begin{equation}
c_m=1-H_i^{-1}-H_i(A_i+\omega)^2/f .
\end{equation}
The covariant thermal derivative in charged plane $i\in\{2,3\}$ is $D_\tau Z_i=(\partial_\tau+\mathrm{i}A_i)Z_i$.
For radial $w$ and real $\omega=m/n$ with $m\in\mathbb Z$, its action and squared complex magnitude are
\begin{equation}
D_\tau Z_i=\mathrm{i}(A_i+\omega)Z_i,
\qquad
|D_\tau Z_i|^2=(A_i+\omega)^2w^2 .
\label{geom18:covariantwinding}
\end{equation}
The positive term $H_i(A_i+\omega)^2w^2/f$ in $1-c_mw^2$ is therefore the angular kinetic contribution in the Euclidean determinant.
Since $A_i\to t_i$, its ultraviolet expansion is $c_m=[q_i-(t_i+\omega)^2]/x+O(x^{-2})$.
We also have $g=x-(B+C+q_j)+O(x^{-1})$ and $B+C+q_i+q_j=1$.
For $r\ge R_0$, we take $w=R_0/r$ in the limiting profile.
With $z=R_0^2/r^2$, the two factors under the square root are $1-c_m z$ and $1+z(g/x-1)$.
Their deviations from unity are uniformly $O(z^2/R_0^2)$.
Expanding the product and integrating $r\,\dd r=-R_0^2\dd z/(2z^2)$ therefore gives
\begin{equation}
\int_{R_0}^{\infty}(\mathcal L-r)\,\dd r
=-\frac{1-(t_i+\omega)^2}{4}+O(R_0^{-2}).
\label{cont:outer}
\end{equation}
\\

\noindent
The two leading corrections combine to $-[1-(t_i+\omega)^2]z^2/R_0^2$ inside the squared density.
The expansion $\sqrt{1+\eta}=1+\eta/2+O(\eta^2)$ is uniform here because $0\le z\le1$ and $R_0$ is taken large at fixed winding.
Multiplication by $r\,\dd r=-R_0^2\dd z/(2z^2)$ cancels the factors of $z^2/R_0^2$, producing the factor $1/4$ in Eq.~(\ref{cont:outer}).
The stated $O(R_0^{-2})$ remainder denotes a bound by a constant times $R_0^{-2}$ for these fixed background and winding data.
The thermal kinetic term on a $1/r$ tail is ultraviolet integrable.
Tapering $rw$ to zero over a long interval of $\ln r$ at fixed $R_0$ adds $R_0^2/2$ in the limit, as in Eq.~(\ref{sl:taper}).
\\

\noindent
The trial's failure to solve the embedding equation is evident on this smooth outer interval.
For $\mathcal A_w=1-c_mw^2$ and $\mathcal B_w=1-w^2+gw'^2$, variation of Eq.~(\ref{l:nonlin}) gives the necessary radial equation
\begin{equation}
\mathcal E_w:=\frac{\dd}{\dd r}
\left(rgw'\sqrt{\frac{\mathcal A_w}{\mathcal B_w}}\right)
+rw\left(c_m\sqrt{\frac{\mathcal B_w}{\mathcal A_w}}
+\sqrt{\frac{\mathcal A_w}{\mathcal B_w}}\right)=0.
\label{geom:trial-eom}
\end{equation}
With $w=R_0/r$, the expansions already used in Eq.~(\ref{cont:outer}) instead give
\begin{equation}
\mathcal E_w=\frac{R_0}{r^2}
\left[q_i-(t_i+\omega)^2-(B+C+q_j)\right]+O(r^{-4}).
\end{equation}
At three balanced copies with $\omega=-1/3$, the residual starts at $-5R_0/(9r^2)$ and thus fails the radial equation already on the smooth outer interval.
Modifying the core or tapering the far tail makes the trial admissible and controls its action, but leaves this interior residual intact.
Its lower action rules out a global minimum at the straight brane.
Identifying a new stationary brane would also require satisfying Eq.~(\ref{geom:trial-eom}) on this interval.
\\

\noindent
A nonzero field cannot keep winding where the thermal circle contracts to a point.
To unwind it smoothly, we multiply the exterior amplitude by $\sqrt{1-\delta^2}$ and keep $\mu_1=\delta$ below $R_0$, with $0<\delta<1$.
On an annulus away from the bolt, we take
\begin{align}
Z_i&=\sqrt{1-\delta^2}\sin\Theta(r)\,\exp(\mathrm{i}m\tau/n),\nonumber\\
Z_j&=\sqrt{1-\delta^2}\cos\Theta(r).
\end{align}
The angle $\Theta$ runs smoothly from $0$ on the inner collar to $\pi/2$ on the outer collar, so the field is independent of $\tau$ near the bolt in the regular gauge.
On each fixed annulus, only the wrapped $\xi_1$ tangent becomes small, with norm $O(\delta)$, while the other three norms stay bounded.
The regular inner collar also costs $O(\delta)$, so the core volume vanishes as $\delta\to0$ at fixed $R_0$.
We smooth the join at positive $\delta$ before taking this limit, and the limiting exterior density has a finite one-sided value there in the $w$ coordinate.
Each approximation keeps the wrapped circle open with the prescribed flat holonomies, while the internal orientation winds.
The fields are independent of the geodesic coordinate, and the five-form gives zero on the interpolating five-chain on the axis.
\\

\noindent
After the large-radius cutoff and taper limits at fixed $R_0$, the inner subtraction is $-(R_0^2-B)/2$.
Eq.~(\ref{cont:outer}) gives a limiting difference $[2B-1+(t_i+m/n)^2]/4$ as $R_0\to\infty$.
The straight graph has zero difference.
Optimizing the integer and the plane yields the upper bound in Eq.~(\ref{cont:bounds}).
At nonzero residual holonomy, this construction bounds the infimum; exactness follows when the upper and lower bounds coincide.
\\

\noindent
The order of approximation also gives a direct criterion for a strictly lower smooth competitor.
At fixed $R_0$, the core radius parameter $\delta$ is positive, the interpolation is smooth, and the ultraviolet taper ends at a finite cutoff; these choices retain the original wrapped-circle topology and its flat holonomies.
The taper energy beyond its required $B_0^2/2$ endpoint term can be made smaller than any prescribed tolerance by taking its logarithmic width much larger than $R_0^2$.
At the same time, the core and smoothing errors tend to zero at fixed $R_0$.
Once those errors are controlled, the remaining exterior error is $O(R_0^{-2})$, and the completed action approaches $[2B-1+(t_i+m/n)^2]/4$.
If this limiting value is strictly negative, the total approximation error can be chosen smaller than half its magnitude, proving that one finite smooth configuration already lowers the action.
If the upper and lower bounds agree only as an infimum, this argument supplies an approximating sequence.
It does not produce an on-shell solution or a smooth minimizer.
More explicitly, if $\mathcal S\subset\mathcal A$ denotes the stationary configurations inside the admissible class, then $\inf_{\Sigma\in\mathcal A}\operatorname{Re}\Delta\mathcal I[\Sigma]\le\inf_{\Sigma\in\mathcal S}\operatorname{Re}\Delta\mathcal I[\Sigma]$.
A finite trial with negative action difference disproves the global minimality of the straight configuration in $\mathcal A$.
However, it does not, by itself, compare it with every member of $\mathcal S$.
A smooth attained global minimum would necessarily lie in $\mathcal S$ by the first-variation condition.
At the same time, the negative sharp infimum considered below has no such representative under the stated regularity assumptions.
For balanced sources, the lower bound is zero for $1\le n\le1+\sqrt{2}$.
The once-wound upper value for $m=-1$ is $(-n^2-2n+11)/(16n^2)$, hence is negative for every $n>2\sqrt{3}-1$.
These inequalities leave a small interval for the onset at continuous $n$ and decide the first integer exactly.
{For integer $n$, the cyclic shift by one sheet sends $\tau$ to $\tau+2\pi$ and multiplies $Z_i$ by $\exp(2\pi\mathrm{i}m/n)$.}
A compensating global R rotation preserves the configuration.
Imposing separate one-sheet periodicity on the graph would restrict $m$ to multiples of $n$.
\\

\noindent
There is a finite-radius sign test at $n=3$, $m=-1$.
We set $B=4/9$, $C=1/9$, $q_i=q_j=2/9$, $t_i=1/3$ and $R_0=2$.
The arithmetic--geometric mean inequality on the outer graph gives
\begin{align}
\limsup_{\delta\downarrow0}\operatorname{Re}\Delta{\cal I}
&\le B/2-J,\nonumber\\
J&=\int_4^\infty(c_{-1}+1-g/x)\frac{\dd x}{x},\nonumber\\
&=\tfrac92\ln(19/18)-4\ln(35/36)\nonumber\\
&\quad+\tfrac12\ln(8/9)-\tfrac1{18}.
\end{align}
The logarithms in this finite-radius test follow from an elementary partial-fraction decomposition.
For the balanced third-replica parameters above, the integrand of $J$ is
\begin{align}
\frac{c_{-1}+1-g/x}{x}
={}&\frac1x-\frac{9}{2(x+2/9)}
+\frac4{x-1/9}\nonumber\\
&-\frac1{2(x-4/9)}-\frac2{9x^2} .
\end{align}
The $1/x$ coefficients sum to zero, so the integral converges.
The primitive $\ln x-\tfrac92\ln(x+2/9)+4\ln(x-1/9)-\tfrac12\ln(x-4/9)+2/(9x)$ tends to zero at infinity, so $J$ equals zero minus its value at the lower endpoint $x=4$.
Eq.~(\ref{an14:log}) with $M=1$ and $t=19/18,36/35,9/8$ puts the upper bound below $-1/60$.
Thus, a smooth graph lowers the action even at finite radial cutoff and fixed $R_0$.
With the same compactly tapered internal map and $y=\kappa/r$, the action relative to the corresponding winding brane varies continuously as $\kappa \to 0$.
The strict decrease therefore persists at small nonzero residue, although this trial does not locate the finite-residue threshold.

\subsubsection{Smooth Winding Shapes Miss their Bound at Three Copies}\label{std:sub635}

\noindent
There is a physical difference between a sequence whose action comes arbitrarily close to the bound and a single smooth brane whose action equals it.
We examine equality for three balanced copies on the geodesic $y=0$, where $k_0=1/2>B=4/9$.
The geodesic length is finite in this test, with common boundary data or a periodic regulator.
In the shell $B<x<k_0$, the comparison form $\Omega_0$ vanishes.
The graph area there is bounded below by $r\sqrt{DU}\,\dd r$ per unit angular and geodesic volume.
The exterior contribution $\mathrm{area}(\Sigma_{\rm out})-\int_{\Sigma_{\rm out}}\Omega_0$ is nonnegative, where $\Sigma_{\rm out}=\Sigma\cap\{x\ge k_0\}$.
Since $S=x/(x+2/9)\ge2/3$ and $D=U+(1-U)S\ge2/3$, this gives
\begin{equation}
\operatorname{Re}\Delta{\cal I}+\frac1{36}
\ \ge\ \frac12\sqrt{\frac23}
\int_{4/9}^{1/2}\!\langle\mu_1\rangle_x\,\dd x .
\label{new:collar}
\end{equation}
Here $\langle\ \rangle_x$ is the normalized average at fixed $x$ over $0\le\tau<2\pi n$, $0\le v<V_1$, and $0\le\xi_1<2\pi$, with normalization $(2\pi n)V_1(2\pi)$.
We use the regulated fixed-source comparison, or equivalently its source-free limit with the boundary term of Eq.~(\ref{sl:taper}).
If $\mu_1\geq\delta>0$ throughout the shell, integration over its width $1/2-4/9=1/18$ puts the action at least $\delta\sqrt{2/3}/36$ above the lower bound.
For any threshold $0<\delta<1$, the integral on the right is at least $\delta$ times the measure of the part of the shell on which $\mu_1\ge\delta$, with the same angular normalization.
If the action tends to $-1/36$, that part must occupy a vanishing fraction of the shell for every fixed $\delta$.
Thus, the wrapped circle must become small across almost all of the shell along a sequence approaching the sharp bound.
An individual graph can already lower the action with its circle still open.
\\

\noindent
A cap could avoid crossing the shell by closing at its outer edge.
To attain $-1/36$, it would then have to saturate the bound on every exterior patch.
For $x>k_0$, the squared comass estimate for $\Omega_0$ falls below unity by
\begin{equation}
1-\frac{1}{D}\left[U+\frac{K^2HS}{xf}z^2\right]
=\frac{z^2S}{D}\left(1-\frac{K^2H}{xf}\right).
\end{equation}
Eq.~(\ref{sm:axisbound}) and $f(k_0)>0$ make the last factor positive at every finite $x>k_0$.
An open patch with $z>0$ therefore adds strictly positive excess, which no other patch can cancel.
Equality requires $z=0$ throughout the smooth exterior and zero volume in the shell.
At $z=0$ the geodesic exterior has only four available dimensions, so a properly embedded component from the fixed edge must follow the straight cylinder to $k_0$.
Neither circle closes there, and extending the cylinder into the shell adds volume.
No smooth homologous brane on the axis attains the bound, including for any screened holonomy with $B<1/2$.
\\

\noindent
At fixed flat boundary holonomies, these real-action bounds are unchanged when allowing a real worldvolume field strength.
In a Euclidean orthonormal frame, we let $\pm\mathrm{i} b_1,\pm\mathrm{i} b_2$ be the eigenvalues of $g^{-1}(2\pi\alpha' F)$.
The DBI density acquires the multiplicative factor $\sqrt{(1+b_1^2)(1+b_2^2)}\ge1$.
In this background, $B_2=C_2=0$ and a real constant axion contributes only an imaginary Euclidean theta term.
The upper sequences use the flat connection on the original topology, so the same infimum follows when real fluxes compatible with the boundary data are included.

\subsection{General Angular Profiles, Wrappings, and External Bending}

\noindent
We test how the action changes when the brane turns at a nonuniform rate, bends away from the geodesic, or wraps the boundary more than once.
At zero scalar residue, radial folds do not lower the limiting action in the family with fixed angular windings and meridian profiles considered below.
When no integer winding cancels the applied rotation on a single wrapping, increasing the number of boundary wrappings brings the action per wrapping arbitrarily close to the universal lower bound.

\subsubsection{Exact Infimum for Continuously Equivariant Internal Graphs}\label{std:sub677}

\noindent
A shift of Euclidean time can act on a brane simply by rotating its internal phases at fixed rates.
This symmetry, called continuous equivariance, still allows the shape to vary freely in the other coordinates.
For every real $n\geq1$ in the continued geometry, the thermal-winding upper bound is the exact infimum in this family.
On the spatial geodesic at $\kappa=0$, the fields have the form
\begin{equation}
Z_i=\exp(\mathrm{i}\nu_i\tau)W_i(r,v,\xi_1),\qquad
\nu_i=m_i/n,\quad m_i\in\mathbb Z .
\end{equation}
After one thermal period, the phase in plane $i$ advances by $2\pi n\nu_i=2\pi m_i$.
At any earlier time, its change is an internal rotation. At the same time, $W_i$ remains an arbitrary smooth function of $r,v,\xi_1$ at fixed sources.
The class $\mathcal A_{\rm eq}$ includes the fixed-source cutoff limits, all such profiles and all integers $m_2,m_3$.
With $t_i=(1-1/n)s_i$ and $B=r_H^2=(1-t_2)(1-t_3)$, the smallest residual rate is
\begin{equation}
d_{\rm eq}=\min_{i=2,3}\min_{m\in\mathbb Z}|t_i+m/n|.
\end{equation}
In the tension and coordinate volume normalization of the axis action,
\begin{equation}
\inf_{\Sigma\in\mathcal A_{\rm eq}}\operatorname{Re}\Delta\mathcal I[\Sigma]
=\min\!\left(0,\frac{2B-1+d_{\rm eq}^2}{4}\right).
\label{up:equivariant}
\end{equation}
\\

\noindent
We separate each amplitude and phase as $W_i=w_i\exp(\mathrm{i}\varphi_i)$ and set $z^2=\sum_{i=2,3}w_i^2$, $U=1-z^2$.
Where $z>0$, the fractions $p_i=w_i^2/z^2$ give $S=\sum_{i=2,3}p_i/H_i$ and $D=U+z^2S$.
With $h_i=H_iw_i^2$ and $b_i=A_i+\nu_i$, the time tangent has squared norm $(fD+\sum_{i=2,3}h_i b_i^2)/\sqrt{HD}$.
Projecting perpendicular to this tangent leaves the spatial phase cost proportional to
\begin{equation}
\sum_{i=2,3} h_i(\dd\varphi_i)^2
-\frac{(\sum_{i=2,3} h_i b_i\,\dd\varphi_i)^2}
{fD+\sum_{i=2,3} h_i b_i^2}.
\end{equation}
Dropping these terms, using $\sum_{i=2,3} H_i(\dd w_i)^2\geq(\dd z)^2/S$, and keeping only the radial derivative in the determinant gives
\begin{align}
{\cal L}&\ge r\sqrt{(1-c_\nu z^2)
[U+g_{\rm eff}(\partial_r z)^2]},\nonumber\\
g_{\rm eff}&=\frac{f}{HS},\qquad
c_\nu=\sum_{i=2,3} p_i\left(1-H_i^{-1}-H_i b_i^2/f\right).
\end{align}
These estimates hold across zeros in Cartesian coordinates by continuity or almost everywhere.
\\

\noindent
Each spatial tangent $a\in\{r,v,\xi_1\}$ can have a component along the time tangent.
Removing it gives the spatial metric $g_{ab}-g_{a\tau}g_{\tau b}/g_{\tau\tau}$, the Schur complement, whose determinant times $g_{\tau\tau}$ is the full determinant.
Weighted Cauchy--Schwarz bounds the square subtracted from the phase cost by its positive first term.
Omitting the remaining cost therefore gives a lower area, and the real WZ action stays fixed on the axis.
\\

\noindent
For each plane, we put $\gamma_i=\nu_i-(1-t_i)$, $k_i=[1-(t_i+\nu_i)^2]/2$, and {take $j\in\{2,3\}$ to be the other plane.}
Using $b_i=H_i^{-1}+\gamma_i$, $f=xH-1$, and $x=r^2$, we define
\begin{align}
\Psi_i&=x\,\frac{f}{H_j}
\left(\frac1{H_i}+\frac{H_i b_i^2}{f}\right)\nonumber\\
&= x^2-2k_i x+\frac{L_i x}{x+{q_j}},
\qquad L_i=q_i\gamma_i^2+2{q_j} k_i .
\end{align}
A single comparison must work for either charged plane, so we choose $k=\max(B,k_2,k_3)$.
At $x=k$, the reference square $(x-k)^2$ vanishes while $\Psi_i\ge0$ by its expression in terms of the metric and $b_i^2$.
For $x\ge k$, the derivative of the difference is $2(k-k_i)+L_iq_j/(x+q_j)^2$.
If $L_i\ge0$, both terms are nonnegative.
If $L_i<0$, then $k_i<0$ and $L_i\ge2q_jk_i$.
In that case $q_j^2/(x+q_j)^2\le1$, so the derivative is at least $2(k-k_i)+2k_i=2k$.
The difference starts nonnegative and cannot decrease, proving $(x-k)^2\le\Psi_i$ for both planes.
Averaging with weights $p_i/(H_i S)$ gives $(x-k)^2\leq xg_{\rm eff}(1-c_\nu)$.
The radial scalar-product bound now gives $\mathcal L\ge r-\partial_r[(x-k)z^2]/2$ on $x\ge k$.
The interior area is nonnegative.
In the fixed-source closure, this proves $\operatorname{Re}\Delta{\cal I}\ge (B-k)/2$ for every pair of frequencies.
\\

\noindent
To approach the infimum over all frequencies, we choose a plane and an integer realizing $d_{\rm eq}$ and take zero frequency in the other plane.
The latter supplies a constant displacement at the bolt in the smooth core interpolation.
The large-radius profile $W_i\simeq R/r$ and its ultraviolet taper then achieve the winding upper bound in the limit.
This proves Eq.~(\ref{up:equivariant}) without needing a bolt filling when both prescribed frequencies are nonzero.
\\

\noindent
For integer $n$, returning to the same field after one sheet, a shift by $2\pi$, requires integer $\nu_i$ in each occupied plane of a continuously equivariant graph.
In this class, the lowest residual rate is $\min(t_2,t_3)$.
Indeed, $t_2+t_3=1-1/n$, so even if $t_i>1/2$, its distance from $1$ is $t_j+1/n>t_j$.
The infimum is therefore the static radial value at every charge split, giving zero at three balanced copies compared with $-1/36$ when only the full thermal period is imposed.
A graph invariant under the discrete sheet shift can mix several frequencies, so the single-time-tangent Schur-complement argument does not by itself give this conclusion for all such graphs.
\\

\noindent
At balance, $d_{\rm eq}=\operatorname{dist}((n-1)/2,\mathbb Z)/n$ for continuous $n$, where $\operatorname{dist}(a,\mathbb Z)=\min_{m\in\mathbb Z}|a-m|$.
Continuous equivariance allows one compensating rotation frequency per occupied plane, while separate one-sheet periodicity requires the field itself to repeat at $\tau+2\pi$.
For $1\le n\le2$, $B\ge9/16$, so the infimum is zero.
For $2<n\le4$, the nearest winding gives $d_{\rm eq}=|n-3|/(2n)$ and $2B-1+d_{\rm eq}^2<0$ exactly when $n^2+2n-11>0$.
For $n\ge4$, $d_{\rm eq}\le1/(2n)$ already ensures strict negativity.
The equivariant family therefore first has lower action for $n>2\sqrt3-1$.
For unrestricted axis shapes, the onset lies between $1+\sqrt2$ and $2\sqrt3-1$.

\subsubsection{Thermal Orientation Waves}\label{std:sub725}

\noindent
A phase can speed up and slow down during one turn of the replica circle.
Even when its motion contains many frequencies, Eq.~(\ref{up:equivariant}) is exact for any charge split if the magnitude $|Z_i|=w_i(r,v,\xi_1)$ of each field is independent of time.
In the determinant estimate obtained by eliminating the angular block (the Schur complement), the relevant angular velocity $b_i$ is then $A_i+\partial_\tau\varphi_i$.
After dropping the nonnegative spatial phase terms, the only time dependence in the lower density is proportional to $\sqrt{fD+\sum_{i=2,3} h_i(A_i+\partial_\tau\varphi_i)^2}$.
At fixed spatial position, this square root is convex in the two phase velocities, so changing the speeds during a circuit cannot lower its average below the value at their mean speeds.
If the $i$th field stays nonzero, its phase must return modulo $2\pi$, and its mean angular speed on a circle of length $T$ is $2\pi m_i/T$ for an integer $m_i$.
Jensen's inequality thus gives the previous radial lower bound evaluated at these mean frequencies.
The common constant $k=\max[B,(1-d_{\rm eq}^2)/2]$ works for every integer pair.
Winding numbers can change across zeros without affecting the proof.
The upper sequence has time-independent individual magnitudes and belongs to the enlarged class.
For separate one-sheet periodicity at integer $n$, we use $T=2\pi$; for the full thermal circle, we use $T=2\pi n$.
\\

\noindent
At balanced charges, one can instead hold only the total norm $z=|Z|$ independent of time.
Wherever $z>0$, write $Z=z\,u$, $u\in S^3\subset\mathbb C^2$.
Because $H_2=H_3\equiv H_s$ and $A_2=A_3=A$, the orientation contribution to the metric is proportional to $H_s z^2|\dd u+\mathrm{i}Au\,\dd\tau|^2$.
The real inner product of $u$ and the covariant derivative vanishes, so it has no cross term with $\dd z$.
The time Schur complement drops all remaining spatial orientation terms by Cauchy--Schwarz.
The lower density then depends on time only through $\sqrt{fD+H_s z^2|(\partial_\tau+\mathrm{i}A)u|^2}$.
At each spatial point, $\exp(\mathrm{i}A\tau)u(\tau)$ is a unit-sphere path from $u(0)$ to $\exp(\mathrm{i}AT)u(0)$.
Its length is at least the round-sphere distance
\begin{equation}
\arccos(\cos AT)=T\min_{m\in\mathbb Z}|A+2\pi m/T|.
\end{equation}
\\

\noindent
The principal inverse cosine $\arccos$ takes values from $0$ to $\pi$, so $\arccos(\cos AT)$ measures the shortest angular separation after all allowed whole turns.
The average speed must be at least that separation divided by $T$.
Because the local cost $\sqrt{fD+H_s z^2 s^2}$ increases and is convex in speed $s\ge0$, Jensen's inequality bounds the average cost below by the cost at that minimum speed.
This gives the fixed-frequency lower density with the nearest integer winding at each radius, and the bound from $\Psi_i$ holds for all integers even where that choice changes.
Hence, Eq.~(\ref{up:equivariant}) gives the exact infimum for arbitrary thermal orientation waves of time-independent total norm on the full thermal circle.
The same argument with $T=2\pi$ gives the static radial infimum for the separately sheet-periodic class of such maps.
At the balanced third replica, any separately sheet-periodic lower-action axis graph must therefore vary its total charged displacement magnitude in thermal time.

\subsubsection{Modulated Escaping Caps and Control of Local Derivative Corrections}\label{std:sub739}

\noindent
The trial cap can also close at a different radial position at each angle around the replica circle.
We allow both its radius and its direction in the two charged planes to vary with Euclidean time.
At zero scalar residue, we write the closing radius as $R\rho(\tau)$, where $R$ here sets the bulk cap scale and $\rho(\tau)$ is smooth, positive, and periodic.
The direction $N(\tau)$ is a smooth periodic unit vector in $\mathbb C^2$, and its two components specify how the displacement is shared between the charged planes.
In the exterior $r\geq R\rho(\tau)$, the trial fields are
\begin{gather}
Z_i=w N_i(\tau),\qquad w=R\rho(\tau)/r,\nonumber\\
Z_1=\sqrt{1-w^2}\,\exp(\mathrm{i}\xi_1),\qquad y=0.
\end{gather}
Near the tip the Cartesian pair $(\operatorname{Re} Z_1,\operatorname{Im} Z_1)$ is regular, and $r=R\rho(\tau)/\sqrt{1-|Z_1|^2}$ is a smooth function of that pair.
A flat gauge field on this cap has trivial holonomy around the circle because that circle bounds a disk.
For the original topology, we keep the wrapped circle open and approach the same limiting area by letting its radius shrink from above at each fixed $R$.
Below $R\min_{0\leq\tau\leq2\pi n}\rho(\tau)$, the loop of orientations $N(\tau)$ can be contracted smoothly to a constant in $S^3$, so the orientation is well defined at the bolt.
\\

\noindent
We measure the fractional change of tip radius by $l=\partial_\tau\ln\rho$ and the change of direction by $D_\tau N_i=(\partial_\tau+\mathrm{i}a_i)N_i$.
Here $a_i=u_i(r^2-B)/(r^2+q_i)$ is the regular connection, $u_i=t_i$ for $i\in\{2,3\}$, $t=w^2$, and $L^2=HD$.
The weighted norm, its mixing with the direction change, and the squared angular speed enter through
\begin{gather}
P_0=\sum_{i=2,3}H_i|N_i|^2,\qquad A_0=t+(1-t)P_0,\nonumber\\
M_{\rm mix}=\operatorname{Re}\sum_{i=2,3} H_i\bar N_iD_\tau N_i,
\qquad V_0=\sum_{i=2,3} H_i|D_\tau N_i|^2 .
\end{gather}
On the trial profile $w=R\rho/r$, the two derivatives obey $\partial_\tau w=lw$ and $r\partial_r w=-w$.
The tangent $\partial_\tau+rl\partial_r$ therefore follows a line of constant $w$, separating the changing cap radius from the changing orientation.
In this basis the radial, mixed, and thermal entries of the induced metric are
\begin{align}
g_{rr}&=L/f+[tP_0+t^2/(1-t)]/(Lx),\nonumber\\
g_{r\tau}&=Lrl/f-tM_{\rm mix}/(Lr),\nonumber\\
g_{\tau\tau}&=fD/L+Lxl^2/f+tV_0/L .
\end{align}
On the axis, the real Wess--Zumino term vanishes, so the area alone determines the real action density.
The radial and thermal tangents span an area whose square is $g_{rr}g_{\tau\tau}-g_{r\tau}^2$.
Including the factor $1-t$ from the remaining directions gives
\begin{align}
\mathcal L^2/r^2={}&D(1-t)+ftA_0/(Hx)\nonumber\\
&+ t A_0 l^2/f+2(1-t)t lM_{\rm mix}/f\nonumber\\
&-(1-t)t^2M_{\rm mix}^2/(L^2x)\nonumber\\
&+tV_0[(1-t)/f+tA_0/(L^2x)] .
\label{mod:det}
\end{align}
The coefficients are regular for $0\le t\le1$.
Expanding in $x^{-1}$ uniformly on this interval yields
\begin{equation}
\mathcal L/r=1+\frac{t}{2x}
\left[-1+l^2+|D_\infty N|^2\right]+O(t/x^2),
\end{equation}
where $D_\infty=\partial_\tau+\mathrm{i}\operatorname{diag}(u_2,u_3)$.
Here $M_{\rm mix}=O(x^{-1})$ by $|N|=1$ and the $H_i$ terms in the first line of Eq.~(\ref{mod:det}) cancel at order $t/x$.
The error is uniform for fixed positive $\min_{0\le\tau\le2\pi n}\rho(\tau)$ and bounded smooth profiles.
At each angle, the missing reference interior contributes $(B-R^2\rho^2)/2$, and the outer taper adds $R^2\rho^2/2$, leaving $B/2$.
The remaining integral $\int_{R\rho(\tau)}^\infty t\,\dd r/r=1/2$ gives
\begin{equation}
\lim_{R\to\infty}\operatorname{Re}\Delta\mathcal I
=\frac{2B-1}{4}
+\frac14\big\langle(\partial_\tau\ln\rho)^2+
|D_\infty N|^2\big\rangle_\tau .
\label{mod:limit}
\end{equation}
Expanding each periodic $N_i$ in $\exp(\mathrm{i}m\tau/n)$ bounds the last term involving $N$ below by $d_n^2\langle|N|^2\rangle=d_n^2$.
The optimum is achieved by a constant-size cap in one of the lowest thermal modes.
In particular, a phase slip modeled by a small cap radius at one angle costs at least $(\operatorname{osc}_{[0,2\pi n]}\ln\rho)^2/(2\pi n)^2$ in the mean squared logarithmic derivative, where $\operatorname{osc}_{[0,2\pi n]}\ln\rho=\max_{0\le\tau\le2\pi n}\ln\rho(\tau)-\min_{0\le\tau\le2\pi n}\ln\rho(\tau)$.
This result controls this family of escaping caps; a compactness or lower-bound theorem for arbitrary competing embeddings would be needed for a sharp unrestricted unscreened infimum.
\\

\noindent
The Fourier estimate follows directly from the orthogonality of the thermal harmonics.
It does not assume that only one harmonic is present.
With $a_{im}$ denoting the complex Fourier coefficients for $i\in\{2,3\}$ and $m\in\mathbb Z$, and $\langle\cdot\rangle_\tau=(2\pi n)^{-1}\int_0^{2\pi n}(\cdot)\,\dd\tau$, the normalization and covariant derivative give
\begin{align}
N_i(\tau)&=\sum_{m\in\mathbb Z}a_{im}\exp(\mathrm{i}m\tau/n),
\qquad \sum_{i=2,3}\sum_{m\in\mathbb Z}|a_{im}|^2=\langle|N|^2\rangle_\tau=1,
\nonumber\\
\langle|D_\infty N|^2\rangle_\tau
&=\sum_{i=2,3}\sum_{m\in\mathbb Z}|u_i+m/n|^2|a_{im}|^2
\ge d_n^2.
\label{mod:fourierbound12}
\end{align}
Parseval's identity in the first line expresses the mean squared amplitude as a sum over the harmonics.
These nonnegative weights sum to one, so the angular cost in the second line cannot fall below the smallest $|u_i+m/n|^2$.
Equality allows a mixture only among harmonics tied at that smallest value, subject to $|N(\tau)|=1$ at every angle.
One occupied plane realizes it, and a constant radius $\rho$ also sets the separate cost $\langle(\partial_\tau\ln\rho)^2\rangle_\tau$ to zero.

\subsubsection{Angular Changes Concentrate}\label{std:sub815}

\noindent
A cap might lower its cost by making a fixed turn in a shrinking angular interval.
We let the largest cap radius tend to infinity and allow the angular derivatives to grow.
At angle $\tau$, the tip lies at $M(\tau)>r_H$, with $w=M/r$ and combined rate $p=(\partial_\tau\ln M,D_\infty N)$.
For each smooth profile we first take the compact cutoff limits, leaving $B/2$ plus the angular average of $\int_{M(\tau)}^\infty(\mathcal L-r)\dd r$.
The argument below bounds this escaping family, while caps at finite radius require a separate comparison.
\\

\noindent
For all sufficiently large fixed $M_0$, at every angle where $M\ge M_0$, Eq.~(\ref{mod:det}) gives
\begin{align}
\int_{M(\tau)}^\infty(\mathcal L-r)\dd r
\ge{}&-\tfrac14-\mathsf C/M^2\nonumber\\
&+\Phi_M\!\left(\sqrt{1-\mathsf C/M^2}\,|p|\right),\nonumber\\
\Phi_a(z)={}&a^2\int_1^\infty s
[\sqrt{1+z^2/(a^2s^4)}-1]\dd s .
\label{mod:phi}
\end{align}
The positive constant $\mathsf C$ depends only on the background and differs from the charge product $C=u_2u_3$.
In Eq.~(\ref{mod:det}), the part independent of derivatives is $1-t/x+O(t/x^2)$, and the angular part times $x/t$ is at least $(1-\mathsf C/x)|p|^2-\mathsf C/x$.
Indeed, $\operatorname{Re}\sum_{i=2,3}\bar N_iD_\tau N_i=0$ gives $|M_{\rm mix}|\le\mathsf C\sqrt{V_0}/x$, and $D_\tau-D_\infty=O(x^{-1})$.
For $a\ge0$ and $0\le b<1$, the square root obeys $\sqrt{1+a-b}\ge\sqrt{1+a}-b/(2\sqrt{1-b})$.
Integrating the subtraction with $b=t/x+O(t/x^2)$ costs $1/4+O(M^{-2})$.
Where $M<M_0$, the angular quadratic form is nonnegative, the compact interval contributes at least $-M_0^2/2$, and the static tail has an integrable bound.
The action there thus has a lower bound independent of the angular derivatives.
\\

\noindent
For $a>0$, $z\ge0$, and $b=z/a$, integration gives $\Phi_a(z)=a^2[1-\sqrt{1+b^2}+b\operatorname{arsinh}b]/2$.
The inverse hyperbolic sine is $\operatorname{arsinh}b=\ln(b+\sqrt{1+b^2})$ for real $b$.
The derivatives are $\Phi_a'(z)=a\operatorname{arsinh}(z/a)/2$ and $\Phi_a''(z)=1/[2\sqrt{1+(z/a)^2}]>0$.
The positive second derivative means that each further increase in rate costs more than the preceding increase of the same size.
More precisely, $\Phi_a(z)/z\to\infty$ as $z\to\infty$, a growth property called superlinearity.
For a fixed change of size $b>0$ across an interval of width $h$, the mean rate is $b/h$.
Convexity says that the uniform rate is the cheapest, so every such change costs at least $h\Phi_a(b/h)=b\,\Phi_a(b/h)/(b/h)$.
This lower bound diverges as the interval shrinks.
Multiplication by the conjugate square-root expression in Eq.~(\ref{mod:phi}) also gives
\[
\Phi_a(z)=\int_1^\infty
\frac{z^2\,\dd s}{s^3\big[1+\sqrt{1+z^2/(a^2s^4)}\big]} .
\]
For fixed $z\ge0$, increasing $a$ increases the integrand to $z^2/(2s^3)$.
The integral of this limit is $z^2/4$, which supplies the coefficient of the limiting angular-gradient energy.
For bounded action, Eq.~(\ref{mod:phi}) bounds the integral of $\Phi_{M_0}(|p|/\sqrt2)$ wherever $M\ge M_0$.
It therefore bounds the total variation of $\ln M$ on each excursion above $M_0$.
A cap that visits $M_0$ and reaches $M_{\max}=\max_{0\le\tau\le2\pi n}M(\tau)$ must vary by at least $\ln(M_{\max}/M_0)$.
If $M_{\max}\to\infty$, this exceeds the available variation, so eventually the entire cap lies above any fixed $M_0$.
The same superlinear cost then controls concentration of $p$ on the full circle.
\\

\noindent
This control, called uniform integrability, means that $\int|p|\,\dd\tau$ is small on any sufficiently short set of angles, uniformly along the sequence.
A finite turn therefore cannot concentrate into a vanishing interval.
After subtracting $\ln M$ at one angle, a subsequence of the normalized log radii and directions $N$ converges uniformly. Hence, the limiting $N_*$ is periodic and unit length.
Their derivatives converge weakly in $L^1$, meaning after integration against every bounded test function.
For fixed $a>0$ and $0<\varepsilon<1$, eventually $\Phi_M(\sqrt{1-\mathsf C/M^2}\,|p|)\ge\Phi_a((1-\varepsilon)|p|)$.
Convexity ensures that the integrated cost of the weak limit is no greater than the lower limit of the costs (weak lower semicontinuity).
Taking $a\to\infty$ and $\varepsilon\to0$ gives Eq.~(\ref{mod:limit}) as a lower bound at the limiting profiles, where the Fourier estimate again applies.

\subsubsection{Stable Infimum at Unscreened Holonomy}\label{std:sub876}

\noindent
We now vary the number of boundary wrappings $p$ while keeping the replica number $n$ and the gauge group rank fixed.
For each positive integer $p$, the reference is a collection of $p$ straight branes with the same total boundary as the wrapped brane.
In the single-probe units of Eq.~(\ref{cont:bounds}), $I_p$ is the greatest lower bound on the difference of their real actions, and $I_p/p$ gives the comparison per wrapping.
An oriented integral probe current counts each coincident sheet with its signed integer multiplicity.
Throughout this wrapping comparison, we keep $n$ and the background fixed, set $\kappa=0$, and choose trivial flat gauge holonomies.
We introduce
\begin{equation}
d_{n,p}=\min_{i=2,3}\,\min_{m\in\mathbb Z}
|t_i+m/(np)|.
\end{equation}
The form in Eq.~(\ref{full:primitive}) then gives
\begin{equation}
L_n\leq I_p/p\leq
\min\!\left(0,\frac{2B-1+d_{n,p}^2}{4}\right).
\label{stable:bounds}
\end{equation}
The lower bound applies to every oriented tangent plane and its boundary integral scales linearly with $p$.
For the upper bound, we parametrize the cap exterior by $r\geq R$ and $\widehat\tau$ of period $2\pi np$, with $\tau=\widehat\tau\bmod 2\pi n$ and
\begin{align}
Z_i&=(R/r)\exp[\mathrm{i}m\widehat\tau/(np)],\qquad Z_j=0,\nonumber\\
Z_1&=\sqrt{1-R^2/r^2}\,\exp(\mathrm{i}\xi_1).
\end{align}
The first internal circle closes at $r=R$, where the real and imaginary parts of $Z_1$ are regular Cartesian coordinates.
The thermal circle still has finite size there, so the brane can wrap it repeatedly without having to cover the point where that circle shrinks (the bolt).
As an integral current in the original geometry, the oriented brane counts each passage through a patch with its signed integer multiplicity.
The ultraviolet taper returns to the straight boundary with multiplicity $p$.
One base thermal period advances the phase on the exterior annulus by $2\pi m/p$.
After $\ell$ turns, the phase returns if $\ell m/p$ is an integer, so the first return is after $p/\gcd(p,|m|)$ turns.
Here $\gcd$ denotes the greatest common divisor, with $\gcd(p,0)=p$.
Over $0\leq\widehat\tau<2\pi np$, every coincident turn has the same orientation, giving $p$ times the radial density for one base period.
The cap and the reference are relatively homologous.
At fixed geodesic coordinate, their spatial sections with the same boundary differ by a closed three-cycle in $D^2\times S^5$, whose third homology vanishes.
The real Wess--Zumino pullback is zero on this axis.
The radial determinant and the taper per turn coincide with those in Eq.~(\ref{cont:outer}) with $m/n$ replaced by $m/(np)$.
Sending $R$ to infinity and also comparing with $p$ straight sheets proves Eq.~(\ref{stable:bounds}).
\\

\noindent
With $p$ wrappings, the allowed compensating rates $m/(np)$ are spaced by $1/(np)$.
For $B<1/2$ and rational $nt_i$, a complete cancellation is possible whenever $p$ is a multiple of the denominator of $nt_i$ in lowest terms.
Even when cancellation is impossible, the nearest rate misses the desired value by at most half a spacing, $d_{n,p}\le 1/(2np)$.
The bound involves the square of this error, giving
\begin{equation}
0\leq I_p/p-L_n\leq\frac{1}{16n^2p^2},
\qquad \lim_{\substack{p\to\infty\\p\in\mathbb Z_{>0}}}I_p/p=L_n .
\label{stable:limit}
\end{equation}
If $B\ge1/2$, the bounds already coincide at zero.
The limit also constrains any lower bound obtained by integrating a single globally defined form of comass at most one with a common boundary and relative homology pairing after Wess--Zumino subtraction.
Such an integral is additive under repeated wrapping.
If its bound on one wrapping is $\ell$, its bound on $p$ wrappings is $p\ell$.
After division by $p$, Eq.~(\ref{stable:limit}) forces $\ell\leq L_n$.
A sharper one-brane estimate at unscreened holonomy would therefore require additional information about the integer winding or the shape of an individual embedding.
For $B<1/2$, the exact single-wrapping value at unscreened holonomy remains open.
\\

\noindent
{An integral probe current assigns a signed integer multiplicity to its oriented supports and weights their area by the absolute value of the net multiplicity.
Coincident sheets with the same orientation therefore add their areas, as in the present wrapping construction.}
The parameter $p$ labels that multiplicity in the geometric variational problem and does not change the ambient gauge rank $N$.
The limit $p\to\infty$ is consequently a statement about the stable geometric infimum, not a controlled limit of interacting coincident D3 branes at fixed $N$.
{At balanced $n=4$, for example, $t_2=t_3=3/8$ and $B=25/64$.
For $p=1$, the nearest winding leaves $d_{4,1}=1/8$, so Eq.~(\ref{stable:bounds}) gives $-7/128\leq I_1\leq-13/256$ in the wrapping notation of this section.
For $p=2$, the winding $m=-3$ cancels the connection exactly, and both bounds give $I_2/2=-7/128$.
This double-wrapping construction fixes the limiting lower edge while leaving a gap of $1/256$ in the single-wrapping estimate.}
A physical interpretation involving many probe branes would additionally require control of their backreaction and worldvolume interactions.

\subsubsection{Charge-Split and Replica Derivatives at Screened Point}\label{std:sub924}

\noindent
At a screened source, a winding exactly cancels the external rotation.
If the source changes slightly, the remaining rotation enters the action through its square, which allows the slope of the limiting value to be determined even when no smooth shape attains it.
We put $s=s_2$ and $s_3=1-s$.
Near a screened point with $B<1/2$, continuity gives $2B-1+d_n^2<0$, so Eq.~(\ref{cont:bounds}) and the entropy normalization in Eq.~(\ref{p:result}) give
\begin{equation}
0\le C_n^{\rm real}-\frac{Nn}{n-1}
\le \frac{Nn}{n-1}d_n^2 .
\label{stable:response}
\end{equation}
Using the infimum in the replica formula shifts the straight-branch coefficient by $4NnI_{\rm real}/(n-1)$.
At $I_{\rm real}=(2B-1)/4$, this shift cancels all dependence on the charge split and leaves $Nn/(n-1)$.
Near $(n_0,s_0)$, a trial can keep the same plane $i$ and integer winding $m$ that canceled the rotation at that point.
Its residual rotation $t_i+m/n$ is at most first order in the change of parameters, so its squared cost is at most second order.
Minimizing over windings can only reduce that cost, giving $d_n^2=O((n-n_0)^2+(s-s_0)^2)$.
The upper and lower bounds on the formal coefficient thus agree through first order even if no shape attains the infimum.
Their common derivatives are those of $Nn/(n-1)$,
\begin{equation}
\left.\partial_s C_n^{\rm real}\right|_0=0,\qquad
\left.\partial_n C_n^{\rm real}\right|_0=-\frac{N}{(n_0-1)^2}.
\label{stable:slope}
\end{equation}
At an endpoint of the allowed charge fractions, we vary the charge only into the allowed interval, so the derivative there is one-sided.
At three balanced copies, a small change in $n$ at fixed split gives slope $-N/4$ for the coefficient inferred from the real-action infimum, while Eq.~(\ref{p:result}) gives $-N/18$ for the winding probe.
A different test fixes $n=3$ and transfers a small source from the occupied plane to the empty one at $s=0$.
The right derivative is then zero for the real infimum and $-4N/3$ for the winding probe.
On integer sheets $n\ge3$, Eq.~(\ref{new:plateau}) and $d_n\le1/(2n)$ also give $0\leq C_n^{\rm real}/N-n/(n-1)\leq[4n(n-1)]^{-1}$.
Hence, its first two large-replica terms, $1+1/n$, are uniform in the charge splitting.

\subsubsection{Arbitrary Meridian Profiles and Folds at Fixed Angular Windings}\label{std:sub950}

\noindent
A radial graph assigns a single shape to each radius, excluding branes that fold back.
We now allow folds with fixed integer angular windings and minimize over the winding choices afterward.
The upper bound in Eq.~(\ref{cont:bounds}) is exact for this class at every charge split.
The angles on the rotation torus take the form
\begin{align}
\psi&=-\omega\tau-j\xi_1+\psi_0,\nonumber\\
\xi_i&=\lambda_i\tau+l_i\xi_1+\alpha_i .
\end{align}
Periodicity requires $n\omega,n\lambda_i,j,l_i\in\mathbb Z$.
At an axis, the phase is undefined, but its complex coordinate continues smoothly in real and imaginary parts.
The remaining coordinates $r,y,w_2,w_3$ form the meridian, the space left after specifying the angular motion.
They may depend on any worldvolume coordinate and may turn back in $r$.
For $k=\max(B,(1-d_n^2)/2)$, we take the primitive in Eq.~(\ref{full:primitive}) with first coefficient $K=(x-k)_+$.
For $x>k$, the three angular directions $(v,\tau,\xi_1)$ are perpendicular to the four meridian directions in the restricted ambient metric.
The form $C_e+\dd P$ is an angular volume form times a meridian covector.
Its maximum on a unit four-plane follows from the angular determinant and the inverse meridian metric in Eq.~(\ref{off:dbi}).
Evaluating on the three angular tangents leaves the covector $b^*$ in Eq.~(\ref{off:gap}), including the electric coupling.
The square bound there gives comass at most one for these winding slopes.
For $B<x<k$, $K=0$ and the projection after Eq.~(\ref{full:gap}) gives the bound on all tangent planes.
At the join, the same primitive enters with opposite orientations, so its two contributions cancel.
Continuity extends the inequality to a closing circle, and Stokes' theorem gives the lower bound $(B-k)/2$ at the stated outer edge.
Pieces with different winding slopes can also meet at a collapsed circle provided their join leaves no boundary contribution.
At zero residue, the upper construction lies in this class by choosing one winding slope for the occupied plane and a zero slope for the auxiliary filling plane.
Minimizing over the angular subtori consequently gives exactly $\min(0,(2B-1+d_n^2)/4)$.
This covers thermal variations of all magnitudes throughout the interior, as well as variations in cap shape near the boundary.

\subsubsection{Loss of Global Minimality Near One Charge}\label{std:sub976}

\noindent
The preceding integer result leaves a finer question when the replica parameter varies continuously near one charge.
We write $s=\min(s_2,s_3)$ and define $n_c(s)$ as the greatest lower bound of the real $n>1$ where the ten-dimensional action difference can be negative.
With $h=n-1$ and $g=s^2+(1-s)^2$, the identity $n^2(2B-1)=1-gh^2$ locates the region where lowering is impossible.
For $h\leq g^{-1/2}$, Eq.~(\ref{cont:bounds}) forces the exact infimum to zero.
Winding $m=-1$ in the more strongly charged plane gives a trial whose signed numerator is
\begin{equation}
n^2[2B-1+(t_{\rm large}-1/n)^2]=2-2h(1-s)-h^2s^2 .
\end{equation}
As $h$ grows, the right side crosses zero once for $0\leq s\leq1/2$ and is negative thereafter.
The lower bound rules out any decrease up to $h=g^{-1/2}$, while this particular trial guarantees a decrease above the positive root.
Together they bracket the onset
\begin{equation}
1+\frac{1}{\sqrt{g}}\leq n_c(s)
\leq 1+\frac{2}{1-s+\sqrt{(1-s)^2+2s^2}} .
\label{stable:onset}
\end{equation}
The lower estimate excludes every $n$ below its threshold, and the upper one provides a negative trial above its threshold.
This brackets the first possible lowering even if the unknown infimum is not monotone in $n$.
Near $s=0$, the two estimates differ only by $s^4/8+O(s^5)$, so either one gives the unrestricted threshold through cubic order,
\begin{equation}
n_c(s)=2+s+\tfrac12 s^2-\tfrac12 s^3+O(s^4)
\qquad (s\downarrow0).
\end{equation}
The first order at which unscreened angular structure can move the onset relative to the simple winding upper construction is quartic in the smaller charge fraction.

\subsubsection{Coupled External Bending and Internal Slipping}\label{std:sub1010}

\noindent
After the finite-radius example of Sec.~\ref{std:sub1000}, we now allow the brane to leave the external geodesic. At the same time, it also slips inside the internal sphere.
In graph coordinates $(\tau,v,r,\xi_1)$, the transverse distance $y=\sinh\chi$ and internal magnitudes $w_i=|Z_i|$ can depend on $(r,v)$, while the phases $\psi,\xi_2,\xi_3$ can depend on all four coordinates.
We denote this class by $\mathcal G$ and keep the same boundary holonomies, sources, and outer-cutoff prescription.
The calculation uses $x=r^2$, $K_0=x-B$, $u_i=t_i$, $e_i=1-1/H_i$, $g_i=f/H_j$ for $j\ne i$, and $h=xH$.
We put $Y=y^2$, $U=1+Y$, $W_i=w_i^2$, $W=\sum_{i=2,3} W_i$, and $D=1-\sum_{i=2,3} e_iW_i$.
\\

\noindent
At fixed $r,v$, the angular metric has constant coefficients in the torus frame.
Only the component of the $v$ tangent perpendicular to the other three tangents contributes to four-volume.
Its ambient geodesic component is already perpendicular, so additional field variation along $v$ can only raise the squared length.
The radial phase derivative likewise adds a nonnegative square after projection off the torus tangents, since the remainder is perpendicular to the meridian directions.
The electric form contains $\dd v\wedge y\,\dd y\wedge\dd\psi$, retaining only the radial derivative of $y$ and the torus derivatives of the phases.
\\

\noindent
The bivector of the two angular tangents records their signed projected areas on each coordinate plane.
Its norm is their area, so the triangle inequality (equivalently, Jensen's inequality for this norm) bounds the mean area below by the norm of the mean bivector.
The components of the bivector are constants, phase derivatives, or two-by-two determinants of phase derivatives called minors.
For these determinants, periodicity removes the contribution from fluctuations about the mean winding when integrated over the torus, as shown explicitly below.
The four-form is linear in the minors up to a constant term, so this averaging preserves the electric action and the integral winding data.
For the lower bound at a point with nonzero amplitudes, we may thus take phases with constant slopes,
\begin{align}
\xi_i&=\lambda_i\tau+l_i\xi_1,\qquad
\psi=-\omega\tau-j\xi_1,\nonumber\\
n\lambda_i,\ n\omega,\ l_i,\ j&\in\mathbb Z .
\end{align}
These winding numbers may change when the corresponding magnitude vanishes.
\\

\noindent
At fixed $(r,v)$ where the corresponding magnitudes are nonzero, the angular-minor identity follows by separating each phase into its winding and periodic parts.
For any two phases $\vartheta,\varphi\in\{\psi,\xi_2,\xi_3\}$, we write $\vartheta=a_\vartheta\tau+b_\vartheta\xi_1+\widetilde\vartheta$ and $\varphi=a_\varphi\tau+b_\varphi\xi_1+\widetilde\varphi$, where $na_\vartheta,na_\varphi,b_\vartheta,b_\varphi\in\mathbb Z$ and both remainders are periodic in $\tau$ and $\xi_1$.
The normalized average, divided by $(2\pi n)(2\pi)$, then satisfies
\begin{align}
\left\langle\partial_\tau\vartheta\,\partial_{\xi_1}\varphi
-\partial_{\xi_1}\vartheta\,\partial_\tau\varphi\right\rangle_{\tau,\xi_1}
&=a_\vartheta b_\varphi-b_\vartheta a_\varphi\nonumber\\
&\quad+\left\langle
\partial_\tau(\widetilde\vartheta\,\partial_{\xi_1}\widetilde\varphi)
-\partial_{\xi_1}(\widetilde\vartheta\,\partial_\tau\widetilde\varphi)
\right\rangle_{\tau,\xi_1}\nonumber\\
&=a_\vartheta b_\varphi-b_\vartheta a_\varphi .
\label{off17:minoraverage}
\end{align}
The average is over one full torus, $0\leq\tau<2\pi n$ and $0\leq\xi_1<2\pi$.
Each term linear in a derivative of a periodic remainder integrates to its change over one full period and hence to zero.
The two products of derivatives combine into the displayed difference of total derivatives, so their integral also vanishes.
This cancellation preserves the signed area set by the integer windings, including its sign in the electric coupling.
\\

\noindent
We define the covariant velocities $b_i=A_i+\lambda_i$ and the minors $\nu_i=j\lambda_i-\omega l_i$.
We put
\begin{align}
c_i&=e_i-H_i b_i^2/f,\quad \sigma_i=ju_i+\nu_i,\nonumber\\
p_i&=ju_iK_0+(x+q_i)\nu_i=(x+q_i)(jb_i-\omega l_i),\nonumber\\
T_i&=q_i(jK_0+\nu_i)-p_i=-jCK_0-x\nu_i .
\end{align}
After the projections and averaging, the lower DBI density is $r\sqrt{\mathcal D}|v_r|$.
With $h_i=H_iW_i$ and $E=hDY$, the meridian kinetic term and direct torus determinant are
\begin{align}
|v_r|^2&=U+fx y'^2+\frac{fU}{HD}\,\boldsymbol w'^T M\boldsymbol w',\nonumber\\
M&=\mathrm{diag}(H_2,H_3)+\frac{\boldsymbol w\boldsymbol w^T}{1-W},\nonumber\\
\mathcal D&=\left[D+\frac{\sum_{i=2,3}h_i b_i^2+E\omega^2}{f}\right]
\left[1-W+\sum_{i=2,3}h_i l_i^2+Ej^2\right]\nonumber\\
&\hspace{3mm}-\frac{(\sum_{i=2,3} h_i b_i l_i+E\omega j)^2}{f}.
\label{off:dbi}
\end{align}
The $w_iw_j$ part of $M$ follows from $\mu_1=\sqrt{1-W}$.
Here and below, primes are radial derivatives at fixed $v$.
With the orientation of the winding solution, the real Wess--Zumino density is
\begin{equation}
\left[jA-\sum_{i=2,3} q_i(jK_0+\nu_i)W_i\right]yy',
\qquad A-K_0=xf .
\label{off:wz}
\end{equation}
The fixed-phase term follows from Eq.~(\ref{sm:slipalpha}); the electric term proportional to $\dd(\mu_i^2)\wedge(\dd\xi_i+A_i\dd\tau)\wedge\mathrm{vol}_{\mathbb H^3}$ supplies $-q_i\nu_i W_i$.
In particular, an external thermal winding and an internal spatial winding enter with the opposite sign to $j\lambda_i$.
\\

\noindent
For $d_n=\min_{i=2,3}\min_{m\in\mathbb Z}|u_i+m/n|$, we take $k=\max(B,[1-d_n^2]/2)$, $K=(x-k)_+$, and
\begin{equation}
F=\tfrac12\left[jK_0Y-\sum_{i=2,3}(K+p_iY)W_i\right].
\end{equation}
To obtain a bound that integrates to endpoint values, we pair the radial tangent $(1,y',\boldsymbol w')$ with the covector
\begin{align}
b_0^*&=1-W+\left(j-\sum_{i=2,3}\sigma_i W_i\right)Y,\nonumber\\
b_y^*&=-rfy\left(j-\sum_{i=2,3} T_iW_i/(xf)\right),\nonumber\\
b_{w_i}^*&=-(K+p_iY)w_i/r .
\end{align}
Its pairing times $r$, plus Eq.~(\ref{off:wz}), equals $r+F'$ on $x>k$ and $r(1-W)+F'$ inside $x<k$.
To check the norm with the metric in Eq.~(\ref{off:dbi}), we define the positive semidefinite quadratic form
\begin{equation}
\mathcal M(\boldsymbol\zeta)=D\sum_{i=2,3} W_i\zeta_i^2/H_i
-\left(\sum_{i=2,3}W_i\zeta_i/H_i\right)^2 .
\end{equation}
Here $\boldsymbol\zeta=(\zeta_2,\zeta_3)\in\mathbb R^2$ is a test vector independent of the charges.
Weighted Cauchy--Schwarz makes $\mathcal M\ge0$ because $\sum_{i=2,3} W_i/H_i=D-(1-W)\le D$.
The inverse metric $M^{-1}_{ij}=\delta_{ij}/H_i-(w_i/H_i)(w_j/H_j)/D$ then gives the squared norm
\begin{multline}
U|b^*|_*^2=(b_0^*)^2+UfY\left(j-\sum_{i=2,3} T_iW_i/(xf)\right)^2+\frac{H}{xf}\mathcal M((K+p_iY)_{i=2,3}).
\end{multline}
We set $\mathcal P=D\sum_{i=2,3} h_il_i^2+h_2h_3(b_2l_3-b_3l_2)^2/f+E(1-W)\omega^2/f$.
The square completion is
\begin{align}
U(\mathcal D-|b^*|_*^2)
={}&U(1-W)\sum_{i=2,3} W_i\left[1-c_i-\frac{K^2}{xg_i}\right]\nonumber\\
&+Y\left(1-W-j+\sum_{i=2,3}\sigma_iW_i\right)^2\nonumber\\
&+\frac{YH}{xf}\mathcal M((p_i-K)_{i=2,3})+U\mathcal P .
\label{off:gap}
\end{align}
For a direct verification, we expand the two-by-two determinant and isolate $\mathcal P$.
The remainder consists of $(1-W)(1-\sum_{i=2,3} c_iW_i)$ and $hDY[Dj^2+\sum_{i=2,3} h_i(jb_i-\omega l_i)^2/f]$.
The mixed identity needed to complete the latter square is
\begin{align}
{}&hD\left[Dj^2+\sum_{i=2,3} h_i(jb_i-\omega l_i)^2/f\right]
-f\left[j-\sum_{i=2,3} T_iW_i/(xf)\right]^2\nonumber\\
&=\left[j-\sum_{i=2,3}\sigma_iW_i\right]^2
+\frac{H}{xf}\mathcal M(p).
\end{align}
It follows by substitution of $p_i$, $T_i$ above, $h(e_2-e_3)=u_2-u_3$, and $h=1+f$.
Finally, we obtain $H\mathcal M((K,K))/(xf)=(1-W)\sum_{i=2,3}W_iK^2/(xg_i)$.
\\

\noindent
The first term of Eq.~(\ref{off:gap}) is nonnegative by the polynomial estimate for $\Psi_i$ in the proof of Eq.~(\ref{up:equivariant}), with $K=0$ for $x<k$.
By Cauchy--Schwarz, the density thus obeys $L\geq r+F'$ outside and $L\geq F'$ inside.
After integration, the $F'$ terms are evaluated at the ends of each radial interval.
For finite $y$ at the bolt, a thermally wound field must have zero magnitude there, giving $Y\omega=0$ and $W_i\lambda_i=0$ and hence $F(r_H)=0$.
At a zero where winding changes, the corresponding coefficient in $F$ vanishes, so the neighboring intervals have matching endpoint values.
For zero residue, the compact cutoff removes the outer term, with the logarithmic taper needed for a zero-source slipping tail.
At finite residue, the prescribed outer winding has $j=1$, $\omega=0$ and $ry\to\kappa$, giving precisely the reference endpoint $\kappa^2/2$.
Subtracting the reference therefore gives the same lower bound $(B-k)/2$ at every fixed $v$, also for finite residue.
At $\kappa=0$, the axis upper-bound sequence lies in this family, giving the sharp result
\begin{equation}
\inf_{\Sigma\in\mathcal G}\operatorname{Re}\Delta\mathcal I[\Sigma]
=\min(0,[2B-1+d_n^2]/4)
\label{off:inf}
\end{equation}
within $\mathcal G$ for every real $n\geq1$ and every charge split.
At balanced charges, the first two integer infima in this class are zero, and the third is $-1/36$.
Under separate one-sheet periodicity at integer $n$, applying the angular average on the shorter torus restricts the thermal frequencies to integers and replaces $d_n$ with $\min(t_2,t_3)$; the matching upper sequence uses the same periodicity.

\section{Ten-Dimensional Action Bounds and Equality Conditions}\label{app:tenbound}

\noindent
Trial branes give an upper bound on the infimum of the action.
To obtain a lower bound even for branes that bend or fold, we bound the action of each tangent four-plane.
The integral of this local inequality leaves a term fixed by the outer boundary.
When the squared horizon radius is at least $1/2$, the reference winding solution is the only smooth, connected brane that attains equality with the prescribed singly wrapped regular end and no other ends.
At three balanced copies and zero scalar residue, the lower bound is sharp, but no smooth brane with such an end attains it.

\subsection{Action Bounds for General Ten-Dimensional Brane Shapes}\label{std:full}

\noindent
A brane that bends away from the geodesic or folds back on itself might have a smaller action than any shape considered in Sec.~\ref{std:axis}.
We compare all real, oriented D3 branes with the prescribed boundary and the same homology class, meaning that the difference between the two branes bounds a region once their ends are matched.
The comparison allows smooth caps, folds, bending into the external space, and a real gauge field on the brane.
For squared horizon radius $B\geq1/2$, the reference brane reaches the lower bound.
For the negative sharp value studied below, smooth branes with a regular anchored end can approach the value without attaining it.
\\

\noindent
A four-form bounds the real action of each brane patch for every tilt in ten dimensions.
After including the electric flux term, the integrated inequality bounds the action by a quantity fixed by the outer boundary and the relative homology class.
At three balanced copies and zero scalar residue, a smooth brane with the prescribed regular end and no other ends cannot saturate the bound at finite regulated geodesic length.
The bound constrains all those shapes, while their weights in the quantum sum require separate information.
\\

\noindent
The coordinate calculation in Appendix~\ref{compact:angular-slopes} gives the bound on tilted brane patches.
It derives the metric factors, the squares that fix the sign of the action excess, and the additional estimate for a brane reaching the horizon.
The equality test in Appendices~\ref{compact:equality-form} and \ref{std:sub1364} singles out the winding solution when its action attains the bound.

\subsubsection{Ten-Dimensional Real Action Bound at Every Charge Split}\label{std:sub1093}

\noindent
A D3 brane has a four-dimensional history with three spatial directions and one time direction.
The enclosing spacetime has ten dimensions, so even a small patch of this history can tilt in several independent directions.
An admissible embedding is a map $X:\Sigma_4\to\mathcal M_{10}$ with four worldvolume coordinates $\sigma^\alpha$, $\alpha\in\{0,1,2,3\}$, and ten target coordinate functions $X^M$, $M\in\{0,\ldots,9\}$.
Its induced metric is the four-by-four matrix
\begin{equation}
h_{\alpha\beta}(\sigma)
=\sum_{M=0}^{9}\sum_{N=0}^{9}
G_{MN}(X(\sigma))\,
\partial_\alpha X^M(\sigma)\,
\partial_\beta X^N(\sigma).
\label{full:embedding-pullback}
\end{equation}
Throughout the comparison, the surrounding metric $G_{MN}$ and electric potential $C_e$ are fixed.
Varying $X$ changes the four tangent vectors $\partial_\alpha X^M$ and hence the proper four-volume of the patch.
A bound valid for every choice of their span covers simultaneous bending in the external space and slipping in the internal space.
It applies even to a trial brane that feels a force and would move if released.
A smooth minimum under all allowed variations must also satisfy the Euler--Lagrange equations.
\\

\noindent
We want a lower bound on the real action that is independent of the interior shape.
The horizon sets the inner edge of the comparison, and in the coordinate $x=r^2$, it lies at $x=B$.
The two charge fractions enter through $u_i=t_i$ for $i=2,3$, with $B=(1-u_2)(1-u_3)$, $C=u_2u_3$, $q_i=u_i-C$, $H_i=1+q_i/x$ and $H=H_2H_3$.
The external displacement is measured by $Y=y^2$, and we use $U=1+Y$.
In the two charged internal planes, the squared radii are $W_i=|Z_i|^2=w_i^2$, so their sum $W=W_2+W_3$ measures the total internal slip.
We abbreviate the coefficients depending on radius by $K_0=x-B$, $a_i=u_iK_0/(x+q_i)$, $e_i=q_i/(x+q_i)=u_i-a_i$ and $h=xH=1+f$, and combine the angular displacements in $D=1-\sum_{i=2,3}e_iW_i$.
The bound will use a function $K$ that stays zero up to the joining radius $x=k$ and then grows linearly,
\begin{equation}
k=\max(B,1/2),\qquad K=(x-k)_+ .
\label{full:k}
\end{equation}
The electric four-form in the horizon-regular gauge, with real action density $\mathrm{vol}-C_e$, is
\begin{align}
C_e={}&\left[(A-K_0\textstyle\sum_{i=2,3} q_iW_i)\dd\tau
-\textstyle\sum_{i=2,3} q_iW_i\dd\xi_i\right]\nonumber\\
&\wedge\dd v\wedge y\,\dd y\wedge\dd\psi ,\qquad A=xf+K_0 .
\label{full:ce}
\end{align}
The derivative of $C_e$ must reproduce the physical electric five-form.
The external, scalar-gradient, and gauge contributions to its $\dd r\wedge\dd\tau$ coefficient add to $A'-2r\sum_{i=2,3}q_iW_i$, where $A'=\partial_r A$.
\\

\noindent
The wedge $\wedge$ is the antisymmetric product of forms, and the exterior derivative $\dd$ gives the field strength $\dd C_e$.
In our orientation, the coefficients of $\dd W_i\wedge\dd\tau$ and $\dd W_i\wedge\dd\xi_i$ in that field strength are $-q_iK_0$ and $-q_i$, each multiplying $\dd v\wedge y\,\dd y\wedge\dd\psi$.
The Euclidean magnetic dual contributes to the imaginary part of the action.
For a patch with oriented volume element $\mathrm{vol}$, we seek a form $\Omega=C_e+\dd P$ such that $\Omega\leq\mathrm{vol}$ on its four tangent vectors.
Subtracting $C_e$ on both sides then bounds the real action density by $\dd P$.
Stokes' theorem makes its integral depend only on the values of $P$ at the boundary, and the identity $\dd^2P=0$ ensures that the electric field strength is preserved.
\\

\noindent
A single three-form supplies the boundary term throughout the spacetime.
The global choice of $P$ satisfying $\Omega=C_e+\dd P$ is
\begin{align}
2P={}&K(1-W)\,\dd\tau\wedge\dd v\wedge\dd\xi_1\nonumber\\
&-K_0(1-\textstyle\sum_{i=2,3} u_iW_i)\,\dd\tau\wedge\dd v\wedge Y\dd\psi
\nonumber\\
&+\textstyle\sum_{i=2,3}(x+q_i)W_i\dd\xi_i\wedge\dd v\wedge Y\dd\psi .
\label{full:primitive}
\end{align}
A polar angle ceases to label a point when its circle shrinks, so we check the potential in Cartesian coordinates there.
For $Z_i=a+\mathrm{i}b$, the apparent angular singularity cancels because $W_i\dd\xi_i=a\,\dd b-b\,\dd a$.
The same cancellation gives smooth forms for the first plane, with squared radius $1-W$, and for the external plane, with angular form $Y\dd\psi$ and area form $y\,\dd y\wedge\dd\psi$.
At the center of the thermal disk, $K_0$ vanishes quadratically in proper distance, making $K_0\dd\tau$ regular.
Near this center, $K\dd\tau$ either equals $K_0\dd\tau$ or is zero, and the horizon-regular gauge preserves the internal periods even where two circles close.
For $k>B$, the formulas for $P$ on the two sides of $x=k$ agree at the join, so differentiation produces no term concentrated there.

\subsubsection{Action Bound for Tilted Brane Patches}\label{std:sub1140}

\noindent
The estimate must work even for a small patch tilted away from all the symmetry directions at once.
We first work away from the axes, where the circle angles are good coordinates.
There the differentials $E=\dd\tau$, $F=\dd\xi_1$, $G=\dd\psi$ and $J_i=\dd\xi_i+a_i\dd\tau$ describe independent angular directions, with $J_i$ accounting for the twist as one follows the thermal circle.
Each term of $\Omega$ in Eq.~(\ref{full:expanded}) contains one meridian covector, which measures a displacement of the radii $(r,y,w_2,w_3)$.
In the proper metric, these displacements are perpendicular to the angular directions.
We can therefore test the form on a general tilted plane by projecting onto mutually perpendicular groups of directions.
\\

\noindent
The form in Eq.~(\ref{full:expanded}) contains the geodesic direction $v$ in every term.
After factoring out its unit covector, the remaining directions fall into three mutually perpendicular groups: the two angles $(F,G)$, the three angles $(E,J_2,J_3)$, and the four meridian directions measuring radii and inclinations.
Each term of the remaining three-form takes one direction from each group.
To handle a general tilted three-plane, we project it onto the two-dimensional first group.
At least one unit vector $b_3$ projects to zero because the plane has three independent directions and the group has only two.
We choose perpendicular axes for the other two projections by diagonalizing the squared projection on the plane.
The resulting basis vectors are $\cos t_\alpha\,a_\alpha+\sin t_\alpha\,b_\alpha$ for $\alpha\in\{1,2\}$, with $0\leq t_\alpha\leq\pi/2$.
Here $a_1,a_2$ are orthonormal in the first group, and $b_1,b_2,b_3$ are orthonormal in its perpendicular complement.
Only the two terms containing one $a_\alpha$ survive when the form acts on this basis, and their absolute weights add to $\sin(t_1+t_2)\leq1$.
For a fixed unit vector $z=(z_F,z_G)$ in the first orthonormal block, the remaining two-form is a mixed meridian--thermal matrix.
The entries of this matrix in Eq.~(\ref{full:matrix}) use proper lengths, so its largest singular value measures the largest possible response on a unit area element.
The tilt weights sum to at most one, and a four-plane contributes only through the component of its fourth direction parallel to $v$.
A bound of one on every such matrix consequently gives the claimed inequality on every tangent four-plane.
\\

\noindent
For a fixed choice of angular directions, the calculation in Appendix~\ref{compact:angular-slopes} expresses the difference between squared volume and squared form as three terms in Eq.~(\ref{full:gap}).
Two terms are sums of squares measuring the angular mismatch and the relative tilt of the charged planes.
The first term is nonnegative provided $K^2\leq xf/H$ outside the joining radius, and this condition holds independently of the brane slopes.
\\

\noindent
The remaining scalar estimate explains why we choose the joining radius as $k=\max(B,1/2)$.
For this estimate, we write $Q_q=q_2+q_3$, $P_q=q_2q_3$, and define the radial gap $\mathcal G_k$ on $x\geq k$ by
\begin{align}
\mathcal G_k(x)
&:=\frac{xf}{H}-(x-k)^2
=2kx-k^2-\frac{x^3}{(x+q_2)(x+q_3)},\nonumber\\*
\mathcal G_k'(x)
&=2k-1+
\frac{(Q_q^2-P_q)x^2+2Q_qP_qx+P_q^2}
{(x+q_2)^2(x+q_3)^2}\geq0.
\label{full16:radial-gap}
\end{align}
The remaining question is whether the gap can ever turn negative as we move out from $x=k$.
It starts at $\mathcal G_k(k)=xf/H|_{x=k}\geq0$ because $k\geq B$ is on or outside the horizon.
Its radial derivative in Eq.~(\ref{full16:radial-gap}) has a nonnegative constant term since $k\geq1/2$, and $Q_q^2-P_q=q_2^2+q_2q_3+q_3^2\geq0$ since both charges are nonnegative.
The gap therefore starts nonnegative and never decreases, proving $K^2\leq xf/H$ at every outer radius.
Inside the joining radius, $K=0$ and the entire term containing $F=\dd\xi_1$ drops out of the physical four-form.
Projecting away that direction gives the inner form from the formal exterior bound with $K=0$. It can only decrease a patch's proper volume.
Thus, the inner patch obeys the same bound, including a crossing or a fold at the join.

\subsubsection{From Local Bounds to Complete Brane Shapes}\label{std:sub1254}

\noindent
Once each small patch obeys the volume bound, integration leaves only a term on the boundary of the brane.
We compare real, oriented branes in the same relative homology class, meaning that their difference bounds a chain when their prescribed boundaries are identified.
With a common outer cutoff and all other ends fixed or made periodic, Stokes' theorem then gives $\operatorname{Re}I/T_3\ge\int_{\partial\Sigma}P$.
The same closure at the cutoff applies to the smooth slipping profiles with a logarithmic taper and zero source before we take the cutoff to infinity.
A real gauge flux on the brane can only increase its Euclidean DBI volume density, and the constant-axion coupling contributes only an imaginary term.
On the winding boundary $W=0$, $y=\kappa/\Lambda$, and $\psi=-\xi_1$ at $\Lambda^2>k$, the primitive integrates per coordinate volume to $[\Lambda^2-k+\kappa^2(1-B/\Lambda^2)]/2$.
Subtracting the reference action gives the unrestricted real bound
\begin{equation}
\operatorname{Re}\Delta\mathcal I\ \ge\ (B-k)/2
=\min(0,(2B-1)/4)
\label{full:lower}
\end{equation}
at every finite fixed residue.
For $B\geq1/2$, the right side is zero, and the winding saddle itself realizes that value for each $\kappa$.
For $B<1/2$, a negative lower bound by itself allows either a lower-action shape or a minimum at the reference value zero.
At zero residue, a sequence supplies the missing upper bound when one charged plane is screened, meaning that $nu_i$ is an integer and a winding cancels the applied rotation there.
The actions of the axis profiles then approach $(B-k)/2$ from above, fixing the infimum.
At balanced sources and zero residue, this gives an unrestricted real infimum of zero for one or two sheets and $-1/36$ for three sheets.
For balanced sources and odd integers $n$, the result is $\min(0,(2B-1)/4)$.
A sequence can therefore fix the infimum without supplying a smooth brane at its endpoint.
\\

\noindent
For example, at three balanced copies $B=4/9$ and $k=1/2$, so the right side of Eq.~(\ref{full:lower}) is $-1/36$.
For a graph reaching the horizon, $W=|Z_2|^2+|Z_3|^2=1-\mu_1^2$ lies between zero and one.
At each $x=r^2$, we average $W$ over one period of each of $\tau$, $v$, and $\xi_1$, dividing their integral by $(2\pi n)V_1(2\pi)$.
The radial shell has width $1/2-4/9=1/18$, so its normalized mean is $\overline W=18\int_{4/9}^{1/2}\langle W\rangle_{\tau,v,\xi_1}\,\dd x$, with $0\leq\overline W\leq1$.
The shell integral of $1-W$ is therefore $(1-\overline W)/18$, and the factor $1/2$ in Eq.~(\ref{full:strict}) gives
\begin{equation}
\operatorname{Re}\Delta\mathcal I+\frac{1}{36}
\ \geq\ \frac{1-\overline W}{36},
\qquad
\operatorname{Re}\Delta\mathcal I\ \geq\ -\frac{\overline W}{36}.
\label{full22:shellmean}
\end{equation}
On the straight graph $W=0$, while at $W=1$ the radius of the wrapped circle vanishes.
A graph that achieves even half the possible action drop, $\operatorname{Re}\Delta\mathcal I\leq-1/72$, must have $\overline W\geq1/2$ by Eq.~(\ref{full22:shellmean}).
As the action tends to $-1/36$, the average of $1-W=\mu_1^2$ over the shell must tend to zero.
This is a finite change in the measurable size of the brane, and it applies to graphs that reach the horizon.
Branes that close off earlier require a separate equality test.

\subsubsection{Nonattainment by Smooth D3 Branes with Regular Anchored End}\label{std:sub1282}

\noindent
A sequence of shapes can have a well-defined limiting action even if it has no smooth limiting shape.
To decide whether a brane can actually attain the negative bound, we take $k>B$ in Eq.~(\ref{full:k}), give the geodesic a finite period, and prescribe one connected winding boundary, with no other ends contributing to the boundary term.
We allow a smooth immersed brane with a regular, singly covered end, meaning that on an open patch $x>k$ and $W<1$, the three coordinates $(v,\tau,\xi_1)$ vary independently.
These conditions hold on a collar of the fixed ultraviolet boundary, and on a source-free end which is a $C^1$ graph over the reference brane there.
The interior may have any topology.
We show that no such surface attains the global Stokes bound $(B-k)/2$.
\\

\noindent
At $x>k$ and $0<W<1$, we write $\Upsilon=\dd v\wedge\dd\tau\wedge\dd\xi_1$.
We introduce an auxiliary direction perpendicular to all ten physical directions and denote its unit covector by $\dd s$.
The brane stays in the original space, but the extra direction gives us another way to test when its tangent plane attains the bound.
The extended four-form
\begin{align}
\widetilde\Omega&=\Omega+c\,\dd s\wedge\Upsilon,\nonumber\\
c^2&=\frac{xfU}{L}(1-W)\!
\left(\sum_{i=2,3}\frac{W_i}{H_i}\right)
\left(1-\frac{HK^2}{xf}\right)>0
\label{non:aux}
\end{align}
has comass at most one.
Here $L=\sqrt{HD}$, and the radial gap in Eq.~(\ref{full16:radial-gap}) is strictly positive at $x=k>B$.
For $0<W<1$, this leaves enough room in the squared-volume estimate to accommodate the indicated positive $c^2$, as shown in Appendix~\ref{compact:equality-form}.
The restriction of the extended form to physical branes remains $\Omega$.
\\

\noindent
Suppose $\Omega$ reaches one on an ordinary oriented unit four-plane $\Pi$.
We keep three orthonormal tangents fixed and replace the fourth, $e$, by $e\cos\theta+\partial_s\sin\theta$.
The original four-form now contributes $\cos\theta$, while the auxiliary term contributes $\pm c\sin\theta$ times $\Upsilon$ evaluated on the three fixed tangents.
If this second coefficient were nonzero, one sign of a small tilt would raise the total above one, contradicting the bound on $\widetilde\Omega$.
Since $c>0$ and we can tilt any one of the four tangents, equality requires
\begin{equation}
\left.\Upsilon\right|_\Pi=0
\qquad (x>k,\ 0<W<1).
\label{non:rank}
\end{equation}
\\

\noindent
If a smooth brane attained the integrated bound at a fixed cutoff, each patch would have to attain its local bound because its excess is nonnegative.
With the cutoff removed, the same argument applies on each compact patch where the common cutoff approximations converge smoothly.
The attaining brane must have zero real flux because a nonzero real antisymmetric field strictly increases the positive-metric DBI determinant.
On the end patch, the three coordinates $v,\tau,\xi_1$ vary independently, so their volume form $\Upsilon$ is nonzero there.
Since $W<1$ on that patch, Eq.~(\ref{non:rank}) leaves only $W=0$.
The brane's stationary equation now determines whether the charged displacement can reappear farther inward.
In local graph coordinates, the area provides all second derivatives, with a positive coefficient for each nonzero covector acting on normal displacements.
The electric force $\dd C_e$ involves only first derivatives of the embedding and leaves this property, called ellipticity, intact.
With analytic coefficients, the stationary shape has convergent local power series~\cite{morrey}.
\\

\noindent
At finite $n$, the physical DBI--WZ equations have analytic coefficients in regular coordinates, including at a polar axis or the bolt.
The corner at $x=k$ belongs to the auxiliary bound and leaves the stationary equations smooth there.
The conclusion applies to smooth immersed branes and leaves open singular limits, including generalized surfaces known as integral currents.
\\

\noindent
A convergent power series for a scalar is fixed by its values in any open neighborhood.
Continuing across overlapping neighborhoods, an analytic scalar that is zero on one open patch stays zero on the whole connected component.
Thus, $W=|Z_2|^2+|Z_3|^2$ vanishes from the anchored end to any smooth cap on that component.
\\

\noindent
The anchored component must therefore stay at $W=0$.
In this slice its relative action is at least zero by Eq.~(\ref{sp:omega}), whose bolt-regular primitive begins with $(x-B)\dd\tau\wedge\dd v\wedge\dd\xi_1/2$.
Each additional closed component also has nonnegative real action by Eq.~(\ref{full:primitive}).
Their sum cannot reach $(B-k)/2<0$.
At three balanced copies and $\kappa=0$, the limiting value $-1/36$ is therefore unattainable even by a brane that closes smoothly in the interior.
The argument compares total actions at common fixed sources and finite periodic geodesic length.
For an infinite geodesic, a localized positive excess of fixed size divided by a length tending to infinity tends to zero.
An equality of action densities in that limit would allow such a localized excess.
\\

\noindent
For $B\geq1/2$, the bound is zero, and the reference brane attains it.
Equality in the remaining tangent-plane estimate fixes $ry\exp[\mathrm{i}(\psi+\xi_1)]$ to its prescribed boundary value $\kappa\exp(\mathrm{i}\varphi_0)$.
Thus, the smooth complete brane in this class is the winding leaf, up to parametrization and gauge at fixed holonomies, and is straight when $\kappa=0$.
Even the sharp action bound does not determine which configurations have nonzero weight on the integration contour or overlap with both cap states.

\subsection{Regularity at Joining Surface}

\noindent
The radius $x=k$ divides the calculation into two regions, and the brane is free to cross it.
Stokes' theorem expresses the integral of a derivative over either region in terms of its boundary.
The shared surface appears twice with opposite orientations and the same value of $P$, so its two contributions cancel.
{A brane can also fold back or lie along the join, so we set $u=x\circ X-k$ on its own parameter space.
There $K=u_+=\max(u,0)$ has weak derivative $\dd u_+=\mathbf 1_{\{u>0\}}\dd u$, where the indicator selects the outer side.
On $u=0$, points with $\dd u\ne0$ form locally a hypersurface of zero four-dimensional volume, and at the remaining points $\dd u=0$.
Thus, even a patch lying along the join gives the same tangential form from either side and adds no flux.}
At genuine polar axes, the Cartesian expressions for the primitive give a single regular value, so collapsed coordinate circles create no additional boundary integral.

\subsection{Metric Blocks and Angular Slopes}\label{compact:angular-slopes}

\noindent
We use the angular covectors $E=\dd\tau$, $F=\dd\xi_1$, $G=\dd\psi$ and $J_i=\dd\xi_i+a_i\dd\tau$ for $i=2,3$, introduced in Appendix~\ref{std:sub1140}.
All calculations are first made outside the axes of the circles.
The four-form $\Omega=C_e+\dd P$ follows by applying the exterior derivative to Eq.~(\ref{full:primitive}).
For $x>k$, direct differentiation gives
\begin{align}
\Omega={}&\dd v\wedge\big[
\alpha\wedge E\wedge F+\gamma\wedge E\wedge G
+\textstyle\sum_{i=2,3}\delta_i\wedge J_i\wedge G\big],\nonumber\\
\alpha={}&r(1-W)\dd r-K\textstyle\sum_{i=2,3} w_i\dd w_i,\nonumber\\
\gamma={}&D[-rY\dd r+xfy\,\dd y],\nonumber\\
\delta_i={}&rW_iY\dd r+xW_i y\,\dd y+(x+q_i)w_iY\dd w_i .
\label{full:expanded}
\end{align}
Inside the join, $B<x<k$, the first term drops out because $K$ vanishes there, giving $\alpha=0$.
To compare a tilted patch with its physical volume, we must convert the angular coordinate increments to proper lengths.
Writing $L=\sqrt{HD}$, we denote by $s_v,s_F,s_G,s_E,s_{J_i}$ the factors that perform this conversion in the indicated mutually perpendicular directions,
\begin{align}
s_v^2&=LxU,&s_F^2&=(1-W)/L,&s_G^2&=LxY,\nonumber\\
s_E^2&=fD/L,&s_{J_i}^2&=H_iW_i/L.&&
\end{align}
The meridian metric $G_m$ in coordinates $(r,y,w_2,w_3)$ has the following block form, with $i,j\in\{2,3\}$ in its charged-plane block $M$:
\begin{align}
G_m={}&\operatorname{diag}\big(L/f,Lx/U,M/L\big),\nonumber\\
M_{ij}={}&H_i\delta_{ij}+w_iw_j/(1-W).
\end{align}
Moving in either charged plane changes the radius $\sqrt{1-W}$ of the first plane, which couples the two displacements in $M$.
We need $M^{-1}$ to measure lengths of covectors such as $\alpha$ and $\det M$ to measure volume.
\\

\noindent
On the chart $W<1$, the coupling changes only one direction of the diagonal matrix $\mathsf H=\operatorname{diag}(H_2,H_3)$.
With $\boldsymbol w=(w_2,w_3)^T$, we have $M=\mathsf H+\boldsymbol w\boldsymbol w^T/(1-W)$ and $D=1-W+\boldsymbol w^T\mathsf H^{-1}\boldsymbol w$.
In particular, $M\mathsf H^{-1}\boldsymbol w=D\boldsymbol w/(1-W)$.
This gives the correction along that direction needed to invert $M$,
\begin{equation}
M^{-1}=\mathsf H^{-1}
-\frac{\mathsf H^{-1}\boldsymbol w\boldsymbol w^T\mathsf H^{-1}}{D},
\qquad
\det M=\frac{HD}{1-W}.
\label{full17:meridianinverse}
\end{equation}
For the determinant, we divide out the diagonal metric on both sides of $M$ to obtain $\mathsf H^{-1/2}M\mathsf H^{-1/2}=1+\boldsymbol t\boldsymbol t^T/(1-W)$ with $\boldsymbol t=\mathsf H^{-1/2}\boldsymbol w$.
Its two eigenvalues are $1$ and $1+|\boldsymbol t|^2/(1-W)=D/(1-W)$, since the added matrix changes only lengths along $\boldsymbol t$.
Their product times $\det\mathsf H=H$ gives the stated determinant, including the case $\boldsymbol t=0$.
At $W=1$, the first circle closes, so lengths there must be computed in regular Cartesian coordinates.
\\

\noindent
As shown in Appendix~\ref{std:sub1140}, the estimate on any four-plane reduces to the size of a mixed two-form.
For each unit angular vector $z=(z_F,z_G)$ in the orthonormal block associated with $(F,G)$, this two-form has one meridian index and one thermal index.
The choice of proper metric on both groups is essential because the coordinates have different physical lengths.
Explicitly, we write $\widehat\eta=G_m^{-1/2}\eta$ for the coefficient columns of meridian covectors.
Its $4\times3$ block is
\begin{equation}
\frac{1}{s_v}
\left[
\frac{z_F\widehat\alpha/s_F+z_G\widehat\gamma/s_G}{s_E},
\frac{z_G\widehat\delta_2}{s_Gs_{J_2}},
\frac{z_G\widehat\delta_3}{s_Gs_{J_3}}
\right].
\label{full:matrix}
\end{equation}
The three columns give the response to each of the three thermal-group directions for this choice of $z$.
Reversing the order of the two test vectors reverses the sign of a two-form, so the other block of its skew matrix is the negative transpose.
\\

\noindent
For fixed $z$, the largest magnitude of the two-form on a unit parallelogram is its comass.
The mixed matrix stretches most strongly by its largest singular value, as the next calculation shows.
The tilt weights sum to at most one, so no tilted combination can exceed the largest value obtained by varying $z$.
Finally, any four-plane has three orthonormal directions perpendicular to $v$.
Only the component of the fourth parallel to $v$ contributes to the four-form, and this component is largest for perfect alignment.
\\

\noindent
The singular-value statement can be verified without restricting the remaining two-plane to one vector in each block.
For the mixed matrix $\mathbb B$ displayed in Eq.~(\ref{full:matrix}), the skew-symmetric coefficient matrix of the contracted two-form and its square are
\begin{equation}
\mathbb A=\begin{pmatrix}0&\mathbb B\\-\mathbb B^T&0\end{pmatrix},
\qquad
-\mathbb A^2=\begin{pmatrix}
\mathbb B\mathbb B^T&0\\0&\mathbb B^T\mathbb B
\end{pmatrix}.
\label{full:skewnorm12}
\end{equation}
For any orthonormal vectors $q_1,q_2$, the area response obeys $|q_1^T\mathbb A q_2|\le\|\mathbb A\|=s_{\max}(\mathbb B)$, as follows by squaring the matrix in the display.
The unit left and right singular vectors that give the largest stretching of $\mathbb B$ sit in perpendicular blocks and attain this bound.
This computes the largest response over all two-planes, even though an attaining plane happens to use one vector from each block.
Together with the two-angle decomposition, the result therefore covers patches tilted away from the symmetric brane.
\\

\noindent
We can now test the area ratio by varying ordinary angular slopes.
When $E(T)$ and $F(S)$ are nonzero, rescaling the two vectors to $E(T)=F(S)=1$ leaves the ratio of form to volume unchanged.
We write $J_i(T)=a_i+\lambda_i$ and $G(S)=-j$ for arbitrary real slopes $j,\lambda_i$ and recover the omitted directions by continuity.
The last free direction is the meridian tangent, tested by the covector $r b=\alpha-j\gamma-j\sum_{i=2,3}(a_i+\lambda_i)\delta_i$.
With $\beta_i=a_i+\lambda_i$, we set
\begin{align}
c_i&=e_i-H_i\beta_i^2/f, &g_i&=fH_i/H,\nonumber\\
p_i&=j(x+q_i)\beta_i, &\sigma_i&=j(u_i+\lambda_i),\nonumber\\
T_i&=j q_i(K_0+\lambda_i)-p_i.&&
\end{align}
The angular determinant is
\begin{equation}
\mathcal D=(1-\textstyle\sum_{i=2,3} c_iW_i)(1-W+j^2hDY).
\end{equation}
The product of the four vector norms is $r\sqrt{\mathcal D}$ times the meridian norm with squared metric $G_* =\operatorname{diag}(U,fx,fUM/(HD))$.
The change of meridian normalization is the scalar rescaling $G_*=(fU/L)G_m$, with $L=\sqrt{HD}$, and it does not restrict the meridian tangent vector.
For the normalized choices $E(T)=F(S)=1$, the remaining angular norm product is
\begin{equation}
s_v^2|T|^2|S|^2=\frac{xfU}{L}\mathcal D,
\qquad
|r b|_{G_m^{-1}}^2=\frac{xfU}{L}|b|_*^2 .
\end{equation}
The same positive multiplier $xfU/L$ appears on both sides, so it cancels when comparing the form with the volume of the patch.
What remains to prove is the sign of a single difference, $\mathcal D-|b|_*^2$.
Expanding it groups the angular slopes into the following terms,
\begin{align}
U(\mathcal D-|b|_*^2)
={}&U(1-W)\sum_{i=2,3}W_i[1-c_i-K^2/(xg_i)]\nonumber\\
&+Y[1-W-j+\textstyle\sum_{i=2,3}\sigma_iW_i]^2\nonumber\\
&+\frac{YH}{xf}\mathcal M((p_i-K)_{i=2,3}),\nonumber\\[-2pt]
\mathcal M(\boldsymbol\zeta)={}&D\sum_{i=2,3}W_i\zeta_i^2/H_i-(\textstyle\sum_{i=2,3} W_i\zeta_i/H_i)^2.
\label{full:gap}
\end{align}
Here $\boldsymbol\zeta=(\zeta_2,\zeta_3)$ is any real test vector, $|b|_*^2=b^TG_*^{-1}b$, and $\sum_{i=2,3}W_i/H_i=D-(1-W)$ gives $\mathcal M\ge0$ as detailed below.
To obtain the mixed term, we substitute $M^{-1}_{ij}=\delta_{ij}/H_i-(w_i/H_i)(w_j/H_j)/D$ and $T_i=j(e_i xf-x\beta_i)$.
With $S=\sum_{i=2,3}W_i\beta_i$ and $V=\sum_{i=2,3}W_iH_i\beta_i^2$, the needed identity is
\begin{multline}
hD(D+V/f)-f(D+S/f)^2-(D-S)^2
=\frac{h}{f}(DV-S^2),
\end{multline}
which follows from $h=f+1$.
\\

\noindent
When a brane tilts into both charged planes, the two slopes enter the same quadratic form and may have different signs.
We can isolate the contribution from changing their relative tilt by expanding the final square in $\mathcal M$.
For $\boldsymbol\zeta=(\zeta_2,\zeta_3)\in\mathbb R^2$, the identity $D=1-W+W_2/H_2+W_3/H_3$ gives
\begin{equation}
\mathcal M(\boldsymbol\zeta)
=(1-W)\sum_{i=2,3}\frac{W_i}{H_i}\zeta_i^2
+\frac{W_2W_3}{H_2H_3}(\zeta_2-\zeta_3)^2\ge0 .
\end{equation}
Equal slopes remove the last square, leaving a nonnegative cost proportional to the squared radius $1-W$ of the wrapped circle.
Opposite slopes increase that square whenever both charged-plane radii are nonzero.
The same sign bound holds when any circle closes because all the weights have nonnegative limits.
Here $\zeta_i$ labels a trial slope and $t_i$ denotes a background charge parameter.
\\

\noindent
Eq.~(\ref{full16:radial-gap}) gives $\mathcal G_k=xf/H-(x-k)^2\geq0$ for $x\geq k$.
This is the only purely radial inequality needed in the outer region.
The remaining dependence on the thermal slopes is a sum of squares.
\\

\noindent
The coefficients in the first line of Eq.~(\ref{full:gap}) can now be written directly as a sum of nonnegative terms.
For $x>k$ and $i\in\{2,3\}$, the identities $1-e_i=1/H_i$, $g_i=fH_i/H$, and $K=x-k$ give
\begin{equation}
1-c_i-\frac{K^2}{xg_i}
=\frac{H\mathcal G_k(x)}{xfH_i}
+\frac{H_i\beta_i^2}{f}\geq0.
\label{full16:coefficient-gap}
\end{equation}
All denominators are positive for $x>k$.
At a polar axis or the bolt, we use regular Cartesian coordinates, and at $x=k>B$ we use the limits on either side.
Inside the join, simply setting $K=0$ in the exterior formula leaves a term $\alpha=r(1-W)\dd r$ multiplying $F$. However, the actual inner coefficient is zero.
Projecting each tangent vector perpendicular to $F$ removes exactly this unwanted term.
\\

\noindent
This projection shortens, or preserves, each vector.
Its four singular values on the tangent plane are at most one, so their product cannot increase the four-volume.
The bound for the projected patch therefore bounds the inner form on the original patch, including its limits at an axis and at the join.
\\

\noindent
Inside the join we can also reverse the $F$ direction without changing any proper length.
The formal $K=0$ form and its reflection are $\Omega\pm r(1-W)\,\dd v\wedge\dd r\wedge E\wedge F$, and both have comass at most one.
Bounding both signs forces the gap between the patch volume and $\Omega$ to be at least the absolute value of the extra term.
On a horizon-reaching graph, $(\tau,v,r,\xi_1)$ are its coordinates and $r\,\dd r=\dd x/2$, so the integrated action excess above the Stokes bound is at least
\begin{equation}
\frac{1}{2}\int_B^k\!\dd x\,\langle 1-W\rangle_{\tau,v,\xi_1} .
\label{full:strict}
\end{equation}
The average in Eq.~(\ref{full:strict}) is over $0\le\tau<2\pi n$, $0\le v<V_1$, and $0\le\xi_1<2\pi$, divided by $(2\pi n)V_1(2\pi)$.
The estimate holds for arbitrary graph coordinate dependence.
It is strict when the wrapped circle has positive radius on a set of nonzero measure in the inner interval.
For balanced $n=3$, this interval is $4/9<x<1/2$.
\\

\noindent
For the balanced third replica, the integral on the right of Eq.~(\ref{full:strict}) is $(1-\overline W)/36$.
Combining it with the unrestricted bound in Eq.~(\ref{full:lower}) gives Eq.~(\ref{full22:shellmean}) for a horizon-reaching graph.
A brane closing off above the horizon requires an equality test on general tangent planes.

\subsection{Auxiliary Form and Pointwise Equality}\label{compact:equality-form}

\noindent
In Appendix~\ref{std:sub1282}, we added a perpendicular auxiliary direction $s$ to test equality for any smooth anchored end.
The extra piece modified the form by $c\,\dd s\wedge\Upsilon$, with $\Upsilon=\dd v\wedge\dd\tau\wedge\dd\xi_1$.
Its coefficient in Eq.~(\ref{non:aux}) is determined by the strictly positive part of the meridian estimate when $x>k>B$ and $0<W<1$.
To see how much room there is for the added component, we subtract the squared norm of the meridian covector from the squared volume factor for fixed angular vectors $T,S$, obtaining
\begin{equation}
\frac{xfU}{L}\,E(T)^2 F(S)^2(\mathcal D-|b|_*^2).
\end{equation}
Here $b$ and $\mathcal D$ are evaluated on the unit-coordinate slopes $T/E(T)$ and $S/F(S)$.
The first term in Eq.~(\ref{full:gap}) already provides $c^2E(T)^2F(S)^2$ of this difference, since $1-c_i-K^2/(xg_i)\ge(1-HK^2/(xf))/H_i$.
This covers the entire squared norm of the new component, which adds independently because $s$ is perpendicular to every physical direction.
The plane estimate thus extends to the enlarged meridian space and, by continuity, to vanishing angular projections and polar axes.
For $x>k>B$, $c^2$ is strictly positive when $0<W<1$, because $xf/H-(x-k)^2$ is positive at $k$ and never decreases.
\\

\noindent
The local excess is the DBI density, including any real flux, minus the pullback of $\Omega$.
It is nonnegative, so a strictly positive contribution from one patch cannot cancel in the integral.
At common cutoff $\Lambda^2>k$, the integral divided by $(2\pi n)(2\pi)V_1$ is exactly $\operatorname{Re}\Delta\mathcal I-(B-k)/2$, since $\Omega-C_e=\dd P$ gives the same boundary term for both branes.
At infinity, this identity uses the prescribed boundary completion, or cutoff shapes that reproduce the completed action and converge smoothly on compact patches.
Equality would then force the excess to vanish on every compact patch of the limiting smooth shape.
A sequence of decreasing actions alone provides no such smooth limit.

\subsection{Rigidity for \texorpdfstring{$k=B$}{k = B}}\label{std:sub1364}

\noindent
For $B\geq1/2$, a smooth brane attains the bound, and equality lets us identify its shape from its regular end.
For these values of $B$ and finite $n$, the auxiliary coefficient in Eq.~(\ref{non:aux}) is strictly positive wherever $0<W<1$ and $x>B$.
Indeed, $xf/H-(x-B)^2$ vanishes at $B$ and has derivative $2B-1+[x(1-H^{-1})]'$.
This is positive if $B>1/2$, and at $B=1/2$ at least one $q_i>0$ makes the second term strictly positive.
Thus, any connected smooth regular-ended saturating brane has $W=0$ throughout, by the rank test and analytic regularity.
Its only remaining equality condition is that of the six-dimensional slice in Eq.~(\ref{sp:omega}).
At each point, the two singular values of its meridian--angular matrix are $1$ and $\sqrt{f/(Uh)}<1$.
Any tilt toward the second singular direction would decrease the value of the form, since its singular value is strictly less than one.
Thus, only one oriented four-plane achieves equality at each regular exterior point.
At $y>0$, the two remaining tangent directions beyond $\partial_\tau$ and $\partial_v$ can be taken as $T_r=\partial_r-(y/r)\partial_y$ and $T_\xi=\partial_{\xi_1}-\partial_\psi$.
They are the meridian and angular tangents saturating Eq.~(\ref{p:bound}) on a winding leaf.
The function $\mathcal Z=r y\exp[\mathrm{i}(\psi+\xi_1)]$ is constant along all four directions, since $T_r(ry)=0$ and $T_\xi(\psi+\xi_1)=0$.
In external Cartesian coordinates $y\cos\psi$ and $y\sin\psi$, $\mathcal Z=r\exp(\mathrm{i}\xi_1)(y\cos\psi+\mathrm{i}y\sin\psi)$ is smooth also at $y=0$.
Thus, each connected brane reaching equality has one constant value of $\mathcal Z$ along its entire extent.
The prescribed boundary fixes that value to $\mathcal Z=\kappa\exp(\mathrm{i}\varphi_0)$ in Eq.~(\ref{p:embed}).
For nonzero $\kappa$, it fixes both $ry$ and the angular combination $\psi+\xi_1$, while for $\kappa=0$, it fixes $y=0$ and gives the straight brane.
A smooth, complete, singly wrapped brane with this regular end and no further ends therefore coincides with the prescribed winding leaf, up to parametrization and gauge at fixed flat holonomies.

\section{Fluctuation Operators and Stability Proofs}\label{app:stability}

\noindent
We test local stability by expanding the real Euclidean action in disturbances that leave the boundary sources fixed.
At zero scalar residue, the straight brane first has a negative quadratic direction at eight balanced copies and at five copies with one applied charge.
In the one-charge case at four copies, the quadratic term vanishes along one profile, and the fourth-order term is negative, so arbitrarily small disturbances along that profile already lower the action.
We also test how a nonzero scalar residue changes stability and which stationary solutions can branch analytically from the straight brane near one copy.

\subsection{Fixed Sources and Quadratic-Form Domain}

\noindent
A curvature test starts at a stationary shape, where the first derivative already vanishes.
Our winding brane satisfies the shape and gauge equations from the DBI--Wess--Zumino action in Eq.~(\ref{geom:d3action}), with its boundary term and the surrounding STU geometry fixed.
Eq.~(\ref{geom:radial-eom}) gives the radial equation on $y=\kappa/r$, transverse rotation symmetries remove linear internal forces, and zero worldvolume field strength solves the gauge equation.
The endpoint terms vanish at fixed sources as in Sec.~\ref{std:sub335}, so stationarity holds for every admissible probe variation.
\\

\noindent
We denote the collection of probe fields by $\Phi$ and its stationary value by $\Phi_0$.
A motion along the brane merely changes the coordinates used to describe its surface.
The physical shape changes are therefore the six perpendicular displacements $\vartheta^A$, $A=1,\ldots,6$, of a four-dimensional surface in ten dimensions.
The fluctuation $\Xi=(\vartheta^A,a_\alpha)$ also includes the brane's abelian gauge potential $a_\alpha$.
In local worldvolume coordinates $\sigma^\alpha$, its field strength changes by $\delta F_{\alpha\beta}=\partial_\alpha a_\beta-\partial_\beta a_\alpha$ with $\alpha,\beta\in\{0,1,2,3\}$.
We sum repeated normal indices from 1 to 6 and repeated worldvolume indices from 0 to 3 using their respective metrics.
The pure gauge transformation $a_\alpha\mapsto a_\alpha+\partial_\alpha\Lambda_{\rm g}$ uses a scalar gauge parameter $\Lambda_{\rm g}$ and is removed when it preserves the boundary connection.
At the same time, the periods fixing flat holonomies remain fixed.
The ambient metric, supergravity fields, and fermions are not varied in this bosonic probe calculation.
\\

\noindent
The first variation has the Euler--Lagrange form
\begin{equation}
\delta I_{\Phi_0}[\Xi]
=\int_{\Sigma}\mathcal E_{\Phi_0}\cdot\Xi
+\delta I_{\partial\Sigma}[\Xi]=0,
\qquad
I^{(2)}[\Xi]=\frac12\delta^2 I_{\Phi_0}[\Xi,\Xi],
\label{st8:stationaryexpansion}
\end{equation}
where $\Sigma$ is the reference worldvolume, $\mathcal E$ denotes its field equations with the integration density included, and $\delta I_{\partial\Sigma}$ includes the surface term and the variation of the boundary completion.
On this worldvolume, the coordinate ranges are $0\leq\tau<2\pi n$, $r_H\leq r<\infty$, and $0\leq\xi_1<2\pi$, while $v\in\mathcal V_{\rm geo}$, with $\mathcal V_{\rm geo}=\mathbb R$ on the complete geodesic or $\mathcal V_{\rm geo}=[0,V_1)$ with identified endpoints for the periodic regulator of length $V_1>0$.
The equations $\mathcal E_{\Phi_0}=0$ remove the bulk term, and admissibility removes the endpoint term.
For the radial modes below, the convention is $I^{(2)}=(T_3V/2)\mathcal Q$, so $T_3V\mathcal Q$ is the Hessian evaluated twice on the mode, and $V$ is its coordinate volume in the three wrapped directions.
The real part of this Hessian controls the real variational sign; the full complex second variation also contains the imaginary Wess--Zumino terms discussed in Appendix~\ref{std:sub1742}.
\\

\noindent
The sign inference in Eq.~(\ref{st7:negativepath}) only requires control of the remainder along the chosen admissible path.
We write $\mathfrak h_\Xi=-\delta^2\operatorname{Re}I_{\Phi_0}[\Xi,\Xi]>0$ and denote that remainder by $r_\Xi(t)$, so $r_\Xi(t)/t^2\to0$ as $t\to0$ for fixed $\Xi$.
There is therefore a number $t_0>0$ such that
\begin{align}
|r_\Xi(t)|&\leq\frac{\mathfrak h_\Xi t^2}{4},
\qquad 0<|t|<t_0,\nonumber\\*
\operatorname{Re}I[\Phi_0+t\Xi]-\operatorname{Re}I[\Phi_0]
&\leq-\frac{\mathfrak h_\Xi t^2}{4}<0 .
\label{dyn14:negativecertificate}
\end{align}
The trial can be off shell because any admissible shape with a smaller action disproves minimality.
Here $t_0$ depends on the disturbance and its support, so the estimate only applies along this path.
A finite deformation can still disprove global minimality when the quadratic test finds no negative direction.
\\

\noindent
An off-shell disturbance obeys the prescribed boundary conditions, topology, and regularity requirements but may have a nonzero restoring force.
Testing only nearby solutions would omit such disturbances.
Differentiating the field equations along a family of solutions gives $\mathscr J_{\rm lin}\Xi=0$, the homogeneous Jacobi equation for the linearized operator $\mathscr J_{\rm lin}$ at $\Phi_0$.
On its operator domain, the Hessian, including its boundary term, pairs $\Xi$ with $\mathscr J_{\rm lin}\Xi$, so the tangent to that family has zero quadratic action.
A negative eigenvalue of the real self-adjoint Hessian instead gives a negative quadratic direction. However, any admissible trial with negative quadratic action already establishes lowering.
\\

\noindent
The Hessian is the bilinear second variation of the action about a stationary embedding; its quadratic form is evaluated on a fluctuation twice.
A negative direction means an admissible fluctuation with negative real quadratic action, without requiring a normalizable eigenfunction on the infinite geodesic.
A zero mode is a nonzero solution of the linearized stationary equation with the prescribed boundary conditions.
In contrast, a marginal mode is a zero mode at a parameter value where stability can change.
The distinction matters because a homogeneous mode should be defined per unit geodesic length even when it is not square integrable on the full noncompact worldvolume.
\\

\noindent
In the sector with zero momentum around the wrapped internal circle, the slipping fields have the asymptotic form $w(r)=[J\ln(r/\mu)+b_\infty]/r+o(r^{-1})$, where $\mu>0$ is an arbitrary reference scale in the logarithm, and $J$ is the coefficient interpreted as the boundary source.
The fixed-source problem studied here sets $J=0$ and allows the response coefficient $b_\infty$ to vary.
The two radial falloffs coalesce because the asymptotic scalar mass saturates the Breitenlohner--Freedman (BF) bound, the lower mass-squared bound compatible with stability in anti-de Sitter space.
In the normalization used below, a source-free tail contributes $|b_\infty|^2/2$ to the nonlinear action and $|b_\infty|^2$ to its quadratic form.
The absolute squares include both real Cartesian components of a charged fluctuation and reduce to ordinary squares for the real fixed-phase trials below.
This convention is equivalent to approximating the tail with smooth functions that vanish at a distant radial cutoff, then taking the common-cutoff limit.
Nonzero internal-circle momentum raises the asymptotic mass and uses the corresponding faster normalizable falloff, with its source likewise fixed to zero.
\\

\noindent
The finite BF endpoint contribution can be seen directly without assigning a value to an infinite difference of bulk integrals.
For finite radial cutoffs $r_H<R_0<R_1$, we set $u=r w$ and $s=\ln r$.
The substitution gives $r^2w'=\partial_su-u$, while $2\operatorname{Re}(\bar u\,\partial_su)=\partial_s|u|^2$ turns the mixed term into a boundary derivative, with the bar denoting complex conjugation.
The asymptotic quadratic density therefore obeys
\begin{equation}
\int_{R_0}^{R_1}(r^3|w'|^2-r|w|^2)\,\dd r
=\int_{\ln R_0}^{\ln R_1}|\partial_su|^2\,\dd s
-[|u|^2]_{\ln R_0}^{\ln R_1}.
\label{st2:bfclosure}
\end{equation}
A small slope spread over a very long tail need not make its total quadratic cost small.
If $u$ starts at $b_\infty$ and falls to zero over a logarithmic width $L$, the derivative term in Eq.~(\ref{st2:bfclosure}) is $O(|b_\infty|^2/L)$.
The boundary difference contributes exactly $+|b_\infty|^2$ at these endpoints, regardless of how wide the taper is.
We first choose the starting radius large enough to suppress the corrections to the asymptotic density, then increase $L$.
The surviving cost is $|b_\infty|^2$ in $\mathcal Q$ and half as much in the action with the stated normalization.
Choosing a different boundary condition at the BF bound would change which fluctuations are being compared.
\\

\noindent
The allowed response belongs to the renormalized quadratic-form domain, which need not coincide with the ordinary Euclidean $L^2$ domain.
For $w\sim b_\infty/r$ with $b_\infty\ne0$, the unrenormalized radial norm $\int_{r_H}^{\infty}r|w|^2\,\dd r$ diverges logarithmically, although the boundary-completed form in Eq.~(\ref{st2:bfclosure}) is finite.
Consequently, a regular source-free radial zero is not automatically an eigenfunction in that unrenormalized norm.
The negative tests obtained below with compact radial and geodesic support belong to either domain and do not rely on admitting such a non-square-integrable tail.
\\

\noindent
The asymptotic exponents can also be derived directly from the full charged-mode potential.
The leading quadratic density for a mode of internal momentum $h_1$ is $r^3|w'|^2+r(h_1^2-1)|w|^2$, because the thermal and geodesic momentum terms are suppressed by $r^{-2}$ relative to the constant mass term.
The substitution $w=r^{-\Delta}$ in its stationary equation gives
\begin{equation}
\Delta(2-\Delta)+h_1^2-1=0,
\qquad \Delta_\pm=1\pm|h_1|.
\label{st3:chargedfalloffs}
\end{equation}
For $h_1\ne0$, the fixed-source condition removes the slower branch and retains $r^{-1-|h_1|}$.
For $h_1=0$, the repeated root produces the second solution $r^{-1}\ln r$, whose coefficient is the source $J$ defined above.
The boundary prescription is therefore determined separately in each harmonic rather than inferred from the static mode alone.

\subsection{Radial Variations at Fixed Sources}

\noindent
An arbitrary small disturbance can be decomposed into waves that wind around the two circles and vary along the geodesic.
The integers $m,h_1\in\mathbb Z$ count oscillations around the thermal and internal circles, respectively.
The geodesic wave number $\ell$ can be any real number on an infinite line, while on a periodic line of regulated length $V_1$ the condition is $\ell V_1/(2\pi)\in\mathbb Z$.
We use $x=r^2$, and a prime on a radial profile denotes differentiation with respect to $r$ unless otherwise specified.
At zero scalar residue ($\kappa=0$), the charged mode $Z_i=w(r)\exp[\mathrm{i}(m\tau/n+h_1\xi_1+\ell v)]$ has radial kinetic coefficient $g=f/H_j$.
In the radial measure $r\,\dd r$, its real potential is
\begin{align}
V_{m,h_1,\ell}={}&-\frac{x+2q_i}{x+q_i}+\frac{H_i}{f}(A_i+m/n)^2
+H_i h_1^2+\frac{\ell^2}{xH_j}.
\label{cont:reV}
\end{align}
\\

\noindent
The field $Z_i$ combines the two Cartesian displacements in internal plane $i\in\{2,3\}$, and $j$ labels the other plane.
The integers $m$ and $h_1$ follow from single-valuedness under $\tau\mapsto\tau+2\pi n$ and $\xi_1\mapsto\xi_1+2\pi$, respectively.
One thermal circuit changes the phase of the wave by $2\pi m$, so its coordinate rotation rate is $m/n$.
The local rate seen by the charged field also contains the imposed connection, giving $D_\tau Z_i=(\partial_\tau+\mathrm{i}A_i)Z_i=\mathrm{i}(m/n+A_i)Z_i$.
A negative winding can therefore reduce this part of the cost at radii where $A_i$ is positive.
The function $w(r)$ is smooth in a regular polar chart at the horizon and obeys the fixed-source condition just specified at infinity.
The magnetic Wess--Zumino term linear in the geodesic momentum $\ell$ contributes only to the imaginary part.
The real part depends on $\ell$ through the nonnegative last term of Eq.~(\ref{cont:reV}), so nonzero geodesic momentum cannot lower it below its value at $\ell=0$ for the same radial profile.
\\

\noindent
The quadratic form associated with this potential is the boundary completion of $\int_{r_H}^{\infty}r[g|w'|^2+V_{m,h_1,\ell}|w|^2]\,\dd r$, with the normalization in Eq.~(\ref{st8:stationaryexpansion}).
Its radial differential operator and first variation, for an admissible radial test $\upsilon$, are
\begin{align}
\mathcal K w&=-\frac1r\partial_r(rg\,\partial_rw)+V_{m,h_1,\ell}w,\nonumber\\
\delta\mathcal Q[w](\upsilon)
&=2\operatorname{Re}\int_{r_H}^{\infty}r\,\upsilon^*\mathcal K w\,\dd r
+[2rg\operatorname{Re}(\upsilon^*w')]_{r_H}^{\infty}
+\delta\mathcal B_{\rm BF},
\label{st8:radialvariation}
\end{align}
where the boundary contribution is $\mathcal B_{\rm BF}=|b_\infty|^2$ for the $h_1=0$ source-free response and zero for faster decay.
For a variation $\upsilon\sim\delta b_\infty/r$, the source remains fixed even though the amplitude of the response changes.
For $w\sim b_\infty/r$, integration by parts then gives $-2\operatorname{Re}(\delta b_\infty^*b_\infty)$ at the outer end.
Varying $|b_\infty|^2$ supplies the opposite term, and regularity removes the term at the bolt.
The interior equation for a stationary direction of this real quadratic action is consequently $\mathcal K w=0$.
A stationary disturbance of the complex action must also account for any imaginary coupling.
A single admissible profile with $\mathcal Q<0$, on the other hand, suffices to exhibit a decrease in the real action.
\\

\noindent
A positive radial comparison function controls all harmonics at every split for $1\le n\le4$.
At single charge, a regular zero mode occurs at $n=4$.
Along this mode, the quartic action is negative, $-\varepsilon^4/20$ in our normalization.
The Hessian itself acquires a negative direction for every $n>4$, as shown in Eq.~(\ref{st12:endpoint}).
At balance, the nonnegativity bound extends through $n=7$.
The neutral bending form is a sum of squares.
Its sole formal zero shifts the prescribed scalar residue.
Internal rotations forbid quadratic mixing with the charged modes, and the worldvolume Maxwell form is nonnegative at fixed holonomies.
These fields exhaust the physical bosonic probe fluctuations.
\\

\noindent
At $n=8$, a negative radial trial remains negative under a broad compact geodesic envelope.
At balance, the first integer with a negative direction of the real bosonic Hessian is therefore eight.
At single charge, a branch of horizon-reaching saddles bifurcates on the $n<4$ side.
Its action above the straight probe is $5(1/n-1/4)^2/4+O((1/n-1/4)^3)$ near the bifurcation (\ref{ind13:subcritical}).
For balanced replicas three through seven, the known lower-action constructions use finite-amplitude deformations.
At the same time, the quadratic form has no negative direction.
This statement does not claim a uniform nonlinear neighborhood of stability in an unspecified norm on the noncompact worldvolume.
A smooth analytic branch continued from the one-sheet straight probe remains straight by injectivity of its fixed-source Jacobi operator (Appendix~\ref{std:sub1775}).
\\

\noindent
Finite residue also permits nonlinear comparisons.
Within the stated fixed-boundary class, the winding brane is the unique smooth complete connected minimizer with the prescribed regular singly wrapped end and no additional ends when $B\ge1/2$, modulo parametrization and gauge at fixed holonomies, as established in Appendix~\ref{std:sub1364}.
At an interior charge split, the static extremal throat mass obeys
\begin{equation}
m_{\rm eff}^2L_2^2=-\frac14-\frac{s_j}{4s_i[1+\kappa^2/(s_i s_j)]}.
\label{l:bf}
\end{equation}
This produces compact negative real variations for sufficiently large finite $n$.
At one charge, $n=3$ and $\kappa=1/10$, Eq.~(\ref{reg:n3cap}) yields a smooth trial with $\Delta{\cal I}<-1/45$.

\subsection{Stationary Radial Profiles Reaching Horizon}\label{std:sub1367}

\noindent
We now restrict the comparison to stationary branes that reach the horizon with zero scalar residue.
The external shape stays on the geodesic, and the only allowed change is a single real, static, horizon-regular radial profile $|w(r)|<1$.
Our source-free $1/r$ tail carries the common boundary term in Eq.~(\ref{sl:taper}).
Multiplying $w$ by $\sqrt{\lambda_0}$ changes its size and keeps both ends admissible for $\lambda_0$ near one.
At a stationary profile, the action therefore has zero first derivative with respect to $\lambda_0$ there.
With $Y=gw'^2-w^2$, the second derivative of the reduced bulk density $\mathcal L/r$ along this path is
\begin{equation}
\frac{\partial^2 (\mathcal L/r)}{\partial\lambda_0^2}
=-\frac{(Y+cw^2)^2}
{4[(1-\lambda_0cw^2)(1+\lambda_0Y)]^{3/2}} .
\end{equation}
The boundary term is linear in $\lambda_0$ and contributes no curvature.
At the horizon we have $g(r_H)=0$ and $c(r_H)=t_i<1$, so the numerator square is nonzero on a whole collar for $w(r_H)\ne0$.
The alternative $w(r_H)=0$ gives the trivial regular solution by the radial equation.
Every nontrivial stationary profile in this family therefore has strictly negative curvature along the amplitude change.
The argument fixes the horizon endpoint and leaves open profiles whose wrapped circle closes above it.
\\

\noindent
Along the amplitude path the action relative to the straight brane is $\mathcal F(\lambda_0)=\Delta\mathcal I[\sqrt{\lambda_0}\,w]$.
The straight brane sits at zero amplitude and gives $\mathcal F(0)=0$.
A strictly concave curve lies below its tangent away from the contact point, so $0=\mathcal F(0)<\mathcal F(1)-\mathcal F'(1)=\mathcal F(1)$.
Thus, a nontrivial regular stationary graph in this class costs more action than the straight brane, even though a sequence losing regularity can approach a lower value.
\\

\noindent
A negative second derivative along a curved path through the space of shapes could in principle depend on how that path is parametrized.
Here the first derivative of the action at the stationary shape is zero, so changing from squared amplitude $\lambda_0$ to amplitude $1+t$ preserves the sign.
For the allowed displacement $w_t=(1+t)w$, the chain rule gives
\begin{equation}
\left.\frac{d^2}{dt^2}\Delta\mathcal I[w_t]\right|_{t=0}
=4\mathcal F''(1)+2\mathcal F'(1)
=4\mathcal F''(1)<0.
\label{st12:amplitudehessian}
\end{equation}
The rescaling leaves the logarithmic source zero while allowing the response to vary.
For sufficiently small $|t|$, the profile stays inside $|w_t|<1$.
The negative curvature thus belongs to a physical direction of the Hessian at this stationary graph.

\subsection{Horizon-Reaching Saddle Below Marginal Replica}\label{std:sub1376}

\noindent
Near the one-charge threshold, we can find a second stationary shape and test its stability.
We let the brane slip into the uncharged plane and reach the horizon.
With $d=1/n$ and $r_H=\sqrt d$, we write $g=r^2(r^2-d)/(r^2+1-d)$ and $T=\sqrt{1-w^2+g w'^2}$.
A zero-source tail has $b_\infty=\lim_{r\to\infty}rw(r)$, giving the common BF boundary term $b_\infty^2/2$.
The action and the equation for a stationary profile are
\begin{align}
\Delta\mathcal I&=\int_{r_H}^{\infty}r(T-1)\,dr+b_\infty^2/2,
\nonumber\\
(rgw'/T)'&=-rw/T .
\label{ind13:ode}
\end{align}
\\

\noindent
The Euler--Lagrange equation follows from $\partial\mathcal L/\partial w'=rgw'/T$ and $\partial\mathcal L/\partial w=-rw/T$.
Since $g$ vanishes linearly at the horizon, the finite part of that equation fixes $g'(r_H)w'(r_H)=-w(r_H)$.
Only the height $h=w(r_H)$ is free there, with initial slope $-h/g'(r_H)$ and $g'(r_H)=2d^{3/2}$.
At infinity the logarithmic source must vanish, and inserting $w=b_\infty/r+c_\infty/r^3+O(r^{-5})$ fixes $c_\infty=b_\infty/4$.
We must also check whether a stationary radial solution feels a force in a direction suppressed by this choice of profile.
A static real slip carries no phase current, and rotations in the other internal and external planes forbid any transverse first variation of the area.
The electric five-form would require two hyperbolic normal directions where one transverse variation supplies only one, while its magnetic dual lacks the external geodesic tangent.
The zero-flux gauge field satisfies its own equation, so the radial solution is stationary under the full set of probe variations in this setting.
\\

\noindent
There is another way to compare the stationary action with the straight value.
Under $w\mapsto\sqrt{t}\,w$, stationarity gives $\partial_t\Delta\mathcal I|_{t=1}=0$.
Subtracting this zero from the action cancels the boundary term, which is linear in $t$, and leaves a square,
\begin{equation}
\Delta\mathcal I=\int_{r_H}^\infty \frac{r(T-1)^2}{2T}\,dr.
\label{ind13:virial}
\end{equation}
\\

\noindent
Rescaling the squared amplitude by $t$ changes the local square root to $\sqrt{1+t(T^2-1)}$.
At $t=1$, its contribution to the first derivative is $r(T^2-1)/(2T)$, and the endpoint contributes $b_\infty^2/2$.
Subtracting this derivative cancels the endpoint and leaves $r(T-1)^2/(2T)$, which is positive wherever $T\ne1$.
The same square root has second derivative $-r(T^2-1)^2/(4T^3)$ in the radial density, and the linear endpoint term has zero second derivative.
A nontrivial regular solution starts at nonzero height $h$, so $g(r_H)=0$ gives $T(r_H)^2=1-h^2<1$.
Thus, its action lies strictly above the straight value, and either sign of a small-amplitude change lowers its action.
\\

\noindent
At $d=1/4$, the linearization of Eq.~(\ref{ind13:ode}) at $w=0$ is $(rg w')'+rw=0$, and direct substitution gives the strictly positive solution $U(r)=(1+1/(4r^2))/(2r)$.
A second solution has the form $U(r)\chi(r)$, where $(rg U^2\chi')'=0$ follows by subtracting $\chi$ times the equation for $U$ and multiplying by $U$.
For a fixed reference radius $r_0>1/2$, we choose the independent solution
\[
U(r)\chi(r)=U(r)\int_{r_0}^r\frac{\dd \xi}{\xi g(\xi)U(\xi)^2}.
\]
At the bolt, the integrand grows as $2/(\xi-1/2)$, so the independent solution diverges logarithmically there.
At infinity it behaves as $4/\xi$, producing the logarithmic source that the boundary condition excludes.
The only regular source-free radial solutions of the linearized equation are therefore multiples of $U$, with $U(1/2)=2$ and $\lim_{r\to\infty}rU(r)=1/2$.
\\

\noindent
Near $d=1/4$, we use $\delta=d-1/4$, and the amplitude coordinate $w=\varepsilon U$ to leading order.
The neutral amplitude is odd under $w\mapsto-w$.
We write $E$ for the compactified form in the derivation of Eq.~(\ref{st12:slope}); the physical quadratic action is $E/4$.
The previously computed $\partial_d E=2$ and quartic coefficient in Eq.~(\ref{st12:quartic}) give the leading terms of the reduced action
\begin{align}
\Delta\mathcal I_{\rm red}
&=\tfrac12\delta\varepsilon^2-\tfrac1{20}\varepsilon^4
+O(\delta^2\varepsilon^2+\delta\varepsilon^4+\varepsilon^6).
\end{align}
A regular solution from the horizon and a source-free solution from the outer boundary must agree in both height and slope at an intermediate radius.
Both depend smoothly on their free amplitudes there.
Matching perpendicular to the zero mode corrects $w$ by $O(\delta\varepsilon,\varepsilon^3)$, which by stationarity leaves the displayed action coefficients unchanged.
Along $U$, Green's boundary pairing and $\lim_{r\to\infty}rU=1/2$ give the remaining source $\lim_{r\to\infty}\partial_{\ln r}[rw]=2\delta\varepsilon-2\varepsilon^3/5+O(\delta^2\varepsilon,\delta\varepsilon^3,\varepsilon^5)$.
The straight branch has $\varepsilon=0$.
For a nonzero branch, dividing the zero-source condition by $\varepsilon$ gives $\varepsilon^2=5\delta+O(\delta^2)$, and $h=2\varepsilon$ to leading order gives
\begin{align}
h^2&=20\delta+O(\delta^2),&
\Delta\mathcal I&=5\delta^2/4+O(\delta^3)
\label{ind13:subcritical}
\end{align}
on the $n<4$ side.
Both signs of $w$ are related by a rotation of the uncharged plane.
\\

\noindent
The cubic source coefficient can be read directly from the radial equation at $d=1/4$.
We insert $w=\varepsilon U+\varepsilon^3Y+O(\varepsilon^5)$ in Eq.~(\ref{ind13:ode}) and write $K_U=g(U')^2-U^2=-1/(16r^6)$, so $1/T=1-\varepsilon^2K_U/2+O(\varepsilon^4)$.
The cubic equation is $(rgY')'+rY=[rg U'K_U]'/2+rUK_U/2$.
Multiplication by $U$, subtraction of $Y$ times the equation for $U$, and one integration by parts give
\[
\left[rg(UY'-U'Y)\right]_{1/2}^{\infty}
=-\frac12\int_{1/2}^{\infty}r K_U^2\,\dd r
=-\frac15 .
\]
Regularity makes the bolt contribution zero, and the surface term $[rgUU'K_U/2]_{1/2}^{\infty}$ vanishes at both ends.
At the outer end, $rU\to1/2$ and $rY=J_3\ln(r/\mu)+O(1)$ leave only $J_3/2$ in the boundary pairing.
Equating this to $-1/5$ fixes the cubic source coefficient $J_3=-2/5$.
Adding any multiple of $U$ to $Y$ changes only the allowed response and leaves this coefficient fixed.
\\

\noindent
Here $\varepsilon$ labels the mode amplitude and $\epsilon$ denotes the ultraviolet cutoff elsewhere in the paper.
The stationary condition is $0=\partial_\varepsilon\Delta\mathcal I_{\rm red}=\delta\varepsilon-\varepsilon^3/5+\cdots$, so the nonzero solution has $\varepsilon^2=5\delta+O(\delta^2)$.
Since $U(1/2)=2$, the horizon height is twice the amplitude to leading order, giving $h^2=20\delta+O(\delta^2)$ and the positive action above.
The branch is called subcritical because it appears for $\delta>0$, where the straight solution still curves upward in this channel.
\\

\noindent
The reduced action also displays the local instability of this additional stationary branch directly.
For small $\delta=d-1/4>0$, substitution of $\varepsilon^2=5\delta+O(\delta^2)$ into its analytic fixed-source amplitude Hessian gives
\begin{equation}
\left.\partial_\varepsilon^2\Delta\mathcal I_{\rm red}
\right|_{\rm branch}
=\delta-\frac35\varepsilon^2+O(\delta^2)
=-2\delta+O(\delta^2)<0 .
\label{dyn14:branchcurvature}
\end{equation}
The orthogonal profile correction in this reduction preserves the prescribed source, so this negative curvature is along an admissible deformation of the new on-shell profile.
Its action excess is nevertheless positive by Eq.~(\ref{ind13:subcritical}), and it therefore supplies neither a lower-action stationary competitor nor a local minimum.
This explicitly separates the existence of a second on-shell branch from the two stronger requirements of lower action and local stability.

\subsection{Boundary Conditions for Capped Radial Probe}\label{std:sub1408}

\noindent
At three balanced copies, there is another possible way for the brane to end smoothly.
An internal circle $\xi_1$ could shrink to a point before the brane reaches the horizon, leaving the thermal circle open.
We test this possibility for $s_2=s_3=1/2$, zero scalar residue $\kappa=0$, zero holonomy on both boundary worldvolume circles, and a single real slip $w$ with no thermal winding.
We write $w=\cos t$, $\mu_1=\sin t$, with the cap at $t=0$, $r=r_*>r_H=2/3$.
For $x=r^2$, the coefficients in the radial action are
\begin{equation}
g=\frac{(x-4/9)(x-1/9)}{x+2/9},\qquad c=\frac1{9x-1}.
\end{equation}
Using $t$ as the coordinate, the area density is $F\sqrt{g+r_t^2}$ with $F=r\sin t\sqrt{1-c\cos^2t}$.
We define $p=r_t/\sqrt{g+r_t^2}$ and $D_p=\sqrt{1-p^2}$.
The Euler--Lagrange equations are
\begin{align}
r_t&=\sqrt g\,p/D_p,\nonumber\\
p_t&=D_p\left(\sqrt g\,\partial_r\ln F+
\frac{g'}{2\sqrt g}\right)-p\,\partial_t\ln F.
\end{align}
Smooth closure in the $(t,\xi_1)$ disk requires $r=r_*+a_2t^2/2+O(t^4)$, where
\begin{equation}
a_2=\tfrac12\left[g\left(\frac1r-\frac{c'}{2(1-c)}\right)
+\tfrac12g'\right]_{r_*}.
\end{equation}
The regular polar chart avoids the divergent derivative of $\arcsin w$ with respect to $r$ at the tip.
\\

\noindent
The prescribed ultraviolet condition is $J=\lim_{r\to\infty}\partial_{\ln r}[r w(r)]=0$.
For a zero-source solution, the area difference in the same normalization as the straight brane is
\begin{align}
\Delta\mathcal I=\frac{r_H^2-r_*^2}{2}+
\lim_{\Lambda\to\infty}\left\{
\int_{r_*}^{\Lambda}({\cal L}_i-r)\,\dd r+
\frac{[\Lambda w(\Lambda)]^2}{2}\right\}.
\end{align}
The first term subtracts the straight brane below the cap.
The ultraviolet term is the fixed-source BF boundary contribution in Eq.~(\ref{sl:taper}).
For any regular solution of this boundary-value problem, the orthogonal internal plane and the external normals have no linear source by rotation symmetry.
The occupied angular coordinate has zero radial current and a time-independent thermal current.
The electric and magnetic five-form contractions vanish as in the horizon-reaching graph.
Regularity at the cap supplies the starting data for each candidate tip radius.
Integrating the radial equation out to the boundary would reveal the source $J$ of that particular solution.
We need a radius at which $J$ vanishes before we can assign an on-shell area to such a cap at three copies, and that radius remains analytically undetermined.
\\

\noindent
The cap equations specify the dimensionless slope variable $p$ and $D_p=\sqrt{1-p^2}$, with $|p|<1$ in this graph chart.
Near the tip, the slope $p=a_2t/\sqrt{g(r_*)}+O(t^3)$ tends to zero, but $\partial_t\ln F=t^{-1}+O(t)$ diverges.
Their product stays finite and contributes as much as $p_t$ to the leading curvature, giving $2a_2=g\,\partial_r\ln[r\sqrt{1-c}]+g'/2$ at $r=r_*$.
A trial tip radius fixes its slope and curvature, while continuing the shape to infinity determines whether its source $J$ vanishes.
\\

\noindent
The logarithmic source can be extracted from the tip solution without knowing its response coefficient.
For a profile extending to infinity, we write $rw(r)=J\ln(r/\mu)+b_\infty+o(1)$ at a fixed reference scale $\mu>0$.
For any fixed ratio $\gamma>1$, subtraction of the expansions at $R_{\rm cut}$ and $\gamma R_{\rm cut}$ then gives
\[
J=\lim_{R_{\rm cut}\to\infty}
\frac{\gamma R_{\rm cut}w(\gamma R_{\rm cut})-R_{\rm cut}w(R_{\rm cut})}{\ln\gamma}.
\]
Both $b_\infty$ and the choice of $\mu$ cancel in this difference.
A root of this limit as a function of $r_*$ would supply the boundary condition needed to evaluate the displayed on-shell area at balanced $n=3$.

\subsection{Finite-Residue Hessian and Balanced Finite-Index Certificate}\label{std:sub1436}

\noindent
The scalar residue fixes how strongly the reference brane is displaced near the outer boundary.
We now keep that residue finite and disturb the brane in just one of its two charged internal planes.
In the selected plane $i\in\{2,3\}$ we take a signed Cartesian displacement $\zeta(r)$ along a fixed line through the origin.
Its polar radius is $\mu_i=|\zeta|$, while $\mu_1=\sqrt{1-\zeta^2}$ and the radius $\mu_j$ in the other charged plane vanishes.
Both signs of $\zeta$ therefore describe regular fluctuations about the same reference brane.
We keep the geodesic coordinate $v$, the winding $\xi_1=-\psi$, and the embedding $y=\kappa/r$.
We work per coordinate volume $V=(2\pi n)(2\pi)\int_{\mathcal V_{\rm geo}}\dd v$ and use
\begin{align}
x&=r^2,\quad b=r_H^2,\quad q=q_i,\quad k=q_j,\quad c=qk/b,\nonumber\\
d&=b+q,\quad a=\kappa^2,\quad B_\kappa=1+aH,\quad C_\kappa=1+a/x .
\end{align}
The horizon equation gives $(b+q)(b+k)=b$ and $f=(x-b)(x-c)/x$.
With $H_\ell=1+q_\ell/x$ for $\ell\in\{1,2,3\}$, where $\ell$ here labels an STU field rather than a geodesic momentum, the horizon-regular Euclidean connection is
\begin{equation}
{\cal A}_i=H_i^{-1}(r)-H_i^{-1}(r_H)=\frac{q(x-b)}{(x+q)d}.
\end{equation}
It is real since the Lorentzian connection is $\mathrm{i}{\cal A}_i\dd t$ and $t=-\mathrm{i}\tau$.
\\

\noindent
Reflection $\zeta\mapsto-\zeta$ describes the same deformation rotated by half a turn in the selected plane, so odd powers of its amplitude drop out.
For a common small rescaling of $\zeta$, we define the quadratic change by $I[\zeta]-I[0]=(T_3V/2){\cal Q}[\zeta]+O(\zeta^4)$.
In the order $(\tau,r,v,\psi)$, the unperturbed induced metric has diagonal entries
\begin{equation}
\left(\frac{f}{\sqrt H},\frac{\sqrt H B_\kappa}{fC_\kappa},
\sqrt H\,x C_\kappa,\frac{B_\kappa}{\sqrt H}\right),\qquad
\sqrt{\det g}=rB_\kappa .
\end{equation}
We set $e_i=H_i^{-1}-1$ and $J=H^{-1/2}$.
The external metric changes by the relative factor $e_i\zeta^2/2$, while the internal winding term $J\dd\psi^2$ changes by $-J(1+e_i/2)\zeta^2\dd\psi^2$.
The new radial and thermal terms are $JH_i[(\dd\zeta)^2+{\cal A}_i^2\zeta^2\dd\tau^2]$.
Taking the trace with the inverse induced metric gives
\begin{align}
{\cal Q}_{\rm DBI}&=\int_{r_H}^{\infty} r\,\dd r\,
[P(\partial_r\zeta)^2+M_{\rm D}\zeta^2],\nonumber\\
P&=fC_\kappa/H_j,\qquad
M_{\rm D}=2B_\kappa e_i-H_i^{-1}+B_\kappa H_i{\cal A}_i^2/f .
\label{sm:slipdbi}
\end{align}
The coefficient $P$ measures the cost of a slip whose size changes with radius, while $M_{\rm D}$ measures the area response to the slip itself.
In particular, a displacement into the charged plane feels the thermal connection even when its coordinate profile is independent of thermal time.
This produces the square $B_\kappa H_i{\cal A}_i^2/f$, which is nonnegative outside the horizon.
\\

\noindent
For a small metric change, the fractional change of volume is half the trace of $g^{-1}\delta g$ to first order in $\delta g$.
The $\tau,r,v$ entries each supply $e_i\zeta^2/2$ to this trace.
The winding entry also feels the shrinking internal circle and gives $[e_i/2-H_i^{-1}/B_\kappa]\zeta^2$.
Adding the radial gradient and the thermal connection gives
\begin{align}
\operatorname{tr}(g^{-1}\delta g)
={}&\frac{fC_\kappa}{B_\kappa H_j}\zeta'^2\nonumber\\
&+\left[2e_i-\frac{H_i^{-1}}{B_\kappa}
+\frac{H_i\mathcal A_i^2}{f}\right]\zeta^2.
\label{st4:metrictrace}
\end{align}
Multiplication by the unperturbed volume density $rB_\kappa$ produces precisely $rP$ and $rM_{\rm D}$ in Eq.~(\ref{sm:slipdbi}).
The inverse radial metric contributes a factor $1/B_\kappa$, which cancels the $B_\kappa$ in the volume when we form the gradient cost.
The remaining factor $C_\kappa$ still records the displacement of the reference brane.
\\

\noindent
To obtain the change of the Wess--Zumino coupling, we continuously turn on the slip as $\mu_i=\lambda\zeta$ with $0\leq\lambda\leq1$.
The four-dimensional worldvolume sweeps out a five-dimensional region, so its change in coupling can be calculated from the five-form flux through that region, using the common endpoint data.
We use Lorentzian orientation $\dd t\wedge\dd r\wedge\omega_3$, where $\omega_3$ is the oriented hyperbolic volume form.
In the STU uplift, $X_\ell=H^{1/3}/H_\ell$ and $\Delta=\sum_{\ell=1}^{3} X_\ell\mu_\ell^2$.
We use the scalar-gradient term $+\tfrac12\sum_{\ell=1}^{3} X_\ell^{-1}\dd(\mu_\ell^2)\wedge *_5\dd X_\ell$ of the corrected five-form~\cite{Suh:2021ifj}.
The purely external five-form pulls back to zero since $y$ depends only on $r$.
The ten-dimensional Hodge dual, which complements the directions of a form using the spacetime metric, gives terms with five, four, or three internal directions.
A nonzero pullback needs that many independent directions on the interpolation, which has only $\dd\mu_i$, $\dd\psi$ and $\mathcal A_i\dd t$.
Even the term with three repeats $\dd t$ through its external factor $F^\ell\propto\dd r\wedge\dd t$, so it vanishes as well.
\\

\noindent
The surviving scalar-gradient and gauge-field terms multiply $\dd(\mu_i^2)\wedge\dd t\wedge\omega_3$.
Their coefficients add to
\begin{equation}
\alpha_i=-\frac{qxf}{x+q}-q{\cal A}_i=-q(x-b),
\label{sm:slipalpha}
\end{equation}
using $q/d=q+c$.
Indeed, $*_5\dd r=-r^3f\dd t\wedge\omega_3$ and $X_i^{-2}*_5 F^i=2\mathrm{i}q\,\omega_3$.
As a closure check, the $\mu_i^2$ variation of $2\sum_{\ell=1}^{3}(X_\ell^2\mu_\ell^2-\Delta X_\ell)\,\mathrm{vol}_5$ has coefficient $+2qr$ along $\dd t\wedge\dd r\wedge\omega_3$, equal to $-\partial_r\alpha_i$.
The radial-gauge coefficient of $\dd t\wedge\omega_3$ therefore changes by $\alpha_i\zeta^2$ and still vanishes at the horizon.
With the orientation for which the background Wess--Zumino density is $+Ayy'$, its variation is $+\alpha_i yy'\zeta^2$.
Inserting $yy'=-a/r^3$ gives the complete restricted quadratic form
\begin{align}
{\cal Q}&=\int_{r_H}^{\infty} r\,\dd r\,
[P(\partial_r\zeta)^2+M\zeta^2],\nonumber\\
M&=-\frac{x+2qB_\kappa}{x+q}
+\frac{B_\kappa q^2(x-b)}{(x+q)d^2(x-c)}
+\frac{2qa(x-b)}{x^2}.
\label{sm:slipmass}
\end{align}
This calculation concerns real static deformations at fixed internal phase.
\\

\noindent
Here $B_\kappa=1+\kappa^2H$ and $C_\kappa=1+\kappa^2/x$ vary with position, while $B=r_H^2$ and $C=t_2t_3$ specify the horizon.
The induced metric starts changing at order $\zeta^2$, so only the first trace in $\sqrt{\det(g+\delta g)}=\sqrt{\det g}[1+\tfrac12\operatorname{tr}(g^{-1}\delta g)+O(\zeta^4)]$ enters the quadratic test.
With $I^{(2)}=(T_3V/2)\mathcal Q$, this factor of $1/2$ has been taken outside $\mathcal Q$.
The Wess--Zumino term must therefore enter its coefficient $M$ with a factor of two, giving the positive sign $2\alpha_i yy'/r=2q\kappa^2(x-b)/x^2$ in Eq.~(\ref{sm:slipmass}).
\\

\noindent
This finite-residue test lets the brane slip in one internal plane and keeps its external winding profile fixed.
A negative value already supplies a direction of negative curvature in the full theory, since the other fields are allowed to stay at zero variation.
A positive value leaves open deformations that combine slipping with bending, angular motion, or gauge fluctuations.
\\

\noindent
The finite-residue bulk formula also uses the same BF endpoint prescription when a $1/r$ tail is present.
If $b_\infty=\lim_{r\to\infty}r\zeta(r)$ and the logarithmic source vanishes, its explicit meaning is
\begin{equation}
\mathcal Q[\zeta]=\lim_{\Lambda\to\infty}
\left\{\int_{r_H}^{\Lambda}r\,\dd r\,
[P\zeta'^2+M\zeta^2]+[\Lambda\zeta(\Lambda)]^2\right\}.
\label{st3:finitebf}
\end{equation}
The asymptotic limits $P=r^2+O(1)$ and $M=-1+O(r^{-2})$ make this identical to the boundary completion in Eq.~(\ref{st2:bfclosure}).
The explicit negative trials below decay faster than $1/r$, so their endpoint term vanishes and their displayed bulk integrals are already the complete quadratic forms.
\\

\noindent
At very large replica number, a long region develops just outside the horizon, called the extremal throat in the limiting geometry.
A disturbance supported deep inside this region tests the competition between its positive radial-gradient cost and its negative potential contribution in Eq.~(\ref{l:bf}).
When both charge fractions $s_i,s_j$ are positive, $n\to\infty$ gives $b=s_is_j$, $q_i=s_i^2$, $q_j=s_j^2$ and $H(r_H)=1/b$.
We measure distance in the squared-radius coordinate by $\rho=x-b$ and set $A_\kappa=1+\kappa^2/b$.
On a closed interval $0<\rho_-<\rho_+$ deep inside the throat, the leading static quadratic form, apart from an overall factor $1/2$, is
\begin{equation}
\int_{\rho_-}^{\rho_+}\dd\rho\left[4s_iA_\kappa\rho^2(\partial_\rho\zeta)^2+
\left(-1-\frac{\kappa^2}{s_j}\right)\zeta^2\right].
\end{equation}
The ratio of the potential coefficient to the radial kinetic coefficient defines the dimensionless effective mass $m_{\rm eff}^2L_2^2$, where $L_2$ is the radius of the two-dimensional anti-de Sitter throat.
This ratio is
\begin{equation}
\frac{-1-\kappa^2/s_j}{4s_iA_\kappa}
=-\frac14-\frac{s_j}{4s_iA_\kappa},
\end{equation}
which is strictly below the $\mathrm{AdS}_2$ BF value $-1/4$ at any finite $\kappa$ and interior split.
The substitution $\zeta=\rho^{-1/2}\chi(\ln\rho)$ turns the throat form into a positive constant times $\int_{\ln\rho_-}^{\ln\rho_+}[\chi'^2-\nu^2\chi^2]\,\dd\ln\rho$, up to endpoints, where $\nu^2=s_j/(4s_iA_\kappa)>0$.
For a nonzero smooth function $\chi_0:\mathbb R\to\mathbb R$ of compact support, we choose $\chi(\ln\rho)=\chi_0((\ln\rho-y_0)/W)$ with logarithmic width $W>0$.
The primes on $\chi_0$ denote derivatives with respect to its real argument $s$, and its reduced throat energy is exactly
\begin{equation}
\frac1W\int_{\mathbb R}(\chi_0')^2\,\dd s
-\nu^2W\int_{\mathbb R}\chi_0^2\,\dd s<0
\quad\hbox{if}\quad
W^2>\frac{\int_{\mathbb R}(\chi_0')^2\,\dd s}
{\nu^2\int_{\mathbb R}\chi_0^2\,\dd s}.
\label{st7:throattrial}
\end{equation}
Doubling the width of the disturbance in $\ln\rho$ halves its gradient cost and doubles the magnitude of its negative potential term.
After choosing $W$ so that the sum is strictly negative, we translate its support deeper into the throat by decreasing $y_0$.
The exact extremal coefficients can then be made close enough to their leading values on this interval to preserve the sign.
\\

\noindent
The extremal throat was used to select one disturbance with a strictly negative quadratic action.
We now hold its profile fixed on $0<\rho_-\leq\rho\leq\rho_+$ and choose finite $n$ sufficiently large that the horizon lies below this interval.
On the chosen interval, the finite-$n$ coefficients approach their limiting values uniformly, so their total effect can be made smaller than the negative action margin.
A small overall amplitude keeps the fluctuation in its regular Cartesian chart, and a sufficiently broad, smooth envelope along the geodesic localizes it while preserving the sign.
The required replica number can depend on both the charge split and the finite residue $\kappa$.
\\

\noindent
To see the instability at a specified finite replica number, we take $n=16$, $s_2=s_3=1/2$ and $\kappa=1/2$, for which $1024(b,c,q)=(289,225,255)$.
The following profile has unit displacement at $x=b$ and a tunable rate of decay at the outer end,
\begin{equation}
\zeta_p(x)=(b/x)^{p/2}\sqrt{(b-c)/(x-c)},\qquad p>0.
\end{equation}
It decays as $r^{-1-p}$ at the AdS boundary.
In $x$ coordinates, its quadratic-form integrand is
\begin{equation}
\frac{\zeta_p^2}{2}\left[xP\left(\frac p x+\frac{1}{x-c}\right)^2+M\right].
\end{equation}
The slow tail contributes $(b-c)b^p(p^2+2p)x^{-1-p}/2$ per unit $x$.
Its coefficient vanishes as $p\downarrow0$, but $\int_b^\infty x^{-1-p}\,\dd x=b^{-p}/p$ grows without bound.
Integrating first gives $(b-c)(1+p/2)\to b-c=1/16$.
After removing this tail, the limiting remainder in $u=1024x$ runs from $289$ to infinity with integrand
\begin{align}
R(u)={}&\frac{17}{900u}-\frac{17}{230400(u+255)}
-\frac{289}{15360(u-225)}\nonumber\\
&+\frac{13583}{1920u^2}-\frac{481}{120(u-225)^2}.
\end{align}
Thus, we obtain
\begin{align}
\lim_{p\downarrow0}{\cal Q}[\zeta_p]
&=\frac{187}{7680}+\frac{5219\ln 2}{46080}
-\frac{8687\ln 17}{230400}<-\frac1{300}.
\end{align}
The rational bound follows from Eq.~(\ref{an14:log}) with $M=2$, using $\ln17=4\ln2+\ln(17/16)$.
Strict negativity holds for sufficiently small positive $p$.
At fixed such $p$, a smooth radial cutoff at large radius preserves the sign, and a sufficiently wide smooth envelope in $v$ gives a test with compact geodesic support.
\\

\noindent
The tail is easy to miss because its weight shifts to ever larger radii as $p$ decreases.
For the leading tail, the fraction of its integral coming from $x\geq X$ is $(X/b)^{-p}$ for $X\geq b$.
Half lies beyond $X=b\exp[(\ln 2)/p]$, a radius in the $x$ coordinate that tends to infinity as $p\downarrow0$.
Subtracting and integrating the tail separately retains this weight in the stability test.
\\

\noindent
A uniform estimate supplies the needed control of the subtracted integral.
For any fixed $p_0>0$ and $0\le p\le p_0$, the exact integrand minus its displayed leading term is bounded in magnitude by $C_{p_0}(1+x)^{-2}$ on $x\ge b$, where $C_{p_0}$ depends only on $p_0$ and the fixed background.
The rational coefficients have no pole there because $b>c>0$, and their large-$x$ expansion after subtraction begins at order $x^{-2-p}$ uniformly on this bounded $p$ interval.
This integrable majorant justifies taking the $p\downarrow0$ limit in the remainder.
\\

\noindent
The remaining rational integral has the elementary primitive
\begin{align}
\mathcal A_R(u)={}&\frac{17}{900}\ln u
-\frac{17}{230400}\ln(u+255)
-\frac{289}{15360}\ln(u-225)\nonumber\\
&-\frac{13583}{1920u}+\frac{481}{120(u-225)}.
\label{st4:certificateprimitive}
\end{align}
The logarithmic coefficients sum to zero, giving $\mathcal A_R(\infty)=0$.
The tail contributes $1/16$, so the whole result is $1/16-\mathcal A_R(289)$.
At the lower limit, $289=17^2$, $544=2^5\cdot17$ and $64=2^6$ reduce every logarithm to $\ln 2$ or $\ln17$.

\subsection{One-Charge Certificate at Nonzero Scalar Residue}\label{std:sub1530}

\noindent
One charge gives a useful finite-residue test because the brane can move into a plane on which that charge does not act.
We take $s_2=1$, $s_3=0$, $b=r_H^2=1/n$, $q=q_2=1-b$ and $a=\kappa^2$, and make a displacement at fixed phase into plane $3$.
The two planes it exchanges have $X_3=X_1$ and $A_3=0$, so the warp factor and the Wess--Zumino coupling stay fixed during the displacement.
Eq.~(\ref{sm:slipmass}) reduces to
\begin{equation}
{\cal Q}=\int_{\sqrt b}^\infty r\,\dd r
\left[(r^2-b)\frac{r^2+a}{r^2+q}w'^2-w^2\right].
\end{equation}
For $w=r^{-p}$ with $p>1$, we substitute $z=b/r^2$ and separate $(r^2+a)/(r^2+q)=1-(q-a)/(r^2+q)$.
The result is
\begin{equation}
2b^{p-1}{\cal Q}=1-(q-a)p^2\int_0^1
\frac{z^{p-1}(1-z)}{b+qz}\,\dd z .
\end{equation}
In particular, at $n=6,\kappa=1/5$, the $p=2$ trial gives $2b{\cal Q}=-1041/625+(2856/3125)\ln 6<-1/40$ by Eq.~(\ref{an14:log}) with $M=1$ and $\ln6=2\ln2+\ln(3/2)$.
The trial is smooth at the bolt and decays faster than $1/r$ at the boundary.
A smooth ultraviolet cutoff preserves the strict inequality.
This example tests the finite-residue conclusion without an extremal two-charge throat.
\\

\noindent
The condition $p>1$ makes the trial norm finite and removes the endpoint contribution because $r w=r^{1-p}$ tends to zero.
If the factor $(r^2+a)/(r^2+q)$ were one, the gradient and mass terms together would give $b^{1-p}/2$ for every such $p$, as the change to $z=b/r^2$ shows.
For $a=\kappa^2<q$, the actual factor is smaller than one, reducing the positive gradient cost while leaving the negative mass term unchanged.
The positive integral above measures this reduction, and the six-copy example shows that it can exceed the entire positive reference value.
\\

\noindent
The $p=2$ integral can be evaluated by polynomial division when $b+q=1$ and $q>0$.
Its integrand satisfies
\begin{equation}
\frac{z(1-z)}{b+qz}
=-\frac zq+\frac1{q^2}-\frac{b}{q^2(b+qz)},
\qquad
\int_0^1\frac{z(1-z)}{b+qz}\,\dd z
=-\frac1{2q}+\frac1{q^2}-\frac b{q^3}\ln\frac1b.
\label{st4:onechargeintegral}
\end{equation}
At $b=1/6$ and $q=5/6$, this integral is $21/25-(36/125)\ln6$.
The factor $4(q-a)$ with $a=1/25$ then gives $1-4(119/150)[21/25-(36/125)\ln6]$, which is the stated expression for $2b\mathcal Q$.

\subsection{Nonlinear Bound at Finite Residue in One-Charge Geometry}\label{std:sub1543}

\noindent
With one charge and replica number $1\leq n\leq2$, the winding solution minimizes the action within the two-profile radial family at any fixed scalar residue $\kappa$.
At three copies, $\kappa^2\geq1/3$ suffices to prevent a slip into the uncharged plane from lowering the action if the external profile stays fixed at $y=\kappa/r$.
If the brane can also bend externally, a smooth trial at $\kappa=1/10$ has lower action than the winding solution at the same sources.
\\

\noindent
A quadratic test only probes very small displacements, but a useful bound here holds for finite radial slips as well.
We take one nonzero charge and use $B=r_H^2=1/n$, $q=1-B$, $x=r^2$, $H=1+q/x$, $f=x-B$, $h=x+q$ and $g=f/H$.
The brane moves into the uncharged internal plane through angle $\theta$, with $w=\sin\theta$ and $\mu_1=\cos\theta$.
The two planes have the same scalar warp factor and vanishing gauge connections, so the Wess--Zumino action stays fixed during this slip.
We also allow the spacetime winding radius $y(r)$ to vary, with $r y(r)\to\kappa$.
We keep the phases fixed and write $U=1+y^2$.
In the regular RR gauge, the action density is
\begin{align}
L={}&r\sqrt{1-w^2+h y^2}\,
\sqrt{U+fx y'^2+gU\theta'^2}+Ayy',
\nonumber\\
A={}&x^2+qx-B,\qquad A-(x-B)=xf .
\label{reg:neutraldbi}
\end{align}
We compare to the on-shell unslipped winding density $L_\kappa=r+\kappa^2B/r^3$ at the same residue.
The result permits arbitrary real radial profiles in this two-field ansatz with the usual fixed-source ultraviolet closure.
\\

\noindent
We choose $K=x-k$ and set $F=[(x-B)y^2-Kw^2]/2$.
To bound $L$ by $r+F'$, we take the scalar product of $(\sqrt U,\sqrt{fx}\,y',\sqrt{gU}\,\theta')$ with
\begin{equation}
\left(\frac{U-w^2}{\sqrt U},\,
-\sqrt f\,y,\,
-\frac{K w\cos\theta}{r\sqrt{gU}}\right).
\end{equation}
After multiplication by $U$, the difference between $1-w^2+h y^2$ and the squared norm of the latter vector is exactly
\begin{equation}
w^2\left[(1-w^2)\left(1-\frac{K^2}{xg}\right)+y^2\right].
\label{reg:neutralgap}
\end{equation}
For $n\leq2$, $B\geq q$ and $K=x-B$ satisfies $K^2\leq xg$ throughout the exterior.
Consequently $L\geq r+F'$.
At the bolt, both terms in $F$ vanish.
Its residue boundary term equals that of the reference solution, and its slip boundary term vanishes for ultraviolet-compact variations.
A source-free tail $w\sim B_0/r$ supplies the compensating $+B_0^2/2$ with the same logarithmic cutoff used above.
Thus, the unslipped winding solution is a global minimum in this two-field sector for every finite $\kappa$ and $1\leq n\leq2$.
\\

\noindent
For $n>2$, we take $k=1/2$.
On $x\geq k$, $xg\geq(x-k)^2$, since the numerator after multiplication by $x+q$ is $(q-1/4)x-q/4$, positive there for $q>1/2$.
On $B\leq x<k$, $L\geq[(x-B)y^2/2]'$ follows from the two-component pairing with $(y^2/\sqrt U,-\sqrt f\,y)$ and $y^4/U\leq y^2$.
The $y$ boundary terms at $x=k$ cancel.
Integration gives
\begin{equation}
\int_{\sqrt B}^\infty (L-L_\kappa)\,\mathrm dr
\ \geq\ \frac{2/n-1}{4}
\qquad(n>2)
\label{reg:neutralfinite}
\end{equation}
in the common ultraviolet closure.
The zero-residue trial establishes sharpness at $\kappa=0$.
\\

\noindent
A stronger conclusion holds if the spacetime winding profile itself is fixed at $y=\kappa/r$.
In that case, $K=x-B$ gives $K^2/(xg)-1=(q-B)/x-Bq/x^2$.
Eq.~(\ref{reg:neutralgap}) is nonnegative at every radius whenever $\kappa^2\geq\max\{0,1-2/n\}$.
Under this condition, no finite-amplitude radial slip in the uncharged plane lowers the action at fixed $y=\kappa/r$.
\\

\noindent
The residue criterion follows from an explicit lower bound on the square-completion remainder.
With $a=\kappa^2$, the bracket multiplying $w^2$ in Eq.~(\ref{reg:neutralgap}) becomes
\begin{equation}
\frac1x\left[a-(1-w^2)(q-B)
+(1-w^2)\frac{Bq}{x}\right]
\ge\frac{a-\max\{0,q-B\}}{x}.
\label{st4:residuegap}
\end{equation}
The inequality uses $0\le1-w^2\le1$, $Bq/x\ge0$, and $q-B=1-2/n$.
At three copies, for example, $\kappa^2\geq1/3$ suffices to prevent any radial slip in the uncharged plane from lowering the action while $y=\kappa/r$ is held fixed.
For smaller residues, this inequality alone leaves the sign open.
The next example also lets $y$ change as the brane slips.

\subsubsection{Strict Third-Replica Test}
\noindent
Three copies give a concrete finite-residue example in which the brane bends externally while slipping internally.
Here $B=1/3$ and $q=2/3$ in the one-charge geometry.
We set $R_0=2$, $a=\kappa^2$, and choose a limiting shape with $w=1$ inside radius $R_0$ and $w=R_0/r$ outside.
The external displacement follows $y=\kappa\sqrt{1-w^2}/r$ throughout.
On the outer interval, we put $t=4/r^2$.
Substitution into Eq.~(\ref{reg:neutraldbi}) gives
\begin{align}
L/r&=\sqrt{E_1E_2}+a(2t-1)A/x^2,\qquad E_1=1+aH,\nonumber\\
E_2&=\left[1+a(1-t)/x\right](1-t+gt/x)
+af(1-2t)^2/x .
\end{align}
Using $\sqrt{E_1E_2}\leq(E_1+E_2)/2$ and subtracting $L_\kappa/r=1+aB/x^2$, the outer action difference is bounded by $\int_0^1(J_0+aJ_1)\,\mathrm dt$, including the Jacobian $|r\,\mathrm dr/\mathrm dt|=2/t^2$.
The two rational functions are
\begin{equation}
J_0=-\frac{3}{2(t+6)},\qquad
J_1=-\frac{t}{24}+\frac{17}{8}+\frac{63}{4(t+6)}.
\end{equation}
The inner limiting action vanishes; removing its reference action and adding the $R_0^2/2$ ultraviolet taper cost gives $B/2-a(1-B/4)/2$.
Hence, we obtain
\begin{align}
\delta I_{\rm rad}\leq{}&
\tfrac16-\tfrac32\ln(7/6)
+\kappa^2\big[\tfrac{79}{48}+\tfrac{63}{4}\ln(7/6)\big].
\label{reg:n3cap}
\end{align}
At $\kappa=1/10$, the right side is $293/1600-(537/400)\ln(7/6)<-1/45$ by Eq.~(\ref{an14:log}) with $M=1$.
\\

\noindent
To realize the strict sign with the original topology, we take $w=m\min\{1,2/r\}$ with $0<m<1$, smooth its corner, and retain $r y=\kappa\sqrt{1-w^2}$ through a distant smooth cutoff of $w$.
The wrapped circle then has positive radius, the original flat holonomies extend, and the exterior boundary data coincide with the winding solution.
For fixed $m$, corner smoothing changes the action only slightly.
As $m\uparrow1$, the inner action tends to zero.
In the outer determinant, the factor $1-w^2$ from the angular radius cancels the apparent singularity in $y'^2$ and $\theta'^2$, giving the finite $E_1E_2$ above with $t$ replaced by $w^2$ inside its factors.
After subtracting the reference density, the outer integral converges to that of the limiting square root; the displayed inequality bounds this integral from above.
The taper at fixed $m$ has the usual cost $(2m)^2/2$ in its slow-cutoff limit.
These limits yield smooth, fixed-source competitors with strictly lower action at nonzero residue.

\subsection{Local Slipping Threshold}\label{std:sub2598}

\noindent
We return to balanced charges and zero scalar residue to ask when the straight brane first becomes sensitive to a small internal slip.
Here $a=(n+1)/(2n)$ and $b=(n-1)/(2n)$ are radii, with $a+b=1$ and $r_H=a$.
In this subsection, these letters replace the earlier residue and squared-radius parameters only within the local notation.
The two radial coefficients are $g=(r^2-a^2)(r^2-b^2)/(r^2+ab)$ and $c=b(a-b)/(r^2-b^2)$.
For $w=\varepsilon\phi$, we define $Y=g\phi'^2-\phi^2$.
Eq.~(\ref{l:nonlin}) gives
\begin{equation}
\frac{L}{r}=1+\frac{\varepsilon^2}{2}(Y-c\phi^2)
-\frac{\varepsilon^4}{8}(Y+c\phi^2)^2+O(\varepsilon^6).
\label{sl:quartic}
\end{equation}
The second derivative of $L/r$ with respect to $t=\varepsilon^2$ is $-(Y+c\phi^2)^2/[4((1-tc\phi^2)(1+tY))^{3/2}]$.
The BF boundary term is linear in $t$ and contributes no second derivative, so the full action is concave in $t$ on each regular amplitude interval.
For a regular marginal mode, the quadratic change in $\varepsilon$ vanishes.
At $r=a$, the argument of the square in the quartic term is $(b-1)\phi(a)^2\ne0$ because $g(a)=0$, $c(a)=b<1$ and $\phi(a)\ne0$.
By continuity, the quartic term is strictly negative on an interval next to the horizon and nonpositive elsewhere, and its integral converges at large radius.
\\

\noindent
We write $P=rg$, $V=-1-c$ and $Q=\int_a^\infty(P\phi'^2+rV\phi^2)\,\mathrm dr+B_0^2$, where $B_0=\lim_{r\to\infty}r\phi(r)$ for a source-free tail.
The quadratic term in the amplitude expansion of the nonlinear action is $Q\varepsilon^2/2$.
The endpoint term cancels the boundary contribution generated by integration by parts, so $Q=0$ on a regular source-free solution of the zero-eigenvalue equation.
The radial form is therefore compatible with the same fixed-source prescription as the nonlinear action.
\\

\noindent
A regular marginal profile satisfies the zero-eigenvalue equation $(P\phi')'=rV\phi$ with $\phi(a)=1$ and $\phi'(a)=-(1+b)/[2(a-b)]$.
The latter follows from $P'(a)=2a(a-b)>0$.
We put $s=\ln(r/a)$, $u=r\phi$, and $D_g=\partial_s\ln g$.
The initial derivative is $u_s(0)=a-a^2(1+b)/[2(a-b)]$, and the regular solution solves
\begin{equation}
u_{ss}=(2-D_g)u_s+(D_g-1+r^2V/g)u .
\end{equation}
A solution regular at the horizon qualifies as a marginal mode only if it also satisfies the boundary condition at infinity.
Since $u=r\phi$ and $s=\ln(r/a)$, a logarithmic source would appear as a nonzero limiting slope of $u$ against $s$.
We can test $\lim_{s\to\infty}u_s=0$ explicitly at one copy, where the horizon-regular solution is
\[
\phi(r)=r^{-1}{}_2F_1(1/2,1/2;1;1-r^{-2}).
\]
The function ${}_2F_1(A,B;C;z)$ is the Gauss hypergeometric function, defined for $|z|<1$ by
\begin{equation}
{}_2F_1(A,B;C;z)=\sum_{j=0}^\infty
\frac{(A)_j(B)_j}{(C)_j\,j!}z^j,
\qquad (A)_0=1,\quad (A)_j=\prod_{a=0}^{j-1}(A+a).
\end{equation}
The product $(A)_j$ is the rising factorial, also called the Pochhammer symbol, with integer $j\geq1$ in the displayed nonempty product and the empty product $(A)_0=1$.
The parameters $A,B,C$ are complex, and the defining series requires $C\notin\{0,-1,-2,\ldots\}$.
The series is continued along the real interval $0\le z<1$ in the solution above, so no branch choice across a cut is involved.
The term zero-balanced means $C=A+B$, which makes the second independent endpoint behavior logarithmic.
In the present case, the integral representation and endpoint expansion are
\begin{align}
{}_2F_1(1/2,1/2;1;z)
&=\frac1\pi\int_0^1\frac{\dd t}{\sqrt{t(1-t)(1-zt)}},\nonumber\\
{}_2F_1(1/2,1/2;1;z)
&=\frac1\pi\ln\frac{16}{1-z}
+O\!\big((1-z)|\ln(1-z)|\big).
\end{align}
The positivity of the integral fixes the real solution for $0\leq z<1$.
For $z$ close to one, putting $v=1-t$ gives a near-endpoint integrand proportional to $1/\sqrt{v[(1-z)+zv]}$ up to a smooth factor tending to one, which explains the logarithm in its expansion.
Since $1-z=r^{-2}$, we find $r\phi=(2/\pi)\ln r+\ln16/\pi+o(1)$ and a limiting slope of $2/\pi$.
Thus, the one-copy solution that is regular at the horizon changes the boundary source and cannot be an allowed zero mode.

\subsection{First Unstable Integer in Balanced Static Slipping Sector}\label{std:sub1602}

\noindent
To locate the first unstable integer, we must exclude every negative disturbance in this sector at all earlier integers.
At the first unstable integer, it suffices to exhibit one disturbance with negative quadratic action.
We impose balance $s_2=s_3=1/2$ at zero scalar residue $\kappa=0$.
Equal charges make the two slip directions equivalent, with $\alpha=r_H=(n+1)/(2n)$, $\eta=1-\alpha$ and $q_2=q_3=\alpha\eta$.
In $x=r^2$, the quadratic form~(\ref{sm:slipmass}) is $2{\cal Q}=\int_{\alpha^2}^\infty (p\zeta_x^2+v\zeta^2)\,\dd x$, with
\begin{align}
p&=4x(x-\alpha^2)(x-\eta^2)/(x+\alpha\eta),\nonumber\\
v&=-1-\eta(\alpha-\eta)/(x-\eta^2).
\end{align}
We set $z=(x-\alpha^2)/(x-\eta^2)$, $k=\eta/\alpha=(n-1)/(n+1)$ and $\zeta=(x-\eta^2)^{-1/2}\phi(z)$.
For smooth compactly supported $\phi$, integration by parts gives
\begin{align}
E_k[\phi]&\equiv 2{\cal Q}/\alpha
=\int_0^1\left[\frac{{\mathcal P_k}}{h}(\phi')^2+U\phi^2\right]\dd z,\nonumber\\
h&=1-kz,\qquad {\mathcal P_k}=4z(1-z)(1-k^2z),\nonumber\\
U&=(1-2k+kz)/h^2 .
\label{sm:slipinteger}
\end{align}
\\

\noindent
The coordinate $z$ puts the whole radial problem on a finite interval, with the horizon at zero and the outer boundary at one.
Primes on $\phi,F,{\mathcal P_k},h$ now mean derivatives with respect to $z$.
The inverse relation $x=(\alpha^2-\eta^2z)/(1-z)$ gives $\dd x/\dd z=(\alpha^2-\eta^2)/(1-z)^2$ and $x-\eta^2=(\alpha^2-\eta^2)/(1-z)$.
In $2\mathcal Q$, these substitutions give the gradient coefficient $\alpha {\mathcal P_k}/h$, and integrating the cross term from differentiating $(x-\eta^2)^{-1/2}$ gives the potential $\alpha U$.
The endpoint term vanishes for compactly supported fields, and the identity extends to their limits in the fixed-source form domain.
Although the potential $U$ is locally negative, a disturbance concentrated there must pay the gradient cost to enter and leave that region.
To test their combined sign, we seek a positive profile $F$ with $L_kF=-[({\mathcal P_k}/h)F']'+UF\geq0$.
Writing the trial profile as $F$ times the ratio $\phi/F$ expresses its full quadratic action as the sum of two nonnegative terms.
For $1\le n\le7$, our choice is
\begin{equation}
s=4k/3,\qquad J=1-2z/5,\qquad F=1-2sz/(15J).
\end{equation}
Here $0\le s,z\le1$ and $F\ge7/9$.
The polynomial $D=J^3h^2L_kF$ has degree at most four in each variable.
Explicitly, we get
\begin{align}
D={}&(1-2k+kz)J^2(J-2sz/15)\nonumber\\
&+\tfrac{2s}{15}({\mathcal P_k}'h+k{\mathcal P_k})J+\tfrac{8s}{75}{\mathcal P_k}h ,
\qquad k=3s/4 .
\end{align}
To prove the sign at every radius and replica parameter, we divide the unit square into four smaller squares and write the polynomial as a weighted average on each one.
For each $i,j\in\{0,1\}$, we expand $D((i+S)/2,(j+Z)/2)=\sum_{a=0}^4\sum_{b=0}^4 c_{ab}S^aZ^b$, with arguments ordered as $(s,z)$ and local subdivision coordinates $S,Z\in[0,1]$.
Its Bernstein coefficients are
\begin{equation}
B_{uv}=\sum_{a=0}^{u}\sum_{b=0}^{v}
c_{ab}\frac{\binom{u}{a}\binom{v}{b}}{\binom{4}{a}\binom{4}{b}},
\qquad u,v\in\{0,1,2,3,4\}.
\end{equation}
The minima over $u,v$, in the order $(i,j)=(0,0),(0,1),(1,0),(1,1)$, are $17117/64000$, $109/3200$, $37/4000$, and $7/4000$.
The Bernstein basis is nonnegative and sums to one, giving $D\ge7/4000$ throughout the square.
\\

\noindent
For $S\in[0,1]$, the Bernstein basis functions are $b_u^4(S)=\binom4u S^u(1-S)^{4-u}$, $u=0,\ldots,4$.
Their sum is $(S+1-S)^4=1$, and the same identity holds for $Z$.
The products $b_u^4(S)b_v^4(Z)$ thus average the coefficients with nonnegative weights, giving a bound valid even between the corners of each square.
With $F$ strictly positive, substituting $\phi=F(\phi/F)$ and integrating by parts at fixed sources gives
\begin{equation}
E_k[\phi]=\int_0^1\left[\frac{{\mathcal P_k}}{h}F^2
\left((\phi/F)'\right)^2+\frac{L_kF}{F}\phi^2\right]\dd z
\end{equation}
which proves positivity for $1\le n\le7$ because the derivative term is a square with nonnegative weight and $L_kF/F$ is positive.
\\

\noindent
This identity is called the ground-state transform.
The radial operator is a Sturm--Liouville operator of the form $L_k\phi=-(p\phi')'+U\phi$ with $p={\mathcal P_k}/h$ positive in the interior.
Writing $\phi=F\psi$ and integrating $2pFF'\psi\psi'$ by parts gives the displayed terms plus $[pF'\phi^2/F]_0^1$.
This boundary term vanishes for compact support and in the stated closure.
A positive profile satisfying $L_kF\ge0$ is called a supersolution and makes both integrals nonnegative.
{Here the certificate gives the quantitative estimate $L_kF/F=D/(J^3h^2F)\ge7/4000$, since $0<J,h,F\le1$ throughout the parameter square.
Thus, $E_k[\phi]\ge(7/4000)\int_0^1|\phi|^2\,\dd z$ uniformly for $1\le n\le7$.
This lower bound uses the compactified norm $\int_0^1|\phi|^2\,\dd z$ in the static slipping channel.}
\\

\noindent
The $n=8$ trial and its strictly negative value are given in Sec.~\ref{main:thresholds}.
Eq.~(\ref{an14:log}) with $t=9/2$ and $M=4$ verifies the strict inequality.
For $n\ge9$, the constant trial suffices.
The decomposition $U=2(1-k)/(1-kz)^2-1/(1-kz)$ gives
\[
E_k[1]=2+\frac{\ln(1-k)}{k}
=2-\int_0^1\frac{\dd z}{1-kz}.
\]
The integrand increases strictly with $k$ for $0<z\le1$, so the energy decreases with the replica number.
At $n=9$, we have $k=4/5$ and $E_{4/5}[1]=2-(5/4)\ln5<0$.
For an explicit bound, we use $\ln5=2\ln2+\ln(5/4)$ and retain positive terms of the logarithm series in Eq.~(\ref{an14:log}), obtaining $\ln5>4(1/3+1/81)+2/9=130/81>8/5$.
These trials should be multiplied by smooth logarithmic cutoffs at $z=0,1$.
Since ${\mathcal P_k}/h$ vanishes linearly at both endpoints, the added gradient cost tends to zero as the inverse logarithmic width.
The potential is bounded at both endpoints for every finite $n$.
This gives a compact negative variation at each integer $n\ge8$ and proves that eight is the first unstable integer in the specified sector.
\\

\noindent
The endpoint cutoff can be made explicit near $z=0$ by letting a taper grow linearly in $\ln z$ between $z=\delta^2$ and $z=\delta$, with smooth rounded endpoints.
Its derivative cost is proportional to $\int_{\delta^2}^{\delta}z[1/(z|\ln\delta|)]^2\dd z=1/|\ln\delta|$, which tends to zero as $\delta\downarrow0$.
The identical construction with $1-z$ treats the other endpoint, and the bounded potential changes only on intervals of vanishing length.
Consequently, the negative trial energies describe admissible compact variations rather than artifacts of an unprescribed endpoint value.
\\

\noindent
The absence of negative modes for $n\le7$ also holds for internal slips depending periodically on either wrapped angle, provided they remain independent of the geodesic coordinate.
For time dependence $\exp(\mathrm{i}m\tau/n)$, the Cartan connection replaces $A_\tau$ by $A_\tau+m/n$ in the quadratic action.
The imaginary magnetic term is proportional to $\operatorname{Im}(Z_i^*\partial_vZ_i)$ and vanishes for these $v$-independent slips.
In Eq.~(\ref{sm:slipinteger}) the additional potential is $m^2(1/z-k)+2mk$.
We set $l=|m|\in\{0,1,2,\ldots\}$, $p={\mathcal P_k}/h$, and take the less favorable sign $m=-l$.
The modified operator obeys
\begin{align}
\frac{L_{-l}(z^{l/2}F)}{z^{l/2}}
&= L_kF-\frac{lp}{z}F' \nonumber\\
&\quad +(1-k)^2\left(\frac{l^2}{h}+\frac{2l}{h^2}\right)F .
\end{align}
The decreasing profile has $F'\leq0$, so the derivative term has a favorable sign even for the thermal winding $m=-l$ that best compensates the connection.
Switching the winding to $m=+l$ increases the right side by $4klF$.
Near the center of the thermal disk, $\sqrt z$ is proportional to the proper radius, so the factor $z^{l/2}$ makes the angular harmonic of order $l$ regular there.
Varying along the internal circle with phase $\exp(\mathrm{i}h_1\xi_1)$ adds the nonnegative cost $H_i h_1^2$.
The two complex slip fields transform differently under the independent internal rotations, which forbids a mixed quadratic term.
The angle-dependent modes therefore preserve the first unstable integer, eight, in this geodesic-independent sector.
\\

\noindent
The sign test at $n=8$ can be checked using just three rational terms of the logarithm.
We write the displayed trial energy as $A-D\ln(9/2)$, where $A=27801259/86436000$ and $D=1447209/6722800$ are positive.
Since $9/2=2^2(9/8)$, applying $\ln t=2\sum_{j=0}^{\infty}u^{2j+1}/(2j+1)$ with $u=(t-1)/(t+1)$ gives
\begin{align}
\ln(9/2)&>4\bigl(\tfrac13+\tfrac1{81}\bigr)
+\tfrac2{17}=\tfrac{2066}{1377},
\nonumber\\*
E_{7/9}[\phi]&<A-D\tfrac{2066}{1377}
=-\tfrac{4599613}{3428628000}.
\end{align}
All omitted terms are positive.
The negative trial has a strict margin, so cutting it off gradually at large radius keeps its quadratic action negative.
Along an infinite geodesic we can also confine the disturbance to a finite region, by spreading a smooth envelope over a length proportional to $L$.
The negative radial contribution grows as $L$, while the extra cost of varying that envelope falls as $L^{-1}$.
A sufficiently long but finite envelope therefore gives a negative variation on the entire four-dimensional worldvolume.
\\

\noindent
The single-charge zero at $n=4$ demands a different sign test.
For the marginal trial of Eq.~(\ref{st12:quartic}), the quadratic bulk term cancels the ultraviolet boundary term.
The next term in $\sqrt{1-u}=1-u/2-u^2/8+O(u^3)$, with $u=\varepsilon^2/(16r^6)$, gives $-\varepsilon^4\int_{1/2}^{\infty} r^{-11}\dd r/2048 =-\varepsilon^4/20$.
Thus, arbitrarily small profiles lower the endpoint action at fourth order.
At balanced $n=3$, by comparison, the quadratic test remains nonnegative, and the action reduction was established by a finite-amplitude construction.
The replica labels and charge splits distinguish these two mechanisms.

\subsection{Quadratic Sign at Arbitrary Charge Split}\label{std:sub1672}

\noindent
The test for arbitrary charge sharing must allow a slip in either plane and any integer number of oscillations around the thermal circle.
For plane $i\in\{2,3\}$ and the remaining index $j\in\{2,3\}\setminus\{i\}$, we put $u=t_i$, $v=t_j$ and $d=1/n$, so $u+v=1-d$.
We map the full exterior radial interval into $z=(x-B)/(x-C)\in[0,1)$, set $H_0=1-u-vz$, and write the radial amplitude as $(x-C)^{-1/2}\phi(z)$.
The bound $H_0\ge d>0$ ensures that every coefficient is regular in the open interval for finite replica number.
With $h_1=\ell=0$, the real radial form in Eq.~(\ref{sm:fullmom}) is represented by $L_m=-\partial_z(p\,\partial_z)+U_m$, where
\begin{align}
p&=4z(1-z)(B-Cz)/H_0,\nonumber\\
U_0&=(1-u)^2(1-u-2v+vz)/H_0^2,\nonumber\\
U_m&=U_0+m^2[(1-v)/z-u]+2mu .
\label{st12:radial}
\end{align}
\\

\noindent
The normalization of this compactified operator is fixed, not just its sign.
For the amplitude $w=(x-C)^{-1/2}\phi$, the renormalized quadratic form and the quadratic action density are
\begin{equation}
\mathcal E_m[\phi]=\int_0^1[p|\phi'|^2+U_m|\phi|^2]\,\dd z
=2\mathcal Q[w],\qquad
\frac{I^{(2)}}{T_3V}=\frac14\mathcal E_m[\phi].
\label{st2:compactnormalization}
\end{equation}
The inverse map $x=(B-Cz)/(1-z)$ has derivative $\dd x/\dd z=d/(1-z)^2$ because $B-C=d$.
The integration by parts generates the boundary expression $[-2xg|\phi|^2/(x-C)^2]_0^1=-2|\phi(1)|^2$, where $g=f/H_j$ and the regular horizon contribution vanishes.
The original source-free response is $b_\infty=\phi(1)$, so the term $2|b_\infty|^2$ in $2\mathcal Q$ cancels that expression exactly.
At balance, we have $\mathcal E_m=\alpha E_{k,m}$, which also accounts for the factor $2\mathcal Q/\alpha$ in Eq.~(\ref{sm:slipinteger}).
\\

\noindent
To determine the sign, we use the auxiliary self-adjoint radial operator $L_0$ in $L^2([0,1],\dd z)$ defined by the closed fixed-source form on $\mathscr D_{\rm st}$.
For finite $n$, the derivative weight vanishes linearly at both ends, with $p(z)=4(1-v)z+O(z^2)$ at zero and $p(z)=4(1-z)+O((1-z)^2)$ at one, and $U_0$ stays bounded.
A logarithm has infinite derivative energy at either end, while the bounded regular eigenfunctions obey $p\phi'\to0$ as $z\downarrow0$ and $z\uparrow1$.
The change of variable $z=(1-\cos\theta)/2$, with $0\leq\theta\leq\pi$, makes this spectral comparison explicit.
We define $\Phi(\theta)=\phi(z(\theta))$ and $a_{\rm st}(z)=(B-Cz)/H_0(z)$, obtaining
\begin{gather}
\int_0^1 |\phi|^2\,\dd z
=\frac12\int_0^\pi |\Phi|^2\sin\theta\,\dd\theta,\nonumber\\
\int_0^1 p|\phi'|^2\,\dd z
=2\int_0^\pi a_{\rm st}(z(\theta))
|\partial_\theta\Phi|^2\sin\theta\,\dd\theta,\nonumber\\
a_{\rm st}(z)-(1-v)=\frac{vdz}{H_0(z)}\geq0,
\qquad 1-a_{\rm st}(z)=\frac{v(1-u)(1-z)}{H_0(z)}\geq0.
\label{dyn17:sphereform}
\end{gather}
The two endpoints in the radial coordinate now correspond to the poles of a unit sphere, and $\sin\theta\,\dd\theta$ is its area measure after integration over the azimuth, up to a constant.
Because $d\leq1-v\leq a_{\rm st}\leq1$ at finite $n$, the radial norm and the gradient cost are bounded above and below by constant multiples of their values for axisymmetric fields on that sphere.
On this compact sphere, any sequence with bounded norm and bounded gradient cost has a subsequence converging in the square-integrable norm.
The bounded potential $U_0$ then gives a discrete list of eigenvalues with a lowest one.
Taking the absolute value of a real profile cannot increase its quadratic cost, so we can choose the lowest eigenfunction to be nonnegative.
An interior zero of such a function would also have zero slope, and uniqueness for the radial equation at that point would force the entire profile to vanish.
For two lowest profiles $F_1,F_2$, their radial equations give $\partial_z[p(F_1F_2'-F_1'F_2)]=0$.
The endpoint conditions set this constant to zero, so $F_2/F_1$ is constant in the interior, and there is only one independent lowest mode.
The form identity in Eq.~(\ref{st2:compactnormalization}) transfers its sign and source-free radial kernel to the original static channel.
Nonzero eigenvalues are defined with respect to the auxiliary measure $\dd z$.
They are not eigenvalues in an independently chosen physical norm or Lorentzian fluctuation frequencies.
\\

\noindent
For this compactified radial problem, the variational characterization of the lowest eigenvalue is
\begin{equation}
\lambda_0=\inf_{\phi\in\mathscr D_{\rm st}\setminus\{0\}}
\frac{\mathcal E_0[\phi]}{\int_0^1|\phi|^2\,\dd z}
\leq\frac{\mathcal E_0[\phi_{\rm trial}]}{\int_0^1|\phi_{\rm trial}|^2\,\dd z},
\label{st8:rayleigh}
\end{equation}
where the infimum and the trial use the same closed fixed-source form domain.
Any one profile with negative quadratic action makes the quotient on the right negative, forcing $\lambda_0<0$ whether or not the trial satisfies $L_0\phi=\lambda\phi$.
The minimizing eigenfunction solves that equation with $\lambda=\lambda_0$, while a marginal deformation solves it at $\lambda=0$.
On an infinite geodesic we can localize the negative disturbance with a compact envelope. Hence, a globally square-integrable negative eigenfunction is unnecessary for the sign test.
\\

\noindent
We use regular behavior at the bolt and zero logarithmic source at infinity.
The boundary terms of the compactified form vanish by the same logarithmic cutoff argument as in Eq.~(\ref{sm:slipinteger}).
In particular, a bounded smooth $\phi$ with finite weighted derivative norm at $z=1$ belongs to the form closure.
For the positive integer $l=|m|\in\{1,2,\ldots\}$, a direct differentiation gives
\begin{align}
\frac{L_{-l}(z^{l/2}F)}{z^{l/2}}
={}& L_0F-l(p/z)F' \nonumber\\
&+d^2\left[l^2/H_0+2l(1-u)/H_0^2\right]F .
\label{st12:compare}
\end{align}
\\

\noindent
The factor $z^{l/2}$ is fixed by regularity rather than by a variational guess.
Near the bolt, $z$ is proportional to the squared polar distance $\rho^2$, and the angular coordinate is $\tau/n$ with period $2\pi$.
A smooth Fourier mode of angular index $m$ therefore begins as $\rho^{|m|}\exp(\mathrm{i}m\tau/n)$, which is precisely $z^{l/2}\exp(\mathrm{i}m\tau/n)$ up to a nonzero smooth factor.
The opposite sign of $m$ adds $4luF$.
Thus, a positive, nonincreasing supersolution $F$ for $m=0$ tests all thermal harmonics.
\\

\noindent
The balanced third replica admits a direct sign test in the same slipping channels for which thermal winding lowers the action at finite amplitude.
Here $u=v=d=1/3$, so Eq.~(\ref{st12:radial}) gives $H_0=(2-z)/3$ and $U_0=4z/[3(2-z)^2]$.
The static form is strictly positive on every nonzero profile since $p$ and $U_0$ are positive for $0<z<1$.
For a negative thermal harmonic $m=-l$ with $l=1,2,\ldots$, the choice $F=1$ in Eq.~(\ref{st12:compare}) gives
\begin{equation}
\frac{L_{-l}(z^{l/2})}{z^{l/2}}
=\frac{4(z+l)}{3(2-z)^2}+\frac{l^2}{3(2-z)}>0,
\qquad 0<z<1.
\label{st22:balancedthird}
\end{equation}
Eq.~(\ref{st22:balancedthird}) gives a strictly positive comparison term for each $m=-l$, and reversing the winding adds another $4l/3$ to the potential.
For the compensating winding $m=-1$, for example, both terms remain positive even arbitrarily close to the outer end $z=1$, where the thermal connection cancels the coordinate rotation in the physical field.
The positive comparison function then bounds the integrated cost for every compact trial, and taking limits gives the same lower bound on the full fixed-source form domain.
The winding profiles of Appendix~\ref{std:sub579} manage to reduce the action because they also change the brane by a finite amount in its core and exterior.
\\

\noindent
Such a test exists for every split throughout $1\le n\le4$.
We take
\begin{equation}
F=1-\frac{(1-u)^2}{4d+1}z,\quad
D=\frac{(4d+1)H_0^2}{(1-u)^2} L_0 F .
\label{st12:witness}
\end{equation}
Here $F\ge1/2$.
To verify $D\ge0$ with rational arithmetic, we substitute $d=(1+3t)/4$, $u=(1-d)s$ and use the two intervals $z=2y/3$ and $z=(2+y)/3$.
In each case, $D$ is a polynomial of degree $(3,3,3)$ in $(s,t,y)$ on the unit cube.
For integer power indices $i,j,k\in\{0,1,2,3\}$, the contribution of $c_{ijk}$ to Bernstein coefficient $(a,b,c)$, with $a,b,c\in\{0,1,2,3\}$, is
\begin{equation}
c_{ijk}\frac{\binom ai\binom bj\binom ck}
{\binom3i\binom3j\binom3k},\qquad 0\le i\le a,\quad 0\le j\le b,\quad 0\le k\le c .
\end{equation}
On the unit cube, the Bernstein basis functions are nonnegative and sum to one, so the polynomial value is a weighted average of its coefficients.
The smallest of the 64 coefficients is zero on each of the two cubes, with smallest positive values $3/16$ and $1/18$, respectively.
These finite lists therefore fix the sign throughout both parameter regions, including points between any sampled values.
Integration by parts with the positive comparison function then gives a nonnegative radial form, and Eq.~(\ref{st12:compare}) includes the nonzero thermal harmonics.
The other momenta in Eq.~(\ref{sm:fullmom}), the neutral fields, and the Maxwell field also have nonnegative forms.
Together they exclude a negative real bosonic quadratic direction for any charge split throughout this interval.
At three copies, each slipping plane has a positive interior comparison term, even though the fully deformed brane can have lower action.
At $n=4$, the coefficients at $t=0$ with Bernstein index $a=3$ are strictly positive on both cubes.
Thus, for $s>0$, the comparison is strict in the interior.
The uncharged slipping plane at the single-charge endpoint is the exceptional zero channel.
\\

\noindent
At the single-charge endpoint, the test in Eq.~(\ref{st12:witness}) gives the explicit factor $4d-1$ in Eq.~(\ref{st12:endpoint}).
The marginal solution at $n=4$ has zero quadratic action after the endpoint term is included.
On this profile, the first nonvanishing contribution, evaluated in Eq.~(\ref{st12:quartic}), is negative and fourth order in the amplitude.
\\

\noindent
At the marginal endpoint, the leading nonlinear term can be evaluated on the zero mode itself.
In physical radial coordinates, we take $w=\varepsilon(1+1/(4r^2))/(2r)$ with $r_H=1/2$ and $|\varepsilon|<1/2$.
In Eq.~(\ref{l:nonlin}), $c_i=0$ and $g_i=r^2(r^2-1/4)/(r^2+3/4)$.
Consequently, we obtain $g_i w'^2-w^2=-\varepsilon^2/(16r^6)$.
The asymptotic tail has $rw\to\varepsilon/2$.
Its slow source-free cutoff costs $\varepsilon^2/8$, independently of the taper in the limiting closure.
Indeed, the quadratic outer integral of $r^3w'^2-rw^2$ is the boundary term plus $\int_{\ln R_0}^{\ln R_1}(\partial_{\ln r}(rw))^2\,d\ln r$; here $R_1>R_0\gg1$ are the two taper radii, the latter cost tends to zero as $\ln(R_1/R_0)\to\infty$, and the higher outer powers vanish as $R_0\to\infty$.
The integral in Eq.~(\ref{st12:quartic}) is the resulting renormalized action.
\\

\noindent
For a disturbance uniform along the geodesic, the negative quartic action is a density per unit length or a total on a finite periodic interval.
On an infinite line, switching the disturbance on and off over a length $L$ costs order $\varepsilon^2/L$, while its interior contributes order $-L\varepsilon^4$.
For each fixed small $\varepsilon\ne0$, a sufficiently long envelope and a sufficiently distant radial cutoff retain a negative total.
As the amplitude shrinks, the support may grow, so the argument leaves open a test at fixed support or in a specified norm.
\\

\noindent
The radial action has a useful strict bound at every allowed nonzero amplitude.
For $0\le t<1$, the difference $\sqrt{1-t}-1+t/2+t^2/8$ vanishes at $t=0$ and has derivative $-(1-\sqrt{1-t})^2(2+\sqrt{1-t})/[4\sqrt{1-t}]\le0$, proving $\sqrt{1-t}\le1-t/2-t^2/8$.
Here $t=\varepsilon^2/(16r^6)\le4\varepsilon^2<1$, so the cancellation of the quadratic endpoint term gives
\begin{equation}
\Delta\mathcal I(\varepsilon)\le-\frac{\varepsilon^4}{20}
\qquad(0<|\varepsilon|<1/2).
\label{st4:quarticmargin}
\end{equation}
A smooth logarithmic radial taper can be chosen with derivative cost at most twice that of a linear taper, giving an added action at most $\varepsilon^2/(4L_{\rm rad})$ at leading asymptotic order.
The choice $L_{\rm rad}>20/\varepsilon^2$ makes this contribution smaller than $\varepsilon^4/80$, and a sufficiently large starting radius makes all remaining taper corrections smaller than the same amount.
The compact radial trial then retains a negative margin of at least $\varepsilon^4/40$, supplying a quantitative version of the limiting cutoff argument.
\\

\noindent
We can also ask how much extra replica number is needed for this zero when a small share $s_i$ of charge is moved into the slipping plane.
At $(u,d)=(0,1/4)$, we keep its known profile $F=1-z/2$ fixed in $E[F]=\int_0^1(p F'^2+U_0 F^2)\,\dd z$.
With $v=1-d-u$, the coefficients give $\partial_u E=2/3$ and $\partial_d E=2$.
The lowest eigenvalue is simple, and its first variation is the first variation of $E$ divided by $\int_0^1F^2\,\dd z=7/12$.
To stay at zero, the two changes must cancel to first order, giving $\dd d=-\dd u/3$.
At the endpoint, $u=(1-d)s_i$ gives $\dd u=3\,\dd s_i/4$, while $n=1/d$ gives $\dd n=-16\,\dd d$.
Combining them gives the critical replica number
\begin{equation}
n_*(s_i)=4+4s_i+O(s_i^2).
\label{st12:slope}
\end{equation}
\\

\noindent
At a zero eigenvalue, varying the background gives a first-order energy shift even if we hold the mode itself fixed.
With $v=1-d-u$ and $F=1-z/2$, the two derivatives at $u=0,d=1/4$ are
\begin{align}
\left.\partial_u(pF'^2+U_0F^2)\right|_*
&=-z^2+\frac{8z}{9}+\frac{29}{27}
-\frac{16}{27(4-3z)^2}-\frac{64}{27(4-3z)^3},\nonumber\\
\left.\partial_d(pF'^2+U_0F^2)\right|_*
&=\frac{20z}{9}+\frac{56}{27}
+\frac{32}{27(4-3z)^2}-\frac{256}{27(4-3z)^3}.
\label{st12:slopedensities}
\end{align}
Here the star means evaluation at that endpoint, and the elementary integrals $\int_0^1(4-3z)^{-2}\,\dd z=1/4$ and $\int_0^1(4-3z)^{-3}\,\dd z=5/32$ give $\partial_u E=2/3$ and $\partial_d E=2$.
The terms from differentiating the eigenfunction itself are proportional to $\langle\partial F,L_0F\rangle$ and vanish because $L_0F=0$, with no endpoint term in the fixed-source domain.
Here the compactified inner product is $\langle f_1,f_2\rangle=\int_0^1f_1(z)^*f_2(z)\,\dd z$, where the subscript labels $1,2$ distinguish its two arguments.
Division by $\int_0^1F^2\,\dd z=7/12$ therefore gives the auxiliary eigenvalue derivatives $\partial_u\lambda_0=8/7$ and $\partial_d\lambda_0=24/7$.
\\

\noindent
The relation between this slope and the replica number follows from the vanishing first-order eigenvalue shift, $2\,\delta d+(2/3)\,\delta u=0$.
At the endpoint, $u=(1-d)s_i=(3/4)s_i+O(s_i^2)$, so $d=1/4-s_i/4+O(s_i^2)$.
Expansion of $n=1/d$ then gives $n=4+4s_i+O(s_i^2)$, independently of the arbitrary normalization of the zero mode.
\\

\noindent
For general finite $n$ at zero residue, the sign of the real bosonic Hessian can be tested in the two static radial channels.
We suppose $L_0$ in one plane is nonnegative.
Its lowest eigenfunction $F>0$ in the compactified regular form has $pF'=0$ at both ends.
For finite $n$, $p$ vanishes linearly at the endpoints, as for the axisymmetric Laplacian on a smooth sphere, and $U_0$ is bounded.
If $v=0$, the ground state is constant.
Otherwise, $U_0'$ has the sign of $3d-v+vz$, and $U_0(1)>U_0(0)$.
When $v\le3d$, the potential increases and the lowest eigenvalue lies between its endpoint values.
When $v>3d$, it has a single minimum, with $U_0(0)=d-v<0$ and the lowest eigenvalue nonnegative by hypothesis.
A constant trial puts that eigenvalue strictly below $U_0(1)$ in either case.
Thus, $U_0-\lambda_0$ changes sign once from negative to positive.
Integrating $(pF')'=(U_0-\lambda_0)F$ from either end gives $F'\le0$.
Eq.~(\ref{st12:compare}) then excludes a thermal instability while the static form is nonnegative.
Conversely, a negative static trial already destabilizes the real Hessian.
This reduces the sign test for each finite $n$ to two one-dimensional problems.
\\

\noindent
The potential identities needed for this reduction are explicit.
Using $1-u=d+v$ in Eq.~(\ref{st12:radial}), we obtain
\begin{align}
U_0(0)&=d-v,& U_0(1)&=\frac{(d+v)^2}{d},\nonumber\\
U_0(1)-U_0(0)&=3v+\frac{v^2}{d},&
U_0'(z)&=\frac{v(1-u)^2[3d-v+vz]}{H_0^3}.
\label{st3:potentialshape}
\end{align}
For $v>0$, these expressions show that $U_0$ either increases throughout the interval or first decreases to a single minimum and then increases to its strictly larger endpoint value.
If $z_*$ is the unique point where $U_0(z_*)=\lambda_0$, integration of the ground-state equation gives
\begin{equation}
p(z)F'(z)=\int_0^z[U_0(t)-\lambda_0]F(t)\,\dd t
=-\int_z^1[U_0(t)-\lambda_0]F(t)\,\dd t.
\label{st3:monotoneground}
\end{equation}
The first integral is nonpositive for $z\le z_*$, and the second is nonpositive for $z\ge z_*$, proving $F'\le0$ on the entire interval.
The constant trial bounds $\lambda_0$ by the average of $U_0$, while $\lambda_0\ge0$ in the assumed nonnegative channel places the left endpoint below it when the potential has an interior minimum.
These facts justify the single-crossing argument and do not assume monotonicity of the ground state in advance.
\\

\noindent
The thermal comparison follows from an explicit product-rule calculation.
For $l=|m|\ge1$, the coefficient multiplying $F$ after conjugation by $z^{l/2}$ is
\begin{align}
\frac{L_{-l}(z^{l/2}F)}{z^{l/2}}
={}&L_0F-\frac{lp}{z}F'\nonumber\\
&+\left[U_{-l}-U_0-\frac{lp'}{2z}
-\frac{l(l-2)p}{4z^2}\right]F,\nonumber\\
U_{-l}-U_0-\frac{lp'}{2z}
-\frac{l(l-2)p}{4z^2}
={}&d^2\left[\frac{l^2}{H_0}
+\frac{2l(1-u)}{H_0^2}\right].
\label{st3:thermalproduct}
\end{align}
The right side is nonnegative when $L_0F=\lambda_0F\ge0$ and $F'\le0$, with the last term strictly positive for finite $n$.
The regularity factor $z^{l/2}$ gives an admissible positive supersolution in the $m=-l$ sector, and the $m=+l$ sector adds $4luF$.
A thermal harmonic therefore cannot acquire a negative quadratic direction before its static radial channel does.
\\

\noindent
At the endpoint $v=0$, the lowest eigenvalues of the quadratic fluctuation operator are known exactly.
Here $p=4z(1-z)$ and $U_0=d=1-u$, so a constant static profile has zero gradient cost and the lowest eigenvalue $d>0$.
For thermal winding $\pm l$, the profile $z^{l/2}$ satisfies
\begin{equation}
L_{-l}z^{l/2}=d(l+1)^2z^{l/2},\qquad
L_{+l}z^{l/2}=[d(l+1)^2+4ul]z^{l/2}.
\label{st3:chargedendpoint}
\end{equation}
The profile is regular at both ends and has no interior zeros, identifying it as the ground state.
The charged plane therefore has a positive lowest eigenvalue at every finite $n$. In contrast, the uncharged plane supplies the instability at this charge split.
As $n\to\infty$, $d=1/n$ tends to zero, so positivity at each finite $n$ permits a vanishing limiting gap.
\\

\noindent
The sign also has a fixed ordering in $n$ at a fixed flux fraction $s=s_i$.
We put $y=(x-B)/d$, $u=(1-d)s$, $v=(1-d)(1-s)$, and $h=1-u$.
For compact radial tests $w(r)=W(y)$, the rescaled static form $\widehat{\mathcal Q}_d[W]=2\mathcal Q[w]/d$ is
\begin{equation}
\widehat{\mathcal Q}_d[W]=\int_0^\infty\left[4y(1+y)R W'^2-
\left(1+\frac{u}{1+y}\right)W^2\right]dy,
\end{equation}
where $R=x/(x+vh)$ and $x=B+dy$.
At fixed $s,y$, one finds
\begin{align}
\partial_d R&=(1-s)\frac{h^2+(1-s+d^2s)y}{(h+dy)^2},\nonumber\\
\partial_d\left(-1-\frac{u}{1+y}\right)&=\frac{s}{1+y}.
\end{align}
Both derivatives are nonnegative, and at least one term improves strictly on any nonzero decaying trial, including the gradient term when $s=0$.
Since $d=1/n$, a compact trial with negative radial quadratic action retains that sign as $n$ increases.
A regular zero mode with no nodes admits logarithmic cutoffs of arbitrarily small quadratic action, so the strict decrease on an interior interval gives a negative trial at larger $n$.
A nodeless zero is the lowest mode at its threshold, which rules out an earlier instability or a later return to stability in that channel.
\\

\noindent
The positive normalization factor follows from $\dd x=d\,\dd y$ and $g=d^2y(1+y)/(x+vh)$, which turn the original static form into $d\widehat{\mathcal Q}_d/2$.
For fixed $s$ and the same nonzero compact function $W$, the fundamental theorem of calculus makes the sign comparison explicit when $0<d_1<d_2\le1$:
\begin{align}
\widehat{\mathcal Q}_{d_2}[W]-\widehat{\mathcal Q}_{d_1}[W]
=\int_{d_1}^{d_2}\dd\delta\int_0^\infty\dd y\,
\left[4y(1+y)\left.\partial_dR\right|_{d=\delta}|W'|^2
+\frac{s}{1+y}|W|^2\right]>0.
\label{st12:orderedforms}
\end{align}
For $s>0$, the term proportional to $|W|^2$ makes the inequality strict for any nonzero trial.
For $s=0$, the gradient term does so instead, since a nonzero compactly supported profile must vary somewhere.
The radial coordinate $y$ lets us use the same profile in every geometry, where it remains admissible.
Increasing $n$ lowers $d=1/n$ and thus lowers this profile's rescaled quadratic action.
This orders the onset of a negative direction even when the norm used to assign a numerical eigenvalue varies with $n$.
\\

\noindent
At balance, the strict inequalities at $n=7,8$, the continuous dependence of the compactified form on $n$, and the persistence of instability as $n$ increases place the first radial zero in the open interval $(7,8)$.
No specific noninteger value is required for the integer-replica result.
This conclusion concerns the first zero of the static radial channel, whose comparison with all other bosonic harmonics was established above.
\\

\noindent
Between integers, we follow the specified smooth family of bulk backgrounds and operators.
Using $\widehat\tau=\tau/n$ and $z$ keeps the circle period and radial endpoints fixed as the coefficients vary continuously with real $n$.
The period $2\pi$ of $\widehat\tau$ keeps the thermal label $m$ integer throughout.
This argument locates a zero of the continued radial operator and leaves open the continuation of the full partition function.
\\

\noindent
The threshold mode has $\ell=0$ and is constant along the geodesic.
It fits a finite periodic line, but on an infinite line its squared norm grows with length, and the homogeneous result is interpreted per unit length.
Localizing it to a finite stretch costs positive action at the edges.
Once the radial contribution becomes strictly negative, a sufficiently broad envelope makes the negative interior contribution exceed that edge cost, as Eq.~(\ref{st2:envelope}) shows.
The resulting disturbance has finite support and still lowers the action.

\subsection{Geodesic Momentum and Real Bosonic Quadratic Form}\label{std:sub1742}

\noindent
Eq.~(\ref{sm:fullmom}) gives the real potential for a general Fourier harmonic at zero scalar residue.
The magnetic term linear in momentum must be treated separately because the action is complex.
We derive its phase by continuation from the real-time action.
\\

\noindent
The five-form does generate a term linear in $\ell$.
Its phase follows by continuing the Lorentzian Wess--Zumino action before restricting to real Euclidean fluctuations.
We orient the ten-dimensional space by $\dd t\wedge\dd r\wedge\omega_3\wedge\dd\xi_1\wedge\dd U_i\wedge\dd W_i\wedge\dd U_j\wedge\dd W_j$.
At the common origin of the two planes, the gauge-field term in $G_5$ contains $2\mathrm{i} q_j\,\omega_3\wedge\dd U_j\wedge\dd W_j$, since $X_j^{-2}*_5 F^j=2\mathrm{i} q_j\omega_3$.
In the horizontal frame, the corresponding term of $*_{10}G_5$, to the order required in the potential, is
\begin{equation}
\mathrm{i}\mathcal A_j'(r)\,\dd t\wedge\dd r\wedge\dd\xi_1
\wedge\dd U_i\wedge\dd W_i,\qquad
\mathcal A_j'=\frac{2q_j}{r^3H_j^2}.
\end{equation}
Connection terms in the last two differentials repeat $\dd t$.
The electric terms have too many external legs on the straight embedding; the other magnetic terms have too many internal legs at quadratic order.
A primitive uses $\lambda_i=(U_i\dd W_i-W_i\dd U_i)/2$ and reads $-\mathrm{i}\mathcal A_j'\dd t\wedge\dd r\wedge\dd\xi_1\wedge\lambda_i$.
At $t=-\mathrm{i}\tau$, this primitive is real.
The continuation $I_E=-\mathrm{i}S_L$~\cite{Chen:2023lzq} supplies the factor $-\mathrm{i}T_3$ in $I_{\rm WZ}=-\mathrm{i}T_3\int_{\Sigma}P[C_4|_{t=-\mathrm{i}\tau}]$, so its contribution is purely imaginary.
For worldvolume orientation $(\tau,r,v,\xi_1)$, it is
\begin{equation}
I_{\rm WZ}^{(2)}
=-\frac{\mathrm{i}T_3}{2}\int_{\Sigma}\dd\tau\,\dd r\,\dd v\,\dd\xi_1\,
\mathcal A_j'\operatorname{Im}(Z_i^*\partial_v Z_i).
\end{equation}
Reversing the brane orientation reverses this term's sign.
The phase does not enter Eq.~(\ref{sm:fullmom}).
\\

\noindent
At balanced charges, the angular comparison for Eq.~(\ref{sm:slipinteger}) controls every $m,h_1$ for $1\leq n\leq7$.
Fourier decomposition in $v$ adds a nonnegative term.
The unbroken U(1)$_2\times $U(1)$_3$ forbids bilinears between the two charged planes and between a charged field and either neutral normal.
The bound from Eq.~(\ref{sp:omega}) controls both neutral bending modes for arbitrary coordinate dependence at fixed boundary data.
After fixing worldvolume diffeomorphisms, these six fields exhaust the embedding normals.
At zero background worldvolume flux, the quadratic gauge-field action is a positive Euclidean Maxwell form.
The DBI determinant is even in the field strength, $B_2=C_2=0$, and the constant-axion term is a boundary term in the fixed flux sector.
Thus, there is no embedding--gauge mixing; flat holonomies are held fixed.
\\

\noindent
A smooth disturbance has a Fourier series in the periodic directions, and a Fourier transform along an infinite geodesic, or a further series along a periodic one.
Approximation by smooth disturbances extends this decomposition to the quadratic-form domain.
Two waves of different momenta give zero cross term when integrated over the angles and the geodesic.
Rotations in the internal space distinguish the two charged planes and likewise prevent them from mixing at this order.
The total real quadratic form is consequently the sum of the two charged radial forms, the neutral squares and the Maxwell term, with positive Fourier measures.
The momenta $h_1$ and $\ell$ enter through positive squares.
The thermal momentum requires its own test because the difference $(A_i+m/n)^2-A_i^2$ can be negative when $m<0$.
\\

\noindent
At $n=8$, we take the negative compact radial trial established above as a single real Cartesian component and multiply it by a real, smooth, compact envelope $g(v/L)$.
Its radial contribution scales as $L$, and the positive geodesic-gradient cost as $1/L$.
The magnetic term vanishes for this polarization.
Consequently, eight is the first positive integer with a negative direction in the real part of the full bosonic fixed-source probe Hessian on the balanced straight embedding.
This variational statement refers to real fields and the fixed bulk background.
\\

\noindent
The support argument can be made quantitative once the radial trial has been smoothly cut off.
If its static radial form is $-A$ with $A>0$, its positive longitudinal coefficient is $B_v=\int_{r_H}^{\infty}r\,\dd r\,|u|^2/(xH_j)$, and $\eta$ is a nonzero smooth function of compact support, then the real Cartesian test $Z_i=u(r)\eta(v/L)$ has
\begin{equation}
\mathcal Q[Z_i]=-AL\int_{\mathbb R}\eta^2(s)\,\dd s
+\frac{B_v}{L}\int_{\mathbb R}[\eta'(s)]^2\,\dd s.
\label{st2:envelope}
\end{equation}
Thus, $L^2>B_v\int_{\mathbb R}[\eta'(s)]^2\,\dd s/[A\int_{\mathbb R}\eta(s)^2\,\dd s]$ is sufficient for strict negativity.
The Wess--Zumino term vanishes because a single real Cartesian polarization has $\operatorname{Im}(Z_i^*\partial_vZ_i)=0$.
This construction uses compactly supported fluctuations on the infinite geodesic.
It therefore does not depend on admitting a nonnormalizable homogeneous mode.
\\

\noindent
The six normal directions are the physical transverse embedding degrees of freedom of a D3 worldvolume inside ten dimensions.
Worldvolume diffeomorphisms remove the four tangential embedding fluctuations, and a gauge transformation removes the longitudinal gauge-field redundancy.
A compact envelope is sufficient to promote a negative radial energy density to a negative total quadratic action, because its longitudinal derivative cost can be made arbitrarily small relative to its volume contribution.
The imaginary Wess--Zumino term can affect saddle phases.
However, its real quadratic contribution vanishes and therefore does not alter the real variational sign established here.

\subsection{Zero-Mode Test for New Stationary Brane Shapes}\label{std:sub1775}

\noindent
The stability calculation also tests whether a new stationary shape can grow continuously out of the one-copy straight solution.
The first nonzero deviation of an analytic branch must be an allowed zero mode of the linearized shape equation, often called the Jacobi equation.
In the neutral normal plane, we write $y\exp(\mathrm{i}\psi)=u(r)\exp[\mathrm{i}(k\xi_1+m\tau/n+\ell v)]$, with $k,m\in\mathbb Z$ and $\ell\in\mathbb R$ on the infinite geodesic or $\ell\in(2\pi/V_1)\mathbb Z$ on the periodic regulator.
In the normalization of Eq.~(\ref{sm:fullmom}), expansion of Eq.~(\ref{sp:metric}) gives the DBI terms $r[xf|u'|^2+(1+hk^2+h(m/n)^2/f+\ell^2)|u|^2]$.
The electric term contributes $-kA(|u|^2)'$, as follows from $y\,dy\wedge d\psi=d(\operatorname{Re}Z)\wedge d(\operatorname{Im}Z)$ for $Z=y\exp(\mathrm{i}\psi)$.
Using $A-xf=x-B$ and $h=1+f$ completes the form:
\begin{align}
{\cal Q}_0={}&\int_{r_H}^{\infty}r\,dr\,\big\{f|r u'-k u|^2\nonumber\\
&+\big[(k+1)^2+h(m/n)^2/f+\ell^2\big]|u|^2\big\}\nonumber\\
&-k\lim_{\Lambda\to\infty}[(x-B)|u|^2]_{r=r_H}^{r=\Lambda}.
\label{new:neutral}
\end{align}
\\

\noindent
The neutral boundary condition can be read from its own large-radius equation, because $u$ here is the hyperbolic coordinate displacement rather than the internal slipping field.
After integration by parts of the electric term, the leading neutral quadratic density is $r^5|u'|^2+r^3(k^2+4k)|u|^2$.
The substitution $u=r^{-\delta}$ gives
\begin{equation}
\delta(4-\delta)+k^2+4k=0,
\qquad \delta_\pm=2\pm|k+2|.
\label{st3:neutralfalloffs}
\end{equation}
The boundary source sets which solution we retain at large radius.
For distinct exponents, the retained solution decays faster, while at $k=-2$ we retain $r^{-2}$ and set the coefficient of $r^{-2}\ln r$ to zero.
In both cases, $u=o(r^{-1})$ makes $(x-B)|u|^2$ vanish at infinity, as in the common Dirichlet cutoff limit.
At the horizon, regularity and the factor $x-B$ make the other endpoint vanish.
The remaining integrand is a sum of squares, all of which could vanish together only for $k=-1$, $m=\ell=0$, and $ru'=-u$.
The candidate $u=c/r$ changes the prescribed complex residue by $c$, so the fixed-source condition permits only $c=0$.
Every other harmonic has a positive term in this integral.
Together with the strict charged comparison in Eq.~(\ref{sm:slipinteger}) and the Maxwell form at fixed flat holonomies, the real Hessian has a trivial kernel at balanced $1\le n\le7$ modulo worldvolume gauge and reparametrizations.
At $n=1$, this also holds for every charge split.
On the fixed-source domain, the complexified Jacobi operator has the form $A_0+\mathrm{i}B_0$, with $A_0,B_0$ real and symmetric.
Its real quadratic expectation probes $A_0$ on both components of a complex displacement, excluding a new zero mode as shown below.
\\

\noindent
For the gauge field, the quadratic action measures the change in field strength.
In worldvolume coordinates $a,b\in\{0,1,2,3\}$ it is $\mathcal Q_M=C_M\int_\Sigma\dd^4\sigma\,\sqrt{g}\,\delta F_{ab}\delta F^{ab}$ with $C_M>0$, $\delta F_{ab}=\partial_a\delta A_b-\partial_b\delta A_a$, and the two indices summed over this range.
If the integral vanishes, a regular fluctuation has $\delta F=0$ everywhere.
Its periods around all noncontractible cycles are fixed, so $\delta A$ is pure gauge on this topology and gives no physical zero mode after imposing the boundary connection.
\\

\noindent
The complexified-kernel argument can be expressed directly as a quadratic identity.
For $\eta=a+\mathrm{i}b$ with real fluctuations $a,b$, symmetry of $A_0$ and $B_0$ on the same fixed-source domain implies
\begin{equation}
\operatorname{Re}\langle\eta,(A_0+\mathrm{i}B_0)\eta\rangle
=\langle a,A_0a\rangle+\langle b,A_0b\rangle.
\label{st3:complexkernel}
\end{equation}
Here, the Hermitian pairing means integration over the reference worldvolume $\Sigma$ with complex conjugation on its first entry and contraction over the field-component ranges stated above; all surface terms use the boundary completion already specified.
If $(A_0+\mathrm{i}B_0)\eta=0$, both nonnegative terms must vanish, so the real-kernel result forces $a=b=0$ after the gauge redundancies are removed.
This implication requires injectivity but not a uniform positive lower bound on the continuous spectrum.
\\

\noindent
We compare the straight family with another analytic family of smooth stationary normal graphs through the same one-copy solution at the same sources.
The coordinates keep the period and radial domain fixed, so the Taylor coefficients are finite-action, source-preserving displacements in the same space.
The first coefficient where the families differ must solve the homogeneous Jacobi equation.
Its trivial kernel gives uniqueness along the common connected analytic interval, even on a noncompact worldvolume with no uniform spectral gap.
Independent saddles, singular limits and changes of integration cycle remain possible.
\\

\noindent
A Jacobi field is an infinitesimal deformation that satisfies the stationary equation to first order.
Here the boundary condition also requires it to preserve the sources.
Analyticity matters because a smooth function can separate from zero while all its derivatives at the origin vanish, as $\exp(-1/t^2)$ does when extended by zero at $t=0$.
The argument thus permits nonanalytic branches and disconnected saddles in other charge sectors, and leaves their integration weights open.
\\

\noindent
The coefficient argument can be written explicitly as an equation for the difference between two proposed branches.
If $\mathscr F(n,X)=0$ denotes the stationary embedding equation, and $X_{\rm st}(n)$ is the known straight family, a first nonzero difference would have the form $X(n)-X_{\rm st}(n)=(n-1)^pX_p+O((n-1)^{p+1})$ with integer $p\ge1$.
The equation for this difference is
\begin{equation}
0=\mathscr F(n,X(n))-\mathscr F(n,X_{\rm st}(n))
=(n-1)^p\mathcal J_1X_p+O((n-1)^{p+1}),
\label{st3:analyticbranch}
\end{equation}
Here $\mathcal J_1$ is the fixed-source Jacobi operator at one copy.
All derivatives of the known straight branch cancel before the first coefficient $X_p$ of the difference is reached.
The operator has no allowed nonzero zero mode, so $X_p$ must vanish, contradicting the supposition that it is the first nonzero coefficient.
An existing analytic family with the same one-copy solution must therefore coincide with the straight family on the connected interval where both are defined.
This uniqueness argument assumes the families exist and leaves open branches outside that continuation.

\section{Lorentzian Dynamics, Conserved Charges, and Supersymmetry}\label{app:energy}

\noindent
We continue the coordinate along the defect geodesic to real time to compare the energies and rotation charges of branes with the same boundary sources.
The energy bound involves a particular combination of angular momenta and momentum around the replica circle.
The magnetic flux contributes to the angular momenta even for a static brane.
At five copies with one applied charge, an exact rotating cap lowers the energy by $N/10$. It raises this charge combination by precisely $N/10$.
It saturates the bound at its own charge, leaving the straight brane's fixed-charge bound intact.

\subsection{Energy, Supersymmetry, and Conserved Charges in Real Time}\label{std:energy}

\noindent
The Euclidean trial shapes of Sec.~\ref{std:axis} keep the brane's outer sources fixed, but they can carry different conserved charges.
To compare energies at a fixed charge, we continue the coordinate $v$ along the defect geodesic to real time, $v=\mathrm{i}t_{\rm L}$.
The replica angle $\tau$ remains a spatial circle of period $2\pi n$.
A motion that conserves a rotation charge can connect only endpoints with the same value of that charge.
A rotation charge is the derivative of the action with respect to angular velocity, so a term linear in velocity, such as the Wess--Zumino coupling to the Ramond--Ramond potential, can give a charge even to a static brane.
\\

\noindent
We derive the Hamiltonian for this choice of time in Appendix~\ref{std:sub1789} and the charge bound from type-IIB supersymmetry in Appendix~\ref{std:sub1887}~\cite{Drukker:2008wr,Ciceri:2014wya,Martucci:2011dn}.
The subsequent calculations give the normal modes, the flux contributions to the charges, the exact rotating solutions, and their spinor and regularity tests.
Here the bound and an explicit rotating brane show when a lower energy is compatible with the same boundary conditions.
\\

\noindent
At zero scalar residue, the straight brane minimizes the energy among probes that share its combined rotation charge, flux data, and regulated boundary.
In the one-plane family with one applied charge, five is the first integer number of copies for which a smooth rotating cap has lower energy.
The explicit cap lowers the energy by $N/10$ and raises the combined charge by $N/10$, saturating the bound at a different charge.

\subsubsection{Charge Fixed by Energy Bound}

\noindent
At zero scalar residue, a simultaneous half-turn in the three normal planes fixes each point of the straight brane.
By ten-dimensional chirality, its action on a background spinor gives the D3 kappa projector, whose oriented eigenspace selects the supersymmetries preserved by the brane.
On unquotiented $\mathbb H^3$, rotational symmetry pairs the opposite spin weights with equal multiplicities, so half the complex background supersymmetries pass this test.
Each of the two preserved spinors gives an energy bound, called a calibration bound because a differential form constrains the brane volume and its coupling to flux.
The two inequalities have opposite contributions from $J_\psi-J_{\xi_1}$, the difference of rotations in the external normal plane and the wrapped internal circle.
Their average therefore eliminates this difference.
\\

\noindent
We use $E$ for the Hamiltonian in $t_{\rm L}$, $J_i$ for rotation in internal plane $i\in\{2,3\}$, and $P_\tau$ for the charge that translates a brane field as $\delta Z=\partial_\tau Z$ in static gauge.
For any energy or charge $Q$, we write $\Delta Q=Q[\text{probe}]-Q[\text{reference}]$, using identical boundary sources and subtractions for both terms.
The reference is the straight probe at zero residue or the profile in Eq.~(\ref{p:embed}) at the prescribed finite residue.
At the same regulated boundary and fixed relative D3, dissolved-string and flux classes, the bound reads
\begin{equation}
\boxed{\Delta(E+\mathcal J)\ge0,\qquad
\mathcal J=\sum_{i=2}^{3}(1-t_i)J_i-P_\tau .}
\label{main8:charge}
\end{equation}
Here $t_i=(1-1/n)s_i$ are the rotation weights of the fixed sources.
This inequality on the sum of energy and conserved charges is a Bogomolny--Prasad--Sommerfield (BPS) bound.
The angular charges include the magnetic contribution to the momentum and the surface terms required by the fixed boundary prescription.
A competitor with the same $\mathcal J$ must have $\Delta E\geq0$.
Along the geodesic, the sum of tension and flux coupling gives the same combination of charges.
\\

\noindent
Fixing the rotation charge constrains both the initial shape and its motion because the background field contributes to the momentum.
We compare initial data $\mathfrak X$ with reference data $\mathfrak X_0$ at the same boundary, relative flux and scalar residue.
For any twice differentiable path $\mathfrak X(\lambda)$ through $\mathfrak X_0$ that preserves $\mathcal J$ exactly, Eq.~(\ref{main8:charge}) gives
\begin{align}
\mathcal J[\mathfrak X(\lambda)]&=\mathcal J[\mathfrak X_0],\nonumber\\
\Delta E[\mathfrak X(\lambda)]
&=\Delta(E+\mathcal J)[\mathfrak X(\lambda)]\geq0,\nonumber\\
\left.\frac{\dd^2 E[\mathfrak X(\lambda)]}{\dd\lambda^2}\right|_{\lambda=0}
&=\left.\frac{\dd^2(E+\mathcal J)[\mathfrak X(\lambda)]}
{\dd\lambda^2}\right|_{\lambda=0}\geq0.
\label{dyn14:constrainedenergy}
\end{align}
Holding only the first derivative of the charge fixed would leave room for a quadratic change in $\mathcal J$.
At $\lambda=0$, the reference realizes equality, and the inequality holds for displacements of either sign along the same fixed-charge path.
This gives the two-sided minimum needed for the second-derivative bound.
Such a change can affect an energy comparison at the same order as the second variation.
Exact charge conservation along the path gives the fixed-charge minimum in Eq.~(\ref{dyn14:constrainedenergy}).
\\

\noindent
For three balanced copies, the smooth static sequence approaching the real-action bound saves $N/6$ in energy but carries an excess $5N/3$ in $\mathcal J$ in the limit.
Restoring the charge with compact D3 probes costs at least $5N/3$, since $E_{\rm closed}\geq|\mathcal J_{\rm closed}|$ in the trivial homology and flux classes.
Smooth closed branes approach that cost, so adding the two component energies in the classical probe approximation gives the limiting excess $-N/6+5N/3=3N/2$, by Eq.~(\ref{cap9:compact}).
The fixed-charge energy bound constrains small disturbances along the same charge surface.
For each thermal harmonic $\nu=m/n$, Eq.~(\ref{sp8:positive}) expresses the conserved quadratic form as squares of velocity, radial-gradient, and internal angular-gradient terms.
The finite-energy bosonic normal modes in the domain specified in Appendix~\ref{std:sub1810} have real frequencies for finite $n\geq1$, every charge split, and fixed finite scalar residue.
At zero residue, one regular family has $m=0,-1,-2,\ldots$ and $\omega=1-t_i-m/n$ in the occupied internal plane $i\in\{2,3\}$.
The two holomorphic functions on the disk in Eq.~(\ref{rot:holomorphic}) extend these waves to finite amplitude.
The eight-copy negative direction measures the curvature of the real Euclidean action.

\subsubsection{On-Shell Rotating Cap at Five Copies}

\noindent
A smooth brane can lower its energy by changing its charge.
At zero residue with the source in plane $2$, the single-plane rotating caps admit a lower energy precisely when $(k+1)^2/n-k<0$, where the winding is $m=-k$ with integer $k\ge1$.
The threshold $k+2+1/k$ is smallest for $k=1$, so five is the first integer replica in the family to allow this.
At balance, all smooth outer caps in the same family have positive excess energy.
\\

\begin{figure}[htbp]
\centering
\includegraphics[width=83mm]{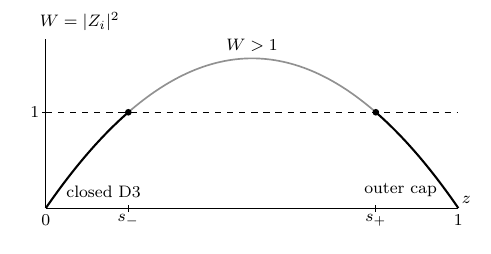}
\caption{The black arcs are the two allowed parts of a once-wound rotating D3 profile.
For $k=1$ and $\mathcal A/d=25/4$, Eq.~(\ref{cap9:graph}) gives $W=1$ at $s_-=1/5$ and $s_+=4/5$.
The filled dots at these two radii mark where the wrapped internal $\xi_1$ circle shrinks to a point.
The left component reaches the thermal tip at $z=0$, and the right component extends to the conformal boundary at $z=1$.
The gray curve continues the algebraic formula between them, where $W>1$ would give a negative squared circle radius.}
\label{fig:cap9}
\end{figure}

\noindent
For $n=5$, $s_2=1$ and $s_3=0$, we take $m=-1$, zero worldvolume two-form, and trivial holonomy about the circle that closes.
The coordinates $Z_i$, $i\in\{1,2,3\}$, describe the three complex internal planes, and $W=|Z_2|^2$ is the squared radius in the occupied plane.
For the amplitude $\mathcal A/d=25/4$ with $d=1/n$, Fig.~\ref{fig:cap9} shows the two physical components of the radial graph.
The root $s=4/5$ selects the component attached to the boundary and lies in the interval of negative excess energy, giving
\begin{align}
z&=\frac{r^2-1/5}{r^2},\qquad
W(z)=\frac{25}{4}z(1-z),\nonumber\\
Z_2&=\sqrt{W(z)}\,
\exp\!\left[-\mathrm{i}\left(\frac{\tau}{5}
+\frac{2t_{\rm L}}5\right)\right],\nonumber\\
Z_1&=\sqrt{1-W(z)}\,\exp(\mathrm{i}\xi_1),\qquad Z_3=0 .
\label{lor11:n5embedding}
\end{align}
The outer branch has $r\ge1$, with $z=4/5$ and $W=1$ at the tip $r=1$, where the $\xi_1$ circle closes with its stipulated trivial holonomy.
Near this tip, $1-W=\tfrac34(r^2-1)+O((r^2-1)^2)$, and the time determinant factor of Eq.~(\ref{sp8:oneDBI}) has the positive tip value $9/20$.
The smooth cap chart of Eq.~(\ref{lor4:capchart}) and the equations verified in Eq.~(\ref{lor8:rotatingeom}) therefore apply to this explicit solution.
At infinity, its amplitude is $\sqrt W=\sqrt5/(2r)+O(r^{-3})$, with no logarithmic source term.
\\

\noindent
The winding supplies a flux contribution even to $J_3$, although the brane has $Z_3=0$.
For winding $m$, this unused plane carries relative charge of magnitude $N|m|$.
In the one-winding example, the root $s=4/5$ gives $S_1(4/5)=1+(4/5)^{-1}=1+5/4=9/4$.
With the same reference, surface improvements and physical normalization as in Eq.~(\ref{cap9:charges}), the four charges are
\begin{align}
\Delta J_2&=-\frac{9N}{4},
&\Delta J_3&=N,\nonumber\\
\Delta P_\tau&=\left(-\frac15\right)
\left(-\frac{9N}{4}\right)=\frac{9N}{20},
&\Delta E&=N\left(\frac25\frac94-1\right)=-\frac{N}{10}.
\label{lor11:n5charges}
\end{align}
The combined charge consequently satisfies
\begin{equation}
\Delta\mathcal J
=\frac15\left(-\frac{9N}{4}\right)+N-\frac{9N}{20}
=\frac{N}{10},\qquad
\Delta(E+\mathcal J)=0 .
\label{lor11:n5bound}
\end{equation}
The smooth real-time solution loses $N/10$ of energy and gains $N/10$ of the combined charge.
It saturates the bound on their sum, but its charge differs from that of the straight solution.
Under $t_{\rm L}=-\mathrm{i}v$, the phase of $Z_2$ becomes $\exp(-2v/5)$ and its independently continued conjugate acquires $\exp(2v/5)$.
These factors generally violate the Euclidean reality condition of Appendix~\ref{std:sub2291}.
A contribution to the balanced three-copy entropy would require the appropriate Euclidean solution, boundary states, and contour for that different source choice.

\subsection{Hamiltonian and Normal Modes}

\noindent
We define energy by continuing the coordinate along the defect geodesic to real time, keeping the replica circle spatial so that the magnetic coupling contributes to the conserved charges.
At zero scalar residue and finite replica number $n\geq1$, the straight brane's regular finite-energy bosonic normal modes have real frequencies for every charge split.
In particular, the direction that lowers the Euclidean action at eight balanced copies does not give an exponentially growing real-time normal mode.

\subsubsection{Real Lorentzian Energy in Geodesic Time}\label{std:sub1789}

\noindent
Energy generates time translations, so the choice of time matters when comparing bulk calculations.
Here the geodesic coordinate $v$ becomes real time $t_{\rm L}$ by $v=\mathrm{i}t_{\rm L}$, with $S_{\rm L}=\mathrm{i}I_E|_{v=\mathrm{i}t_{\rm L}}$.
The hyperbolic space $\mathbb H^3$ then becomes global Lorentzian $\mathrm{AdS}_3$ with metric $\dd\chi^2-\cosh^2\chi\,\dd t_{\rm L}^2+\sinh^2\chi\,\dd\psi^2$.
The replica circle remains a spatial circle and shrinks smoothly to zero radius at $r_H$.
All ten-dimensional bosonic background fields are real after this continuation.
The electric five-form picks up a second factor of $\mathrm{i}$ from $\dd v=\mathrm{i}\dd t_{\rm L}$, while the real magnetic part has no component along $v$.
Ref.~\cite{Arav:2024exg} studied backgrounds of this type, with $\mathrm{AdS}_3$ slices and an R-symmetry rotation around the spatial circle.
Time translations now assign a Lorentzian energy to each static probe, independently of the state later chosen at a replica junction.
\\

\noindent
The static target metric is $-\mathcal N^2\dd t_{\rm L}^2+G_{IJ}\dd X^I\dd X^J$, so a clock at fixed spatial coordinates measures proper time $\mathcal N\dd t_{\rm L}$, with lapse $\mathcal N>0$.
To measure a change of shape, we first remove any velocity due to sliding the coordinate labels along the brane.
With the brane time set equal to $t_{\rm L}$, the induced spatial metric $h_{ab}$ gives this sliding velocity as $\beta^a=h^{ab}G(\dot X,\partial_bX)$.
The remaining velocity $V=\dot X-\beta^a\partial_a X$ is perpendicular to the brane.
The same change of frame gives $B_{ab}=\mathcal F_{ab}$ and $E_a=\mathcal F_{0a}-\beta^b B_{ba}$ for the magnetic and electric fields, with $2\pi\alpha'$ absorbed in $\mathcal F$.
Only the symmetric part $S^{ab}=[(h+B)^{-1}]^{(ab)}$ enters the electric-field term in the DBI density,
\begin{align}
{\cal L}_{\rm DBI}&=-W\sqrt{\Delta},\qquad
W=T_3\sqrt{\det(h+B)},\nonumber\\
\Delta&=\mathcal N^2-G(V,V)-E_a S^{ab}E_b .
\end{align}
The positive matrix $S$ makes $E_a S^{ab}E_b$ nonnegative, so both a normal velocity and an electric field reduce the expression under the square root.
The indices $a,b,c\in\{1,2,3\}$ label spatial worldvolume coordinates, and $I,J\in\{1,\ldots,9\}$ label the nine spatial target coordinates.
Repeated contracted indices in these Hamiltonian formulas are summed over these ranges; $h$, $B$, and $S$ are $3\times3$ matrices, whereas $G$ is a $9\times9$ matrix.
The vector $V$ is the component of the embedding velocity orthogonal to the spatial brane, since $G(V,\partial_aX)=0$ by construction.
The shift $\beta^a$ removes motion produced solely by relabeling worldvolume points.
The two-form $\mathcal F$ is the gauge-invariant worldvolume field strength; in the present background $B_2=0$, so $\mathcal F=2\pi\alpha'F$, with $\alpha'$ the squared string length.
We evaluate the determinant in the frame $\partial_{t_{\rm L}}-\beta^a\partial_a$, which follows the normal motion and allows us to eliminate the spatial block first.
\\

\noindent
Eliminating the spatial block of a matrix changes its remaining time entry by a term built from the time--space entries.
The corrected time entry is called the Schur complement.
Multiplying it by the spatial determinant gives the full determinant, which here reads
\begin{equation}
-\det(P[g]+\mathcal F)
=\det(h+B)\left[\mathcal N^2-G(V,V)-E_aS^{ab}E_b\right].
\end{equation}
Each component $E_aE_b$ has the same value when $a$ and $b$ are exchanged, so the antisymmetric part of $(h+B)^{-1}$ cancels from the sum.
To see the sign of what remains, we put $\widehat B=h^{-1/2}Bh^{-1/2}$ for a positive spatial metric $h$.
For every real vector $v$, antisymmetry gives $v^{T}(1-\widehat B^2)v=|v|^2+|\widehat B v|^2$, positive for $v\ne0$.
Consequently, $S=h^{-1/2}(1-\widehat B^2)^{-1}h^{-1/2}$ is positive as well.
We use a time-independent RR potential $C_4=\dd t_{\rm L}\wedge C_e+C_m$.
Its electric density is $\mathcal C=T_3 P[C_e]_{123}$.
The magnetic coupling is linear in $\dot X$, and the constant-axion coupling is linear in $\mathcal F_{0a}$.
Differentiation with respect to these velocities therefore adds terms to the canonical momenta even when the velocities vanish.
\\

\noindent
The kinetic momenta are the canonical momenta after subtracting the Wess--Zumino contributions.
The electric displacement and the normal projection of the embedding momentum are
\begin{equation}
\pi_{\rm kin}^{a}=\frac{W S^{ab}E_b}{\sqrt\Delta},\qquad
p_{I,\perp}^{\rm kin}=\frac{W G_{IJ}V^J}{\sqrt\Delta}.
\end{equation}
A spatial magnetic field can carry momentum tangent to the brane together with the electric field.
To find this part of the brane momentum, we vary the shift $\beta^a$, which controls how the spatial coordinates on successive time slices line up, and keep track of the induced change in $E_a$, which gives
\begin{align}
p_I^{\rm kin}
&=\frac{W G_{IJ}V^J}{\sqrt\Delta}
-\pi_{\rm kin}^{a}B_{ba}h^{bc}G_{IJ}\partial_cX^J,\nonumber\\
p_I^{\rm kin}\partial_bX^I+\pi_{\rm kin}^{a}B_{ba}&=0.
\label{lor2:momentumconstraint}
\end{align}
The second line expresses invariance under a change of the spatial coordinates on the brane.
A coordinate displacement along the brane moves its field labels too, and the two momentum terms cancel for this pure relabeling.
\\

\noindent
The shift-dependent terms cancel between the embedding and gauge contributions to the Legendre transform.
Indeed, $\dot X=V+\beta^b\partial_bX$ and $\mathcal F_{0a}=E_a+\beta^bB_{ba}$ imply
\begin{align}
p_I^{\rm kin}\dot X^I+\pi_{\rm kin}^{a}\mathcal F_{0a}
&=p_{I,\perp}^{\rm kin}V^I+\pi_{\rm kin}^{a}E_a\nonumber\\
&=\frac{W}{\sqrt\Delta}\left[G(V,V)+E_aS^{ab}E_b\right].
\end{align}
The contraction in the first line uses Eq.~(\ref{lor2:momentumconstraint}), so it remains valid when the spatial magnetic flux is nonzero.
Adding the negative of the DBI Lagrangian gives $W\mathcal N^2/\sqrt\Delta$, because the three contributions in the definition of $\Delta$ sum to $\mathcal N^2$.
The remaining gauge constraint is Gauss' law, which removes the bulk term multiplying the nondynamical time component of the gauge potential from the Hamiltonian.
The integration by parts also produces electric displacement times the boundary electrostatic potential.
We use the energy with no externally supplied electric work, so this boundary term vanishes in the zero-electric-source convention; a nonzero prescribed boundary potential would require its work term in the generator.
On this constraint, the full Legendre transform is
\begin{equation}
{\cal H}=\frac{W\mathcal N^2}{\sqrt{\Delta}}-\mathcal C
\ \geq\ \mathcal N W-\mathcal C .
\end{equation}
Equality requires the normal velocity $V$ and the electric field $E_a$ to vanish.
The canonical momenta can still contain the contributions from the background potentials.
At zero spatial flux, the induced electric displacement satisfies Gauss' law.
In an orthonormal spatial frame, a real antisymmetric $3\times3$ matrix $B$ has eigenvalues $0,\pm\mathrm i b$ for some real $b$.
Thus, $\det(h+B)/\det h=1+b^2$ in that frame, so switching on magnetic flux at fixed shape can only increase the tension contribution.
When the flux sector contains zero and the momenta and rotation charges are free to vary, the remaining functional is precisely the static DBI term plus the electric Wess--Zumino term.
A time-independent change of RR gauge changes the canonical variables and can add a boundary term.
Separate rotation charges can therefore be compared using a common regulated boundary and RR gauge, or using the gauge-improved Noether charges.
\\

\noindent
The same inequality can be expressed entirely in kinetic momenta, so that the variables being minimized are explicit.
With $(S^{-1})_{ab}$ the inverse of the positive matrix $S^{ab}$, the two momentum formulas give
\begin{align}
\mathscr P^2
&:=G^{IJ}p_{I,\perp}^{\rm kin}p_{J,\perp}^{\rm kin}
+\pi_{\rm kin}^{a}(S^{-1})_{ab}\pi_{\rm kin}^{b}
=W^2\frac{\mathcal N^2-\Delta}{\Delta},\nonumber\\
\mathcal H&=\mathcal N\sqrt{W^2+\mathscr P^2}-\mathcal C .
\label{lor12:canonicalenergy}
\end{align}
The square root makes the energy cost of motion explicit.
At a given nondegenerate spatial shape, $W$ and $\mathcal N$ are positive, and every nonzero normal kinetic momentum or kinetic electric displacement increases the quantity under the root.
The tangential momentum is already fixed by Eq.~(\ref{lor2:momentumconstraint}), since sliding a coordinate along the brane only relabels the same points.
The minimum over the independent momenta occurs at $\mathscr P^2=0$.
To obtain the conserved angular charges, we must still add the shifts from the Wess--Zumino coupling, so a brane at rest can carry angular momentum.
\\

\noindent
At three balanced copies, the smooth static trial gives initial data with lower energy even though these data need not be stationary in real time.
We write $E$ for energy and $E_{K_0}=E+\mathcal J$ for the averaged generator derived below.
Multiplying the limiting shift $-1/36$ by $T_3(2\pi n)(2\pi)$ gives $-N/6$ in energy units.
This comparison allows the angular charges to vary.
We fix the singly wrapped regulated boundary, relative homology, zero scalar residue, and compatible holonomies, admit zero flux, and exclude other ends.
The tangent-plane bound applies to every allowed shape, and a sequence of static shapes approaches it without a smooth stationary minimizer.
Fixing the angular charge requires retaining even the contribution to momentum present at rest.
\\

\noindent
Locally, a term linear in an angular velocity has the form $b(q)\dot\varphi$, where $q$ denotes the shape.
Differentiation with respect to $\dot\varphi$ adds $b(q)$ to the momentum even at zero speed.
In the Legendre transform, the corresponding $b(q)\dot\varphi$ in momentum times velocity cancels the same term in the Lagrangian.
This is a Berry term, and the exterior derivative of its velocity coefficient as a one-form on shape space gives its curvature.
Two static shapes can therefore have different angular momenta even when the Berry term vanishes in each static Lagrangian.
\\

\noindent
Cutting the Euclidean cylinder at its ends gives a propagation amplitude between the states prepared at the two cuts.
For its leading exponential to measure the unrestricted ground energy, we must identify the Hilbert space, check that the summed ground-state overlap survives, and control the normalized factors multiplying the end states.
Closing the ends to take a trace, inserting a charge projector, or giving fermions a grading changes the weights assigned to states.
Reflection in $v$ relates the phases of conjugate real configurations. However, it leaves the endpoint overlaps and the positivity of the supersymmetric integral undetermined.
\\

\noindent
For a transfer generator $H_v$ admitting a convergent discrete spectral resolution, the cylinder statement takes the spectral form
\begin{equation}
\mathcal A(\ell,\eta)=\sum_{\alpha\in\mathscr S_v}
c_{{\rm out},\alpha}(\eta)c_{{\rm in},\alpha}(\eta)
\exp(-\ell\varepsilon_\alpha),\qquad
H_v|\alpha\rangle=\varepsilon_\alpha|\alpha\rangle,
\label{lor7:capamplitude}
\end{equation}
Here $\ell>0$ is the separation of the caps, $\eta>0$ regulates each cap, and $\mathscr S_v$ labels a finite or countable discrete spectrum.
For state $\alpha$, the two factors are the amplitudes to prepare and to receive it, using left and right eigenvectors if $H_v$ is not self-adjoint.
States of equal energy have the same exponential and contribute the sum of these products, which can cancel for complex or graded weights.
A continuous spectrum gives an energy integral.
To identify $H_v$ with our real-time Hamiltonian, we must match the continuation, boundary conditions, and integration contour.
Even then, fixing a charge selects eligible states but leaves their preparation and reception amplitudes to be determined.
For example, a cap factor $\eta^\sigma$ adds $\sigma\ln\eta$ to the logarithm without changing any energy or charge.
Its contribution to the replica exponent depends on the empty-background and one-sheet subtractions and on how $\eta$ tracks the cutoff.

\subsubsection{Real Frequencies and Exact Rotating Modes}\label{std:sub1810}

\noindent
A normal mode is a disturbance with a definite time frequency.
We follow it in the real time defined by $v=\mathrm{i} t_{\rm L}$ and separate its spatial variation into integer harmonics $m,\ell_1\in\mathbb Z$ on the $\tau$ and $\xi_1$ circles, respectively.
Writing $u_i=t_i$ and $\nu=m/n$, the displacement in a charged plane takes the form $Z_i=\zeta(x,t_{\rm L})\exp[\mathrm{i}(\nu\tau+\ell_1\xi_1)]$.
We suppress a common positive factor and use $x=r^2$, which runs from the smooth tip at $B=r_H^2$ to infinity, with open exterior $x>B$.
The action to quadratic order has density
\begin{align}
{\cal L}_2={}&D_j|\dot\zeta|^2+b_j\operatorname{Im}(\bar\zeta\dot\zeta)
-p_j|\zeta'|^2-M_{\nu,\ell_1}|\zeta|^2,\nonumber\\
D_j={}&(x+q_j)^{-1},\quad b_j=2q_jD_j^2,\nonumber\\
p_j={}&4x(x-B)(x-C)D_j,\nonumber\\
M_{\nu,0}={}&-1-\frac{u_i}{n(x-C)}+\frac{2u_i\nu}{x-C}
+\frac{(x+q_i)\nu^2}{(x-B)(x-C)},\nonumber\\
M_{\nu,\ell_1}={}&M_{\nu,0}+H_i\ell_1^2 .
\label{sp8:action}
\end{align}
Primes here denote $d/dx$.
\\

\noindent
The indices satisfy $i,j\in\{2,3\}$ and $j\ne i$, so each fluctuating complex plane couples to the charge parameter of the other plane through $D_j$ and $b_j$.
The integer $m$ enforces single-valuedness around the thermal circle, while $\ell_1$ enforces single-valuedness around the wrapped internal circle.
The symbol $\operatorname{Im}$ denotes the imaginary part, and the overbar denotes complex conjugation.
The coefficient $D_j>0$ is the kinetic weight, while $p_j>0$ on $x>B$ is the radial derivative weight.
The sign of $b_j$ follows by continuing the imaginary Wess--Zumino term in Eq.~(\ref{sm:fullmom}) and the formula following it.
In particular, a field at rest can carry charge under the $i$-th internal rotation.
For the conventions $\delta_i Z_i=\mathrm{i}Z_i$ and $\delta_\tau Z_i=\partial_\tau Z_i$, the angular momenta in this harmonic are
\begin{equation}
J_i=\int_B^\infty\dd x\,\big[2D_j\operatorname{Im}(\bar\zeta\dot\zeta)+b_j|\zeta|^2\big],
\qquad P_\tau=\nu J_i .
\end{equation}
These are normalized changes from the straight brane.
We define
\begin{align}
O_m&=1-u_i-\nu,\qquad z=(x-B)/(x-C),\nonumber\\
F_m&=(x-C)^{-1/2}z^{-m/2}.
\end{align}
Using $B-C=1/n$ gives $F_m'/F_m=-(x-B+\nu)/[2(x-B)(x-C)]$.
\\

\noindent
The real, positive profile $F_m$ sets a reference scale for comparing fluctuations at each $x>B$.
Regularity where the thermal circle closes is imposed on the physical field $\zeta$, even when $F_m$ itself diverges there.
At an outer cutoff $X>B$, writing $\zeta=F_m\eta$ separates the cost of changing the ratio $\eta$ from contributions at the two ends.
\begin{align}
\int_B^X p_j|\zeta'|^2\,\dd x
&=\int_B^X\left[p_jF_m^2|\eta'|^2
-\frac{(p_jF_m')'}{F_m}|\zeta|^2\right]\dd x
+\left[p_j\frac{F_m'}{F_m}|\zeta|^2\right]_B^X .
\end{align}
This identity is called a ground-state transformation even when $F_m$ itself is not a normalizable eigenfunction.
Expanding $|(F_m\eta)'|^2$ and integrating the mixed term by parts gives the displayed endpoint contribution.
The derivative left inside the integral can be evaluated with the identities
\[
p_j\frac{F_m'}{F_m}=-\frac{2x(x-B+\nu)}{x+q_j},
\qquad
\frac{(p_jF_m')'}{F_m}
=\left(p_j\frac{F_m'}{F_m}\right)'
+p_j\left(\frac{F_m'}{F_m}\right)^2 .
\]
In the resulting rational expression, the STU relations $B=(1-u_i)(1-u_j)$, $C=u_i u_j$, and $q_j=u_j(1-u_i)$ give
\begin{equation}
\frac{(p_jF_m')'}{F_m}=M_{\nu,0}+b_jO_m-D_jO_m^2 .
\label{sp8:factor}
\end{equation}
Combining the velocity square with this radial factorization yields the contribution of each harmonic to the conserved quadratic charge:
\begin{align}
E_2+O_mJ_i =\int_B^\infty\dd x\,\big\{&
D_j|\dot\zeta+\mathrm{i}O_m\zeta|^2
+p_jF_m^2|(\zeta/F_m)'|^2\nonumber\\
&+H_i\ell_1^2|\zeta|^2\big\}.
\label{sp8:positive}
\end{align}
The squares give a positivity result only after both endpoint contributions have been accounted for.
At the bolt, a regular field with $m\ne0$ vanishes as $O((x-B)^{|m|/2})$, fast enough to remove the endpoint contribution even when $F_m$ diverges.
For $m=0$, both fields are finite there, and the endpoint term again vanishes.
At the outer end, compactly cut off profiles give zero directly.
A source-free tail $\zeta\sim c/\sqrt{x}$ at $\ell_1=0$ leaves $-2|c|^2$ in this doubled radial normalization.
The fixed-source Breitenlohner--Freedman boundary term of Eq.~(\ref{sl:taper}) contributes the opposite amount, leaving the finite squares displayed above throughout the stated closed domain.
\\

\noindent
The distinction between a static energy variation and a fixed-charge variation is explicit already at quadratic order.
We take $m=\ell_1=0$ and initial data $\zeta(x)=\lambda_{\rm amp}\zeta_0(x)$, $\dot\zeta=0$, where $\lambda_{\rm amp}$ is a real amplitude near zero and $\zeta_0$ is a nonzero regular source-free radial profile in the charge-form domain.
Writing $\mathcal J_2$ for the quadratic change in the calibrated charge, the displayed Noether momentum gives
\begin{align}
\mathfrak j_i&=(1-u_i)\int_B^\infty b_j|\zeta_0|^2\,\dd x,
&\mathcal J_2(\lambda_{\rm amp})&=\lambda_{\rm amp}^2\mathfrak j_i,\nonumber\\
\left.\frac{\dd\mathcal J_2}{\dd\lambda_{\rm amp}}\right|_{\lambda_{\rm amp}=0}&=0,
&\left.\frac{\dd^2\mathcal J_2}{\dd\lambda_{\rm amp}^2}\right|_{\lambda_{\rm amp}=0}&=2\mathfrak j_i>0
\qquad(q_j>0).
\label{dyn16:staticcharge}
\end{align}
For $q_j>0$, both $1-u_i$ and $b_j=2q_j/(x+q_j)^2$ are positive, and bounded $b_j/D_j$ at finite $n$ makes the integral finite.
The charge therefore rises for either sign of the disturbance, even when the initial velocity is zero.
A negative-energy trial of this form makes precisely this quadratic change of charge, whereas Eq.~(\ref{dyn14:constrainedenergy}) fixes it.
The required $q_j>0$ holds for the uncharged slipping mode at the one-charge instability and for either slipping mode at balance when $n>1$.
\\

\noindent
Near the outer boundary, the radial equation determines which disturbances can survive when the external source is held fixed.
At large $x$, its leading coefficients are $p_j=4x^2+O(x)$, $D_j=x^{-1}+O(x^{-2})$, and $M_{\nu,\ell_1}=-1+\ell_1^2+O(x^{-1})$.
For a power $\zeta=x^a$, the leading derivative is $(4x^2\zeta')'=4a(a+1)x^a$, so matching the terms proportional to $x^a$ gives $4a(a+1)=\ell_1^2-1$ and hence
\begin{equation}
a_\pm=\frac{-1\pm|\ell_1|}{2}.
\end{equation}
At $\ell_1=0$, the powers merge at $a=-1/2$. The independent leading behavior is $x^{-1/2}\ln x$, as seen by taking the difference of the two powers and dividing by the difference in their exponents before they merge.
The resulting profile is $\zeta=x^{-1/2}[c_{\rm src}\ln x+c_{\rm vev}+o(1)]$.
The zero-source condition sets $c_{\rm src}=0$, leaving $c_{\rm vev}$ free to describe a response of the brane.
For $|\ell_1|>0$, the same physical prescription selects the faster-decaying power $a_-$, for which the endpoint term vanishes.
Square integrability tests the size of a disturbance, whereas fixing its source specifies which boundary experiment the disturbance describes.
\\

\noindent
The finite BF counterterm is part of the definition of the renormalized generator.
For the $\ell_1=0$ tail, the leading quantities $p_j\sim4x^2$ and $F_m'/F_m\sim-1/(2x)$ give the endpoint value $-2|c_{\rm vev}|^2$ explicitly.
The counterterm contributes $+2|c_{\rm vev}|^2$ in the same quadratic normalization, leaving only the bulk squares in Eq.~(\ref{sp8:positive}).
For time-dependent data, the same source-free boundary condition makes the renormalized symplectic flux through infinity vanish; a boundary condition that exchanges flux with an external source would require a different conserved generator.
\\

\noindent
The radial boundary pairing makes this flux statement explicit for the BF mode.
For two solutions $\zeta_a=x^{-1/2}(c_{{\rm src},a}\ln x+c_{{\rm vev},a}+o(1))$, with $a=1,2$, the leading pairing is
\begin{equation}
\lim_{x\to\infty}p_j
(\bar\zeta_1\zeta_2'-\bar\zeta_1'\zeta_2)
=4(\bar c_{{\rm vev},1}c_{{\rm src},2}
-\bar c_{{\rm src},1}c_{{\rm vev},2}).
\end{equation}
It vanishes when both variations preserve the source-free condition.
The regular bolt expansion gives zero pairing at the other endpoint, so the radial operator has no residual boundary contribution on this domain.
\\

\noindent
We first compute the quadratic charge for smooth disturbances of compact support and extend it to limits with finite renormalized charge and finite squares.
At the Breitenlohner--Freedman (BF) mass bound, the two radial powers coincide, producing an independent logarithmic solution.
Removing its source still allows an $x^{-1/2}$ response.
Its finite boundary term is needed for the positive squares to equal the conserved charge.
\\

\noindent
The common charge is $E_2+\sum_{i=2}^{3}(1-u_i)J_i-P_\tau$.
In the neutral bending sector, completing the time and translation square in Eq.~(\ref{new:neutral}) replaces $h\nu^2/f$ by $(h/f-1)\nu^2=\nu^2/f$, leaving a nonnegative form.
For the Maxwell field, the induced combination of geodesic time translation and unit $\tau$ translation is future timelike, of squared norm $-1/\sqrt H$ on the straight brane.
The Maxwell stress tensor has nonnegative flux against it.
\\

\noindent
For a finite-norm mode with time dependence $\exp(-\mathrm{i}\omega t_{\rm L})$, the radial equation is $-(p_j\zeta')'+(M_{\nu,\ell_1}+b_j\omega-D_j\omega^2)\zeta=0$.
We shift the frequency to $s=\omega-O_m$ and set $A=\int_B^\infty D_j|\zeta|^2\,\dd x>0$ and $B_1=\int_B^\infty(b_j-2D_jO_m)|\zeta|^2\,\dd x$.
The two spatial squares on the right of Eq.~(\ref{sp8:positive}) sum to $C_1\ge0$.
Multiplication by $\bar\zeta$ and integration in the radial coordinate then turn the mode equation into a scalar quadratic in $s$,
\begin{equation}
A s^2-B_1s-C_1=0 .
\end{equation}
All coefficients are real, and the discriminant is nonnegative, even when $\zeta$ is complex.
\\

\noindent
The discriminant is $B_1^2+4AC_1$, with $A>0$ and $C_1\ge0$.
For $C_1>0$, it is strictly positive, so both roots are real and distinct.
For $C_1=0$, the spatial squares in Eq.~(\ref{sp8:positive}) require $\ell_1=0$ and $\zeta$ proportional to $F_m$, and bolt regularity then forces $m\le0$.
Writing $k=-m\ge0$, the bound $q_j/(x+q_j)\le q_j/(B+q_j)=u_j$ and the identity $O_m=u_j+(k+1)/n$ give
\[
B_1=2\int_B^\infty D_j
\left(\frac{q_j}{x+q_j}-O_m\right)|\zeta|^2\,\dd x
\le -\frac{2(k+1)}{n}A<0.
\]
When both spatial squares vanish, $C_1=0$ and the quadratic factors as $s(As-B_1)=0$.
Since $B_1<0$ at finite $n$, the shifted root $s=0$ is simple and corresponds to $\omega=O_m$ in geodesic time.
Each actual radial mode must pass this test. However, both $B_1$ and $A$ depend on the radial profile, so the two roots do not, by themselves, give two independent modes.
A real $\omega$ keeps the magnitude of $\exp(-\mathrm{i}\omega t_{\rm L})$ constant and thus excludes exponential growth of the charged mode.
The neutral modes and the physical Maxwell modes also have real frequencies with the stated regular boundary conditions and positive kinetic energy.
The linear bosonic spectrum of this straight, zero-residue probe consequently has no exponentially growing normal mode at any finite $n\ge1$ in geodesic time.
A bound on polynomial growth for arbitrary initial data would also require control of the full time evolution.
\\

\noindent
The frequency equation follows from the time-domain Euler--Lagrange equation
\begin{equation}
D_j\ddot\zeta+\mathrm{i} b_j\dot\zeta-(p_j\zeta')'
+M_{\nu,\ell_1}\zeta=0,
\end{equation}
where $b_j$ is independent of time.
Substitution of $\zeta=\exp(-\mathrm{i}\omega t_{\rm L})\zeta_\omega(x)$ produces the linear term $+b_j\omega$, whose sign is fixed by the Berry term rather than by an arbitrary frequency convention.
After the shift $\omega=O_m+s$, the radial factorization isolates the nonnegative contribution $C_1$, yielding $C_1+B_1s-As^2=0$.
The argument applies to a candidate mode with complex $\omega$ because all coefficient integrals contain $|\zeta_\omega|^2$ and the renormalized boundary pairing vanishes on the same domain.
\\

\noindent
An explicit tower has $\ell_1=0$, $m=0,-1,-2,\ldots$, $\zeta=F_m\exp\big(-\mathrm{i}O_mt_{\rm L}\big)$.
The wave is regular at the bolt, source-free, and has finite $\int_B^\infty D_jF_m^2\,\dd x$.
This tower saturates Eq.~(\ref{sp8:positive}); it is not a completeness assertion.
At $n=1$, its frequencies reduce to $1+|m|$.
At balanced $n=3$, the two examples $m=0,-1$ have $\omega=2/3,1$.
\\

\noindent
The norm of the explicit tower can be bounded without evaluating a special function.
For $k=-m\ge0$ and $d=B-C=1/n$, the change of variables $z=(x-B)/(x-C)$ gives
\begin{align}
\int_B^\infty D_jF_m^2\,\dd x
&=\int_0^1\frac{z^k\,\dd z}{d+u_j(1-z)},\nonumber\\
\frac{1}{(d+u_j)(k+1)}
&\le\int_B^\infty D_jF_m^2\,\dd x
\le\frac{1}{d(k+1)}.
\label{lor2:modenorm}
\end{align}
The positive denominator is bounded away from zero for every fixed finite replica number.
The upper estimate is not uniform as $n\to\infty$, so the finite-$n$ statement does not implicitly include the extremal limit.
A negative real Euclidean Hessian at balanced $n=8$ therefore detects a different property from Lorentzian exponential growth.

\subsection{Supersymmetry and Fixed-Charge Bound}

\noindent
A supersymmetry preserved by the probe must respect the background fields and satisfy a projection fixed by the brane's tangent plane.
Two such supersymmetries give energy inequalities whose average bounds the energy in terms of a definite combination of angular momenta and momentum around the replica circle.
At zero scalar residue, a brane with the same value of this combination, the same regulated boundary, and the same flux and brane charges as the straight probe has energy at least as large.

\subsubsection{Supersymmetry Data used in Probe Calculation}\label{lor8:susydata}

\noindent
We test supersymmetry by asking whether it leaves the vanishing background fermions equal to zero.
In the bosonic type-IIB sector with D3 action specified by Eqs.~(\ref{geom:iibsector}) and (\ref{geom:d3action}), the axiodilaton is constant, and the three-form strengths vanish.
The fermions set to zero are the complex positive-chirality gravitino $\psi_M$ and the opposite-chirality dilatino $\lambda_{\rm IIB}$, distinct from the coupling $\lambda$.
Curved indices $M,N$ and orthonormal indices $A,B,C,D,E$ range over $0,\ldots,9$, with repeated contracted indices summed.
Our mostly-plus Lorentzian frame has $\{\Gamma_A,\Gamma_B\}=2\eta_{AB}$ and unit-weight antisymmetrization, for example $\Gamma_{AB}=[\Gamma_A,\Gamma_B]/2$.
The parameter $\epsilon=\epsilon_1+\mathrm{i}\epsilon_2$ combines two real Majorana--Weyl spinors of the same chirality, $\Gamma_{11}\epsilon=\epsilon$.
The fermion variations on this background are~\cite{Ciceri:2014wya,Lietti:2017gtc}
\begin{align}
\delta_\epsilon\lambda_{\rm IIB}&=0,\nonumber\\
\delta_\epsilon\psi_M
&=\mathscr D_M\epsilon
=\left(\partial_M+\frac14\omega_M{}^{AB}\Gamma_{AB}
+\frac{\mathrm{i}}{16}\mathcal F_5\Gamma_M\right)\epsilon,
\nonumber\\
\mathcal F_5&=\frac{1}{5!}F_{ABCDE}\Gamma^{ABCDE}.
\label{lor8:killingequation}
\end{align}
The orthonormal coframe $e_M{}^A$ converts coordinate to frame indices, $\Gamma_M=e_M{}^A\Gamma_A$, and its Levi--Civita spin connection $\omega_M{}^{AB}$ transports spinors.
The dilatino variation vanishes because its scalar-gradient and three-form sources both vanish.
The remaining equation $\mathscr D_M\epsilon=0$ transports a surviving symmetry parameter through the background, defining a Killing spinor.
At unit radius, $F_5=4(\operatorname{vol}_{\mathrm{AdS}_5}+\operatorname{vol}_{S^5})$ gives coefficient $\mathrm{i}/(16\cdot5!)=\mathrm{i}/1920$ for $F_{ABCDE}\Gamma^{ABCDE}\Gamma_M$.
At radius $L_{\rm AdS}$, the orthonormal flux has magnitude $4/L_{\rm AdS}$ and its action on the relevant chiral spinor gives magnitude $1/(2L_{\rm AdS})$ in the Killing equation.
Complex conjugation reverses the explicit $\mathrm{i}$, so the spinor, flux and brane orientations must use a common convention.
\\

\noindent
The D3 fermion $\Theta$ is a type-IIB spinor doublet, half of whose components can be removed by a local freedom called kappa symmetry.
A background supersymmetry survives on the brane if its change of $\Theta=0$ can be undone by this local freedom, giving
\begin{equation}
\delta\Theta=\epsilon+(1+\Gamma_\kappa)\varkappa=0,
\qquad \Gamma_\kappa^2=1,
\qquad \Gamma_\kappa\epsilon=\epsilon,
\label{lor8:kappavariation}
\end{equation}
where the local parameter $\varkappa$ is distinct from the scalar residue $\kappa$.
Multiplying the first equation by $1-\Gamma_\kappa$ removes $\varkappa$ because $\Gamma_\kappa^2=1$, leaving the last equation.
Conversely, any $\epsilon$ satisfying that last equation cancels the variation with $\varkappa=-\epsilon/2$.
For the fluxless configurations tested below, the oriented projector in the same complex convention is~\cite{Drukker:2008wr}
\begin{equation}
\Gamma_\kappa=-\mathrm{i}\Gamma_{(4)},\qquad
\Gamma_{(4)}=
\frac{\varepsilon^{\alpha\beta\gamma\delta}
\gamma_{\alpha\beta\gamma\delta}}
{4!\sqrt{-\det\gamma}},\qquad
\gamma_\alpha=\partial_\alpha X^M e_M{}^A\Gamma_A,
\qquad \varepsilon^{0123}=+1 .
\label{lor8:fluxlessprojector}
\end{equation}
The indices $\alpha,\beta,\gamma,\delta\in\{0,1,2,3\}$ label all worldvolume directions and are summed when contracted.
The tensor $\gamma_{\alpha\beta}=P[g]_{\alpha\beta}$ is the induced metric, and $\gamma_{\alpha\beta\gamma\delta}$ is the antisymmetrized product of four pulled-back gamma matrices.
In an oriented orthonormal Lorentzian tangent frame, $\Gamma_{(4)}$ is the product of one timelike and three spacelike gamma matrices, so $\Gamma_{(4)}^2=-1$ and $\Gamma_\kappa^2=1$.
Reversing the D3 orientation changes the projector sign together with its Wess--Zumino charge.
The general-flux competitors in the energy inequality use the full D-brane Hamiltonian theorem~\cite{Martucci:2011dn}; they are not tested with the fluxless projector of Eq.~(\ref{lor8:fluxlessprojector}).
\\

\noindent
These are the fermionic transformation data needed for the classical supersymmetry claims in this paper.
The bosonic variations vanish when all fermion fields vanish, and the classical embedding and gauge equations then follow from the bosonic D3 action.
The bosonic normal-mode calculation yields no fermionic fluctuation spectrum, and a complete fermion action is not needed for the projector or energy arguments used here.

\subsubsection{Nonlinear Lorentzian Bound at Fixed Conserved Charges}\label{std:sub1887}

\noindent
An energy comparison requires a prescription for what the brane can exchange with its surroundings.
On the real Lorentzian continuation, we hold fixed the spatial Noether charges, the relative D-brane and dissolved-string charges, and the regulated boundary.
Within this class, the straight zero-flux D3 at $\kappa=0$ minimizes the classical energy.
We first compare deformations supported away from the boundary and then take their closure whenever the renormalized energy and charges are limits of the compact-data differences.
\\

\noindent
The smooth magnetic $\mathrm{AdS}_3$-sliced STU solution is supersymmetric in Lorentzian signature on the branch with one vanishing monodromy~\cite{Arav:2024exg}.
Equivalently, the complex Killing solution continues locally through $v=\mathrm{i} t_{\rm L}$ and extends over the simply connected geometry with the bounding cigar spin structure as in the global projector test of Appendix~\ref{std:sub2616}.
In a real Lorentzian Majorana frame, a complex positive-chirality IIB spinor $\epsilon=\epsilon_1+\mathrm{i}\epsilon_2$ describes two real Majorana--Weyl spinors.
With a real self-dual five-form and no three-forms, its complex-linear Killing equation is exactly the real IIB doublet equation in this notation.
The Lorentzian fluxless D3 projector is $\pm \mathrm{i}\Gamma_T$ in the same notation.
The three normal half-turns, one around the timelike geodesic and two around the internal axes, fix the D3 pointwise.
Their product acts on a chiral spinor as $\pm\Gamma_T$.
At a point on the geodesic, the Spin(2,1) isotropy of $\mathrm{AdS}_3$ commutes with the two internal rotations.
The ambient spinor fiber restricts to copies of its complex spin doublet, and evaluation embeds each joint internal weight space of Killing spinors as an invariant subrepresentation.
Consequently, its spatial Spin(2) weights $\pm1/2$ occur in pairs.
The two characters of the product of half-turns occur, and the one selected by the oriented D3 satisfies the projector along its whole fixed locus.
This gives a physical Lorentzian supersymmetry of the probe for either choice of D3 orientation.
\\

\noindent
The preserving subspace is invariant under the commuting generators $\partial_{t_{\rm L}},\partial_\psi,\partial_\tau,\partial_{\xi_i}$.
We choose a simultaneous weight spinor, namely a Killing spinor on which each commuting circle symmetry acts by a phase.
Global time lifts the compact Cartan of the $\mathrm{AdS}_3$ isometry algebra. It acts with imaginary weights on the finite-dimensional ambient spinor representation even on the universal cover.
The other generators are circle rotations.
Their phases cancel in the Hermitian spinor current $K$, a future, nonvanishing causal Killing vector.
On the open set of regular torus orbits, the orbit and meridian metric blocks are orthogonal.
The mixed Killing equations give $g_{\alpha\beta}\partial_a K^\beta=0$ for orbit coordinate labels $\alpha,\beta\in\{t_{\rm L},\psi,\tau,\xi_1,\xi_2,\xi_3\}$ and meridian coordinate label $a\in\{r,\chi,\mu_2,\mu_3\}$ on a regular chart, so all orbit components are constant.
Invariance of $g_{tt}$ and $g_{\psi\psi}$ fixes $xL$ and $Y$ along $K$.
For $n>1$, some $q_i\ne0$, and invariance of $g_{\tau\xi_i}/g_{\xi_i\xi_i}=a_i(x)$ then fixes $x$, since $a_i'(x)\ne0$.
The internal diagonal components $H_iW_i/L$ fix the remaining meridians.
This extends by continuity to the axes.
At $n=1$, the same Cartans form a maximal torus in the isometry algebra of $\mathrm{AdS}_5\times S^5$.
Thus, after positive normalization,
\begin{gather}
K=\partial_{t_{\rm L}}+\sum_{A=1}^{5} c_A\partial_{\theta^A},\nonumber\\
\theta^A=(\psi,\tau,\xi_1,\xi_2,\xi_3),\qquad A=1,\ldots,5.
\end{gather}
\\

\noindent
The D-brane Hamiltonian calibration inequality of Ref.~\cite{Martucci:2011dn} applies to arbitrary real probe initial data satisfying the gauge constraint and Bianchi identity.
In an invariant RR gauge, the charge it bounds is the canonical $E_K=E-\sum_{A=1}^{5} c_A J_A$, with $J_A$ the momenta for target rotations, including their Wess--Zumino terms.
An equivalent improved charge is used across RR patches.
The lower bound is the integral of a closed generalized calibration together with the pairing of a closed one-form with the conserved fundamental-string displacement class.
It is common to relative homologous deformations with the same boundary, magnetic flux class, and dissolved fundamental-string class.
The straight D3 saturates it by its kappa projector.
\\

\noindent
A generalized calibration is a differential-form bound adapted to the background flux and the conserved energy generator.
Its closedness implies that its integral does not change under a deformation within the same relative homology class, meaning that the difference of the two branes bounds a chain after their common boundary is identified.
The kappa condition $\Gamma_{\rm D3}\epsilon=\epsilon$ states that a background Killing spinor $\epsilon$ also generates a supersymmetry preserved by the brane.
Saturation uses this condition, while the inequality itself applies to all admissible initial data in the comparison class.
Hence
\begin{equation}
\Delta E-\sum_{A=1}^{5} c_A\Delta J_A\geq0 .
\end{equation}
When all $\Delta J_A=0$, this gives $\Delta E\ge0$.
Here, a relative comparison uses one RR trivialization and the same boundary terms on the interpolation.
Compact data cancel these terms before removing the cutoff.
The fixed-charge conclusion needs no choice of signs for the coefficients $c_A$.
A cap-state projection or an integration cycle in the original Euclidean replica is additional information.
\\

\noindent
We can compare a bent brane with the reference even when only the reference preserves the chosen supersymmetry.
For a spatial section $\Sigma$, the supersymmetry bound assigns a geometric quantity $\mathcal Z_K[\Sigma]$ that includes the contributions from any fixed dissolved-string charges.
The argument requires three facts about this quantity and the energy $E_K$, listed in the order in which they are used below.
\begin{align}
E_K[\Sigma]&\ge\mathcal Z_K[\Sigma],\nonumber\\
E_K[\Sigma_0]&=\mathcal Z_K[\Sigma_0],\nonumber\\
\mathcal Z_K[\Sigma]-\mathcal Z_K[\Sigma_0]&=0.
\label{lor2:calibratedsubtraction}
\end{align}
The first line bounds the energy of the candidate, and the second identifies the reference energy with its bound.
To subtract them, we must also know that the two bounds have the same value.
This is where the common boundary and topology enter, since the two branes together bound an interpolating region $\mathcal B$.
For example, at zero flux the closed calibration form obeys $\int_{\Sigma-\Sigma_0}\Phi_K=\int_{\partial\mathcal B}\Phi_K=\int_{\mathcal B}\dd\Phi_K=0$.
If the branes carry magnetic flux or electric displacement, the corresponding terms cancel only when these flux classes and their boundary data are also held fixed.
\\

\noindent
If the candidate carries the same $\mathcal J$ as the reference, the charge term cancels, and the averaged inequality reads $\Delta E\ge0$.
Other shapes could tie the reference energy if they saturate the same bound under the same boundary and flux conditions.
The two separate spinor inequalities also constrain the remaining charge difference.
The weight of a shape in the Euclidean replica integral requires the state prepared at each cap or an analysis of the integration contour.
\\

\noindent
The general inequality allows real initial data wherever the induced spatial metric is nondegenerate, and the DBI square root is real.
The gauge field obeys Gauss' law and, since $B_2=0$, the Bianchi identity $\dd\mathcal F=0$.
A competitor can leave the geodesic, break the wrapped-circle symmetry, or fail its own kappa condition.
For such general shapes, the bound follows from the background Killing spinor and the D-brane calibration theorem.
The direct two-dimensional calculation below proves the bound for the subclass of geodesics that preserves the wrapped-circle symmetry.
\\

\noindent
At a smooth cap, the wrapped circle shrinks to a point, just as circles of latitude shrink at a pole.
The apparent edge appears when we represent each circle by a single point in the quotient.
A magnetic potential that is regular in the graph coordinates may therefore need a second coordinate patch at the cap.
The corresponding magnetic patch improvement must be included before comparing either side of Eq.~(\ref{lor2:calibratedsubtraction}).
For the asymptotic end, the renormalized comparison additionally requires a differentiable Hamiltonian on the common source-free domain and vanishing boundary symplectic flux.

\subsubsection{Identification of Nonlinear Conserved Charge}\label{std:sub1968}

\noindent
A supersymmetry generator selects a direction in spacetime through its spinor current.
To identify the conserved charge, we need the angular velocity of that direction in each plane.
We can infer these coefficients from symmetry at the axes, beginning with $n>1$, $q_2,q_3>0$ and the future $t_{\rm L}$ component normalized to one.
At the axis $\mu_a=1$ ($a\in\{1,2,3\}$), the other two complex coordinates vanish, so rotations in their planes fix the point.
These rotations commute, and the spinor can have definite weights under both.
The two weights select a normal spinor up to scale and fix its chirality, the sign distinguishing the two spin representations.
Ten-dimensional chirality then leaves a Weyl spinor of definite chirality in the six tangent directions.
Its Hermitian current is null, meaning that its Lorentzian squared norm vanishes, by the six-dimensional Fierz identity~\cite{Gutowski:2003rg}.
In two-component quaternionic notation, the squared norm is proportional to the determinant of the spinor column times its conjugate transpose, a rank-one matrix with zero determinant.
A vector invariant under both rotations has no component in either normal plane, so the ten-dimensional current is also null at every $x,Y$ on the axis.
\\

\noindent
We write $e=c_\tau$, $d_a=c_{\xi_a}-(1-u_a)e$, and set $H_1=1$, $u_1=0$.
On this axis at $Y=0$, multiplying the norm by $LH_a$ and using $a_a=H_a^{-1}-(1-u_a)$ and $1+f=xH$ gives
\begin{equation}
0=xH(e^2-1)+2H_a e d_a+H_a^2 d_a^2 .
\end{equation}
At large $x$, only the first term can grow linearly, forcing $e^2=1$.
The remaining terms determine $d_a$ from the radial dependence of $H_a$.
They give $d_a=0$ for a charged plane and $c_{\xi_1}=\pm1$ for the uncharged plane.
Allowing $Y>0$ adds $xLY(c_\psi^2-1)$ to the norm and gives $c_\psi=\pm1$.
\\

\noindent
The two stages of this coefficient comparison use different powers of the radial coordinate.
The term $xH(e^2-1)$ grows linearly in $x$, whereas the other terms remain bounded as $x\to\infty$, so its coefficient must vanish.
After $e^2=1$ is imposed, the remaining identity is
\begin{equation}
H_a d_a(2e+H_a d_a)=0
\qquad\text{for every }x>B.
\end{equation}
On a charged axis, $H_a>0$ varies with $x$, so a nonzero constant $d_a$ would require $H_a(x)=-2e/d_a$ at every radius.
The only possibility is $d_a=0$.
For the uncharged axis, $H_1=1$ instead permits $d_1=0$ or $d_1=-2e$, giving $c_{\xi_1}=e+d_1=\pm1$.
The dependence on the independent external radius $Y$ then fixes $c_\psi^2=1$ without selecting its sign.
\\

\noindent
The orientation of $e$ follows from a strict test of the calibration inequality.
We excite plane $i$ in its $m=\ell_1=0$ harmonic, with $\psi$ collapsed.
The $\tau$ and $\xi_1$ target translations are tangential on these data and carry no momentum.
Minimizing the quadratic charge $E_K$ over its velocity gives the radial potential $M_{0,0}+b_j O-D_j O^2$ with $O=-e(1-u_i)$.
For $F_0=(x-C)^{-1/2}$, Eq.~(\ref{sp8:factor}) gives zero in the compact-data closure at $O=1-u_i$.
For the opposite sign, its value is
\begin{equation}
-2(1-u_i)\int_B^\infty b_j F_0^2\,\dd x <0 .
\end{equation}
Indeed, one can use regular profiles $F_0$ times a compact logarithmic taper.
Their radial square tends to zero, and the displayed integral has a finite strictly positive magnitude.
A sufficiently far taper already gives a negative second variation, contradicting the nonlinear calibration inequality.
Thus, every oriented straight-D3 weight spinor has $e=-1$ and $c_{\xi_i}=-(1-u_i)$ for $i=2,3$.
\\

\noindent
The strict sign can be verified without an unspecified spectral limit.
For $d=B-C=1/n>0$ and $u_j>0$, the identities $C+q_j=u_j$ and $q_j=u_j(1-u_i)$ give
\begin{align}
\mathcal I_j
&:=\int_B^\infty b_jF_0^2\,\dd x
=2q_j\int_d^\infty\frac{\dd\widetilde x}{\widetilde x(\widetilde x+u_j)^2}\nonumber\\
&=\frac{2(1-u_i)}{u_j}
\left[\ln\!\left(1+\frac{u_j}{d}\right)
-\frac{u_j}{d+u_j}\right]>0.
\label{lor3:berryintegral}
\end{align}
Here $\widetilde x=x-C$ is the shifted radial integration variable.
The function $f_0(a)=\ln(1+a)-a/(1+a)$ obeys $f_0(0)=0$ and $f_0'(a)=a/(1+a)^2>0$ for $a>0$, proving the displayed sign.
The opposite choice of $e$ therefore produces the finite negative contribution $-2(1-u_i)\mathcal I_j$.
\\

\noindent
The compact approximation can be chosen explicitly in logarithmic radial coordinates.
We take a smooth cutoff $\chi(s)$ equal to one for $s\le0$ and zero for $s\ge1$, choose a fixed $X>B$, and set $\eta_{\ell_{\rm cut}}(x)=\chi(\ln(x/X)/\ell_{\rm cut})$ with $\ell_{\rm cut}>0$.
The trial $F_0\eta_{\ell_{\rm cut}}$ agrees with $F_0$ near the bolt and vanishes for $x\ge X\exp(\ell_{\rm cut})$.
Since $p_jF_0^2/x$ remains bounded on $x\ge X$, its additional derivative square satisfies
\begin{equation}
\int_X^{X\exp(\ell_{\rm cut})}p_jF_0^2|\eta_{\ell_{\rm cut}}'|^2\,\dd x
\le \frac{C_X}{\ell_{\rm cut}}\int_0^1|\chi'(s)|^2\,\dd s,
\end{equation}
where $C_X$ is independent of $\ell_{\rm cut}$.
The negative term converges to the strictly negative value above by dominated convergence, whereas this cutoff cost tends to zero.
Consequently, an actual finite-cutoff variation violates the opposite-sign calibration bound for sufficiently large $\ell_{\rm cut}$, which fixes the sign before taking the ultraviolet limit.
\\

\noindent
The neutral field fixes the relative signs of the two remaining coefficients.
In the $m=0$, $k=-2$ harmonic of $y \exp\big(\mathrm{i}\psi\big)$, we take $u=r^{-2}$.
Eq.~(\ref{new:neutral}) has a vanishing derivative square and a residual spatial coefficient $(k+1)^2=1$.
A shift of the target angle $\xi_1$ must be accompanied by a relabeling of brane coordinates to restore static gauge, producing a phase rotation with coefficient $-k$.
At the phase velocity that minimizes the quadratic $E_K$, the remaining coefficient is $1-(-c_\psi+k c_{\xi_1})^2$.
Each angular coefficient has magnitude one, so with $k=-2$ equal signs, we get $1-3^2=-8$, whereas opposite signs give $1-1^2=0$.
The negative value would also occur for a smooth compact trial, because the cost of switching it off gradually is bounded by a constant times $\int_{\ln r_H}^{\infty}|\partial_{\ln r}\eta|^2\,\dd\ln r$ and can be made smaller than the finite negative interior contribution.
The nonnegative calibrated charge therefore requires $c_\psi=-c_{\xi_1}$.
\\

\noindent
There is a second preserved spinor with $c_\psi$ and $c_{\xi_1}$ both reversed.
The reflection ${\cal S}:(\psi,\xi_1)\mapsto(-\psi,-\xi_1)$ preserves the metric and spacetime orientation.
Each term of the electric five-form contains the $\mathrm{AdS}_3$ volume and no $\dd\xi_1$, since the first gauge curvature vanishes.
Thus, we get ${\cal S}^*F_5=-F_5$, including its Hodge dual.
In a real Majorana frame, the five-form enters the complex IIB Killing connection multiplied by $\mathrm{i}$.
The map $\epsilon\mapsto\widehat{\cal S}\,\bar\epsilon$, with the bar here denoting ordinary complex conjugation, preserves that equation.
The reflection reverses the D3 orientation and conjugation changes the sign of $\mathrm{i}$ in its projector.
Hence, the map preserves the oriented kappa condition.
The Hermitian currents of these two spinors are related by ${\cal S}$.
Their two calibrated charge bounds therefore give the explicit nonlinear inequality
\begin{equation}
\Delta\!\left(E+\sum_{i=2}^{3}(1-u_i)J_i-P_\tau\right)
\geq |\Delta(J_\psi-J_{\xi_1})| .
\label{sp8:nonlinearcharge}
\end{equation}
Here $P_\tau$ generates the shift of field arguments in static gauge, the negative of the momentum for the target translation.
The averaged target current is $K_0=\partial_{t_{\rm L}}-\partial_\tau- \sum_{i=2}^{3}(1-u_i)\partial_{\xi_i}$ and its norm is $-(1-W)/L-xLY$.
Taking smooth limits of the parameters at fixed compact data gives the same charge inequality on either single-charge edge and at $n=1$.
The relative homology, worldvolume flux, and ultraviolet conditions are those of the preceding bound.
\\

\noindent
The absolute value in Eq.~(\ref{sp8:nonlinearcharge}) follows by combining two distinct supersymmetry inequalities.
We denote $D_\perp=\partial_\psi-\partial_{\xi_1}$ and write the corresponding normalized spinor currents as $K_\pm=K_0\pm D_\perp$.
The canonical generators then satisfy
\begin{align}
E_{K_\pm}&=E+\mathcal J\mp(J_\psi-J_{\xi_1}),\nonumber\\
\Delta E_{K_+}\ge0,\quad\Delta E_{K_-}\ge0
&\quad\Longrightarrow\quad
\Delta(E+\mathcal J)\ge|\Delta(J_\psi-J_{\xi_1})|.
\end{align}
Each inequality uses the same reference brane and its own saturated calibration, so the subtraction does not assume that the competitor preserves either spinor.
Their average gives the weaker but sufficient bound at fixed $\mathcal J$.
\\

\noindent
The norms provide a local consistency condition on these generators.
With $U=1-W$, the metric gives $K_0\cdot D_\perp=0$, $K_0^2=-U/L-xLY$, and $D_\perp^2=U/L+xLY$.
Thus, we get $K_+^2=K_-^2=0$, whereas $K_0$ is timelike wherever $U+xL^2Y>0$.
The null spinor currents are compatible with the general causal calibration inequality, while the quotient metric used below requires the stronger condition $U>0$ on the geodesic.
This is why the general inequality can remain meaningful at a smooth cap even though a particular quotient-coordinate formula becomes singular there.
\\

\noindent
The sign of the thermal generator can be fixed directly in static gauge.
A target-space translation $\delta\tau=\varepsilon$ must be followed by the worldvolume reparametrization $\sigma^\tau\mapsto\sigma^\tau-\varepsilon$ to keep the embedding coordinate equal to $\sigma^\tau$.
Its action on a transverse field is therefore $\delta Z=-\varepsilon\partial_\tau Z$, whereas $P_\tau$ was defined to generate $+\partial_\tau Z$.
Consequently, the target translation charge is $J_\tau^{\rm target}=-P_\tau$ and the canonical generator associated with $K_0$ is
\begin{equation}
E_{K_0}
=E+J_\tau^{\rm target}+\sum_{i=2}^{3}(1-u_i)J_i
=E+\mathcal J.
\end{equation}
This relation fixes the same sign in the quadratic harmonic formula $P_\tau=\nu J_i$ and in the nonlinear cap charges.
Reversing the convention for field-argument translations would reverse both occurrences of $P_\tau$ together.

\subsection{Rotating Embeddings and Flux Momenta}

\noindent
A wave on the geodesic can extend to a rotating brane of finite amplitude with a smooth cap where its wrapped circle closes.
For a cap with $k$ turns in one plane, where $k$ is a positive integer, the magnetic flux supplies a relative rotation charge of magnitude $Nk$ in the unoccupied plane.
At five copies with one applied charge, adding a closed inner brane cancels that charge. It leaves the pair at an energy $N$ above the straight brane in the classical probe comparison.

\subsubsection{Finite-Amplitude Rotating Solutions in One Charged Plane}\label{std:sub2054}

\noindent
Some of the small rotating waves survive as exact solutions even when the displacement is large.
For an explicit example, we keep just one charged plane on a smooth, fluxless graph reaching the horizon along the geodesic.
Its rotating coordinate is $Z_i=w(r)\exp[\mathrm{i}(\nu\tau+\varphi(t_{\rm L}))]$, and the wrapped coordinate is $Z_1=\sqrt{1-w^2}\,\exp(\mathrm{i}\xi_1)$.
We take $|w|<1$ in this coordinate patch and keep the sources and flat holonomies fixed.
In a common regular gauge on this graph patch, the Lorentzian DBI plus magnetic coupling per unit coordinate volume is
\begin{align}
{\cal L}_{\rm L}={}&-r\sqrt{(1-cw^2-D_jw^2\dot\varphi^2)(1-w^2+g w'^2)}
\nonumber\\ &+\tfrac12 A_j' w^2\dot\varphi,\nonumber\\
c={}&\frac{q_i}{x+q_i}-\frac{H_i}{f}(A_i+\nu)^2,\qquad g=f/H_j .
\label{sp8:oneDBI}
\end{align}
Here primes denote $d/dr$, and $D_j$ is defined in Eq.~(\ref{sp8:action}).
\\

\noindent
The notation $A_j(r)=a_j(r)=H_j^{-1}(r)-(1-u_j)$ denotes the same horizon-regular gauge component in the two notational conventions used here.
Its derivative is $A_j'=2rq_j/(x+q_j)^2$, so the magnetic term in Eq.~(\ref{sp8:oneDBI}) has the same sign and radial dependence as the quadratic Berry term.
The symbol $g=f/H_j$ in this subsection is a scalar radial coefficient, not the target metric.
The Schur complement of the thermal direction gives the angular velocity coefficient.
On the submanifold with the other charged plane set to zero, the magnetic five-form is proportional to $A_j'\,d\tau\wedge dr\wedge d\xi_1\wedge w\,dw\wedge d\xi_i$.
This follows by taking the dual of the electric term with the two normals of the unoccupied plane; all other dual components vanish on that submanifold.
The orientation is fixed by the Berry term in Eq.~(\ref{sp8:action}).
Consequently, the displayed primitive, including its normalization, holds for every $|w|<1$.
For a static profile, the relative charge in DBI units is $\Delta J_i=\tfrac12\int_{r_H}^{\infty} A_j'w^2\,\dd r$.
It is strictly positive if $q_j>0$ and the profile is nonzero on a set of positive measure.
\\

\noindent
The shape can be held fixed while we vary its angular speed $\dot\varphi$.
An angular Legendre transform exchanges that speed for its conjugate momentum $p_\varphi$ so that we can minimize the appropriate combination of energy and charge.
For $0<|w|<1$, we set $U_w=1-w^2+g w'^2$, $a_w=1-cw^2$, $\mu_w=D_jw^2$, $\mathcal T_w=r\sqrt{U_w}$, and $\mathcal B_w=A_j'w^2/2$.
The density then has the form $\mathcal L_{\rm L}=-\mathcal T_w\sqrt{a_w-\mu_w\dot\varphi^2}+\mathcal B_w\dot\varphi$, and its canonical angular momentum and Hamiltonian are
\begin{align}
p_\varphi-\mathcal B_w
&=\frac{\mathcal T_w\mu_w\dot\varphi}
{\sqrt{a_w-\mu_w\dot\varphi^2}},\nonumber\\
\mathcal H
&=\sqrt{a_w}\sqrt{\mathcal T_w^2
+\frac{(p_\varphi-\mathcal B_w)^2}{\mu_w}},
\qquad \frac{\partial\mathcal H}{\partial p_\varphi}=\dot\varphi .
\label{lor12:angularlegendre}
\end{align}
The last equality gives a physical meaning to the derivative with respect to angular momentum, since it equals the angular speed.
In the generator $\mathcal H+O_mp_\varphi$, this derivative becomes $\dot\varphi+O_m$, so its stationary speed is $-O_m$.
For $a_w,\mu_w,\mathcal T_w>0$, the square root is strictly convex in $p_\varphi$, so the stationary point is therefore its minimum whenever $V_w=a_w-\mu_wO_m^2>0$.
The momentum due to motion there is $p_\varphi-\mathcal B_w=-\mathcal T_w\mu_wO_m/\sqrt{V_w}$, and substitution gives $\mathcal T_w\sqrt{V_w}+O_m\mathcal B_w$ for the minimum density.
At $w=0$, the polar phase $\varphi$ no longer specifies a direction, and the result continues smoothly in the Cartesian field $Z_i$.
\\

\noindent
We introduce
\begin{align}
S&=-\frac{x(x-B+\nu)}{x+q_j},\qquad S'=-2r+O_m A_j',\nonumber\\
S^2/(xg)&=1-c-D_jO_m^2 .
\end{align}
This identity also verifies the required velocity domain, since $V_w=1-w^2+S^2w^2/(r^2g)>0$ for $|w|<1$ and $x>B$.
It follows that $a_w=V_w+\mu_wO_m^2>0$, justifying the positivity used in Eq.~(\ref{lor12:angularlegendre}).
The scalar product of $(\sqrt{1-w^2},\sqrt g\,w')$ and $(\sqrt{1-w^2},Sw/(r\sqrt g))$ then gives
\begin{equation}
{\cal H}+O_m{\cal J}_i
\ \ge\ r+\tfrac12(Sw^2)' .
\label{sp8:nonlinear}
\end{equation}
The lower endpoint vanishes since $S(B)=-(1-u_j)\nu$ and every thermally wound field vanishes at the bolt.
The UV endpoint is zero at the common compact cutoff, or cancels the prescribed BF boundary term.
This proves a finite-amplitude bound at the straight probe's charges throughout this graph sector.
\\

\noindent
The equality condition also follows directly from the two-dimensional Cauchy--Schwarz inequality used above.
Its two vectors have the same first component $\sqrt{1-w^2}>0$, so equality forces their second components to agree, giving $g w'=Sw/r$.
The velocity condition $\dot\varphi=-O_m$ is independent and comes from the Legendre minimum of the rotating generator.
Both conditions are necessary for the nonlinear rotating configuration to saturate the bound.
At a single charge, the static neutral-plane lowering sequence has $m=0$, $t_i=0$, $q_j>0$.
Its energy can decrease when the charge is free to change.
\\

\noindent
The radial condition $gw'=Sw/r$ is linear in $w$, even though the full action is nonlinear.
It therefore fixes the shape up to an overall real amplitude $c_0$, giving $w(r)=c_0F_m(r^2)$ with $c_0$ chosen so that $|w|<1$.
Increasing $|c_0|$ within this patch increases the excursion into the charged plane. At the same time, the phase continues to turn with the same speed $\dot\varphi=-O_m$.
For $m\le0$, the factor $w\exp(\mathrm{i}m\tau/n)$ is a smooth angular harmonic in regular coordinates at the cigar center.
Saturation makes the rotating action stationary, and rotations fixing the unoccupied plane and the hyperbolic axis force the transverse first variations to vanish.
The radial phase current is zero, and the azimuthal and gauge equations hold, yielding a finite-amplitude solution with the frequency of its linear mode.
\\

\noindent
The radial equation can be checked directly rather than inferred solely from saturation.
With $U_w$ and $V_w$ as defined above, the rotating Hamiltonian density after minimizing over angular velocity is
\begin{equation}
\mathcal H_{\rm rot}=r\sqrt{U_wV_w}
+\frac{O_mA_j'}{2}w^2.
\label{lor8:rotatingdensity}
\end{equation}
The identity $1-c-D_jO_m^2=S^2/(r^2g)$ makes $U_w=V_w>0$ on $g w'=Sw/r$ in the open graph region.
On this first-order solution, the two sides of the radial Euler--Lagrange equation are explicitly
\begin{align}
\frac{\partial\mathcal H_{\rm rot}}{\partial w'}&=rgw'=Sw,\nonumber\\
\frac{\partial\mathcal H_{\rm rot}}{\partial w}
&=\big[-r(1+c+D_jO_m^2)+O_mA_j'\big]w
=\left(S'+\frac{S^2}{rg}\right)w
=\frac{\dd}{\dd r}(Sw).
\label{lor8:rotatingeom}
\end{align}
The middle equality uses $S'=-2r+O_mA_j'$, and the last uses $w'=Sw/(rg)$.
The phase equation is charge conservation, satisfied because the cyclic angular momentum is time-independent and the radial phase current vanishes.
The unoccupied-plane and transverse-geodesic variations vanish by their fixing rotations, so this calculation tests the nontrivial embedding equation without discarding an independent linear force.
\\

\noindent
The worldvolume gauge equation must also hold independently of the embedding equation~\cite{Martucci:2011dn}.
With no attached string endpoints, it is $\partial_\alpha(\partial\mathcal L/\partial\mathcal F_{\alpha\beta})=0$, together with $\dd\mathcal F=0$, where $\mathcal L$ is the full Lorentzian D3 density.
At $\mathcal F=0$, the DBI derivative is proportional to the antisymmetric part of $\gamma^{-1}$ and hence vanishes, while the Wess--Zumino derivative vanishes because $C_2=0$ and the constant-axion term is quadratic in $\mathcal F$.
Thus, the gauge equation, its Gauss-law component, and the Bianchi identity are all satisfied by these fluxless rotating solutions.

\subsubsection{Nonlinear Rotating Calibration on Geodesic}\label{std:sub2099}

\noindent
The energy bound also has a geometric interpretation for shapes that rotate as a whole.
In geodesic Lorentzian time, we keep the orientation used for the one-plane Berry term, with the magnetic contribution linear in the rotation speed.
We confine the brane to $y=0$ and have it wrap the full $\xi_1$ circle, so removing that common circle leaves a two-dimensional spatial surface to describe.
The motion of the rotating frame is generated by
\begin{equation}
K=\partial_{t_{\rm L}}-\partial_\tau-
\sum_{i=2}^{3}(1-u_i)\partial_{\xi_i}.
\end{equation}
Here $i,j\in\{2,3\}$ label the two charged planes; an unsummed complementary index obeys $j=5-i$, while a summed dummy index runs independently over both values.
We put $b_i=1/H_i$, $e_i=1-b_i$, $W_i=w_i^2$, $U=1-\sum_{i=2}^{3} W_i$, $D=U+\sum_{i=2}^{3} b_iW_i$, $L^2=HD$.
Here $U$ is the squared internal direction cosine of the wrapped circle, whose squared proper radius is $U/L$.
The invariant angular coframe has $E=\dd\tau$ and $\mathsf j_i=\dd\xi_i+a_iE$.
We define angular one-forms, for $i\ne j$,
\begin{align}
o_i&=(1-u_i)E-\dd\xi_i=b_i E-\mathsf j_i,\nonumber\\
S_i&=-x E+b_j o_i=-b_j[(x-B)E+\dd\xi_i],\nonumber\\
\Delta&=S_2-S_3=b_3o_2-b_2o_3,\nonumber\\
\widehat S_i&=\big[U S_i+\textstyle\sum_{j=2}^{3} b_jW_j S_j\big]/D .
\label{rot:mixeds}
\end{align}
For $U>0$, $-K^2=U/L$ is positive, so $K$ defines a time direction.
The wrapped circle is orthogonal to $K$ and has metric coefficient $g_{\xi_1\xi_1}=U/L$.
After minimizing over normal velocities, the DBI energy per unit wrapped coordinate volume is the area of the remaining two-surface in the metric $g_*=(U/L)g_{\rm quot}$.
In the spatial quotient by $K$, directions that change radii (meridians) are orthogonal to directions that change angles, giving the two blocks
\begin{align}
g_m&=L\dd r^2/f+\sum_{i,j=2}^{3}M_{ij}\dd w_i\dd w_j/L,\nonumber\\
M_{ij}&=H_i\delta_{ij}+w_iw_j/U,\nonumber\\
g_a&=L^{-1}\big[fD E^2+\textstyle\sum_{i=2}^{3} H_iW_i\mathsf j_i^2\nonumber\\
&\hspace{12mm}+(fD E+\textstyle\sum_{i=2}^{3}W_i\mathsf j_i)^2/U\big].
\end{align}
The two-form
\begin{equation}
\omega=rU\dd r\wedge E+
\tfrac12\sum_{i=2}^{3}\dd W_i\wedge\widehat S_i
\label{rot:omega}
\end{equation}
has comass one for $g_*$, meaning that its largest value on an oriented patch of unit area is one.
It therefore bounds the area of each patch, even when the magnitudes and spatial phases vary along both surface coordinates.
\\

\noindent
The quotient metric $g_{\rm quot}$ measures displacements perpendicular to the time evolution generated by $K$.
Here $\mathsf j_i$ measures angular displacement, while $J_i$ is the conserved charge of a rotation.
The area estimate applies to trial shapes before imposing the equations of motion.
Where $U=0$, the quotient description degenerates, so we use regular cap coordinates and the corresponding magnetic gauge patch there.
\\

\noindent
To bound a small area patch, we first specify its angular tangent $T$ and evaluate the angular one-forms on this vector.
The bound is homogeneous in the angular tangent $T$, so we can rescale it to $E(T)=1$ whenever $E(T)\ne0$.
Continuity supplies the directions with $E(T)=0$.
We denote the angular displacements on this tangent by $\beta_i=\mathsf j_i(T)$ and their shifts by $o_i=b_i-\beta_i$.
For a pure meridian tangent, the squared reduced area is $r^2\mathcal P$ times its squared norm in $U[\dd r^2+f\sum_{i,j=2}^{3}M_{ij}\dd w_i\dd w_j/(HD)]$, where
\begin{align}
\mathcal P={}&D+\sum_{i=2}^{3} H_iW_i\beta_i^2/f
-\sum_{i=2}^{3} H_iW_i o_i^2/(xH)\nonumber\\
&-W_2W_3\Delta^2/(xfD).
\end{align}
The last term is the two-plane angular Gram minor.
We let $g_i=fH_i/H$ and $\mathcal M(s)=D\sum_{i=2}^{3} b_iW_i s_i^2-(\sum_{i=2}^{3} b_iW_is_i)^2$ for $s=(s_2,s_3)\in\mathbb R^2$.
The single-plane identity reads
\begin{equation}
S_i^2/(xg_i)=b_i+H_i\beta_i^2/f-H_i o_i^2/(xH).
\end{equation}
The two-plane identity then is
\begin{equation}
\mathcal P=U+\frac{H}{xfU}\mathcal M(\widehat S).
\label{rot:iso}
\end{equation}
In fact, if $h=\sum_{i=2}^{3} b_iW_i$, $\bar S=\sum_{i=2}^{3} b_iW_iS_i/h$, $V=b_2b_3W_2W_3\Delta^2/h$, both $(xf/H)(\mathcal P-U)$ and $\mathcal M(\widehat S)/U$ equal $h\bar S^2+(U/D)V$.
The right side of Eq.~(\ref{rot:iso}) is precisely the dual meridian norm of $\omega(\cdot,T)/r$.
Thus, the mixed meridian--angular matrix in orthonormal frames is an isometry; its largest singular value gives the two-form comass.
Dropping the hats would instead give a negative dual deficit $-W_2W_3\Delta^2(1/U+1/D)/(xf)$.
\\

\noindent
The magnetic contribution to the rotating charge has the following two-form representative:
\begin{align}
\mathcal B={}&\tfrac12\sum_{i=2}^{3} W_i\,\dd a_{5-i}\wedge o_i\nonumber\\
&-\frac{(b_2W_2\dd W_3-b_3W_3\dd W_2)\wedge\Delta}{2D},
\qquad (j\ne i).
\label{rot:berry}
\end{align}
The one-plane limit fixes the sign, since its magnetic contribution is $+W_i a_j'o_i(T)\dd r/2$.
When the magnetic term is added to the geometric term $\omega$, the result is an exact derivative.
Its integral over a patch can therefore be read from the boundary of that patch, as expressed by the following identity.
\begin{align}
\omega+\mathcal B
&=\dd\left[\tfrac12(x-B)E+
\tfrac12\textstyle\sum_{i=2}^{3}W_i S_i\right].
\label{rot:exact}
\end{align}
It uses $\dd b_j=\dd a_j$.
The two terms in the second line of Eq.~(\ref{rot:berry}) are necessary even in an equivariant sector with constant bare winding numbers if both amplitudes vary.

\subsubsection{Magnetic Flux Contributes to Rotation Charges}\label{std:sub2197}

\noindent
The magnetic field contributes to a rotation charge through its flux, so we need to normalize it and fix its sign.
We first express the electric five-form after factoring out the unit-radius hyperbolic three-volume.
The remaining coefficients form a $3\times4$ matrix $X$ whose rows describe changes in $(r,W_2,W_3)$ and whose columns refer to the angular one-forms $(E,\dd\xi_1,\mathsf j_2,\mathsf j_3)$.
In this order the entries are
\begin{align}
X_{rE}&=A'-2r\sum_{i=2}^{3} q_iW_i,&
X_{W_iE}&=-e_i xf,\nonumber\\
X_{W_i\mathsf j_i}&=-q_i,& A&=xf+x-B .
\end{align}
The spatial angular metric before taking the quotient is
\[ G_a=L^{-1}\operatorname{diag}(fD,U,H_2W_2,H_3W_3). \]
We use $G_m=g_m$ in $W_i$ coordinates.
The product of their volume densities is $1/(4\sqrt L)$, and the reciprocal hyperbolic volume factor is $(Lx)^{-3/2}$.
For each constant bare angular vector $T$, the cofactor of the three vectors $K,\partial_{\xi_1},T$ in the magnetic term is $z=(\Delta,0,o_3,-o_2)$.
The required Hodge contraction, as a two-form on the meridians, is consequently
\begin{equation}
-\frac1{4L^2r^3}
\iota_{G_m^{-1}XG_a^{-1}z}
(\dd r\wedge\dd W_2\wedge\dd W_3).
\label{rot:hodge}
\end{equation}
For the component evaluation, we set $h_i=b_iW_i$, $z_2=o_3$, $z_3=-o_2$ and
\begin{align}
H_0&=\Delta\sum_{i=2}^{3} h_ie_i/D^2+\sum_{i=2}^{3} b_ie_iz_i/D,\nonumber\\
v_i&=-h_ie_i\Delta/D-b_ie_i z_i+h_iH_0 .
\end{align}
In the ordered pairs $(\dd x/x,\dd W_2)$, $(\dd x/x,\dd W_3)$, $(\dd W_2,\dd W_3)$, the three coefficients of twice Eq.~(\ref{rot:hodge}) are
\begin{equation}
-v_3,\qquad v_2,\qquad
-\frac{\Delta}{D^2}[b_2+b_3-b_2e_3W_3-b_3e_2W_2].
\end{equation}
The coefficients of $2\mathcal B(\cdot,T)$ in the meridian coframe are, independently,
\begin{equation}
o_2b_3e_3W_2+o_3b_2e_2W_3,\quad
\Delta b_3W_3/D,\quad -\Delta b_2W_2/D .
\end{equation}
Differentiating these last three entries with $x\partial_x b_i=b_ie_i$ yields exactly the preceding three curvature coefficients.
This checks the $\dd\tau$, $\dd\xi_2$, $\dd\xi_3$ sectors independently by taking $(o_2,o_3)$ equal to $(1-u_2,1-u_3)$, $(-1,0)$ and $(0,-1)$, respectively.
The electric part has zero contraction on the geodesic.
Angles with zero charged radius are included by Cartesian smoothness.
\\

\noindent
For a fixed-source horizon-reaching smooth graph with $U>0$, the primitive in Eq.~(\ref{rot:exact}) is regular at the bolt and axes: $S_i=-b_j[(x-B)\dd\tau+\dd\xi_i]$ and $W_i\dd\xi_i$ is a Cartesian polar one-form.
The quotient by the wrapped circle in this region has a disk in the thermal directions and an open four-ball in the charged coordinates, so two smooth magnetic representatives with this curvature differ by an exact form.
A common ultraviolet gauge and boundary fixes the corresponding boundary improvement.
Integrating gives a nonnegative rotating-charge difference from the straight brane under these hypotheses.
For an interior cap where $U=0$, the quotient surface has a new edge; the primitive can have a nonzero trace there.
Including such a cap in an integrated charge statement requires its magnetic patch and boundary term.
The local area comparison extends to the edge by a limit wherever the smooth wrapped embedding exists.

\subsubsection{Charge on Collapsing Trial}\label{std:sub2263}

\noindent
The collapsing trial is static in geodesic time, so its mechanical Dirac--Born--Infeld momenta vanish.
The full conserved charge also measures the coupling to the background magnetic field.
Consequently, the difference between its rotating and ordinary energies comes entirely from this magnetic contribution in the common gauge of Eq.~(\ref{rot:berry}).
We let plane $i$ wind with $\nu_i=m/n$ and use the other plane $j$ to fill the tip without rotating.
We set the open-wrapped direction cosine $\delta:=\mu_1>0$ on the core to zero at fixed joining radius $R>r_H$, before sending $R\to\infty$.
The charges in this comparison use the common renormalized ultraviolet prescription, with the taper and smoothing errors removed at fixed joining data as in Sec.~\ref{std:axis}.
On the limiting core $W=1$, $\sum_{i=2}^{3}\dd W_i=0$ and $\widehat S_i$ is independent of $i$; hence $\omega$ pulls back to zero there.
Eq.~(\ref{rot:exact}) reduces $\mathcal B$ to the derivative of $[-BE+\sum_{i=2}^{3} W_i b_{5-i} o_i]/2$.
With $o_i(T)=1-u_i-\nu_i$, the core contribution is $[b_j(R)o_i(T)-B]/2$, since $b_i(r_H)=1-u_i$ and $o_j(T)=1-u_j$ at the bolt.
Only $W_i\,\dd a_j\wedge o_i/2$ survives on the exterior.
The integral of its absolute value, including the taper, is bounded by $|o_i(T)|[1-b_j(R)]/2=O(R^{-2})$.
The magnetic form is continuous in the open-core limit on the slope-fixed interpolation, and all gauges are fixed before taking that limit.
Thus, the charge carried by this sequence is
\begin{align}
\lim_{R\to\infty}\lim_{\delta\downarrow0}\Delta(E_{K_0}-E)&=(1-u_i-\nu_i-B)/2,\nonumber\\
\lim_{R\to\infty}\lim_{\delta\downarrow0}\Delta E_{K_0}&=(1-u_i-\nu_i)^2/4 ,
\end{align}
in normalized DBI units, in combination with its known static energy $[2B-1+(u_i+\nu_i)^2]/4$.
At balanced $n=3$, $\nu_i=-1/3$, the two values are $5/18$ and $1/4$.
A static-energy lowering and a vanishing rotating charge are different variational conditions.
\\

\noindent
The common factor that restores physical probe charges is
\begin{equation}
\mathcal N_{\rm D3}=T_3(2\pi n)(2\pi)=2Nn,
\qquad T_3=\frac{N}{2\pi^2}
\end{equation}
in units of the AdS radius.
At $n=3$, multiplication of $-1/36$, $5/18$, and $1/4$ by $\mathcal N_{\rm D3}=6N$ gives $\Delta E=-N/6$, $\Delta\mathcal J=5N/3$, and $\Delta(E+\mathcal J)=3N/2$, respectively.
The energy is per unit Lorentzian time and is not multiplied by the Euclidean geodesic length $V_1$.

\subsubsection{Exact Regular Rotating Waves}\label{std:sub2291}

\noindent
Exact rotating profiles become easier to construct once the spatial directions are paired.
The geometric map in Eq.~(\ref{rot:iso}) pairs each angular tangent vector with one in a radial or internal-amplitude direction.
Written as $JT=g_{*,m}^{-1}\omega(\cdot,T)$ on angular vectors, the map obeys $J^2=-1$ on their meridian partners, the defining property of an almost-complex structure.
Indeed, $\sum_{j=2}^{3}(M^{-1})_{ij}w_j\widehat S_j=w_i b_i U S_i/D$ for each $i\in\{2,3\}$, and consequently
\begin{align}
J\partial_\tau&=rf\partial_r-(x-B)\textstyle\sum_{i=2}^{3}w_i\partial_{w_i},
\nonumber\\
J\partial_{\xi_i}&=-w_i\partial_{w_i}.
\end{align}
Integrability follows from explicit complex coordinates
\begin{equation}
z=\sqrt{\frac{x-B}{x-C}}\,\exp\big(-\mathrm{i}\tau/n\big),\qquad
g_i=\sqrt{x-C}\,w_i \exp\big(\mathrm{i}\xi_i\big).
\end{equation}
Each coordinate obeys $\dd z(JT)=\mathrm{i}\dd z(T)$ or $\dd g_i(JT)=\mathrm{i}\dd g_i(T)$.
Here $rf\partial_r\ln|z|=B-C=1/n$ and $rf\partial_r\ln\sqrt{x-C}=x-B$.
The coordinates extend smoothly in Cartesian charts at the bolt and the charged-plane axes.
\\

\noindent
On an ordinary complex plane, multiplication by $\mathrm i$ rotates a tangent vector by a quarter turn, and applying it twice reverses that vector.
The map $J$ does the same in each tangent space, as expressed by $J^2=-1$.
The displayed interior coordinates show that these pointwise operations fit together into complex coordinate charts, a property called integrability.
A holomorphic profile is complex differentiable on the disk. It has a convergent expansion $G_i(z)=\sum_{k=0}^{\infty}c_{ik}z^k$ for $i\in\{2,3\}$ and $|z|<1$.
Since $z$ has phase $-\tau/n$, the term $z^k$ winds $-k$ times as $\tau$ runs from $0$ to $2\pi n$, reproducing precisely the regular linear harmonics $m=-k$.
The brane orientation $(JT,T)$ gives positive $\omega$ on a $J$-invariant tangent plane, as on the straight brane.
For any two holomorphic functions $G_i$ on the unit disk smooth up to its boundary, a sufficient size condition $\sup_{|z|\le1}\sum_{i=2}^{3}|G_i(z)|^2<B-C$ keeps the wrapped circle open.
Then $g_i=G_i(z)$ gives an exactly calibrated spatial surface.
Its Lorentzian lift in the original horizon-regular gauge, with $t=t_{\rm L}\in\mathbb R$, is
\begin{equation}
Z_i(t,r,\tau)=\frac{\exp\big(-\mathrm{i}(1-u_i)t\big)}{\sqrt{x-C}}\,
G_i\big(z(r,\tau+t)\big).
\label{rot:holomorphic}
\end{equation}
At large radius, the profile can vary with the angle in its decaying response, while its prescribed source stays zero.
The standard BF boundary term cancels the finite $-\sum_{i=2}^{3} |G_i|^2/2$ in the ultraviolet primitive relative to the straight branch.
The calibration gives stationarity under compact spatial deformations.
In coordinates moving with $K$, the embedding is time-independent, so its stationary Euler--Lagrange equations are the full Lorentzian equations evaluated on that embedding.
The compact $\xi_1$ symmetry and the transverse rotation fixing the geodesic exclude omitted linear forces: averaging an arbitrary first variation over these rotations gives its invariant part with unchanged first variation.
Vanishing worldvolume flux obeys its equation at $B_2=C_2=0$ and constant axion.
\\

\noindent
The stationary quantity in this argument is the rotating Hamiltonian $E_{K_0}=E+\mathcal J$, rather than the ordinary energy with all angular velocities set to zero.
On the reduced physical phase space, saturation and the velocity minimum give $\delta E_{K_0}=0$, so its Hamiltonian vector field obeys
\begin{equation}
X_E+\sum_{i=2}^{3}(1-u_i)X_{J_i}-X_{P_\tau}=0,
\qquad
\dot Z_i=\partial_\tau Z_i-\mathrm{i}(1-u_i)Z_i.
\label{lor8:relativeequilibrium}
\end{equation}
Here $X_Q$ is the phase-space vector field generated by the conserved charge $Q$, and the second equation is the corresponding evolution of the embedding coordinates in static gauge.
Its solution is exactly the time dependence in Eq.~(\ref{rot:holomorphic}), which makes the calibrated spatial surface an on-shell relative equilibrium, meaning a solution whose time dependence is a continuous symmetry transformation.
The simple-root caps and compact inner components below extend these local solutions through smooth coordinate tips and therefore also solve the classical equations.
In contrast, the double-root limits and collapsing trial sequences are not asserted to be smooth solutions.
Minimizing $E_{K_0}$ yields ordinary-energy minimality only after the comparison charge $\mathcal J$ and the relative boundary and flux classes have been fixed; it does not turn every rotating family into a global minimum of $E$ with those data free.
\\

\noindent
A rotating solution in real time raises a separate question about its continuation to imaginary time.
For real frequency $\Omega$, a field $Z\propto\exp(-\mathrm{i}\Omega t_{\rm L})$ and its conjugate $\bar Z\propto\exp(\mathrm{i}\Omega t_{\rm L})$ rotate in opposite senses.
After $t_{\rm L}=-\mathrm{i}v$, their time factors are $\exp(-\Omega v)$ and $\exp(\Omega v)$, respectively.
For $\Omega\ne0$, one grows while the other decays in the same direction along $v$, so they generally cease to be complex conjugates.
The continued fields solve the local continued equations wherever regular. However, a contribution to the replica observable also requires admissible cap data and a contributing integration contour.

\subsubsection{Quantized Relative Spectator Charge of Winding Cap}\label{std:sub2336}

\noindent
A brane winding in plane $i$ can carry charge for rotations of the unused plane $j$ even though it has no mechanical motion there.
We compute this relative spectator charge directly from the five-form flux, avoiding the need to choose a single RR potential on the whole sphere $S^5$.
The rotation is generated by $K_j=\partial_{\xi_j}$, where $i\ne j$ and $i,j\in\{2,3\}$, and the magnetic flux in real units obeys $T_3\int_{S^5}F_5=2\pi N$.
The direction of the spectator rotation can be inserted into the five-form, giving the closed four-form $\iota_{K_j}F_5$ on the smooth filling $D^2\times\widetilde{\mathrm{AdS}}_3\times S^5$.
The topology of the filling lets us describe this flux with one three-form throughout space.
Here $H^4=0$ gives $d\Omega_j=\iota_{K_j}F_5$ globally, and $H^3=0$ makes the difference between any two choices of $\Omega_j$ an exact form.
To identify the current, we let the rotation angle $\lambda$ vary from point to point along the brane.
For the embedding $X:\mathcal W_4\to D^2\times\widetilde{\mathrm{AdS}}_3\times S^5$ of its oriented four-dimensional worldvolume, the variation $\delta X=\lambda K_j$ changes the Wess--Zumino action by $-T_3\int_{\mathcal W_4}d\lambda\wedge X^*\Omega_j$ up to a boundary term.
The factor multiplying the gradient of the angle identifies the magnetic contribution to the conserved current.
Wick rotation carries the usual overall phase of the Wess--Zumino action.
\\

\noindent
At fixed external spatial position and geodesic time, the brane lies in $M'=D^2\times S^3_{1i}$, where $S^3_{1i}$ is $Z_j=0$.
Here $K_j$ vanishes, so the DBI spectator current vanishes and $\Omega_j|_{M'}$ is closed.
Its period has the familiar D3 five-form normalization~\cite{McGreevy:2000cw}.
It is fixed by a hemisphere $B^4$ at a fixed external point, defined by $\operatorname{Im}Z_j=0$ and $\operatorname{Re}Z_j\geq0$.
It bounds $S^3_{1i}$.
Rotating $B^4$ around the spectator phase sweeps the internal $S^5$ once away from sets of measure zero.
In compatible orientations,
\begin{equation}
T_3\int_{S^3_{1i}}\Omega_j=T_3\int_{B^4}\iota_{K_j}F_5
=\frac{T_3}{2\pi}\int_{S^5}F_5=N .
\end{equation}
The warp factors leave this period fixed by flux quantization.
\\

\noindent
The flux through the hemisphere in one angular position represents only one slice of the full five-form flux.
Except for the fixed points of the spectator rotation, each point of the internal sphere occurs once as $p\in B^4$ rotates through $0\le\alpha<2\pi$ under $R_j(\alpha)$.
All angular slices contribute equally because the flux is invariant, so the full integral is
\begin{equation}
\int_{S^5}F_5
=\int_0^{2\pi}\dd\alpha\int_{B^4}\iota_{K_j}F_5
=2\pi\int_{B^4}\iota_{K_j}F_5.
\end{equation}
The orientation of $B^4$ is chosen so that its oriented boundary is the three-sphere used in the charge period.
This construction uses the globally quantized flux and therefore does not require a globally defined RR potential $C_4$.
\\

\noindent
The four-form $\iota_{K_j}F_5$ measures the flux with one direction chosen along the spectator rotation.
Its exterior derivative is $\dd\iota_{K_j}F_5=\mathcal L_{K_j}F_5-\iota_{K_j}\dd F_5=0$, since rotating leaves the flux invariant. The five-form satisfies its Bianchi identity $\dd F_5=0$.
Here $\mathcal L_{K_j}$ denotes differentiation along that rotation.
The contractible factors in the full filling do not change the de Rham cohomology of $S^5$, so $H^4=0$ gives a global potential $\Omega_j$ for this four-form, and $H^3=0$ fixes that potential up to an exact form.
On $M'$, the rotation vector vanishes, so the restriction of $\Omega_j$ is closed there and its integral over the internal three-sphere can measure the nonzero flux found above.
\\

\noindent
The same convention relates the global current to a canonical charge in any regular RR patch.
If $\mathcal L_{K_j}C_4=\dd\Lambda_j$, with $\Lambda_j$ a local three-form, the Cartan identity gives
\begin{equation}
\Omega_j=\Lambda_j-\iota_{K_j}C_4,
\qquad \dd\Omega_j=\iota_{K_j}F_5,
\qquad
J_j^{\rm WZ}=T_3\int_\Sigma
P[\iota_{K_j}C_4-\Lambda_j]
=-T_3\int_\Sigma P[\Omega_j] .
\label{lor7:noetherimprovement}
\end{equation}
Here $\Sigma$ is the oriented spatial section of the probe, and $J_j^{\rm WZ}$ is the part of its rotation charge due to the Wess--Zumino coupling.
A rotation can change the chosen potential even though it preserves the flux, so the charge includes the compensating term $-T_3P[\Lambda_j]$, which vanishes in an invariant gauge.
Under $C_4\mapsto C_4+\dd\Lambda_3$ and $\Lambda_j\mapsto\Lambda_j+\mathcal L_{K_j}\Lambda_3$, the moment form changes by $\Omega_j\mapsto\Omega_j+\dd(\iota_{K_j}\Lambda_3)$.
Since the change is an exact form, its integral depends only on the boundary.
It vanishes on a closed brane and cancels between open branes compared with a common boundary and the same gauge patches.
\\

\noindent
We compare a smooth cap and the straight brane with common ultraviolet boundary data.
On the cap, $Z_1=\cos\theta\,\exp(\mathrm{i}\xi_1)$ and $Z_i=\sin\theta\,\exp[\mathrm{i}(m\tau/n+\varphi(r))]$.
The radial profile joins $\sin^2\theta=1$ at the tip to $\sin^2\theta=0$ at infinity, and a full thermal circuit turns the phase of $Z_i$ through $2\pi m$.
The straight reference lies entirely on the neutral circle $S^1_1$, so it adds no three-dimensional internal volume when we join it to the cap along their common boundary.
Integrating $\dd(\sin^2\theta)\wedge\dd\arg Z_i\wedge\dd\xi_1/(4\pi^2)$ counts the wrapping, since the radial factor contributes one in magnitude, and the two angular integrals contribute $2\pi m$ and $2\pi$ up to orientation.
The radial phase $\varphi(r)$ drops out because its derivative is parallel to $\dd(\sin^2\theta)$.
If the finite-cutoff endpoints differ by a decaying response, a short joining collar near $Z_i=0$ closes the cycle before we take the limit.
Each wrapping contributes one flux period of magnitude $N$, giving
\begin{equation}
|\Delta Q_j^{\rm probe}|=N|m| .
\end{equation}
\\

\noindent
The integer degree can be displayed directly in the radial parametrization.
We write $W=\sin^2\theta$ and $\phi_i=m\tau/n+\varphi(r)$, with $\tau\in[0,2\pi n)$ and $\xi_1\in[0,2\pi)$.
For the outward radial orientation, the normalized three-form integrates to
\begin{align}
\frac{1}{4\pi^2}\int_{\rm cap}\dd W\wedge\dd\phi_i\wedge\dd\xi_1
&=\frac{1}{4\pi^2}\int_{r_*}^{\infty}W'(r)\dd r
\int_0^{2\pi n}\frac{m}{n}\dd\tau
\int_0^{2\pi}\dd\xi_1\nonumber\\
&=m[W(\infty)-W(r_*)]=-m .
\label{lor2:capdegree}
\end{align}
The integral in Eq.~(\ref{lor2:capdegree}) counts full turns.
The radial factor depends only on the difference of $W$ at the two ends, and the phase accumulated around the thermal circle counts the integer $m$.
Changing the radial phase profile therefore leaves the result unchanged, since $\dd W\wedge\varphi'(r)\dd r=0$.
The reference gives zero, and adding a collar to match the two boundaries leaves the integer degree unchanged.
Converting that signed degree to angular momentum still requires the orientation of the spatial brane and the sign convention for the Noether current.
With $\dd\Omega_j=\iota_{K_j}F_5$, the local-rotation variation above gives the magnetic current $-T_3\Omega_j$.
The spatial orientation compatible with the positive Berry term in Eq.~(\ref{sp8:oneDBI}) is $\dd\tau\wedge\dd r\wedge\dd\xi_1$, opposite to the radial-first orientation used in Eq.~(\ref{lor2:capdegree}).
Consequently, its degree is $+m$ and the current integral gives $\Delta J_j=-Nm$, agreeing with $\Delta J_j=Nk$ for $m=-k$.
The absolute value is independent of a simultaneous reversal of these orientation conventions.
Both the radial profile and a global improvement $\Omega_j\to\Omega_j+dK$ drop out.
For the occupied generator $K_i$, the same internal period vanishes: $K_i$ is tangent to the filling $B^4$, so its contraction of $F_5$ pulls back to zero there.
A local occupied-plane moment form regular on $M'$ with zero internal period is therefore equivalent to the global one, up to an exact term on $M'$.
\\

\noindent
The relative charge has a direct Wilson-line test.
We quotient the geodesic translation by $v\sim v+L$ and insert a flat spectator angle $\vartheta$ around this new cycle.
On its cover this is the pullback by $\xi_j\mapsto\xi_j+\vartheta v/L$, so for the invariant flux
\begin{equation}
F_5(\vartheta)=F_5(0)+\frac{\vartheta}{L}
dv\wedge\iota_{K_j}F_5(0).
\end{equation}
The metric pullback to either embedding is unchanged since $K_j=0$ there.
We choose a relative five-chain $S^1_v\times B_4$ with the two three-sections as the boundary of $B_4$ at fixed $v$.
The derivative of its Wess--Zumino holonomy is $T_3\int_{B_4}\iota_{K_j}F_5$.
Hence the relative probe weight in this twisted quotient acquires $\exp(\pm \mathrm{i} Nm\vartheta)$.
The phase is periodic under $\vartheta\mapsto\vartheta+2\pi$.
The original geometry has a noncompact geodesic.
Applying the flux result as a selection rule there requires identifying the charge sectors prepared at its ends, including potential bulk and edge contributions.
\\

\noindent
At balanced sources, the collective orientation group is $G=$ U(2) on $(Z_2,Z_3)$.
Its spectator subgroup $H=$ U(1)$_j$ fixes a reference one-plane cap pointwise.
In any common trivialization of the boundary anomaly line, we let $\chi_{\rm st}$ denote the straight section's character.
The cap's $H$ character differs from $\chi_{\rm st}|_H$ by weight $\pm Nm$.
Consequently, the undressed $G$ orbit of this cap has no equivariant overlap with the same one-dimensional $G$ representation as straight for $m\ne0$: restricting such an overlap to $H$ already gives zero.
This argument allows all collective orientations.
It assumes no additional excitation carries the compensating spectator charge.
\\

\noindent
The vanishing overlap follows from invariance under the spectator circle alone.
If $\mathcal A_{\rm ov}$ were an equivariant amplitude between the straight sector and an undressed cap, a spectator rotation by $\vartheta$ would require
\begin{equation}
\mathcal A_{\rm ov}=\exp(\mathrm{i}\Delta J_j\vartheta)\mathcal A_{\rm ov}
\qquad\text{for every }\vartheta\in[0,2\pi).
\end{equation}
For $m\ne0$, one can choose $\vartheta=\pi/|\Delta J_j|$ since the relative spectator charge is a nonzero integer.
The rotated overlap is then its own negative, which forces $\mathcal A_{\rm ov}=0$.
An additional excitation or operator carrying $-\Delta J_j$ cancels the phase and removes this particular obstruction.
\\

\noindent
Once the spectator charges agree, every state with that charge acquires the same phase under rotation, even if the states are mutually orthogonal.
In a common lift with integral relative charges, the charge projector is
\begin{equation}
\Pi_q=\frac{1}{2\pi}\int_0^{2\pi}\dd\vartheta\,
\exp\!\left[\mathrm{i}\vartheta(\widehat J_j-q)\right],
\label{lor7:chargeprojection}
\end{equation}
where $\widehat J_j$ is the charge operator and $q\in\mathbb Z$ is the selected eigenvalue in that integral lift.
On an eigenvector of charge $q'\in\mathbb Z$, the integral is one for $q'=q$ and zero otherwise.
However, it acts identically on all independent states of charge $q$.
Thus, a compensating excitation can restore the charge without identifying the straight state, its other quantum numbers, or its scalar cap normalization.
The phase measured by the Wilson-line test fixes this selection rule.
At the same time, the full replica amplitude still requires the dynamical pairings in Eq.~(\ref{lor7:capamplitude}).

\subsubsection{Exact Rotating Caps and Conserved Charges}\label{std:sub2418}

\noindent
A cap closes where the wrapped circle shrinks to a point at finite radius.
The source-free rotating wave gives an exact real-time cap with calculable energy and both internal charges even at finite amplitude.
We impose zero scalar residue and trivial gauge transport (Wilson line) around the closing circle.
We use $d=1/n$, $k=-m\in\mathbb Z_{\ge0}$, $\nu=-kd$, $O=1-u_i+kd$ and $z=(x-B)/(x-C)$.
For the one-plane solution of Eq.~(\ref{sp8:nonlinear}), the squared amplitude reads
\begin{equation}
W=|Z_i|^2=\frac{\mathcal A}{d}z^k(1-z),\qquad
\arg Z_i=\nu\tau-Ot_{\rm L},\quad \mathcal A>0 .
\label{cap9:graph}
\end{equation}
We choose a simple root $s$ of $W=1$ with $k/(k+1)<s<1$, and keep $s\le z<1$.
For $k=0$, the condition is $0<s<1$.
Here $x_*=C+d/(1-s)$ is the tip and $\mathcal A=d/[s^k(1-s)]$.
The squared internal direction cosine $1-W$ has a simple zero, and the squared proper radius of the wrapped circle is $(1-W)/L$.
The embedding is smooth in the Cartesian coordinate $Z_1=\sqrt{1-W}\,\exp\big(\mathrm{i}\xi_1\big)$, with $x-x_*=O(|Z_1|^2)$.
At the tip, the time determinant factor in Eq.~(\ref{sp8:oneDBI}) equals $S_*^2/[x_*g(x_*)]>0$ because $x_*-B>kd$.
Thus, the worldvolume is Lorentzian there.
The smooth bulk equations on the open calibrated graph extend through the tip in this chart.
At infinity, the $1/r$ normalizable mode obeys the same fixed-source boundary condition as the straight probe.
\\

\noindent
The simple-root condition determines both the admissible branch and the local smoothness at its tip.
The amplitude parameter in Eq.~(\ref{cap9:graph}) is $\mathcal A=c_0^2$ in the one-plane solution $w=c_0F_m$.
For $k\ge1$, the function $z^k(1-z)$ has its unique interior maximum at $z=k/(k+1)$, so two distinct roots exist precisely when
\begin{equation}
\frac{\mathcal A}{d}>\frac{(k+1)^{k+1}}{k^k}.
\label{lor4:caproot}
\end{equation}
For $k=0$, the corresponding outer cap exists when $\mathcal A>d$, and its root is $s=1-d/\mathcal A$.
At equality for $k\ge1$, the graph touches the level that closes the circle at its maximum, and the two roots merge.
The smooth-cap construction uses a crossing with nonzero slope, which explains the strict inequality.
\\

\noindent
At the cap, the graph over $x$ develops an infinite slope, so regularity must be tested in coordinates adapted to the circle that closes there.
The relation $\dd z/\dd x=(1-z)^2/d$ gives the slope of $1-W$ at the outer root,
\begin{equation}
\left.\frac{\dd(1-W)}{\dd x}\right|_{x_*}
=\frac{[(k+1)s-k](1-s)}{ds}>0.
\label{lor4:capchart}
\end{equation}
Because this slope is nonzero, the variable $\rho=\sqrt{1-W}$ measures distance from the closing circle up to a constant factor, with $x-x_*=\rho^2/[(1-W)'(x_*)]+O(\rho^4)$.
The leading metric in this plane is $L_*^{-1}(\dd\rho^2+\rho^2\dd\xi_1^2)$, where $L_*=L(x_*,W=1)>0$ sets the local length scale.
The circumference divided by the proper radius tends to $2\pi$ because $\xi_1$ has period $2\pi$, so the apparent endpoint is the smooth center of a plane.
Derivatives of the other embedding coordinates contribute only higher-order radial corrections.
The separate inequality $s>k/(k+1)$ gives $x_*-B=ds/(1-s)>kd$, so the time direction also retains its Lorentzian signature at the cap.
\\

\noindent
We use charges with the common spatial normalization $T_3(2\pi n)(2\pi)=2Nn$ restored.
We define $S_k(s)=\sum_{h=0}^k s^{-h}$.
Relative to straight, the cap carries
\begin{align}
\Delta J_i&=-N S_k(s),& \Delta J_j&=Nk,\nonumber\\
\Delta E/N&=O S_k(s)-k(1-u_j),&
\Delta P_\tau&=\nu\,\Delta J_i .
\label{cap9:charges}
\end{align}
In particular, it saturates $\Delta(E+\mathcal J)=0$.
\\

\noindent
The function $S_k$ is the finite geometric sum, explicitly
\begin{equation}
S_k(s)=\frac{1-s^{-(k+1)}}{1-s^{-1}}
=\frac{s^{-k}-s}{1-s},\qquad 0<s<1,
\qquad \lim_{s\uparrow1}S_k(s)=k+1 .
\end{equation}
Its argument is restricted to the outer-root interval stated above, so the apparent singularity at $s=1$ is removable only as a limit.
Substitution of $P_\tau=\nu J_i$ and $O=1-u_i-\nu$ gives $\Delta\mathcal J=O\Delta J_i+(1-u_j)\Delta J_j=-\Delta E$ term by term.
For an outer cap with lower ordinary energy, $\Delta\mathcal J=-\Delta E>0$ requires the spectator term $(1-u_j)\Delta J_j$ to exceed $-O\Delta J_i>0$.
Saturation alone also occurs for $k=0$, where $\Delta J_j=0$ and $\Delta E=-O\Delta J_i>0$.
Here and below, $P_\tau$ generates translation of the field argument.
\\

\noindent
For the occupied charge, we first differentiate Eq.~(\ref{sp8:oneDBI}) with respect to the angular velocity.
At $\dot\varphi=-O$, the two factors under its radical are equal by $g w'=S w/r$.
Per unit normalization, the local momentum density in the coordinate $x$ is $W[-O/(x+q_j)+q_j/(x+q_j)^2]/2$.
A potential smooth through both poles of the internal $S^3$ is proportional to $a_j\,d\tau\wedge dW\wedge d\xi_i\wedge d\xi_1$.
Here $a_jd\tau$ is regular at the bolt and the internal three-form is the smooth sphere volume up to normalization.
In this invariant gauge, the magnetic term in the occupied momentum is $-a_jdW/2$, replacing $Wda_j/2$.
It has the same curvature and the correct zero internal period for the occupied generator.
The integral on the outer cap consequently acquires $+a_j(x_*)/2$ relative to the graph-patch expression.
\\

\noindent
The patch correction is an endpoint term and has opposite signs on the outer and inner components.
Per unit D3 normalization, the two occupied-plane magnetic momentum forms differ by
\begin{equation}
-\frac12a_j\,\dd W-\frac12W\,\dd a_j
=-\frac12\dd(a_jW).
\end{equation}
On the outer cap, $W(x_*)=1$ and $W(\infty)=0$, so its integral is $+a_j(x_*)/2$.
On the inner component, $a_j(B)=0$ and $W(x_-)=1$, so the correction is instead $-a_j(x_-)/2$.
Using one regular charge convention on both components is necessary before their momenta can be added.
We put $D(z)=d+u_j(1-z)$.
The bulk integrand in the graph patch becomes $-(\mathcal A d/2)\,\partial_z[z^{k+1}/D(z)]$.
Using $a_j(x_*)=u_j d s/D(s)$ gives
\begin{equation}
\frac{2\Delta J_i}{2Nn}=x_*-B-\mathcal A
=\frac{d(s-s^{-k})}{1-s}=-d S_k(s).
\end{equation}
\\

\noindent
The change of integration variable explains the cancellation of the spectator background parameter from the final occupied charge.
The identities needed for the substitution are
\begin{equation}
x+q_j=\frac{D(z)}{1-z},\qquad
\dd x=\frac{d\,\dd z}{(1-z)^2},\qquad
O=(k+1)d+u_j.
\end{equation}
We denote the dimensionless outer relative charge by $\mathfrak j_i^{\rm out}=\Delta J_i/(2Nn)$ and the compact inner charge by $\mathfrak j_i^{\rm in}=J_i^{\rm in}/(2Nn)$.
The outer graph contribution and its patch correction give
\begin{align}
\mathfrak j_i^{\rm out}
&=-\frac{\mathcal A d}{2}
\left[\frac{z^{k+1}}{D(z)}\right]_{s}^{1}
+\frac{u_jds}{2D(s)}\nonumber\\
&=-\frac{\mathcal A}{2}
+\frac{\mathcal A d s^{k+1}+u_jds}{2D(s)}
=\frac12\left[-\mathcal A+\frac{ds}{1-s}\right].
\label{lor4:occupiedcharge}
\end{align}
The last equality uses $\mathcal A s^k(1-s)=d$, rather than an assumption that $u_j$ vanishes.
Restoring the common factor gives $\Delta J_i=(2Nn)(-dS_k/2)=-NS_k$, because $nd=1$.
The same antiderivative on the inner interval yields $\mathfrak j_i^{\rm in}=-ds_-/[2(1-s_-)]$ after its opposite patch correction.
\\

\noindent
For the energy, we integrate the equality in Eq.~(\ref{sp8:nonlinear}) from $x_*$ to infinity.
The fixed-source boundary term cancels the upper endpoint.
We subtract the missing straight disk and include the same occupied-charge improvement.
Since $S_*=-x_*(x_*-B+\nu)/(x_*+q_j)$, $a_j=u_j(x-B)/(x+q_j)$ and $q_j=u_j(1-u_i)$, this gives
\begin{equation}
\frac{2\Delta(E+O J_i)}{2Nn}
=-(x_*-B)-S_*+Oa_j(x_*)=\nu(1-u_j).
\end{equation}
\noindent
Each term in this expression has a separate endpoint origin.
The missing straight disk contributes $-(x_*-B)/2$, the lower endpoint of the saturated primitive contributes $-S_*/2$, and the occupied-charge patch contributes $Oa_j(x_*)/2$, all per unit factor $2Nn$.
The finite ultraviolet term $-\mathcal A/2$ from $SW/2$ is canceled by the same source-free boundary term used for the rotating mode, so it supplies no additional relative term.
The remaining algebra can be displayed with $h_*=x_*-B$:
\begin{align}
-h_*-S_*+Oa_j(x_*)
&=\frac{x_*\nu+h_*(Ou_j-q_j)}{x_*+q_j}\nonumber\\
&=\nu\frac{(1-u_j)x_*+u_jB}{x_*+q_j}
=\nu(1-u_j).
\end{align}
Here $Ou_j-q_j=-u_j\nu$ and $u_jB=(1-u_j)q_j$ follow from the same STU parameter relations used in the action.
Thus, the energy subtraction, the charge improvement, and the spectator contribution have been normalized in one common convention.
The combination of target translations $\partial_\tau+\nu\partial_{\xi_i}$ is spatially tangent.
Its canonical momentum vanishes by the spatial reparametrization constraint in the invariant gauge.
This gauge also gives the global moment improvements for these two translations on $D^2\times S^3$ up to exact terms.
Their period ambiguities vanish at the bolt for $\partial_\tau$, which fixes the bolt pointwise, and on the internal filling four-ball for $\partial_{\xi_i}$, which is tangent to that ball.
It follows that $\Delta P_\tau=\nu\Delta J_i$ in the common boundary trivialization.
The spectator period gives $|\Delta J_j|=Nk$.
For $k>0$, the orientation calculation in Eq.~(\ref{lor2:capdegree}) fixes $\Delta J_j=Nk$.
The independent calibration inequality agrees with this sign, since $1-u_j>0$ and $\Delta(E+O J_i)=-Nk(1-u_j)$.
For $k=0$, the period is zero.
\\

\noindent
{The outer-cap energy in Eq.~(\ref{cap9:charges}) can be minimized over its modulus at any charge split.
For fixed $k\ge1$, $S_k'(s)=-\sum_{h=1}^k h\,s^{-h-1}<0$ and $O=(k+1)/n+u_j>0$, so $\Delta E$ decreases strictly throughout $k/(k+1)<s<1$.
Using $\lim_{s\uparrow1}S_k(s)=k+1$ gives
\[
\inf_{k/(k+1)<s<1}\frac{\Delta E}{N}
= (k+1)O-k(1-u_j)
= \frac{(k+1)^2}{n}-k+(2k+1)u_j .
\]
The upper endpoint $s=1$ would send $x_*=C+d/(1-s)$ to infinity, so each finite smooth outer cap lies strictly above this value.
For $k=0$, $S_0(s)=1$ instead gives the constant energy $\Delta E/N=1/n+u_j$ at every $0<s<1$.
\\

\noindent
At balance, $u_j=(1-1/n)/2$ puts the infimum at $1/2+(k^2+k+1/2)/n>0$ for every finite $n\ge1$.
Thus, every smooth outer cap in this one-plane rotating family has positive energy relative to the straight probe at balance, including the unwound case.
At the single-charge endpoint with $u_i=1-1/n$ and $u_j=0$, the infimum reduces to $(k+1)^2/n-k$.}
The first integer allowing a negative-energy cap in this family is five.
At balanced $n=3$ and $k=1$, the outer family instead gives $\Delta E/N=1/3+1/s>4/3$.
These are on-shell comparisons in geodesic time.
\\

\noindent
At the single-charge endpoint, $u_j=0$ and $O=(k+1)/n$.
For every $k\ge1$, $S_k(s)$ approaches $k+1$ from above as the outer root $s$ approaches one.
Thus, a finite cap can have negative energy relative to the reference precisely when the limiting difference is strictly negative, giving
\begin{equation}
\frac{(k+1)^2}{n}-k<0
\quad\Longleftrightarrow\quad
n>\frac{(k+1)^2}{k}=k+2+\frac1k\ge4 .
\label{lor12:capthreshold}
\end{equation}
The smallest threshold on the right occurs at $k=1$ and equals four.
At four copies, every smooth cap still lies above the straight energy. At the same time, five is the first integer that permits a lower-energy cap.
Whenever the inequality is strict, continuity gives a finite $s<1$ with negative energy difference.
For $k=0$, Eq.~(\ref{cap9:charges}) gives $\Delta E/N=1/n>0$.
\\

\noindent
An explicit lower-energy solution fixes the source assignment to $s_2=1$, $s_3=0$ at $n=5$, so $u_2=4/5$, $u_3=0$, and the occupied plane is $i=2$.
We take $\kappa=0$, $\mathcal F=0$, $k=-m=1$, and the outer root $s=4/5$, which gives $d=B=1/5$, $C=0$, $O=2/5$, and $\mathcal A=5/4$.
Along this once-wound family, the energy at a general outer root is $\Delta E/N=(2-3s)/(5s)$, so the sign changes at $s=2/3$.
Because $\mathcal A/d=1/[s(1-s)]$ is strictly increasing on $1/2<s<1$, the outer cap exists for $\mathcal A/d>4$ and has lower energy for $\mathcal A/d>9/2$.
The embedding and all four charges at the chosen root are given by Eqs.~(\ref{lor11:n5embedding}) and (\ref{lor11:n5charges}).

\subsubsection{Spectator-Charge Cancellation by Closed D3}\label{std:sub2525}

\noindent
The gap in Fig.~\ref{fig:cap9} separates the outer cap from a second smooth component.
For $k\ge1$ and a strict outer root $s_+$, the other root of Eq.~(\ref{cap9:graph}) satisfies $0<s_-<k/(k+1)$ and ends the inner interval $0\le z\le s_-$.
The thermal circle closes at the bolt, where $Z_i$ is a regular polar harmonic of order $k$.
The wrapped $\xi_1$ circle closes at $s_-$.
Between them, the two circles form a torus, and closing its two elementary cycles at opposite ends gives a three-sphere $S^3$ because those cycles intersect once.
This closed brane lies entirely inside the gap's inner edge [Fig.~\ref{fig:cap9}] and has zero ambient spatial homology class.
The form $\dd W\wedge\dd\arg Z_i\wedge\dd\xi_1$ gives opposite signs on the inner and outer components.
The inner component therefore carries spectator charge $-Nk$ in the outer cap's gauge and orientation.
\\

\noindent
The same primitive on the interval $[0,s_-]$ gives
\begin{align}
J_i^{\rm in}&=-N s_-/(1-s_-),\nonumber\\
E^{\rm in}/N&=k(1-u_j)+O s_-/(1-s_-).
\end{align}
For example, the graph-patch occupied integral ends at $s_-$ and the smooth gauge now contributes $-a_j(x_-)/2$.
The two terms sum to $-d s_-/[2(1-s_-)]$ per unit normalization.
The closed component and the outer cap together have zero relative spectator charge and energy
\begin{equation}
\Delta E_{\rm pair}=NO\left[S_k(s_+)+\frac{s_-}{1-s_-}\right]>0 .
\label{cap9:pair}
\end{equation}
For $k=1$ and $\mathcal A/d>4$, the equation $W(s)=1$ reads $s^2-s+d/\mathcal A=0$, so its two roots obey $s_-+s_+=1$.
In Eq.~(\ref{cap9:pair}), this gives $S_1(s_+)+s_-/(1-s_-)=1+1/s_++(1-s_+)/s_+=2/s_+$.
At balanced $n=3$, the values $d=u_i=u_j=1/3$ give $O=1$ and hence $\Delta E_{\rm pair}=2N/s_+$.
This is an explicit two-component probe configuration with the straight brane's spectator charge.
It still differs in the full conserved charge $\mathcal J$, since $\Delta\mathcal J_{\rm pair}=-\Delta E_{\rm pair}$.
The comparison uses additive classical probe charges and leaves the critical double root outside the smooth families.
\\

\noindent
For the one-charge $n=5$ example in Fig.~\ref{fig:cap9}, the roots are the same as for any once-wound profile with $\mathcal A/d=25/4$, but the energy uses $O=2/5$.
The inner component has $s_-/(1-s_-)=1/4$ and $u_j=0$, giving $E^{\rm in}/N=1+(2/5)(1/4)=11/10$ and $J_3^{\rm in}=-N$.
Adding the outer component of Eq.~(\ref{lor11:n5charges}) gives $\Delta E_{\rm pair}=(-1/10+11/10)N=N$ and $\Delta J_{3,{\rm pair}}=N-N=0$.
The cost of canceling the spectator charge thus exceeds the energy gained on the outer cap alone.

\subsubsection{Energy Cost of Restoring Straight Charge with Compact D3s}\label{std:sub2553}

\noindent
A second brane can compensate the charge of a winding configuration, but that compensation has an energy cost.
We let $C$ be a compact D3 configuration carrying no additional relative homology, worldvolume magnetic flux, or dissolved-string charge.
Several separated components may be included in the classical probe approximation by adding their charges and actions.
We use the reflection $\mathcal R_{\rm f}:(\tau,\psi,\xi_2,\xi_3)\mapsto(-\tau,-\psi,-\xi_2,-\xi_3)$, which fixes $t_{\rm L}$, $\xi_1$ and the meridians.
It preserves the metric and spacetime orientation.
In Eq.~(\ref{full:ce}), the sign change of $\dd\psi$ cancels that of the thermal or charged internal one-form, so $\mathcal R_{\rm f}$ preserves the electric five-form and its magnetic dual.
The reflection reverses the oriented straight boundary, whereas the compact component has no boundary.
We apply the calibration bound to $C$ relative to zero, and separately to $\mathcal R_{\rm f}(C)$ relative to zero.
Equivalently, each compact component can be added to the oriented straight reference before applying Eq.~(\ref{sp8:nonlinearcharge}).
The improved charges on a compact cycle transform with the target isometry because a change of global moment primitive with fixed curvature is exact in the ambient spatial homotopy type $S^5$.
The resulting inequalities are
\begin{align}
E_C+\mathcal J_C&\ge |J_{\psi,C}-J_{\xi_1,C}|,\nonumber\\
E_C-\mathcal J_C&\ge |J_{\psi,C}+J_{\xi_1,C}| .
\label{cap9:compact}
\end{align}
In particular, $E_C\ge|\mathcal J_C|$.
For the unrestricted static sequence at balanced $n=3$, the unnormalized limits are $\Delta E_{\rm stat}=-N/6$ and $\Delta\mathcal J_{\rm stat}=5N/3$.
Restoring the straight value of $\mathcal J$ with compact probes requires those probes to carry the opposite of $\Delta\mathcal J_{\rm stat}$.
Their limiting cost is at least $5N/3$ by the charge bound, so the total excess above the straight energy is at least $5N/3-N/6=3N/2$.
The following family of compact branes makes this lower bound sharp along the stated sequence.
At balanced charges, the $k=2$ inner component has $\mathcal J_{\rm in}=-E_{\rm in}$ and $E_{\rm in}/N=4/[3(1-s_-)]$, by the formulas preceding Eq.~(\ref{cap9:pair}).
At $s_-=1/5$, its energy is $5N/3$, and this modulus lies strictly inside the allowed interval $(0,2/3)$.
For every sufficiently advanced static trial, we choose the nearby modulus for which $E_{\rm in}=\Delta\mathcal J_{\rm stat}$, thereby restoring the combined charge exactly.
The inner brane occupies plane $i$ and has $Z_j=0$.
In the static trial, we keep the auxiliary plane $j$ occupied, with $|Z_j|$ close to one, from the bolt to a fixed radius above all these compact tips, then perform the core interpolation to $i$.
The original limiting action and charge are independent of this interpolation radius, and the two components are disjoint.
Their total excess therefore tends to $3N/2$ in energy units.
\\

\noindent
For the balanced once-wound outer solution of Eq.~(\ref{cap9:charges}), we have $\Delta\mathcal J_{\rm out}=-\Delta E_{\rm out}$ and $\Delta E_{\rm out}=N(1/3+1/s_+)$ with $1/2<s_+<1$.
Restoring the combined charge now requires $\mathcal J_C=\Delta E_{\rm out}$.
Eq.~(\ref{cap9:compact}) gives $\Delta E_{\rm out}+E_C\ge2\Delta E_{\rm out}>8N/3$.
The threshold is sharp in this channel.
For $3/4<s_+<1$, we select an independent $k=-m=1$ inner component with modulus
\begin{equation}
\frac{s_-}{1-s_-}=\frac1{s_+}-\frac13 .
\end{equation}
It has $0<s_-<1/2$ and $E_{\rm in}=\Delta E_{\rm out}$ by the inner charge formula leading to Eq.~(\ref{cap9:pair}).
We reflect this inner component using $\mathcal R_{\rm f}$.
Its energy is unchanged, and its combined charge is $+E_{\rm in}$.
The two branes have disjoint radial supports and give $\Delta\mathcal J=0$ with $\Delta E=2\Delta E_{\rm out}\to8N/3$ as $s_+\uparrow1$.
This sharp comparison fixes only $\mathcal J$ and applies to the specified outer-cap family dressed by additive compact probes.
An interaction energy or a deformation of the boundary-anchored brane would require a different comparison.

\subsection{Spinor Transport at Finite Residue}

\noindent
At zero scalar residue, a half-turn in the three normal planes identifies the supersymmetries preserved along the straight brane.
At nonzero residue, we follow the background spinors along the winding brane and compare the projection on each tangent plane with the known projection in pure anti-de Sitter space.
The energy bound then uses the winding solution at the same residue as its reference. It excludes exponentially growing normal modes in the prescribed finite-energy charge domain.

\subsubsection{Supersymmetries Survive along Straight Branes}\label{std:sub2616}

\noindent
A local supersymmetry condition is useful for the energy bound only if the same supersymmetry persists all along the brane.
We test this for a single zero-residue D3 with zero worldvolume flux at finite $n$ on the unquotiented hyperbolic black hole.
Its tangent space $T$ is four-dimensional, and its six normal directions comprise the hyperbolic plane perpendicular to the geodesic and the two charged internal complex planes.
The zero-residue brane preserves a nonzero subspace of the complex background supersymmetries, as follows from the global isometry below.
The global isometry
\begin{equation}
{\cal R}=R_{\mathbb H,\perp}(\pi)\,R_2(\pi)\,R_3(\pi)
\end{equation}
fixes the entire brane pointwise.
Its derivative is the identity on $T$ and minus the identity on every normal.
Its spin lift is the product of the three normal Clifford two-volumes, up to a single overall sign.
In particular, $\widehat{\cal R}^{\,2}=-1$ on spinors.
On a chiral ten-dimensional spinor, the product of all six normal Clifford matrices is proportional to the product of the four tangent matrices.
The fluxless D3 kappa involution in Lorentzian conventions is $-\mathrm{i}\Gamma_T$ on one complex IIB component~\cite{Drukker:2008wr}.
Thus, on that component the involution is $\pm \mathrm{i}\widehat{\cal R}$, with the sign fixed by the orientations.
The complex-conjugate component has the corresponding opposite sign.
Constant axiodilaton and vanishing three-forms decouple the two complexified Killing equations.
Wick rotation continues the tangent time matrix and the involution together, preserving its square and the normal-plane character test.
\\

\noindent
We can count the spinors that pass the projector by evaluating them at one point on the straight brane.
A Killing spinor satisfies a first-order parallel-transport equation, so its value at that point uniquely determines it along any path on the connected background where the spinor exists.
The point is fixed by the spatial rotation group Spin(3) of $\mathbb H^3$, whose action commutes with the two internal circle rotations and preserves the metric and five-form.
We work in any nonzero joint internal weight space of its image.
The restriction of the ten-dimensional spin representation to these three spatial directions is a sum of spin doublets.
Thus, the hyperbolic normal-plane weights $+1/2$ and $-1/2$ occur with equal multiplicity in each such internal weight space.
Under the half-turn, the two opposite half-integer weights acquire opposite signs relative to one another.
Each pair therefore contributes one spinor with the sign required by the oriented brane.
Because the rotation acts on global Killing spinors and fixes every point of the brane, that spinor obeys the kappa condition throughout its connected fixed locus.
Exactly half of the ambient complex supersymmetries pass this test.
Conversely, an ambient supersymmetry which extends the boundary condition and has the usual asymptotic GW kappa character retains that character along the entire brane.
Existence of a preserved subspace alone does not identify any externally specified linear combination.
\\

\noindent
Here, a character is the eigenvalue of a symmetry acting on a one-dimensional spinor weight space.
The normal half-turn has spinor eigenvalues $\pm \mathrm{i}$, although its action on normal vectors squares to the identity, because a $2\pi$ rotation acts by minus one on spinors.
Multiplication by the orientation-dependent factor $\pm \mathrm{i}$ converts this action into the kappa involution with eigenvalues $\pm1$.
The projector condition selects its $+1$ eigenspace.
\\

\noindent
There is a local check independent of the choice of spin frame.
The fixed locus is totally geodesic, so $\Gamma_T$ is Levi--Civita parallel along it.
In $G_5$, the external five-volume has three tangent legs.
The terms involving $\dd(\mu_b^2)$ and $*_5\dd X_b$, with $b\in\{1,2,3\}$ labeling the three internal planes, vanish on the locus as tensors, since each $\dd(\mu_b^2)$ vanishes there.
The smooth limit of the gauge-field term is proportional to the hyperbolic three-volume times the oriented area form in a charged plane, and has one tangent leg.
Their ten-dimensional duals have one and three tangent legs, respectively.
Each nonvanishing flux component has odd tangent parity, so $\Gamma_T$ commutes with $\mathcal F_5\Gamma_a$ for every tangent-frame index $a\in\{0,1,2,3\}$.
Here $\mathcal F_5=F_{ABCDE}\Gamma^{ABCDE}/5!$.
This is the flux-dependent Clifford product in the complex IIB gravitino equation with the five-form alone.
Consequently, the supercovariant derivative preserves the kappa eigenspaces along the brane.
\\

\noindent
This reasoning assumes the standard local supersymmetric STU uplift.
The five-dimensional Killing solution is constructed in Ref.~\cite{Huang:2014pda}; its supersymmetric sphere uplift follows the fermionic reduction framework of Refs.~\cite{Ciceri:2014wya,Baguet:2015sma}.
No explicit fermionic compensator is needed here.
For finite $n$, the exterior solution extends analytically over the Euclidean cigar in the horizon-regular gauge: $A_i$ and $r-r_H$ are of order the squared proper polar radius.
Its sphere bundle over the cigar times $\mathbb H^3$ is topologically trivial, and the full manifold is simply connected.
The complexified IIB superconnection is analytic in regular charts.
A local parallel spinor of an analytic connection on a simply connected manifold extends globally, by the analytic local-to-restricted holonomy result of Ref.~\cite{ozeki}.
This yields the bounding spin structure around the shrinking thermal circle; in a rotating polar frame, the spin lift acquires its usual minus sign.
The internal-circle identification is likewise inherited from the global target spin bundle.
\\

\noindent
A spinor transported along two paths to the same point must agree if it is to define one global supersymmetry.
Together, the paths form a closed loop, so this test asks whether transport around every loop leaves the starting spinor fixed.
The set of maps obtained by going around such loops is the holonomy group of the superconnection.
For an analytic connection, the local curvature and its covariant derivatives generate the restricted holonomy algebra, so a locally parallel spinor is fixed under transport around contractible loops~\cite{ozeki}.
The simply connected filling has only such loops, and the smooth extension at the bolt makes the transport meaningful through the tip.
Together, these properties give a unique global extension of the local spinor.
\\

\noindent
Near the bolt, regular Cartesian coordinates are $X_{\rm b}=\rho\cos(\tau/n)$ and $Y_{\rm b}=\rho\sin(\tau/n)$.
A smooth spinor is single-valued in that Cartesian frame.
The polar frame itself rotates by $2\pi$ in one circuit of $\tau$, so components in that frame acquire the spinor sign $-1$.
The smooth filling fixes this sign and leaves no separate thermal boundary condition to choose.
\\

\noindent
The argument establishes supersymmetry of the straight probe on the chosen bulk replica.
It neither proves uniqueness of supersymmetric embeddings nor determines their coefficients in the integration cycle.
A negative direction of the real Euclidean action does not contradict the kappa equation.

\subsubsection{Local Kappa-projector Comparison at Finite Residue}\label{std:sub2632}

\noindent
A nonzero scalar residue tilts the brane's tangent plane and changes its local supersymmetry projector.
To calculate this change, we use the mostly-plus Lorentzian orthonormal frame, complexified electric fields, and the D3 orientation $(t,v,r,\xi)$ from the explicit construction in Ref.~\cite{Drukker:2008wr}.
We write $\xi=\xi_1$, $\mathcal R=r\sqrt{H_2H_3}$, and $f=\mathcal R^2-1$ in AdS units.
On the complex IIB spinor, the zero-flux D3 projector is $-\mathrm{i}$ times the oriented product of four unit tangent gamma matrices.
For $\mu_1=1$, $r\sinh\chi=\kappa$, and $\psi+\xi=\varphi_0$, it is
\begin{align}
\Gamma_{\rm D3}
&=\frac{-\mathrm{i}\Gamma_{0v}(\Gamma_r-u\Gamma_\chi)
(\Gamma_\xi-w\Gamma_\psi)}
{\sqrt{(1+u^2)(1+w^2)}} ,
\nonumber\\
u&=\sqrt f\,\tanh\chi,\qquad w=\mathcal R\sinh\chi .
\label{sm:slipkappa}
\end{align}
The minus sign in the angular tangent follows from $\partial_\xi\psi=-1$.
At each exterior point, this is exactly the pure-AdS projector at radius $\mathcal R$ and the same $\mathbb H^3$ and internal angles, on the pure-AdS brane of residue $\kappa'=\mathcal R\sinh\chi$.
\\

\noindent
The corresponding five-dimensional Killing spinors can also be compared.
In the explicit Killing-spinor construction for the Cartan truncation of Ref.~\cite{Huang:2014pda}, we take spatial curvature $k=-1$, $G_0=\mathrm{i}\gamma_0$, and $G_r=\gamma_r$.
These involutions anticommute.
The radial constraint has the form
\begin{gather}
(1+XG_0+YG_r)\epsilon_5=0,\nonumber\\
X=-\mathrm{i}/\sqrt f,\qquad Y=-\mathcal R/\sqrt f .
\end{gather}
For a constant seed $G_0s=-s$, the radial matrix, up to a scalar, sends $s$ to $[1-(1-X)G_r/Y]s$.
The hyperbolic transport equation in that Killing-spinor construction is independent of the charges.
Thus, the charged and pure-AdS five-dimensional spinors with this seed agree up to a scalar in the comparison frames.
\\

\noindent
The five-dimensional calculation matches the spinor projection in the external directions at a point.
To compare ten-dimensional supersymmetries, we use the sphere reduction of Ref.~\cite{Ciceri:2014wya} and the external isometries on the real Lorentzian section.
We must still identify spinors with the same internal rotation weights and show that their one-dimensional span agrees as they are transported away from the external center.

\subsubsection{Spinor Comparison for Winding Probe at Finite Residue}\label{std:sub2664}

\noindent
A comparison of projectors at finite residue also requires a way to compare the spinors on which they act.
We begin on the internal axis $\mu_1=1$ of the real $v=\mathrm{i}t_{\rm L}$ geometry and choose orthonormal frames with the same ordering and orientation in the charged and pure backgrounds.
Here $R=r\sqrt{H}$ obeys $R^2=1+f$.
At each $r>r_H$, the exterior three-space is a constant multiple of unit $\mathrm{AdS}_3$.
Its spin isometries act on the external frame in the same way in both backgrounds.
The Cartan connections have only a $\tau$ component.
\\

\noindent
We start with a chiral $\mathrm{AdS}_3$ doublet and a state in it that passes the straight-brane projector.
The supersymmetric STU truncation supplies such doublets.
Each solves the unit-$\mathrm{AdS}_3$ Killing-spinor equation of Ref.~\cite{Arav:2024exg} with fixed chirality.
The sphere uplift preserves this external symmetry action, giving the doublet representation $(\mathbf2,\mathbf1)$ or $(\mathbf1,\mathbf2)$.
The internal circle rotations commute with that action, so we can fix their weights and let the normal half-turn select one spatial weight.
To find the matching pure-AdS spinor, we follow the smooth main branch to $n=1$.
The STU spinor keeps its internal weights, its external doublet obeys the same unit-radius equation, and its uplift varies smoothly with the scalars.
At one common regular point, the normalized spinors lie on a finite-dimensional unit sphere. Hence, a subsequence converges to a nonzero spinor.
Smooth parallel transport extends that limit over compact sets and preserves the projector, internal weights, and external doublet action.
The continued doublet suffices even if extra supersymmetries appear at $n=1$.
\\

\noindent
At the external center $\chi=0$, the three rotations of the normal planes $(\psi,\xi_2,\xi_3)$ fix the point.
Their spin weights specify a normal spinor line.
The remaining factor is a complex Weyl spinor of the tangent four-plane $(t_{\rm L},r,\tau,\xi_1)$.
Such a spinor is determined up to a nonzero complex scalar by the direction of its future null current.
The associated Hermitian $2\times2$ matrix has rank one and its image is the spinor line.
On the straight worldvolume, the orthonormal components of this current, after a common rescaling, are
\begin{equation}
(R,0,-\sqrt{R^2-1},c_{\xi_1}),\qquad c_{\xi_1}=\pm1 .
\end{equation}
This follows from $K^t=1$, $K^\tau=-1$ and the metric on the axis.
The continued pure spinor has the same $c_{\xi_1}$ by continuity of this discrete sign.
Its current at pure radial coordinate $R$ has exactly the displayed components up to scale.
The charged weight spinor at $r$ and its pure comparator at $R$ thus span the same line in the identified ten-dimensional fiber at the center.
\\

\noindent
The reconstruction of the spinor line from its current can be written as a two-dimensional matrix statement.
For a nonzero Weyl spinor $\lambda$ in the tangent four-plane, the Hermitian matrix $\lambda\lambda^\dagger$ is positive, has rank one, and its image is its complex span.
After division by its trace, this matrix has the form
\begin{equation}
\frac{\lambda\lambda^\dagger}{\lambda^\dagger\lambda}
=\frac12\left(\mathbf1_2+\sum_{a=1}^{3}\widehat n_a\sigma_a\right),
\qquad \sum_{a=1}^3\widehat n_a^2=1,
\end{equation}
where $a,b,c\in\{1,2,3\}$ and $\sigma_a$ are the Pauli matrices, satisfying $\sigma_a\sigma_b=\delta_{ab}\mathbf1_2+\mathrm{i}\sum_{c=1}^{3}\epsilon_{abc}\sigma_c$.
The vector $\widehat n$ is the spatial direction of the null current divided by its positive time component, and $\epsilon_{abc}$ is the completely antisymmetric symbol with $\epsilon_{123}=1$.
Equality of the normalized currents therefore gives equality of the rank-one projectors, leaving only an irrelevant nonzero scalar multiplying the spinor.
\\

\noindent
This pointwise statement extends to all $\chi$.
We identify the abstract external doublets by the chiral isometry representation, matching their selected weight vectors.
Their evaluations at the center intertwine its Spin(2,1) isotropy with its spin action in the same orthonormal frame.
The diagonal Spin(2,1) acts irreducibly on either chiral doublet.
Its orbit of the chosen vector therefore spans the doublet, and the two evaluation maps at $(r,R)$ are proportional on the whole doublet.
Acting with an external isometry taking the center to the specified $\mathrm{AdS}_3$ point now proves equality of the spinor lines there.
This step uses both members of the doublet for transport.
Only its original weight vector is required to pass the straight projector.
The $\tau$ and $\xi_1$ translations can be applied independently, since the lifted spinors are circle weights.
Their possibly different phases multiply the spinor by a scalar and leave its kappa equation invariant.
The spinors themselves have the smooth bounding spin structure of their own cigars.
\\

\noindent
The radial tangent to $r\sinh\chi=\kappa$ is proportional to $\Gamma_r-\sqrt f\tanh\chi\,\Gamma_\chi$ and its angular tangent to $\Gamma_{\xi_1}-R\sinh\chi\,\Gamma_\psi$.
The other two tangent directions are $t_{\rm L},\tau$.
Their normalized oriented product is therefore exactly the pure winding projector at radius $R$ with pure residue $\kappa'=R\sinh\chi$ and the same phase $\psi+\xi_1$.
In the pure embedding coordinates one has $X_1+\mathrm{i}X_2=R\sinh\chi\,\exp\big(\mathrm{i}\psi\big)$, so these are the usual pure-AdS Gukov--Witten probes $X_1+\mathrm{i}X_2=\kappa'\exp\big(\mathrm{i}(\varphi_0-\xi_1)\big)$.
The constant spinor projection obtained from the explicit pure-AdS surface-probe calculation of Ref.~\cite{Drukker:2008wr} is independent of $\kappa'$ and $\varphi_0$.
The pure comparator, which preserves the straight member, consequently passes this local projector for every $\kappa'$.
Equality of the spinor lines and of the projectors gives the charged winding kappa condition at every exterior point, with the bolt following by smoothness.
Applying the reflection-conjugation construction gives the second current (the reflection sends $\varphi_0$ to $-\varphi_0$, and a circle shift restores the chosen phase).
Thus the charge bound (\ref{sp8:nonlinearcharge}) also holds relative to the winding brane at each fixed scalar residue, for competitors in the same relative class and with the boundary conditions of that bound.
This comparison uses each residue's own reference energy and momenta.
At fixed winding phase, the angular symmetry is the combined rotation generated by $\partial_\psi-\partial_{\xi_1}$, whose conserved charge is precisely the difference on the right-hand side of the bound.
\\

\noindent
The pure-AdS comparison is pointwise and does not assert that the charged embedding is globally the same pure-AdS surface.
Indeed, along $r\sinh\chi=\kappa$, its comparison residue is $\kappa'=R\sinh\chi=\kappa\sqrt H$, which generally varies with $r$.
The required pure spinor projection is independent of that residue, so the same fixed seed passes the pure kappa equation at every comparison point.
The agreement of spinor lines then transfers this algebraic projector equation to the charged background without differentiating a fictitious family of pure embeddings.
The smoothness argument at the bolt completes the result after the exterior pointwise comparison.
\\

\noindent
The nonzero scalar relating two spinor lines is harmless specifically because the kappa condition is a pointwise homogeneous linear equation.
Both comparison spinors already solve their respective Killing equations, so this step does not assume that multiplication by an arbitrary position-dependent scalar preserves a differential Killing equation.
It also makes no statement about scalar factors in a cap path integral, whose logarithms can change the replica exponent as in Eq.~(\ref{lor7:capamplitude}).
\\

\noindent
The averaged bound excludes exponentially growing finite-energy normal modes at fixed residue.
On the reduced linearized phase space, we let $q$ be the second variation of $E+\mathcal J$ at the winding brane, where $\mathcal J=\sum_{i=2}^{3}(1-u_i)J_i-P_\tau$.
The winding brane is fixed by these Cartan actions modulo worldvolume reparametrization, and $q$ is nonnegative and conserved by the linearized $E$ flow.
The compact spatial and internal circle actions commute with this flow, so a normal mode $\exp\big(\lambda t_{\rm L}\big)U$ can be resolved into its weight spaces.
In a nonzero such component, the linearized $\mathcal J$ flow acts as $\mathrm{i} a$ with $a$ real.
For $\operatorname{Re}\lambda\ne0$, conservation of the Hermitian extension of $q$ gives $q(U,U)=0$.
Positivity implies $q(U,V)=0$ for every test datum $V$, so the linearized Hamiltonian vector field of $E+\mathcal J$ annihilates $U$.
Its value is also $(\lambda+\mathrm{i} a)U$, which is impossible.
This argument uses physical modes in the charge form domain and permits zero-frequency degeneracies.
\\

\noindent
The linearized phase space in this argument is reduced by both the worldvolume diffeomorphism constraints and the gauge constraint.
Its symplectic form is therefore nondegenerate on physical perturbations, and the renormalized charges must be differentiable on their common Hamiltonian domain.
For a candidate mode $U$, conservation gives
\begin{equation}
q\big(\exp(\lambda t_{\rm L})U,\exp(\lambda t_{\rm L})U\big)
=\exp(2\operatorname{Re}\lambda\,t_{\rm L})q(U,U)=q(U,U),
\end{equation}
where complex conjugation in the first argument accounts for the real exponent $2\operatorname{Re}\lambda$.
If $\operatorname{Re}\lambda\ne0$, the exponential changes with time, so conservation forces $q(U,U)=0$.
The Cauchy--Schwarz inequality for the nonnegative form then gives $|q(U,V)|^2\le q(U,U)q(V,V)=0$ for every physical test vector $V$.
On the reduced phase space, the symplectic form is nondegenerate, so a generator that pairs to zero with every $V$ gives zero motion of $U$, contradicting the proposed growing or decaying mode.
This excludes such eigenmodes in the stated charge domain and allows zero modes, since the proof supplies neither a positive lower bound proportional to the full perturbation norm nor control of nonlinear time evolution.

\section{Microscopic Gauge Theory, Charge Splitting, and Localization}\label{app:chargesources}

\noindent
The coupled gauge theory lets us trace the response to a change in the radius of fields connecting different color blocks.
With one applied charge and fixed angular cap width, each of the $N-1$ color pairs crossing the simple defect's split contributes two units to the logarithmic entropy coefficient.
At three copies, the resulting $2(N-1)$ supports the straight-brane value $2N$ at leading order, while using the lowest real action would give $3N/2$.
Transferring this comparison to a spatial replica whose caps shrink with the cutoff also requires the dependence on cap width.

\subsection{Microscopic Actions, Charge Measurements, and Replica Bounds}\label{compact:microscopic-data}

\noindent
The microscopic action specifies how the surface fields exchange charge with the surrounding gauge theory.
Transferring a whole unit of flux between the two applied rotations can leave the rotation around a cap unchanged. Yet, an integrated current measurement distinguishes the preparations.
At zero scalar residue and integer replica number $n\geq3$, finite deformations lower the straight brane's real action for every charge split. At the same time, the entropy still depends on which states the caps prepare.

\subsubsection{Ambient Gauge Fields and Surface Matter}

\noindent
Charge can flow between the surface and its surroundings, so both sets of fields enter the measurement.
The surrounding four-dimensional $\mathcal N=4$ super Yang--Mills theory has gauge group SU($N$), sixteen real Poincaré supercharges and dimensionless coupling $g_{\rm YM}$.
Its gauge connection, six real scalars, and four Weyl fermions transform in the adjoint representation, by conjugation of their color matrices.
Their interactions follow by suppressing dependence on six coordinates of ten-dimensional supersymmetric Yang--Mills theory~\cite{Pestun:2007rz}.
We use anti-Hermitian connections $\mathcal A_M$ and the color pairing $(U,V)=-\operatorname{tr}_{\mathbf N}(UV)$.
The derivative $\mathcal D_M U=\partial_M U+[\mathcal A_M,U]$ accounts for changes in the local color basis.
The curvature $\mathcal F_{MN}=\partial_M\mathcal A_N-\partial_N\mathcal A_M+[\mathcal A_M,\mathcal A_N]$ measures the difference between the two orders of differentiation, $[\mathcal D_M,\mathcal D_N]U=[\mathcal F_{MN},U]$.
The ten directions $M,N$ split into spacetime directions $\mu,\nu=1,\ldots,4$ and internal directions $I,J=1,\ldots,6$.
Since $\partial_I=0$, the six internal connection components act in four dimensions as scalars $Y_I=\mathcal A_I$.
We sum repeated spacetime and internal indices over these ranges and trace over the $N$ color indices.
On the round four-sphere, the analytically continued action is
\begin{align}
S_4^{\rm round}
&=\frac1{g_{\rm YM}^2}\int_{S_R^4}\dd^4x\sqrt g\,
\left[\frac12(\mathcal F_{MN},\mathcal F^{MN})
-(\Psi,\Gamma^M\mathcal D_M\Psi)
+\frac{\mathcal R}{6}(Y_I,Y^I)\right]
-\mathrm{i}\theta_{\rm YM}\mathcal I,\nonumber\\
\mathcal I&=-\frac1{8\pi^2}\int_{S_R^4}
\operatorname{tr}_{\mathbf N}(\mathcal F\wedge\mathcal F).
\label{bdy8:ambient-action}
\end{align}
Here $S_R^4$ is the round four-sphere of radius $R$, and $\Psi$ is the analytically continued ten-dimensional chiral fermion, whose Lorentzian form has sixteen real components.
Its suppressed chiral spinor indices run from $1$ to $16$ and are contracted with the charge-conjugation pairing.
The matrices $\Gamma^M$ obey the Clifford algebra, and $\Gamma^{MN}=\tfrac12[\Gamma^M,\Gamma^N]$ generates spin rotations.
The integer $\mathcal I$ is the instanton number in this orientation convention, so $\theta_{\rm YM}$ weights its sector by $\exp(\mathrm{i}\theta_{\rm YM}\mathcal I)$.
With $\mathcal A_\mu=-\mathrm{i}A_\mu$, $Y_I=\mathrm{i}X_I$, and Hermitian physical fields $A_\mu,X_I$, the bosonic terms in Eq.~(\ref{bdy8:ambient-action}) become $\operatorname{tr}_{\mathbf N}[\tfrac12F_{\mu\nu}F^{\mu\nu}+\sum_{I=1}^{6} D_\mu X_I D^\mu X_I-\sum_{1\le I<J\le6}[X_I,X_J]^2+\mathcal R\sum_{I=1}^{6} X_I^2/6]$.
The commutator potential is nonnegative because $[X_I,X_J]$ is anti-Hermitian, and the reduced fermion derivative supplies the scalar--fermion interactions.
\\

\noindent
The round-sphere transformations can be written in the same reduced notation as
\begin{align}
\delta_\varepsilon\mathcal A_M&=\varepsilon\Gamma_M\Psi,\nonumber\\
\delta_\varepsilon\Psi
&=\frac12\mathcal F_{MN}\Gamma^{MN}\varepsilon
+\frac12Y_I\Gamma^{\mu I}\nabla_\mu\varepsilon,\nonumber\\
\nabla_\mu\varepsilon&=\Gamma_\mu\widetilde\varepsilon,
\qquad
\nabla_\mu\widetilde\varepsilon
=-\frac1{4R^2}\Gamma_\mu\varepsilon.
\label{bdy8:ambient-susy}
\end{align}
Here $\varepsilon$ generates supersymmetry and $\widetilde\varepsilon$ gives its conformal part.
The last two equations specify how this conformal Killing spinor varies over a sphere of radius $R$.
In the flat Poincaré limit, $\widetilde\varepsilon=0$ and $\varepsilon$ is constant.
Composing transformations on a fermion gives the prescribed symmetry algebra once its field equation holds.
Localization needs the same algebra for fields away from a solution, which is why it introduces auxiliary fields.
In Euclidean signature, we choose a scalar integration contour and continue the spinor without imposing a ten-dimensional Majorana reality condition.
Appendix~\ref{bdy8:rigid} gives the additional background multiplets for a smooth replica.
\\

\noindent
At short distances, the defect is described by a two-dimensional $(4,4)$ gauged linear sigma model~\cite{Huang:2026gqx,Constable:2002xt}.
The word \emph{linear} refers to its elementary fields before gauge-equivalent configurations are identified.
We arrange these fields in a chain, with groups at the nodes and matter fields connecting neighboring nodes.
We choose positive integer block sizes $N_I$, with $I=1,\ldots,\nu$, $1\le\nu\le N$, and $\sum_{I=1}^{\nu}N_I=N$.
We set $E_i=\mathbb C^{p_i}$, $p_i=\sum_{I=1}^iN_I$ for $i=1,\ldots,\nu$, and $p_\nu=N$.
The gauge group $H$ is the product of the groups U($p_i$), with $i=1,\ldots,\nu-1$, and the terminal flavor group is SU($N$).
For $\nu=1$, the gauge-group product is the trivial group, and there are no gauge nodes.
In $(2,2)$ superspace, each gauge node contains a vector superfield $V_i$ and an adjoint chiral superfield $X_i^{\rm q}$, while each link contains a pair of chiral superfields $Q_i:E_{i+1}\to E_i$ and $\widetilde Q_i:E_i\to E_{i+1}$.
The node and link labels in these multiplets are $i=1,\ldots,\nu-1$, whereas $i=\nu$ denotes the terminal flavor space.
The superscript on $X_i^{\rm q}$ distinguishes this quiver field from the ambient real scalars, and the two link fields are in conjugate representations of both endpoint groups.
A trace over $E_i$ sums its matrix index from $1$ to $p_i$; $Q_i$ is a $p_i\times p_{i+1}$ matrix and $\widetilde Q_i$ is a $p_{i+1}\times p_i$ matrix.
A chiral superfield obeys $\bar D_\pm Q_i=0$.
At the same time, the vector field strength $\Sigma_i$ is covariantly twisted chiral, obeying $\bar D_+\Sigma_i=D_-\Sigma_i=0$ in the gauge-covariant representation.
In a chiral gauge frame, the field strength is $\Sigma_i=(2\sqrt2)^{-1}\bar D_+[\exp(-2V_i)D_-\exp(2V_i)]$, and its conjugate is expressed in the same covariant frame in the kinetic term.
These constraints package a scalar, its fermionic partners and auxiliary components into each superfield.
\\

\noindent
The action below specifies the interactions of whole supersymmetry multiplets at once.
In addition to the ordinary coordinates on $\Sigma_{\rm flat}=\mathbb R^{1,1}$ before Wick rotation, it uses four anticommuting coordinates $\theta^\pm,\bar\theta^\pm$.
Integration over an anticommuting coordinate extracts its coefficient, as in $\int\dd\theta\,(a+\theta b)=b$ for ordinary coefficients $a,b$.
The measure $\dd^4\theta$ extracts the coefficient of all four coordinates in the specified measure order, while the chiral and twisted-chiral terms each use the indicated pair.
These coefficient operations are called Berezin integrals.
The gauge couplings $e_i$ have mass dimension one, while the Fayet--Iliopoulos parameters and the theta angles are dimensionless in the following normalization.
\begin{align}
S_\Sigma^{\rm flat}
&=\int_{\Sigma_{\rm flat}}\dd^2x\,\dd^4\theta\,
(\mathcal K_{\rm vec}+\mathcal K_{\rm hyp})\nonumber\\
&\quad+\left[\int_{\Sigma_{\rm flat}}\dd^2x\,\dd\theta^+\dd\theta^-\,\mathcal W
+\int_{\Sigma_{\rm flat}}\dd^2x\,\dd\theta^+\dd\bar\theta^-\,
\widetilde{\mathcal W}+\text{h.c.}\right],\nonumber\\
\mathcal K_{\rm vec}
&=\sum_{i=1}^{\nu-1}\frac1{e_i^2}
\operatorname{Tr}_{E_i}(\overline X_i^{\rm q}X_i^{\rm q}
-\overline\Sigma_i\Sigma_i),\nonumber\\
\mathcal K_{\rm hyp}
&=\sum_{i=1}^{\nu-1}\left\{
\operatorname{Tr}_{E_{i+1}}
[Q_i^\dagger\exp(2V_i)Q_i\exp(-2V_{i+1})]
+\operatorname{Tr}_{E_i}
[\widetilde Q_i^\dagger\exp(2V_{i+1})
\widetilde Q_i\exp(-2V_i)]\right\}.
\label{bdy8:glsm-action}
\end{align}
The bars in the adjoint kinetic term denote gauge-covariant conjugates in a common frame; for example, $\operatorname{Tr}(\overline X X)=\operatorname{Tr}[X^\dagger\exp(2V)X\exp(-2V)]$.
The notation h.c. means the Hermitian-conjugate superspace integral before Euclidean continuation.
The superpotential is a holomorphic interaction integrated over chiral superspace, and its twisted counterpart supplies the real FI parameter and topological theta coupling.
In these conventions, they are
\begin{align}
\mathcal W
&=\sqrt2\sum_{i=1}^{\nu-1}
\operatorname{Tr}_{E_{i+1}}
[\widetilde Q_iX_i^{\rm q}Q_i
-X_{i+1}^{\rm q}\widetilde Q_iQ_i]
-\sqrt2\sum_{i=1}^{\nu-1}\zeta_{\mathbb C,i}
\operatorname{Tr}_{E_i}X_i^{\rm q},\nonumber\\
\widetilde{\mathcal W}
&=-\sqrt2\sum_{i=1}^{\nu-1}t_i^{\rm FI}\operatorname{Tr}_{E_i}\Sigma_i.
\label{bdy8:glsm-superpotential}
\end{align}
The complex FI parameter $\zeta_{\mathbb C,i}$ and the real FI parameter $\zeta_{\mathbb R,i}$ form the three real components $(2\operatorname{Re}\zeta_{\mathbb C,i},2\operatorname{Im}\zeta_{\mathbb C,i},\zeta_{\mathbb R,i})$.
The real and imaginary parts of $t_i^{\rm FI}$ are normalized by requiring its component action to contain $-\zeta_{\mathbb R,i}\operatorname{Tr}D_i+\theta_i^{\rm 2d}\operatorname{Tr}F_{01,i}/(2\pi)$, where $D_i$ is the real vector auxiliary field.
This requirement defines the conversion between the superspace coupling and the real FI/theta parameters.
It avoids identifying either with the replica-splitting parameters $s_i$ or the rotation weights $t_i$.
The component convention is written in Lorentzian signature before Wick rotation.
The Euclidean continuation weights the integer flux sector $k_i=(2\pi)^{-1}\int_{\Sigma_{\rm E}}\operatorname{Tr}_{E_i}F_i$ by $\exp(\mathrm{i}\theta_i^{\rm 2d}k_i)$, where $\Sigma_{\rm E}$ is the Euclidean defect surface and $i=1,\ldots,\nu-1$.
\\

\noindent
The four manifest supersymmetries act on any superfield $\mathscr U$ by $\delta\mathscr U=\sum_{s\in\{+,-\}}(\epsilon^s Q_s+\bar\epsilon^s\bar Q_s)\mathscr U$, where $s$ is a chirality label taking the two displayed signs.
In flat coordinates $x^\pm$, our differential operators are $Q_\pm=\partial_{\theta^\pm}+\mathrm{i}\bar\theta^\pm\partial_\pm$ and $\bar Q_\pm=-\partial_{\bar\theta^\pm}-\mathrm{i}\theta^\pm\partial_\pm$, so $\{Q_\pm,\bar Q_\pm\}=-2\mathrm{i}\partial_\pm$ and mixed anticommutators vanish.
The covariant derivatives $D_\pm,\bar D_\pm$ have the opposite signs in their translation terms and anticommute with these generators.
The vector-plus-adjoint and paired-link interactions are the reduction of a four-dimensional $\mathcal N=2$ quiver, which supplies the additional four real supersymmetries and yields $(4,4)$ supersymmetry in the massless flat model.
The same construction coupled through the terminal flavor group preserves the eight Poincaré supercharges of the planar half-BPS GW surface.
In contrast, a curved replica retains only the supercharges compatible with all of its background sources.
\\

\noindent
The Higgs branch consists of vacua in which the matter scalars can take nonzero values and the vector-multiplet scalars are set to zero.
We use $Q_i,\widetilde Q_i$ also for the scalar components of the link fields.
The auxiliary fields in $X_i^{\rm q}$ and $V_i$ have algebraic equations of motion, so we can eliminate them without solving a differential equation.
This leaves a potential built from the following complex and real combinations of the link fields, called moment maps.
\begin{align}
\mu_{\mathbb C,i}
&=Q_i\widetilde Q_i-\widetilde Q_{i-1}Q_{i-1},\nonumber\\
\mu_{\mathbb R,i}
&=Q_iQ_i^\dagger-\widetilde Q_i^\dagger\widetilde Q_i
-Q_{i-1}^\dagger Q_{i-1}
+\widetilde Q_{i-1}\widetilde Q_{i-1}^\dagger,\nonumber\\
V_H&=\sum_{i=1}^{\nu-1}\frac{e_i^2}{2}\operatorname{Tr}_{E_i}
\left[(\mu_{\mathbb R,i}-\zeta_{\mathbb R,i}\mathbf1)^2
+4(\mu_{\mathbb C,i}-\zeta_{\mathbb C,i}\mathbf1)
(\mu_{\mathbb C,i}-\zeta_{\mathbb C,i}\mathbf1)^\dagger\right].
\label{bdy8:glsm-momentmaps}
\end{align}
At the first node there is no incoming link, so terms labeled $0$ vanish.
On the physical scalar contour, every square is nonnegative, and the potential vanishes when each moment map takes its prescribed Fayet--Iliopoulos value.
Solutions related by a gauge transformation in $H$ count as the same vacuum.
For zero complex parameters and real parameters in a regular geometric chamber, the vacua form the cotangent bundle of a partial flag space.
A flag is a nested sequence of subspaces of $\mathbb C^N$ of dimensions $p_1<\cdots<p_{\nu-1}<N$.
For each gauge generator, one real and one complex constraint remove three real coordinates, and a gauge rotation removes the fourth, giving Eq.~(\ref{bdy3:quiver-count}).
At singular parameter values, the vacuum space can be singular, and nonzero complex parameters can change its complex geometry.
\\

\noindent
The relative coefficient of the two moment-map squares follows from eliminating the nonpropagating auxiliary fields.
We write $\Delta_{\mathbb R,i}=\mu_{\mathbb R,i}-\zeta_{\mathbb R,i}\mathbf1$, $\Delta_{\mathbb C,i}=\mu_{\mathbb C,i}-\zeta_{\mathbb C,i}\mathbf1$, and $F_{X,i}$ for the complex auxiliary component of $X_i^{\rm q}$, and denote the $i$th summand of $V_H$ by $V_{H,i}$.
In Lorentzian signature, the relevant auxiliary Lagrangian and its stationary values are
\begin{align}
\mathcal L_{{\rm aux},i}
&=\operatorname{Tr}_{E_i}\left[
\frac{D_i^2}{2e_i^2}+D_i\Delta_{\mathbb R,i}
+\frac{F_{X,i}^\dagger F_{X,i}}{e_i^2}
+\sqrt2\bigl(F_{X,i}\Delta_{\mathbb C,i}+\text{h.c.}\bigr)\right],\nonumber\\
D_i&=-e_i^2\Delta_{\mathbb R,i},\qquad
F_{X,i}=-\sqrt2e_i^2\Delta_{\mathbb C,i}^\dagger,\qquad
\mathcal L_{{\rm aux},i}\big|_{\rm stationary}=-V_{H,i}.
\label{bdy12:auxiliary-elimination}
\end{align}
The first square therefore contributes $e_i^2\operatorname{Tr}\Delta_{\mathbb R,i}^2/2$ to the potential, whereas the complex auxiliary field contributes $2e_i^2\operatorname{Tr}(\Delta_{\mathbb C,i}\Delta_{\mathbb C,i}^\dagger)$, reproducing Eq.~(\ref{bdy8:glsm-momentmaps}).
The auxiliary fields of the link multiplets add terms involving the vector-multiplet scalars, which vanish on this Higgs branch with the isolated massless terminal flavor background.
Nonzero ambient scalar restrictions in the coupled theory retain those extra terms, so the isolated quotient does not classify every coupled saddle.
\\

\noindent
The distinction between an isolated surface and an interacting one can be seen in the last gauge node.
In the isolated massless flavor background, the terminal superfields are fixed at $V_\nu=X_\nu^{\rm q}=0$.
In the coupled theory, the four-dimensional fields determine their values at the surface and fluctuate in the same path integral, with action $S_4$.
The surface current and auxiliary fields therefore couple to those fluctuations, as Eq.~(\ref{bdy6:conditional-expectation}) makes explicit.
The lower-energy sigma-model description holds below the two-dimensional gauge scales in the chosen regular chamber and retains the coupling to the surroundings.
The flat-space action gives the fields and interactions. At the same time, the replica observable also requires curved-space sources, normalized states at the caps, and a matched regulator.
The compact free torus in Sec.~\ref{junction:workedexample} is an independently specified example.

\subsubsection{Replica Normalization and Finite Differences}

\noindent
The sign of the replica subtraction follows from comparing two ordinary measurements on the same ball, one with a defect and one without.
For the corresponding normalized density matrices $\rho_D$ and $\rho_0$, the difference $\ln\operatorname{Tr}\rho_D^n-\ln\operatorname{Tr}\rho_0^n=W_n-nW_1$ contains a one-sheet subtraction for each copy.
An action enters a partition function with a minus sign, so $W_n=\ln\langle D\rangle_n=-I_n$.
We keep this subtraction for the supersymmetric observable, whose complex sources can prevent an interpretation in terms of probabilities.
At zero scalar residue, the logarithmic coefficients of the winding solution are $w_n^{\rm wind}=2NnB$ and $w_1=2N$.
At a fixed finite residue $\kappa$, Eq.~(\ref{geom:residue-replica-cancellation}) shifts both $w_n$ and $nw_1$ by $-2Nn\kappa^2$, and their difference gives
\begin{align}
C_n^{\rm wind}&=\frac{nw_1-w_n^{\rm wind}}{n-1}
=\frac{2Nn(1-B)}{n-1},\nonumber\\
B&=1-(1-1/n)+(1-1/n)^2s_2s_3,\nonumber\\
\frac{n(1-B)}{n-1}&=1-\frac{n-1}{n}s_2s_3.
\end{align}
The residue affects both the joined and the independent copies. However, its contribution to the joined geometry is exactly $n$ times its one-copy contribution.
Any term satisfying $I_n^{\rm fin}=nI_1^{\rm fin}$ cancels at finite cutoff, before taking any ultraviolet limit.
This cancellation is algebraic and requires no additional expansion in $1/N$ once the classical probe action has been specified.
\\

\noindent
For a fixed-Cartan preparation, the change in $p$ in Eq.~(\ref{split:discrete}) compares different ways of extending flux across a smooth cap despite the same rotation around its rim.
An exterior compact-charge trace identifies the two unscreened fluxes $a_L=1/4,3/4$ by periodicity and flavor reflection.
The anomaly prescription predicts a difference $-k_R/6$ in their logarithmic partition coefficients (\ref{ind13:mirror}).
\\

\noindent
The second differences in Eq.~(\ref{split:discrete}) follow from one quadratic polynomial in the screened label.
For $n\in\mathbb Z_{\ge3}$ and $p\in\{1,\ldots,n-2\}$, we define $\mathcal P_n(p)=p(n-1-p)$, so that $s_2s_3=\mathcal P_n(p)/(n-1)^2$.
The three labels $p-1,p,p+1$ all belong to the screened set, and direct expansion gives
\begin{align}
\delta_p^2\mathcal P_n
&=(p+1)(n-2-p)-2p(n-1-p)+(p-1)(n-p)\nonumber\\*
&=-2.
\label{rep17:screened-second-difference}
\end{align}
In the straight coefficient $2N[1-\mathcal P_n(p)/(n(n-1))]$, the constant drops out and the factor $-2$ from the polynomial gives a positive second difference $4N/[n(n-1)]$.
The anomaly prescription has the same dependence on $p$ with $2N$ replaced by $k_R$.
The real infimum takes the same value $Nn/(n-1)$ at each screened point, so its second difference vanishes.
Eq.~(\ref{split:discrete}) collects these three responses as the cap flux varies at fixed exterior holonomy.

\subsubsection{Operator Check in Decoupled Two-Dimensional Theory}\label{std:sub2793}

\noindent
We can isolate the contribution of the surface fields by switching off their four-dimensional flavor gauging.
The resulting two-dimensional $(4,4)$ fixed point of the GW quiver has equal left and right central charges, which govern its stress-tensor fluctuations.
In the GLSM and R-symmetry conventions of Ref.~\cite{Huang:2026gqx}, these are $c=3k_R$, with $k_R=N^2-\sum_{I=1}^{\nu}N_I^2$.
We normalize the commuting Cartan currents so that their supercurrents carry unit charge.
Their zero modes are $2J_L$ and $2J_R$, where $J_L=(R_2-R_3)/2$ and $J_R=(R_2+R_3)/2$.
Thus $s_2R_2+s_3R_3=f_LJ_L+f_RJ_R$, with $f_L=s_2-s_3$ and $f_R=s_2+s_3=1$.
\\

\noindent
In a quiver, a graph records the gauge and matter multiplets.
Gauging its flavor symmetry couples a surface current to the four-dimensional gauge field.
Removing that coupling leaves the surface with its own stress tensor and chiral currents.
Here $(4,4)$ counts four real supercharges moving in each direction, and $c$ is the central charge for either direction separately.
The two commuting rotations $J_L,J_R$ are the Cartan generators of the two R-symmetry factors.
Their integer-normalized charges are $Q_A=2J_A$ with $A\in\{L,R\}$ denoting chirality and summed only when indicated.
The diagonal current adds the contributions from the $n$ copies, so its operator-product coefficient is $nk_R=nc/3$.
\\

\noindent
The anomaly in Eq.~(\ref{bdy3:quiver-count}) can be counted directly from the surface multiplets of Ref.~\cite{Huang:2026gqx}.
Each quaternionic link dimension contributes four real scalar coordinates.
The gauge group $H$ has $\dim H=n_{\rm v}=\sum_{i=1}^{\nu-1}p_i^2$ generators.
For each generator $a=1,\ldots,\dim H$, three real moment-map constraints fix the prescribed levels of $\mu_{A}^{a}$, and identifying gauge-equivalent configurations removes one further real coordinate on the regular Higgs branch.
The resulting space of vacua is the hyper-K\"ahler quotient, of quaternionic dimension $n_{\rm h}-n_{\rm v}$.
The three closed, nondegenerate two-forms $\omega_A$ define the moment maps through $\dd\mu_A^a=\iota_{v_a}\omega_A$, where $v_a$ is the vector field generating the gauge transformation and $\iota_{v_a}$ contracts the two-form with that vector.
Here $A=1,2,3$ labels the hyper-K\"ahler forms, independently of the color-block index $I=1,\ldots,\nu$.
For three colors split into blocks of sizes one and two, the two pairs of colors in different blocks leave two quaternionic dimensions, giving $c=12$ and $k_R=4$ in the isolated theory.
The latter reproduces the simple-defect anomaly in Ref.~\cite{Huang:2026gqx}.
The localized anomaly survives the coupling to the surrounding fields if the symmetry is preserved. At the same time, the isolated-model entropy also requires the scaling dimension of the state at the join.
We determine that dimension from the twist operator and the current algebra.
\\

\noindent
An endpoint of the interval permutes the copies. Hence, a field on one sheet arrives on the next after one circuit, and returns to its original sheet after $n$ circuits.
The neutral twist $T_n$ is the local insertion that implements this permutation without adding charge.
In the coordinate $w=z^{1/n}$ on the cover, one circuit of the cover is $n$ circuits in $z$, and the vacuum stress tensor is zero.
In the $z$ coordinate, the stress tensor acquires a term proportional to the Schwarzian derivative $\{w,z\}=w'''/w'-\tfrac32(w''/w')^2$, which measures this change of coordinates.
For a power $w=z^a$, we have $w''/w'=(a-1)/z$ and $w'''/w'=(a-1)(a-2)/z^2$.
Substitution with $a=1/n$ gives $(1-n^{-2})/(2z^2)$, and summing the equal contribution from each sheet gives
\begin{equation}
\langle T_{\mathrm{diag}}(z)\rangle_{T_n}
=n\frac c{12}\{z^{1/n},z\}
=\frac{c}{24}\left(n-\frac1n\right)\frac1{z^2}.
\label{bdy3:twist-schwarzian}
\end{equation}
Near an insertion of holomorphic weight $h$, the Ward identity predicts a term $h/z^2$ in the mean stress tensor, so the coefficient just obtained gives $h_0=c(n-1/n)/24$.
The other chirality has the same central charge and gives $\bar h_0=h_0$.
Here $z$ measures displacement within the defect plane, whereas the latter four-dimensional one-point function uses $z$ for a displacement transverse to it.
To attach charge to the endpoint, we use a scalar $H$ to represent the diagonal current of each chirality as $\mathrm{i}\sqrt{cn/3}\,\partial H$, normalized by $H(z)H(0)\sim-\ln z$ and the corresponding antiholomorphic relation.
The scalar exponential in the supersymmetric twist of Ref.~\cite{Giveon:2015cgs} then supplies the charged part of the insertion,
\begin{align}
{\cal T}_{n,f}&=T_n\exp\!\left[\mathrm{i}\alpha_n(f_LH_L-f_RH_R)\right],
\nonumber\\
\alpha_n&=\frac{n-1}{2}\sqrt{\frac{c}{3n}} .
\end{align}
The relative sign implements the same oriented holonomy for holomorphic and antiholomorphic probes.
At general $f_L$, the vertex prescribes a background Cartan twist.
Its weights and charge magnitudes are
\begin{align}
h_A&=h_0+\frac{c(n-1)^2}{24n}f_A^2,\nonumber\\
|Q_A|&=\frac{c(n-1)}6 |f_A|,\qquad A=L,R .
\end{align}
The same normalization lets us read both the weight and the charge of $\exp(\mathrm{i}\alpha H)$ from the singular part of a correlation function near the vertex.
One contraction with $\partial H$ supplies $-\mathrm{i}\alpha/z$ times the vertex.
Two such contractions in $T_H=-\tfrac12:(\partial H)^2:$ supply $\alpha^2/(2z^2)$, so this vertex adds weight $\alpha^2/2$ to the neutral twist.
The colons remove the singular contraction of the two derivatives with each other.
The current contains one derivative, so its simple pole has coefficient $\sqrt{nc/3}\,\alpha$, giving the indicated charge for $\alpha=\alpha_nf_A$.
The two endpoints of the interval carry conjugate insertions, whose correlation scales as $R^{-2(h_L+h_R)}$.
Taking the logarithm and dividing by $1-n$ therefore converts their summed weights into the entropy coefficient below.
\begin{align}
C_n^{\rm iso}
&=\frac{2(h_L+h_R)}{n-1}\nonumber\\
&=\frac{c(n+1)}{6n}
+\frac{c(n-1)}{12n}(f_L^2+f_R^2)\nonumber\\
&=\frac c3\left[1-\frac{n-1}{n}s_2s_3\right]
=k_R\left[1+s_2s_3(1/n-1)\right],
\label{bdy5:independent-twist}
\end{align}
where $f_L^2+f_R^2=(s_2-s_3)^2+1=2-4s_2s_3$.
For example, at $n=3$ and $s_2=s_3=1/2$, the exterior group element $\exp[2\pi \mathrm{i}(R_2+R_3)]=\exp(4\pi \mathrm{i}J_R)$ is the identity.
The prescribed right-moving insertion has $|Q_R|=k_R$, whereas the undressed cycle twist has zero charge.
\\

\noindent
Eq.~(\ref{bdy5:independent-twist}) follows without assuming the extended equivariant integration prescription.
The multiplet count gives the anomaly and central charge, the covering map fixes the neutral twist, and the current algebra gives the extra weight of the charged insertion.
Replica subtraction then gives the entropy without using the proposed entropy formula or an auxiliary rotation parameter to fix the weights.
In Appendices~\ref{std:sub3636}--\ref{std:sub3668}, the compact torus model realizes this argument with a normalizable vacuum and a specified smooth cap.
Agreement with the anomaly prediction therefore holds for that theory, source, and prepared sector. In contrast, other caps with the same exterior holonomy can prepare different states.
\\

\noindent
The current algebra determines local correlations once a vacuum sector has been specified.
For the noncompact target $T^*(G/L)$, these normalized correlations obey Ward identities, the relations between observables implied by symmetry.
A calculation within that sector still leaves open whether its vacuum wavefunction has a finite norm when integrated over the entire target.
Coupling the surface fields to the four-dimensional gauge fields preserves the global small $(4,4)$ generators, but using the same calculation then requires identifying the operator at the replica intersection and evaluating its correlator in the coupled theory.
\\

\noindent
The target $T^*(G/L)$ is the cotangent bundle of the homogeneous space $G/L$, with $L$ the Levi subgroup of $G$.
The choice of vacuum also matters when the surface fields can explore a noncompact target.
Motion arbitrarily far along that target can give a continuous spectrum or an infinite zero-mode volume, so an identity within the formal vacuum sector alone cannot establish that the full Hilbert space contains a normalizable vacuum.
The calculation determines the weight of the specified charged twist in the isolated current algebra.
Using it for a microscopic preparation additionally requires showing that the chosen smooth cap produces that twist.
\\

\noindent
The noncompact GW sigma model supplies the anomaly coefficient and the formal vacuum-sector calculation of the twist weight.
The compact torus supplies a normalizable vacuum and a smooth cap for which the state can be calculated explicitly.
With the multiplicity chosen so that $k_R=2(N-1)$, its anomaly dependence agrees with that of the simple Levi defect.
The four-dimensional gauging introduces additional source dependence, so the balanced coupled defect still requires its own cap calculation, including the ambient and auxiliary sources.
\\

\noindent
The local coupling in Eq.~(\ref{bdy6:conditional-expectation}) requires the ambient and defect fields to obey a common replica gluing rule.
For integer $n\geq2$, we label sheets by $r=0,\ldots,n-1$ and write $r_+=(r+1)\bmod n$, with the signs $+$ and $-$ denoting the two banks of the cut.
In a common gauge trivialization, with the prescribed spin and R-symmetry identifications understood, the cyclic boundary conditions are
\begin{equation}
\Phi^{[r]}_+=\Phi^{[r_+]}_-,
\qquad
\chi^{[r]}_+=\chi^{[r_+]}_-
\quad\text{on the defect part of the cut}.
\label{bdy14:common-replica-gluing}
\end{equation}
The surface derivative of a charged field $\chi$ includes $\varrho_{\rm fl}(\mathcal A_a|_\Sigma)\chi$, where $a=1,2$ is tangent to the surface and $\varrho_{\rm fl}$ is its flavor representation.
If the field crosses the cut to sheet $p(r)$ and the connection to sheet $q(r)$, the derivative would pair $\chi^{[p(r)]}$ with $\mathcal A_a^{[q(r)]}$.
Different sheets can carry different connections, so this derivative is on sheet $p(r)$ only when the two sheet assignments agree up to the common bundle identifications.
Both fields therefore share the geometry in Eq.~(\ref{bdy6:conditional-expectation}), including when a separate spectator factor cancels from the normalized ratio.
\\

\noindent
The change in the normalized partition function under a small change of source measures what the defect contributes to the response of the whole system.
We label the source by $\mathfrak S(\xi)$ and keep the regulated integration variables and domain fixed as $\xi$ varies, including any variation of the measure in the regulated action.
For each nonzero partition function, differentiating its logarithm brings down the negative derivative of its action inside the normalized average.
The difference of these two averages for the ratio in Eq.~(\ref{bdy6:conditional-expectation}) gives
\begin{align}
\partial_\xi\ln\frac{Z_D}{Z_0}
&=\frac{\langle\partial_\xi\mathcal Z_\Sigma\rangle_{0,\mathfrak S}}
{\langle\mathcal Z_\Sigma\rangle_{0,\mathfrak S}}
-\langle\partial_\xi S_4\rangle_{D,\mathfrak S}
+\langle\partial_\xi S_4\rangle_{0,\mathfrak S}\nonumber\\
&=-\langle\partial_\xi S_\Sigma\rangle_{D,\mathfrak S}
-\left(\langle\partial_\xi S_4\rangle_{D,\mathfrak S}
-\langle\partial_\xi S_4\rangle_{0,\mathfrak S}\right).
\label{bdy6:coupled-source-variation}
\end{align}
The average marked $D$ includes both sets of fields.
For an observable $\mathcal O$ of the ambient fields $\Phi$ alone, it equals $\langle\mathcal Z_\Sigma\mathcal O\rangle_{0,\mathfrak S}/\langle\mathcal Z_\Sigma\rangle_{0,\mathfrak S}$.
The surface factor thus changes how often each ambient configuration contributes.
Varying a supersymmetric source can change the metric, scalar, and auxiliary fields together with the gauge source.
A second variation measures their correlations and also the response to two variations at the same point, the contact terms in Appendix~\ref{std:sub3801}.
\\

\noindent
{The second source derivative separates the effect of ambient reweighting from a mixed ambient--defect correlator.
At fixed regulators, we write $A=\partial_\xi S_4$ and $B=\partial_\xi S_\Sigma$, use primes for one more $\xi$ derivative, and define the connected product $\langle UV\rangle_{X,c}=\langle UV\rangle_X-\langle U\rangle_X\langle V\rangle_X$ for $X\in\{D,0\}$.
We suppress $\mathfrak S(\xi)$ in the brackets and use $\Delta\langle U\rangle=\langle U\rangle_D-\langle U\rangle_0$ for ambient insertions, with the same subtraction for connected products.
Differentiating a normalized expectation gives $\partial_\xi\langle U\rangle_X=\langle\partial_\xi U\rangle_X-\langle U\,\partial_\xi S_X\rangle_{X,c}$, where $S_D=S_4+S_\Sigma$ and $S_0=S_4$.
Applying this identity to Eq.~(\ref{bdy6:coupled-source-variation}) gives
\[
\partial_\xi^2\ln\frac{Z_D}{Z_0}
=\Delta\langle A^2\rangle_c-\Delta\langle A'\rangle
+2\langle AB\rangle_{D,c}
+\langle B^2\rangle_{D,c}-\langle B'\rangle_D .
\]
The first two terms measure how inserting the defect changes the ambient response, even when both derivatives act only on ambient sources.
The factor of two in the mixed term comes from expanding the connected square of $A+B$, and its value measures whether the ambient and surface insertions fluctuate together.
When $S_\Sigma$ is independent of the ambient fields, and the measures factorize, both ambient differences vanish and $\langle AB\rangle_D=\langle A\rangle_D\langle B\rangle_D$, leaving just the response of the isolated surface.
For a complex Euclidean action, the real response is obtained by taking the real part of the displayed sum, whose connected products use ordinary multiplication.}
\\

\noindent
Even with the bulk and surface coupled, a protected sector could account for the measured response.
Such a sector must contain the required currents and stress tensor, evolve correctly as the sources vary, and reproduce the normalized pairing between the ends in Appendix~\ref{junction:sufficientconditions}.
An endpoint state known only up to a factor can acquire a logarithm from that factor, as Eq.~(\ref{junction:identitylogshift}) shows.
Whether the balanced interacting GW defect admits this reduction remains open.
Ref.~\cite{Huang:2026gqx} distinguished coupled and autonomous defects and left the field-theory derivation of the extended prescription open.
Failure of full factorization alone cannot decide its entropy formula or the complementary checks.
\\

\noindent
Even when the surface exchanges charge with the four-dimensional fields, symmetry fixes the excess charge flowing through a small surface surrounding a cap.
This restriction is a Ward identity for the coupled current.
For each $A\in\{L,R\}$ separately, we let $A_A$ couple to $2J_A$ and set $x_A=\dd A_A/(2\pi)$.
The doublet has Chern roots $\pm x_A$, the formal curvature eigenvalues that determine its characteristic classes.
Its total Chern class is $(1+x_A)(1-x_A)=1-x_A^2$, so its degree-four component, the second Chern class, is $c_2(A)=-x_A^2$.
Products of these differential forms denote wedge products.
The GLSM anomaly calculation of Ref.~\cite{Huang:2026gqx} gives $I_4=\tfrac{k_R}{2}(x_L^2-x_R^2)$; its gravitational term cancels.
We take one oriented smooth cap disk $D=\Sigma\cap B^4$ in the tangent plane of the GW surface, orthogonal to the replica locus.
We use a trivial normal frame, no normal-bundle twist, and an R connection regular at the center with unwrapped flux $\int_D x_A=(n-1)f_A/2$.
We subtract the ambient current on the same background.
For the covariant Cartan currents with the diagonal Bardeen--Zumino improvement and no extra charged insertion, descent gives, in real charge units,
\begin{equation}
\int_{\partial B^4}\!*\delta j^{\rm cov}_A
=\sigma_A k_R\int_Dx_A,\qquad (\sigma_L,\sigma_R)=(+1,-1).
\end{equation}
The relative signs in this formula use the orientation of one cap.
Reversing it changes the signs of the measured fluxes.
The normalization also fixes which current is being measured, since in the diagonal convention used here the covariant current has twice the flux of the consistent current obtained by differentiating the generating functional.
\\

\noindent
The closed four-form $I_4$ determines how the two-dimensional generating functional varies under a background gauge transformation, a construction called anomaly descent.
The source derivative of this functional defines the consistent current.
A local source term, the Bardeen--Zumino term, converts it to a current that transforms covariantly.
For an abelian factor, $I_4=\sigma_A k_R F_A\wedge F_A/(8\pi^2)$ gives divergence coefficients $\sigma_Ak_R/(4\pi)$ for the consistent current and $\sigma_Ak_R/(2\pi)$ for the covariant current in real charge units.
The latter therefore gives flux $\sigma_Ak_R\int_DF_A/(2\pi)$ on the oriented cap.
Reversing orientation changes the sign, and the choice of current fixes the factor of two.
A conformal weight also depends on the state.
\\

\noindent
The distinction between the two currents is an explicit local source term in the regular Cartan trivialization on the cap.
With the ambient contribution subtracted and the preceding real-charge convention, the Bardeen--Zumino improvement can be written
\begin{align}
*\delta j_A^{\rm cov}
&=*\delta j_A^{\rm cons}
+\sigma_A\frac{k_R}{4\pi}\,\delta_\Sigma\wedge A_A,\nonumber\\
\int_{\partial B^4}\!\left(*\delta j_A^{\rm cov}-*\delta j_A^{\rm cons}\right)
&=\frac{\sigma_A k_R}{2}\int_D\frac{F_A}{2\pi}.
\label{bdy7:bz-surface-term}
\end{align}
The two-form $\delta_\Sigma$ restricts a four-dimensional integral to the part of the defect inside the integration region.
The boundary integral containing $A_A$ thus reduces to a line integral around the cap, and Stokes' theorem turns it into the integral of $F_A$ across the disk.
Taking the exterior derivative of the improvement adds $\sigma_Ak_R\delta_\Sigma\wedge F_A/(4\pi)$, accounting for the second half of the covariant flux.
A source derivative measures the consistent current, so using the covariant one requires subtracting this improvement and varying it as well in a second derivative.
Identifying either current with the charge in a thermal trace requires matching the source, normalization, and boundary contribution in those two calculations.
\\

\noindent
The coupled Ward identity can be written as a four-dimensional distribution supported on the defect.
We denote by $\delta_\Sigma$ its Poincare-dual two-form, defined by $\int_{B^4}\delta_\Sigma\wedge\omega=\int_{B^4\cap\Sigma}\omega$ for every smooth two-form $\omega$ with suitable support.
With the ambient contribution subtracted, the covariant anomaly equation is
\begin{equation}
\dd(*\delta j_A^{\rm cov})
=\sigma_A\frac{k_R}{2\pi}\delta_\Sigma\wedge F_A,
\qquad F_A=\dd A_A.
\label{bdy3:localized-ward}
\end{equation}
Integration over $B^4$ converts this local equation into a boundary flux by Stokes' theorem.
The argument still works when the surface exchanges fields with its surroundings because it uses the coupled current on the full four-dimensional region.
To turn that flux into the power of distance in a state amplitude requires the additional identifications between currents, charges, and scaling weights made in the isolated theory.

\subsubsection{Charge Splitting at Identical Exterior Holonomy}\label{std:sub2860}

\noindent
The final rotation around a circle can be the same even when the fields take different paths through the joining disk.
The coupled anomaly prediction of Ref.~\cite{Huang:2026gqx} is $C_n^{\rm anom}=k_R[1+s_2s_3(1/n-1)]$ in our length convention $V_1=2\ln(R/\epsilon)+O(1)$.
For $n>1$, we compare two allowed source splittings related by the integer shift
\begin{equation}
s'_2=s_2+\frac{j}{n-1},\qquad s'_3=s_3-\frac{j}{n-1},
\qquad j\in\mathbb Z .
\end{equation}
The change in the thermal insertion is $\exp[2\pi \mathrm{i} j(R_2-R_3)]=\exp(4\pi \mathrm{i} j J_L)=1$, including on spinors.
In the smooth Cartan backgrounds just specified, the left cap flux changes by $j$, and the right cap flux is unchanged.
The integrated covariant Ward identity therefore gives a signed difference of $k_Rj$ in the left flux for our orientation.
Substituting into the prescribed coefficient gives
\begin{equation}
\frac{C_n^{\rm anom}(s'_2,s'_3)-C_n^{\rm anom}(s_2,s_3)}
{k_R}=\frac{j(s_2-s_3)}{n}+\frac{j^2}{n(n-1)} .
\label{new:flow}
\end{equation}
The same difference follows from the left vertex weight in the decoupled calculation, since $f'_L=f_L+2j/(n-1)$ while $f'_R=f_R=1$.
At $n=3$, moving from $(1/2,1/2)$ to $(1,0)$ gives $j=1$ and changes $C_3^{\rm anom}$ from $5k_R/6$ to $k_R$.
If the split enters a trace only through the exterior rotation, two identical group elements give identical traces at fixed Hamiltonian and operator domain, even with a common fermion grading.
The differing entropy coefficients predicted by the anomaly at those two splits must therefore probe additional information about the preparation.
\\

\noindent
A holonomy measures the net rotation of a charged field transported once around the edge of a disk.
For a unit charge and an abelian connection, a flux $a$ through the disk gives the phase $\exp(2\pi\mathrm{i}a)$, which is unchanged when $a$ increases by one.
The integrated flux $\int_D F/(2\pi)$ retains both the whole and fractional parts of the rotation through the oriented disk $D$, so it can distinguish smooth interiors with the same boundary phase.
The following subtraction shows how that information enters the predicted entropy as the split between the two sources varies.
\begin{align}
s'_2s'_3-s_2s_3
&=\frac{j(s_3-s_2)}{n-1}-\frac{j^2}{(n-1)^2},\nonumber\\
\frac{\Delta C_n^{\rm anom}}{k_R}
&=-\frac{n-1}{n}(s'_2s'_3-s_2s_3)
=\frac{j(s_2-s_3)}{n}+\frac{j^2}{n(n-1)}.
\label{bdy14:lift-subtraction}
\end{align}
Here $\Delta C_n^{\rm anom}=C_n^{\rm anom}(s'_2,s'_3)-C_n^{\rm anom}(s_2,s_3)$, so multiplication by $-(n-1)/n$ reproduces Eq.~(\ref{new:flow}).
A compact trace depending only on the holonomy loses precisely this integer-lift information.
The smooth-cap covariant charge flux supplies such a distinction already in the coupled theory.
The Ward identity alone does not determine a scaling dimension or a decomposition into bulk saddles.

\subsubsection{Compact Charge Insertion and Finite Flux at Replica Three}\label{std:sub2884}

\noindent
A thermal trace allows us to test exactly how much information the final rotation carries in an interacting theory.
We put $\mathbb H^3$ at finite size and insert a real, unitary background holonomy while holding the Hamiltonian, operator domain, and regulator fixed as the flux varies.
The thermal generator is $K_X$ for $X\in\{D,0\}$, denoting the theories with the original zero-residue neutral-plane defect and without it, respectively.
We choose boundary conditions preserving the compact flavor group SU(2)$_L$.
We set $a=a_L$, $Q=R_2-R_3=2J_L$.
On the third replica, the balanced group element $\exp[2\pi \mathrm{i}(R_2+R_3)]$ is the identity, including on spinors.
The varying insertion is consequently $\exp(2\pi \mathrm{i}aQ)$.
At $a=0,\pm1$, this prescription gives the same ordinary third-defect R\'enyi entropy at every coupling.
Its common absolute value is a dynamical quantity.
\\

\noindent
At finite regulator, let $P_X(q)$ be the probability of measuring integer charge $q$ in the ensemble with density operator proportional to $\exp(-6\pi K_X)$.
Exchanging planes 2 and 3 reverses the sign of the charge, so $P_X(q)=P_X(-q)$.
Since $[Q,K_X]=0$, inserting a rotation multiplies each charge sector by its own phase, giving the normalized trace $M_X(a)$ and the defect-to-empty ratio $M(a)$,
\begin{align}
M_X(a)&=\sum_{q\in\mathbb Z}P_X(q)\exp(2\pi \mathrm{i}qa),\nonumber\\
M(a)&=M_D(a)/M_0(a).
\end{align}
Increasing $a$ by one multiplies each sector by $\exp(2\pi\mathrm{i}q)=1$, while pairing opposite charges makes the trace even in $a$.
This periodicity also holds term by term in the free ambient heat kernels of Ref.~\cite{Huang:2014pda}.
For charge distributions with finite second moments, $(\ln|M|)''$ at zero is $-4\pi^2[\mathrm{Var}_D(Q)-\mathrm{Var}_0(Q)]$.
Its logarithmic part gives the compact-trace susceptibility if the derivative and the extraction of that coefficient commute.
At $a=1/2$, even and odd charges contribute opposite signs, so $M_X(1/2)=1-2\sum_{q\in2\mathbb Z+1}P_X(q)$.
If each parity carries half the probability, the trace is zero, and its logarithm cannot be used in a finite difference.
\\

\noindent
The moment condition makes the source differentiation explicit at fixed regulator.
For each $X\in\{D,0\}$, we assume $\sum_{q\in\mathbb Z}q^2P_X(q)<\infty$, which gives the bound
\begin{equation}
\sum_{q\in\mathbb Z}P_X(q)
\left|\frac{\partial^2}{\partial a^2}\exp(2\pi\mathrm{i}qa)\right|
=4\pi^2\sum_{q\in\mathbb Z}q^2P_X(q)<\infty,
\qquad a\in\mathbb R.
\label{rep19:charge-moment-bound}
\end{equation}
The first derivative also converges absolutely because Cauchy--Schwarz bounds the mean of $|q|$ by the square root of the mean of $q^2$.
Both derivatives can therefore be taken inside the sum.
Charge reflection makes each $M_X$ real, and $M_X(0)=1$.
Continuity keeps both functions positive near zero, giving a real logarithm of their ratio.
The size of that interval and the derivative bounds may depend on the cutoff.
\\

\noindent
The response to a small rotation measures the spread of charges.
The trace $M_X(a)$ averages the phases $\exp(2\pi\mathrm{i}aQ)$ over charges $Q$.
At zero rotation, all phases equal one and opposite charges cancel in the first derivative, giving $M_X(0)=1$ and $M_X'(0)=0$.
In the second derivative the charges are squared, so $M_X''(0)-M_X'(0)^2=-4\pi^2\mathrm{Var}_X(Q)$, with $\mathrm{Var}_X(Q)=\langle Q^2\rangle_X-\langle Q\rangle_X^2$.
Taking the logarithm of the ratio subtracts the two variances at fixed regulator.
Its logarithmic divergence must still be extracted as the cutoff is removed.
\\

\noindent
The sign is also fixed by specializing the general source-variation identity in Appendix~\ref{std:sub3801} to this compact insertion.
The source-dependent effective action is $S_X(a)=S_X(0)-2\pi \mathrm{i}aQ$, so its first derivative is $-2\pi \mathrm{i}Q$ and its second derivative vanishes.
The connected square is algebraic, rather than an absolute square, and consequently
\begin{equation}
\left.\frac{\partial^2}{\partial a^2}\ln Z_X(a)\right|_{a=0}
=(-2\pi \mathrm{i})^2\langle Q^2\rangle_{X,c}
=-4\pi^2\mathrm{Var}_X(Q).
\label{bdy4:trace-curvature}
\end{equation}
This normalization uses integer charge $Q$ and a source whose period is one; replacing $Q$ by a differently normalized Cartan generator would change both the period and the derivative coefficient.
Each variance is nonnegative in its ordinary positive thermal ensemble.
However, their defect-to-empty difference need not have either sign.
The full smooth supersymmetric cap has scalar and auxiliary source variations in addition to the gauge insertion, so its susceptibility must retain the action's second derivative and the contact contributions described in Appendix~\ref{std:sub3801}.
The uniform source-expansion condition in Eq.~(\ref{junction:uniformresponse}) is one sufficient criterion for extracting the logarithmic coefficient after differentiating; pointwise convergence at each flux does not imply that criterion.
\\

\noindent
Two positive fluxes let us test the prescriptions by subtracting two values of the observable directly.
The identity $1/2+h=1-(1/2-h)$ relates the two fluxes by a reflection followed by one full period, both symmetries of each compact trace.
The trace prediction for their difference in $w_3^{\rm tr}$ is consequently zero whenever both real logarithms exist and are extracted with the same regulator.
With the Cartan direction fixed, Eq.~(\ref{split:response}) instead gives a difference of $-2k_Rh/3$.
At $h=1/4$, the two results are
\begin{equation}
w_3(3/4)-w_3(1/4)=
\begin{cases}
0 & \text{compact trace},\\
-k_R/6 & \text{anomaly prescription}.
\end{cases}
\label{ind13:mirror}
\end{equation}
Both test fluxes are unscreened.
For the compact trace, $3/4$ differs from $-1/4$ by a full period, and reflection identifies $-1/4$ with $1/4$ already at finite regulator.
The smooth fixed-Cartan prescription can distinguish the full fluxes in the two disks even when that trace assigns them the same value.
Interpreting the difference as a test of a single physical preparation requires matching the end sources and regulator.

\subsubsection{Joining Caps with Different Interior Fluxes}\label{std:sub2906}

\noindent
An overlap between two preparations can be measured by joining one cap to the reflected copy of the other.
For a north cap of left flux $a$ and a reflected south cap of flux $a'$, their exterior rotations agree if $j=a-a'\in\mathbb Z$.
The resulting defect sphere would carry the quantized flux $\int_{S^2_D}F_L/(2\pi)=j$, which is allowed for a line bundle defined on that sphere alone.
In the coupled theory, the R connection must extend over the surrounding resolved sphere as well.
The topology of this larger space places a further constraint even before supersymmetry is imposed.
\\

\noindent
For a field of unit charge, a complex line bundle specifies how to compare its phase in different coordinate patches.
Its first Chern class $c_1(L)=[F/(2\pi)]$ records the integer flux obtained by integrating $F/(2\pi)$ over a closed two-surface.
The possible line-bundle classes on a smooth space $M$ form the degree-two integral cohomology group $H^2(M;\mathbb Z)$.
If the same connection acts on the surrounding fields, its flux on the defect must be the restriction of a class on the full space.
\\

\noindent
We assume the resolved geometry has topology $S^4$ and preserves one fixed internal U(1)$_L$ generator everywhere, with $Q$ in elementary charge units.
A unit-charge field then defines a line bundle $L$ on $S^4$, or the splitting $L\oplus L^{-1}$ of the fundamental SU(2)$_L$ bundle for a reducible connection preserving that generator.
Since $H^2(S^4;\mathbb Z)=0$, the first Chern class of $L$ is zero.
Its restriction to the defect sphere must also be zero, so the total flux obeys
\begin{equation}
j=\langle c_1(L|_{S^2_D}),[S^2_D]\rangle=0 .
\label{ind13:sew}
\end{equation}
There is a geometric way to see the same restriction.
The defect two-sphere bounds an oriented three-chain $K$ because $H_2(S^4;\mathbb Z)=0$.
For a smooth abelian connection without magnetic sources, the curvature is closed throughout this region, $\dd F_L=0$.
The total flux across the boundary must therefore vanish, since Stokes' theorem gives $2\pi j=\int_{\partial K}F_L=\int_K\dd F_L=0$.
The proposed pair with $j\ne0$ fails this test for a common Cartan connection. In contrast, a matched pair with $a=a'$ passes the test in the physical diagonal replica.
Nonabelian transport such as the disk construction in Appendix~\ref{std:sub3193} can change the interior sources and the lifted generator.
A symmetry acting jointly on spacetime and flavor likewise requires its own analysis.
Eq.~(\ref{ind13:sew}) precludes inferring an orthogonality or a scaling dimension for the physical diagonal amplitude from such a mixed-cap sewing.
\\

\noindent
The obstruction can be checked against the same defect on another topology.
For a general closed spin ambient manifold $M$, the allowed integer $j$ must belong to the image of $H^2(M;\mathbb Z)$ paired with the embedded defect.
For $M=S^2\times S^2$ and $S^2_D=S^2\times\{x_0\}$, we pull back the degree-$j$ line of the first sphere, embed it as $L\oplus L^{-1}$ in SU(2)$_L$, and turn off other R connections.
Every integer is then possible.
To measure the charge of the whole amplitude, we use $c$ as a test Cartan class that records its response to a constant flavor rotation.
Integrating the microscopic anomaly polynomial $I_4$ over the defect gives the first Chern class of the relative anomaly line~\cite{Huang:2026gqx,Closset:2019ucb}.
The term linear in the test class comes from taking one factor of the physical flux and one factor of $c$, which gives
\begin{equation}
\int_{S^2_D}\tfrac{k_R}{2}(c_1(L)+c)^2=k_R j\,c .
\label{ind13:weight}
\end{equation}
The cross term on the closed surface gives the amplitude a definite integer charge in units of $Q$.
In the limit where the empty theory is neutral, rotating the defect amplitude by angle $\vartheta$ multiplies it by $\exp(\mathrm{i} k_Rj\vartheta)$.
For this pure flavor background, the ambient SU(4)$_R$ fundamental has weights $(1,-1,0,0)$ with zero linear and cubic sums, and the dynamical gauge symmetry is anomaly free.
Invariant sources with no charged insertions require the same amplitude at every angle.
For $k_Rj\ne0$ there are angles with phase different from one, so the amplitude must vanish.
Insertions of opposite total charge can cancel the phase.
This tests the coupled four-dimensional Ward identity on a topology allowing the flux, directly on the unnormalized amplitude and without assuming a sphere supercharge.
\\

\noindent
At each background field, the anomalous partition function takes its value in a one-dimensional vector space called the anomaly line.
A constant symmetry rotation multiplies that value by a phase, its character, fixed here by the cross term in Eq.~(\ref{ind13:weight}).
For invariant sources and measure, $Z=\exp(\mathrm{i} k_Rj\vartheta)Z$ must hold at every angle $\vartheta$.
If $k_Rj\ne0$, we can choose an angle with a phase different from one, forcing the unnormalized amplitude to vanish without dividing by a partition function or assuming a normalizable state.

\subsubsection{All Charge Splittings and Replica Coefficient from Real Minimization}\label{std:sub2924}

\noindent
We can now ask whether changing the split between the two charges can restore the straight brane as a global minimum of the real action.
At zero residue, every splitting obeys $1/n\leq B\leq(n+1)^2/(4n^2)$.
For one or two copies, the lower bound in Eq.~(\ref{cont:bounds}) is zero and the straight probe attains it.
For every integer $n\geq3$, $B\leq4/9$ and $d_n\leq1/(2n)\leq1/6$ imply $2B-1+d_n^2\leq8/9-1+1/36=-1/12$.
The resulting negative trial bound guarantees an allowed smooth shape of lower action for every charge split.
For integer $n$, the relation $nt_2+nt_3=n-1$ gives $d_n=\operatorname{dist}((n-1)s_2,\mathbb Z)/n$, the distance of the applied rotation from the nearest canceling winding in these units.
This distance vanishes at $s_2=j/(n-1)$ with $j\in\{0,\ldots,n-1\}$ for $n\ge2$.
There are $n$ ordered choices and $\lceil n/2\rceil$ after we identify a choice with the one obtained by exchanging the two planes.
The individual rotation angles are $2\pi j$ and $2\pi(n-1-j)$. Each full turn reverses a spinor's sign, giving the same combined sign $(-1)^{n-1}$ at every screened split.
\\

\noindent
For the straight branch, we rewrite Eq.~(\ref{p:result}) as $C_n^{\rm wind}=2N n(1-B)/(n-1)$.
The one-sheet infimum equals the straight action.
By Eq.~(\ref{full:lower}), bounds on the full real replica coefficient follow directly from
\begin{equation}
C_n^{\rm real}=\frac{2Nn}{n-1}(1-B+2I_{\rm real}).
\end{equation}
Here $V_1=2\ln(R/\epsilon)+O(1)$ and $T_3=N/(2\pi^2)$.
On integer replicas $n\ge3$, the two bounds both use their nonzero-branch expressions.
The two factors of $B$ cancel, giving
\begin{equation}
\frac{Nn}{n-1}\le C_n^{\rm real}\le
\frac{Nn}{n-1}(1+d_n^2).
\label{new:plateau-supp}
\end{equation}
The upper edge comes from restricting the shapes to $\mathcal G$ in Eq.~(\ref{off:inf}).
At $d_n=0$, the two edges coincide, so trial shapes approach the lowest value allowed in the entire homology class.
Other branes in that class can still have higher real action.
The comparisons keep the regulated longitudinal length and its end data common to both branes.
Because the bounds are uniform in that length, they pass to the common logarithmic density used for the coefficient.
\\

\noindent
The two curves are separated for every integer $n\ge3$, even if the splittings used to compare them differ.
Since $s_3=1-s_2$ and $s_2s_3=1/4-(s_2-1/2)^2$, Eq.~(\ref{p:result}) gives the smallest straight coefficient at $s_2=1/2$.
For the real coefficient, the distance to the nearest integer is at most $1/2$, so $d_n\le1/(2n)$ in Eq.~(\ref{new:plateau-supp}).
With the splitting written as the argument of each coefficient, the two bounds give
\begin{align}
\min_{s_2\in[0,1]} C_n^{\rm wind}(s_2)
-\sup_{s_2\in[0,1]} C_n^{\rm real}(s_2)
&\ge \frac{N(3n+1)}{2n}
-\frac{Nn}{n-1}\left(1+\frac{1}{4n^2}\right)\nonumber\\
&=\frac{N[2n(n-2)-3]}{4n(n-1)}>0 .
\label{rep22:uniform-gap}
\end{align}
The comparison allows the straight branch to choose its smallest possible coefficient and the limiting-action prescription to choose its largest, even at a different charge split.
At $n=3$, these estimates compare $5N/3$ with at most $(3N/2)(1+1/36)=37N/24$, leaving a gap of at least $N/8$.
For every larger integer $n$, the numerator $N[2n(n-2)-3]$ remains positive, so even an unscreened splitting cannot close the gap.
\\

\noindent
At the balanced third replica, the normalization can be checked before taking the infinite-length limit.
Multiplying the dimensionless action difference by the tension and the coordinate lengths gives $T_3(2\pi n)(2\pi)V_1\operatorname{Re}\Delta\mathcal I=2NnV_1\operatorname{Re}\Delta\mathcal I$.
The one-sheet saddle already attains its bound, so only the joined geometry changes in the replica subtraction.
The factor $V_1=2\ln(R/\epsilon)+O(1)$ supplies the logarithm, and dividing the action difference by $n-1$ gives the coefficient shift $4NnI_{\rm real}/(n-1)$.
In particular, $t_2=t_3=1/3$ gives $B=4/9$, and $m=-1$ gives $d_3=0$.
The equality of the bounds in Eq.~(\ref{cont:bounds}) then implies
\begin{equation}
C_3^{\rm real}-C_3^{\rm wind}
=\frac{4N\cdot3}{3-1}\frac{2(4/9)-1}{4}
=-\frac{N}{6}.
\end{equation}
Adding this difference to $5N/3$ from Eq.~(\ref{p:result}) gives $3N/2$.
The shift is already of the same order in $N$ as the classical brane action.
\\

\noindent
A single smooth trial of lower action is enough to exclude the straight brane as the global minimum at the same sources.
To obtain the number $3N/2$, we also need a bound on every admissible shape and smooth trials approaching the limiting shift $-1/36$ at a common regulated boundary.
The individual trials can be tapered and smoothed before the limit. At the same time, the equality conditions at finite periodic geodesic length exclude a smooth, regular, singly wrapped minimizer with the specified boundary end.
The physical amplitude poses a further question about which stationary shapes enter the integration cycle and which have nonzero overlap with the states prepared at the two ends.

\subsection{Localization at One Charge and Choice of Defect}\label{std:localize}

\noindent
At one external charge, a calculation entirely within the interacting field theory can distinguish the straight brane from the prescription of inserting the lowest real action into the replica formula.
The model is four-dimensional $\mathcal N=4$ SU($N$) super Yang--Mills theory coupled to the two-dimensional $(4,4)$ Gukov--Witten defect of Sec.~\ref{std:replica}, with integer $N\geq2$.
The microscopic fields and source conventions are given in Appendix~\ref{compact:microscopic-data}.
We fix the scalar residue to zero, keep the defect orientation $D_1$, and distinguish one color from the other $N-1$.
The measurement compares partition functions with and without this defect as the sphere and its smooth endpoint caps are enlarged in proportion.
A cap is a smooth disk filling the neighborhood of an endpoint of the replica cut.
Two disks can give the fields the same net rotation around the rim while carrying different sources in their interiors.
We therefore fix the fields and the preserved supercharge throughout the disk when comparing the two partition functions.
Scaling the cap with the sphere reads off the fixed-shape logarithm, while shrinking the cap relative to the sphere can expose a second logarithm.
\\

\noindent
Appendix~\ref{bdy8:rigid} specifies the curved-space supersymmetry transformations.
In the parabolic, or orbifold, description, a discrete rotation acts on the fields and their color indices, and only the allowed modes contribute to the fluctuation determinant.
Appendix~\ref{std:sub2948} gives this projection and the integration contour.
The radius dependence follows by pairing fluctuation modes and checking the remaining measure and instanton factors.
The orientation and time-circle tests below determine which other observables these backgrounds measure.
\\

\noindent
For one charge and smooth caps of fixed angular width, the coefficient $2(N-1)$ agrees at leading order in $N$ with the straight brane's $2N$ at three copies.
Extending this comparison to shrinking caps requires their logarithmic response to a change of width.
At balanced sources, the ellipsoid supercharge preserves the rotated defect $D_2$, while the original orientation $D_1$ fails the spinor test.

\subsubsection{Single-Charge Comparison}

\noindent
In the original functional integral, fields can fluctuate independently at each point on the sphere.
Supersymmetric localization adds a deformation whose derivative with respect to its coefficient integrates to zero when the contour and boundary conditions preserve the chosen supercharge.
The integral is then independent of this coefficient.
At large coefficient, only configurations fixed by this symmetry and their fluctuations remain.
The remaining continuous coordinate, called the Coulomb parameter, is a constant diagonal scalar $a$ with eigenvalues $a_r$, $r=1,\ldots,N$, and $\sum_{r=1}^{N}a_r=0$.
Writing $e_r(a)=a_r$, the positive roots of SU($N$) form the set $\Delta_+=\{e_r-e_s:1\leq r<s\leq N\}$.
A root $\alpha=e_r-e_s$ evaluates to the eigenvalue difference $\alpha(a)=a_r-a_s$, and it is a cross-block root when $r$ and $s$ lie in different blocks.
The defect assigns each color to one of $\nu$ blocks of sizes $N_I$ with $I=1,\ldots,\nu$ and $\sum_{I=1}^{\nu}N_I=N$.
\\

\noindent
On the one-charge family $(s_2,s_3)=(1,0)$, applying the preserved supercharge twice generates a combination of spacetime and internal rotations.
The eigenvalue of this infinitesimal action on a mode is its equivariant weight.
At the poles of a sphere of radius $R$, the rotation weights $u=1/(nR)$ along the defect and $t=1/R$ normal to it both have units of inverse length.
The smooth flavor field and its action on the modes fix the mass in the fluctuation determinant to $M=u$~\cite{Huang:2014pda,Naseer:2021cfm,Nawata:2014nca,Ashok:2017odt}.
After mode pairing, each positive root between different blocks leaves a factor $-1/[\mathrm{i}\alpha(a)]^2$ in the defect-to-empty ratio.
When we replace $R$ with $\lambda R$ at fixed dimensionless $Ra_r$, each surviving factor acquires a factor of $\lambda^2$.
A localization chamber is a connected range of sources and integration contours over which no pole crosses the contour.
We hold the Levi blocks, dimensionless couplings, cap profile, and normalization fixed and follow the contour continuously within a regular chamber.
For the specified smooth scalar field and discrete rotation, with no operator inserted at either endpoint, the remaining dimensionless integral is invariant under this rescaling and the normalized ratio is finite and nonzero.
There are $\sum_{1\le I<J\le\nu}N_I N_J$ such pairs.
Both the count and the mass ratio $M/u=1$ are the same on one sheet and on the joined sphere.
Thus, at finite $N$, the logarithmic powers satisfy $w_1=w_n=k_R$ and the smooth entropy subtraction gives $(w_n-nw_1)/(1-n)=k_R$, or
\begin{equation}
C_n^{\rm loc}=2\sum_{1\le I<J\le\nu}N_I N_J\equiv k_R=2(N-1)
\quad\text{(simple Levi)} .
\label{new:local}
\end{equation}
For the simple Levi defect, the blocks have sizes $1,N-1$, so there are $N-1$ pairs.
For example, with three colors the fixed-shape radius power is four on every joined sphere.
At three copies, the normalized ratio then scales as $R^{4-3\times4}=R^{-8}$, and dividing its logarithm by $1-3$ gives $4\ln R$ up to an additive constant set by the reference length.
\\

\noindent
We compare the gravity candidates at fixed $n>1$, including noninteger values only along the specified smooth continuation.
The straight brane has $B=1/n$ for $(s_2,s_3)=(1,0)$, so Eq.~(\ref{p:result}) gives
\begin{align}
C_n^{\rm wind}&=\frac{2Nn}{n-1}\left(1-\frac1n\right)=2N,
\nonumber\\
C_n^{\rm loc}&=\frac{n k_R-k_R}{n-1}=2(N-1),
\qquad C_n^{\rm loc}-C_n^{\rm wind}=-2,
\nonumber\\
\lim_{N\to\infty}\frac{C_n^{\rm loc}}{N}
&=\frac{C_n^{\rm wind}}{N}=2.
\label{loc15:saddle-comparison}
\end{align}
The two-unit difference at fixed $N$ is a finite-rank effect in the boundary count.
Every additional color increases both answers by two.
Whether fluctuations about the straight brane account for the constant difference requires a separate quantum calculation.
\\

\begin{figure}[htbp]
\centering
\includegraphics[width=.90\linewidth]{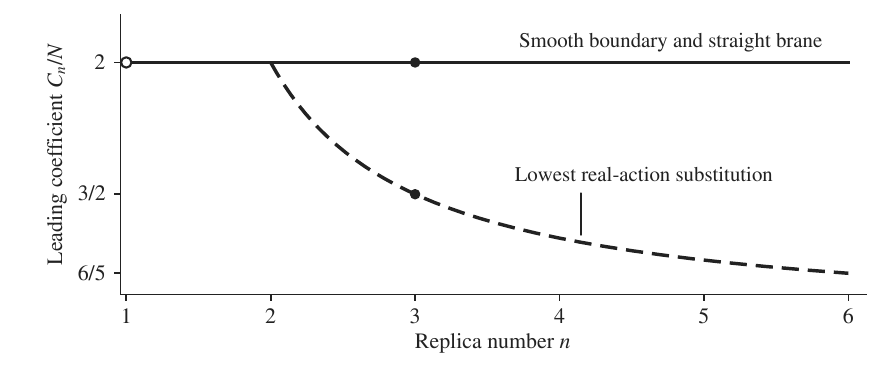}
\caption{Logarithmic entropy coefficient per color with one external charge.
At large $N$ and fixed $n>1$, both the smooth boundary calculation and the straight brane give $2$.
Using the limiting real action gives the same value for $1<n\leq2$ and $n/(n-1)$ for $n>2$, or $3/2$ for three copies.
Integer values of $n$ count copies, and the intervening values refer to the smooth family specified in the text.}
\label{fig:onechargebranches}
\end{figure}

\noindent
At one charge, the uncharged slipping plane permits zero thermal winding with vanishing covariant angular velocity.
The two real-action bounds of Eq.~(\ref{cont:bounds}) then coincide.
The mismatch $d_n$ between the outer rotation and the allowed winding vanishes in this plane for every real $n>1$ in the stated continuation.
Writing $I_{\rm real}$ for the limiting normalized action relative to the straight reference and substituting it into the replica formula gives
\begin{align}
I_{\rm real}&=\min\left(0,\frac{2/n-1}{4}\right),\nonumber\\
C_n^{\rm real}&=2N+\frac{4Nn}{n-1}I_{\rm real}
=\begin{cases}
2N,&1<n\leq2,\\
Nn/(n-1),&n>2,
\end{cases}\nonumber\\
C_n^{\rm loc}-C_n^{\rm real}
&=\frac{N(n-2)}{n-1}-2,\qquad n>2.
\label{loc15:infimum-comparison}
\end{align}
At three copies, the smooth boundary result is $2N-2$, the straight answer is $2N$, and using the limiting action gives $3N/2$.
The straight coefficient exceeds the smooth boundary result by $2N-(2N-2)=2$.
Subtracting the limiting-action result from the smooth boundary result instead gives $C_3^{\rm loc}-C_3^{\rm real}=(2N-2)-3N/2=N/2-2$, in agreement with Eq.~(\ref{loc15:infimum-comparison}) at $n=3$.
Fig.~\ref{fig:onechargebranches} compares their leading coefficients at fixed replica number.
For fixed $n>2$, the two gravity prescriptions already differ at order $N$, although this distinction can shrink to order one when $n-2=O(1/N)$.
The localized logarithmic coefficient stays constant through $n=2$ along this continuation.
The scale calculation alone does not establish analyticity of the finite part.
For $n>2$ at finite periodic geodesic length, the equality test in Appendix~\ref{std:sub1282} excludes attainment of the real infimum by a smooth probe with the prescribed regular anchored end.

\subsubsection{Matching Smooth and Shrinking Caps}

\noindent
A fixed angular width $\eta$ makes the cap grow in proportion to the sphere.
The microscopic replica probes a different path in which the physical cap radius shrinks with the shortest resolved distance.
Writing $B_n^{\rm one}$ for the coefficient of $\ln(1/\eta)$ in the finite part, Eq.~(\ref{bdy7:matched-localization}) gives, under uniform matching without a surviving replica-subtracted cutoff logarithm,
\begin{equation}
C_n^{\rm one,matched}
=2(N-1)+\frac{nB_1^{\rm one}-B_n^{\rm one}}{n-1}.
\label{loc15:matched-saddle-condition}
\end{equation}
For a round one-sheet cap $B_1^{\rm one}=0$.
The smooth result then carries over exactly if $B_n^{\rm one}=0$, and at leading large $N$ it suffices that $B_n^{\rm one}=o(N)$.
To reach the limiting-action result at three copies would instead require $B_3^{\rm one}=N+o(N)$ for this cap.
Thus the one-charge calculation supports the straight saddle at leading order if the source and regulator match. At the same time, actual dominance also depends on its overlap and the weights of competing configurations.
\\

\subsubsection{Defect Orientation in Balanced Ellipsoid Localization}\label{std:sub3048}

\noindent
At equal charge sharing, the applicability of the localization calculation depends on the defect's orientation relative to the vector multiplet.
The six real scalars provide the two real directions in each of the three complex planes $\Phi_a$, $a=1,2,3$.
A Gukov--Witten surface $D_a$ singles out the plane $\Phi_a$ even when the residue of its singular scalar field is zero.
The brane embedding in Eq.~(\ref{p:embed}) represents $D_1$.
For the original defect $D_1$, equal charge sharing rotates $\Phi_2$ and $\Phi_3$ and leaves $\Phi_1$ neutral.
The standard massless $\mathcal N=2$ construction on the balanced ellipsoid assigns the neutral plane to the vector multiplet and the four real scalars in the two charged planes to the adjoint hypermultiplet.
\\

\noindent
At a pole of the sphere, a supercharge must respect the local conditions of both the defect and the background.
In an orthonormal frame, the half-supersymmetric projector for $D_a$ is diagonal in the spin weights $j_\perp$ and $r_a$ of rotations in the normal plane and the plane $\Phi_a$, respectively.
It gives $j_\perp=\pm r_a$ with a common sign set by the orientation, as can also be read from the gamma-matrix projection in the rotated-plane test below~\cite{Drukker:2008wr,Choi:2024ktc}.
In the balanced $\mathcal N=2$ embedding, $r_1$ is proportional to the U(1)$_r$ generator, so both Weyl spinors of a given chirality in the SU(2)$_R$ doublet have the same $r_1$ weight.
Their perpendicular spins must therefore lie in the same one-dimensional eigenspace.
If $S$ is the matrix with these spinors as columns and $P_\pm$ projects onto that eigenspace, this condition gives
\begin{equation}
P_\pm S=S,\qquad \operatorname{rank}P_\pm=1
\quad\Longrightarrow\quad
\operatorname{rank}S\leq1,
\qquad \operatorname{rank}S_{\rm polar}=2.
\label{bdy14:polar-rank-obstruction}
\end{equation}
Here the rank counts independent columns, and $S_{\rm polar}$ is the two-column matrix furnished by the standard localizing supercharge~\cite{Huang:2014pda,Hama:2012bg}.
The nonzero determinant of $S_{\rm polar}$ means that its columns span a two-dimensional space. In contrast, the defect projector would put both columns on a single line.
An invertible change of the spin frame or the internal SU(2)$_R$ frame preserves the rank.
A mismatch at even one pole therefore precludes using this supercharge for the complete background and defect together.
The argument tests this construction and leaves open a choice of different spinors at the poles.
\\

\noindent
Choosing $D_2$ gives a direct way to see why orientation matters.
In that case the defect selects a charged plane, and the same background admits a compatible polar supercharge.
Its fluctuation mass is $M=(u+t)/2$ with $t=nu$; the power of radius per cross-block pair is $2M/u$, compared with $2$ on the one-sheet sphere.
The finite, nonzero normalized integral in the regular chamber consequently gives
\begin{align}
w_n(D_2)&=k_R\frac{M}{u}=\frac{n+1}{2}k_R,\nonumber\\
C_n(D_2)&=\frac{nw_1-w_n}{n-1}=\frac{k_R}{2},\qquad n>1 .
\label{bal9:rotated}
\end{align}
For instance, $w_3=2k_R$ and $w_1=k_R$ on this smooth balanced family with the rotated defect.
Interpreting this scaling as a singular-replica entropy again requires the cap matching of Eq.~(\ref{bdy7:matched-localization}).
Appendix~\ref{std:anomaly} instead keeps $D_1$ fixed and measures its response to the balanced sources directly.

\subsection{Supersymmetric Sources and Localization Determinants}

\noindent
For the one-charge comparison in Appendix~\ref{std:localize}, the smooth sources and the defect must preserve a common supercharge.
Once the paired fluctuations cancel, each pair of colors in different blocks supplies two powers of the sphere radius, provided the remaining dimensionless integral is finite and nonzero on the chosen contour.
In the balanced three-copy example, the normalized trace around the time circle has decay rate $4(N-1)/3$ under the specified continuation.
Using this result for the spatial entropy would also require matching the fluxes and the states prepared at both ends.

\subsubsection{Rigid Supersymmetric Background Data}\label{bdy8:rigid}

\noindent
The symmetry transformation has to preserve both the curved space and the surface condition.
Supersymmetry relates fields in sets called multiplets, and here we use an $\mathcal N=2$ vector multiplet and an adjoint hypermultiplet~\cite{Pestun:2007rz,Hama:2012bg}.
Of the six real scalar fields in the original theory, two combine to give the complex scalar $\varphi$ that belongs with the gauge field.
The vector multiplet consists of the gauge potential $A_\mu$, the scalar pair $\varphi,\bar\varphi$, their fermion partners $\lambda_A,\bar\lambda_A$, and three auxiliary components $D_{AB}=D_{BA}$, with $\mu\in\{1,2,3,4\}$ and SU(2)$_R$ indices $A,B\in\{1,2\}$.
The four remaining real scalars per adjoint generator belong to the hypermultiplet with two Weyl fermions.
In quaternionic notation, its scalars are $q^{\mathfrak a A}$ with $(q^{\mathfrak a A})^*=q_{\mathfrak a A}=\Omega_{\mathfrak a\mathfrak b}\epsilon_{AB}q^{\mathfrak b B}$, where $\mathfrak a,\mathfrak b=1,\ldots,2(N^2-1)$ label the doubled adjoint representation and $\Omega$ is its invariant antisymmetric symplectic form.
The antisymmetric tensor $\epsilon_{AB}$ raises and lowers the R-symmetry doublet index, and the symplectic index $\mathfrak a$ is suppressed in $q_A$ below.
The choice of which ambient scalar plane supplies $\varphi$ is part of the supersymmetry embedding, and this choice is precisely what distinguishes $D_1$ from the rotated orientations below.
The notation $\varphi$ for the dynamical vector scalar is separate from the background flavor scalar $\phi$ used in the one-charge completion.
\\

\noindent
A rigid supersymmetric background consists of the metric and the external fields held fixed in the path integral.
When we change the geometry, we must adjust these external fields to preserve the supercharge.
They include an SU(2)$_R$ connection $V_{\mu A}{}^B$, two tensors $T_{\mu\nu},\bar T_{\mu\nu}$ of opposite duality, and an auxiliary scalar $M_{\rm aux}$ with units of inverse length squared~\cite{Huang:2014pda,Hama:2012bg}.
The spacetime indices $\mu,\nu,\rho,\sigma$ in the following equations all run from $1$ to $4$, and repeated spacetime and SU(2)$_R$ indices are contracted over their stated ranges.
Each suppressed chiral or antichiral Weyl-spinor index takes two values, so $\sigma^\mu$ and $\bar\sigma^\mu$ are two-by-two matrices.
The background spinors $\xi_A,\bar\xi_A$ and their conformal partners obey
\begin{align}
D_\mu\xi_A+T_{\rho\sigma}\sigma^{\rho\sigma}\sigma_\mu\bar\xi_A
&=-\mathrm{i}\sigma_\mu\bar\xi'_A,\nonumber\\
D_\mu\bar\xi_A+\bar T_{\rho\sigma}\bar\sigma^{\rho\sigma}
\bar\sigma_\mu\xi_A
&=-\mathrm{i}\bar\sigma_\mu\xi'_A,\nonumber\\
\sigma^\mu\bar\sigma^\nu D_\mu D_\nu\xi_A
+4D_\rho T_{\mu\nu}\sigma^{\mu\nu}\sigma^\rho\bar\xi_A
&=M_{\rm aux}\xi_A,\nonumber\\
\bar\sigma^\mu\sigma^\nu D_\mu D_\nu\bar\xi_A
+4D_\rho\bar T_{\mu\nu}\bar\sigma^{\mu\nu}\bar\sigma^\rho\xi_A
&=M_{\rm aux}\bar\xi_A.
\label{bdy8:rigid-spinors}
\end{align}
The derivative $D_\mu$ follows a spinor through both the changing spacetime frame and the internal R-symmetry frame.
The chiral Clifford matrices are $\sigma^\mu,\bar\sigma^\mu$, with $\sigma^{\mu\nu}=\tfrac12(\sigma^\mu\bar\sigma^\nu-\sigma^\nu\bar\sigma^\mu)$ and the analogous barred definition.
Given the background and the spinors, the first two lines determine their primed partners.
The last two lines test whether the same symmetry closes on the auxiliary field of the vector multiplet, so a solution to the first two lines still has to pass this test.
The auxiliary curvature source $M_{\rm aux}$ has units of inverse length squared and is called $M$ in Appendix~\ref{std:anomaly}.
The mass $M$ in the determinant below has units of inverse length.
\\

\noindent
The gaugino transformations provide the explicit equations used to test the bosonic localizing background.
In the conventions of Ref.~\cite{Hama:2012bg}, the chosen supercharge $\mathcal Q$ acts as
\begin{align}
\mathcal Q\lambda_A
&=\frac12\sigma^{\mu\nu}\xi_A
(F_{\mu\nu}+8\bar\varphi T_{\mu\nu})
+2\sigma^\mu\bar\xi_A D_\mu\varphi
+\sigma^\mu D_\mu\bar\xi_A\,\varphi\nonumber\\
&\quad+2\mathrm{i}\xi_A[\varphi,\bar\varphi]+D_{AB}\xi^B,\nonumber\\
\mathcal Q\bar\lambda_A
&=\frac12\bar\sigma^{\mu\nu}\bar\xi_A
(F_{\mu\nu}+8\varphi\bar T_{\mu\nu})
+2\bar\sigma^\mu\xi_A D_\mu\bar\varphi
+\bar\sigma^\mu D_\mu\xi_A\,\bar\varphi\nonumber\\
&\quad-2\mathrm{i}\bar\xi_A[\varphi,\bar\varphi]+D_{AB}\bar\xi^B.
\label{bdy8:gaugino-variations}
\end{align}
The bosonic transformations are $\mathcal QA_\mu=\mathrm{i}\xi^A\sigma_\mu\bar\lambda_A-\mathrm{i}\bar\xi^A\bar\sigma_\mu\lambda_A$, $\mathcal Q\varphi=-\mathrm{i}\xi^A\lambda_A$, and $\mathcal Q\bar\varphi=\mathrm{i}\bar\xi^A\bar\lambda_A$.
A bosonic configuration has zero fermion fields, so these three bosonic variations vanish there.
The configuration is fixed by $\mathcal Q$ only if the fermion variations vanish there as well, including those of the gauginos above and of the hypermultiplet.
The auxiliary fields let us apply $\mathcal Q$ twice before imposing any equations of motion.
The resulting transformation moves the fields along $v^\mu=2\bar\xi^A\bar\sigma^\mu\xi_A$ and rotates them by gauge, R and flavor symmetries.
For our sphere spinors, the motion along $v$ preserves distances and produces no Weyl rescaling.
A fluctuation therefore feels both motion on the sphere and an internal rotation, which together set its weight in the determinant.
The abelian relation $\dd(\mathrm{i}\phi-\iota_vA_F)=0$ used below is one consequence. The complete background must still satisfy Eq.~(\ref{bdy8:rigid-spinors}) and the auxiliary conditions.
\\

\noindent
The action tells us which particles acquire a mass from the curvature of the cap.
In the $\mathcal N=2$ normalization, the vector-scalar terms are $-4D_\mu\varphi D^\mu\bar\varphi+2M_{\rm aux}\varphi\bar\varphi$, and the hypermultiplet terms are $\tfrac12 D_\mu q^A D^\mu q_A+\tfrac18(\mathcal R+M_{\rm aux})q^Aq_A$~\cite{Hama:2012bg}.
The background also enters the covariant derivatives through the R connection and couples to the gauge field through $16F^{\mu\nu}(\bar\varphi T_{\mu\nu}+\varphi\bar T_{\mu\nu})$.
The smooth-source variation includes these interactions, the scalar terms quadratic in the tensor fields, and the associated fermion terms.
The mass squared is the coefficient of the scalar bilinear divided by the coefficient of its kinetic term, giving
\begin{equation}
m_{\rm vec}^2=-\frac12M_{\rm aux},
\qquad
m_{\rm hyp}^2=\frac14(\mathcal R+M_{\rm aux}).
\label{bdy8:curvature-masses}
\end{equation}
On the round sphere, the auxiliary field has value $M_{\rm aux}=-\mathcal R/3$, so both masses reduce to $\mathcal R/6$, as in Eq.~(\ref{bdy8:ambient-action}).
As the balanced cap shrinks, $M_{\rm aux}$ stays bounded even where the curvature grows.
Only the hypermultiplet mass therefore acquires a concentrated part, equal to one quarter of the concentrated curvature.
This fixes the scalar-mass insertion in the source variation. At the same time, the full normalized amplitude also depends on the tensor fields, currents, and terms supported at coincident insertions.

\subsubsection{Limits of One-Charge Saddle Comparison}

\noindent
At one charge, Eqs.~(\ref{loc15:saddle-comparison}) and (\ref{loc15:infimum-comparison}) distinguish the straight and limiting-action answers at fixed $n>2$.
At finite periodic geodesic length, no smooth connected probe with the prescribed regular anchored end attains the limiting action there, as shown by Eq.~(\ref{full:lower}) and the nonattainment argument following it.
The fixed-shape coefficient of the localized ratio is analytic through $n=2$ in the specified continuation. However, the finite part requires its own test.
\\

\noindent
The holographic interpretation of Eq.~(\ref{loc15:saddle-comparison}) uses large $N$ and large 't Hooft coupling in the classical probe regime, together with a match of the complete observable.
This match includes the defect orientation and Levi data, zero scalar residue, smooth metric and R/flavor sources with their scalar and auxiliary partners, insertion normalization, one-sheet subtraction, contour, and cutoff prescription.
We denote by $B_n^{\rm one}$ the coefficient of $\ln(1/\eta)$ in the dimensionless finite part of the one-charge amplitude, where $\eta>0$ is the dimensionless angular cap width.
Under the uniform cutoff matching of Eq.~(\ref{bdy7:matched-localization}), the singular coefficient is given by Eq.~(\ref{loc15:matched-saddle-condition}).
A cap factor repeated independently on every sheet cancels from the normalized ratio.
Thus, $B_n^{\rm one}=nB_1^{\rm one}$ recovers $2(N-1)$ exactly under the stated cutoff matching.
At fixed $n$, agreement at leading order with the straight-brane result $2N$ requires only $nB_1^{\rm one}-B_n^{\rm one}=o(N)$, meaning that the difference divided by $N$ tends to zero.
Removing a regulator while increasing $N$ also requires an estimate valid uniformly in both limits.
The round one-sheet cap has $B_1^{\rm one}=0$, so a shrinking-cap calculation of $B_n^{\rm one}$ tests this leading-order comparison for fixed $n>2$.
Deciding whether the straight brane dominates also requires its cap overlap and the weights, fluctuations, and phases of the other configurations in Eqs.~(\ref{discussion:prefactoridentity}) and (\ref{discussion:prefactorentropy}).
A separate variation of the action tests its local stability.
\\

\noindent
We can turn the one-charge comparison around and ask what the shrinking cap would need to contribute if the real-action infimum gave the leading entropy.
For fixed $n>2$, the candidate coefficient is $Nn/(n-1)$, so we subtract it from the matched boundary coefficient in Eq.~(\ref{loc15:matched-saddle-condition}) and obtain
\[
C_n^{\rm one,matched}-C_n^{\rm real}
=\frac{N(n-2)-(B_n^{\rm one}-nB_1^{\rm one})}{n-1}-2 .
\]
For the limiting-action coefficient to agree at leading order, the cap must supply $B_n^{\rm one}-nB_1^{\rm one}=N(n-2)+o(N)$ at fixed $n>2$.
At three copies with a round one-sheet cap, this would require $B_3^{\rm one}=N+o(N)$, whereas agreement with the straight brane requires $B_3^{\rm one}=o(N)$.
To distinguish the two, one must vary the cap size relative to the sphere while keeping its normalization fixed.

\subsubsection{Coupled Localization Check at One R Charge}\label{std:sub2948}

\noindent
The one-charge calculation requires a smooth background that couples only to $R_2$, with $s_2=1$, $s_3=0$ and zero scalar residue.
We group the scalars into an $\mathcal N=2$ vector multiplet containing $\Phi_3$ and an adjoint hypermultiplet containing $\Phi_1,\Phi_2$.
The equal connections on the resolved sphere of Ref.~\cite{Huang:2014pda} supply a source for $(R_1+R_2)/2$.
A second connection for $R_2-R_1$ cancels the first-plane rotation and reinforces the second-plane rotation.
Along the GW sphere, the angle is $\tau$, and the symmetry used for localization squares to the rotation
\begin{equation}
v=u\partial_\tau+t\partial_\chi,\qquad
u=(n\ell)^{-1},\quad t=\ell^{-1}.
\end{equation}
Both angles have period $2\pi$.
We choose the flavor connection $A_F=(n-1)\rho\,d\tau/2$ for $R_2-R_1$.
Its smooth invariant profile $\rho$ equals one outside the cap and vanishes quadratically where the $\tau$ circle shrinks.
Outside, the sum and difference sources combine to give $(n-1)R_2\,d\tau$.
We set the exterior flavor scalar to zero in a single regular gauge and denote the overall sphere radius by $\ell$.
For the invariant flavor multiplet, $d(\mathrm{i}\phi-\iota_v A_F)=0$ and the auxiliary triplet is fixed algebraically by the flavor-multiplet supersymmetry equations~\cite{Naseer:2021cfm}.
A smooth choice has $\mathrm{i}\phi=(n-1)u(\rho-1)/2$ and vanishing scalar difference.
At either pole, denoted by an asterisk, $\mathrm{i}\phi_*=-(t-u)/2$.
\\

\noindent
The exterior scalar condition fixes the scalar shift at the pole even when the cap profile changes.
Indeed, with $b=(n-1)/2$, the contraction $\iota_vA_F=ub\rho$ is the component of $A_F$ along the rotation.
The constant $\mathrm{i}\phi-ub\rho$ is $-ub$ outside the cap and equals $\mathrm{i}\phi_*$ at its center, where $\rho=0$.
\\

\noindent
For $\nu$ Levi blocks, we use the orbifold action $(z_\perp,\Phi_1,\Phi_2)\mapsto(\omega z_\perp,\omega^{-1}\Phi_1,\Phi_2)$, $\omega=\exp(2\pi \mathrm{i}/\nu)$, and a color grade $c_I=I-1$ of multiplicity $N_I$ for $I=1,\ldots,\nu$, as in the orbifold construction of Ref.~\cite{Ashok:2017odt}.
Its sign preserves $\Phi_1\sim1/z_\perp$.
Under $\chi\mapsto\chi+\delta$, the two Killing-spinor columns acquire $\exp\!\left(\pm \mathrm{i}\delta/2\right)$.
The inverse $R_1$ rotation cancels these phases, and the background connection transforms by the same conjugation in the resolved-sphere spinor background~\cite{Huang:2014pda}.
The forward adjoint hyper letter $\Phi_2$ has zero orbifold grade and flavor charge $+1$.
Its complementary letter has orbifold R weight 1, as in the two ceiling functions in the orbifold one-loop determinant of Ref.~\cite{Nawata:2014nca}.
The ceiling function $\lceil y\rceil$ is the smallest integer greater than or equal to $y$, and it specifies which derivative tower the orbifold projection retains.
At each pole we must record both the change of a field under a continuous rotation (its weight) and its phase under the discrete rotation (its grade).
The north and south poles use opposite signs to expand the derivative modes, a choice called polarization.
In the fixed-point localization complex of Ref.~\cite{Naseer:2021cfm}, each north derivative increases a weight by $u$ or $t$, while the raw south rotation parameters $(u,-t)$ give steps $(-u,-t)$ in the minus complex.
For a root from block $I$ to block $J$, we write $x=\mathrm{i}\alpha(a)$ for its Coulomb weight and $d=c_I-c_J$ for its grade, with $I,J=1,\ldots,\nu$ and all grades taken modulo $\nu$.
The two elementary hypermultiplet contributions, often called letters, have (weight, grade) $(x+u,d)$ and $(-x+t,1-d)$ at the north pole.
In the raw south convention, these pairs are $(x-t,d-1)$ and $(-x-u,-d)$.
Indeed, the spin half-sum is $\pm(u+t)/2$ with grade $\pm1/2$ and the positive flavor shift $\mathrm{i}\phi_*=(u-t)/2$ has grade $-1/2$.
Reversing all south weights and grades exchanges the two letters and preserves the invariant subspace.
The resulting positive-period sphere determinant therefore uses $M=(u+t)/2+\mathrm{i}\phi_*=u$ and $u+t-M=t$, as in the Barnes-regularized adjoint determinant of Ref.~\cite{Nawata:2014nca}.
The cotangent mass in its two-dimensional determinant interpretation is $M-u=0$.
\\

\noindent
Only modes invariant under the combined spatial and color rotation survive the projection.
A mode of total grade $d_{\rm tot}$ receives the factor $\nu^{-1}\sum_{j=0}^{\nu-1}\omega^{j d_{\rm tot}}$, which is one for grade zero modulo $\nu$ and zero otherwise.
For example, when $\nu=2$, this average retains even grades and cancels odd grades.
Here $\nu$ counts Levi blocks, whereas $n$ counts replica sheets.
After combining the conjugate north and south expansions, let $U$ and $P$ record tangent and normal derivatives of grades zero and one.
The independent derivative sums give $1/[(1-U)(1-P)]$, while at the one-charge mass the fields give the numerator $1+UP-U-P=(1-U)(1-P)$.
The cancellation holds term by term in the projection, since both factors see the same substitution $P\mapsto\omega^jP$.
What survives is the constant adjoint character restricted to generators within a single Levi block.
\\

\noindent
A determinant multiplies a factor for each mode, so its formal product is infinite.
Barnes zeta regularization records these factors in a convergent sum. Then it continues the sum until its derivative gives the logarithm of the regularized product in the chosen convention.
For positive mode spacings $u,t$ and initially $\operatorname{Re}z>0$, we use
\begin{align}
\zeta_2(s,z\mid u,t)&=\sum_{j=0}^{\infty}\sum_{k=0}^{\infty}(z+ju+kt)^{-s},
\qquad \operatorname{Re}s>2,\nonumber\\
\Gamma_2(z\mid u,t)&=\exp\left[\left.\partial_s\zeta_2(s,z\mid u,t)\right|_{s=0}\right],\nonumber\\
\Upsilon(z\mid u,t)&=\frac{1}{\Gamma_2(z\mid u,t)\Gamma_2(u+t-z\mid u,t)}.
\end{align}
The nonnegative integers $j,k$ count steps of size $u,t$ from the initial weight $z$, so every term of the sum corresponds to a point on a two-dimensional lattice of weights.
To take the derivative at $s=0$, we analytically continue from $\operatorname{Re}s>2$, and we continue the resulting functions in $z$ to the Coulomb contour.
We use the same reference mass in the numerator and denominator when taking powers of dimensionful weights.
The ordinary Euler gamma function is $\Gamma(z)=\int_0^\infty x^{z-1}\exp(-x)\,\dd x$ for $\operatorname{Re}z>0$, with continuation defined by $\Gamma(z+1)=z\Gamma(z)$.
The ratio $\gamma(z)=\Gamma(z)/\Gamma(1-z)$ is meromorphic, meaning analytic except for isolated poles, and its argument distinguishes it from the induced metric $\gamma_{ab}$.
All factors below share the same $u,t$, which we suppress in $\Upsilon$.
\\

\noindent
The radius dependence of this prescription follows from the value of the spectral zeta function at zero, rather than from an informal count of infinitely many factors.
The Mellin representation, which is an integral transform relating the spectral sum to its heat kernel, is
\begin{equation}
\zeta_2(s,z\mid u,t)=\frac1{\Gamma(s)}
\int_0^\infty\frac{v^{s-1}\exp(-zv)}
{(1-\exp(-uv))(1-\exp(-tv))}\,\dd v,
\qquad \operatorname{Re}s>2.
\label{loc2:mellin}
\end{equation}
The expansion $[1-\exp(-uv)]^{-1}=(uv)^{-1}+1/2+uv/12+O(v^3)$ identifies the constant term of the heat kernel.
Multiplication by the analogous $t$ expansion and by $\exp(-zv)=1-zv+z^2v^2/2+O(v^3)$ gives
\begin{align}
K(v)&:=\frac{\exp(-zv)}{(1-\exp(-uv))(1-\exp(-tv))}\nonumber\\
&=\frac{1}{utv^2}+\frac{(u+t)/2-z}{utv}+A_0+O(v),\nonumber\\
A_0&=\frac{z^2}{2ut}-\frac{(u+t)z}{2ut}
+\frac14+\frac{u}{12t}+\frac{t}{12u}.
\label{loc17:heat-kernel-coefficients}
\end{align}
To evaluate the Mellin integral at $s=0$, we can follow one power $v^p$ of the small-$v$ expansion at a time.
Its integral over $0<v<1$ is $1/(s+p)$, where the integral converges, and this expression continues it to other $s$.
For $p=-2$ and $p=-1$, the continued integral is finite at zero and vanishes after multiplication by $1/\Gamma(s)=s+O(s^2)$.
For $p=0$, the factor $1/s$ cancels this zero, leaving precisely $A_0$.
The $O(v)$ remainder near the origin and the integral over $v>1$ are both regular there for $\operatorname{Re}z>0$ and vanish after the same multiplication.
Thus, the constant coefficient in Eq.~(\ref{loc17:heat-kernel-coefficients}) gives the polynomial
\begin{equation}
p_2(z):=\zeta_2(0,z\mid u,t)
=\frac{z^2-(u+t)z}{2ut}
+\frac{u^2+3ut+t^2}{12ut}.
\label{loc2:zeta-zero}
\end{equation}
The reflection property $p_2(u+t-z)=p_2(z)$ accounts for the factor of two in the sphere determinant.
A fixed mass unit can equivalently be kept explicit by replacing each spectral weight by its ratio to that unit, and it cancels from the comparison of radius derivatives.
A change of finite normalization that depends on the radius is not included in this fixed Barnes prescription.
\\

\noindent
In the dimensionful Barnes prescription~\cite{Nawata:2014nca,Chalabi:2020iie}, the orbifold average of the perturbative character in Ref.~\cite{Nawata:2014nca} shifts the determinant argument for an ordered color pair by $t\lceil(c_J-c_I)/\nu\rceil$.
An ordered pair uses the block labels $c_I=I-1$ for $I\in\{1,\ldots,\nu\}$.
For different blocks, $(c_J-c_I)/\nu$ lies strictly between zero and one in one direction and strictly between minus one and zero in the reverse direction.
Rounding up therefore distinguishes the two orders, giving
\begin{equation}
\left\lceil\frac{c_J-c_I}{\nu}\right\rceil
=\begin{cases}
1,&1\leq I<J\leq\nu,\\
0,&1\leq J\leq I\leq\nu.
\end{cases}
\label{loc17:grade-ceiling}
\end{equation}
Same-block factors cancel in the ratio to the theory without the defect.
For each unordered cross-block pair, Eq.~(\ref{loc17:grade-ceiling}) shifts exactly one ordering by $t$ and leaves the reverse ordering unshifted.
We write $x=\mathrm{i}\alpha(a)$ for the shifted ordering and define its relative determinant by
\begin{equation}
\mathcal R_{\rm pair}(x;M):=\frac{\Upsilon(x+t)\Upsilon(x+M)}
{\Upsilon(x)\Upsilon(x+t+M)}
=u^{-2M/u}\frac{\gamma(x/u)}{\gamma((x+M)/u)} .
\label{loc17:pair-shift}
\end{equation}
Here $\gamma(z)=\Gamma(z)/\Gamma(1-z)$.
This is the Upsilon shift identity used in Ref.~\cite{Nawata:2014nca}.
At $M=u$, the factor equals $-1/x^2$ and cancels one Vandermonde pair.
\\

\noindent
The Euler recurrence gives $\Gamma(z+1)=z\Gamma(z)$ in the numerator of $\gamma(z+1)$ and $\Gamma(-z)=\Gamma(1-z)/(-z)$ in its denominator.
The result is $\gamma(z+1)=-z^2\gamma(z)$.
For the double product, the Barnes recurrence gives $\Upsilon(x+t)/\Upsilon(x)=u^{2x/u-1}\gamma(x/u)$.
Dividing this expression by the same ratio evaluated at $x+M$ leaves the factor $u^{-2M/u}$ and the ratio of the two $\gamma$ functions above.
At $M=u$, this yields $u^{-2}\gamma(x/u)/\gamma(x/u+1)=-x^{-2}$ without a remaining function of $x/u$.
The Vandermonde factor is the Jacobian $\prod_{\alpha\in\Delta_+}\alpha(a)^2$ from diagonalizing the gauge zero mode.
Since $x=\mathrm{i}\alpha(a)$, the factor $-x^{-2}=\alpha(a)^{-2}$ cancels exactly the positive-root Jacobian associated with each pair of distinct Levi blocks.
\\

\noindent
The cancellation at $M=u$ also has a simple description in the two sums defining $\zeta_2$.
A term sits at a lattice point $(j,k)$, with nonnegative integers $j,k$ and weight $z+ju+kt$.
We define the shift $T_hg(z)=g(z+h)$ for $h\in\{u,t\}$ and denote the identity by $1$.
Subtracting the $u$-shifted sum cancels every term with $j\geq1$, leaving the row $j=0$.
Subtracting its $t$-shifted copy leaves only the corner $(0,0)$, an operation justified by convergence for $\operatorname{Re}s>2$ and $\operatorname{Re}z>0$.
The surviving weight gives
\[
(1-T_t)(1-T_u)\zeta_2(s,z\mid u,t)=z^{-s}.
\]
Continuation to $s=0$ and differentiation give $(1-T_t)(1-T_u)\ln\Gamma_2(z\mid u,t)=-\ln z$ in the fixed Barnes mass unit.
In the four Upsilon factors of Eq.~(\ref{loc17:pair-shift}), the direct arguments give exactly this double difference at $z=x$, and the reflected arguments give it at $z=-x$.
Exponentiating their sum gives $1/[x(-x)]$ by meromorphic continuation, exhibiting the two uncanceled weights and the sign of the Vandermonde cancellation.
\\

\noindent
At positive integer $M/u=h$, the same determinant reduces to a finite product whose factors can be inspected individually.
Repeated use of $\gamma(z+1)=-z^2\gamma(z)$ gives
\begin{align}
\gamma(z+h)&=(-1)^h\gamma(z)\prod_{j=0}^{h-1}(z+j)^2,\nonumber\\
\mathcal R_{\rm pair}(x;M=hu)
&=(-1)^h\prod_{j=0}^{h-1}(x+ju)^{-2}.
\label{bdy4:integer-mass-product}
\end{align}
The values $h=1$ and $h=2$ reproduce the one-charge factor $-x^{-2}$ and the balanced rotated-defect factor $[x^2(x+u)^2]^{-1}$, respectively.
Each inverse square in the product supplies two powers of length when all frequencies scale as inverse length.
The $h$ factors thus give the length degree $2h$ in Eq.~(\ref{loc2:pair-scale}).
For real Coulomb parameters, $x=\mathrm{i}\alpha(a)$ runs along the imaginary axis, while the poles $x=-ju$ for $1\le j\le h-1$ lie on the negative real axis for $u>0$.
On the imaginary axis, only the pole at $x=0$ can be encountered, and the squared eigenvalue difference in the integration measure cancels its double pole.
This checks the regularity of the displayed pair factor together with its measure for integer $h$.
The instanton factors and the convergence of the full integral still require the contour assumptions stated below.
For noninteger $M/u$, we retain the Barnes expression because the recursion cannot terminate after an integer number of steps.
\\

\noindent
The same radius power follows directly from Eqs.~(\ref{loc2:mellin})--(\ref{loc2:zeta-zero}) and therefore does not depend on taking $M/u$ to an integer.
Under a length rescaling by $\lambda>0$, all \mbox{weights} $z,u,t,M$ become their original values divided by $\lambda$, and the spectral sum obeys $\zeta_2(s,z/\lambda\mid u/\lambda,t/\lambda)=\lambda^s\zeta_2(s,z\mid u,t)$.
Differentiation at zero gives $\ln\Gamma_2(z/\lambda\mid u/\lambda,t/\lambda)=\ln\Gamma_2(z\mid u,t)+p_2(z)\ln\lambda$.
For $\mathcal R_{\rm pair}$ defined in Eq.~(\ref{loc17:pair-shift}), the reflected pair of double gamma functions consequently gives
\begin{align}
\Delta_\lambda\ln\mathcal R_{\rm pair}
&=-2\bigl[p_2(x+t)+p_2(x+M)
-p_2(x)-p_2(x+t+M)\bigr]\ln\lambda\nonumber\\*
&=\frac{2M}{u}\ln\lambda.
\label{loc2:pair-scale}
\end{align}
The operation $\Delta_\lambda$ measures the change when all lengths are multiplied by $\lambda$ with $M/u$ fixed.
The four appearances of the constant term in $p_2$ carry two plus signs and two minus signs, and the linear terms cancel as well.
The remaining numerator is $(x+t)^2+(x+M)^2-x^2-(x+t+M)^2=-2tM$, which becomes $-M/u$ after division by $2ut$.
The dependence on the integration variable $x$ has disappeared, so every pair of colors in different blocks contributes the same power of the scale.
At the one-charge value $M=u$, each such pair gives two units, just as the elementary factor $-x^{-2}$ gains a factor $\lambda^2$.
The instanton sum can therefore be left unevaluated if its remaining factors have zero scale power.
In the fixed-point counting formula with the surface insertion of Ref.~\cite{Ashok:2017odt}, the factor $1-T_4$ pairs each tangent weight with a copy shifted by the adjoint flavor weight $T_4$.
Each such pair contributes a ratio with one inverse-length factor above and one below, so a common length rescaling cancels.
The calculation at the opposite pole has the same scale dependence.
The instanton counting parameters are dimensionless, leaving a function only of $a/u$, $t/u$, $M/u$, and the dimensionless couplings for each normalized block.
This proves the scaling term by term wherever the sum converges and on a common continuation preserving the scaling relation for the nonzero normalized partition function.
The Gaussian and the dimensionless defect couplings introduce no further relative scale power.
\\

\noindent
An instanton sector contributes a sum over configurations fixed by the localizing symmetry.
We label such a fixed configuration by $Y$, a set of colored Young diagrams (arrays of boxes recording integers and color labels).
After the gauge zero modes have been canceled, the remaining fluctuation weights occur in a finite list of pairs indexed by $j\in\mathcal J_Y$.
Each pair has a signed multiplicity $c_j\in\mathbb Z$, and $\beta_{\rm ch}$ has units of inverse mass so that the exponent used to record each weight is dimensionless.
The index set changes with $Y$.
The factor $1-T_4$ in the orbifold-projected character of Ref.~\cite{Ashok:2017odt} then has the form
\begin{align}
\chi_Y(\beta_{\rm ch})
&=\sum_{j\in\mathcal J_Y} c_j\left[\exp(-\beta_{\rm ch}w_j)
-\exp\bigl(-\beta_{\rm ch}(w_j+m_{\rm ch})\bigr)\right],\nonumber\\
Z_Y&=\prod_{j\in\mathcal J_Y}\left(\frac{w_j+m_{\rm ch}}{w_j}\right)^{c_j},
\qquad
\frac{w_j/\lambda+m_{\rm ch}/\lambda}{w_j/\lambda}
=\frac{w_j+m_{\rm ch}}{w_j}.
\label{bdy12:instanton-degree}
\end{align}
Here the flavor rotation shifts a weight $w_j$ by $m_{\rm ch}$, with $T_4=\exp(-\beta_{\rm ch}m_{\rm ch})$.
In the Euler-product convention, a positive character term supplies an inverse weight, giving the pair in the second line above.
Doubling every length halves both weights in that pair and leaves their ratio unchanged whenever the weights are nonzero.
This proves scale independence at each generic fixed configuration, while summing over configurations still requires convergence or a common meromorphic continuation to the specified sources.
\\

\noindent
The prescribed rotation around the surface and its Levi blocks restrict which instanton configurations can contribute.
Instantons obeying these restrictions are called ramified instantons.
At each fixed configuration, the fluctuation factor is a ratio of products of weights, with the same number of inverse-length factors above and below after counting multiplicities.
The defect description also has a Fayet--Iliopoulos coupling multiplying an abelian auxiliary field and a theta coupling weighting the topological charge.
We keep both dimensionless couplings and the Levi reduction fixed in a regular chamber, so varying the sphere radius gives neither coupling an explicit scale factor.
At a nonregular source value, the formula refers to continuation of this orbifold prescription wherever its normalized partition function is finite and nonzero.
The perturbative measure is regular at coincident eigenvalues after the Vandermonde cancellation.
Cartan factors agree since the Levi has full rank, and the neutral hyper letters have strictly positive weights $u,t$ for finite $n$.
We use continuation from $n=1$ along $M=u$ only within a chamber satisfying these conditions.
At a fixed replica number $n$, the first comparison is between two partition functions on the same smooth sphere, $\langle D\rangle_n=Z_{D,n}/Z_{0,n}$.
We read $w_n$ from the coefficient of $\ln(\mu_{\rm B}\ell)$ in $\ln|\langle D\rangle_n|$ with the angular width $\eta$ fixed, or equivalently from $\ln(\ell/\epsilon)$ at fixed microscopic reference length $\epsilon$.
Under $\ell\mapsto\lambda\ell$ and $a\mapsto a/\lambda$ for $\lambda>0$, each cross-block pair multiplies the ratio by $\lambda^2$ and adds $2\ln\lambda$ to its logarithm.
The count gives the same $w_n$ on the joined sphere as $w_1$ on a single sphere.
The second comparison is with $n$ independent spheres, which contribute $nw_1$ to the logarithm, so division of $w_n-nw_1$ by $1-n$ gives the smooth entropy coefficient,
\begin{align}
w_n &=2\sum_{1\le I<J\le\nu}N_I N_J=N^2-\sum_{I=1}^{\nu} N_I^2=k_R,\nonumber\\
C_n &=(w_n-nw_1)/(1-n)=k_R .
\end{align}
\\

\noindent
Each color in block $I$ pairs with all $N_J$ colors in a different block $J$, giving $N_I N_J$ pairs counted once for $I<J$.
Expanding $N^2=(\sum_{I=1}^{\nu}N_I)^2$ separates the same-block term $\sum_{I=1}^{\nu}N_I^2$ from twice the cross-block count.
The two integration measures have equal Cartan rank, so their common powers cancel, leaving only the missing cross-block eigenvalue factors.
For block sizes $1,N-1$, the result is $2(N-1)$, including the constant offset from the classical probe value $2N$.
\\

\noindent
A scale exponent can be extracted before integrating over the gauge eigenvalues.
The variables $\widehat a=\ell a$ are dimensionless, and $r_G=N-1$ of them are independent.
There are $n_\times=\sum_{1\le I<J\le\nu}N_I N_J$ positive roots between blocks.
At fixed $n$, $M/u$, and dimensionless sources, both partition functions carry the same bulk power $\mathfrak p_0(n)$ of $\mu_{\rm B}\ell$, where $\mu_{\rm B}$ is the fixed reference mass.
The defect contributes an additional radius power for each of the $n_\times$ roots, giving
\begin{align}
Z_0(\ell)&=(\mu_{\rm B}\ell)^{\mathfrak p_0(n)}\,\mathfrak Z_0(n),\nonumber\\
Z_D(\ell)&=(\mu_{\rm B}\ell)^{\mathfrak p_0(n)+2n_\times M/u}\,\mathfrak Z_D(n),\nonumber\\
\mathfrak Z_X(n)&=\int_{\widehat{\mathcal C}_X}
\dd^{r_G}\widehat a\;\widehat{\mathcal M}_X(\widehat a;n),
\qquad X=0,D.
\label{loc2:full-rescaling}
\end{align}
For $X=0,D$, $\widehat{\mathcal C}_X$ is the contour for the dimensionless variables in $\mathbb C^{r_G}$.
The weight $\widehat{\mathcal M}_X$ includes the Gaussian, fluctuations, defect sources, and normalized instanton sum.
The two integrals can differ in value while each remains constant under rescaling, provided its contour and weight stay fixed and no pole crosses it.
The common factor cancels in the ratio of the first two lines of Eq.~(\ref{loc2:full-rescaling}).
For finite integrals with a nonzero ratio and real $M/u$, the remaining power gives
\begin{equation}
\ell\frac{\partial}{\partial\ell}\ln\left|\frac{Z_D}{Z_0}\right|
=2n_\times\frac M u=k_R\frac M u.
\label{loc2:scale-derivative}
\end{equation}
For the instanton sum, rescaling each term yields the result in a convergent chamber or after a common meromorphic continuation that preserves the scaling relation.
The calculation requires a nonsingular contour and a defined, nonzero ratio at the chosen sources.
At complex $M/u$, taking the logarithm of the magnitude picks out $k_R\operatorname{Re}(M/u)$.
\\

\noindent
A radius measurement that holds the angular width $\eta$ and dimensionless profile fixed enlarges the caps with the sphere.
It cannot determine how the dimensionless ratio of integrals itself changes with $\eta$.
We denote its logarithm by $\mathfrak F_n(\eta)=\ln|\mathfrak Z_D(n;\eta)/\mathfrak Z_0(n;\eta)|$ and obtain
\begin{equation}
\ln\left|\frac{Z_D}{Z_0}\right|
=k_R\frac M u\ln(\mu_{\rm B}\ell)+\mathfrak F_n(\eta).
\label{bdy7:scale-cap-split}
\end{equation}
A term $B_n\ln(1/\eta)$ in $\mathfrak F_n$ stays constant as the sphere grows at fixed angular width, so it is invisible to the radius derivative.
Eliminating it would require a proof that the complete localized amplitude, including its scalar normalization, is independent of the smoothing profile.
Otherwise, applying the uniform cutoff matching of Eq.~(\ref{loc2:two-scale-expansion}) to $\mathfrak F_n(\eta)=B_n\ln(1/\eta)+O(1)$ gives
\begin{equation}
C_n^{\rm matched}
=C_n^{\rm loc}+\frac{nB_1-B_n}{n-1}.
\label{bdy7:matched-localization}
\end{equation}
The numerator $nB_1-B_n$ tests whether $n$ independent one-sheet preparations have the same logarithm as the caps on the joined geometry.
An additive contribution repeated on each sheet has $B_n=nB_1$ and cancels, as does a contribution explicitly removed by the chosen normalization.
For the usual round one-sheet cap, $B_1=0$, so agreement with $C_n^{\rm loc}$ requires $B_n=0$ for the fully normalized amplitude, including factors multiplying the cap state.
\\

\noindent
The normalization uses two divisions, each with its own radius dependence.
First, the defect-to-empty ratio on the joined sphere has radius power $w_n=k_R$ at fixed $\eta$ by Eq.~(\ref{bdy7:scale-cap-split}), since $M/u=1$ at one charge.
Then division by $n$ independent one-sheet ratios removes the power $nw_1=nk_R$, leaving
\begin{align}
\ln|\mathfrak R_n|
&=(1-n)k_R\ln(\mu_{\rm B}\ell)
+\mathfrak F_n(\eta)-n\mathfrak F_1(\eta),\nonumber\\
C_3^{\rm one,matched}
&=k_R-\frac12 B_3^{\rm one},
\qquad B_1^{\rm one}=0.
\label{bdy14:onecharge-cap-condition}
\end{align}
For example, the simple defect in SU(3) has $N=3$ and blocks of sizes $1,2$, so its radius exponent is $k_R=4$.
Doubling the radius at fixed cap profile multiplies both the three-sheet and one-sheet defect ratios by $2^4$.
The normalized three-sheet ratio in Eq.~(\ref{intro:ratio}) therefore changes by the factor $2^4/(2^4)^3=2^{-8}$, so its logarithm changes by $-8\ln 2$.
Dividing by $1-3=-2$ gives a change of $4\ln 2$ in the smooth entropy, an explicit instance of $C_n^{\rm loc}=(w_n-nw_1)/(1-n)=k_R$.
If the cap shrinks along with the microscopic cutoff, the finite terms $\mathfrak F_n-n\mathfrak F_1$ can themselves acquire a radius logarithm.
The second line uses the cutoff matching of Eq.~(\ref{bdy7:matched-localization}) for a round one-sheet cap and denotes the one-charge cap logarithms by $B_n^{\rm one}$.
Equality with $k_R$ at three copies then requires $B_3^{\rm one}=0$.
The different response at balanced charge, $\mathcal D_3$ in Eq.~(\ref{cap15:double}), still requires its own calculation.
\\

\noindent
A second way to enlarge the sphere is to keep the coordinate size of its cap fixed.
Writing $\rho_{\rm coord}=\eta\ell$, we see that doubling $\ell$ at fixed $\rho_{\rm coord}$ halves $\eta$ and can change the finite term $\mathfrak F_n(\eta)$.
In the following derivative formulas, $A_n=k_RM/u$ denotes the scale slope, with $n$, $M/u$, and the dimensionless couplings fixed.
The cap radius measured with a ruler also involves the metric profile in Eq.~(\ref{junction:proper-capmetric14}).
When $\mathfrak F_n$ is differentiable, Eq.~(\ref{bdy7:scale-cap-split}) gives
\begin{align}
\left.\frac{\dd}{\dd\ln\ell}\ln\left|\frac{Z_D}{Z_0}\right|\right|_{\rho_{\rm coord}}
&=A_n-\eta\,\mathfrak F_n'(\eta),\nonumber\\
\left.\frac{\partial}{\partial\ln\ell}\ln\left|\frac{Z_D}{Z_0}\right|\right|_\eta&=A_n.
\label{bdy12:cap-radius-derivative}
\end{align}
If the finite part contains $B_n\ln(1/\eta)+r_n(\eta)$, shrinking the angular width as the sphere grows adds $B_n-\eta r_n'(\eta)$ to the radius derivative.
The slope approaches $A_n+B_n$ when $\eta r_n'(\eta)\to0$ as $\eta\downarrow0$.
For example, the bounded remainder $r_n(\eta)=\sin[\ln(1/\eta)]$ contributes $\cos[\ln(1/\eta)]$ to the derivative, which continues to oscillate as the cap narrows.
The two-width measurement in Eq.~(\ref{cap15:slope}) divides a bounded difference by a growing logarithm and therefore removes even this oscillation.
A cap shrinking at the same time as the microscopic cutoff still requires an estimate along that joint limit.
\\

\noindent
A ruler measures a proper cap radius that includes the metric profile $c_f$.
For a fixed replica number and profile family, $\rho_{\rm cap}=\ell\eta c_f(\eta)$ gives $0=\dd\ln\ell+[1+\eta\partial_\eta\ln c_f]\dd\ln\eta$ at fixed $\rho_{\rm cap}$.
If $c_f$ is differentiable and the bracket is nonzero, solving for the required change of width gives
\begin{equation}
\left.\frac{\dd}{\dd\ln\ell}\ln\left|\frac{Z_D}{Z_0}\right|\right|_{\rho_{\rm cap}}
=A_n-\frac{\eta\mathfrak F_n'(\eta)}{1+\eta\partial_\eta\ln c_f(\eta)}.
\label{loc16:proper-radius-derivative}
\end{equation}
A profile factor independent of $\eta$ recovers Eq.~(\ref{bdy12:cap-radius-derivative}), because fixing either radius then fixes the other up to a constant factor.
If $c_f$ stays bounded above and away from zero, $\ln(\ell/\rho_{\rm cap})=\ln(1/\eta)-\ln c_f(\eta)$ differs from $\ln(1/\eta)$ by a bounded amount.
This preserves the coefficient of a growing logarithm, even when $c_f$ varies so rapidly with width that the two derivatives differ.
\\

\noindent
The power of the radius can also be counted directly from the integration measures at $M=u$.
Each squared eigenvalue difference contributes $\ell^{-2}$ when we set $a=\widehat a/\ell$.
There are $N(N-1)/2$ such squares without a defect and only $\sum_{I=1}^{\nu}N_I(N_I-1)/2$ within the surviving Levi blocks.
Both integrals contribute the same Jacobian $\ell^{-r_G}$ with $r_G=N-1$, so subtracting the two powers gives
\begin{equation}
\left[-r_G-\sum_{I=1}^{\nu} N_I(N_I-1)\right]
-\left[-r_G-N(N-1)\right]
=N^2-\sum_{I=1}^{\nu} N_I^2=k_R.
\label{bdy4:measure-power}
\end{equation}
The cancellation of the terms linear in the block sizes uses $\sum_{I=1}^{\nu} N_I=N$.
It explains why the Cartan rank itself contributes no relative power.
Any remaining dimensionless Gaussian, instanton sum, or fixed source factor changes the rescaled integral rather than this exponent, under the hypotheses of Eq.~(\ref{loc2:full-rescaling}).
A scale-dependent normalization of the defect insertion would be an additional input and is excluded by the fixed insertion convention used throughout this comparison.
\\

\noindent
For SU(2), the sign of the scale power also appears in the zero-instanton integral with vanishing defect source factors.
The Gaussian coefficient $c_{\rm G}>0$ is fixed when $n$ and the coupling are fixed; this symbol is unrelated to a conformal central charge.
The change of variable $y_{\rm G}=\sqrt{c_{\rm G}}\,\ell a$ gives
\begin{align}
\int_{-\infty}^{\infty}\dd a\,\exp(-c_{\rm G}\ell^2a^2)
&=\frac{\sqrt\pi}{\sqrt{c_{\rm G}}\,\ell},\\
\int_{-\infty}^{\infty}\dd a\,a^2\exp(-c_{\rm G}\ell^2a^2)
&=\frac{\sqrt\pi}{2c_{\rm G}^{3/2}\ell^3}.
\end{align}
The extra $a^2$ makes the defect-free integral fall as $\ell^{-3}$, while the defect integral falls as $\ell^{-1}$.
Their ratio consequently grows as $2c_{\rm G}\ell^2$.
Doubling the radius multiplies this ratio by four, so the coefficient of $\ln\ell$ in its logarithm is $+2$, precisely $k_R$ for this simple SU(2) defect.
\\

\noindent
This result uses the stated orbifold lift, zeta normalization, and smooth flavor completion without an extra junction insertion.
The original single-charge anomaly formula gives the same number~\cite{Huang:2026gqx}.
Its agreement alone does not determine a D3 integration cycle.
\\

\noindent
The one-charge calculation gives two independent ways to count the same quantity.
The microscopic anomaly count in Eq.~(\ref{bdy3:quiver-count}) and the localized measure count in Eq.~(\ref{bdy4:measure-power}) each give $2\sum_{1\le I<J\le\nu}N_IN_J$.
In the measure count, $u,t$ are the actual rotation weights of the supercharge.
The auxiliary parameter $\mu_T$ enters the extended equivariant prescription used for comparison and is absent from this calculation.
The equality concerns the specified smooth background, fixed normalization and contour, with finite partition functions and a nonzero ratio.
\\

\noindent
The agreement at one charge constrains only the axis $s_2s_3=0$ of the charge-splitting family.
If $s=s_2$ and $s_3=1-s$, the anomaly-prescribed dependence can be written $C_n^{\rm anom}(s)=k_R-k_R(n-1)s(1-s)/n$.
Its axis value and its splitting curvature are
\begin{equation}
C_n^{\rm anom}(0)=C_n^{\rm anom}(1)=k_R,
\qquad
\frac{\partial^2 C_n^{\rm anom}}{\partial s^2}
=\frac{2k_R(n-1)}n.
\label{bdy3:axis-versus-mixed}
\end{equation}
A one-charge measurement gives the height of this curve at $s=0$ or $s=1$.
For example, adding $A\,s(1-s)$ with any constant $A$ changes neither endpoint but shifts the midpoint at equal charges by $A/4$.
A measurement with both sources present could distinguish these possibilities if it preserves the original defect.
We next test that requirement for the supercharge used at the poles.

\subsubsection{Rotation Tests for Balanced Polar Complexes}

\noindent
For the original $D_1$ defect the polar-rank test is Eq.~(\ref{bdy14:polar-rank-obstruction}) in Appendix~\ref{std:sub3048}.
The spinor projection $\Gamma^{23}\Gamma^{89}\epsilon=-\epsilon$ fixes the common orientation sign in the relation between the normal and internal spin weights~\cite{Drukker:2008wr,Choi:2024ktc}.
The polar columns proportional to $\kappa_{++},\kappa_{--}$ in Ref.~\cite{Huang:2014pda} are independent, as in the equivalent ellipsoid construction of Ref.~\cite{Hama:2012bg}.
\\

\noindent
The obstruction persists under rotations of the vector plane in the same class of resolved-sphere constructions.
We let $V$ be the real two-plane of the $\mathcal N=2$ vector scalar and $P$ the distinguished GW plane.
A rank-two polar matrix identifies the entire internal SU(2)$_R$ spinor doublet with the external Weyl doublet.
The GW projector forces the rotation of $P$ to preserve this internal doublet, acting there with the two opposite normal-spin weights.
In the $\mathbf4$ of SU(4), the doublet spans a two-dimensional complex space $W$.
The vector scalar transforms in the antisymmetric product of two vectors in $W$, the line $\bigwedge^2W$ in $\mathbf6=\bigwedge^2\mathbf4$ (or its conjugate, depending on convention).
A rotation multiplies this product by the product of the two phases, so its weight is their sum and vanishes for the two opposite weights here.
The rotation in $P$ therefore fixes both real components of the vector scalar, placing their plane $V$ perpendicular to $P$.
The resolved $R$ background and its commuting adjoint flavor shift act within the hypermultiplet directions and vanish on $V$.
For the specified fixed-Cartan lift and a source preserving $P$, the induced antisymmetric rotation on its four-dimensional orthogonal complement consequently has a kernel of dimension at least two.
Its Pfaffian vanishes in every such localizable frame.
\\

\noindent
A four-dimensional antisymmetric matrix can generate independent rotations in two perpendicular planes.
The Pfaffian $\operatorname{Pf}(F)$ of the rotation generator $F$ is the product of these strengths with sign fixed by orientation, so its square equals $\det F$.
With strengths $t_2$ and $t_3$, its magnitude is $|t_2t_3|$.
A two-dimensional plane on which the generator vanishes forces that product to be zero, and a change of coordinates leaves this test intact.
For $D_1$ at $n>1$ and $s_2s_3\ne0$, the two rotation strengths in $P^\perp$ are $t_2,t_3$, and $|\operatorname{Pf}(F)|=|t_2t_3|=(1-1/n)^2s_2s_3>0$.
At $n=1$, both strengths vanish, and this Pfaffian test imposes no obstruction.
Thus, even continuously rotating this entire family of rank-two polar complexes cannot measure the mixed term in $n(1-t_2)(1-t_3)$.
\\

\noindent
The same obstruction can be tested after a full turn around the defect.
We call the resulting rotation of the fields $U$, the exterior holonomy.
If every vector in a plane $V\subset P^\perp$ returns to itself, $1-U$ has a zero eigenvalue there and $\det_{P^\perp}(1-U)=0$.
Rotating the sources and $P$ together changes their basis and preserves this determinant.
A rotation by angle $\alpha$ in a real two-plane has eigenvalues $\exp(\pm\mathrm{i}\alpha)$ and contributes $4\sin^2(\alpha/2)$ to the determinant.
On the physical third replica the two angles are $2\pi(1+a_L)$ and $2\pi(1-a_L)$, so their product of determinant factors is $16\sin^4(\pi a_L)$.
Throughout $0<|a_L|<1$, that product is positive, and no such fixed plane exists.
Even if the determinant vanishes at a screened point, this family of polar complexes cannot follow the physical flux through neighboring points to measure a derivative there.
\\

\noindent
A different orientation gives a coupled observable that can be computed explicitly on the same balanced resolved sphere.
For $D_2$, we take the inverse $r_2$ lift of the normal orbifold rotation, the neutral vector scalar $\Phi_1$, and the forward hyper letter $\Phi_3$.
The orbifold preserves the polar supercharge as in the one-charge calculation.
Exchanging scalar labels changes no orbifold grades.
There is no background flavor mass, so the sphere mass argument is $M=(u+t)/2$ with $t/u=n$.
For $x=\mathrm{i}\alpha(a)$, each positive cross-block root contributes the relative factor
\begin{equation}
u^{-2M/u}\,\frac{\gamma(x/u)}{\gamma((x+M)/u)} .
\end{equation}
The remaining ramified-instanton ratios and the dimensionless Coulomb integral have degree zero under a common rescaling as above.
In the stated parabolic and dimensionful Barnes prescription, this rescaling gives Eq.~(\ref{bal9:rotated}) in a chamber where the normalized integral is finite and nonzero.
On the round sphere, $w_1=k_R$, so at three copies $w_3=2k_R$ gives $(3w_1-w_3)/2=k_R/2$ for the rotated defect.
These quantities measure the change under rescaling at fixed angular profile, and interpreting them on the singular replica requires the matching of Eq.~(\ref{bdy7:matched-localization}).
We can see the doubling of $w_3$ directly because $M=2u$ gives $1/[x^2(x+u)^2]$ for each cross-block pair, which scales as four powers of length.
At small Coulomb parameter $x$, the measure cancels the double pole at zero and the second inverse square tends to the nonzero value $u^{-2}$.
At weak coupling, with zero instanton number and vanishing source factors, the remaining Gaussian integral over the Levi variables is nonzero.
The SU(2)$_L$ flavor symmetry exchanges the two charged planes and gives the same result for $D_3$.
\\

\noindent
The same polar complex also gives the two charged-plane orientations at an arbitrary splitting in a specified smooth completion.
We keep $\Phi_1$ as the vector scalar.
For $D_2$, the forward hyper letter $\Phi_3$ has charge $+1$ under the flavor generator $R_3-R_2$.
In addition to the equal $R$ connection, we use $A_F=b\rho\,d\tau$, $b=(n-1)(s_3-1/2)$, with the smooth cutoff $\rho$ and zero exterior flavor scalar of the one-charge construction.
The equivariant scalar at the poles is $\mathrm{i}\phi_*=-ub$.
Consequently, we obtain
\begin{align}
M/u&=(n+1)/2-b=1+(n-1)s_2,\nonumber\\
w_n(D_2)&=k_R[1+(n-1)s_2],\nonumber\\
C_n(D_2)&=k_R s_3,\qquad C_n(D_3)=k_Rs_2 .
\label{bal9:splitrotated}
\end{align}
The last formula uses the exchanged lift with $\Phi_2$ as the forward hyper letter.
The splitting parameters $s_i$, with $i\in\{2,3\}$, $0\le s_i\le1$ and $s_2+s_3=1$, are held fixed in comparing replicas.
Throughout the interval $u\le M\le t$, the two equivariant hyper periods $M$ and $u+t-M$ are positive.
The same finiteness, contour, and normalization conditions as in the balanced determinant apply.
\\

\noindent
The scalar part of the limiting answer in Eq.~(\ref{bal9:rotated}) can be compared with the protected round-sphere one-point function~\cite{Choi:2024ktc}.
In the six-dimensional real scalar space, we let $P_a$ project onto $\Phi_a$ and put $A_a=3P_a-\mathbf1_6$.
The traceless, dimension-two one-point tensor of $D_a$ is proportional to $A_a$ by the unbroken SO(2)$\times $SO(4) symmetry.
The balanced relative curvature source is proportional to $A_1$.
The projector $P_a$ has rank two, so $A_a$ has eigenvalue $2$ on the selected plane and $-1$ on its four perpendicular directions.
Contracting the scalar source of the balanced background with the defect one-point tensor therefore gives $\Tr(A_1^2)=2(2^2)+4(-1)^2=12$ for the original orientation.
For $D_2$, the two selected planes are perpendicular, giving $\Tr(A_1 A_2)=2(2)(-1)+2(-1)(2)+2(-1)^2=-6$.
The separated curvature-source contribution is consequently multiplied by $-1/2$, taking $k_R/3$ to $-k_R/6$.
Adding the common ordinary coefficient $2k_R/3$ gives $k_R/2$ when there is no independent edge variation.
The scalar ratio alone cannot calibrate the whole response by summing over the three orientations.
In the adjoint representation, the oriented invariant tensors are instead the area two-forms $\omega_a$ of the three distinguished real planes.
While $A_1+A_2+A_3=0$, the sum $\omega_1+\omega_2+\omega_3$ is nonzero.
A Cartan gauge source can couple to the invariant current component, and an azimuthal current one-point function is explicitly allowed by the defect Ward identities~\cite{Bianchi:2019sxz}.
Its integrated contribution depends on the actual source variation.
The scalar contraction thus cannot replace the current and contact terms of the coupled sphere.
The nonzero traceless one-point tensor itself distinguishes these two insertions at zero residue.
Eq.~(\ref{bal9:rotated}) supplies a comparison observable for the balanced sphere.
The charge sector of $D_1$ remains a separate dynamical question.

\subsubsection{Smooth Caps can Share Identical Exterior Sources}\label{std:sub3193}

\noindent
The phase acquired by a field going around the cap records only its transport along the rim.
On the rim, a charged component can complete an extra whole turn and return to the same value.
We extend such a rotation across the disk to compare what a measurement on the rim can detect with what the full preparation can detect.
We write $\vartheta=\tau/n$ with period $2\pi$.
Here $\tau$ is the thermal replica angle of period $2\pi n$, so $\vartheta$ is the angle called $\tau$ in the preceding localization formulas.
Two sets of exterior weights $(n-1)s_2$ and $(n-1)s_3$ whose shifts are opposite integers $j$ and $-j$, with $j\in\mathbb Z$, have identical phases after one circuit.
On the rim this change is the single-valued matrix $g=\operatorname{diag}(\exp(\mathrm{i}j\vartheta),\exp(-\mathrm{i}j\vartheta))$ in SU(2)$_L$.
The matrix acts on the two charged planes and commutes with the normal orbifold of the simple Levi defect.
The next matrix extends this change of variables over the entire disk by allowing the two components to mix.
For $j\ne0$, one extension is
\begin{equation}
g_{\rm disk}=
\begin{pmatrix}
b(\rho)\exp\!\left(\mathrm{i}j\vartheta\right)&-c(\rho)\\
c(\rho)&b(\rho)\exp\!\left(-\mathrm{i}j\vartheta\right)
\end{pmatrix},\qquad b^2+c^2=1 .
\end{equation}
We choose $b=\sin f_0$ and $c=\cos f_0$, with $f_0$ equal to a constant times $\rho^{|j|}$ near zero and $f_0=\pi/2$ near the rim.
At the rim, the off-diagonal entries vanish and the two phases wind in opposite directions.
At the center, $b$ vanishes, so no angular phase has to be assigned to that single point.
More precisely, $\rho^{|j|}\exp(\pm\mathrm{i}j\vartheta)$ is a polynomial in Cartesian coordinates and the remaining radial factors are smooth in $\rho^2$.
This construction uses the off-diagonal entries in the interior, since a nonzero winding in the diagonal circle cannot contract within that circle.
Using the inverse loop reverses the convention for the connection shift.
\\

\noindent
A smooth change of variables must rotate the supercharge, sources, insertion, and regulator together.
Transporting the convention for the anomalous phase as well preserves the real scale exponent.
At $n=3$, this carries the one-charge configuration of Eq.~(\ref{new:local}) to a balanced exterior with the original coefficient $2(N-1)$, with the cap profile and one-sheet data fixed.
The transformed cap mixes the charged planes in its interior, where the connection can leave the diagonal subgroup (the Cartan).
For two caps, Eq.~(\ref{ind13:sew}) tests whether one Cartan can be chosen throughout the surrounding space.
For balanced sources kept in the fixed Cartan, the prescription of Ref.~\cite{Huang:2026gqx} instead gives $5(N-1)/3$.
A measurement outside the caps therefore cannot tell which preparation was used.
\\

\noindent
{The difference between these two extensions can be seen in the curvature of the left connection on one cap.
In the fundamental representation, we use the Hermitian generator $H=\operatorname{diag}(1,-1)$ and write $A_L=a_L h(\rho)H\,\dd\vartheta$, where the smooth profile $h$ vanishes as $O(\rho^2)$ at the center and equals one in the exterior collar.
With $D=\dd+\mathrm{i} A_L$ and fields transformed by $g=g_{\rm disk}$, the connection and curvature transform as $A_L^g=gA_Lg^{-1}+\mathrm{i}(\dd g)g^{-1}$ and $F_L^g=gF_Lg^{-1}$, where $F_L=\dd A_L+\mathrm{i}A_L\wedge A_L$.
The exterior coefficient becomes $a_L-j$, while in the interior the gauge-invariant trace at fixed disk coordinates satisfies
\[
\operatorname{tr}_{\mathbf 2}\!\left[(F^g_{L,\rho\vartheta})^2\right]
=2a_L^2\,[h'(\rho)]^2 .
\]
At $n=3$, the one-charge choice $s_2=1$ gives $a_L=1$, so $j=1$ sets the exterior left connection to zero while preserving a nonzero field strength wherever $h'\ne0$.
The fixed-Cartan balanced preparation with $a_L=0$ throughout has zero left field strength even in that region.
This local difference explains why gauge transport of the one-charge family and a fresh balanced cap with the same exterior holonomy need separate partition-function calculations.}
\\

\noindent
The bulk ambient solution makes this distinction visible at the classical level.
At a screened integer, we set $p=(n-1)s_2$.
Here $p\in\{0,\ldots,n-1\}$ for integer $n\ge1$, and $nB=(p+1)(n-p)/n$.
The horizon area per unit $\mathbb H^3$ volume, in AdS units, is $r_H^3\sqrt{H(r_H)}=B$.
In the subtraction convention of Ref.~\cite{Huang:2014pda}, the renormalized ambient action is $I_n^{\rm amb}=nB I_1^{\rm amb}$.
A smooth rotation of the internal two-plane doublet on the cigar can change the representative at the boundary while preserving both the area and the action.
For three copies, however, the one-charge endpoint gives $nB=1$, and the balanced solution gives $nB=4/3$.
The areas thus distinguish two interior solutions that share an exterior representative, and the path integral must still determine their weights for the chosen cap preparation.

\subsubsection{Spatial Replica Flux and Temporal Hopf Index}\label{std:sub3209}

\noindent
A partition function can impose a rotation in two physically different ways.
A field can return rotated after going around a spatial circle, or a trace can weight states by their rotation charge as they evolve in time.
To locate the circle used by the spatial replica, we introduce Fermi coordinates $(\chi,x,\psi)$ about the defect geodesic of $\mathbb H^3$.
Here $\chi\in[0,\infty)$ measures distance from the geodesic, $x\in\mathbb R$ runs along it, and $\psi\sim\psi+2\pi$ is the azimuthal angle.
With $\sin\vartheta=\operatorname{sech}\chi$, we have $0<\vartheta\le\pi/2$ before adding the conformal boundary, and the metric takes the form
\begin{multline}
\operatorname{sech}^2\!\chi\,(d\tau^2+ds^2_{\mathbb H^3})
=dx^2+d\vartheta^2+\sin^2\!\vartheta\, d\tau^2
+\cos^2\!\vartheta\,d\psi^2 .
\end{multline}
Here $\tau\sim\tau+2\pi n$.
The GW circle at $\vartheta=\pi/2$ and branch circle at $\vartheta=0$ form a Hopf link in the compactified spatial three-sphere.
\\

\noindent
Here $\operatorname{sech}\chi=1/\cosh\chi$, with $\cosh\chi=[\exp(\chi)+\exp(-\chi)]/2$.
The circles form a Hopf link because each winds once about the other and cannot contract in its complement.
In the conformally rescaled metric, the noncompact coordinate $x$ measures evolution.
A circuit of $\tau$ keeps $x$ fixed. It tests a spatial flavor rotation, while a temporal twist acts on a state after it evolves around a time circle.
For $(\omega_1,\omega_2)=(1/n,1)$, $\Delta_1=0$ and $\Delta_i=-1+s_i(1-1/n)$ for $i\in\{2,3\}$, the Casimir energy $E_C$ of Ref.~\cite{Huang:2026gqx} gives $-2E_C$ equal to the proposed coefficient $w_n$ of $\ln(R/\epsilon)$ in $\ln|\langle D\rangle_n|$.
Deriving the spatial coefficient this way would require identifying its cap state and evolution operator with those of the temporally twisted Hopf-surface partition function.
\\

\noindent
The distinction can also be made algebraically at the level of anomaly integration.
The equivariant rule of Ref.~\cite{Huang:2026gqx} replaces the Cartan curvatures in $I_4$ with symmetry weights and divides by the tangent rotation weight, giving
\begin{equation}
E_C^{\rm eq}
=\frac{k_R}{2\omega_1}
\left[\left(\frac{\Delta_2-\Delta_3}{2}\right)^2
-\left(\frac{\Delta_2+\Delta_3}{2}\right)^2\right]
=-\frac{k_R\Delta_2\Delta_3}{2\omega_1}.
\label{bdy3:equivariant-casimir}
\end{equation}
Here, an equivariant weight is the infinitesimal symmetry parameter assigned to a fixed-point field, and the division by $\omega_1$ is the fixed-point integration factor for the tangent plane.
The extended replica rule includes an auxiliary rotation weight $\mu_T$ and uses $\widetilde E_D=-k_R\Delta_2\Delta_3/(2\omega_1\mu_T)$~\cite{Huang:2026gqx}.
At $\omega_1=1$, $\mu_T=1/n$ and $\Delta_i=-1+(1-1/n)s_i$ for $i=2,3$, this is $-k_RnB/2$.
The prescribed replica subtraction therefore gives
\begin{equation}
\frac{2[n\widetilde E_D(1)-\widetilde E_D(n)]}{1-n}
=\frac{k_Rn(1-B)}{n-1}
=k_R\left[1-\frac{n-1}{n}s_2s_3\right].
\label{bdy3:extended-rule}
\end{equation}
The two ends give $V_1=2\ln(R/\epsilon)$ and hence the factor of two.
Substituting into the polynomial gives the proposed number.
Its interpretation as an entropy requires the amplitude for the smooth sources, and endpoint states actually used to join the copies.
The one-charge integral tests that identification in one family of backgrounds.
\\

\noindent
The Schur comparison in Ref.~\cite{Huang:2026gqx} instead uses the protected chiral algebra of the ambient four-dimensional theory and a defect module with weight $h_\sigma=-k_R/4$.
A module is a vector space of states on which that chiral algebra acts, and the Schur specialization restricts the index fugacities to the protected subspace used in its character.
If its normalized character behaves as $\langle D\rangle= q^{h_\sigma}[1+O(q^{\delta_{\rm gap}})]$ with $q=\exp(-\beta\omega_2)$, $\beta>0$, $\omega_2>0$ fixed and $\delta_{\rm gap}>0$, then
\begin{equation}
-\lim_{\beta\to\infty}\frac1\beta\ln\langle D\rangle
=\omega_2 h_\sigma=-\frac{k_R\omega_2}{4}.
\label{bdy3:schur-limit}
\end{equation}
Eq.~(\ref{bdy3:schur-limit}) lengthens the time circle and uses the leading exponential in that length to read the Casimir energy of the chosen protected module.
Eq.~(\ref{loc2:scale-derivative}) enlarges the sphere together with its smooth sources.
Eq.~(\ref{cap15:slope}) instead keeps the sphere fixed and compares two sizes of cap.
The independent $(4,4)$ theory in Eq.~(\ref{bdy3:twist-schwarzian}) supplies its own current algebra and propagation states.
A common anomaly coefficient can enter these measurements even though their states, source preparations, and regulators need separate matching.
Eq.~(\ref{comparison:schurnorm}) explains why the ambient Schur algebra fails the stated unitary-sector test and leaves open the possibility of another protected description of the spatial replica.

\subsubsection{Exact Normalized Hopf Index on Screened Lattice}\label{std:sub3225}

\noindent
For the simple Levi defect, we can evaluate the temporal index at a discrete set of charge parameters even at finite $N$.
An index weights states by their charges and includes a sign for fermion parity so that supersymmetry can cancel contributions in pairs.
We use the additive variables $(\sigma,T,D_1,D_2)$ of Ref.~\cite{Chen:2023lzq}, with $T$ denoting the parameter called $\tau$ there and $q=\exp(2\pi\mathrm{i}\sigma)$.
Here $D_1,D_2$ are chemical potentials of the index and have a different meaning from the defect orientations labeled $D_a$ earlier.
We evaluate at $D_2=m\sigma$ for integer $m$, keeping $D_1$ generic so the diagonal ambient modes remain regulated as we form the ratio.
The additive Jacobi theta function used here is
\begin{equation}
\theta_0(\sigma\mid z)=\prod_{r=0}^{\infty}
\left(1-\exp(2\pi \mathrm{i}z)q^r\right)
\left(1-\exp(-2\pi \mathrm{i}z)q^{r+1}\right),
\qquad q=\exp(2\pi \mathrm{i}\sigma),\quad |q|<1.
\end{equation}
For fixed $|q|<1$, the product converges locally uniformly in $z$ and defines an entire function of the additive argument.
A ratio can have a pole where its denominator vanishes.
At fixed $q$, the identities for ratios below are therefore meromorphic identities.
The variables $u_i$, with $i=1,\ldots,N$, are gauge holonomies, defined modulo the periods appropriate to the index contour and obeying the SU($N$) determinant-one condition.
The simple Levi singles out one color $i$ and pairs it with the other colors $j\in\{1,\ldots,N\}\setminus\{i\}$.
Summing over which color is singled out gives the $N$ terms in the insertion of Ref.~\cite{Chen:2023lzq}.
\\

\noindent
For $z=u_i-u_j$, $W=z+T-D_1$ and $k=1-m$, each $j\ne i$ contributes
\begin{equation}
\frac{\theta(-z+k\sigma)\theta(W+k\sigma)}
{\theta(z)\theta(-W)}
= \exp\!\left(2\pi \mathrm{i} m(T-D_1)\right)q^{-m(m-1)} .
\end{equation}
Here $\theta(z)=\theta_0(\sigma|z)$, with the nome and theta function defined above.
The equality follows from the quasi-periodicity and reflection identities
\begin{align}
\theta(z+k\sigma)&=(-1)^k\exp(-2\pi \mathrm{i}kz)
q^{-k(k-1)/2}\theta(z),\\
\theta(-z)&=-\exp(-2\pi \mathrm{i}z)\theta(z).
\end{align}
The shift identity holds for every integer $k$, since the elementary shift by $\sigma$ can be iterated forward or backward with $|q|<1$ throughout.
The pair identity first holds off the denominator zeros and then determines the ratio at its removable singularities by continuation.
The insertion is independent of every gauge holonomy before the four-dimensional integral.
\\

\noindent
A shift by the complex period multiplies a theta function by a known factor, a property called quasi-periodicity.
For the shifted factors here, those multipliers give $q^{-k(k-1)}\exp[2\pi\mathrm{i}k(z-W)]$, and reflection of the unshifted factors adds $\exp[2\pi\mathrm{i}(W-z)]$.
Their product depends only on $W-z=T-D_1$, so the difference $u_i-u_j$ of gauge holonomies has disappeared.
Using $1-k=m$ gives the exponential factor $\exp[2\pi\mathrm{i}m(T-D_1)]$ and the power $q^{-m(m-1)}$.
We denote the resulting pair factor by $\mathcal K_m=\exp[2\pi\mathrm{i}m(T-D_1)]q^{-m(m-1)}$ and write $\boldsymbol u=(u_1,\ldots,u_N)$ for the constrained gauge holonomies.
Each selected color has $N-1$ remaining colors, so the complete insertion and its bulk integral factorize as
\begin{align}
\mathcal O_D(\boldsymbol u)
&=\sum_{i=1}^{N}\prod_{\substack{j=1\\ j\ne i}}^{N}\mathcal K_m
=N\mathcal K_m^{N-1},\nonumber\\
\mathcal I_D
&=\int_{\mathcal C_{\rm ind}}\dd\mu_{\rm ind}(\boldsymbol u)\,
\mathcal O_D(\boldsymbol u)
=N\mathcal K_m^{N-1}\mathcal I.
\label{loc19:index-factorization}
\end{align}
The defect multiplies the integrand by the same factor at every point of the gauge-holonomy contour $\mathcal C_{\rm ind}$.
The integral over the common nonsingular contour therefore leaves the bulk index $\mathcal I=\int_{\mathcal C_{\rm ind}}\dd\mu_{\rm ind}$, with the bulk integrand included in $\dd\mu_{\rm ind}$.
Where this integral is finite and nonzero, division gives the following meromorphic expression for the normalized index.
\begin{equation}
\frac{\mathcal I_D}{\mathcal I}=
N\left[\exp\!\left(2\pi \mathrm{i} m(T-D_1)\right)q^{-m(m-1)}\right]^{N-1}.
\label{bdy14:screened-hopf-index}
\end{equation}
We first form the ratio where the bulk integral is finite and nonzero and only then continue $D_1$ to the desired value.
If both original integrals vanish at that value, the continued ratio specifies their normalized answer wherever the continuation exists.
This normalization follows from shifting charge sectors of the elliptic genus, the operation called spectral flow.
A convergent sum over occupation numbers uses a different range of the parameters.
\\

\noindent
For the proposed radial specialization, we set $T=n\sigma$, $q=\exp\!\left(-L/n\right)$ with $L>0$, $D_1\to0$ by the stated meromorphic continuation, and $m=n-(n-1)s_2$.
For integer replicas with screened charges, $n\geq1$ and $m\in\{1,\ldots,n\}$.
The exponential involving $T=n\sigma$ supplies $q^{mn}$, so combining it with $q^{-m(m-1)}$ and multiplying the $N-1$ pair factors gives $Nq^{(N-1)m(n+1-m)}$.
Since $\ln q=-L/n$, the limit of $-L^{-1}\ln(\mathcal I_D/\mathcal I)$ keeps $(N-1)m(n+1-m)/n$ and loses the constant $-\ln N/L$.
At three copies with equal charges, $m=2$ gives $4(N-1)/3$ in this temporal measurement.
Its term linear in $L$ in the logarithm cancels the term from the substituted Casimir energy in the formal product $\exp(-LE_C)\mathcal I_D/\mathcal I$.
Applying that product to evolution between the spatial replica endpoints would additionally require matching the flux background and the overlaps of the states prepared by the caps.

\section{Smooth-Cap Geometry, Scale Response, and Cutoff Limits}\label{app:caplimits}

\noindent
For equally shared charge, enlarging the sphere at fixed angular cap width and narrowing the caps at fixed sphere radius probe two different responses.
In the one-copy limit, the response to the supersymmetric scalar source cancels the ambient-curvature correction, leaving the right-current anomaly coefficient $k_R$ as the entropy coefficient.
At three copies, intrinsic curvature contributes $2k_R/3$ to the logarithm of the inverse cap width in the round reference metric.
To infer the entropy as the caps shrink with the cutoff, we must also determine the remaining response and any cutoff error that survives the replica subtraction.

\subsection{Smooth Sources Reveal Defect Scale Dependence}\label{std:anomaly}

\noindent
Equal charge sharing poses a different measurement problem from the one-charge case in Appendix~\ref{std:localize}.
The two internal planes now receive equal fractions $s_2=s_3=1/2$, so their difference gives left flux $a_L=(n-1)(s_2-s_3)/2=0$ and their sum gives right flux $a_R=(n-1)(s_2+s_3)/2=(n-1)/2$.
Using the one-charge localization background at this splitting would also rotate the defect $D_1$; here we keep its orientation fixed and vary the geometry and applied fields together.
\\

\noindent
The microscopic theory couples four-dimensional $\mathcal N=4$ SU($N$) super Yang--Mills theory to the two-dimensional $(4,4)$ Gukov--Witten gauged linear sigma model of Sec.~\ref{bdy8:microscopic}.
For block sizes $1,N-1$, the surface has a U(1) vector multiplet and $N$ hypermultiplets, each consisting of two $(2,2)$ chiral multiplets with opposite U(1) charges.
The SU($N$) flavor field on the surface is the restriction of a fluctuating four-dimensional field.
The defect-to-empty ratio therefore averages the surface partition function over the surrounding fields, as in Eq.~(\ref{bdy6:conditional-expectation}), and the scalar and stress expectation values below include this coupling.
The intrinsic curvature response can nevertheless be isolated in a specified reference metric because its anomaly coefficient is known for the coupled theory.
\\

\noindent
The variations below keep the surface $D_1$ fixed in the coupled four- and two-dimensional theory.
We write $\mathcal B$ for the complete smooth geometry and $\Sigma$ for the surface supporting the defect.
Ambient indices $\mu,\nu=1,\ldots,4$ and tangential indices $a,b=1,2$ are summed over those ranges when repeated, with measures $\dd^4x$ and $\dd^2y$, respectively.
The two independently adjustable lengths are the microscopic resolution $\epsilon$ and the proper radius $\rho_{\rm cap}$ of each disk that rounds off a cone.
For the round-sphere variation, we differentiate at fixed positive angular width and remove the microscopic cutoff. At the same time, the cap is resolved and then shrunk.
When the cap shrinks with the cutoff in the spatial replica, extracting an entropy coefficient requires a separate matching estimate.
\\

\noindent
Appendices~\ref{std:sub3265} and \ref{std:sub3384} give the scalar and stress insertions on the round sphere and derive the scale anomaly at finite cap width.
Appendices~\ref{std:sub3472} and \ref{std:sub3569} derive the intrinsic-curvature logarithm in a fixed round reference metric and the error estimate for comparing two cap widths.
These results distinguish the response to enlarging the whole sphere from the response to narrowing the caps at fixed sphere radius.
\\

\noindent
In the one-copy limit, the scalar-source and ambient-curvature contributions cancel, leaving the entropy coefficient $k_R$.
At three balanced copies, comparing two cap widths at fixed sphere radius measures a logarithmic slope whose intrinsic-curvature contribution is $2k_R/3$ in the round reference metric.
For a round one-sheet cap, agreement with the predicted entropy coefficient $5k_R/6$ requires the full slope and the replica-subtracted cutoff correction together to give $k_R/3$.

\subsubsection{Infinitesimal Change of Replica Number}

\noindent
The real part of $W_n=\ln(Z_{D,n}/Z_{0,n})$ measures the logarithm of the magnitude of the partition-function ratio with and without the defect on the same smooth $n$-sheet background.
At one copy, the ordinary and supersymmetric backgrounds agree so that the first derivative can be obtained from expectation values on the round sphere.
The Euclidean action $S_{{\rm act},X,n}$ refers to the theory with the defect for $X=D$ and without it for $X=0$.
We hold the field variables, integration domains, cutoffs, and rescaled cap profile fixed, absorbing any variation of the measure into the action.
Differentiating the weight gives $\partial_n\exp(-S_{{\rm act},X,n})=-(\partial_n S_{{\rm act},X,n})\exp(-S_{{\rm act},X,n})$.
Dividing by that sector's partition function gives a normalized mean $\langle\cdot\rangle_{X,n}$, and subtracting the two means gives
\begin{equation}
\partial_n\operatorname{Re}W_n
=-\operatorname{Re}\left[
\left\langle\partial_n S_{{\rm act},D,n}\right\rangle_{D,n}
-\left\langle\partial_n S_{{\rm act},0,n}\right\rangle_{0,n}
\right].
\label{a14:relative-first-variation}
\end{equation}
The insertion includes changes in the metric, gauge fields, scalars, and auxiliary fields along the prescribed family.
Any response identical in the two sectors cancels in Eq.~(\ref{a14:relative-first-variation}).
A bulk field that responds differently when the surface is present survives this subtraction.
\\

\noindent
We denote the sphere radius by $R$, the cutoff length by $\epsilon$, and the angular width of a cap by $\eta$.
At fixed smooth width, $w_n$ is the coefficient of $\ln(R/\epsilon)$, and a prime denotes its derivative with respect to $n$ at one copy.
The ordinary metric response and the additional scalar source can be evaluated separately when $\epsilon\ll\eta R\ll R$.
The integrated intrinsic curvature of the smooth spherical defect is $8\pi$ for every $n$. In contrast, the change of the ambient Weyl curvature gives $w'_{1,{\rm ord}}=d_2/9$ in the shrinking-cap limit.
For the additional scalar source, the normal-plane area element $2\pi r\,\dd r$ multiplies a one-point function proportional to $1/r^2$, producing the radius logarithm.
The integrated curvature source has derivative $-4\pi$ at each of the two tips, and its known scalar coupling gives $w'_{1,{\rm bal}}-w'_{1,{\rm ord}}=-k_R/3$ by Eq.~(\ref{a14:round}).
\\

\noindent
The normalized replica logarithm and its denominator both vanish at $n=1$.
Expanding the numerator to first order before taking the quotient gives
\begin{align}
n\operatorname{Re}W_1-\operatorname{Re}W_n
&=(n-1)\left[\operatorname{Re}W_1
-\left.\partial_n\operatorname{Re}W_n\right|_{n=1}\right]+o(n-1),\nonumber\\
\left[\lim_{n\to1^+}\frac{n\operatorname{Re}W_1-\operatorname{Re}W_n}{n-1}\right]_{\ln(R/\epsilon)}
&=w_1-w'_1(\eta).
\label{a15:one-sheet-replica-limit}
\end{align}
Here the brackets select the coefficient of the radius logarithm, and the smooth cap shrinks after this derivative is taken.
The Euler and ambient-curvature anomaly coefficients for the coupled defect are $b=d_2=3k_R$, with $w_1=b/3$.
The two responses therefore enter the entropy with the signs
\begin{align}
C_{1^+}^{\rm bal}
&=w_1-w'_{1,{\rm ord}}
-\bigl(w'_{1,{\rm bal}}-w'_{1,{\rm ord}}\bigr)\nonumber\\
&=\frac b3-\frac{d_2}{9}+\frac{k_R}{3}=k_R,
\label{bdy4:round-accounting}
\end{align}
The ordinary variation subtracts $d_2/9=k_R/3$ from the round Euler term $b/3=k_R$, and the extra scalar source adds back precisely $k_R/3$.
The required expectation values and anomaly coefficients are known at finite rank. Hence, this cancellation gives the finite-rank entropy coefficient in the stated order of limits.
A first derivative at one copy leaves the cap response at three copies undetermined.

\subsubsection{Scale Response and Cutoff Matching}

\noindent
At any fixed replica number $n>0$, the local scale anomaly of the resolved balanced sphere has $w_n^{\rm smooth}(\eta)=k_R+O_n(\eta^2)$ for the smooth profiles specified in Appendix~\ref{std:sub3384}.
The scalar source cancels the potentially divergent tangent curvature point by point, and the remaining bounded local terms are integrated over caps whose area is of order $R^2\eta^2$.
The Euler term integrates to $b/3=k_R$ independently of width.
This argument controls scaling at fixed angular width, while narrowing the cap can also produce a logarithm in the finite part.
After common power divergences have been subtracted, we set $\delta=\epsilon/R$ and write
\begin{align}
\operatorname{Re}W_n(\delta,\eta)
&=w_n^{\rm smooth}(\eta)\ln(1/\delta)
+B_n\ln(1/\eta)+F_n(\eta)
+\mathcal E_n(\delta,\eta),\nonumber\\
&\hspace{12mm}F_n(\eta)=O(1)\quad\text{as }\eta\downarrow0.
\label{loc2:two-scale-expansion}
\end{align}
The coefficient $B_n$ multiplies the cap logarithm, $F_n$ is bounded at small $\eta$, and $\mathcal E_n$ denotes the remaining cutoff error.
\\

\noindent
For a fixed angular width, removing the cutoff resolves the cap with increasingly many microscopic lengths.
Along the simultaneous path $\eta=c_{\rm match}\delta$ with fixed $c_{\rm match}>0$, the cutoff probes a fixed fraction of the cap radius, so an error estimate at fixed width need not apply.
On this path $\ln(1/\eta)=\ln(1/\delta)-\ln c_{\rm match}$, and the cap term itself adds $B_n$ to the coefficient of $\ln(1/\delta)$.
For example, the plot shows $\mathcal E_{\rm ex}=(\delta/\eta)^2\ln(1/\eta)$, with $\delta$ decreasing from $1/8$ on the right to zero on the left.
At fixed $\eta=1/8$, the numerator becomes $64\delta^2\ln 8$, so its ratio to $\ln(1/\delta)$ tends to zero along the solid curve.
On the dashed curve, $\eta=\delta$ makes the same ratio exactly one.
More generally, for $\eta=c_{\rm match}\delta$ with fixed $c_{\rm match}>0$, the normalized error is $c_{\rm match}^{-2}[1-\ln(c_{\rm match})/\ln(1/\delta)]$ and tends to $c_{\rm match}^{-2}$ as $\delta\downarrow0$.
The example illustrates how a cutoff error can survive when the cap shrinks with the cutoff.
Its coefficient for the interacting defect must be calculated in that theory.
\begin{center}
\includegraphics[width=.94\linewidth]{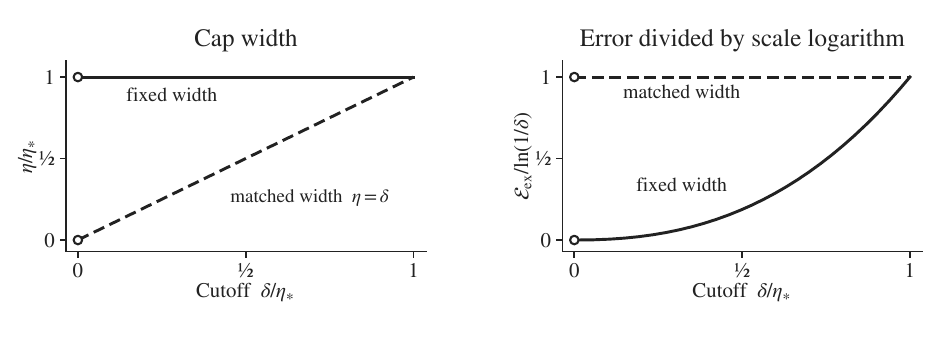}
\end{center}

\noindent
To read off the entropy in a simultaneous limit, we specify widths $\eta_j(\delta)$ on $j\in\{1,n\}$ sheets with $\eta_j(\delta)/\delta$ bounded above and away from zero for fixed $n>1$.
Both cap logarithms then equal $\ln(1/\delta)+O(1)$.
If each cutoff error is $o(\ln(1/\delta))$ along its path, the individual error vanishes upon division by that logarithm.
The bounded finite part vanishes under the same division, and $w_n^{\rm smooth}(\eta)=k_R+O_n(\eta^2)$ tends to $k_R$, giving the individual matched coefficient $w_n^{\rm matched}=k_R+B_n$.
The replica subtraction can have a definite logarithmic slope even when the errors for the two geometries are individually logarithmic, so we retain both terms.
Substituting Eq.~(\ref{loc2:two-scale-expansion}) in the replica subtraction cancels every bounded term after division by $\ln(1/\delta)$ and gives, whenever the indicated limit exists,
\begin{align}
e_n&:=\lim_{\delta\downarrow0}
\frac{\mathcal E_n(\delta,\eta_n(\delta))-n\mathcal E_1(\delta,\eta_1(\delta))}
{\ln(1/\delta)},\nonumber\\
C_n^{\rm matched}&=k_R+\frac{nB_1-B_n-e_n}{n-1}.
\label{cap22:normalized-matching-error}
\end{align}
The two individual errors may be logarithmic even if their replica-subtracted coefficient $e_n$ vanishes.
For a round one-sheet cap ($B_1=0$), the proposed $C_3=5k_R/6$ therefore requires $B_3+e_3=k_R/3$.

\subsubsection{Measuring Three-Copy Cap Response}

\noindent
At fixed $n$, a two-width measurement isolates $B_n$ without involving a simultaneous cutoff limit.
We fix $R$, the reference scale $\mu$, the subtraction convention, and the profile measured in units of the cap width.
At each width, we first remove the cutoff divergences and denote the remaining real logarithm by $G_n(\eta;R,\mu)$.
If $G_n=B_n\ln(1/\eta)+O(1)$, changing the width to $\eta^q$ with fixed $q>1$ increases the logarithmic width variable by $(q-1)\ln(1/\eta)$ and gives
\begin{equation}
B_n=\lim_{\eta\downarrow0}
\frac{G_n(\eta^q;R,\mu)-G_n(\eta;R,\mu)}
{(q-1)\ln(1/\eta)} .
\label{cap15:slope}
\end{equation}
For a bounded remainder $r_n(\eta)=G_n(\eta;R,\mu)-B_n\ln(1/\eta)$, the error in the numerator is $r_n(\eta^q)-r_n(\eta)$.
If both magnitudes are bounded by $K$, their difference has magnitude at most $2K$, so the slope error is at most $2K/[(q-1)\ln(1/\eta)]$.
A common additive constant cancels at finite width, and even a bounded oscillation gives zero slope error in the limit.
For example, $q=2$ compares $\ln(1/\eta)$ with $2\ln(1/\eta)$, so the denominator in Eq.~(\ref{cap15:slope}) is simply $\ln(1/\eta)$.
The slope measures the response of a resolved cap, and obtaining $e_n$ requires information along the simultaneous cutoff path.
\\

\noindent
Changing the inverse-length reference scale from $\mu$ to $\exp(t_\mu)\mu$ changes the renormalized finite logarithm by $t_\mu w_n^{\rm smooth}$ at each width, with $t_\mu$ fixed.
The two-width measurement removes the common part of this shift.
Since $w_n^{\rm smooth}(\eta)=k_R+O_n(\eta^2)$, its contribution to the quotient is
\begin{equation}
\frac{t_\mu\,[w_n^{\rm smooth}(\eta^q)-w_n^{\rm smooth}(\eta)]}
{(q-1)\ln(1/\eta)}
=O_n\!\left(\frac{\eta^2}{\ln(1/\eta)}\right),
\qquad q>1.
\label{bdy4:slope-scale}
\end{equation}
Width-independent finite terms drop out of this measurement, and the scale correction tends to zero.
A width-dependent junction normalization or a change in the state prepared on the cap would instead be a different physical input.
\\

\noindent
One contribution to this slope follows from the surface curvature alone in a fixed round reference metric.
Near each tip the physical metric is $\dd r^2+F(r)^2\dd\vartheta^2$, with proper radius $r$, angular period $2\pi$, and $F(r)\sim nr$ on the cone outside the cap.
A conformal radius $u$ satisfying $\dd\ln u=\dd r/F$ makes the collar length in $\ln u$ equal to $n^{-1}\ln(1/\eta)+O(1)$.
To find the change in the local scale factor, we compare the circumference $2\pi F(r)$ in the physical metric with $4\pi Ru/(1+u^2)$ in the reference metric, fixing the equator at $u=1$.
Writing the ratio as $\exp\sigma$ and differentiating its logarithm gives
\begin{equation}
\exp\sigma=\frac{F(r)(1+u^2)}{2Ru},
\qquad
\frac{\dd\sigma}{\dd\ln u}=\frac{\dd F}{\dd r}-1+\frac{2u^2}{1+u^2}.
\label{loc2:weyl-slope}
\end{equation}
On the collar, $F=nR\sin\theta$ and $\dd r=R\dd\theta$, where $\theta$ is the polar angle.
The derivative $\dd F/\dd r=n\cos\theta$ differs from $n$ by $O(\theta^2)$, whose integral against $\dd\ln u=\dd\theta/(n\sin\theta)$ stays finite at the tip.
The correction $2u^2/(1+u^2)$ is also integrable against $\dd u/u$, leaving constant slope $n-1$ as the source of the logarithm.
\\

\noindent
At the smooth center, the rescaled radial profile $f(x)=x+O(x^3)$ makes the core integrand $(f'-1)^2/f$ of order $x^3$, so its integral stays finite.
The reference-curvature term is finite as well, since a logarithm at a pole is integrable against its round area.
Only the two conical collars then contribute to the Euler logarithm.
The squared slope, multiplied by the angular period, the length, the number of tips, and the anomaly coefficient $b/(24\pi)$, therefore gives
\begin{equation}
B_n^{\rm Euler}=\frac{b(n-1)^2}{6n},
\qquad B_3^{\rm Euler}=\frac{2k_R}{3}.
\label{e15:Bn}
\end{equation}
For a round one-sheet cap and no replica-subtracted cutoff logarithm ($B_1=e_3=0$), Eq.~(\ref{cap22:normalized-matching-error}) gives $C_3^{\rm matched}=k_R-B_3/2$.
Agreement with $5k_R/6$ therefore requires a total $B_3=k_R/3$, half the curvature contribution $2k_R/3$ in this round frame.
The remaining responses must cancel the other half by supplying $-k_R/3$.
The free surface model of Sec.~\ref{std:field} supplies this contribution through its currents. At the same time, the corresponding response of the coupled defect remains to be determined.

\subsection{First Variation of Balanced Smooth-Cap Source}\label{std:sub3265}

\noindent
We start with a single round sphere and vary its opening angle in two experiments.
Both experiments use the same smooth metric and the same defect with zero scalar residue. However, only the balanced experiment adjusts the other fields to preserve supersymmetry.
The difference between the two variations therefore isolates the extra sources at finite coupling.
Curvature acts as a position-dependent mass squared for the six real scalars.
Near a shrinking cap, the concentrated part is $\mathcal R_{\rm sing}/6$ for each ordinary scalar, zero for the two balanced vector scalars, and $\mathcal R_{\rm sing}/4$ for each of the four balanced hypermultiplet scalars.
The scalar couplings follow from the curved-space vector and hypermultiplet actions of Ref.~\cite{Hama:2012bg} and from the bounded auxiliary scalar in the resolved-sphere background of Ref.~\cite{Huang:2014pda}.
We call the relevant combination of scalars $D=\operatorname{Tr}(4\Phi\Phi^\dagger-\sum_{I=1}^4\phi_I^2)$, with Hermitian real fields and a neutral complex vector scalar $\Phi$.
Here $I=1,\ldots,4$ labels real hypermultiplet fields and $a=1,2$ below labels real vector fields, while the trace sums over the $N$ colors of the adjoint matrices.
The subscript $D$ on an expectation value indicates the presence of the surface defect, whereas $D(z)$ inside the expectation denotes the scalar operator just defined.
We need its value only in the round geometry because the change in the concentrated curvature multiplying it is already first order in $n-1$.
In our conventions, the two inputs are
\begin{equation}
\bigl({\cal L}_{\rm bal}-{\cal L}_{\rm ord}\bigr)_{\rm sing}
=-\frac{\mathcal R_{\rm sing}}{12g_{\rm YM}^2}D,
\qquad |z|^2\langle D(z)\rangle_D=\frac{g_{\rm YM}^2}{4\pi^2}k_R .
\end{equation}
The second equality gives the mean value of $D$ at a distance $|z|$ from the defect, using the exact dimension-two correlator of Ref.~\cite{Choi:2024ktc}.
The conversion from its anti-Hermitian scalars to our Hermitian scalars multiplies their quadratic product by minus one.
The resulting positive sign agrees with the Hermitian convention of Ref.~\cite{Drukker:2008wr}.
\\

\noindent
The trace-free scalar combination and the sign of this action difference can be checked directly from the real masses.
We label the two real vector scalars by $\phi_{{\rm v},1},\phi_{{\rm v},2}$ and normalize the neutral complex field as $\Phi=(\phi_{{\rm v},1}+\mathrm{i}\phi_{{\rm v},2})/\sqrt2$.
Cyclicity of the color trace removes its commutator term, so $\operatorname{Tr}(4\Phi\Phi^\dagger)=2\operatorname{Tr}(\phi_{{\rm v},1}^2+\phi_{{\rm v},2}^2)$.
With $M=M_{\rm aux}$ and the real-field kinetic normalization of Eq.~(\ref{bdy8:ambient-action}), the mass differences are
\begin{align}
\Delta m_{\rm vec}^2
&=-\frac M2-\frac{\mathcal R}{6}
=-\frac{\mathcal R+3M}{6},\qquad
\Delta m_{\rm hyp}^2
=\frac{\mathcal R+M}{4}-\frac{\mathcal R}{6}
=\frac{\mathcal R+3M}{12},\nonumber\\
\Delta\mathcal L_{\rm mass}
&=-\frac{\mathcal R+3M}{12g_{\rm YM}^2}
\operatorname{Tr}\left(2\sum_{a=1}^2\phi_{{\rm v},a}^2
-\sum_{I=1}^{4}\phi_I^2\right)
=-\frac{\mathcal R+3M}{12g_{\rm YM}^2}D.
\label{bdy12:scalar-source-normalization}
\end{align}
The two vector fields carry coefficient $+2$ each inside $D$, and the four hypermultiplet fields carry coefficient $-1$ each.
Their sum is zero, so this source measures how the two groups respond differently to curvature.
We denote the curvature concentrated at the tips as the cap shrinks by $\mathcal R_{\rm sing}$.
The auxiliary scalar $M$ stays bounded, leaving only $\mathcal R_{\rm sing}$ in the concentrated part of the mass source.
Because the statistical weight is $\exp(-S)$, a negative variation of the action enters the logarithm of the partition function with a positive sign through $\delta\ln Z=-\langle\delta S\rangle$, as used in Eq.~(\ref{a14:round}).
\\

\noindent
We hold the renormalized defect $D_1$ and its couplings fixed, so varying $n$ changes only the smooth background fields.
At fixed dimensionless cap width $\eta>0$ and profile, we take the derivative at $n=1$ separately in the ordinary and balanced families.
We call the coefficient of $\ln(R/\epsilon)$ in that derivative $w'_1(\eta)$, where $R$ is the sphere radius and $\epsilon$ the ultraviolet cutoff.
\\

\noindent
The physical cap radius is $\rho_{\rm cap}=R\eta c_f(\eta)$, with $c_f$ bounded above and away from zero by Eq.~(\ref{junction:proper-capmetric14}).
After taking the replica derivative, we extract the radius logarithm with $\epsilon\ll\rho_{\rm cap}\ll R$, so that many resolved lengths fit inside the cap.
If the cap radius instead stays proportional to $\epsilon$, a finite term depending on $\eta$ can become a logarithm of the cutoff.
\\

\noindent
The first-variation identity in Eq.~(\ref{a14:relative-first-variation}) uses the normalized means of the complete action derivatives in sectors $D$ and $0$.
Its subtraction cancels terms identical in the two systems and retains the response of fluctuating bulk fields to the surface.
For the ordinary and balanced paths that agree at one copy, the same identity compares their source derivatives in a common round-sphere state.
\\

\noindent
The ordinary and balanced families coincide on the round one-sheet background, where $\mathcal R+3M=0$ and their additional replica gauge and tensor sources vanish.
We define $V_X(\eta)=\left.\partial_n(S_{{\rm act},X,n}^{\rm bal}-S_{{\rm act},X,n}^{\rm ord})\right|_{n=1}$ at fixed regulator and cap profile, with the same sector label $X\in\{D,0\}$ as above.
The common one-sheet measure then gives the first-order response
\begin{align}
S_{{\rm act},X,n}^{\rm bal}-S_{{\rm act},X,n}^{\rm ord}
&=(n-1)V_X(\eta)+O\bigl((n-1)^2\bigr),\nonumber\\*
\left.\partial_n\operatorname{Re}(W_n^{\rm bal}-W_n^{\rm ord})\right|_{n=1}
&=-\operatorname{Re}\left[
\langle V_D\rangle_{D,1}-\langle V_0\rangle_{0,1}\right].
\label{a15:common-round-response}
\end{align}
In one copy, the balanced and ordinary actions coincide within each sector.
Their difference is already proportional to $n-1$, so a first-order change in its averaging measure contributes only at second order.
Eq.~(\ref{a15:common-round-response}) consequently needs only a round-sphere mean in each sector.
At second order, the calculation would also probe correlations and contact terms from coincident insertions.
\\

\noindent
For a smooth test source $J$, a scalar one-point function with $a_D=\lim_{z\to0}|z|^2\langle D(z)\rangle_{D_1}$ gives
\begin{equation}
\left[\int_{\mathcal B}\dd^4x\sqrt g\, J\langle D\rangle_{D_1}\right]_{\ln(R/\epsilon)}
=2\pi a_D\int_\Sigma\dd^2y\sqrt\gamma\,J|_\Sigma .
\label{a14:residue}
\end{equation}
The coordinate $z\in\mathbb C$ lies in the two-plane perpendicular to the defect, and $r=|z|$ is the distance to it.
A ring between $r$ and $r+\dd r$ has area $2\pi r\,\dd r$, while the leading field response on it is $a_D/r^2$.
Thus, an annulus from $r$ to $2r$ contributes the same $2\pi a_DJ|_\Sigma\ln 2$ to the normal integral at every sufficiently small scale, up to integrable corrections.
Integrating these rings between the cutoff $\epsilon$ and a fixed outer radius $r_0$ gives $2\pi a_DJ|_\Sigma\ln(r_0/\epsilon)$.
Near the defect, a smooth source differs from its surface value by $O(r)$, so its correction to $\dd r/r$ gives a finite radial integral.
A choice of value right on the surface can add $c\,\delta^{(2)}(z)$ to the singular field, where $c$ is a finite constant, and the delta function samples $z=0$.
After integration, this adds $c\int_\Sigma\dd^2y\sqrt\gamma\,J$.
Under an overall change of length, the surface area scales as length squared and the source $J$ as inverse length squared, leaving this finite addition independent of scale.
This is the case $\Delta=q=2$ of the distributional one-point anomaly discussed by Ref.~\cite{Herzog:2019rke}, where $\Delta$ is the operator dimension and $q$ is the number of perpendicular directions.
\\

\noindent
The function $1/|z|^2$ gives a logarithmically divergent integral against a source that is nonzero at $z=0$.
A distribution defines its finite action on smooth sources by subtracting this local divergence.
For a smooth compactly supported test source $\varphi_{\rm test}$, we define the extension $\mathcal U_\mu=[1/|z|^2]_\mu$ by
\begin{align}
\langle\mathcal U_\mu,\varphi_{\rm test}\rangle
&:=\lim_{\epsilon\downarrow0}\bigg[
\int_{|z|>\epsilon}\frac{\varphi_{\rm test}(z)}{|z|^2}\,\dd^2z\nonumber\\*
&\hspace{22mm}+2\pi\varphi_{\rm test}(0)\ln(\mu\epsilon)\bigg],\nonumber\\*
\mu\frac{\partial\mathcal U_\mu}{\partial\mu}
&=2\pi\delta^{(2)}(z).
\label{bdy4:distribution-residue}
\end{align}
The inverse length $\mu$ fixes the subtraction scale.
Inside a disk of fixed small radius $r_0$, the constant part of the test source contributes $2\pi\varphi_{\rm test}(0)\ln(r_0/\epsilon)$, whose cutoff dependence cancels the subtraction term.
The rest of the source is $O(|z|)$, giving a convergent radial integral.
A scale derivative therefore measures only the source value at the origin, $2\pi\varphi_{\rm test}(0)$, as expressed by the delta function.
Any finite contact term $c\delta^{(2)}(z)$ with constant $c$ drops out of that derivative.
Applying this result to $J$ at every point of the defect gives Eq.~(\ref{a14:residue}).
\\

\noindent
In the Hermitian conventions of the preceding calculation, $a_D=g_{\rm YM}^2 k_R/(4\pi^2)$~\cite{Drukker:2008wr,Choi:2024ktc}.
The singular action difference has density $-\mathcal R D/(12g_{\rm YM}^2)$.
The Euclidean weight is $\exp(-S)$, so differentiating its logarithm inserts the negative of the action variation and reverses this sign.
The remaining sign comes from the geometry, since the two intersections together give $\int_\Sigma\dd^2y\sqrt\gamma\,\partial_n\mathcal R_{\rm cap}|_1=-8\pi$ in the shrinking-cap limit.
\\

\noindent
A circle at proper distance $r$ from the center of a cap has circumference $2\pi F_n(r)$.
At the smooth center its slope is $2\pi$, while on the matching cone the slope tends to $2\pi n$.
We can compute the total curvature from this change in slope.
In the metric $\dd r^2+F_n(r)^2\dd\vartheta^2$, the cap covers $0\le r\le r_{\rm out}$ with $0\le\vartheta<2\pi$ periodic, $F_n'(0)=1$, and $F_n'(r_{\rm out})=n+o(1)$ as the outer radius shrinks.
The curvature $\mathcal R_{(2)}=-2F_n''/F_n$ is multiplied by $F_n$ in the area measure, leaving
\begin{equation}
\int_{\rm cap}\dd^2y\sqrt\gamma\,\mathcal R_{(2)}
=-4\pi\int_0^{r_{\rm out}}F_n''(r)\,\dd r
=4\pi(1-n)+o(1).
\label{bdy4:cap-curvature}
\end{equation}
At an orthogonal intersection, the singular geometry is a curved tangent plane times a flat normal plane.
Any bounded mixed curvature integrates to zero as the cap area shrinks.
To differentiate at one copy, we keep the angular edge $\theta=\eta$ fixed.
At this edge, $F_n=nR\sin\theta$ and $\dd r=R\dd\theta$ give $F'_n=n\cos\eta$, so the integrated intrinsic curvature is $4\pi(1-n\cos\eta)$ per cap.
Its derivative, $-4\pi\cos\eta$, includes a variation in area, whereas the one-sheet scalar insertion uses the round area element.
Their difference is the integral of $(\partial_n\sqrt\gamma)_{n=1}\mathcal R_{(2)}|_{n=1}$.
For a fixed rescaled profile, the fractional area variation is bounded, the round curvature is $2/R^2$, and each cap has area $O(R^2\eta^2)$.
The area correction and the integrated derivatives of bounded mixed curvatures are thus $O(\eta^2)$.
Each tip leaves $-4\pi$ as $\eta\downarrow0$, giving $-8\pi$ for the pair.
All other relative scalar sources stay bounded in the shrinking cap~\cite{Huang:2014pda,Hama:2012bg}.
The balanced SU(2) connection probes a current that transforms nontrivially under the unbroken SO(4) of $D_1$, so its round one-point function vanishes.
The linear auxiliary tensors likewise carry nonzero internal weights.
For a smooth source vanishing at $n=1$, a term quadratic in that source has zero first derivative.
Eq.~(\ref{a14:residue}) therefore yields
\begin{equation}
\lim_{\eta\downarrow0}
[w'_{1,{\rm bal}}(\eta)-w'_{1,{\rm ord}}(\eta)]
=\frac{2\pi a_D}{12g_{\rm YM}^2}(-8\pi)=-\frac{k_R}{3}.
\label{a14:round}
\end{equation}
\\

\noindent
The scalar first variation can also be integrated before either cutoff is removed.
The round-sphere metric is $ds^2=R^2(\dd\theta^2+\sin^2\theta\,\dd\tau^2+\cos^2\theta\,\dd\Omega_2^2)$, where $0\le\theta\le\pi/2$, $0\le\varphi\le\pi$ is the polar angle on the last sphere, and both azimuthal angles have period $2\pi$.
The entangling sphere lies at $\theta=0$, and the two branches of the defect lie at $\varphi=0$ and $\varphi=\pi$.
Here $z=R\cos\theta\sin\varphi$ denotes a nonnegative distance from the ambient point to the three-plane of the defect, so the conformal one-point function is $a_D/z^2$.
The cutoff $z\ge\epsilon$ excludes a neighborhood of each branch, whereas the restriction $\theta<\eta<\pi/2$ limits where the axisymmetric source $J(\theta)$ acts.
With both restrictions in place, the integral is
\begin{equation}
I_J=8\pi^2 R^2 a_D \int_0^\eta d\theta\,\sin\theta\,J(\theta)
\operatorname{arcosh}\!\left(\frac{R\cos\theta}{\epsilon}\right).
\label{a14:exactcut}
\end{equation}
Here $\epsilon<R\cos\eta$.
\\

\noindent
The definition $\operatorname{arcosh}x=\ln(x+\sqrt{x^2-1})$ for $x\ge1$ makes the logarithm in the normal integral explicit.
With $x=\epsilon/(R\cos\theta)$, the allowed angles contribute $\int_{\arcsin x}^{\pi-\arcsin x}\dd\varphi/\sin\varphi=2\operatorname{arcosh}(1/x)$ in Eq.~(\ref{a14:exactcut}).
The factor of two counts the two ends, and each azimuthal integral supplies $2\pi$.
Throughout the cap the argument is at least $R\cos\eta/\epsilon$, so $\operatorname{arcosh}x=\ln(2x)+O(x^{-2})$ applies uniformly as $\epsilon/R$ vanishes.
The logarithm at angle $\theta$ equals the common $\ln(2R/\epsilon)$ plus $\ln\cos\theta=O(\eta^2)$.
To control the integral of this correction, we keep the rescaled source profile fixed with bounded total variation, as for a monotone profile.
Writing $g_{\theta\theta}=R^2[1+2(n-1)u_\eta(\theta)+\cdots]$ gives $R^2\partial_n\mathcal R|_1=2(\cot\theta-2\tan\theta)u_\eta'+O(u_\eta)$ on the collar.
The area weight $\sin\theta$ cancels the potential $1/\theta$ singularity, so $R^2\int_0^\eta\sin\theta\,|\partial_n\mathcal R|_1\,\dd\theta$ stays bounded even as the peak curvature grows.
Multiplying this bound by the uniform $O(\eta^2+\epsilon^2/R^2)$ correction to the angular kernel in Eq.~(\ref{a14:exactcut}) bounds its contribution to the scalar variation.
A uniformly bounded dimension-two auxiliary source contributes at most $O(\eta^2\ln(R/\epsilon))$, including a source that varies over the last sphere.
For this tubular cutoff, the separated scalar insertion thus produces no additional unsuppressed $\ln(1/\eta)$ even if $\eta$ scales with $\epsilon/R$.
\\

\noindent
We can use the same order of limits to calculate the change due to the ordinary metric alone.
The smooth defect has the topology of a sphere for every $n$, so its integrated scalar curvature stays $8\pi$ as we vary the opening at its poles.
Another curvature measures how the surrounding four-dimensional geometry departs locally from a conformally flat one.
At an orthogonal intersection, the leading geometry is the product of the curved tangent two-plane and a flat normal two-plane.
The component of the ambient Weyl curvature along the defect then contracts to $W_{ab}{}^{ab}=\mathcal R_{\rm cap}/3$.
In the convention $w=(24\pi)^{-1}\int_\Sigma\dd^2y\sqrt\gamma\,(b\mathcal R_\Sigma-d_2 W_{ab}{}^{ab} +\ldots)$, the Euler term has zero first replica derivative because its integral is topological~\cite{Jensen:2018rxu}.
The Weyl term instead combines its coefficient $-d_2/(24\pi)$, the tangent contraction factor $1/3$, and the two-cap curvature variation $-8\pi$ from Eq.~(\ref{bdy4:cap-curvature}), giving
\begin{equation}
\lim_{\eta\downarrow0}w'_{1,{\rm ord}}(\eta)
=-\frac{d_2}{24\pi}\frac13(-8\pi)=\frac{d_2}{9}.
\label{a15:ordinary-geometric-response}
\end{equation}
The quadratic trace-free extrinsic-curvature term has zero first derivative because the round surface is totally geodesic.
The vanishing exterior Weyl curvature and the bounded mixed-curvature corrections leave precisely the cap contribution displayed in \mbox{Eq.}~(\ref{a15:ordinary-geometric-response}).
\\

\noindent
At fixed smooth width, the replica expansion in Eq.~(\ref{a15:one-sheet-replica-limit}) combines the round logarithm with the negative of its first source derivative.
The round Euler term gives $w_1=b/3$, and the coefficients satisfy $b=d_2=3k_R$ at finite rank.
The scalar insertion in Eq.~(\ref{a14:round}) and the ordinary variation in Eq.~(\ref{a15:ordinary-geometric-response}) contribute equally and oppositely to Eq.~(\ref{bdy4:round-accounting}).
\\

\noindent
At a fixed cap width $\eta$, the term $B_n\ln(1/\eta)$ stays finite as the microscopic cutoff is removed.
If the physical cap radius $\eta R$ is proportional to $\epsilon$, that same term becomes $B_n\ln(R/\epsilon)$ plus a constant.
It adds $B_n$ to the measured scale coefficient provided the residual cutoff error supplies no further logarithm.
The three-copy entropy thus also depends on how the two cutoffs are tied together and how the junction is prepared, including any independent scale dependence assigned to its normalization.

\subsection{Local Scale Anomaly at Fixed Resolving Radius}\label{std:sub3384}

\noindent
We now enlarge the whole geometry while keeping the cap's angular width $\eta$, the dimensionless couplings, and the orientation and zero scalar residue of $D_1$ fixed.
The coefficient $w_n^{\rm smooth}(\eta)$ records the resulting logarithmic change in the defect-to-empty ratio.
To identify all local terms that can contribute, we assume that the defect regulator respects gauge symmetry and that its real scale anomaly is a gauge-invariant local polynomial in the smooth physical sources and their derivatives, analytic at zero source.
The orientation is transported without change by the background connection, and we introduce no independent sources on the defect or at its intersections.
The resulting prediction applies when these sources exhaust those of the regulated defect.
\\

\noindent
A Weyl rescaling changes the local unit of length in the metric.
A local scale anomaly expresses the resulting logarithmic response as an integral of densities built from the fields and the geometry at each point.
The defect selects an internal plane.
A change of internal basis must carry that plane and the applied fields together to describe the same system, so we assign a transformation law to the fixed orientation, often called a spurion.
Analyticity at zero source rules out expressions that become singular when the external fields are turned off.
Assuming no independent source at either intersection also excludes a freely chosen local term there, a restriction that the number $k_R$ alone cannot impose.
We take the balanced smooth supergravity background of Ref.~\cite{Huang:2014pda} and a positive, bounded fixed-shape resolving profile, at each fixed $0<n<\infty$.
\\

\noindent
For the real integrated scale anomaly, the geometric terms surviving on this surface are $(b\mathcal R_\Sigma-d_2W_{ab}{}^{ab})/(24\pi)$.
The surface is fixed by a rotation of the two normal directions. It is totally geodesic, so its extrinsic curvature vanishes.
Its normal connection is flat, and the warped metric has zero parity-odd curvature contraction with two distinct tangent and two distinct normal indices.
The balanced scalar masses add $-(\mathcal R+3M)D/(12g_{\rm YM}^2)$ to the action relative to the ordinary masses.
The vector and hypermultiplet masses squared are $-M/2$ and $(\mathcal R+M)/4$, respectively, where $\mathcal R$ is the four-dimensional scalar curvature~\cite{Hama:2012bg}.
The insertion of $D$ contributes $2\pi a_D/(12g_{\rm YM}^2)=k_R/(24\pi)$ times its external source to the scale anomaly.
This source already has the required mass dimension two, so no higher power of it can appear in a local polynomial density of that dimension.
The terms quadratic in the bounded auxiliary tensors are estimated below.
Combining the scalar source with the ambient curvature gives
\begin{equation}
\frac{k_R}{24\pi}\bigl(\mathcal R-3W_{ab}{}^{ab}+3M\bigr),
\label{a14:alldensity}
\end{equation}
using $d_2=3k_R$.
\\

\noindent
The balanced connection rotates fields within an unbroken SU(2), so a local anomaly density must be unchanged by a change of basis in this group.
A term linear in its field strength would pick one internal direction, and SU(2) has no invariant linear functional to make that choice.
This rules out a linear term for either a tangential or a normal field-strength component, and a bare gauge potential is gauge dependent.
The dimension-one tensor sources $T,\bar T$ and their covariant derivatives carry nonzero charge under the independent rotation of the neutral scalar plane, U(1)$_r$.
At zero residue, the regulator preserves this rotation, so only neutral combinations such as a quadratic product of oppositely charged sources can contribute.
The explicit smooth background fields of Ref.~\cite{Huang:2014pda} obey $T,\bar T=O(R^{-1})$ and $M=O(R^{-2})$ uniformly in the collar for fixed $n$; outside it $T=\bar T=0$, $M=-4/R^2$.
Hence all such quadratics have integral $O(\eta^2)$.
Any dimensionless defect-orientation spurion is covariantly constant since this SU(2) acts in its stabilizer.
This solution turns on no independent U(1)$_r$ gauge curvature or position-dependent marginal coupling.
\\

\noindent
The scale response is dimensionless, while a defect area element scales as length squared.
Its local density must therefore have mass dimension two, which permits a dimension-two scalar to enter linearly.
A dimension-one tensor can enter in a product of two tensors or with one derivative. However, a single tensor retains its nonzero internal charge even after differentiation.
The product of tensors with opposite charges is neutral and can contribute.
Gauge invariance allows a linear gauge-field contribution only through a field strength, and unbroken SU(2) supplies no invariant linear contraction of that field strength here.
The geometric candidates are the intrinsic scalar curvature, the tangential contraction of ambient Weyl curvature, and the square of the trace-free extrinsic curvature.
The last measures bending of the surface in the surrounding space and vanishes on this totally geodesic defect.
This counting assumes no further defect source or dimensionless spurion with a nonzero covariant derivative.
\\

\noindent
We can see the curvature cancellation in a frame whose first direction measures proper radial distance $t$.
The metric is $ds^2=dt^2+a^2d\tau^2+c^2d\Omega_2^2$, with $dt=f\,d\theta$, $a=nR\sin\theta$, and $c=R\cos\theta$.
The sectional curvature $K_{ij}$ measures curvature in the two-plane spanned by orthonormal directions $i$ and $j$, with $i,j\in\{t,\tau,\hat s_1,\hat s_2\}$ and $i\ne j$.
The defect lies along $(t,\tau)$, and $s$ denotes either one of the two perpendicular sphere directions, with no sum over $s$.
The contraction of the ambient Weyl curvature along the defect gives
\begin{align}
\mathcal R-3W_{ab}{}^{ab}
&=6(K_{ts}+K_{\tau s})\nonumber\\
&=\frac{12}{f^2}-\frac{6\tan\theta\, f'}{f^3},
\qquad f'=\frac{df}{d\theta}.
\label{a14:allcancel}
\end{align}
Here $K_{ts}=-\ddot c/c$ and $K_{\tau s}=-\dot a\dot c/(ac)$; dots denote $t$ derivatives.
The potentially singular $f'\cot\theta$ terms cancel pointwise.
\\

\noindent
The cancellation follows directly from the sectional-curvature decomposition.
If $A=K_{t\tau}$, $B_s=K_{ts}$, $C_s=K_{\tau s}$ and $D_s$ is the curvature of the sphere two-plane, then
\begin{equation}
\mathcal R=2(A+2B_s+2C_s+D_s),\qquad
W_{ab}{}^{ab}=\frac23(A+D_s-B_s-C_s).
\end{equation}
The tangent-plane curvature $A=-\ddot a/a$ can grow as the cap shrinks.
Its coefficient in $\mathcal R-3W_{ab}{}^{ab}$ is $2-3(2/3)=0$, and the coefficient of the sphere-plane curvature $D_s$ vanishes in the same way.
The cancellation takes place at each point, leaving only $6(B_s+C_s)$ from planes with one direction along the defect and the other perpendicular to it.
Using $\dd/\dd t=f^{-1}\dd/\dd\theta$ to differentiate $c=R\cos\theta$ and $a=nR\sin\theta$ gives $B_s=f^{-2}-\tan\theta f'/f^3$ and $C_s=f^{-2}$, as in Eq.~(\ref{a14:allcancel}).
For a fixed-shape profile on $\theta<\eta$, $\tan\theta f'/f$ is bounded at fixed $n$.
Outside, Eq.~(\ref{a14:allcancel}) is $12/R^2$ and cancels $3M$ exactly.
The induced area of both polar caps is $O(R^2\eta^2)$, while $\int_\Sigma\dd^2y\sqrt\gamma\, \mathcal R_\Sigma=8\pi$.
It follows that
\begin{equation}
\lim_{\eta\downarrow0}w_n^{\rm smooth}(\eta)=\frac b3=k_R .
\label{a14:alllocal}
\end{equation}
\\

\noindent
We can bound the finite-width correction in Eq.~(\ref{a14:alllocal}) by keeping the shape of the cap fixed in units of its width.
For $f(\theta)=R\widehat f_n(\theta/\eta)$, we assume $0<m_n\le\widehat f_n\le M_n$ and $|\widehat f_n'|\le L_n$, with constants independent of $\eta$ at the chosen $n$.
A derivative with respect to $\theta$ then brings down $1/\eta$, which is compensated by the factor $\tan\theta$ on $0\le\theta\le\eta$,
\begin{equation}
\left|\frac{\tan\theta\,f'}{f^3}\right|
\le\frac{L_n}{R^2m_n^3}\frac{\tan\eta}{\eta},
\qquad 0\le\theta\le\eta.
\label{loc2:cap-bound}
\end{equation}
After the cancellation in Eq.~(\ref{a14:alldensity}), the remaining local densities on each cap, including the allowed tensor-source squares, are bounded by $K_n/R^2$ for small $\eta$.
Their total integration area shrinks as $R^2\eta^2$, so they can change the scale coefficient by at most a constant times $\eta^2$.
Outside the caps the combination $\mathcal R-3W_{ab}{}^{ab}+3M$ vanishes.
The Euler contribution is exactly $b/3$ because the surface is a smooth sphere of Euler characteristic two.
This gives $w_n^{\rm smooth}(\eta)=k_R+O_n(\eta^2)$ and a smooth entropy coefficient tending to $k_R$ for each fixed $n\ne1$, with an error constant that may depend on $n$.
To compare with the singular replica, suppose the finite part of the normalized logarithm has $B_n\ln(1/\eta)+O(1)$ with $B_1=0$, and the microscopic matching supplies no further logarithm.
Matching the two scales at $\eta R\propto\epsilon$ would then give $w_n^{\rm matched}=k_R+B_n$.
At balance, the prescription of Ref.~\cite{Huang:2026gqx} gives $C_n^{\rm anom}=k_R[1-(n-1)/(4n)]$.
Since $w_n=nw_1-(n-1)C_n$, consistency requires
\begin{equation}
B_n^{\rm required}=\frac{k_R(n-1)^2}{4n},\qquad
B_3^{\rm required}=\frac{k_R}{3}.
\label{a14:matching}
\end{equation}
Near one copy, the required cap term is proportional to $(n-1)^2$, so its first derivative vanishes in agreement with Eq.~(\ref{a14:round}).
\\

\noindent
The same requirement can be read backward from the entropy normalization.
The one-sheet result fixes $w_1=k_R$.
The proposed balanced entropy would therefore require the joined amplitude to have coefficient
\begin{equation}
nw_1-(n-1)C_n^{\rm anom}
=nk_R-(n-1)k_R\left(1-\frac{n-1}{4n}\right)
=k_R+\frac{k_R(n-1)^2}{4n}.
\end{equation}
The first $k_R$ comes from enlarging the smooth sphere at fixed angular width.
If cutoff matching contributes no logarithm, the excess must come from narrowing the coupled cap.
It begins at $k_R(n-1)^2/4+O((n-1)^3)$, so the first derivative at one copy misses it.
Determining it at three copies requires the full cap amplitude or an equivalent junction calculation with the specified sources and cutoff corrections.
\\

\noindent
The two-width expansion in Eq.~(\ref{loc2:two-scale-expansion}) separates the radius logarithm, the cap logarithm, the bounded finite part, and the remaining cutoff error.
Along $\eta=c_{\rm match}\delta$ with $c_{\rm match}>0$, the cap logarithm equals $\ln(1/\delta)-\ln c_{\rm match}$.
The example $\mathcal E_{\rm ex}=(\delta/\eta)^2\ln(1/\eta)$ plotted in Appendix~\ref{std:anomaly} gives a limiting normalized error $c_{\rm match}^{-2}$ on this path, although its fixed-width limit vanishes.
An error estimate uniform at a fixed fraction of cap width is thus a separate condition on the coupled calculation.
\\

\noindent
A fixed number of microscopic cutoff lengths may fit across each cap even when its angular width changes with the metric profile.
If the cap measures $\kappa\epsilon$ in proper length for a fixed $\kappa>0$, Eq.~(\ref{junction:proper-capmetric14}) gives $\eta c_f(\eta)=\kappa\delta$.
For fixed $n$, suppose $0<c_{f,-}\leq c_f(\eta)\leq c_{f,+}<\infty$.
Then $\eta/\delta$ remains between $c_-=\kappa/c_{f,+}$ and $c_+=\kappa/c_{f,-}$, although it may vary from one cap width to the next.
An error estimate that covers all such paths bounds the largest normalized error among these ratios,
\begin{equation}
\lim_{\delta\downarrow0}\sup_{c\in[c_-,c_+]}
\frac{|\mathcal E_n(\delta,c\delta)|}{\ln(1/\delta)}=0,
\qquad 0<c_-\leq c_+<\infty.
\label{a17:proper-cutoff-matching}
\end{equation}
When $\eta/\delta$ stays in this interval, $\ln(1/\eta)=\ln(1/\delta)-\ln(\eta/\delta)$ differs from the cutoff logarithm by a bounded term.
Eq.~(\ref{loc2:two-scale-expansion}) then gives coefficient $k_R+B_n$ whenever the error on the chosen path grows more slowly than the logarithm.
Eq.~(\ref{a17:proper-cutoff-matching}) bounds all ratios in the interval at once.
A bound along the actual path also suffices, but checking just one constant ratio does not control a varying ratio.
The prescribed ratio depends on the profile on each of the one-sheet and $n$-sheet geometries.
\\

\noindent
We first impose the separate matching estimates on both terms of the replica normalization.
We keep $B_1$ in the subtraction to see which part of a cap logarithm is repeated on each independent sheet.
For the round one-sheet preparation used here, the width drops out and $B_1=0$.
For fixed $n>1$, inserting Eq.~(\ref{loc2:two-scale-expansion}) into $\operatorname{Re}\ln\mathfrak R_n=\operatorname{Re}W_n-n\operatorname{Re}W_1$ along $\eta=c_{\rm match}\delta$ gives
\begin{align}
\operatorname{Re}\ln\mathfrak R_n
&=\bigl[(1-n)k_R+B_n-nB_1\bigr]\ln(1/\delta)
+o\bigl(\ln(1/\delta)\bigr),\nonumber\\
C_n^{\rm matched}
&=k_R+\frac{nB_1-B_n}{n-1}.
\label{a14:matched-replica-subtraction}
\end{align}
Dividing by the growing logarithm removes the bounded finite parts and the constants $-B_n\ln c_{\rm match}$, and the smooth correction of order $\eta^2$ also vanishes on this path.
With a round one-sheet cap, Eq.~(\ref{a14:matched-replica-subtraction}) gives $C_3^{\rm matched}=k_R-B_3/2$, so reaching $5k_R/6$ requires the coupled cap to contribute $B_3=k_R/3$.
In comparison to the free reference, the difference between the two cap coefficients must vanish, as Eq.~(\ref{junction:residualdecomposition14}) shows.
{The same replica subtraction applies to the nonzero scalar cap multipliers $F_j^{\rm cap}$ on $j\in\{1,n\}$ sheets in Eq.~(\ref{junction:identitylogshift}).
Their contribution to $\operatorname{Re}\ln\mathfrak R_n$ is $\ln|F_n^{\rm cap}/(F_1^{\rm cap})^n|$, which is $O(1)$ if the modulus of this ratio stays bounded above and away from zero.
An upper bound alone allows the ratio to decay as a power of the cutoff and to change the logarithmic coefficient.}
\\

\noindent
The entropy involves a difference between the $n$-sheet error and $n$ copies of the one-sheet error.
These errors can cancel even if each one is appreciable.
We can therefore test a weaker condition directly on their difference along the prescribed cutoff trajectory.
For $j\in\{1,n\}$ at fixed $n>1$, we denote by $\eta_j(\delta)$ the width prescribed on the $j$-sheet geometry, with $\eta_j(\delta)/\delta$ bounded above and away from zero as $\delta\downarrow0$.
We then get $\ln[1/\eta_j(\delta)]=\ln(1/\delta)+O(1)$ on both geometries, so all bounded terms in Eq.~(\ref{loc2:two-scale-expansion}) vanish after division by $\ln(1/\delta)$.
When the normalized difference of cutoff errors has a limit, its value $e_n$ enters the entropy through Eq.~(\ref{cap22:normalized-matching-error}).
For example, suppose the one-sheet error contains $c\ln(1/\delta)$ and the three-sheet error contains $(3c+d)\ln(1/\delta)$, with real constants $c,d$ and all remaining errors smaller than the logarithm.
The three repeated copies of $c$ cancel, leaving $e_3=d$ and an entropy shift $d/(1-3)=-d/2$.
More generally, Eq.~(\ref{a14:matched-replica-subtraction}) follows if the subtracted error at the specified $n>1$ grows more slowly than $\ln(1/\delta)$.
Which terms recur independently on each sheet is a property of the regulated preparation of the coupled defect.

\subsection{Intrinsic Curvature Enters Coupled Surface Entropy}\label{std:sub3472}

\noindent
Curvature intrinsic to the defect gives one computable part of the response to narrowing a cap.
At each nonzero width $\eta$, we choose coordinates in which the intrinsic metric is a round metric $\hat\gamma$ of radius $R$ multiplied by a local scale factor, $\gamma=\exp(2\sigma)\hat\gamma$.
This choice is called uniformization, and placing the reflection equator at unit stereographic radius fixes the remaining axial dilation.
The field $\sigma$ extends smoothly off the surface.
Integrating the Euler term in the defect trace anomaly~\cite{Jensen:2018rxu} as the metric moves from $\hat\gamma$ to $\gamma$ along $\gamma_t=\exp(2t\sigma)\hat\gamma$ gives
\begin{equation}
{\cal W}_b=\frac{b}{24\pi}\int_\Sigma\dd^2y\sqrt{\hat\gamma}\,
\big[(\hat\nabla\sigma)^2+\hat{\mathcal R}\sigma\big].
\label{e15:W}
\end{equation}
A constant $\sigma$ gives $b\sigma/3$ on the sphere, fixing the sign in the convention for $w_1$.
Here $b=3k_R$ is the Euler anomaly of the coupled surface.
\\

\noindent
To compute the Euler contribution, we increase the local scale factor continuously from $1$ to $\exp(\sigma)$, using $\exp(t\sigma)$ with $0\le t\le1$.
The accumulated change in the logarithm is called the Euler--Weyl cocycle $\mathcal W_b$.
At parameter $t$ the curvature density is $\sqrt{\gamma_t}\mathcal R[\gamma_t]=\sqrt{\hat\gamma}(\hat{\mathcal R}-2t\hat\nabla^2\sigma)$.
Multiplying by the local rescaling rate $\sigma$ and integrating in $t$ gives $\hat{\mathcal R}\sigma-\sigma\hat\nabla^2\sigma$.
Integration by parts on the closed sphere turns the last term into the squared gradient in Eq.~(\ref{e15:W}).
\\

\noindent
The coupled defect can exchange stress with its surroundings.
Even so, its anomaly coefficient $b=3k_R$ fixes the intrinsic Euler contribution in our round reference metric.
Rescaling the surface also changes the surrounding geometry and the scalar and tensor sources.
After subtracting the Euler contribution from the full normalized logarithm, the remainder contains those responses and their contact terms.
\\

\noindent
Near either tip, we write the physical metric as $dr^2+F(r)^2d\vartheta^2$, with $\vartheta$ of period $2\pi$ and $r$ measured in proper length.
We define a conformal radius $u$ by $\dd\ln u=\dd r/F$, so the radial and angular parts of the metric have the same local length scale in the coordinates $(\ln u,\vartheta)$.
In the conical collar $F\sim nr$, doubling the proper radius adds $(\ln 2)/n$ to $\ln u$ to leading order.
From the cap edge to a fixed exterior radius there are therefore $n^{-1}\ln(1/\eta)+O(1)$ units of length in $\ln u$.
The slope $\dd\sigma/\dd\ln u$ approaches $n-1$ on this collar, so each unit of length supplies the same leading contribution to the integral of the squared gradient.
In the smooth core, $F=\rho f(r/\rho)$ with $\rho=\eta R$ and $f(x)=x+O(x^3)$ at the center, and rescaling by $\rho$ gives a finite integral.
The reference-curvature term also stays finite because $\ln u$ is integrable against the round area near a pole.
The explicit uniformizing coordinate and the uniform cap estimates are given below Eq.~(\ref{cap15:polyakov}).
The Dirichlet term is the integral of the squared gradient of $\sigma$.
In the fixed round frame, the logarithm comes from the long interval in $\ln u$ between the cap edge $u_{\rm in}=u(\eta)$ and a fixed exterior angle $u_{\rm out}=u(\theta_0)$ with $\theta_0>\eta$.
Each collar contributes $2\pi\int_{\ln u_{\rm in}}^{\ln u_{\rm out}}(\partial_{\ln u}\sigma)^2\dd\ln u$, whose leading term is its angular period $2\pi$ times the squared slope $(n-1)^2$ times the length $\ln(1/\eta)/n$.
The two collars have weight $b/(24\pi)$ each, which gives the coefficient in Eq.~(\ref{e15:Bn}).
\\

\noindent
We can calculate the collar contribution by reading the local scale factor directly from the angular lengths in the two metrics.
In the stereographic radial coordinate $u$ centered at a tip, the reference metric is $\hat\gamma=4R^2(\dd u^2+u^2\dd\vartheta^2)/(1+u^2)^2$.
A circle at $u$ has circumference $4\pi R u/(1+u^2)$ in the reference metric and $2\pi F(r)$ in the physical metric.
The circumference ratio and its radial derivative give Eq.~(\ref{loc2:weyl-slope}) in Appendix~\ref{std:anomaly}.
On the exterior collar, $F=nR\sin\theta$ and $\dd r=R\dd\theta$, so $\dd F/\dd r=n+O(\theta^2)$ and $\dd\ln u=\dd\theta/(n\sin\theta)$.
The $O(\theta^2)$ correction to the slope has a bounded integral because $\int_\eta^{\theta_0}\theta^2\dd\theta/\theta$ stays finite at fixed $\theta_0$.
The $u^2$ correction is likewise integrable against $\dd u/u$, so the constant slope $n-1$ fixes the logarithm in Eq.~(\ref{e15:Bn}).
In the core, setting $x=r/\rho_{\rm cap}$ and $F=\rho_{\rm cap}f(x)$ leaves a dimensionless integral proportional to $\int_0^{x_{\rm core}}(f'-1)^2\dd x/f(x)$ at fixed $x_{\rm core}$.
Smoothness gives $f(x)=x+O(x^3)$ and $f'(x)-1=O(x^2)$, so the core integrand is $O(x^3)$ and adds no logarithm.
Fixing the equator bounds the outer scale factor and keeps the reference-curvature contribution finite.
Subtracting this intrinsic Euler response $\mathcal W_b$ from the full normalized logarithm leaves the ambient, source and junction responses, without assuming how those terms transform under rescaling.
{For $B_1=0$ and $e_3=0$, the target $C_3=5k_R/6$ therefore requires $B_3^{\rm rem}=B_3-B_3^{\rm Euler}=k_R/3-2k_R/3=-k_R/3$ in this frame.
With a nonzero replica-subtracted error coefficient $e_3$, Eq.~(\ref{cap22:normalized-matching-error}) instead fixes $B_3^{\rm rem}+e_3=-k_R/3$ for the same target.}
The corresponding current term can be computed in an isolated two-dimensional model.
The four-dimensional remainder includes additional responses.
\\

\noindent
At a general replica number, the same subtraction yields a required remainder coefficient
\begin{equation}
B_n^{\rm rem,required}
=B_n^{\rm required}-B_n^{\rm Euler}
=-\frac{k_R(n-1)^2}{4n},
\qquad b=3k_R.
\label{loc2:required-remainder}
\end{equation}
Both terms in the subtraction use the same round reference metric.
At three copies, the curvature supplies $2k_R/3$, whereas the proposed total is $k_R/3$.
Agreement would require the rest of the coupled response to remove $k_R/3$ under the stated matching conditions, and its value still has to be calculated.
Changing the reference metric can shift a contribution between the two terms, so the same frame must be used to compare the coupled and free theories.

\subsection{Round Stress Response and Cap Radius}\label{std:sub3515}

\noindent
A change of metric probes the stress tensor, which measures how the system responds to stretching or compressing its geometry.
This provides an independent way to check whether an infinitesimal change in the number of sheets changes the logarithm of the cap width.
At $n=1$, we take the geometry to be round for every width $\eta$.
The coefficient $t_D$ measures the stress expectation away from the defect after we subtract the corresponding empty-background expectation.
In the same round coordinates as Eq.~(\ref{a14:exactcut}), we set $z=R\cos\theta\sin\varphi$ and let $e_\psi$ be the unit azimuthal normal vector to the defect.
Conformal invariance gives
\begin{equation}
\langle T^\mu{}_\nu\rangle_D-\langle T^\mu{}_\nu\rangle_0
=\frac{t_D}{z^4}(\delta^\mu{}_\nu-4 e_\psi^\mu e_{\psi\nu}).
\label{cap15:stress}
\end{equation}
Away from the defect, rescaling $ds^2$ by $z^{-2}$ gives the product of unit hyperbolic three-space $\mathbb H^3$ with a circle.
In this frame, symmetry makes the three hyperbolic stress components equal, say $p$, and allows a separate component along the circle.
Zero trace then fixes the circle component to $-3p$, explaining the coefficient $-4$ multiplying the projector onto $e_\psi$.
On returning to the original frame, the common bulk Weyl contribution cancels between the two expectations away from the defect~\cite{Jensen:2018rxu,Bianchi:2019sxz}.
\\

\noindent
We compare the $n$ derivatives of two resolutions, of widths $\eta$ and $\eta_0$.
Among metric variations only $\partial_n g_{\theta\theta}=2R^2u_\eta(\theta)$ depends on the width.
The difference of the two full variations is smooth at the axis, since their opening angles agree there.
We define the contraction $\mathcal T=\frac12\int_{\mathcal B}\dd^4x\sqrt g\,\Delta T^{\mu\nu}\partial_n g_{\mu\nu}$, where $\Delta T$ denotes the defect excess.
The width-dependent part is a difference of the following integrals, each evaluated with $z\ge\epsilon$ and $x=\epsilon/(R\cos\theta)$.
Both polar intersections are included in the angular integral.
\begin{align}
\mathcal T[u_\eta]&=4\pi^2t_D\int_0^\eta
\frac{\sin\theta}{\cos^2\theta}\,u_\eta(\theta) K(x)\,\dd\theta,
\nonumber\\
K(x)&=\int_{\arcsin x}^{\pi-\arcsin x}
\frac{\dd\varphi}{\sin^3\varphi}
=\frac{\sqrt{1-x^2}}{x^2}+\operatorname{arcosh}(1/x).
\label{cap15:metricangular}
\end{align}
The integral is symmetric about $\varphi=\pi/2$, so the two halves contribute equally.
With $v=\cos\varphi$ on one half, their sum becomes $2\int_0^{\sqrt{1-x^2}}(1-v^2)^{-2}\,\dd v$ for $0<x<1$.
An antiderivative is $v/(1-v^2)+\tfrac12\ln[(1+v)/(1-v)]$, and evaluating it at the two limits gives Eq.~(\ref{cap15:metricangular}).
As $x$ decreases, the first term of the kernel is $x^{-2}-1/2+O(x^2)$ and the second is $\ln(2/x)+O(x^2)$.
Our finite normalization removes the area term $x^{-2}$ and the common scale term $\ln(2R/\epsilon)$, leaving
\[
K(x)-x^{-2}-\ln(2R/\epsilon)
=-\tfrac12+\ln\cos\theta+O(x^2),
\qquad x=\frac{\epsilon}{R\cos\theta}.
\]
For $0\leq\theta\leq\eta\leq\eta_0<\pi/2$ and $\epsilon/R$ sufficiently small, the subtracted kernel is uniformly bounded.
With bounded $u_\eta$, its integral against $\sin\theta\,\dd\theta/\cos^2\theta$ is therefore $O(\eta^2)$, since the integral of this measure is $1/\cos\eta-1$.
Eq.~(\ref{a14:exactcut}) gives the same absence of a cap-size logarithm for the scalar response.
Its bounded integrated curvature can leave a finite constant, since after smooth common-scale subtraction the remaining angular kernel is $\ln\cos\theta$ plus a scheme constant.
The other linear sources have vanishing one-point functions at separated points in this balanced family.
A local response can still occur where two insertions coincide, a contribution called a contact term.
For a fixed rescaled smooth profile, a second derivative in a dimension-two contact density can grow as $\eta^{-2}$. However, it acts on a cap of area proportional to $\eta^2$.
Its integral stays bounded, and sources in the exterior give the same contribution at both widths.
The renormalized first variation therefore has zero coefficient of $\ln(1/\eta)$.
Identifying this coefficient with $B'_1$ also requires that taking the replica derivative commutes with extracting the cap logarithm.
\\

\noindent
{The second replica derivative specifies the next independent test of the balanced cap.
For a specified smooth continuation near $n=1$, we assume that the round one-sheet value is $B_1=0$, that Eq.~(\ref{a14:matched-replica-subtraction}) holds for $n>1$ near one, and that $B_n$ has a twice differentiable right extension to $n=1$.
With $t=n-1>0$, its expansion gives
\[
C_{1+t}^{\rm matched}
=k_R-\frac{B_{1+t}}{t}
=k_R-B'_1-\tfrac12 t B''_1+o(t)
\qquad(t\downarrow0).
\]
Under the preceding interchange of derivative and cap-logarithm extraction, the round first variation fixes $B'_1=0$.
The balanced prediction in Eq.~(\ref{intro:anomaly}) has slope $-k_R/4$ at $n=1$, so it requires $B''_1=k_R/2$ under these matching assumptions.
The Euler term in Eq.~(\ref{e15:Bn}) already gives $(B^{\rm Euler})''_1=b/3=k_R$, leaving a required curvature $-k_R/2$ for the remainder in this fixed round frame.
Evaluating that curvature requires the connected response to two first-order source insertions and the explicit second source variation along the replica family.}

\subsection{Extracting Cap Logarithm at Fixed Sphere Radius}\label{std:sub3569}

\noindent
The coefficient $B_n$ measures how the normalized partition function changes as the two caps narrow.
We hold the sphere radius $R$, the replica number $n$, the reference scale $\mu$, the rescaled cap profile, and the subtraction convention fixed.
At each angular width $\eta$, we first remove the ultraviolet divergences and take the logarithm of the magnitude of the defect-to-empty ratio, obtaining $G_n(\eta;R,\mu)$.
Comparing that result with the one at $\eta^q$, for fixed $q>1$, increases the logarithmic width variable by $(q-1)\ln(1/\eta)$.
For $G_n=B_n\ln(1/\eta)+O(1)$, the quotient in Eq.~(\ref{cap15:slope}) isolates the logarithmic coefficient.
For example, choosing $q=2$ changes the width from $\eta$ to $\eta^2$ and doubles $\ln(1/\eta)$.
The numerator of the quotient removes a width-independent offset exactly, and any bounded difference divided by $\ln(1/\eta)$ tends to zero.
The limiting slope therefore survives changes of subtraction convention that add only bounded terms.
Pure bulk terms cancel in the defect-to-empty ratio.
For this fixed-shape balanced family, finite defect counterterms polynomial in the sources of Eq.~(\ref{a14:alldensity}) have bounded integrals when their coefficients are independent of width, even for terms linear in the concentrated curvature.
For example, the tangent sectional curvature has the concentrated term $\cot\theta f'/f^3$.
With the induced area $nR f\sin\theta\,\dd\theta\,\dd\tau$, its integral is bounded by a constant times $\int_0^\eta |f'|/f^2\,\dd\theta=O(1)$ for $f/R$ uniformly positive and of bounded rescaled variation (with $R$ fixed).
The mixed curvatures and bounded auxiliary terms obey the preceding estimates.
The Euler term is constant and a linear SU(2) field strength has zero invariant trace.
Thus these finite changes of the smooth scheme drop out of Eq.~(\ref{cap15:slope}).
A width-dependent junction normalization or a change of cap-state sector is additional physical input.
\\

\noindent
At finite width, the bounded remainder of each renormalized logarithm changes the two-width slope by at most $2K/[(q-1)\ln(1/\eta)]$ if both remainders are bounded in magnitude by $K$.
Changing the reference scale gives the correction in Eq.~(\ref{bdy4:slope-scale}), which also vanishes in the limiting slope.
The simultaneous replica path samples the error in Eq.~(\ref{loc2:two-scale-expansion}) before the cutoff is taken away, so its logarithm still requires separate control.
\\

\noindent
This measurement determines the smooth-cap coefficient $B_n$ in the chosen subtraction scheme by first resolving the interior of each cap.
In the physical replica, the cutoff $\epsilon$ and the cap size $\eta R$ can shrink with a finite nonzero ratio, so the cutoff error itself can supply another logarithm.
The use of Eq.~(\ref{cap22:normalized-matching-error}) for that replica then requires an independent estimate along the path on which both lengths shrink.

\section{Replica States, Torus Model, and Coupled Cap Response}\label{app:capstates}

\noindent
The path integral over a disk prepares a state on its rim, so joining two disks measures which states can propagate between their rims.
Following the regular vacuum through the applied flux gives the balanced three-copy entropy coefficient $5k_R/6$ for the compact torus, where $k_R$ is its current anomaly coefficient.
The excess logarithmic slope $\mathcal D_3$ measures how the interacting defect's partition-function ratio changes relative to this reference as identical caps narrow.
If the cutoffs are matched and the replica-subtracted matching error has no logarithmic term, the interacting coefficient differs from $5k_R/6$ by $-\mathcal D_3/2$.

\subsection{Disk Wavefunctionals and Sewing}

\noindent
For a cap prepared in a definite symmetry sector, a rotation measures the phase associated with that sector.
Two states can have the same phase and propagate with different energies, so we must also calculate the amplitudes for the states the cap can emit or absorb.
We can do this explicitly in the compact theory and use its partition function as a reference for the interacting defect.
\\

\noindent
We can follow the fields from one circle to the next by using the logarithm of the radius as Euclidean time, a description called radial quantization.
The disk assigns an amplitude to every possible field pattern on its outer circle.
These amplitudes give the state vector, and multiplying them all by the same nonzero complex number leaves its direction, or state ray, unchanged.
States with the same values of the commuting charges form a sector.
If the cap has zero projection onto a sector, every state in it, including the lowest-energy one, has zero amplitude from that end.
\\

\noindent
We write $D_{\rm cap}=\{0\leq\rho\leq\rho_c,\ 0\leq\vartheta<2\pi\}$ for the disk of radius $\rho_c>0$ and $\varphi(\vartheta)$ for the field data on its rim.
Fermions use coherent-state boundary data, which specify a state without simultaneously fixing conjugate fermion components.
The set $\mathscr F_n(D_{\rm cap};\varphi)$ contains the regular histories of the torus fields $\Phi$ that agree with these data and obey the prescribed sewing and smooth sources $\mathcal B_{\rm cap}$.
Their sum gives the amplitude for this particular rim pattern,
\begin{equation}
\Psi^{\rm tor}_{n,\rm cap}[\varphi]
:=\langle\varphi|\Psi^{\rm tor}_{n,\rm cap}\rangle
=\int_{\mathscr F_n(D_{\rm cap};\varphi)}\mathcal D\Phi\,
\exp\!\left[-S_{\rm tor}^{E}[\Phi;\mathcal B_{\rm cap}]\right].
\label{junction:capfunctional14}
\end{equation}
The Euclidean action $S_{\rm tor}^{E}$ of Sec.~\ref{junction:torustheory} uses the disk metric, the commuting symmetry connections and the prescribed normalization terms.
Because a time slice here is a whole circle, the amplitude depends on the function $\vartheta\mapsto\varphi(\vartheta)$ and is called a wavefunctional.
Eq.~(\ref{junction:capfunctional14}) includes every allowed interior history with that final pattern.
\\

\noindent
A single bosonic mode illustrates how the disk integral determines the dependence on boundary data.
For a real free scalar $X$ normalized by $S_E[X]=\tfrac12\int_{D_{\rm cap}}\dd^2x\,(\nabla X)^2$ on a flat disk, we prescribe $X(\rho_c,\vartheta)=b\cos(\ell\vartheta)$ with $b\in\mathbb R$ and integer $\ell\geq1$.
The regular harmonic extension and its action are
\begin{align}
X_{\rm cl}(\rho,\vartheta)
&=b\left(\frac{\rho}{\rho_c}\right)^\ell\cos(\ell\vartheta),
&0&\leq\rho\leq\rho_c,\quad0\leq\vartheta<2\pi,\nonumber\\
S_E[X_{\rm cl}]
&=\frac12\int_0^{2\pi}\dd\vartheta\,
\rho_c X_{\rm cl}(\rho_c,\vartheta)
\partial_\rho X_{\rm cl}(\rho_c,\vartheta)
=\frac{\pi\ell b^2}{2},\nonumber\\
\frac{\Psi_{\rm cap}^{X}[b\cos(\ell\vartheta)]}
{\Psi_{\rm cap}^{X}[0]}
&=\exp\!\left(-\frac{\pi\ell b^2}{2}\right).
\label{junction:scalar-wavefunctional14}
\end{align}
Only the amplitude $b$ on the rim is fixed.
The classical solution falls inward as $(\rho/\rho_c)^\ell$, so a rapidly oscillating rim pattern decays more quickly toward the center.
Its bulk Laplacian vanishes, which is why integration by parts leaves just the rim integral in the second line.
There $\partial_\rho X_{\rm cl}=(\ell/\rho_c)X_{\rm cl}$ and the angular integral of $\cos^2(\ell\vartheta)$ is $\pi$.
Every other history is $X_{\rm cl}+\xi$, with $\xi=0$ on the rim, so the same integration by parts kills the cross term.
The Gaussian factor from $\xi$ cancels against its value at $b=0$, giving the relative amplitude in Eq.~(\ref{junction:scalar-wavefunctional14}) for this free, zero-winding sector.
The replica calculation also includes the other torus fields, the curved metric and the symmetry sources.
\\

\noindent
The two cap wavefunctionals enter the complete replica partition function through sewing, meaning integration over the common field data of adjacent path-integral regions.
For the north and south boundaries, the labels $b\in\{\mathrm N,\mathrm S\}$ distinguish the boundary-configuration spaces $\mathscr C_b$, and $K_n^{\rm ext}[\varphi_{\rm S},\varphi_{\rm N}]$ is the exterior-region path integral with these data fixed.
With $\Psi_{{\rm S},n}^{\vee}$ denoting the oriented dual-cap wavefunctional, the same regulator and normalization give
\begin{align}
Z_n^{\rm tor}
&=\int_{\mathscr C_{\rm S}}\mathcal D\varphi_{\rm S}
\int_{\mathscr C_{\rm N}}\mathcal D\varphi_{\rm N}\,
\Psi_{{\rm S},n}^{\vee}[\varphi_{\rm S}]
K_n^{\rm ext}[\varphi_{\rm S},\varphi_{\rm N}]
\Psi_{{\rm N},n}[\varphi_{\rm N}]\nonumber\\
&=\langle\Psi_{{\rm S},n}|U_n^{\rm ext}|\Psi_{{\rm N},n}\rangle.
\label{junction:cap-sewing14}
\end{align}
For conjugate normalized endpoints, the southern disk prepares the Hermitian dual of the corresponding state.
Independent complex sources at the two ends need not have this relation.
Eq.~(\ref{junction:cap-sewing14}) sums over the common rim fields, so a field value held fixed while computing a disk is integrated over once the pieces are joined.
The exterior kernel includes the normalization from its sources and metric.
Keeping a physical boundary or putting an operator at a disk center would change the preparation and could change the entropy.
\\

\noindent
{On a cylinder of dimensionless radial length $T>0$ with constant exterior sources, we can express the same sewing in an energy basis.
We factor out the common scalar from the exterior Weyl transformation and use the Hamiltonian $H_{\rm ext}$ in that cylinder frame.
For the discrete spectrum of the compact torus model, we choose a complete orthonormal set $|\beta\rangle$, $\beta\in\mathcal I_{\rm ext}$, with $H_{\rm ext}|\beta\rangle=E_\beta|\beta\rangle$, including a separate label for each vector at a degenerate energy.
For each boundary $b\in\{\mathrm N,\mathrm S\}$, we set $c_{b,\beta}=\langle\beta|\Psi_{b,n}\rangle$ in a common exterior trivialization.
Insertion of $\sum_{\beta\in\mathcal I_{\rm ext}}|\beta\rangle\langle\beta|=\mathbf 1$ in Eq.~(\ref{junction:cap-sewing14}) gives the cylinder factor
\[
\langle\Psi_{\mathrm S,n}|\exp(-T H_{\rm ext})|\Psi_{\mathrm N,n}\rangle
=\sum_{\beta\in\mathcal I_{\rm ext}}
c_{\mathrm S,\beta}^{*}c_{\mathrm N,\beta}\exp(-T E_\beta).
\]
Every extra unit of energy costs a factor $\exp(-T)$ on a cylinder of length $T$.
To find the leading energy, we group all states of each energy and start at the lowest energy whose total coefficient survives.
For conjugate ends, the coefficient is a sum of squared magnitudes, so one nonzero projection suffices.
For two independently prepared ends, a cancellation is possible even if each end reaches that energy.
For example, in a two-dimensional eigenspace, normalized end projections proportional to $(1,1)$ and $(1,-1)$ have zero inner product, so the two contributions at that energy cancel.
The caps stay fixed throughout the sum over intermediate states, and changing an insertion on a disk would give a different set of coefficients.}
\\

\noindent
The interacting GW defect changes what must be specified on the rim of the excised region in Eq.~(\ref{junction:capfunctional14}).
Around an intersection we remove a small four-ball $B^4$ whose boundary three-sphere meets the two surfaces in linked circles.
The boundary data now include the surrounding fields $\varphi_4$ on the three-sphere and the defect fields $\varphi_2$ on the GW circle.
The set $\mathscr F_n^{\rm GW}(B^4;\varphi_4,\varphi_2)$ consists of the coupled histories with those data and gives the wavefunctional
\begin{equation}
\Psi^{\rm GW}_{n,\rm cap}[\varphi_4,\varphi_2]
=\int_{\mathscr F_n^{\rm GW}(B^4;\varphi_4,\varphi_2)}
\mathcal D\Phi_4\,\mathcal D\Phi_2\,
\exp\!\left[-S_{4d\text{--}2d}^{E}
[\Phi_4,\Phi_2;\mathcal B_{\rm cap}]\right].
\label{junction:coupled-capfunctional14}
\end{equation}
The action is that of Sec.~\ref{std:replica}, with gauge fixing in the measure and the associated constraints on the rim fields.
The sources $\mathcal B_{\rm cap}$ include both metrics, the R-symmetry connections, the scalar sources and the auxiliary fields of Sec.~\ref{std:replica} and Appendix~\ref{std:localize}, extended across the cap.
The torus in Eq.~(\ref{junction:capfunctional14}) describes possible values of the scalar fields on a two-dimensional surface.
Here the four-dimensional fields themselves fluctuate.
In gravity, a D3 cap is a brane shape that closes off, so its action alone supplies neither the state in Eq.~(\ref{junction:coupled-capfunctional14}) nor an entropy coefficient of $3N/2$ for that state.
\\

\noindent
Ref.~\cite{Huang:2026gqx} proposed computing the defect entropy through an extended equivariant prescription applied to the anomaly polynomial, with an auxiliary rotation parameter carrying the replica dependence.
Our boundary calculation follows the phase acquired by a fermion as it crosses from one copy to the next.
That phase allows several possible energies, and we find which one occurs by evolving the vacuum outward from the center of the disk.
In the isolated model, the resulting entropy has precisely the charge dependence predicted by the prescription.
The same calculation supplies a reference against which we can measure any additional response of the coupled defect.
\\

\noindent
There is a direct sector test in a free $(4,4)$ theory.
We write $a_R=(n-1)/2$ and $a_L=(n-1)(s_2-s_3)/2$ for the unwrapped cap fluxes.
At each replica Fourier momentum, a fermion measures only a phase after a circuit, so its vertex charge can shift by an integer without changing this measurement~\cite{Giveon:2015cgs}.
Keeping the charges obtained by extending the flux through the disk reproduces the split dependence of Ref.~\cite{Huang:2026gqx}.
Alternatively, choosing the representative of smallest absolute value in each mode lowers the total weight of chirality $A\in\{L,R\}$ by $k_R[a_A^2-\operatorname{dist}(a_A,\mathbb Z)^2]/(2n)$ before any further projection, where $\operatorname{dist}$ is the distance to the nearest integer.
At balanced $n=3$, one right-moving mode has representatives $2/3$ and $-1/3$, with identical phase and respective weights $(2/3)^2/2=2/9$ and $(-1/3)^2/2=1/18$.
The smaller weight would require changing the occupation of this mode.
On a bare smooth disk with only an axially symmetric Cartan connection, the radial Hamiltonian preserves the canonical charge at every radius, so this different occupation has zero amplitude starting from the regular vacuum.
\\

\noindent
At higher replica numbers, the cap anomaly determines the local anomalous charge and rotation responses in the specified lift.
Identifying them with conserved junction weights and imposing the two right-moving shortening relations would give Eq.~(\ref{split:conditional}) for every split.
The isolated defect algebra~\cite{Chen:2023lzq} and the smooth ambient localization spinor~\cite{Huang:2014pda} leave this identification open at their intersection.
In the specified smooth Cartan completion, the classical character test allows a bare end state to couple to at most one undressed winding for each fixed occupied plane, by its charge under a combined normal and internal rotation.
This constraint leaves its absolute character and lowest-energy overlap undetermined.
Measuring the flavor response supplies a distinct test.
{We write $w_n$ for the coefficient of $\ln(R/\epsilon)$ in $\ln|\langle D\rangle_n|$, the real part of the defect logarithm.}
On a single free $T^4$, the two vertex choices both give $w_3''(0)=-4/3$, although their balanced entropy coefficients are $5/3$ and $4/3$.
The unit-step difference of $w_3$ gives $-4/3$ and zero, respectively.
For the original coupled defect, the anomaly prediction $w_3''(0)=-4(N-1)/3$ remains open.
The entropy at one endpoint of the same cap family and the finite flux response together determine the balanced entropy through Eq.~(\ref{response12:integral}).

\subsection{Junction Ward Identities for General Charge Splitting}\label{std:sub3602}

\noindent
At the intersection, the defect and the surface where the replicas join look locally like two perpendicular planes in four dimensions.
Removing a small ball leaves a three-sphere on which the planes trace two linked circles.
Ref.~\cite{Nishioka:2016guu} constructs the replica defect in the theory of the replicated fields.
A dilation preserves both planes, as does rotation within either plane.
A translation that preserves both must point along both, and the planes share no tangent direction.
Inverting about the intersection gives the same restriction on a special conformal transformation.
Thus, dilations and the two plane rotations are continuous geometric symmetries available at the junction.
In particular, the full global conformal group acting on the isolated GW plane does not automatically act on the joint boundary condition.
\\

\noindent
The circles on the surrounding three-sphere form a Hopf link, meaning that each threads the other once.
A Ward identity follows by letting the parameter of a symmetry transformation vary with position and tracking the partition function's response.
It relates that response to the divergence of the current, including a local term when the symmetry has a quantum anomaly.
In two dimensions, these local anomalies are encoded in a four-form, the anomaly polynomial.
The anomalous partition function belongs to a one-dimensional complex space over each background, called the anomaly line, so comparing its phases requires a common convention.
Its transformation law restricts the phase under a symmetry. At the same time, the amplitude's magnitude and the states contributing to it depend on the dynamics.
\\

\noindent
The parameters $s_2,s_3\in[0,1]$ divide the applied symmetry flux between two planes, with $s_2+s_3=1$ and $n\in\mathbb Z_{\ge2}$ copies.
Their difference $f=s_2-s_3\in[-1,1]$ distinguishes balance ($f=0$) from putting all the flux in one plane ($f=\pm1$).
In left- and right-moving variables, this means that changing the split varies $a_L=af$ while $a_R=a=(n-1)/2$ stays fixed.
For each chirality $A\in\{L,R\}$, the smooth disk has a connection $A_A$ coupled to the generator $2J_A$ and a normalized curvature $x_A=dA_A/(2\pi)$.
We use $x_{A,B}$ for the part of the curvature pulled back from a two-dimensional test base, whose fields probe the disk's symmetry response.
The profile $h$ used to smooth the connection in this paragraph is unrelated to the conformal weight $h$ introduced below.
We fiber the disk over a two-dimensional test base with angular connection $\Theta$, normalized by $\oint_{\partial D}\Theta=2\pi$ and $e=d\Theta/(2\pi)$.
If $h\in[0,1]$ increases from a quadratic zero at the center to one at the edge, we set $y=d(h\Theta)/(2\pi)$.
Then $\int_D y=1$ and $\int_D y^2=e$, since $2\int_0^1 h\,dh=1$.
\\

\noindent
The symbol $\int_D$ integrates over the radial and angular directions of the oriented disk, leaving a form on the test base.
In a local patch, $\Theta=d\vartheta+\omega_B$ with $0\leq\vartheta<2\pi$ and $\omega_B$ a connection on the base.
Thus, the rim integral gives $2\pi$ and $e=d\omega_B/(2\pi)$ measures the curvature of that connection.
Here $y$ is a two-form, whereas in the probe calculation the same letter was a radial coordinate.
In these variables the two integrals are
\begin{align}
y&=\frac{dh\wedge\Theta}{2\pi}+h e,\nonumber\\
\int_D y&=\int_0^1 dh=1,\qquad
\int_D y^2=2e\int_0^1h\,dh=e.
\label{junction:diskintegrals}
\end{align}
Only terms containing one radial and one angular differential can be integrated over a disk.
The term $h^2e^2$ contains neither, while the two cross terms both survive with the same sign because forms of degree two commute.
Although the angle $\vartheta$ itself is undefined at the center, the quadratic zero of $h$ makes the connection $h\,d\vartheta$ regular there.
We substitute $x_A=x_{A,B}+a_Ay$ into the microscopic polynomial $I_4=k_R(x_L^2-x_R^2)/2$~\cite{Huang:2026gqx}.
The expansion of one squared Chern form is $x_A^2=x_{A,B}^2+2a_Ax_{A,B}y+a_A^2y^2$.
The first term points entirely along the test base and drops out on integration over the disk.
The other terms contain $y$ and $y^2$, whose disk integrals are $1$ and $e$, respectively.
Thus, integrating the four-form over the two disk directions, an operation called a pushforward, leaves the following two-form on the test base.
\begin{equation}
\int_D I_4=k_R\!\left[a_L x_{L,B}-a_R x_{R,B}
+\tfrac12(a_L^2-a_R^2)e\right].
\label{split:descent}
\end{equation}
The coefficients of the two background fields give the left and right current responses, $k_Ra_L$ and $-k_Ra_R$, with signs set by the disk orientation.
The coefficient of $e$ measures the response to rotation on the smooth cover.
One unit of the base angular generator is $1/n$ of a cover unit, so the base response in this lift is $j_{\rm resp}=k_R(a_L^2-a_R^2)/(2n)$.
A different lift adds an internal rotation to the geometric one, and replacing $x_{A,B}$ by $x_{A,B}+b_A e$ adds $k_R(a_Lb_L-a_Rb_R)$ to the coefficient of $e$.
The current assigned to the disk also depends on what is counted at its rim.
In a regular disk gauge, Stokes' theorem identifies the covariant flux $\sigma_Ak_R\int_Dx_A$ with the rim term $\sigma_Ak_R\oint_{\partial D}A_A/(2\pi)$, where $(\sigma_L,\sigma_R)=(+1,-1)$.
A generator defined by subtracting that rim term therefore assigns zero to this combination.
\\

\noindent
Here a covariant current is one whose anomalous divergence transforms covariantly when the background gauge fields change gauge.
Adding a local boundary term to a conserved charge leaves the bulk anomaly polynomial intact.
In this example, the rim subtraction cancels the entire integrated response. However, the flux through the disk is the same in both conventions.
To infer a conserved charge eigenvalue from a response, we therefore need both a boundary convention and a choice of the internal transformation that accompanies a geometric rotation.
\\

\noindent
A supercharge preserved by the smoothed join must return to itself after a circuit around it.
To test this requirement, we add its phase under the spatial rotation to its phases under the two internal rotations.
With $J_\parallel$ generating rotations within the tangent plane, the infinitesimal excess rotation is
\begin{equation}
G=J_\parallel+s_2 R_2+s_3 R_3
\end{equation}
for one choice of cap orientation.
In geometric rotation units, the eight GW Poincar\'e supercharge weights tabulated in Ref.~\cite{Chen:2023lzq} give the following multiset of $G$ eigenvalues.
Here $i\in\{2,3\}$ labels the two internal charged planes.
The factors $R_i$ are half the R-charge units used in Ref.~\cite{Chen:2023lzq}.
\begin{equation}
\{0,0,-1,-1,s_2,s_2,s_3,s_3\}.
\label{split:weights}
\end{equation}
Away from the two endpoints, the neutral entries are $Q^{-,1}$ and $\bar Q^-_{\,2}$, each with weights $(-1/2,1/2,1/2)$ under $(J_\parallel,R_2,R_3)$.
Their net weight is $(-1+s_2+s_3)/2=0$ because the two charge fractions sum to one.
At a single-charge endpoint, one fraction vanishes, so the two entries proportional to that fraction also become neutral.
We can test the phase cancellation at every radius in a collar with metric $dr^2+F(r)^2d\vartheta^2$ and a flat normal plane.
A smooth center has $F'(0)=1$, while the conical exterior has $F'(r)\to n$, so $F'-1$ measures the excess over a flat disk.
In the regular frame, the combined geometric and internal connection for this excess is $(F'-1)G\,d\vartheta$, up to the orientation sign.
In either state with $G=0$, the resulting curvature is zero throughout the collar.
To decide whether an actual supersymmetry survives, we must also solve the spinor equations with the remaining prescribed fields.
\\

\noindent
An auxiliary field in these equations is a prescribed background field with no independent propagating mode.
A neutral spinor passes the test by returning with the right phase as it travels around the join.
The differential equations still determine whether such a spinor exists over the whole cap.
In a unitary space, the expectation of a supercharge anticommutator on $|v\rangle$ is a sum of nonnegative squared norms, $\|Qv\|^2+\|Q^\dagger v\|^2$.
Equality to zero requires both terms to vanish, leaving fewer states related by supersymmetry, a condition called shortening.
This argument requires $Q$ and its adjoint to act with the stated boundary conditions in the same Hilbert space.
\\

\noindent
In a unitary radial realization of the defect superalgebra, each neutral supercharge pairs with its adjoint, and their two anticommutators are $2\bar L_0-\bar J_0+C_{\rm ext}$ and $2\bar L_0-\bar J_0-C_{\rm ext}$~\cite{Chen:2023lzq}.
Here $C_{\rm ext}$ is the central generator, distinct from an entropy coefficient.
If the same junction eigenstate saturates both relations, both expressions vanish on it.
Subtracting them gives a zero eigenvalue for $C_{\rm ext}$, and adding them gives $2\bar h=\bar J_0$, with the conjugate orientation used for positive charge.
The value zero here follows from simultaneous saturation, because a generator can have a nonzero eigenvalue even with its external source switched off.
The smooth localization spinor constructed in Ref.~\cite{Huang:2014pda} has Weyl components $\xi_{\mathsf A},\bar\xi_{\mathsf A}$, where the R-doublet index $\mathsf A=1,2$ is distinct from the chirality label $A=L,R$.
Their bilinear furnishes the compact rotation of the chosen localization supercharge.
\\

\noindent
The operators $L_0$ and $\bar L_0$ generate left- and right-moving dilations in the isolated two-dimensional algebra, and their eigenvalues are $h$ and $\bar h$.
The current normalization in the shortening relation is the one in which the positive right-moving R charge is $Q_R=2J_R$; accordingly, the eigenvalue denoted by $\bar J_0$ in that relation is compared with $|Q_R|$ below.
The notation $C_{\rm ext}$ denotes a central charge operator in the superalgebra and must not be confused with either the Virasoro central charge $c$ or the entropy coefficient $C_n$.
Establishing the shortening argument at the intersection would require identifying both radial supercharges and their adjoints there, a step the construction of the smooth localization spinors leaves open.
\\

\noindent
To turn this charge calculation into an entropy, we make two further assumptions.
First, in the stated lift, the selected junction has physical Cartan charge $|Q_R|=k_Ra$ and tangent rotation weight $j_{\rm resp}$.
Second, the leading states at the two ends have a nonzero total pairing, no lower exponent contributes, and the scalar factors leave only subleading terms after the empty and one-sheet subtractions.
Appendix~\ref{junction:sufficientconditions} spells out the required control as the cutoffs are removed.
With these assumptions, the scaling dimension $\Delta=h+\bar h$ and angular weight $h-\bar h=j_{\rm resp}$ yield
\begin{align}
\Delta_{\rm cand}&=k_R a+\frac{k_R}{2n}(a_L^2-a^2),\nonumber\\
C_n^{\rm cand}&=\frac{2\Delta_{\rm cand}}{n-1}
=k_R\left[1-\frac{n-1}{n}s_2s_3\right].
\label{split:conditional}
\end{align}
This implication holds for every integer $n>1$.
\\

\noindent
The algebraic substitution can be exhibited without using any additional anomaly argument.
The two shortening conditions give $\bar h=k_Ra/2$, while the assigned angular weight gives $h=\bar h+k_R(a_L^2-a^2)/(2n)$.
Their sum is therefore the first line of Eq.~(\ref{split:conditional}), and the identity $1-f^2=4s_2s_3$ gives its second line after division by $(n-1)/2$.
The assumptions concern the same selected junction state throughout this substitution, so the conclusion does not follow by combining charges from different candidate states.
Its balanced specialization gives $5k_R/6$ at $n=3$.
The conformal dimension of a charged insertion and the real scale dependence of the normalized replica ratio require information beyond the anomaly line.
In a cylinder expansion, for example, the overlap of the end states with a given eigenstate multiplies its exponential.
Excising two disks determines where those overlaps occur, while the Ward identity above does not compute them.
A positivity bound on a single Hilbert space also cannot, in general, be subtracted between the defect and defect-free partition functions.

\subsection{Extended Supersymmetry and Torus Currents}

\noindent
The model lives on a two-dimensional spacetime $\Sigma$, and its fields take values on a torus.
Each field configuration is a map $X:\Sigma\to\mathcal M$, the defining feature of a sigma model.
Here $\mathcal M=\mathbb R^{4m_T}/\Lambda$ has $4m_T$ real scalar coordinates, where $m_T$ is a positive integer and values separated by a vector of the full-rank lattice $\Lambda$ represent the same point.
For a product lattice, $\mathcal M=(T^4)^{m_T}$.
We choose a constant positive product metric $g_{IJ}$, zero antisymmetric two-form, and zero potential, so the local action is quadratic.
Repeated target labels $I,J=1,\ldots,4m_T$ are summed, and target matrices are $4m_T\times4m_T$.
Periodicity gives the constant field a finite volume. It allows quantized momentum and winding, both zero in the regular vacuum used here.
\\

\noindent
Supersymmetry relates the scalar and fermion fields, and superspace lets us write one action that couples them with the required coefficients~\cite{Gates:1984nk}.
For each target coordinate $I$, one real superfield $\Phi^I(x,\theta^+,\theta^-)$ contains a scalar $X^I=\Phi^I|$, two real fermions $\psi_\pm^I=D_\pm\Phi^I|$, and an auxiliary field $F^I=\mathrm{i}D_+D_-\Phi^I|$.
The vertical bar means that we set the two anticommuting coordinates $\theta^+,\theta^-$ to zero after taking the indicated derivatives.
In the $\mathcal N=(1,1)$ notation with Lorentzian derivatives $\partial_\pm=\partial_0\pm\partial_1$, the action and its manifest supersymmetry transformation are
given in Eq.~(\ref{junction:torusaction}).
The spacetime coordinates in Eq.~(\ref{junction:torusaction}) are $x^0,x^1$, and the signs $\pm$ label the two light-cone derivatives and the two Grassmann coordinates.
The positive constant $\alpha'_T$ fixes target-length units and is unrelated to the string parameter of the D3 probe.
At the same time, $\epsilon^\pm$ are constant, anticommuting supersymmetry parameters.
We fix the Berezin integration convention by $\int_{\mathbb R^{0|2}}d^2\theta\,\mathcal U=D_+D_-\mathcal U|$; after Wick rotation, the bosonic term is $(4\pi\alpha'_T)^{-1}\int_\Sigma\dd^2x\sqrt\gamma\,\gamma^{ab}g_{IJ}\partial_aX^I\partial_bX^J$ with positive Euclidean metric $\gamma_{ab}$ and coordinate indices $a,b=1,2$.
The notation $\mathbb R^{0|2}$ denotes the purely odd coordinate space with the two independent Grassmann coordinates $\theta^+,\theta^-$ and no commuting coordinates; its Berezin integral is an algebraic operation rather than an integral over a real interval.
The remaining quadratic terms supply $4m_T$ real fermions of each chirality, and the $F^I$ equations set these nondynamical fields to zero.
This superspace action specifies all free fermion couplings and the scalar kinetic term, so no interacting sigma-model completion is inferred from an anomaly coefficient.
\\

\noindent
The additional six real supersymmetries follow from three constant endomorphisms $I^a$ of the target tangent space, meaning linear maps from that space to itself, with $a=1,2,3$.
In a $g$-orthonormal frame on each four-dimensional block, these should be chosen as left multiplication by the three imaginary quaternion units, and they obey
\begin{equation}
I^aI^b=-\delta^{ab}\mathbf1+\sum_{c=1}^{3}\varepsilon^{abc}I^c,
\qquad (I^a)^{\mathsf T}gI^a=g,
\qquad \nabla I^a=0.
\label{junction:torusstructures}
\end{equation}
Here $a,b,c=1,2,3$ are quaternionic-structure labels, distinct from the worldsheet coordinate labels in the preceding kinetic term, and the metric-compatibility equation holds for each fixed $a$ without summing over it.
The convention is $\varepsilon^{123}=1$, the superscript $\mathsf T$ means matrix transpose, and $\nabla$ is the Levi--Civita connection of $g$.
Each $I^a$ acts on a tangent vector like multiplication by the imaginary unit, since applying it twice reverses the vector.
For such a map to define a complex structure, it must also fit together consistently in local complex coordinates, the condition of integrability.
Here the $I^a$ are constant on the flat target, so they are integrable and covariantly constant.
Their three multiplication rules are those of the quaternion units.
A metric compatible with a covariantly constant triple of this kind is called hyperk\"ahler, and Eq.~(\ref{junction:torusstructures}) supplies precisely this input for the torsion-free $\mathcal N=(4,4)$ model.
The constant tensors descend through the translation identifications of the torus, without requiring continuous rotations to preserve the target lattice.
\\

\noindent
For each chirality, the three extra transformations and their generators are
\begin{equation}
\delta_{\rm extra}\Phi^I
=\sum_{a=1}^3\left[\epsilon_a^+(I^a)^I{}_J D_+\Phi^J
+\epsilon_a^-(I^a)^I{}_J D_-\Phi^J\right],
\qquad \mathsf R_{a\pm}=I^aD_\pm.
\label{junction:torussusy}
\end{equation}
The Hermiticity condition in Eq.~(\ref{junction:torusstructures}) makes $I^a$ antisymmetric with respect to the metric, $(I^a)^{\mathsf T}g=-gI^a$.
This identity allows the two terms in the variation of the action to combine into a total derivative after integration by parts in superspace.
Varying the fields themselves gives $D_+D_-\Phi^I=0$, since the constant metric is invertible.
We can now examine what two successive supersymmetry transformations do to the same field.
\begin{equation}
\{\mathsf R_{a\pm},\mathsf R_{b\pm}\}
=-2\mathrm{i}\delta_{ab}\partial_\pm,
\qquad
\{\mathsf R_{a+},\mathsf R_{b-}\}
=[I^a,I^b]D_+D_-.
\label{junction:torusclosure}
\end{equation}
For two transformations of the same chirality, the quaternion anticommutator and $D_\pm^2=\mathrm{i}\partial_\pm$ give the translation in the first anticommutator.
For opposite chiralities, $\{D_+,D_-\}=0$ leaves a term proportional to $D_+D_-\Phi$, which vanishes on a solution of the field equations.
This is on-shell closure of the extra transformations.
Counting the manifest generator $\mathsf Q_\pm$, whose square is $-\mathrm{i}\partial_\pm$, gives four real supersymmetries of each chirality.
\\

\noindent
The scalar components make the field content of these supersymmetry transformations explicit.
At $\theta^+=\theta^-=0$, the transformations reduce to
\begin{align}
\delta_0X^I&=\epsilon^+\psi_+^I+\epsilon^-\psi_-^I,\nonumber\\
\delta_{\rm extra}X^I
&=\sum_{a=1}^3\left[\epsilon_a^+(I^a)^I{}_J\psi_+^J
+\epsilon_a^-(I^a)^I{}_J\psi_-^J\right].
\label{junction:scalartransformations}
\end{align}
These formulas follow directly because $D_\pm|=\mathsf Q_\pm|=\partial_{\theta^\pm}|$ on the lowest component and $\psi_\pm^I=D_\pm\Phi^I|$.
The matrices $I^a$ act on target tangent indices, so the extra supersymmetries mix scalar and fermion fields through the parallel complex structures without requiring continuous rotations of the target lattice.
\\

\noindent
The operator normalization used for the replica calculation can now be fixed directly in the free theory.
After constant normalization of the fields, the real chiral fermions satisfy $\psi_A^I(z_A)\psi_A^J(0)\sim\delta^{IJ}/z_A$, with $z_L=z$ and $z_R=\bar z$ in Euclidean signature.
The four real fermions of each torus factor form two complex fermions $\chi_{A,t,\alpha}$, where $t=1,\ldots,m_T$ labels the factor and $\alpha=1,2$, and we choose their Cartan charges to be $q_1=1$ and $q_2=-1$.
The corresponding R current is
\begin{align}
J_A&=\sum_{t=1}^{m_T}\sum_{\alpha=1}^{2}
q_\alpha:\!\chi_{A,t,\alpha}\chi_{A,t,\alpha}^{\dagger}\!:\,,
\nonumber\\
J_A(z_A)\chi_{A,t,\alpha}(0)
&\sim\frac{q_\alpha}{z_A}\chi_{A,t,\alpha}(0),\nonumber\\
J_A(z_A)J_A(0)&\sim\frac{2m_T}{z_A^2}.
\label{junction:toruscurrent}
\end{align}
The dagger denotes the conjugate fermion, and the displayed normal-ordering order fixes the sign of its charge.
Normal ordering, denoted by colons, subtracts the coincident free-field contraction.
The term Cartan here means the chosen U(1) generator inside each chiral SU(2) R symmetry.
The last operator product follows by contracting both fermion pairs and summing $q_\alpha^2$, which identifies $k_R=2m_T$ independently of any entropy prescription.
These chiral R transformations act on the fermions and the supercharges; they do not require a continuous rotation symmetry of the compact target coordinates.
The regular center uses the Neveu--Schwarz vacuum, meaning antiperiodic fermions in the polar cylinder frame before the cap holonomy is added, with the constant normalized target zero-mode wavefunction specified below.
The minimal Cartan source couples to this current, while its local identity terms and the smooth geometry are normalized separately in the cap calculation; these data define the observable and do not assert supersymmetry of every intermediate source profile.

\subsection{Free Replica Spectrum at Fixed Phase}\label{std:sub3636}

\noindent
We can list the possible excitations once we know what happens to a field carried around the rim.
A field passing through the cut moves to the next of the $n$ copies.
A discrete Fourier transform combines fields on the copies so that this move multiplies each combination by a phase.
Its integer Fourier label counts these distinct combinations and is independent of momentum on the target torus.
One $T^4$ factor has four real periodic bosons, their fermionic partners, and four real supercharges in each propagation direction.
Its left and right Virasoro central charges are $c_L=c_R=6$, and its chiral current has level $k_R=2$ in $J_A(z)J_A(0)\sim k_R/z^2$ with zero-mode charge $Q_A=2J_A^{\rm Cartan}$.
Independent torus factors give tensor products of these spectra.
\\

\noindent
One torus factor has four real bosons that contribute one unit each to the central charge of either chirality.
Its four real fermions of that chirality contribute one half each, giving $c_A=4+4/2=6$.
The fermions form two complex fields of charges $+1$ and $-1$, whose contributions to the current level sum to $1^2+(-1)^2=2$.
A complex chiral fermion of charge $q$ contributes $\sigma_Aq^2x_A^2/2$ to the gauge anomaly polynomial.
With $\sigma_L=+1$ and $\sigma_R=-1$ in our orientation, the sum is
\begin{equation}
I_4^{T^4}=x_L^2-x_R^2
=\frac{k_R}{2}(x_L^2-x_R^2),\qquad
c_L-c_R=0,
\label{junction:freeanomalynorm}
\end{equation}
where the last equality excludes a gravitational-anomaly term in this reference model.
The coefficient $c_A=3k_R$ is thus verified independently of the replica calculation.
An arbitrary abelian current in a general conformal theory need not obey this relation, so equality of $c_A$ and $3k_R$ is part of the supersymmetric model specification.
\\

\noindent
The same normalization follows from the small $(4,4)$ superconformal algebra when an isolated unitary model realizes it.
If the chiral SU(2) current has affine level $k_{\rm aff}$, its Cartan operator product is $K^3(z)K^3(0)\sim k_{\rm aff}/(2z^2)$, and the algebra fixes $c_A=6k_{\rm aff}$.
The generator $Q_A=2K^3_0$ corresponds to the abelian current $J_A=2K^3$, hence $k_R=2k_{\rm aff}$ and again $c_A=3k_R$.
This statement concerns the isolated superconformal algebra and does not endow the interacting four-dimensional defect with an independent two-dimensional stress tensor.
We restrict to zero target momentum and winding.
In the replica Fourier basis $r=0,\ldots,n-1$, each complex boson contributes $b_r(1-b_r)/2$ with $b_r=r/n$.
For a complex fermion in chirality $A$, the bosonized vertex has weight $\nu_r^2/2$, with
\begin{equation}
\nu_r=\frac{r-(n-1)/2+a_A}{n}.
\end{equation}
These weights follow from unit vertex normalization, the replica Fourier transform, and fermion sewing in Ref.~\cite{Giveon:2015cgs}.
\\

\noindent
Following a single sheet around the join moves its field to the next sheet, so the boundary condition initially couples all $n$ sheet labels.
We number them $j=0,\ldots,n-1$ and write this operation as $\mathsf P\chi^{(j)}=\chi^{(j+1\bmod n)}$, keeping the torus and chirality labels fixed.
The Fourier combinations $\chi^{[r]}$ turn this cyclic shift into multiplication by a phase, allowing each combination to be treated separately.
\begin{align}
\chi^{[r]}&=\frac1{\sqrt n}\sum_{j=0}^{n-1}
\exp\!\left(-\frac{2\pi\mathrm{i} rj}{n}\right)\chi^{(j)},
\qquad r=0,\ldots,n-1,\nonumber\\
\mathsf P\chi^{[r]}&=\exp\!\left(\frac{2\pi\mathrm{i} r}{n}\right)\chi^{[r]}.
\label{junction:fouriersewing15}
\end{align}
Relabeling $j+1$ modulo $n$ gives the phase in the second line.
For $n=2$, the two combinations are the sum and difference of the sheet fields, and a sheet exchange multiplies them by $+1$ and $-1$, respectively.
For general $n$, the identity $\sum_{j=0}^{n-1}\exp[2\pi\mathrm{i}(r-r')j/n]=n\delta_{rr'}$ for $r,r'\in\{0,\ldots,n-1\}$ gives their orthonormality, so the change of basis preserves the free-field operator products.
We spread the common spin and Cartan phase equally over the $n$ crossings, with $a_A$ aligned with its chirality.
A fermion of charge $q_\alpha\in\{1,-1\}$ then has the sewing operator
\begin{align}
\mathsf M_{A,\alpha}
&=\exp\!\left[\frac{2\pi\mathrm{i}}{n}
\left(q_\alpha a_A-\frac{n-1}{2}\right)\right]\mathsf P,
\nonumber\\
\mathsf M_{A,\alpha}^{\,n}
&=(-1)^{n-1}\exp(2\pi\mathrm{i} q_\alpha a_A)\,\mathbf1,
\nonumber\\
\mathsf M_{A,\alpha}\chi^{[r]}
&=\exp(2\pi\mathrm{i}\nu_{r,\alpha})\chi^{[r]},
&\nu_{r,\alpha}
&=\frac{r-(n-1)/2+q_\alpha a_A}{n}.
\label{junction:spinsewing15}
\end{align}
After $n$ crossings, the sheet label returns to its initial value.
The remaining factors are the spin sign $(-1)^{n-1}$ for the regular Neveu--Schwarz cover vacuum and the rotation $\exp(2\pi\mathrm{i}q_\alpha a_A)$ measured by the charged fermion.
A neutral boson has only the sheet permutation $\mathsf P$ and hence $b_r=r/n$, while a fermion of charge $+1$ has the phase labeled by $\nu_r$ above.
Moving a phase from one sheet crossing to another changes the basis for this calculation.
The flux through the disk and the state at its center specify how the path integral prepares the outer modes.
\\

\noindent
The complex-boson twist weight can be obtained directly from its oscillator vacuum energy.
For a monodromy parameter $0\leq b\leq1$, the two positive-frequency sequences are $m+b$ and $m+1-b$, with $m=0,1,\ldots$, and a zero-frequency term contributes no oscillator energy.
With a dimensionless exponential regulator $\delta>0$, distinct from the spacetime ultraviolet cutoff $\epsilon$, we define
\begin{align}
S_b(\delta)
&=\sum_{m=0}^{\infty}(m+b)\exp[-\delta(m+b)]
=-\frac{d}{d\delta}
\frac{\exp(-\delta b)}{1-\exp(-\delta)},\nonumber\\
S_b(\delta)
&=\delta^{-2}-\frac12\left(b^2-b+\frac16\right)+O(\delta).
\label{junction:bosonoscillators}
\end{align}
The differentiated geometric series converges for any $\delta>0$.
Its expansion before differentiation is $\delta^{-1}+(1/2-b)+\tfrac12(b^2-b+1/6)\delta+O(\delta^2)$, giving the finite part of $S_b$ in the second line.
The cylinder has the same additive vacuum-energy convention in both sectors, so subtracting the untwisted energy gives the plane twist weight,
\begin{equation}
h_{\rm bos}(b)
=\frac12\lim_{\delta\downarrow0}
[S_b(\delta)+S_{1-b}(\delta)-2S_1(\delta)]
=\frac{b(1-b)}2.
\label{junction:bosontwistweight}
\end{equation}
The large terms $\delta^{-2}$ cancel with coefficient $1+1-2=0$.
Including the untwisted zero-frequency term would add zero to the energy.
For a half turn, $b=1/2$, the shift costs $1/8$ for one complex boson, whereas either $b=0$ or $b=1$ returns the untwisted spectrum at zero cost.
The sum over replica modes in Eq.~(\ref{junction:modesums}) uses this weight for every $b=r/n$.
In particular, the cost vanishes for $b=0$ and takes the same value for opposite fractional shifts $b$ and $1-b$.
\\

\noindent
Bosonization represents a complex chiral fermion by a chiral scalar $H$ with $H(z)H(0)\sim-\ln z$.
A normal-ordered vertex $V_\nu=:\!\exp(\mathrm{i}\nu H)\!:$ then has weight $\nu^2/2$, because its contraction with the free-boson stress tensor produces that coefficient of $z^{-2}V_\nu$.
The colons denote normal ordering, which subtracts coincident self-contractions; in the oscillator description, annihilation operators are placed to the right of creation operators.
Its monodromy is the phase acquired when a fermion is continued once around the insertion, and this phase depends on $\nu$ modulo an integer.
Spin sewing is the choice of fermionic signs in cyclically gluing the replicas, which accounts for the centered shift $(n-1)/2$ in the numerator of $\nu_r$.
Reversing the Cartan charge replaces $a_A$ by $-a_A$ and leaves the summed weights unchanged by $r\mapsto n-1-r$.
There are two complex bosons and two complex fermions per chirality per copy of $T^4$.
In particular, the half-integer centered indices for even $n$ are included.
For the chosen unwrapped vertices, summing these weights gives
\begin{equation}
h_A^{\rm lift}=\frac{k_R}{8}(n-1/n)+\frac{k_R a_A^2}{2n}.
\label{split:mode}
\end{equation}
Indeed, the centered indices sum to zero and their squares sum to $n(n^2-1)/12$.
\\

\noindent
The phase acquired by circling a vertex, its energy under a change of scale, and its symmetry charge can all be read from local measurements near the vertex.
Bosonization expresses a fermion in terms of a scalar $H$, so that these three measurements become products of free fields.
For one chirality, the fermion is $\chi=:\!\exp(\mathrm{i}H)\!:$ and its stress tensor is $T_H=-\tfrac12:\!(\partial H)^2\!:$, giving
\begin{align}
\chi(z)V_\nu(0)
&\sim z^\nu:\!\exp[\mathrm{i}H(z)+\mathrm{i}\nu H(0)]\!:,
\nonumber\\
T_H(z)V_\nu(0)
&\sim\frac{\nu^2}{2z^2}V_\nu(0)
+\frac1z\partial V_\nu(0),
&\mathrm{i}\partial H(z)V_\nu(0)&\sim\frac{\nu}{z}V_\nu(0).
\label{junction:vertexcontractions15}
\end{align}
In the first line, one circuit sends $z^\nu$ to $\exp(2\pi\mathrm{i}\nu)z^\nu$, so replacing $\nu$ by $\nu+1$ preserves the circuit phase.
The coefficient of $1/z^2$ in the stress-tensor product gives the weight $\nu^2/2$, while the coefficient of $1/z$ in the current product gives the charge $\nu$.
An integer shift can therefore change both weight and charge even when a circuit cannot detect it.
Adding these charges for the chosen lifts of all fermion modes gives the following Cartan charge of the torus model.
\begin{equation}
Q_A^{\rm lift}
=\sum_{t=1}^{m_T}\sum_{r=0}^{n-1}\sum_{\alpha=1}^{2}
q_\alpha\nu_{r,\alpha}
=2m_Ta_A=k_Ra_A,
\qquad A\in\{L,R\}.
\label{junction:liftedcharge15}
\end{equation}
The terms proportional to $r-(n-1)/2$ cancel between the two opposite charges, while $q_1^2+q_2^2=2$ gives the remaining term.
This is the outer covariant charge in the spectral-flow convention used below; the canonical charge of the regular vacuum remains zero, so the calculation does not imply a charged insertion at the smooth center.
\\

\noindent
For one torus factor, the bosonic and fermionic sums in a single chirality are separately
\begin{align}
h_{A,\rm bos}
&=\sum_{r=0}^{n-1}\frac{r}{n}\left(1-\frac{r}{n}\right)
=\frac{n^2-1}{6n},\nonumber\\
h_{A,\rm ferm}
&=\frac{1}{n^2}\sum_{r=0}^{n-1}
\left(r-\frac{n-1}{2}+a_A\right)^2
=\frac{n^2-1}{12n}+\frac{a_A^2}{n}.
\label{junction:modesums}
\end{align}
Expanding the square in the fermion sum gives a term linear in $a_A$ times the sum of the centered mode labels.
Those labels occur in opposite pairs even when they are half-integers, so only the term quadratic in the flux survives alongside the zero-flux weight.
The sum of the boson and fermion contributions gives $(n-1/n)/4+a_A^2/n$ for one torus, or Eq.~(\ref{split:mode}) with $k_R=2$.
Independent tori add their weights and current levels, so the same formula applies to their product.
The two endpoints contribute twice the total weight, giving $2(h_L^{\rm lift}+h_R^{\rm lift})/(n-1)$ in Eq.~(\ref{split:conditional}).
The right sector satisfies $2h_R^{\rm lift}=k_Ra$, while for generic $|f|<1$ the left weight exceeds $k_Ra|f|/2$.
For example, with one torus, three copies and $(s_2,s_3)=(3/4,1/4)$, the left and right weights are $3/4$ and $1$.
Two endpoints then give $2(3/4+1)$, and division by $n-1=2$ gives $C_3=7/4$.
\\

\noindent
At $a_A=0$, the bosonic and fermionic Fourier sums in Eq.~(\ref{junction:modesums}) already give the complete neutral twist weight $c_A(n-1/n)/24$.
The Schwarzian calculation in Eq.~(\ref{junction:schwarzian}) reproduces this same contribution, so it is not an additional term to append to the Fourier result.
The flux contribution $k_Ra_A^2/(2n)$ can likewise be obtained from the shifted fermion charges or from spectral flow on the cover, and both methods count the neutral twist contribution once.
\\

\noindent
At fixed fermion monodromy, each vertex charge admits arbitrary integer shifts.
The smallest oscillator weight before imposing any additional orbifold projection uses $\nu_r-\operatorname{round}(\nu_r)$.
To evaluate the sum, we shift $a_A$ by an integer.
This permutes the modes and adds an integer at the end of the list, so the reduced sum is periodic in $a_A$.
For $|a_A|\le1/2$, every $\nu_r$ already belongs to $[-1/2,1/2]$.
This gives the exact reduction
\begin{equation}
h_A^{\rm lift}-h_A^{\rm min}
=\frac{k_R}{2n}\left[a_A^2-\operatorname{dist}(a_A,\mathbb Z)^2\right].
\label{split:reduced}
\end{equation}
Ties have the same weight.
\\

\noindent
The function $\operatorname{dist}(a,\mathbb Z)=\min_{m\in\mathbb Z}|a-m|$ is the distance to the nearest integer.
The function $\operatorname{round}(a)$ selects one nearest integer, with either choice allowed at half-integer ties because the squared weight is the same.
An orbifold projection further restricts to states invariant under the group used to construct the orbifold; it can remove a candidate whose unconstrained oscillator energy is minimal.
Eq.~(\ref{split:reduced}) concerns the mode sum before such a restriction and therefore does not assert the existence of every minimizing vertex in an arbitrary projected theory.
At balanced $n=3$, the right charges at unit flavor sign are $(0,1/3,2/3)$, with $(0,1/3,-1/3)$ giving the neutral cycle spectrum.
Their total two-point exponents differ by twice $k_R/6$.
This example shows precisely how fixing exterior monodromy leaves the dimension ambiguous.
The free torus realizes the specified microscopic calculation, while gauging the four-dimensional flavor symmetry of a GW quiver changes the junction theory.
\\

\noindent
The reduction to the nearest charge representative can also be done by explicitly permuting the Fourier labels.
We write $a_A=\ell+\delta_A$, where $\ell\in\mathbb Z$ is a nearest integer and $-1/2\leq\delta_A\leq1/2$, and set $j_r=\lfloor(r+\ell)/n\rfloor$ and $r'=r+\ell-nj_r$.
The floor $\lfloor x\rfloor$ is the greatest integer not exceeding $x$, so $0\leq r'\leq n-1$, and $r\mapsto r'$ is a permutation.
The positive-charge fermion then obeys
\begin{equation}
\nu_r(a_A)
=j_r+\frac{r'-(n-1)/2+\delta_A}{n},
\qquad
\sum_{r=0}^{n-1}\widetilde\nu_r^{2}
=\frac{n^2-1}{12n}+\frac{\delta_A^2}{n},
\label{junction:reducedreindex}
\end{equation}
where $\widetilde\nu_r=\nu_r-j_r$ is in $[-1/2,1/2]$ and therefore minimizes the square among its integer translates.
The negative-charge fermion uses $-a_A$ and gives the same sum of squares.
Indeed, the reflection $r\mapsto n-1-r$ reverses the centered Fourier label and pairs $\nu_{r,+}(a_A)$ with $-\nu_{n-1-r,-}(a_A)$, where $+$ and $-$ denote species of charges $+1$ and $-1$.
At the same time, the bosonic contribution is unchanged, which proves Eq.~(\ref{split:reduced}).
Away from half-integer ties, the total Cartan charge of these minimizing vertices is $Q_A^{\rm min}=m_T\sum_{r=0}^{n-1}\sum_{\alpha=1}^{2}q_\alpha\widetilde\nu_{r,\alpha}=2m_T\delta_A=k_R\delta_A$, since each centered sum vanishes.
At a half-integer $a_A$, precisely one Fourier mode of each charged species per torus factor lies at $\nu=1/2\pmod{1}$, since the $n$ phases of each species are separated by $1/n$ around the unit circle.
For each of these modes, representatives $\widetilde\nu=\pm1/2$ contribute the same weight $\widetilde\nu^2/2=1/8$, while reversing its sign changes its Cartan charge $q_\alpha\widetilde\nu$ by one unit in magnitude.
The minimum weight is consequently unambiguous in a tie, but assigning charge or overlap requires a choice of state and any projection imposed on the oscillator space.
\\

\noindent
{The charge ambiguity at a tie can be counted explicitly in the unprojected chiral fermion space at fixed target momentum and winding.
For each species, the untied representatives occur in opposite pairs (and possibly one zero), so their sum vanishes.
The $2m_T=k_R$ tied modes independently contribute either $+1/2$ or $-1/2$ to the outer Cartan charge after multiplication by their respective $q_\alpha$.
Consequently, choosing $j$ positive contributions gives
\[
Q_A^{\rm min}=j-\frac{k_R}{2},\qquad
\text{multiplicity}=\binom{k_R}{j},\qquad j=0,\ldots,k_R .
\]
The binomial coefficient counts the ways of choosing which $j$ of the $k_R$ tied modes contribute positively.
For a single torus, $k_R=2$, so the minimum has possible charges $-1,0,+1$ with respective multiplicities $1,2,1$ before projection.
For an even number of copies, the smooth right-moving cap has outer charge $k_R(n-1)/2$, whereas the largest charge among the minima is $k_R/2$.
They coincide at $n=2$, and for every even $n\geq4$ the smooth cap carries too much charge to belong to any of those minima.
Any additional projection must be applied to this oscillator count before interpreting it as a multiplicity in a projected Hilbert space.}

\subsection{State Prepared by Smooth Flux Disk}\label{std:sub3657}

\noindent
The disk starts with its regular vacuum at the center.
In cylindrical coordinates, this is the end $s\to-\infty$, where the smooth connection vanishes as $\alpha_A=O(r^2)$ and no operator has been inserted.
Compactness and unitarity give a normalizable vacuum in the chosen sector of zero target momentum and winding.
In a noncompact model, the zero-mode integral may behave differently, so one must establish that the prepared ray exists and has the required vacuum projection.
Agreement of anomaly coefficients alone therefore cannot replace the compact torus with the interacting GW gauged linear sigma model.
In the compact example, we can now evolve outward to find which state reaches the rim.
\\

\noindent
The current contribution to this decomposition follows from normal ordering its mode expansion.
For one chirality, the current modes are $J_m$ with $m\in\mathbb Z$ and $Q=J_0$, and the abelian Sugawara zero mode is
\begin{equation}
L_0=L_0^{\perp}+\frac{Q^2}{2k_R}
+\frac{1}{k_R}\sum_{m=1}^{\infty}J_{-m}J_m,
\qquad [L_0^{\perp},J_m]=0,
\label{junction:sugawaramodes}
\end{equation}
Here $L_0^{\perp}$ collects the part of the dilation energy that commutes with the current.
A current disturbance with mode number $m>0$ and its partner at $-m$ give equal terms after normal ordering, which places creation operators to the left.
The pair of equal terms changes the factor $1/(2k_R)$ to $1/k_R$ in the sum over $m=1,2,\ldots$.
The source shifts the charge zero mode from $Q$ to $Q+k_R\alpha$ and leaves those oscillators and $L_0^\perp$ unchanged.
Expanding the shifted square gives $[(Q+k_R\alpha)^2-Q^2]/(2k_R)=\alpha Q+k_R\alpha^2/2$.
For a state initially at $Q=0$, the linear term vanishes, but the quadratic term survives.
The source can therefore change the energy assigned to the vacuum. At the same time, radial evolution keeps the state on the same ray in the fixed cylinder basis.
\\

\noindent
Two charge conventions describe this evolution.
In the gauge regular at the disk center, the canonical charge $Q$ is conserved, while at its rim the covariant charge $Q_\alpha=Q+k_R\alpha$ includes the applied flux.
The vacuum with $Q=0$ therefore gives a rim charge $k_Ra_A$.
The chirality and orientation convention in Eq.~(\ref{split:descent}) fixes the sign of the measured charge and leaves its quadratic energy invariant.
On the annulus, a large gauge transformation can relabel this charge. However, a U(1) transformation with nonzero winding cannot extend smoothly to the disk center.
Specifying the regular gauge and the flux through the disk thus fixes information invisible in the final rotation at the rim.
\\

\noindent
The charge difference between the lifted and minimizing vertices is now explicit in the same regular gauge.
Away from the half-integer ties, the outer charge $Q_A^{\rm min}=k_R\delta_A$ from Eq.~(\ref{junction:reducedreindex}) corresponds to the canonical charge
\begin{equation}
Q_{A,\rm can}^{\rm min}
=Q_A^{\rm min}-k_Ra_A
=-k_R\ell,
\qquad a_A=\ell+\delta_A.
\label{junction:mincanonicalcharge}
\end{equation}
Three balanced copies give a particularly simple distinction between the state of lowest exterior energy and the state prepared by the disk.
The source has $a_R=1$, so $\ell=1$ and $\delta_R=0$, and the lowest-energy representative has canonical charge $-k_R$.
The regular center prepares a state with canonical charge zero.
These states have zero overlap because they are eigenstates of the same self-adjoint charge with different eigenvalues.
The specified radial evolution preserves each charge eigenspace, so increasing the propagation length cannot give a nonzero coefficient to the lower-energy representative.
\\

\noindent
{The balanced third replica gives an explicit alternative charged cap preparation in the compact model.
On the cover, the right-moving fermions defined in Eq.~(\ref{junction:toruscurrent}) give the normal-ordered local operator
\[
\mathcal O_{-}=\prod_{t=1}^{m_T}
:\!\chi_{R,t,1}^{\dagger}\chi_{R,t,2}\!:
\]
with canonical charge $q=-2m_T=-k_R$ and cover weight $h_{\rm cover}=m_T=k_R/2$ before spectral flow.
Each factor has two fermions of weight $1/2$ and charge $-1$ apiece.
For $a_R=1$, the inserted state's flowed cover energy above the common cylinder vacuum term is $h_{\rm cover}+q+k_R/2=k_R/2-k_R+k_R/2=0$.
The bare cap gives $k_R/2$ on the cover, so its right weight on the base is larger by $k_R/(2n)=k_R/6$ despite the common neutral twist and exterior rotation.
A cap with one insertion has zero amplitude with a bare cap at the other end because their canonical charges differ.
With conjugate insertions at the two ends, fixed cap frames and no extra projection, the normalized free-field two-point function is nonzero.
The exponent then takes the smaller value, reducing $C_3$ by $2(k_R/6)/(3-1)=k_R/6$ at fixed one-sheet vacuum normalization.
The lower vertex has $Q_R=0$ and $h_R=2m_T/3$, so it does not obey the positive-charge shortening equality $2h_R=Q_R$ of the specified supersymmetric twist.}
\\

\noindent
The boundary rotation $g_m(\vartheta)=\exp(\mathrm{i}m\vartheta)$ winds $m\in\mathbb Z$ times around U(1).
On an annulus, it shifts the angular connection by an integer in the chosen sign convention.
If $g_m$ extended smoothly over the disk $D$, the one-form $g^{-1}\dd g/\mathrm{i}$ would be closed there.
Stokes' theorem would then give $2\pi m=\oint_{\partial D}g^{-1}\dd g/\mathrm{i}=0$, allowing only $m=0$.
A loop can contract in the full SU(2) because its group manifold is $S^3$, but this contraction leaves the fixed Cartan subgroup and rotates the source and charge frame.
At fixed Cartan profile and frame, changing the lift $a_A$ changes which cap state we prepare.
A charged operator at the center can supply the missing charge if it is included in the amplitude.
\\

\noindent
For a simultaneous eigenstate $|h,q,\lambda\rangle$ of $L_0$ and $Q$, the pair $(h,q)$ ranges over the joint spectrum of these operators, and $\lambda\in\mathcal A_{h,q}$ labels an orthonormal basis of their common eigenspace, with $\mathcal A_{h,q}$ its degeneracy index set.
Eq.~(\ref{junction:radialtransfer}) gives the explicit matrix element
\begin{equation}
\langle h,q,\lambda|U(s_{\rm out},s_{\rm in})|0\rangle
=\exp\!\left[-\int_{s_{\rm in}}^{s_{\rm out}}
\mathcal E_{\rm id}(s)\,ds\right]
\langle h,q,\lambda|0\rangle .
\label{junction:diagonaloverlap}
\end{equation}
The right-hand side vanishes for any vector orthogonal to the regular vacuum, including an occupation-shifted state of another canonical charge.
An instantaneous level crossing changes which eigenvalue is lowest, but it changes none of these matrix elements because the transfer generator remains diagonal.
This conclusion assumes precisely the minimal current coupling and vacuum preparation stated above; a charged insertion or an additional source coupled to an operator outside this commuting algebra can invalidate it.
The state-selection argument does not require every interpolating cap profile to preserve the same supercharge pointwise, because it computes the same endpoint ray for all the specified minimal axial profiles.
The supersymmetric character of that endpoint is verified independently by its right-moving charge and conformal weight in the worked example below.
A claim about a fully supersymmetric four-dimensional smoothing would require its own auxiliary-field completion and is outside this isolated construction.
\\

\noindent
In base replica units, the shift of the weight is $k_R a_A^2/(2n)$.
The factor $1/n$ converts from the cover dilation to the base, and the neutral twist weight is $k_R(n-1/n)/8$.
The cover coordinate $t$ and base coordinate $z$ near a branch point satisfy $z=t^n$, so $z\partial_z=n^{-1}t\partial_t$.
The transformation of the stress tensor also contains the Schwarzian derivative $\{t,z\}=\frac{\partial_z^3t}{\partial_zt}-\frac32\left(\frac{\partial_z^2t}{\partial_zt}\right)^2$, which supplies the neutral twist contribution $c(n-1/n)/24$ in each chirality.
Since $c=3k_R$, this contribution is precisely $k_R(n-1/n)/8$ and is distinct from the spectral-flow shift of the cover state.
\\

\noindent
The Schwarzian term can be computed directly for $t=z^{1/n}$:
\begin{equation}
\{t,z\}=\frac{1-n^{-2}}{2z^2},\qquad
n\frac{c}{12}\{t,z\}
=\frac{c}{24}\left(n-\frac1n\right)\frac1{z^2}.
\label{junction:schwarzian}
\end{equation}
The factor $n$ sums the stress tensors of the replica copies, and the coefficient of $z^{-2}$ is the neutral twist weight.
The state on the cover contributes its additional weight divided by $n$, because its dilation generator is $n$ times the base dilation generator.
The unwrapped vertex dimension and its entropy coefficient can now be related directly.
For conjugate primary insertions with fixed operator normalization and separation $\mathcal L$, their dimensionful two-point function has the power law
\begin{equation}
\langle\mathcal V_n(\mathcal L)\mathcal V_n^\dagger(0)\rangle
\propto\mathcal L^{-2(h_L+h_R)},
\qquad
C_n^{\rm vertex}=\frac{2(h_L+h_R)}{n-1}.
\label{junction:vertexentropy}
\end{equation}
When the endpoint separation $\mathcal L$ grows by a factor $b>0$, each insertion contributes $b^{-(h_L+h_R)}$, which explains the factor of two in the exponent.
Taking the logarithm and dividing by $1-n$ converts this decaying power into a positive coefficient $2(h_L+h_R)/(n-1)$ in the one-sheet-normalized entropy.
The factor $\epsilon^{2(h_L+h_R)}$ in Eq.~(\ref{junction:normalizedvertex15}) supplies the units once for the pair of insertions.
Because $\mathcal L$ is a constant times the ball radius $R$, replacing $\ln(\mathcal L/\epsilon)$ by $\ln(R/\epsilon)$ shifts only the finite term.
For the selected lifted state, substitution of Eq.~(\ref{split:mode}) yields $C_n^{\rm vertex}=k_R[1-(n-1)s_2s_3/n]$ without inserting a value of the entropy from Ref.~\cite{Huang:2026gqx}.
These two independent contributions reproduce Eq.~(\ref{split:mode}) and fix the normalization of the selected-state exponent.
Consequently, the normalized twist selected by the prescribed smooth disk has $C_3(0)=5k_R/6$ in the isolated model; the scalar normalization of the complete smooth amplitude is evaluated separately below.
In one $T^4$ factor at balance, the right-moving fermion vertices of positive flavor sign have charges $(0,1/3,2/3)$.
Replacing the last by $-1/3$ and shifting the opposite-charge species accordingly changes the occupations and reduces the right weight from $1$ to $2/3$.
The radially evolved vacuum has zero overlap with this different charge sector.
This conclusion uses a definite disk and does not require minimizing oscillator weights or projecting onto an instantaneous ground state.
\\

\noindent
The one-sheet normalization and the sign of the entropy coefficient can also be made explicit at the vertex-observable level.
We put $\Delta_n=h_L+h_R$ and choose the conjugate endpoints to have unit two-point coefficient, so the dimensionless normalized ratio is
\begin{align}
\mathcal R_n^{\rm vertex}
&:=\epsilon^{2\Delta_n}
\langle\mathcal V_n(\mathcal L)\mathcal V_n^\dagger(0)\rangle_{\rm norm}
=\exp\!\left[-2\Delta_n\ln\frac{\mathcal L}{\epsilon}\right],
\nonumber\\
\frac{\ln\mathcal R_n^{\rm vertex}}{1-n}
&=\frac{2\Delta_n}{n-1}\ln\frac{\mathcal L}{\epsilon},
\qquad n\in\mathbb Z_{\geq2},\quad\mathcal L>\epsilon>0.
\label{junction:normalizedvertex15}
\end{align}
On one sheet the fluxes vanish, and the identity insertion has $\Delta_1=0$ and $\mathcal R_1^{\rm vertex}=1$.
The subscript norm includes this vacuum normalization, and the exponent $2\Delta_n$ in the replica ratio already counts both ends.
Multiplying this ratio by a nonzero finite constant independent of $\mathcal L/\epsilon$ adds a constant to its logarithm.
A smooth coupled cap can supply a factor that itself depends on $\mathcal L/\epsilon$, so using the vertex exponent for that cap would require computing or bounding its scalar normalization.
\\

\noindent
For the coupled four-dimensional $D_1$, the corresponding spatial source is a gauge connection along the replica angle on a three-dimensional slice.
Its variation couples to an integral of a \emph{spatial} current component, together with the auxiliary and defect operators of the resolved background.
The conserved flavor charge integrates the \emph{time} component.
Chirality identifies these components in the isolated current algebra.
Four-dimensional global charge conservation by itself supplies no such identification.
Invariance of the relevant microscopic ray under the entire radial transfer, together with its outer dilation eigenvalue, would identify the corresponding state-selection data.
Those data alone do not determine the complete amplitude, because an identity-valued source can change its scalar factor without changing the ray.
Carrying the result over to the entropy additionally requires a uniformly controlled, nonzero total leading end pairing, control of residual scalar logarithms and the stated reference subtraction and cutoff identification, as made explicit in Appendix~\ref{junction:sufficientconditions}.

\subsection[Symmetry Currents Suffice to Determine Replica Entropy]{Symmetry Currents Suffice to Determine\\ Replica Entropy}\label{junction:sufficientconditions}

\noindent
The torus example separates three pieces of information needed to repeat its argument elsewhere.
We must know the allowed energies, which of those states the two caps actually couple to, and what overall factor multiplies their amplitude.
The conditions below are sufficient for this derivation and can be tested separately in a proposed application.
The local anomaly by itself supplies only part of this information, and other derivations may require different hypotheses.
\\

\noindent
First, the sources must preserve a closed sector with a positive inner product.
This sector must contain two commuting abelian current algebras of positive level $k_R$, stress tensors with $c_L=c_R=3k_R$, and a normalizable vacuum with $L_0^A=Q_A=0$ for $A=L,R$.
It must reproduce the amplitude after dividing out the surrounding theory and the independent copies.
For an independent surface theory, this can be checked directly. In contrast, a coupled surface needs a mechanism, such as supersymmetry-protected factorization, to justify restricting the calculation to these states.
\\

\noindent
The second condition specifies the entire source transfer and its exterior generator.
The transfer must preserve the vacuum ray, or a closed current-vacuum module whose end states have nonzero vacuum components, while the exterior holonomy acts through
\begin{equation}
L_{0,A}^{\rm ext}=L_0^A+a_AQ_A+\frac{k_Ra_A^2}{2}\,\mathbf 1,
\qquad a_R=\frac{n-1}{2},\qquad a_L=\frac{n-1}{2}(s_2-s_3).
\label{junction:sufficientgenerator}
\end{equation}
The term proportional to the identity is part of the generator.
It is fixed by the current-algebra calculation in Eq.~(\ref{junction:sugawaramodes}).
Preservation of a charge sector alone is weaker than this requirement, since a neutral auxiliary source can mix its states or change their propagation energies.
When the prepared states lie in the current-vacuum module, every non-vacuum descendant has positive integer excess energy and unchanged canonical charge.
Hence, the vacuum is its unique lowest-energy propagation state.
\\

\noindent
Third, the vacuum must contribute through both ends of the cylinder and dominate their combined amplitude.
Propagation over dimensionless length $T$ is $\exp(-T H_{\rm ext})$ for a self-adjoint generator $H_{\rm ext}$ with selected vacuum energy $E_0$.
The signs in $\Psi_\pm(T)$ label the ends, and $E\in\operatorname{spec}(H_{\rm ext})\subset\mathbb R$ labels a propagation energy.
For the spectral projector $P(dE)$, the net weight $d\mu_{+-}(E)=\langle\Psi_+(T)|P(dE)|\Psi_-(T)\rangle$ must have no support below $E_0$.
This holds, for example, if one end has zero projection on every lower state.
At $E_0$ the relevant number is $A_0(T)=\langle\Psi_+(T)|P_0|\Psi_-(T)\rangle$, where $P_0$ projects onto the entire eigenspace.
For the real logarithm we require $0<a_*\leq|A_0(T)|\leq b_*<\infty$ uniformly at large $T$.
The phase may vary, but the sum of amplitudes at a degenerate energy must survive their possible cancellation.
For the contribution above $E_0$, a uniform gap $\delta>0$ and bounded end-state norms suffice, since the spectral decomposition gives
\begin{align}
\langle\Psi_+|\exp(-T H_{\rm ext})|\Psi_-\rangle
&=\exp(-TE_0)\bigl[A_0(T)+\mathcal R(T)\bigr],\nonumber\\
|\mathcal R(T)|&\leq\exp(-\delta T)\|\Psi_+\|\,\|\Psi_-\|.
\label{junction:sufficientpairing}
\end{align}
The lower bound on $|A_0(T)|$ makes the error small relative to the leading term and in absolute size.
For the fixed current-vacuum preparations, the vacuum is unique, and the first excited descendant is separated from it by a gap.
An exact normalized vacuum ray gives a pairing of unit magnitude, and a fixed smooth source with angular dependence gives a uniform positive lower bound by Eq.~(\ref{junction:coherentcap}).
Establishing either pairing requires information about the prepared state beyond its anomalous charge.
\\

\noindent
The two ingredients of Eq.~(\ref{junction:sufficientpairing}) are evident in the spectral decomposition.
For example, suppose the eigenspace at $E_0$ contains orthonormal states $|1\rangle$ and $|2\rangle$ with the same conserved charge.
If the projected end states are $P_0|\Psi_\pm\rangle=(|1\rangle\pm|2\rangle)/\sqrt{2}$, their contributions to $A_0$ are $+1/2$ and $-1/2$, so the entire coefficient of $\exp(-TE_0)$ vanishes.
For the remaining energies, we write $P_{>}=P((E_0,\infty))$ for the projection onto the spectrum strictly above $E_0$.
With the stated gap, the spectral theorem bounds the operator norm of $\exp[-T(H_{\rm ext}-E_0)]P_>$ by $\exp(-T\delta)$ for $T\geq0$.
Applying the Cauchy--Schwarz inequality to its matrix element between the two end states gives the bound on $\mathcal R(T)$ in Eq.~(\ref{junction:sufficientpairing}).
\\

\noindent
For the entropy, we need the logarithm of the magnitude of the full sum in Eq.~(\ref{junction:sufficientpairing}), which we denote by $\mathcal A(T)$.
At sufficiently large $T$, suppose $|A_0(T)|\geq a_*>0$ and $\|\Psi_+(T)\|\,\|\Psi_-(T)\|\leq K_*<\infty$.
Then the correction relative to the leading term, $z(T)=\mathcal R(T)/A_0(T)$, obeys $|z(T)|\leq(K_*/a_*)\exp(-\delta T)$.
Once $|z|\leq1/2$, the inequalities $1-|z|\leq|1+z|\leq1+|z|$ imply $|\ln|1+z||\leq2|z|$, giving
\begin{align}
\left|\ln|\mathcal A(T)|+TE_0-\ln|A_0(T)|\right|
&\leq\frac{2K_*}{a_*}\exp(-\delta T),\nonumber\\*
\lim_{T\to+\infty}\frac{\ln|\mathcal A(T)|}{T}
&=-E_0.
\label{junction:pairing-log-bound17}
\end{align}
In this range, the higher energies cannot cancel the leading term.
The bounds $a_*\leq |A_0(T)|\leq b_*$ keep its logarithm bounded even if its phase keeps changing.
Dividing by $T$ therefore isolates the energy, unless the preparation supplies an additional scalar factor whose logarithm is proportional to $T$.
\\

\noindent
The fourth condition concerns the overall size of the amplitude after we account for the known current and metric responses.
The normalized replica ratio must have no further scalar factor whose logarithm contributes at order $\ln(\mathcal L/\epsilon)$.
For the real entropy, it suffices that the modulus of the residual factor stays between two fixed positive constants as the cutoffs are removed, since its logarithm is then bounded.
A result for the complete complex logarithm would also require control of the phase.
Even an unbounded scalar logarithm in an individual amplitude cancels if its coefficient on $n$ sheets is exactly $n$ times its coefficient on one sheet.
If the starting observable is a smooth-cap partition function, its identification with a singular replica additionally requires the uniform two-cutoff control described around Eq.~(\ref{junction:nonuniformexample}).
A normalized vertex two-point function instead fixes its operator normalization directly.
It does not require that additional smooth-to-singular identification.
\\

\noindent
Under these conditions, the Schwarzian term and the exterior generator determine the selected weights, rather than assuming them:
\begin{align}
h_A^{\rm sel}
&=\frac{c_A}{24}\left(n-\frac1n\right)
+\frac{k_Ra_A^2}{2n},\nonumber\\
\Delta_n^{\rm sel}
&=\frac{k_R}{4}\left(n-\frac1n\right)
+\frac{k_R}{2n}(a_L^2+a_R^2).
\label{junction:sufficientweights}
\end{align}
Propagation between the two ends then gives a term $-2\Delta_n^{\rm sel}\ln(\mathcal L/\epsilon)$ in the logarithm of the normalized amplitude.
The overlap and remainder assumptions make every unaccounted term smaller than $\ln(\mathcal L/\epsilon)$ in this logarithm.
Dividing its coefficient by $1-n$ gives
\begin{equation}
C_n=\frac{2\Delta_n^{\rm sel}}{n-1}
=k_R\left[1-\frac{n-1}{n}s_2s_3\right],
\label{junction:sufficiententropy}
\end{equation}
where we used $c_A=3k_R$ and $1-(s_2-s_3)^2=4s_2s_3$.
The stated conditions give the anomaly--entropy relation directly from the symmetry currents, without the extended equivariant prescription.
Each input can be tested separately through the operator products, the generator in the applied sources, the cap overlaps and the overall normalization.
\\

\noindent
The importance of the scalar condition is clear when we add $v_n(s)\mathbf 1$ to any ray-preserving transfer generator.
The transfer acquires the scalar factor
\begin{equation*}
\exp\!\left[-\int_{s_{\rm in}}^{s_{\rm out}}v_n(s)\,\dd s\right],
\end{equation*}
which leaves its prepared ray, its charge, and its relative overlaps with other states unchanged.
If the additional scalar factor in the unnormalized $n$-sheet amplitude has real logarithm $\gamma_n\ln(\mathcal L/\epsilon)+o(\ln(\mathcal L/\epsilon))$, its contribution changes the entropy coefficient to
\begin{equation}
C_n^{\rm full}=C_n^{\rm current}
+\frac{n\gamma_1-\gamma_n}{n-1}.
\label{junction:identitylogshift}
\end{equation}
As a concrete case, an extra logarithm with $\gamma_3=3\gamma_1$ drops out of the three-copy entropy, even if both coefficients are large.
If $\gamma_3=3\gamma_1+\delta$, its surviving contribution is $-\delta/2$, although it leaves every charge eigenvalue unchanged.
A Ward identity that fixes the anomalous charge thus leaves this scalar response of the coupled source to be calculated.

\subsection{Endpoint Operators and Alternative Preparations}\label{cap:alternative-endpoints}

\noindent
In the free torus model, we can specify the microscopic preparation before asking which state survives.
Its target is $\mathcal M=(T^4)^{m_T}$, where $m_T$ counts torus factors and $m$ elsewhere counts winding of a brane.
We choose the regular vacuum with zero target momentum and winding, use the minimal Cartan source of Eq.~(\ref{junction:radialtransfer}), and place no charged operator at either center.
The vacuum is uniform on the target, with wavefunction $\operatorname{Vol}(\mathcal M)^{-1/2}$, so its integrated squared norm is one.
With these choices fixed, the diagonal transfer in Eq.~(\ref{junction:diagonaloverlap}) determines the overlap with the prepared state.
\\

\noindent
To see why the endpoint preserves supersymmetry, we also need the positive inner product of the torus model.
For the relevant right-moving $\mathcal N=2$ subalgebra, the adjoint pair $\mathcal Q=\bar G^+_{-1/2}$ and $\mathcal Q^\dagger=\bar G^-_{1/2}$ obeys $\{\mathcal Q,\mathcal Q^\dagger\}=2\bar L_0-Q_R$.
Here $\bar G^\pm_r$, with $r\in\mathbb Z+1/2$, are the half-integer modes of the right-moving supersymmetry currents in the Neveu--Schwarz sector, with R charges $\pm1$.
For the normalized twist state, the adjoint relation gives
\begin{equation}
\|\mathcal Q|\mathcal V_n\rangle\|^2
+\|\mathcal Q^\dagger|\mathcal V_n\rangle\|^2
=2h_R-Q_R=0.
\label{junction:workedshortening}
\end{equation}
Each squared norm is nonnegative, so their zero sum implies that both supercharges annihilate the state.
This is the supersymmetry property called shortening.
Eq.~(\ref{junction:diagonaloverlap}) answers a different question by showing that the specified disk actually prepares this state.
Applying the same reasoning to a coupled four-dimensional system would require identifying the corresponding adjoint supercharges for its sources.
\\

\noindent
The state selected at balanced $n=3$ can also be written explicitly in the replica operator basis.
With the bosonization and orientation of Appendix~\ref{std:sub3636}, the diagonal right-moving boson obeys $H_R(\bar z)H_R(0)\sim-\ln\bar z$, and the lifted state is
\begin{align}
|\mathcal V_3^{\rm lift}\rangle
&=\left[T_3:\!\exp\!\left(-\mathrm{i}\sqrt{\frac{2m_T}{3}}\,H_R\right)\!:\right](0)|0\rangle,
\nonumber\\
|\Psi^{\rm tor}_{3,\rm cap}\rangle
&=\mathcal N_{\rm cap}|\mathcal V_3^{\rm lift}\rangle,
\nonumber\\
\Psi^{\rm tor}_{3,\rm cap}[\varphi]
&=\mathcal N_{\rm cap}\langle\varphi|\mathcal V_3^{\rm lift}\rangle.
\label{junction:selected-statefunctional14}
\end{align}
The charged operator has unit two-point normalization; the colons denote normal ordering; and the scalar $\mathcal N_{\rm cap}$ contains the disk normalization after the fixed conformal map and regular source trivialization in Eq.~(\ref{junction:radialtransfer}).
The neutral three-cycle twist has weights $(2m_T/3,2m_T/3)$, while the right-moving vertex adds $(2m_T/3)/2=m_T/3$ to its right weight, giving $(h_L,h_R)=(2m_T/3,m_T)$ and $C_3=5m_T/3$.
The absence of a left vertex follows from $a_L=0$, and the sign of the right exponent is the stated orientation convention, not a change of its positive weight.
Eq.~(\ref{junction:selected-statefunctional14}) identifies the entire ray rather than merely its eigenvalues: the same scalar multiplies every allowed boundary configuration, while the detailed scalar logarithm still requires the normalization calculation below.
This operator representation is not an evaluated Gaussian functional of all boundary modes, and it is not a replacement for the coupled wavefunctional in Eq.~(\ref{junction:coupled-capfunctional14}).
\\

\noindent
{Equal charges allow a simple test of whether symmetry alone fixes the entropy coefficient.
In one torus factor we place the unit-normalized operator $\mathcal O=:\!\partial X^1\bar\partial X^1\!:$ at the center of the covering disk and its conjugate at the other endpoint.
Here $X^1$ is a compact scalar and the two derivatives act on the complex cover coordinate and its conjugate.
One derivative excites a left-moving oscillation of weight $(1,0)$ and the other excites a right-moving oscillation of weight $(0,1)$.
Together they have zero spin and raise both cover weights by one while carrying no R charge, since the Cartan source acts on the fermions.
On the replica surface each added weight is divided by $n$ by Eq.~(\ref{junction:schwarzian}), so the endpoint carrying the insertion has
\[
h_{A,n}^{\mathcal O}=h_{A,n}^{\rm lift}+\frac1n
\quad(A\in\{L,R\}),\qquad
2h_{R,n}^{\mathcal O}-Q_R=\frac{2}{n}.
\]
The last equality uses the bare relation $2h_{R,n}^{\rm lift}=Q_R$. It shows why this insertion loses the right-moving shortening of Eq.~(\ref{junction:workedshortening}).}
\\

\noindent
{The effect on the normalized coefficient depends on what is placed on the one-sheet disks.
We write $\delta\Delta_j$ for the change in the dimension of one endpoint on the $j$-sheet geometry, $j\in\{1,n\}$, at fixed regulator and separation $\mathcal L$.
Since two conjugate endpoints contribute $-2\delta\Delta_j\ln(\mathcal L/\epsilon)$ to the logarithm, Eq.~(\ref{intro:ratio}) gives
\[
\delta C_n=\frac{2(\delta\Delta_n-n\delta\Delta_1)}{n-1},
\qquad \delta\Delta_n=\frac{2}{n},\quad n\in\mathbb Z_{\geq2}.
\]
With the regular vacuum on the one-sheet disks, $\delta\Delta_1=0$ and only the numerator changes, giving $4/[n(n-1)]$.
With the same insertion on the one-sheet disks, $\delta\Delta_1=2$ and subtracting their contribution gives $-4(n+1)/n$.
For example, at three sheets the two choices give $2/3$ and $-16/3$, respectively.
Their different signs reflect which one-sheet quantity is divided out, even though both choices leave the cap charges fixed.
The bare supersymmetric entropy in Eq.~(\ref{junction:workedentropy}) uses its own specified, unexcited endpoints.}
\\

\noindent
A literal decoupled-defect realization is obtained by supporting $\mathcal M$ on the defect surface while leaving the ambient theory as a spectator.
By definition of the decoupled theory, its partition functions factorize as $Z_{D,n}=Z_{0,n}Z_{\mathcal M,n}$, so the normalized defect expectation is exactly $Z_{\mathcal M,n}$.
The replica subtraction then makes Eq.~(\ref{junction:workedentropy}) an exact defect contribution in this realization, with the ambient factor canceled rather than approximated.
The supersymmetry checked above belongs to the torus factor, whose source-dependent partition function is the entire contribution left after that cancellation.
This construction supplies an explicit anomaly--dSRE example without a further anomaly-based prescription. However, it provides no factorization or state-selection theorem for the coupled four-dimensional GW theory.
\\

\noindent
The sufficient conditions above have distinct statuses in this compact example.
The current levels and central charges are microscopic fermion and boson counts, the compact target gives a normalizable vacuum, and the chosen minimal Cartan source gives the complete diagonal transfer in Eq.~(\ref{junction:radialtransfer}).
For the axial preparation, the resulting ray is exactly the vacuum ray in its regular trivialization, so the nonzero pairing and the exclusion of lower charge-sector competitors are calculated rather than assumed.
The normalized vertex fixes the endpoint scalar normalization, while Eqs.~(\ref{cap15:polyakov}) and (\ref{cap15:benchmark}) calculate the geometric and current scalar contributions for the separately specified smooth-cap family.
The remaining cap integrals are uniformly bounded for its fixed smooth profiles, since $\alpha_A=O(v^2)$ and $ds=O(dv/v)$ give $\int_0^1\alpha_A^2\,dv/v<\infty$.
These verified statements replace extra hypotheses in the defined model; they do not assert the same source-generator or normalization properties for every completion with the same exterior holonomy.
\\

\noindent
For the GW defect of Ref.~\cite{Huang:2026gqx}, the surface couples to the surrounding fields, so the independent two-dimensional calculation cannot be applied directly.
A protected reduction could still reproduce the normalized amplitude if it gives the source evolution, the overlap between the ends, and every scalar logarithm.
The anomaly prediction supplies a target for the coupled partition-function ratio and flux response measured below.

\subsection{Cap-Radius Logarithm from Two-Dimensional Partition Function}\label{std:sub3668}

\noindent
There is a second way to check the torus result.
We change the size of the smoothed disks and measure the change of the partition function.
The term proportional to the logarithm of their relative size is the coefficient entering Eq.~(\ref{a14:matching}).
We keep the same regular vacuum, minimal axially symmetric Cartan coupling and central charges $c_L=c_R=c=3k_R$.
On the single smooth covering sphere, the polar angle runs from $0$ to $\pi$, the angle $\tau$ has period $2\pi$, and the metric reads
\begin{equation}
ds^2=R^2[f_\eta(\theta)^2 d\theta^2+
n^2\sin^2\theta\,d\tau^2] .
\label{junction:smoothspheremetric14}
\end{equation}
Both caps have angular width $0<\eta<\pi/2$, and the rescaled cap coordinate satisfies $0\le v\le1$.
In the exterior, $f_\eta=1$, and the gauge potentials for $Q_A=2J_A$ are $A_A=a_A\,d\tau$ ($A=L,R$).
At each smooth pole, we write $v$ for its angular distance divided by $\eta$.
Inside the caps, we take positive fixed-shape profiles bounded above and away from zero, with $f_\eta=n+O(v^2)$ and $A_{A,\tau}=O(v^2)$ at their centers.
These potentials define a global connection with zero total flux, with oppositely oriented flux at the two ends.
The logarithm below is the real part in a gauge-covariant normalization with the specified current-algebra stress tensor.
\\

\noindent
The disk metric near the north pole follows directly from Eq.~(\ref{junction:smoothspheremetric14}).
For $0\leq\theta\leq\eta$, the proper radial coordinate and circumference function are
\begin{align}
\rho(\theta)&=R\int_0^\theta f_\eta(t)\,\dd t,
&F_{\rm cap}(\rho)&=Rn\sin\theta(\rho),\nonumber\\
ds^2_{\rm cap}&=\dd\rho^2+F_{\rm cap}(\rho)^2\,\dd\tau^2,
&\frac{\dd F_{\rm cap}}{\dd\rho}
&=\frac{n\cos\theta}{f_\eta(\theta)}.
\label{junction:proper-capmetric14}
\end{align}
At proper distance $\rho$ from the center, a circle has circumference $2\pi F_{\rm cap}(\rho)$ because $\tau$ has period $2\pi$.
For fixed $\eta>0$, smoothness gives $F_{\rm cap}(0)=0$ and $F_{\rm cap}'(0)=1$, so small central circles have circumference $2\pi\rho$ to leading order.
Near the pole in the exterior, $f_\eta=1$ instead gives circumference slope $2\pi n$ to leading order in $\theta$.
At the cap edge, the proper distance is $\rho_c=R\eta c_f(\eta)$, with $c_f(\eta)=\int_0^1 f_\eta(\eta v)\,\dd v$ bounded above and away from zero for the fixed-shape profiles considered here.
Thus, replacing $\ln(1/\eta)$ by $\ln(R/\rho_c)$ adds only the bounded term $-\ln c_f(\eta)$ and leaves the coefficient of the growing logarithm unchanged.
\\

\noindent
The complete covering sphere is denoted by $\Sigma\simeq S^2$, including its two resolved poles.
We define $x\in\mathbb R$ with $x=0$ at the equator and $dx=f_\eta\,d\theta/(n\sin\theta)$.
Outside the caps $x=n^{-1}\ln\tan(\theta/2)$, so their outer edges are at $x=\pm X$, where $X=n^{-1}\ln\cot(\eta/2)$.
In the same coordinates, a smooth reference sphere has $g_0=R^2\operatorname{sech}^2x\,(dx^2+d\tau^2)$.
We write $g=\exp(2\sigma)g_0$.
In the exterior, $\sigma=\ln[n\cosh x/\cosh(nx)]$.
Here $\cosh x=[\exp(x)+\exp(-x)]/2$, $\sinh x=[\exp(x)-\exp(-x)]/2$, $\tanh x=\sinh x/\cosh x$, and $\operatorname{sech}x=1/\cosh x$.
The Weyl factor $\sigma$ is the logarithm of the local change in length units between $g$ and $g_0$.
The integrated trace anomaly, also called the Polyakov--Liouville Weyl cocycle, is the finite change of $\ln Z$ obtained by integrating its infinitesimal response to this rescaling.
In these conventions, the geometric part is the following contribution to $\ln Z[g]-\ln Z[g_0]$~\cite{Lunin:2000yv},
\begin{equation}
\frac{c}{24\pi}\int_\Sigma\dd^2y\sqrt{g_0}\,
\big[(\nabla_0\sigma)^2+\mathcal R_0\sigma\big].
\label{cap15:polyakov}
\end{equation}
The sign and coefficient of this finite Weyl response follow by integrating along $g_t=\exp(2t\sigma)g_0$, with $0\leq t\leq1$.
At fixed positive cap width, each metric in this interpolation is a smooth metric on the closed sphere and obeys
\begin{align}
\frac{d}{dt}\ln Z[g_t]
&=\frac{c}{24\pi}\int_\Sigma\dd^2y\sqrt{g_t}\,\sigma\mathcal R_t,
&\sqrt{g_t}\mathcal R_t
&=\sqrt{g_0}(\mathcal R_0-2t\nabla_0^2\sigma),
\nonumber\\
\ln Z[g]-\ln Z[g_0]
&=\frac{c}{24\pi}\int_\Sigma\dd^2y\sqrt{g_0}
(\sigma\mathcal R_0-\sigma\nabla_0^2\sigma).
\label{junction:weylpath}
\end{align}
Here $\nabla_0^2=g_0^{ab}\nabla_a\nabla_b$ is the Laplacian of the reference metric, summed over the two coordinates $a,b=1,2$.
Integration by parts converts $-\int_\Sigma\dd^2y\sqrt{g_0}\,\sigma\nabla_0^2\sigma$ into $\int_\Sigma\dd^2y\sqrt{g_0}(\nabla_0\sigma)^2$.
We do this on the entire smooth sphere, which has no edge, before estimating the exterior and the two caps separately.
The two chiralities contribute $(c_L+c_R)/(48\pi)=c/(24\pi)$ when $c=c_L=c_R$, giving the coefficient in Eq.~(\ref{cap15:polyakov}).
\\

\noindent
On $|x|<X$,  we have $\partial_x\sigma=\tanh x-n\tanh(nx)$.
Its squared integral is $2(n-1)^2X+O(1)$, since the deviation from its asymptotic square is integrable.
The curvature term is bounded since $\sqrt{g_0}\mathcal R_0=2\operatorname{sech}^2x$ and $|\sigma|\lesssim 1+|x|$ uniformly.
On the northern cap, $\partial_x\sigma=n\cos\theta/f_\eta+\tanh x =O(v^2)+O(\exp(2x))$.
Since $dx=O(dv/v)$, its squared integral is uniformly bounded in $\eta$.
The southern cap obeys the reflected estimate.
Including the $2\pi$ angular integral, the coefficient of $\ln(1/\eta)$ in Eq.~(\ref{cap15:polyakov}) is $c(n-1)^2/(6n)$.
\\

\noindent
The coefficient follows by multiplying $2(n-1)^2X$ by the angular integral $2\pi$ and the prefactor $c/(24\pi)$.
The result is $c(n-1)^2X/6$, and $X=n^{-1}\ln(1/\eta)+O(1)$ gives the stated logarithm.
The remainder estimates require fixed smooth cap profiles as $\eta$ changes, because a profile carrying an additional shrinking scale could generate another logarithm.
\\

\noindent
The exterior estimate follows from $\tanh x=\operatorname{sgn}(x)+O(\exp(-2|x|))$ and its version with argument $nx$.
For fixed $n>1$, the difference between $(\partial_x\sigma)^2$ and $(n-1)^2$ is integrable on both half-lines, leaving an error bounded independently of the collar length $X$.
On a cap, the potentially singular measure is only $dv/v$, whereas the squared derivative is bounded by a constant times $v^4+\exp(4x)$.
The first contribution is controlled by $\int_0^1v^3\,dv=1/4$, and the second is bounded by $\int_{-\infty}^{-X}\exp(4x)\,dx=\exp(-4X)/4$ at the northern pole.
The same argument bounds the squared gauge potential because its regularity is $A_{A,\tau}=O(v^2)$.
These estimates explain why the growing logarithm comes from the exterior cylinder length and not from a divergent evolution within either fixed-shape cap.
The neutral coefficient also follows from the two-twist covering calculation in Ref.~\cite{Lunin:2000yv}, after converting cutoff conventions.
\\

\noindent
For the flux contribution, we use the circumference-$2\pi$ cylinder in the $x$ coordinate.
Relative to the neutral vacuum, spatial Cartan holonomies raise the energy of the unwrapped vacuum by $k_R(a_L^2+a_R^2)/2$~\cite{Benjamin:2020swg}.
Axial symmetry and minimal coupling preserve its ray during each cap evolution.
The integral of the local holonomy squared on either rescaled cap is finite because $A_{A,\tau}=O(v^2)$ and $|dx|=O(dv/v)$.
The constant exterior energy shift acts for a cylinder length $2X$ and enters $\ln Z$ with a minus sign.
With $L=\ln(1/\eta)$, we write the smooth partition function as $\ln Z=(c/3)\ln(R/\epsilon)+B_n^{\rm 2d}L+ O(1)$ after removal of power divergences and in the separated-cutoff limit.
Thus, the Weyl integral and the current algebra give
\begin{align}
B_n^{\rm 2d}
&=\frac{c(n-1)^2}{6n}-\frac{k_R}{n}(a_L^2+a_R^2)\nonumber\\
&=\frac{k_R(n-1)^2}{n}s_2s_3 .
\label{cap15:benchmark}
\end{align}
The last line uses $a_R=(n-1)/2$ and $a_L=(n-1)(s_2-s_3)/2$.
\\

\noindent
The simplification uses $c=3k_R$ and
\begin{equation}
a_L^2+a_R^2=\frac{(n-1)^2}{4}(1+f^2),\qquad
\frac12-\frac{1+f^2}{4}=s_2s_3.
\end{equation}
Two short lengths enter the calculation.
The ultraviolet cutoff $\epsilon$ sets the shortest resolvable distance for the fields, and $R\eta$ is the physical size of the smoothed part of the surface.
We first remove the field cutoff at a fixed cap size, then compare smaller caps successively at the same sphere radius and replica number.
The coefficient $B_n^{\rm 2d}$ measures the logarithm in this second comparison.
At balanced $n=3$, the geometric part adds $2k_R/3$ and the flux part subtracts $k_R/3$, leaving $k_R/3$ in total.
At either one-charge endpoint, the two parts cancel.
This smooth calculation therefore checks the compact model separately from the endpoint-weight calculation.
Agreement of these coefficients checks the value required by cutoff matching.
However, it does not by itself establish a uniform simultaneous cutoff limit.
The four-dimensional spatial-current response of $D_1$ and its couplings to the background auxiliary fields lie outside this two-dimensional calculation.
\\

\noindent
The same coefficient allows us to relax axial symmetry for the two-dimensional gauge source inside the caps.
We keep the axisymmetric metric and the same flat exterior connection, work in radial gauge, and require the smooth, nonzero Fourier components of $A_\tau$ to have fixed rescaled profiles supported inside the caps and vanishing on an outer collar.
A smooth one-form in this gauge has $A_\tau=O(v^2)$ at the pole.
In one chirality, the integer mode labels are $m,p\in\mathbb Z$, and $[J_m,J_p]=k_R m\delta_{m+p,0}$ and $[L_0,J_m]=-mJ_m$.
Thus, a linear current source can create only current descendants of the initial vacuum, all with $Q=0$ in its regular trivialization.
In the interaction picture, the commutator of two such linear sources is a multiple of the identity.
Normal ordering the evolution therefore yields a scalar exponential times an exponential of current-creation operators on the vacuum.
At a finite mode cutoff, its vacuum component is nonzero.
The continuum and shrinking-cap limits require a uniform bound on the oscillator norm and on the real scalar exponent, which the fixed smooth profiles and the source-free outer collar supply below after the same local contact-term normalization.
Higher descendants have positive integer excess energy throughout the constant exterior, since the holonomy shift there depends only on $Q$.
For these normalized end states, their absolute excited-state contribution after removal of the vacuum exponential is $O(\exp(-2X))$, by the unit gap in this module and Cauchy--Schwarz.
The uniform lower bound on the vacuum pairing then makes its relative contribution of the same order.
\\

\noindent
In the current vacuum module, a descendant is obtained by acting with one or more negative current modes, and its excess $L_0$ eigenvalue is the sum of their positive mode numbers.
All such descendants have $Q=0$, because $[J_0,J_m]=0$, while the vacuum itself remains the unique level-zero vector in this module.
For fixed finite-norm end states, the norm of exterior propagation restricted to levels at least one is at most $\exp(-2X)$; the inequality $|\langle u,v\rangle|\leq\|u\|\|v\|$ then bounds their total contribution.
For the cap states used here, the uniform coherent-state bound below verifies both the required norm control and the lower bound on their vacuum coefficients.
A nonzero coefficient at each fixed $\eta$ would not suffice on its own, because it could approach zero exponentially in the exterior length.
Thus, angular structure in the cap changes the prepared vector but leaves Eq.~(\ref{cap15:benchmark}) unchanged under these conditions.
\\

\noindent
The nonzero vacuum coefficient also appears in oscillator notation.
At a finite positive-integer cutoff $M_{\rm osc}$, the oscillator sums run over $m=1,\ldots,M_{\rm osc}$.
After normal ordering, the following formulas denote their limit as $M_{\rm osc}\to\infty$, whose existence is controlled by the norm bound below:
\begin{align}
|\Psi\rangle&=\exp(C_{\rm cap})|\widehat\Psi\rangle,\qquad
|\widehat\Psi\rangle=
\exp\!\left(\sum_{m=1}^{\infty}\lambda_mJ_{-m}\right)|0\rangle,
\nonumber\\
\langle\widehat\Psi|\widehat\Psi\rangle
&=\exp\!\left(k_R\sum_{m=1}^{\infty}m|\lambda_m|^2\right).
\label{junction:coherentcap}
\end{align}
The angular components of the cap source set the excitation amplitudes $\lambda_m$, and the prescribed local normalization and central commutators give the finite scalar $C_{\rm cap}$.
Two current modes commute to a number, which commutes with all remaining modes, so expanding the ordered exponential produces only linear currents and a scalar.
For a fixed smooth profile with a source-free collar, one bound $\sum_{m=1}^{\infty}m|\lambda_m(\eta)|^2\leq M$ holds for every sufficiently small width $\eta$.
After normalizing $|\psi\rangle=|\widehat\Psi\rangle/\|\widehat\Psi\|$, this gives the vacuum overlap
\begin{equation}
|\langle0|\psi\rangle|
=\exp\!\left[-\frac{k_R}{2}\sum_{m=1}^{\infty}m|\lambda_m(\eta)|^2\right]
\geq\exp(-k_RM/2)>0.
\label{junction:uniformcoherent}
\end{equation}
The unique vacuum in this module makes the leading two-end pairing the product of these coefficients, so no degeneracy cancellation is possible.
\\

\noindent
The uniform estimate follows directly from the source-to-state map.
We translate the conformal radial coordinate so that the outer cap edge is $u=0$, and denote by $j_{-m}(u,\eta)$ the coefficient of $J_{-m}$ in its linear source Hamiltonian, with $m=1,2,\ldots$ and $-\infty<u\le0$.
The smooth fixed profiles have integrable radial coefficients at $u\to-\infty$, since regularity gives $j_{-m}=O(v^2)$ and $du=O(dv/v)$, and their angular Fourier coefficients obey uniform decay of every fixed inverse power of $m$.
If the nonzero Fourier sources vanish on an outer collar of fixed conformal width $d_0>0$, propagation of a level-$m$ creation operator to the edge gives
\begin{equation}
|\lambda_m(\eta)|
\leq\int_{-\infty}^{-d_0}\!du\,
|j_{-m}(u,\eta)|\exp(mu)
\leq K_p\exp(-md_0)(1+m)^{-p},
\label{junction:sourcecoherentbound}
\end{equation}
with $K_p$ independent of small $\eta$ for every fixed positive integer $p$.
Squaring this estimate, multiplying by $m$ and summing gives the finite bound $M$ in Eq.~(\ref{junction:uniformcoherent}).
Current contractions contribute scalar integrals bounded by $k_Rm|j_m(u,\eta)j_{-m}(u',\eta)|\exp[-m|u-u'|]$ for $m\geq1$ and $u,u'\leq-d_0$.
Integrating over this full square bounds the ordered integral, and radial integrability and Fourier decay give uniform convergence of its sum over $m$.
The bounded geometric integrals and the prescribed local terms then bound $\operatorname{Re}C_{\rm cap}$, keeping the scalar modulus finite and away from zero.
\\

\noindent
The two-cap contraction can also be evaluated exactly within one chiral current module after removing its exterior vacuum energy.
We write $\lambda_{m,\pm}$ for the two coherent-state coefficients, with $m=1,2,\ldots$, and set $M_\pm=\sum_{m=1}^{\infty}m|\lambda_{m,\pm}|^2\leq M$ using a common uniform bound for the two caps.
The vacuum obeys $L_0|0\rangle=0$, and the normalized vectors of Eq.~(\ref{junction:uniformcoherent}) satisfy
\begin{gather}
\begin{aligned}
\mathcal P(X)
&:=\langle\psi_+|\exp(-2XL_0)|\psi_-\rangle\nonumber\\*
&=\exp\!\left[-\frac{k_R}{2}(M_++M_-)
+k_R\sum_{m=1}^{\infty}m\overline{\lambda_{m,+}}\lambda_{m,-}
\exp(-2Xm)\right].
\end{aligned}\nonumber\\*
\left|\ln|\mathcal P(X)|+\frac{k_R}{2}(M_++M_-)\right|
\leq k_R\sqrt{M_+M_-}\exp(-2X),\qquad X\geq0.
\label{junction:coherent-pairing19}
\end{gather}
Propagation over length $2X$ multiplies a level-$m$ excitation by $\exp(-2Xm)$ because $\exp(-2XL_0)J_{-m}\exp(2XL_0)=\exp(-2Xm)J_{-m}$.
The commutator $[J_m,J_{-p}]=k_Rm\delta_{mp}$ pairs equal modes $m,p=1,2,\ldots$ from opposite ends, giving the mixed sum in the exponent.
Cauchy--Schwarz bounds that sum before its $k_R$ factor by $\sqrt{M_+M_-}\exp(-2X)$ even when the amplitudes are complex.
The pairing is a nonzero exponential whose real logarithm approaches the bounded vacuum term up to this error.
For the full partition function of the isolated theory, we multiply the two chiral pairings and restore both bounded cap factors.
\\

\noindent
For the full left-right transfer, the two end states consequently give
\begin{equation}
Z_{\rm cyl}
=\exp(-2X E_0)\left[
\langle\Psi_+|0\rangle\langle0|\Psi_-\rangle
+O(\exp(-2X))\right],
\label{junction:cylinderspectral}
\end{equation}
where $E_0$ is the vacuum energy for fixed exterior holonomies, and the remaining states in the current vacuum module have at least unit excess energy.
For the stated fixed-profile preparations, Eq.~(\ref{junction:uniformcoherent}) bounds the modulus of the leading coefficient away from zero uniformly as $X$ grows, and the norm bound controls it from above.
Its real logarithm therefore contributes only a bounded term; nonvanishing of each overlap at individual widths would not prove this conclusion.
The normalization of the two cap states must remain fixed when comparing widths; a width-dependent multiplicative insertion would define a different observable and could change the extracted logarithm.
\\

\noindent
The two isolated boundary calculations can now be compared without using the entropy prescription as an input.
The smooth sphere has common-scale coefficient $c/3=k_R$ and cap coefficient $B_n^{\rm 2d}$, whereas the selected vertex has coefficient $C_n^{\rm vertex}$.
Their independently evaluated expressions satisfy
\begin{equation}
k_R-\frac{B_n^{\rm 2d}}{n-1}
=k_R\left[1-\frac{n-1}{n}s_2s_3\right]
=C_n^{\rm vertex}.
\label{junction:twoboundaryroutes}
\end{equation}
The first equality follows from Eq.~(\ref{cap15:benchmark}), and the second follows from the selected Fourier spectrum in Eq.~(\ref{junction:vertexentropy}).
Identifying the smooth sphere with a singular observable still specifies how the cap cutoff matches the ultraviolet cutoff.
For the coupled defect, $B_n^{D_1}$ replaces $B_n^{\rm 2d}$ and contains additional ambient and auxiliary-source responses, which the isolated identity does not evaluate.

\subsection{Cutoff Matching and Error Bounds}

\noindent
For the interacting GW defect, we can determine what the smooth-cap calculation would yield if the proposed entropy were correct.
Appendix~\ref{std:sub3384} gives $\lim_{\eta\downarrow0}w_n^{\rm smooth}(\eta)=k_R$ when the limits are taken in the stated order, and the round one-sheet normalization gives $w_1=k_R$ and $B_1=0$.
If the joint removal of cutoffs satisfies Eq.~(\ref{loc2:two-scale-expansion}), shrinking the three-sheet cap contributes the further coefficient $B_3^{D_1}$, giving $w_3^{\rm matched}=k_R+B_3^{D_1}$.
We can therefore solve for the required cap coefficient before using the torus as a reference.
\begin{align}
C_3^{\rm anom}
&=\frac{3k_R-w_3^{\rm required}}2=\frac{5k_R}{6},
&w_3^{\rm required}&=\frac{4k_R}{3},\nonumber\\
B_3^{\rm required}
&=w_3^{\rm required}-k_R=\frac{k_R}{3}.
\label{junction:requiredcapbeforecomparison}
\end{align}
For example, at three copies the replica subtraction divides $3k_R-w_3^{\rm matched}$ by two.
Producing $5k_R/6$ therefore requires $w_3^{\rm matched}=4k_R/3$, one third of $k_R$ above the smooth fixed-width result in the stated ordered limit.
This gives a target for the coupled calculation under the matching assumptions and uses no factorization into free fields.
\\

\noindent
For the simple Levi defect, our reference consists of $N-1$ independent compact $T^4$ models, each with $c_L=c_R=6$ and $k_R=2$.
Both calculations use the same induced metric, cap widths, and exterior holonomies.
The reference fields couple minimally to the Cartan sources, while the four-dimensional calculation retains the full balanced source multiplet.
At fixed sphere radius and renormalization scale, we divide the renormalized defect-to-empty ratio by the product of the reference sphere partition functions.
We call the logarithm of the magnitude of this quotient $H_n(\eta)$.
At each width, the intrinsic Euler anomaly responds only to the common metric and its coefficient $b=6(N-1)$, which both computations share.
This part cancels before taking any limit, allowing the ratio to probe what the surrounding fields and their sources add.
\\

\noindent
The matched quantity is explicitly
defined in Eq.~(\ref{junction:matchedreference}).
The numerator of Eq.~(\ref{junction:matchedreference}) measures how inserting the interacting surface defect changes its four-dimensional partition function.
The denominator is a separate calculation on the same induced surface, using the specified torus current sources and normalization.
The real logarithm turns their ratio into a subtraction, so any identical metric response cancels even when the four-dimensional quantum fields remain fully coupled.
The superscript $\mathrm{ren}$ means that each partition function was renormalized at a fixed positive width.
The width is then varied at fixed sphere radius, renormalized couplings, and subtraction convention, over a range where all the amplitudes are finite and nonzero.
\\

\noindent
An Euler cocycle is the finite Weyl response obtained by integrating the intrinsic curvature term in the two-dimensional trace anomaly.
Equality of the induced metrics and intrinsic anomaly coefficients makes the entire Euler contribution equal at each width, a stronger match than equality of total flux.
The reference also has the same total $k_R=2(N-1)$ as the defect.
The isolated torus fields have no coupling to the spatial currents of the four-dimensional theory or to its extra auxiliary sources, so those effects must still be measured in the coupled numerator.
Comparing $H_n$ at two widths by Eq.~(\ref{cap15:slope}) then isolates the difference of the cap logarithms,
as expressed in Eq.~(\ref{cap15:double}).
The equality holds at balance when the four-dimensional smooth finite part has a single cap logarithm plus a bounded remainder.
\\

\noindent
The third-replica difference can be derived directly by separating the two logarithms in Eq.~(\ref{junction:matchedreference}).
At fixed sphere radius, renormalized couplings, and common subtraction convention, we put $L_\eta=\ln(1/\eta)$ for $0<\eta<1$ and write
\begin{align}
\mathcal W_3^{\rm GW}(\eta)
&:=\ln\left|\frac{Z_{D_1,3}^{\rm ren}(\eta)}
{Z_{0,3}^{\rm ren}(\eta)}\right|
=B_3^{\rm GW}L_\eta+r_{\rm GW}(\eta),\nonumber\\
\mathcal W_3^{\rm tor}(\eta)
&:=\ln\left|\bigl[Z_{T^4,3}^{\rm ren}(\eta)\bigr]^{N-1}\right|
=B_3^{\rm tor}L_\eta+r_{\rm tor}(\eta),\nonumber\\
H_3(\eta)
&=\bigl(B_3^{\rm GW}-B_3^{\rm tor}\bigr)L_\eta
+r_{\rm GW}(\eta)-r_{\rm tor}(\eta),\nonumber\\
\mathcal D_3
&=B_3^{\rm GW}-B_3^{\rm tor}
=B_3^{D_1}-\frac{k_R}{3}.
\label{junction:residualdecomposition14}
\end{align}
The symbols $B_3^{\rm GW}$ and $B_3^{D_1}$ denote the same cap coefficient, and Eq.~(\ref{cap15:double}) assumes bounded remainders $r_X=O(1)$ for $X\in\{\mathrm{GW},\mathrm{tor}\}$.
The known torus term already counts both ends and all $N-1$ factors, giving $B_3^{\rm tor}=(N-1)B_3^{T^4}=2(N-1)/3=k_R/3$.
Subtracting the two measured logarithms uses $\ln|A/B|=\ln|A|-\ln|B|$ and requires no factorization of the interacting theory.
A zero slope $\mathcal D_3$ means the two measurements have the same leading growth as the cap narrows, even if their bounded parts and their prepared states differ.
Identifying this ordered measurement with an entropy in the singular geometry still requires the uniform cutoff matching specified above.
\\

\noindent
The same subtraction can be applied after normalizing each theory by its one-sheet amplitude.
At fixed positive $\eta$, we denote the two nonzero renormalized amplitudes by $A_n^{\rm GW}=Z_{D_1,n}^{\rm ren}/Z_{0,n}^{\rm ren}$ and $A_n^{\rm tor}=[Z_{T^4,n}^{\rm ren}]^{N-1}$, with all quantities evaluated in the common convention of Eq.~(\ref{junction:matchedreference}).
The corresponding replica ratios satisfy the exact algebraic identity
\begin{align}
\mathcal R_n^X&=\frac{A_n^X}{(A_1^X)^n},
\qquad X\in\{\mathrm{GW},\mathrm{tor}\},\quad n\in\mathbb Z_{\geq2},
\nonumber\\
\ln\left|\frac{\mathcal R_n^{\rm GW}}{\mathcal R_n^{\rm tor}}\right|
&=H_n(\eta)-nH_1(\eta).
\label{junction:normalizedresidual15}
\end{align}
Under the stated joint-cutoff matching for both theories and their common scale-anomaly normalization, the residual cap coefficients therefore shift the entropy by $(n\mathcal D_1-\mathcal D_n)/(n-1)$.
The round normalization has $\mathcal D_1=0$, so at $n=3$ this shift is $-\mathcal D_3/2$ relative to the computed reference value $5k_R/6$.
The finite-width identity needs no factorization of the GW amplitude, whereas extracting the singular logarithmic coefficient from it still needs the uniformity assumptions; it does not evaluate the unknown $\mathcal D_3$.
\\

\noindent
The torus calculation in Eq.~(\ref{cap15:benchmark}) independently gives $B_3^{\rm ref}=k_R/3$, which equals the required value in Eq.~(\ref{junction:requiredcapbeforecomparison}).
With this reference, the anomaly prediction and the stated cutoff matching would give $\mathcal D_3=0$.
For example, a nonzero constant in $H_3(\eta)$ disappears when we subtract the two widths, so two different partition functions can pass this slope test.
The test concerns the original interacting defect with the specified sources and normalization.
\\

\noindent
One can isolate a logarithm without knowing the constant part of the amplitude.
At width $\eta$, suppose that $H_n(\eta)=\mathcal D_n\ln(1/\eta)+r_n(\eta)$, where $r_n$ stays bounded as the cap shrinks.
At width $\eta^q$, the measurement multiplies the logarithm by $q$, so subtracting the two measurements leaves $(q-1)\mathcal D_n\ln(1/\eta)+r_n(\eta^q)-r_n(\eta)$.
Division by $(q-1)\ln(1/\eta)$ removes the bounded difference in the limit.
Here $q>1$ is a fixed choice of widths, independent of the STU charge parameters $q_i$.
A residual power divergence or a squared logarithm would also survive this procedure. It must be identified before the result can be interpreted as $\mathcal D_n$.
\\

\noindent
A finite-width estimate makes the error in this logarithmic extraction explicit.
We denote the quotient before taking the limit by $\widehat{\mathcal D}_n(\eta;q)$ and suppose that $|r_n(\eta)|\leq M_n$ for $0<\eta<\eta_0<1$.
For fixed $q>1$ and sufficiently small $\eta$, the same decomposition gives
\begin{equation}
\left|\widehat{\mathcal D}_n(\eta;q)-\mathcal D_n\right|
=\frac{|r_n(\eta^q)-r_n(\eta)|}{(q-1)\ln(1/\eta)}
\leq\frac{2M_n}{(q-1)\ln(1/\eta)}.
\label{junction:residualfiniteerror}
\end{equation}
For a concrete pair of widths, $q=2$ compares $\eta$ with $\eta^2$ and bounds the uncertainty in the measured slope by $2M_n/\ln(1/\eta)$.
Replacing both widths by their squares doubles the logarithmic separation and halves this bound.
Under the cutoff-matching assumptions, the entropy estimate $5k_R/6-\widehat{\mathcal D}_3/2$ therefore has error at most $M_3/[(q-1)\ln(1/\eta)]$ relative to $C_3^{\rm matched}$.
This estimate covers the bounded remainder at finite width, while using the same result when the ultraviolet cutoff and width vanish together requires a separate estimate on that path.
\\

\noindent
The subtraction defining $\mathcal D_n$ follows from the computed reference partition function, independently of the entropy prescription; its vanishing is a further predicted condition.
The anomaly prediction together with the matching conditions of Eq.~(\ref{a14:matching}) would then imply $\mathcal D_3=0$.
More generally, under the same matching, the measured value determines the entropy shift, $C_3^{\rm matched}=5k_R/6-\mathcal D_3/2$.
A nonzero measured limiting residual falsifies the combination of that entropy prediction and the specified cutoff matching.
If the result vanishes, extracting the singular entropy still requires control over simultaneously removing the two cutoffs.
\\

\noindent
The numerical residual is reference dependent, although the reconstructed coupled coefficient is not.
We denote the full reference denominator in Eq.~(\ref{junction:matchedreference}) by $Z_{{\rm ref},n}$ and consider another fully normalized reference with
\begin{align}
\operatorname{Re}\ln\frac{Z'_{{\rm ref},n}}{Z_{{\rm ref},n}}
&=\Delta B_n^{\rm ref}\ln(1/\eta)+O(1),\nonumber\\
\mathcal D'_n&=\mathcal D_n-\Delta B_n^{\rm ref},
&\mathcal D'_n+B_n^{{\rm ref}\prime}
&=\mathcal D_n+B_n^{\rm ref}=B_n^{D_1}.
\label{junction:referencechange}
\end{align}
A bounded reference change leaves the slope unchanged.
In contrast, a new logarithmic normalization shifts the benchmark and must be included explicitly.
The target for the new third-replica residual is therefore $k_R/3-B_3^{{\rm ref}\prime}$, which need not be zero.
Holding the chosen reference and cap normalization fixed makes Eq.~(\ref{cap15:double}) a definite observable, while excluding arbitrary width-dependent insertions that would change the observable itself.
\\

\noindent
The distinction between the ordered and simultaneous limits can be made explicit without assuming a particular microscopic correction.
For example, an otherwise uncomputed term of the form
\begin{equation}
\delta G(\epsilon,\eta)
=\frac{\epsilon/(\eta R)}{1+\epsilon/(\eta R)}
\ln\frac{R}{\epsilon}
\label{junction:nonuniformexample}
\end{equation}
vanishes as $\epsilon\to0$ at every fixed positive $\eta$, and hence is invisible to the renormalized smooth-width slope.
Along a simultaneous path $\eta=\zeta\epsilon/R$ with fixed $\zeta>0$, the same expression becomes $(1+\zeta)^{-1}\ln(R/\epsilon)$ and changes the singular logarithmic coefficient.
This example is a mathematical demonstration of the required uniformity, not a claim that such a term is present in the defect theory.
The actual matching calculation must exclude terms of this type, or determine their contribution, in the microscopic two-regulator expansion.
\\

\noindent
A first derivative at one sheet cannot detect a cap contribution proportional to $(n-1)^2$.
The replica entropy divides the subtracted partition coefficient by $1-n$, so this contribution first changes the entropy at order $n-1$.
At three sheets, measuring $\mathcal D_3$ with two smooth cap widths can reveal a difference that the one-sheet normalization and the anomaly polynomial leave undetermined.
Turning that measured slope into a shift of the singular entropy still requires control along the path on which both regulators are removed.
\\

\noindent
The residual coefficient also distinguishes two possible large-rank behaviors.
To see how it enters the entropy, we hold $R$ and all renormalized couplings fixed.
At balance, the reference partition function has cap logarithm $k_R/3$ at $n=3$.
Hence a measured $\mathcal D_3$ would give $B_3^{D_1}=k_R/3+\mathcal D_3$ by Eq.~(\ref{cap15:double}).
We suppose that the smooth common-scale coefficient is $k_R$ and the matched limit adds exactly this cap logarithm with $B_1=0$, as in Eq.~(\ref{a14:matching}).
The three-sheet partition coefficient becomes $w_3=4k_R/3+\mathcal D_3$.
Subtracting three one-sheet copies gives $(3w_1-w_3)/2=5k_R/6-\mathcal D_3/2$, fixing the sign and the factor of two with $w_1=k_R$.
\\

\noindent
For the simple Levi defect, substituting $k_R=2(N-1)$ gives the matched entropy coefficient $5(N-1)/3-\mathcal D_3/2$.
Matching the anomaly prescription at finite rank then requires $\mathcal D_3=0$.
Matching only the leading classical straight-probe result requires the weaker condition $\lim_{N\to\infty}\mathcal D_3/N=0$.
If the physical coefficient instead has the value $3N/2+o(N)$ from real minimization, its leading difference from $5N/3$ is $-N/6$, which requires $\lim_{N\to\infty}\mathcal D_3/N=1/3$.
The comparison uses two smooth cap widths at $n=3$ with the same microscopic sources and renormalization convention in the original coupled theory.
It requires no extrapolation from one sheet, and the classical calculation supplies only the order-$N$ term.
\\

\noindent
The residual is in principle calculable from the interacting theory, and several routes address the same missing information.
A direct route evaluates the complete renormalized coupled defect-to-empty ratio at the two cap widths entering Eq.~(\ref{cap15:double}), with the same ambient coupling and full source multiplet.
A localization route would first need a balanced $D_1$ background, supercharge, contour and cap normalization compatible with that observable; the polar obstruction in Appendix~\ref{std:sub3048} and the fixed-profile one-charge scale result cannot be bypassed by determinant homogeneity alone.
A source-response route integrates the full connected and contact response of Appendix~\ref{std:sub3801} with a same-family baseline, as explained in Eq.~(\ref{response12:integral}), before extracting its cap logarithm.
A holographic route requires the contributing Euclidean saddle sum, its contour, and normalized endpoint pairings; an off-shell real infimum or a Lorentzian rotating cap alone supplies none of these.
A classical probe approximation accesses only the leading large-rank part of this last route, while finite-rank corrections require quantum contributions.
None of these routes has evaluated the balanced coupled $\mathcal D_3$ here, and reconstructing the singular entropy would still require the uniform joint-limit control stated above.

\subsection{Measuring How Coupled Defects Respond to Changes in Flux}\label{std:sub3801}

\noindent
One way to probe the unknown response is to vary the left symmetry flux while keeping $n$, the right flux $a_R$, and the GW defect fixed.
The left flux is $a_L=(n-1)(s_2-1/2)$ in the connection coupled to $2J_L$.
At each value we extract $w_n(a_L)$ from the coefficient of $\ln(R/\epsilon)$ in $\operatorname{Re}\ln[Z_{D,n}(a_L)/Z_{0,n}(a_L)]$.
Subtracting the $n$ independent one-sheet logarithms and dividing by $1-n$ gives $C_n=(n w_1-w_n)/(n-1)$.
For comparison, both the prescription of Ref.~\cite{Huang:2026gqx} and the free calculation with a fixed lift predict the following simple quadratic response.
\begin{align}
w_n(a_L)-w_n(0)&=-k_R a_L^2/n,\nonumber\\
\partial_{a_L}^2 w_n&=-2k_R/n .
\label{split:response}
\end{align}
For the original coupled defect, the second line is an independent question about a correlation function.
We suppose that the cap family admits a common local regulator, a differentiable action, and a fixed integration domain, with defect insertions, background counterterms, and measure variations incorporated into the regulated action $S_X$ of each ensemble.
The partition functions must be nonzero in the neighborhood where their logarithms are differentiated.
For each ensemble $X\in\{D,0\}$, two derivatives of its path integral give
\begin{align}
H_X&:=\langle (\partial_{a_L}S_X)^2\rangle_{X,c}
-\langle\partial_{a_L}^2 S_X\rangle_X
=\partial_{a_L}^2\ln Z_X,\nonumber\\
\partial_{a_L}^2 w_n
&=\bigl[\operatorname{Re}(H_D-H_0)\bigr]_{\log}.
\label{junction:coupledresponse}
\end{align}
The second equality assumes that the common logarithm extraction commutes with differentiation, with a sufficient uniformity condition given below.
The second expectation includes contact terms, including those from the smooth source multiplet.
\\

\noindent
Moving the flux changes the weight assigned to each field configuration. It can also change the operator whose expectation we take.
The first effect gives the connected correlation $\langle AB\rangle_c=\langle AB\rangle-\langle A\rangle\langle B\rangle$, where the subtraction comes from differentiating the partition function that normalizes the expectation.
Since $\partial_{a_L}\ln Z_X=-\langle\partial_{a_L}S_X\rangle_X$, the second effect contributes $-\langle\partial_{a_L}^2 S_X\rangle_X$ when the operator itself changes with the flux.
This derivative and the local regulator terms include contributions where the two source variations occur at the same point, called contact terms.
They are required for the chain rule if we express the source in a new coordinate.
The notation $[\,\cdot\,]_{\log}$ retains the coefficient of $\ln(R/\epsilon)$, so the susceptibility measures the curvature of that coefficient as a function of the chosen flux.
At $n=3$, the predicted value is $-2k_R/3$ throughout the interval $-1<a_L<1$.
\\

\noindent
For a source-dependent operator $\mathcal O$, differentiation of a normalized expectation value gives
\begin{equation}
\partial_{a_L}\langle\mathcal O\rangle_X
=\langle\partial_{a_L}\mathcal O\rangle_X
-\langle\mathcal O\,\partial_{a_L}S_X\rangle_{X,c}.
\label{junction:expectationderivative}
\end{equation}
Choosing $\mathcal O=\partial_{a_L}S_X$ gives both terms in $H_X$, with a minus sign for the contact contribution.
The connected term contains a product of operators, so its sign need not be positive for a complex Euclidean measure.
Taking the real part extracts the parity-even coefficient $w_n$ of the logarithm of the magnitude.
\\

\noindent
Exchanging differentiation and logarithm extraction also requires uniform control of the source.
With $t=\ln(R/\epsilon)$, we write the power-subtracted real logarithm of the partition-function ratio near a fixed source $a_0$ as $G_n(a,t)=w_n(a)t+r_n(a,t)$, where $a=a_L$ and $w_n$ is twice differentiable.
A sufficient condition on a fixed source neighborhood $I\subset\mathbb R$ of $a_0$ is
\begin{equation}
\lim_{t\to+\infty}\sup_{a\in I}\frac{|\partial_a^j r_n(a,t)|}{t}=0
\quad(j=0,1,2),\qquad
\frac{\partial_a^2G_n(a,t)}{t}
=w_n''(a)+\frac{\partial_a^2r_n(a,t)}{t}.
\label{junction:uniformresponse}
\end{equation}
The last term goes to zero uniformly under the stated bound, leaving the curvature $w_n''$ of the logarithmic coefficient.
A remainder can be tiny and still have large curvature if it oscillates increasingly rapidly as a function of source.
For example, $r(a,t)=t^{-1}\cos(t^2a)$ is uniformly small for large $t$, yet $t^{-1}\partial_a^2 r(0,t)=-t^2$.
When the cap width and ultraviolet cutoff shrink together, this estimate must hold along their joint path to justify the physical susceptibility.
A bound at each fixed positive width controls the result of taking those limits in order.
\\

\noindent
A nonlinear parametrization $a_L=a_L(u)$ obeys the exact relation
\begin{equation}
\frac{d^2 w_n}{du^2}
=\left(\frac{da_L}{du}\right)^2\partial_{a_L}^2w_n
+\frac{d^2a_L}{du^2}\partial_{a_L}w_n.
\label{junction:sourcechainrule}
\end{equation}
The first term tells us how a change in the unit of flux rescales the curvature measured with respect to that flux.
The second appears because equal steps in $u$ need not be equal steps in $a_L$.
At the Weyl-symmetric stationary point, $\partial_{a_L}w_n=0$, so only the factor $(da_L/du)^2$ survives.
With all local contact terms included, one can therefore compare with the anomaly prediction either in the physical Cartan-flux variable $a_L$ or by converting the measured curvature with this rule.
\\

\noindent
Three resolved sphere measurements also give a curvature test when no derivative is known to exist.
The integer $p=(n-1)s_2\in\{0,\ldots,n-1\}$ sets the flux $a_L=p-(n-1)/2$, so one step in $p$ is one unit of $a_L$.
As $p$ changes, a spinor transported around the exterior sees the same group element even though the flux through the cap changes.
At these points the real bounds give $C_n^{\rm real}(p)=Nn/(n-1)$ for $n\ge3$, while the prescription gives
\begin{equation}
C_n^{\rm anom}(p)=k_R\left[1-\frac{p(n-1-p)}{n(n-1)}\right].
\end{equation}
The central difference uses the interior labels $p=1,\ldots,n-2$ so that all three arguments $p-1,p,p+1$ lie in the prescribed set.
The unrescaled central difference gives Eq.~(\ref{split:discrete}).
{Equivalently, $\delta_p^2 w_n$ is the coefficient of $\ln(R/\epsilon)$ in $\ln|\langle D\rangle_{p+1}\langle D\rangle_{p-1}/\langle D\rangle_p^2|$ at fixed $n$.}
For $n=3$, the two outer arguments are exchanged by the flavor Weyl reflection in a covariant family.
Even when identity, monodromy and single-sheet contributions cancel, the three resolved caps carry distinct flux distributions.
A change of completion with nonlinear dependence on $p$ can affect this test and must be kept fixed.
\\

\noindent
There is also a first-variation result before any shortening assumption.
We take a common smooth, Weyl-covariant family in which the splitting enters only through a Cartan flavor source of amplitude $a_L$, including its scalar and auxiliary partners.
The neutral plane $D_1$ is invariant under exchange of planes 2 and 3 at zero residue.
Conjugation of the entire background by this exchange gives $w_n(a_L)=w_n(-a_L)$ for the real coefficient, with a symmetry-preserving choice of contact terms.
Thus, a differentiable family is stationary at balance.
If $w_n(a_L)$ is jointly analytic near $(n,a_L)=(1,0)$ after the common log extraction, we write $w_n(a_L)-w_n(0)=\chi_n a_L^2/2+O(a_L^4)$.
For fixed $f=s_2-s_3$, this gives
\begin{equation}
C_n(f)-C_n(0)=-\frac{n-1}{8}\chi_n f^2+O((n-1)^3 f^4) .
\end{equation}
Here the arguments $f,0$ label splittings.
All splits then have the same one-sheet limit, and their first relative slope measures the round susceptibility $\chi_1$.
\\

\noindent
The expansion follows from $a_L=(n-1)f/2$, for which the quadratic change of $w_n$ is $\chi_n(n-1)^2f^2/8$.
The one-sheet subtraction is independent of the split because all these source families meet at $a_L=0$ when $n=1$.
The factor $-(n-1)^{-1}$ in the entropy therefore converts the quadratic change of $w_n$ into $-(n-1)\chi_nf^2/8$, while its quartic remainder becomes $O((n-1)^3f^4)$.
Joint analyticity or an equivalent uniform expansion is essential here; separate differentiability at each fixed $n>1$ does not by itself control the limit $n\to1$.
The value $\chi_1=-2k_R$ extrapolates from Eq.~(\ref{split:response}).
Its magnitude requires the coupled susceptibility.
\\

\noindent
There is a second comparison at an odd replica $n\ge3$.
At balance, $p_0=(n-1)/2$ is integral.
We set $u=a_L=p-p_0$ and take $|u|\le1/2$, so $d_n=|u|/n$.
Eq.~(\ref{stable:response}) gives, without assuming a smooth minimizing family,
\begin{equation}
0\le C_n^{\rm real}(u)-C_n^{\rm real}(0)
\le \frac{N u^2}{n(n-1)} .
\label{split:localbound}
\end{equation}
The centered difference divided by $u^2$ is bounded above by $2N/[n(n-1)]$.
Here $w_n^{\rm real}=n w_1^{\rm real}-(n-1)C_n^{\rm real}$ in the same normalization.
The corresponding lower limit of its centered second quotient is therefore at least $-2N/n$; no second derivative needs to exist.
In contrast, Eq.~(\ref{split:response}) for the simple Levi gives $-4(N-1)/n$, whose leading term is twice as negative as the classical lower edge.
The probe approximation controls the order-$N$ comparison.
At $n=3$, the real quotient lies between $-2N/3$ and zero, whereas the straight probe gives $-4N/3$.
Thus, even an arbitrarily small change of split can distinguish the two prescriptions with a single centered response about balance.

\subsection{Radial Check of Straight-Probe Response}\label{std:sub3837}

\noindent
The straight brane provides a gravitational check on the response to changes in the left flux.
We hold the replica number $n$ fixed and set the scalar residue to zero.
With $u=(n-1)/(2n)$, $b=a_L/n$ and $t_{2,3}=u\pm b$, a change of $b$ alters both the electric sources $q_2,q_3$ and the squared radius $B$ at which the replica circle contracts.
\begin{align}
q_{2,3}&=u(1-u)\pm b+b^2, &
B&=(1-u)^2-b^2 .
\end{align}
The straight probe's metric entries along $(\tau,r,v,\xi_1)$ are $f/\sqrt H$, $\sqrt H/f$, $r^2\sqrt H$ and $1/\sqrt H$.
The real electric pullback vanishes in the regular gauge of Eq.~(\ref{p:result}).
The first two entries multiply to one and the last two to $r^2$, so the area density, their product's square root, is $r$ for every charge split.
The straight brane stays stationary as the sources vary, and its radial integral changes only through its lower endpoint, with the outer cutoff fixed.
It gives $\partial_{a_L}^2w_n^{\rm wind}=2NnB''=-4N/n$, reproducing the straight-probe action response of Ref.~\cite{Huang:2026gqx}.
\\

\noindent
The radial integral also displays the normalization of this derivative.
With $T_3=N/(2\pi^2)$ in unit AdS radius, the factors from the thermal circle, the wrapped internal circle, and $V_1=2\ln(R/\epsilon)+O(1)$ give
\begin{align}
[I_n^{\rm bare}]_{\log}
&=4Nn\int_{\sqrt B}^{\Lambda}r\,dr
=2Nn(\Lambda^2-B),\nonumber\\
[\ln\langle D\rangle_n^{\rm bare}]_{\log}
&=-[I_n^{\rm bare}]_{\log}=2Nn(B-\Lambda^2).
\label{junction:bareprobeintegral}
\end{align}
The leading subtraction at fixed $\Lambda$ removes the term $-2Nn\Lambda^2$, leaving $w_n^{\rm wind}=2NnB$.
Since $B=(1-u)^2-a_L^2/n^2$ at fixed $n$, its second derivative is $B''=-2/n^2$ and hence $2NnB''=-4N/n$.
The sign of the response follows from $\ln\langle D\rangle=-I_n$, rather than from a choice of radial-coordinate convention.
\\

\noindent
In the five-dimensional Fefferman--Graham coordinate $z$ normalized by $\lim_{r\to\infty}z(r)r=1$, $-d\ln z/dr=H^{1/6}/\sqrt f$.
Consequently
\begin{equation}
r^2=z^{-2}+c_{\rm FG}+O(z^2),\qquad
c_{\rm FG}=\tfrac12-(q_2+q_3)/3 .
\end{equation}
The asymptotic inversion can be derived directly from the STU functions.
Writing $Q_{\rm STU}=q_2+q_3$ and $P_{\rm STU}=q_2q_3$, solely in this expansion, gives
\begin{align}
H&=1+\frac{Q_{\rm STU}}{r^2}+\frac{P_{\rm STU}}{r^4},
&f&=r^2+Q_{\rm STU}-1+\frac{P_{\rm STU}}{r^2},
\nonumber\\
\frac{H^{1/6}}{\sqrt f}
&=\frac1r\left[1+\frac{1/2-Q_{\rm STU}/3}{r^2}
+O(r^{-4})\right],
&z&=\frac1r\left[1+\frac{c_{\rm FG}}{2r^2}
+O(r^{-4})\right].
\label{junction:fgseries}
\end{align}
The first correction follows from $H^{1/6}=1+Q_{\rm STU}/(6r^2)+O(r^{-4})$ and $f^{-1/2}=r^{-1}[1-(Q_{\rm STU}-1)/(2r^2)+O(r^{-4})]$.
Integration of $d\ln z/dr=-r^{-1}-c_{\rm FG}r^{-3}+O(r^{-5})$ fixes the displayed expression for $z$, with its integration constant chosen by $\lim_{r\to\infty}z(r)r=1$.
Squaring and inverting gives $r^2=z^{-2}+c_{\rm FG}+O(z^2)$.
At fixed $z$, the finite coefficient left after removing the leading divergence is $2Nn(B-c_{\rm FG})$.
The original subtraction also has a finite part in this coordinate, $2Nn c_{\rm FG}$.
At $n=3$ the two curvatures per $N$ are $-4/9$ and $-8/9$, which add to $-4/3$.
\\

\noindent
At a fixed small cutoff $z_c$, the bare logarithmic coefficient in Eq.~(\ref{junction:bareprobeintegral}) is consequently $2Nn[B-z_c^{-2}-c_{\rm FG}+O(z_c^2)]$.
Subtracting only its divergent $z_c^{-2}$ term gives the finite value $2Nn(B-c_{\rm FG})$.
The original fixed-$\Lambda$ counterterm transforms as $2Nn\Lambda^2=2Nn[z_c^{-2}+c_{\rm FG}+O(z_c^2)]$, so keeping the same renormalization convention restores the finite contribution $2Nn c_{\rm FG}$.
The sum is again $2NnB$; retaining only the divergent part after changing coordinates would instead make a finite scheme change.
\\

\noindent
The split dependence makes the factors explicit: $q_2+q_3=2u(1-u)+2a_L^2/n^2$, so $c_{\rm FG}''=-4/(3n^2)$, whereas $B''=-2/n^2$.
The two contributions to the curvature are therefore $2Nn(B''-c_{\rm FG}'')=-4N/(3n)$ and $2Nn c_{\rm FG}''=-8N/(3n)$.
Their sum is $-4N/n$ for every replica number, so the apparent split response from changing the radial regulator is precisely canceled when the original subtraction is transformed consistently.
The Fefferman--Graham coordinate used here is a near-boundary coordinate in which the radial metric is $dz^2/z^2$, and the boundary metric is the leading coefficient of the remaining $z^{-2}$ term.
The finite-rank response also requires the coupled replica state and its contact terms.

\subsection{Information Fixed by Local Flux Response}\label{std:sub3853}

\noindent
A response to a small change in flux measures the local shape of an entropy curve.
Two preparations can give identical changes near balance and still give different values for the entropy there.
For an explicit comparison, we take three copies, fix $a_R=1$, and vary $a=a_L$ between $-1$ and $1$.
With $d(a)=\operatorname{dist}(a,\mathbb Z)$ the distance to the nearest integer, Eqs.~(\ref{split:mode}) and (\ref{split:reduced}) give the two free oscillator curves
\begin{align}
C_3^{\rm lift}(a)&=k_R(5+a^2)/6,\nonumber\\
C_3^{\rm min}(a)&=k_R[4+d(a)^2]/6 .
\label{response12:free}
\end{align}
The second line chooses the nearest fermion vertex in each mode before any further projection.
Throughout $|a|<1/2$, their difference is the constant $k_R/6$ from the right movers.
Every split derivative of positive order thus agrees in this neighborhood.
At balance, a single $T^4$ has left weight $2/3$ in both cases and right weights $1$ and $2/3$ respectively.
This accounts directly for the difference between the two entropy coefficients for the free torus at balance.
\\

\noindent
Three measurements suffice to test a finite change in flux, one at balance and two at equal distances $h$ on opposite sides, with $0<h\leq1$.
The combination $Q_h[w]=[w(h)+w(-h)-2w(0)]/h^2$ cancels any constant and any term linear in the flux.
For a quadratic dependence, it returns the curvature at every $h$, so changing $h$ tests whether the same quadratic curve persists away from balance.
The replica relation applied to the two preparations gives
\begin{align}
Q_h[w^{\rm lift}]&=-2k_R/3,\nonumber\\
Q_h[w^{\rm min}]&=-\frac{2k_R}{3}\frac{d(h)^2}{h^2}.
\label{response12:finite}
\end{align}
For $h=1/4,3/4,1$, the ratio of the second quotient to the first is $1,1/9,0$, respectively.
Independently, the classical affine angular winding sector of Eq.~(\ref{off:inf}) gives $Q_h[w^{\rm aff}]=-(2N/3)d(h)^2/h^2$ because $d_3=d(a)/3$.
For the full ten-dimensional real infimum, the two sides of Eq.~(\ref{new:plateau}), together with equality at balance, instead give
\begin{equation}
-\frac{2N}{3}\frac{d(h)^2}{h^2}
\ \le\ Q_h[w^{\rm real}]\ \le\ 0 .
\label{response12:whole}
\end{equation}
For $h=3/4$, the nearest integer is one, so $d(h)=1/4$ and the squared ratio in the bound is $(1/4)^2/(3/4)^2=1/9$.
The allowed interval for $Q_{3/4}[w^{\rm real}]/N$ is therefore $[-2/27,0]$.
At $h=1$, the distance vanishes, and both bounds give zero, irrespective of whether a regular minimizer exists between the screened points.
\\

\noindent
For a Weyl-even physical family with a common regulator, the exact identity $C_3(0)=C_3(1)+Q_1[w_3]/4$ needs only three values.
If $w_3'$ is absolutely continuous on $[0,1]$, twice integrating the response gives the equivalent formula
\begin{equation}
C_3(0)=C_3(1)+\tfrac12\int_0^1(1-a)w_3''(a)\,da .
\label{response12:integral}
\end{equation}
Evenness gives $Q_1[w_3]=2[w_3(1)-w_3(0)]$, while replica subtraction gives $C_3(0)-C_3(1)=[w_3(1)-w_3(0)]/2$.
The finite-difference formula therefore uses only the values at $a=-1,0,1$.
For the integral formula, evenness and differentiability give $w_3'(0)=0$, hence $w_3'(a)=\int_0^a w_3''(t)\,dt$.
Integrating again counts $w_3''(t)$ once for each $a$ from $t$ to 1, producing the weight $1-t$ in Eq.~(\ref{response12:integral}).
The anomaly curve gives $-k_R/6$ for the integral term.
An independent measurement of $C_3(1)=k_R$ and $Q_1[w_3]=-2k_R/3$ on the same physical path would therefore yield $C_3(0)=5k_R/6$.
Using the smooth endpoint in Eq.~(\ref{new:local}) for this purpose requires matching it to that path.
A curvature measurement near balance alone leaves both the right-sector offset in Eq.~(\ref{response12:free}) and the response farther from balance undetermined.
\\

\noindent
The minimized free curve changes branch at the flux $a=1/2$, where zero and one are equally near.
On $0\leq a\leq1$, the distance to the nearest integer is $d(a)=a$ on the first half and $d(a)=1-a$ on the second.
The ordinary curvature of $w_3^{\rm min}$ is $-2k_R/3$ on each open half, yet the slope jumps upward by $2k_R/3$ where the branches meet.
To recover this jump by integrating the curvature, the distributional second derivative includes the term $(2k_R/3)\delta(a-1/2)$, with $\delta$ normalized to unit integral.
The weight $1-a$ equals $1/2$ at the jump, so this point contributes $k_R/3$ to the weighted integral.
The smooth part contributes $(-2k_R/3)\int_0^1(1-a)\,da=-k_R/3$, and the two pieces cancel exactly as the unit-step comparison requires.
The ordinary absolutely-continuous formula does not apply to this kinked curve.
At the same time, the finite-difference identity remains exact without a differentiability assumption.

\section{Anomaly Inflow and Charge Selection}\label{app:inflow}

\noindent
The rotation response of the straight brane depends on the curvatures of the two planes normal to its fixed circle, and their product fixes the relative normalization of the two currents.
For an internal torus bundle specified independently of the spin structure, there is no additional global anomaly phase. However, a state with the correct rotation charge can still have zero overlap with the cap.
At balanced sources and fixed replica number, a brane on the geodesic with no extra charged excitations cannot lower its energy by an amount of order $N$ relative to the straight brane if both combined rotation charges agree up to terms of order one.

\subsection{Normal Flux and Current Normalizations}

\noindent
The fixed-circle calculation in Sec.~\ref{std:sub3884} gives the normal curvature factor $b_2b_3$.
Its coefficient determines the response of the straight D3 probe to background rotations.
The same normalization follows from the geometry of the two planes normal to the fixed circle.
\\

\noindent
The fixed circle lies entirely in the trivial plane.
We obtain a second normalization by integrating the angular form once around this circle, which gives one.
Restricting the Thom class of the two normal planes to their zero section then supplies the remaining factor, the Euler class $e(L_2\oplus L_3)=b_2b_3$.
\\

\noindent
A Thom class can be represented by a form supported near the zero section of the normal bundle and normalized to have unit integral over each oriented fiber.
When restricted to the zero section itself, this class gives the Euler class of the normal bundle.
Each of the two complex normal lines contributes its own curvature, which explains the product $b_2b_3$.
Its degree is four, exactly what remains of a five-form after we integrate one direction around the circle.
\\

\noindent
The disk computation also gives a direct comparison with the left and right current conventions of Eq.~(\ref{split:descent}).
The changes of basis $b_2=x_R+x_L$ and $b_3=x_R-x_L$ apply to both the base curvatures and the fluxes, so $p_2=a_R+a_L$ and $p_3=a_R-a_L$.
Substitution gives $p_3b_{2,B}+p_2b_{3,B}=2a_Rx_{R,B}-2a_Lx_{L,B}$ and $p_2p_3=a_R^2-a_L^2$.
Multiplication by the oriented coefficient $-N$ in Eq.~(\ref{jn9:cap}) therefore gives both current terms and the angular term of Eq.~(\ref{split:descent}) with the leading level $k_R=2N$.
At finite rank, the microscopic level $2(N-1)$ multiplies the same combination in the same lift.

\subsection{Period of Character and Regulator Symmetries}

\noindent
The label of a character is the number of turns its phase makes during one full symmetry rotation.
For period $2\pi$, its weight $d(n)$ is integral, while period $4\pi$ also permits half-integral weights.
Three separate measurements at $n=1,2,3$ can give different labels unless the nonzero rays extend along a common continuously regulated family, with the same circle action and lift even if the Hilbert spaces change.
Within such a family, the label stays fixed, although an overlap with an individual energy state can vanish.
\\

\noindent
The generator $n\mathcal J$ of Eq.~(\ref{main8:charge}) contains a replica rotation and no normal azimuthal rotation.
At balance, the magnitude of its geometric replica weight is one, while the magnitude of its SU(2)$_R$ Cartan weight is $n+1$ in doublet units $\sigma_3/2$.
These weights differ from those of the compensated symmetry just established, which rotates the geometric and internal angles equally.
For one unaveraged calibration, adding a normal rotation brings the magnitudes into agreement.
The same calibration also rotates plane $1$, which contains the $\mathcal N=2$ vector scalar in this embedding.
At nonzero resolution, the two auxiliary tensors in the smooth background of Ref.~\cite{Huang:2014pda} are fixed functions of the meridional coordinates in an angle-independent frame.
The term linear in the Yang--Mills field strength and the vector scalars in the supersymmetric action of Ref.~\cite{Huang:2014pda} shows that these tensors carry vector-scalar rotation charge.
A constant rotation of this plane, with these fixed sources, therefore requires a further justification.
Restoration of the exterior group away from the smoothing region does not establish its Ward identity for the state prepared inside the region.
\\

\noindent
Eq.~(\ref{jn9:inflow}) matches the local symmetry response at order $N$.
Following a charge on the microscopic sphere additionally requires a common action of the symmetry on both regulated rays, including the boundary definitions of the conserved generators.
The rays must persist continuously from the round vacuum with nonzero magnitude.
\\

\noindent
The spatial section of the smooth unwound Lorentzian outer cap illustrates what the character of the compensated rotation $K_j=B_\psi+\varepsilon R_j$ of Sec.~\ref{std:sub4052} can distinguish.
At $k=0$, Eq.~(\ref{cap9:charges}) gives $S_0(s)=1$, $\Delta J_i=-N$ in the occupied plane, and $\Delta J_j=0$ in the spectator plane.
Its relative $B_\psi$ moment also vanishes, so this cap and the straight probe have the same $K_j$ weight even though their occupied-plane charges differ.
If the end ray has that weight, the $K_j$ test allows both classical lines, and their individual overlaps still depend on the preparation.

\subsection{Flat Internal Phases and Spin Bordism}

\noindent
Even after the local anomaly cancels, a closed spin three-manifold carrying flux might in principle detect a phase.
For an internal torus $T^{r_T}=$U(1)$^{r_T}$ with $r_T\in\mathbb Z_{\ge0}$, we take a lift in which the spin structure and gauge bundle are specified independently.
A remaining flat phase would be tested by $\Omega^{\rm Spin}_3(BT^{r_T})$.
The Atiyah--Hirzebruch spectral sequence leaves one candidate group in total degree three, $H_2(BT^{r_T};\mathbb Z_2)$.
The relation $\mathrm{Sq}^2x_i=x_i^2$ for the mod-two generators $i=1,\ldots,r_T$ shows that each candidate comes from an integral class in $H_4(BT^{r_T};\mathbb Z)$~\cite{Davighi:2019rcd}.
The next step explains why each such image becomes zero in the final group.
\\

\noindent
Two closed spin manifolds with bundles are spin bordant if they are the oppositely oriented ends of a higher-dimensional spin manifold whose bundle extends over it.
The symbol $BT^{r_T}$ denotes the classifying space of torus bundles, and $\Omega^{\rm Spin}_3(BT^{r_T})$ groups three-dimensional examples by this equivalence.
The Atiyah--Hirzebruch spectral sequence assembles candidates for that group from the ordinary homology of $BT^{r_T}$ and the spin bordism groups of a point.
The second stage of this calculation, called the second page, is
\begin{align}
E^2_{p,q}&=H_p(BT^{r_T};\Omega_q^{\rm Spin}({\rm pt})),
\qquad p,q\in\mathbb Z_{\ge0},\nonumber\\
\Omega_0^{\rm Spin}({\rm pt})&=\mathbb Z,\qquad
\Omega_1^{\rm Spin}({\rm pt})=\Omega_2^{\rm Spin}({\rm pt})=\mathbb Z_2,
\qquad \Omega_3^{\rm Spin}({\rm pt})=0.
\label{junction:ahss}
\end{align}
The indices $p$ and $q$ are respectively the base-homology degree and the spin-bordism coefficient degree, and total degree three means $p+q=3$.
The classifying space has only even-dimensional homology, so the only surviving candidate of total degree three is $E^2_{2,1}=H_2(BT^{r_T};\mathbb Z_2)$.
The differential $d_2:E^2_{4,0}\to E^2_{2,1}$ is dual to the degree-two Steenrod square after reduction modulo two.
The Steenrod square is a cohomology operation, and on a degree-two torus Chern generator $x_i$, with $i=1,\ldots,r_T$, it satisfies $\mathrm{Sq}^2x_i=x_i^2$.
The integral degree-four cycles dual to the separate squares $x_i^2$ therefore map onto every basis vector of $H_2(BT^{r_T};\mathbb Z_2)$, proving surjectivity and eliminating the last candidate.
The result does not address a quotient identifying fermion parity with an internal center, nor a geometry with a different spin or spin--charge structure.
\\

\noindent
The surjectivity can be checked component by component.
For $i,j\in\{1,\ldots,r_T\}$, if $z_j\in H_4(BT^{r_T};\mathbb Z)$ is dual to $x_j^2$, then the defining pairing of the differential gives
\begin{equation}
\langle x_i,d_2z_j\rangle
=\langle\mathrm{Sq}^2x_i,z_j\bmod2\rangle
=\langle x_i^2,z_j\bmod2\rangle=\delta_{ij}\pmod2.
\label{junction:bordismpairing}
\end{equation}
In Eq.~(\ref{junction:bordismpairing}), the Kronecker symbol is one for $i=j$ and zero for $i\ne j$, with neither index summed.
Thus, $d_2z_j$ is the $j$th basis vector, and the incoming map reaches every candidate.
At each stage, a differential squares to zero, so every incoming image lies in the kernel of the outgoing map.
The next group is the quotient of that kernel by the incoming image, here $E^3_{2,1}=\ker(d_2^{\rm out})/\operatorname{im}(d_2^{\rm in})$.
Because the image already fills $E^2_{2,1}$, the kernel is the same whole group and the quotient is zero.
All other entries at total degree three vanish as well, ruling out a flat internal-torus anomaly for these ordinary bundles with independent spin structure.
The geometric lift and the local terms used to define charges at the cut still enter the cap preparation.

\subsection{Comparison at Fixed Compensated Charges}

\noindent
The two compensated generators $T_\vartheta=B_\vartheta+\varepsilon J_R$ and $T_\psi=B_\psi+\varepsilon J_R$ use unit geometric rotations of the $2\pi$-periodic bosonic angles $\vartheta$ and $\psi$, with a common specified lift on spinors.
Here $B_\vartheta$ and $B_\psi$ generate rotation of the replica and normal angles, respectively, and $\Delta$ denotes a difference of moments evaluated in that lift.
On the geodesic fixed locus, the relative-cycle argument gives $\Delta B_\psi=0$.
Solving the two linear charge relations there yields
\[
\Delta J_R=\varepsilon\,\Delta T_\psi,\qquad
\Delta B_\vartheta=\Delta T_\vartheta-\Delta T_\psi .
\]
{At balance, $t_2=t_3=(n-1)/(2n)$ and $J_2+J_3=2J_R$, so Eq.~(\ref{main8:charge}) reduces to
\[
\Delta\mathcal J=\frac{n+1}{n}\,\Delta J_R-\Delta P_\tau .
\]
The coordinate relation $\vartheta=\tau/n$ gives $\partial_\vartheta=n\partial_\tau$, with the sign of the generator on fields fixed by the choice of active rotation.
For fixed finite $n$, matching both $T_\psi$ and $T_\vartheta$ to the straight weights up to $O(N^0)$ therefore gives $\Delta J_R=O(N^0)$ and $\Delta P_\tau=O(N^0)$ on the geodesic.
The bound $\Delta E\geq-\Delta\mathcal J$ then excludes a negative energy difference of order $N$, including that of the collapsing third-replica sequence, in this matched-lift, undressed comparison.}
Off the geodesic, the independent normal angular momentum enters the comparison.
A match of the conserved boundary lifts and a uniformly controlled nonzero total leading pairing are logically distinct from the local inflow test and from each other.

\section{Comparisons, Matching Conditions, and Saddle Weights}\label{app:comparisons}

\noindent
A protected trace around a time circle determines a vacuum energy. At the same time, the spatial replica also depends on the amplitudes for preparing and receiving states at the two ends of the cut.
The one-charge localization result and the compact torus calculation provide two comparisons in which the boundary coefficient is known, and varying the cap width tests what is still missing for the balanced interacting defect.
At three balanced copies, the straight brane and the lowest limiting real action give different classical estimates.
Their contributions to the entropy depend on the weights of the configurations in the replica amplitude and on possible cancellations when these contributions are added.

\subsection{Anomaly, Vacuum Energy, and Spatial Replica}

\noindent
Ref.~\cite{Huang:2026gqx} studied a Gukov--Witten surface coupled to a four-dimensional gauge theory.
The $(4,4)$ gauged linear sigma model describes the surface fields, whose flavor current couples to a gauge field of the surrounding $\mathcal N=4$ theory.
One way to find the anomaly is to add the contributions of the surface fermions.
Another follows from the variation of the surrounding action under a symmetry transformation to the surface, where it gives the same coefficient.
\begin{equation}
k_R=N^2-\sum_{I=1}^{\nu}N_I^2,
\qquad
I_4=-\frac{k_R}{2}\big[c_2(\mathtt L)-c_2(\mathtt R)\big].
\label{comparison:anomalyinput}
\end{equation}
The defect divides $N$ colors into $\nu$ blocks of positive sizes $N_I$, where $1\leq\nu\leq N$, $I=1,\ldots,\nu$ and $\sum_{I=1}^{\nu}N_I=N$.
There are $N^2$ ordered pairs of colors, and $\sum_{I=1}^{\nu}N_I^2$ counts the pairs whose two colors lie in the same block.
Their difference therefore counts ordered pairs that cross between blocks.
The second Chern classes $c_2(\mathtt L)$ and $c_2(\mathtt R)$ describe the topology of the background gauge fields for the two preserved R symmetries.
For blocks of sizes $1$ and $N-1$, the single distinguished color can be paired with each of the other $N-1$ colors in either order, giving $k_R=2(N-1)$.
This counting fixes the symmetry coefficient before we calculate any entropy.
\\

\noindent
Ref.~\cite{Huang:2026gqx} also followed the theory around a circle in time while tracking its symmetry charges.
In the Schur limit, the states counted by this protected trace form a representation of the ambient chiral algebra, a set of symmetry-protected operators whose products can be described in two dimensions.
The defect selects a representation whose lowest weight, $h_\sigma=-k_R/4$, fixes the leading exponent in that trace.
The corresponding vacuum energy is $E_C=\omega_2 h_\sigma=-k_R\omega_2/4$, where $\omega_2$ is the remaining rotation weight.
Closing a circle in time sums over states that return to themselves, with the charge weights prescribed by the trace.
A spatial cut has two ends, and a state contributes there only if the first end can prepare it and the second can receive it.
Using the time-circle result in Eq.~(\ref{standard:comparison}) therefore requires the replica prescription or an independent identification of the states, sources and end amplitudes on the spatial geometry.
\\

\noindent
The sign of a single squared norm illustrates why a time-circle result cannot simply be read as a spatial transition amplitude.
The protected Schur algebra in Ref.~\cite{Huang:2026gqx} has central charge $c_{\rm Schur}=-12c_{4d}<0$, where $c_{4d}$ is the positive four-dimensional Weyl-anomaly coefficient.
The operators $\mathsf L_m$, called Virasoro modes, generate conformal transformations in the protected algebra and are indexed by integers $m$.
They obey $\mathsf L_m|0\rangle=0$ for $m\geq-1$ in the vacuum normalized by $\langle0|0\rangle=1$.
With the ordinary unitary adjoint $\mathsf L_m^\dagger=\mathsf L_{-m}$, the squared norm of $\mathsf L_{-2}|0\rangle$ would be $\langle0|\mathsf L_2\mathsf L_{-2}|0\rangle$.
The reversed product has zero expectation because $\mathsf L_2$ annihilates the vacuum, so the commutator gives
\begin{align}
\bigl\|\mathsf L_{-2}|0\rangle\bigr\|^2
&=\langle0|[\mathsf L_2,\mathsf L_{-2}]|0\rangle\nonumber\\
&=\langle0|(4\mathsf L_0+c_{\rm Schur}/2)|0\rangle
=\frac{c_{\rm Schur}}2<0.
\label{comparison:schurnorm}
\end{align}
The $4\mathsf L_0$ term also annihilates the vacuum, leaving only the negative central term.
A squared norm in the spatial problem must be nonnegative, so these protected modes with this adjoint cannot supply the inner product required in Appendix~\ref{junction:sufficientconditions}.
This is consistent with unitarity of the four-dimensional theory, since the Schur construction retains classes of operators selected by a supercharge whose square vanishes.
A spatial calculation still needs its own inner product and the normalization of both end states.

\subsection{Boundary Calculations and Conditions for Agreement}

\noindent
With one applied charge, we can calculate the scale dependence directly in the interacting theory.
Appendix~\ref{std:localize} specifies the smooth background, supercharge, defect orientation, lift of normal rotations, flavor scalar and auxiliary fields.
Localization reduces the ratio of partition functions to an integral on a prescribed contour.
Each positive root pairs two distinct color eigenvalues, and pairs within a single Levi block cancel in the ratio.
In the regular chamber, each of the $N_I N_J$ pairs connecting blocks $I<J$ contributes two powers of the sphere radius.
Squaring $N=\sum_{I=1}^{\nu}N_I$ gives their total exponent, $2\sum_{1\le I<J\le\nu}N_I N_J=N^2-\sum_{I=1}^\nu N_I^2=k_R$.
After rescaling the Coulomb integral in Eq.~(\ref{new:local}), we obtain $C_n^{\rm loc}=k_R$, in agreement with the one-charge prediction of Eq.~(\ref{standard:comparison}).
This calculation keeps the angular cap width and profile fixed.
If the replica-subtracted cutoff error has no logarithm, the same value holds for the shrinking cap precisely when its logarithm cancels against the one-sheet contribution.
\\

\noindent
At balanced charges, the defect's orientation matters for localization.
The supercharge at the poles selects a plane among the scalar fields, and rotating the defect to preserve it can change the defect's orientation relative to the applied sources.
The rotated surface may share the original Levi subgroup and anomaly while defining a different partition function.
The finite-rank scale test at one charge therefore leaves open the entropy of the original balanced defect and the identification with a singular cap.
\\

\noindent
For the isolated calculation, the fields take values on $(T^4)^{m_T}$ and start in the vacuum with zero target momentum and winding.
The cap carries the minimal commuting symmetry source and contains no charged insertion.
We use the replica twist and its covering geometry from Refs.~\cite{Giveon:2015cgs,Lunin:2000yv} and follow the shift of the current modes under flux, called spectral flow~\cite{Benjamin:2020swg}.
The two applied rotations $a_R=(n-1)/2$ and $a_L=(n-1)(s_2-s_3)/2$ fix the weights in Eq.~(\ref{intro:freeweights}).
Adding their charge contributions to the geometric cost of the join gives Eq.~(\ref{intro:freeentropy}).
With $m_T=N-1$, this reproduces Eq.~(\ref{standard:comparison}) at finite rank, including $C_3=5(N-1)/3$ at balance.
\\

\noindent
The regular center of the disk prepares the vacuum.
In the axially symmetric minimal source, radial evolution multiplies each state of definite charge and weight by a known factor without mixing the states in this basis.
It therefore fixes both the state on the rim and its amplitude, including the response to geometry and flux.
An exterior state of lower energy can contribute only if both ends overlap with it.
For the coupled defect, the same calculation requires integrating over the surrounding fields as well.
\\

\noindent
Carrying this calculation over to another theory requires three kinds of information.
First, the currents and stress tensor must act within a unitary sector with $c_L=c_R=3k_R$ and a normalizable reference state, or the observable must admit an equivalent reduction.
The full sources must preserve that sector and give the exterior energy used in the propagation.
Second, the two caps must see that energy with a total amplitude bounded above and away from zero in magnitude.
Lower energies must have zero net contribution and higher energies must stay negligible relative to the leading term throughout the cutoff limit.
Third, the overall normalization, including metric, cap and cutoff factors, must reproduce the physical replica ratio.
Tab.~\ref{comparison:conditions} records which of these sufficient conditions are verified in each theory.

\begin{table}[!t]
\centering\small
\caption{Conditions for the present current-algebra route.
The compact-model column refers to the specified vacuum, minimal sources, and normalized twist pairing.
Failure of full tensor-product factorization in the coupled theory does not exclude a protected invariant reduction.}
\label{comparison:conditions}
\begin{tabular}{@{}p{.24\linewidth}p{.32\linewidth}p{.36\linewidth}@{}}
\hline
Input & Compact torus model & Coupled Gukov--Witten defect
\\
\hline
States retained & The currents and stress tensor act in a known sector with a normalizable vacuum.
& The surface interacts with its surroundings.
A closed set of protected states for this calculation is still sought.
\\
Action of applied sources & The current coupling fixes the shift under flux.
The response to local rescaling is known.
& It remains to include the surrounding currents and the fields required by supersymmetry in the same evolution.
\\
States seen by both caps & Both caps couple to the regular vacuum.
Their overlap with lower charged sectors vanishes.
& Which spatial states can propagate from one cap to the other is unknown.
\\
Overall cap amplitude & The normalized endpoint amplitude and the smooth cap calculation give the scale dependence.
& The unknown slope $\mathcal D_3$ measures the excess cap response over the compact model.
\\
Removal of the cutoff & The endpoint correlation gives the entropy directly in its specified regulator.
& With uniform matching and zero cutoff-error slope, agreement requires $\mathcal D_3=0$.
\\
\hline
\end{tabular}
\end{table}

\subsection{End Normalization and Cap-Width Tests}

\noindent
A preparation can send the same state into the exterior and still multiply its amplitude by a scale-dependent number.
This matters because the observable is the logarithm of a ratio of amplitudes.
The simplest example adds a term proportional to the identity operator to the generator of radial evolution.
\begin{equation}
\begin{aligned}
H_{\rm cap}(s)&=H_{\rm current}(s)+u(s)\mathbf 1,\\
U_{\rm cap}(s_{\rm out},s_{\rm in})
&=\exp\!\left[-\int_{s_{\rm in}}^{s_{\rm out}} u(s)\,\dd s\right]
U_{\rm current}(s_{\rm out},s_{\rm in}).
\end{aligned}
\label{comparison:identitysource}
\end{equation}
Radial time $s$ runs from the regulated inner radius $s_{\rm in}$ to the rim $s_{\rm out}$.
The identity $\mathbf 1$ multiplies every state equally, so the factor containing $u(s)$ can be taken outside the current evolution even when the latter varies with $s$.
The prepared state has the same relative components and exterior energy but a different amplitude.
If the new factor adds $\gamma_n$ to the logarithmic coefficient $w_n$, its contribution to the entropy is
\begin{equation}
\delta C_n=\frac{n\gamma_1-\gamma_n}{n-1}.
\label{comparison:scalarnormalization}
\end{equation}
A factor that contributes the same logarithm on every sheet gives $\gamma_n=n\gamma_1$ and disappears from the entropy.
In the torus model, we evaluate the current and metric contributions directly, and the remaining fixed-profile cap factor has a uniformly bounded logarithm.
More generally, we call the nonzero multiplier left after these calculations $F_n$.
Its effect on the real entropy coefficient vanishes precisely when its logarithm after one-sheet subtraction grows more slowly than $\ln(R/\epsilon)$, as expressed by
\begin{equation}
\ln\left|\frac{F_n}{F_1^n}\right|=o\!\left(\ln\frac R\epsilon\right).
\label{comparison:residualnorm}
\end{equation}
Here $o(L)$ means that the ratio to $L=\ln(R/\epsilon)$ tends to zero.
A multiplier $|F_n/F_1^n|$ bounded above and away from zero meets this condition.
A multiplier proportional to $(\epsilon/R)^p$, with $p>0$, gives a logarithm $-pL+O(1)$ and raises $C_n$ by $p/(n-1)$.
\\

\noindent
{The same subtraction quantifies the effect of changing the cap prescription itself.
For two complete prescriptions $a,b$ at the same exterior sources, we write $G_j^{(p)}=(Z_{D,j}/Z_{0,j})^{(p)}$ for $p\in\{a,b\}$ and $j\in\{1,n\}$, with a common power-subtraction scheme.
If all four ratios are nonzero, $F_j=G_j^{(b)}/G_j^{(a)}$ is defined even when the change alters the propagated state.
At fixed integer $n>1$, division of their normalized replica ratios gives
\[
C_n^{(b)}-C_n^{(a)}
=-\frac{1}{n-1}\lim_{L\to\infty}
\frac{\ln|F_n/F_1^n|}{L},
\qquad L=\ln(R/\epsilon),
\]
provided the logarithmic limits exist along the prescribed cutoff trajectories.
Thus, a change of cap data can alter the finite amplitude while leaving its entropy coefficient unchanged.
A different coefficient would require a logarithm that survives this one-sheet subtraction.
For the coupled GW observable, the prescribed sources and insertions fix which cap amplitudes enter each $G_j$.
A different insertion or source profile defines a second preparation whose equivalence for this coefficient would have to be established by such a comparison.}
\\

\noindent
For the surface in Ref.~\cite{Huang:2026gqx}, four-dimensional gauge fields couple directly to the surface flavor current.
This coupling prevents an exact separation of the whole theory into independent surface and ambient factors.
A smaller set of states might remain closed under the sources that join the copies.
Establishing that possibility requires knowing which states the two disks prepare and what overall factor those disks supply.
The known anomaly and the trace around time do not determine these spatial data, so a calculation with the original coupling is needed to test the prediction of Ref.~\cite{Huang:2026gqx}.
\\

\noindent
A second compact-model calculation varies the cap size while keeping the sphere fixed.
The angular width $\eta$ measures the cap size as a fraction of the sphere radius, and $B_n^{\rm 2d}$ denotes the coefficient of $\ln(1/\eta)$.
For $c_L=c_R=3k_R$, the metric and flux responses give
\begin{equation}
B_n^{\rm 2d}=\frac{k_R(n-1)^2}{n}s_2s_3,
\qquad B_3^{\rm 2d}\big|_{s_2=s_3=1/2}=\frac{k_R}{3}.
\label{comparison:isolatedcap}
\end{equation}
At three balanced copies, curvature supplies $2k_R/3$, and the current subtracts $k_R/3$, as derived in Eq.~(\ref{cap15:benchmark}).
After matching the cutoffs, their sum reproduces the entropy found from the two endpoint operators in Eq.~(\ref{intro:freeentropy}).
In the coupled model, the surrounding gauge fields correlate the currents, and supersymmetry ties these currents to additional sources.
\\

\noindent
We can test the response to flux by varying the left rotation $a_L=(n-1)(s_2-1/2)$ through its balanced value $a_L=0$.
At fixed regulator prescription, we take the logarithm of the defect-to-empty ratio at each flux.
Supersymmetry ties scalar and auxiliary fields to the rotation, so they must vary with it.
The second derivative includes both the fluctuations of the first action variation and the second variation itself, including terms at coincident points.
The extended prescription and the isolated calculation predict the same curvature of $w_n$ as a function of $a_L$,
\begin{equation}
\chi_n\equiv\partial_{a_L}^2 w_n=-\frac{2k_R}{n}.
\label{comparison:susceptibility}
\end{equation}
For the interacting theory, Eq.~(\ref{comparison:susceptibility}) can be tested under the smoothness and cutoff assumptions of Appendix~\ref{std:sub3801}.
The combination $w_n(h)+w_n(-h)-2w_n(0)$ uses three fluxes separated by $h>0$.
Dividing by $h^2$ and taking $h\downarrow0$ gives $\chi_n$ if the second derivative exists.
At finite allowed $h$, the difference is measurable even without that limit.
Two curves differing by a constant or a linear term give the same difference, so the balanced value $w_n(0)$ must be measured separately.
\\

\noindent
A second test changes the cap width while keeping the sphere radius and three balanced copies fixed.
At each width, we divide the interacting defect-to-empty ratio by the $N-1$ torus reference partition functions evaluated with the same induced metric, commuting symmetry backgrounds, and renormalization convention.
The two surfaces have the same intrinsic curvature response, which cancels in the ratio.
Eq.~(\ref{cap15:double}) defines $\mathcal D_3$ as the coefficient of the remaining $\ln(1/\eta)$ growth.
If matching the cap width to the ultraviolet cutoff introduces no replica-subtracted logarithm and the joint limit is uniform, we obtain
\begin{equation}
C_3^{\rm coupled}=\frac{5k_R}{6}-\frac{\mathcal D_3}{2}.
\label{comparison:coupledtest}
\end{equation}
Under these assumptions, a vanishing residual slope gives the anomaly prediction.
A positive residual slope would lower the entropy coefficient by half that slope, because the three-copy replica logarithm is divided by $1-3$.
The compact reference is known, while the interacting amplitude and the error from shrinking both cutoffs together require separate calculations.

\subsection{Five-Form Sign and Classical Action Normalization}

\noindent
On the gravity side, varying the brane shape brings in a term that vanishes on the straight brane.
The scalar-gradient term in the ten-dimensional field printed in Ref.~\cite{Huang:2026gqx} has a minus sign, while the corrected field of Ref.~\cite{Suh:2021ifj} gives
\begin{equation}
G_5\big|_{\nabla X}
=+\frac{1}{2g}\sum_{i=1}^3 X_i^{-1}
\,\dd(\mu_i^2)\wedge *_5\dd X_i .
\label{standard:upliftsign}
\end{equation}
Here $g$ is the five-dimensional gauge coupling, $X_i$ are the three uplift scalars, $\mu_i$ specify the internal direction, and $*_5$ is the five-dimensional Hodge dual.
Interchanging the one-form and four-form gives $(-1)^{1\cdot4}=+1$.
Closure of the five-form selects the displayed sign in the test following Eq.~(\ref{sm:slipalpha}).
The straight potential is evaluated at fixed $\mu_i$, where $\dd(\mu_i^2)=0$.
A probe moving internally can detect the sign, while the straight action still gives $5N/3$ at balance in the common gauge.
\\

\noindent
Our comparison lets the brane change shape while keeping the boundary sources fixed.
At zero scalar residue and balanced charges, a sequence of winding shapes approaches the lower bound $-1/36$ for the normalized action shift in Eq.~(\ref{cont:third}).
To convert a normalized shift $\delta\widehat I_n$ to a coefficient, we restore the action factor $T_3(2\pi n)(2\pi)V_1$, where $T_3=N/(2\pi^2)$ and $V_1=2\ln(R/\epsilon)+O(1)$.
The two periods give $(2\pi n)(2\pi)=4\pi^2 n$.
Multiplication by the tension and by the coefficient $2$ from the geodesic length therefore gives $4Nn$.
The logarithm of the classical weight is $-I_n$, so a change in the action enters $w_n^{\rm cl}$ with the opposite sign.
With the one-sheet term held fixed, the resulting shifts are
\begin{equation}
\delta w_n^{\rm cl}=-4Nn\,\delta\widehat I_n,
\qquad \delta C_n^{\rm cl}=\frac{4Nn}{n-1}\delta\widehat I_n
\quad (\delta w_1^{\rm cl}=0).
\label{comparison:normalization}
\end{equation}
The superscript $\rm cl$ indicates that this conversion uses only the classical action of a chosen shape.
At $n=3$, inserting the limiting action subtracts $N/6$ from $5N/3$, giving $C_3^{\rm real}=3N/2$.
At finite periodic geodesic length, no smooth brane in the stated class with a regular singly wrapped end attains this limit.
Ref.~\cite{Huang:2026gqx} used the straight branch, and our minimization identifies no lower-action stationary brane that contributes to the entropy.
A physical comparison would require summing over contributing saddles, their fluctuations, and the cap amplitudes, including the constant term in $5(N-1)/3$ beyond the leading classical order.
\\

\noindent
Ref.~\cite{Huang:2026gqx} established the anomaly coefficient, checked the vacuum energy, and obtained the leading entropy on the straight brane.
Here we also allow the brane to deform, compare the one-charge result with the response to changing the sphere radius, and calculate the state at the join in the isolated model.
The black-hole index in Ref.~\cite{Chen:2023lzq} and the six-dimensional Wilson surface in Ref.~\cite{Huang:2025eze} probe other partition functions.
The open-boundary calculation is the change in the balanced interacting partition function as the cap narrows, including control of the limit in which the cutoff shrinks with it.

\subsection{Weights of Stationary and Limiting Configurations}

\noindent
We can isolate the straight contribution if both its regulated amplitude and the total defect-to-empty ratio are nonzero.
The factor $\mathcal P_n^{\rm str}$ multiplying its classical exponential includes the contour weight, fluctuations, and the pairing with the caps.
Writing all other contributions as a fraction $r_n^{\rm rel}$ of this straight amplitude gives the exact decomposition
\begin{align}
\frac{Z_{D,n}}{Z_{0,n}}
&=\mathcal P_n^{\rm str}\,
\exp\!\left[-I_n^{{\rm str},{\rm ren}}\right]
(1+r_n^{\rm rel}),\nonumber\\
\operatorname{Re}\ln\frac{Z_{D,n}}{Z_{0,n}}
&=-\operatorname{Re}I_n^{{\rm str},{\rm ren}}
+\ln|\mathcal P_n^{\rm str}|+\ln|1+r_n^{\rm rel}|.
\label{discussion:prefactoridentity}
\end{align}
For nonzero $z$, $\operatorname{Re}\ln z=\ln|z|$ makes the second line independent of the logarithm's branch.
Its three terms measure the classical action, the weight of the straight brane, and interference with other contributions.
For example, a second amplitude of equal magnitude and phase doubles the total but adds only the constant $\ln 2$.
A nearly opposite amplitude can make $|1+r_n^{\rm rel}|$ shrink with the cutoff and thereby change the logarithmic slope.
\\

\noindent
A sufficient condition for the relative remainder to leave the logarithmic coefficient unchanged is $|r_n^{\rm rel}|\le\rho<1$ throughout the regulator range under consideration, with $\rho$ independent of the removed regulator.
The triangle inequality then gives $\ln(1-\rho)\le\ln|1+r_n^{\rm rel}|\le\ln(1+\rho)$, so this term divided by $L_{\rm UV}=\ln(R/\epsilon)$ tends to zero as $L_{\rm UV}\to\infty$.
After the common power subtractions, we suppose that the prefactor coefficient $\gamma_n^{\rm pref}$ exists and apply the same argument at one sheet, obtaining
\begin{align}
\gamma_n^{\rm pref}
&=\lim_{L_{\rm UV}\to\infty}
\frac{\ln|\mathcal P_n^{\rm str}|}{L_{\rm UV}},
&w_n&=w_n^{\rm str}+\gamma_n^{\rm pref},\nonumber\\
C_n-C_n^{\rm str}
&=\frac{n\gamma_1^{\rm pref}-\gamma_n^{\rm pref}}{n-1}.
\label{discussion:prefactorentropy}
\end{align}
Here $w_n^{\rm str}$ is the logarithmic coefficient of $-\operatorname{Re}I_n^{{\rm str},{\rm ren}}$, and $C_n^{\rm str}=(nw_1^{\rm str}-w_n^{\rm str})/(n-1)$ is its replica subtraction.
If the prefactor contributes $\gamma_1^{\rm pref}$ independently on each sheet, then $\gamma_n^{\rm pref}=n\gamma_1^{\rm pref}$ and the subtraction cancels it exactly.
At fixed $n>1$, agreement at leading order in $N$ needs only $n\gamma_1^{\rm pref}-\gamma_n^{\rm pref}=o(N)$, meaning that the difference divided by $N$ tends to zero.
If $N$ increases as the regulator is removed, the prefactor slope and the bound on the other amplitudes must also be controlled along that joint limit.
For the latter, it suffices that the same $\rho<1$ works at all ranks and cutoff values under consideration.
These estimates remain open for the coupled amplitude.
\\

\noindent
Even when several contributions are as large as the straight one, we can ask whether their combined effect survives the replica subtraction.
At fixed $n>1$ and for $j\in\{1,n\}$, we collect everything multiplying the straight exponential into $M_j=\mathcal P_j^{\rm str}(1+r_j^{\rm rel})$, using matched regulators and the common power subtraction of Eq.~(\ref{discussion:prefactorentropy}).
Taking $n$ times the one-sheet logarithm in Eq.~(\ref{discussion:prefactoridentity}) and subtracting the $n$-sheet logarithm leaves the following correction,
\[
C_n-C_n^{\rm str}
=-\frac{1}{n-1}\lim_{L_{\rm UV}\to\infty}
\frac{\ln|M_n/M_1^n|}{L_{\rm UV}} .
\]
We assume that both normalized amplitudes are nonzero and that the limit exists.
Different contributions within either amplitude can still cancel before taking the magnitude.
For instance, let $\ln|M_1|$ be bounded and $\ln|M_n|=-\alpha L_{\rm UV}+O(1)$ with $\alpha>0$.
The relative weight of the joined copies then vanishes as a power of $\epsilon/R$, increasing the entropy coefficient by $\alpha/(n-1)$.
At fixed $n$, the straight result survives precisely when $\ln|M_n/M_1^n|=o(L_{\rm UV})$.
\\

\noindent
At three balanced copies and zero residue, the straight shape withstands the quadratic test. However, any direction of zero curvature requires a higher-order test.
A finite change of shape lowers the normalized real action toward $-1/36$, a bound unattained by smooth connected branes with the prescribed regular end at finite regulator.
If the straight amplitude supplies the leading nonzero term and its complete prefactor adds no order-$N$ replica logarithm, its leading entropy coefficient is $5N/3$.
Formally substituting the infimum for its action would give $3N/2$. However, the weight of the limiting shapes is unknown, and no lower-action stationary Euclidean contributor has been identified.
The normalized amplitude therefore remains the test of Ref.~\cite{Huang:2026gqx}.
\\

\noindent
Other stationary branes, real or complex, could contribute if the contour includes them and the caps couple to them.
A limit of shapes can also matter if its neighborhood carries sufficient integrated weight.
An elementary integral shows the distinction,
\begin{equation}
\int_0^1\exp(-\lambda_{\rm toy}x)\,\dd x
=\frac{1-\exp(-\lambda_{\rm toy})}{\lambda_{\rm toy}}
\sim\frac1{\lambda_{\rm toy}},
\qquad \lambda_{\rm toy}\to+\infty.
\end{equation}
The change of variables $y=\lambda_{\rm toy}x$ turns the integral into $\lambda_{\rm toy}^{-1}\int_0^{\lambda_{\rm toy}}\exp(-y)\,\dd y$.
This prefactor gives the characteristic width of the region in $x$ that contributes at leading order. However, there is no stationary point in the open interval.
For a family of branes approaching a limit, its measure, contour and normalization determine the weight of that region.
Only the scale logarithm left after one-sheet subtraction enters the entropy coefficient.
Appendix~\ref{std:sub2291} gives the additional charge and continuation tests for lower-energy rotating solutions found in real time.
\pdfbookmark[1]{References}{bibliography}

\end{document}